\documentclass[11pt]{article}
\usepackage[T1]{fontenc}
\usepackage{lmodern}
\usepackage[margin=1in]{geometry}
\usepackage{amsmath,amssymb,amsthm,mathtools}
\usepackage{microtype,enumitem,booktabs,array}
\usepackage[numbers,sort&compress]{natbib}
\usepackage{xcolor}
\usepackage{tikz}
\usetikzlibrary{arrows.meta,positioning,calc}
\usepackage[colorlinks=true,linkcolor=blue!45!black,citecolor=blue!45!black,urlcolor=blue!45!black]{hyperref}
\usepackage{fancyhdr,needspace,bookmark}
\definecolor{ink}{RGB}{24,55,85}
\definecolor{accent}{RGB}{0,98,97}
\hypersetup{pdftitle={Deterministic Graph Isomorphism in n\string^\string{o(log n)\string} Time},
  pdfauthor={MohammadTaghi Hajiaghayi and Mahdi JafariRaviz}, pdfsubject={Deterministic algorithms for graph isomorphism},
  pdfkeywords={graph isomorphism, permutation groups, string isomorphism, deterministic algorithms},
  linkcolor=ink,citecolor=accent,urlcolor=accent,bookmarksnumbered=true,bookmarksdepth=2}
\setlist{topsep=3pt,itemsep=1.5pt plus .5pt minus .5pt,leftmargin=1.65em}
\allowdisplaybreaks[1]
\newcommand{\guideentry}[2]{%
 \hyperref[app:#1]{\textbf{#1}} & \hyperref[app:#1]{#2} & \pageref{app:#1}\\}
\newcommand{\guidegroup}[1]{\addlinespace[4pt]\multicolumn{3}{@{}l}{\textbf{#1}}\\[1pt]}

\makeatletter
\g@addto@macro\normalsize{%
 \@setfontsize\normalsize\@xipt{13.2pt}
 \abovedisplayskip=8pt plus 2pt minus 2pt
 \belowdisplayskip=8pt plus 2pt minus 2pt
 \abovedisplayshortskip=3pt plus 1pt minus 1pt
 \belowdisplayshortskip=5pt plus 2pt minus 1pt
}
\normalsize
\renewcommand\section{\@startsection{section}{1}{\z@}%
 {-2.2ex plus -.7ex minus -.3ex}{.9ex plus .2ex}{\normalfont\large\bfseries}}
\renewcommand\subsection{\@startsection{subsection}{2}{\z@}%
 {-1.8ex plus -.6ex minus -.2ex}{.7ex plus .2ex}{\normalfont\normalsize\bfseries}}
\renewcommand\subsubsection{\@startsection{subsubsection}{3}{\z@}%
 {-1.5ex plus -.5ex minus -.2ex}{.5ex plus .2ex}{\normalfont\normalsize\bfseries}}
\renewcommand\paragraph{\@startsection{paragraph}{4}{\z@}%
 {1.4ex plus .5ex minus .2ex}{-1em}{\normalfont\normalsize\bfseries}}
\renewcommand\@maketitle{%
 \newpage
 \begingroup
 \centering
 {\LARGE\@title\par}
 \vskip .75em
 {\normalsize\lineskip .4em
  \begin{tabular}[t]{c}\@author\end{tabular}\par}
 \ifx\@date\@empty\else\vskip .5em {\normalsize\@date\par}\fi
 \endgroup
 \par\vskip .8em
}
\makeatother
\renewenvironment{abstract}{%
 \par\addvspace{.5\baselineskip}\normalfont\normalsize
 \begin{list}{}{%
  \setlength{\leftmargin}{.05\textwidth}%
  \setlength{\rightmargin}{\leftmargin}%
  \setlength{\labelwidth}{0pt}\setlength{\labelsep}{0pt}%
  \setlength{\itemindent}{0pt}\setlength{\listparindent}{0pt}%
  \setlength{\topsep}{0pt}\setlength{\partopsep}{0pt}%
  \setlength{\parsep}{0pt}%
 }%
 \item\relax
 {\centering\bfseries\abstractname\par}%
 \nobreak\vspace{.35\baselineskip}\noindent\ignorespaces
}{\par\end{list}\addvspace{.8\baselineskip}}
\newtheoremstyle{compactplain}
 {6pt plus 2pt minus 2pt}{6pt plus 2pt minus 2pt}
 {\itshape}{}{\bfseries}{.}{.5em}{}
\newtheoremstyle{compactremark}
 {6pt plus 2pt minus 2pt}{6pt plus 2pt minus 2pt}
 {\normalfont}{}{\itshape}{.}{.5em}{}
\theoremstyle{compactplain}

\newtheorem{theorem}{Theorem}[section]
\newtheorem{lemma}[theorem]{Lemma}
\newtheorem{proposition}[theorem]{Proposition}

\theoremstyle{definition}
\newtheorem{definition}[theorem]{Definition}

\theoremstyle{compactremark}

\DeclareMathOperator{\Alt}{Alt}
\DeclareMathOperator{\Sym}{Sym}
\DeclareMathOperator{\Aut}{Aut}
\DeclareMathOperator{\Iso}{Iso}
\DeclareMathOperator{\GL}{GL}

\DeclareMathOperator{\End}{End}

\newcommand{\F}{\mathbb F}

\newcommand{\one}{\mathbf 1}

\newcommand{\poly}{\operatorname{poly}}

\newcommand{\proc}[1]{\mbox{\normalfont\scshape #1}}
\newcounter{algorithm}
\newcounter{algline}

\newcommand{\pc}{\stepcounter{algline}\makebox[1.13em][r]{\scriptsize\color{ink}\arabic{algline}}\>}
\newenvironment{pseudocode}[1]{%
  \begin{figure}[htbp]\centering
  \begin{minipage}{\linewidth}\normalsize
  \refstepcounter{algorithm}%
  \hrule height .8pt\medskip
  \noindent\textbf{Algorithm \thealgorithm. #1}\par\smallskip
  \setcounter{algline}{0}%
}{\smallskip\hrule height .5pt\end{minipage}\end{figure}}

\DeclareMathOperator{\SL}{SL}

\DeclareMathOperator{\Hom}{Hom}

\DeclareMathOperator{\rk}{rk}

\numberwithin{equation}{section}
\newcommand{\GroupClass}{\texorpdfstring{\(\mathfrak C\)}{C}}

\title{\bfseries Deterministic Graph Isomorphism in \(n^{o(\log n)}\) Time}
\author{MohammadTaghi Hajiaghayi \and Mahdi JafariRaviz}
\date{}
\begin{document}
\maketitle

\begin{abstract}
For two graphs on \(n\) vertices each, we give a deterministic
isomorphism algorithm that uses
\[
  2^{\,O\left((\log n)^2/(\log\log n)^{1/6}\right)}
\]
bit operations. This improves the \(n^{O(\log n)}\) bound of Hajiaghayi and JafariRaviz
to \(n^{o(\log n)}\) for general graphs. If the graphs are isomorphic, the algorithm returns an
isomorphism and generators for the automorphism group of the first graph.
Otherwise it reports that the graphs are not isomorphic.

\smallskip
The central problem is to combine local comparisons that must
induce the same permutation on shared data. We retain this
permutation in full. Eliminating the private translations in
each piece leaves linear tests on the displacement of a lift. The action of special linear
groups determines which equations we can test together.
The analysis must bound the dimensions of the subspaces used
by these tests. When a test depends on a previous comparison,
we charge the growth in dimension only up to the first stage
that determines the earlier affine map. Summing these charges
along a chain of comparisons gives the sixth-root saving.\footnote{Independently and concurrently, Chen and Li~\cite{ChenLi2026}
also obtained a deterministic \(2^{o(\log^2 n)}\)-time algorithm for graph
isomorphism. Their saving is implicit, with terms
\(O((\log n)^2/\log^* n)\) in their exponent analysis (Section~9),
whereas ours gives an explicit \((\log\log n)^{1/6}\) saving.
We were unaware of their paper even when we submitted ours to Hexagon
(\texttt{2612.06414}) at 05:18 UTC and uploaded it to
\href{https://github.com/mahdi-jfri/GraphIsomorphismSubLog2}{GitHub} at
\href{https://github.com/mahdi-jfri/GraphIsomorphismSubLog2/commit/8e4aa7758db9ad27ee23fabaddd3da5d0baa2089}{06:08:21 UTC}
on 23 December 2026.}
\end{abstract}

\section{Introduction}
\label{sec:introduction}

Two graphs are isomorphic if a bijection of their vertex sets
preserves adjacency in both directions. How much of that bijection
must an algorithm guess? On \(n\) vertices, even guessing the
images of a logarithmic number of vertices can cost
\(n^{\Theta(\log n)}\) trials. The same scale arises in a less
obvious way when the possible maps form a linear group. Our result
puts the worst-case running time for general graph isomorphism
below this scale.

We consider finite simple undirected graphs and use base-two
logarithms. We write \(\Aut(G)\) for the group of permutations of
the vertices of \(G\) that preserve adjacency.

\begin{theorem}[Graph isomorphism]\label{thm:graph-isomorphism}
Given two graphs \(G_0,G_1\), each on \(n\) vertices, there is a deterministic
algorithm that in
\[
                 n^{O\left(\log n/(\log\log n)^{1/6}\right)}
\]
time either returns an isomorphism from \(G_0\) to \(G_1\) and a generating set
for \(\Aut(G_0)\), or reports that the graphs are not isomorphic.
\end{theorem}

The running time is measured in bit operations.
For the internal analysis put \(K=\lceil\log_2(2n+2)\rceil\),
the rounded logarithm of the order of the disjoint union, with a constant
shift. In particular, for every fixed positive \(c\), the running time is
eventually smaller than \(n^{c\log n}\), since the divisor in the
exponent tends to infinity. One returned isomorphism composed with
the source automorphisms gives all isomorphisms. Thus the same bound
applies to computing a coset description of the full solution set.
This output depends on the
two inputs. Computing a canonical form for each graph separately
is a different task~\cite{Babai19}.

\Needspace{9\baselineskip}
\paragraph{Why linear groups matter.}
Consider all invertible linear maps of the \(r\)-dimensional vector
space over the two-element field. They act faithfully on its
\(2^r-1\) nonzero vectors. Yet
\[
       |\GL_r(2)|=\prod_{i=0}^{r-1}(2^r-2^i)
                   =2^{\Theta(r^2)} .
\]
The product counts ordered bases. After choosing \(i\) independent
images we must avoid their span, which contains \(2^i\) vectors.
Each of the \(r\) factors lies between \(2^{r-1}\) and \(2^r\),
giving the second equality. So enumerating this group alone can
cost a quadratic logarithm in the exponent, measured in the number
of points. This example isolates the challenge even after one has
dealt with the large alternating groups that arise in graph
isomorphism.

\paragraph{From permutation groups to a quadratic logarithm.}
Luks~\cite{Luks82} showed how to test isomorphism for bounded-degree
graphs by comparing colorings under groups given by generators.
Babai~\cite{Babai16,Babai18} obtained a quasipolynomial bound for
general graphs by combining local certificates of symmetry with
combinatorial refinement. The analysis of the corrected algorithm
by Helfgott~\cite[Appendix~A]{Helfgott17} gives
\(\exp(O((\log n)^3))\) time.
For maximum degree \(d\) at least two, Grohe, Neuen and
Schweitzer~\cite{cm:GNS} obtained \(n^{O((\log d)^c)}\) time for
an absolute constant \(c\) via groups with restricted composition
factors. Hajiaghayi and JafariRaviz~\cite{dr:HJ} reduced the bound
to \(n^{O(\log d)}\), and hence to \(n^{O(\log n)}\) for arbitrary
graphs. Their recursive calls inherit a decomposition of the
current instance. A call can then make progress by removing a layer
of symmetry even if it retains almost all the positions.

\paragraph{Going below a quadratic logarithm.}
Our improvement concerns the unrestricted worst case. The
degree-sensitive bound can still be preferable for small \(d\).
Combining Theorem~\ref{thm:graph-isomorphism} with the fixed-parameter
algorithm of Ye, Chu and Lin~\cite{YCL26} gives the degree-sensitive bound
\(n^{O(1+\log(d+2)/(\log\log(n+2))^{1/12})}\) for maximum degree \(d\).
We outline this consequence in Appendix~\ref{app:Z}.
We continue to work with groups of permitted maps, but in the
linear case we ask a different question. Once several local
problems have been solved, \emph{which choices must their
solutions make in common?} We retain the entire permutation on the
shared data. This makes the remaining choices independent across
pieces and turns the obstruction to combining affine maps into an
explicit space of equations. We bound the size of the subspaces
needed to generate and test these equations. The key to the
exponent is to separate the moment when an earlier map becomes
known from the moment when the current comparison finishes.

We still use the general string algorithm of
\cite[Proposition~7.2]{dr:HJ} on two tables of fixed arity in a
bounded-width subroutine. Section~\ref{sec:fixed-arity} accounts
for these calls. A table of arity \(t\) on \(q\) letters can have
\(q^t\) entries. Applying the same bound to every such table
would cost \(O(t^2\log^2 q)\) in the exponent, which need not
give any saving. The next section explains how the algorithm
avoids that cost.

\section{Our Approach and Techniques}
\label{sec:overview}

\subsection{From graphs to one color stabilizer}

Let a group \(G\) act on a finite set \(\Omega\). Given colorings
\(a,b\) of \(\Omega\) with a common palette, we seek
\[
  \Iso_G(a,b)=\{g\in G:\ b(gz)=a(z)\text{ for every }z\in\Omega\}.
\]
The first equality defines the set of allowable maps, and the
second expresses preservation of the color at each position.
Comparing a coloring with itself gives its stabilizer.
In the graph application we need just one such self-comparison.
During the recursion we will also compare different colorings.

\label{sec:components}

Form the disjoint union \(J=G_0\sqcup G_1\), without marking which
vertices came from which graph. Color each ordered pair of vertices
by equality and adjacency. The symmetric group \(\Sym(V(J))\)
acts by applying the same permutation to both entries. The
stabilizer of this coloring is precisely \(\Aut(J)\).

\begin{lemma}[Recovery on the original vertices]\label{lem:components}
Given generators of \(\Aut(J)\), one can recover the decision, an
isomorphism whenever one exists, and generators of both original
automorphism groups, in polynomial time in \(n\) and the generator
description. In particular, this gives the outputs of
Theorem~\ref{thm:graph-isomorphism}.
\end{lemma}
\begin{proof}
Let \(H\) denote the given automorphism group of \(J\).
Compute the connected components and the action of \(H\) on them. Two components in one orbit are isomorphic. Conversely,
an isomorphism of two different components extends to an automorphism
of \(J\) by using its inverse on the other component and the identity
elsewhere. The orbits are therefore precisely the isomorphism types.

\smallskip
\noindent\emph{Recovering the isomorphism.}
In each orbit choose a component \(R\). Traverse the orbit with the
given generators, storing for each component \(D\) the restriction
\(f_D:R\to D\) of a permutation reaching it. The graphs are
isomorphic if and only if each orbit contains equally many components
from the two sides. When the counts agree, pair the components
within each orbit and use
\[
                         f_{D'} f_D^{-1}:D\longrightarrow D'
\]
on a pair \(D\subseteq G_0,\ D'\subseteq G_1\).
Their union is the desired vertex bijection.

\smallskip
\noindent\emph{Recovering both groups.}
Let \(N\) be the kernel of
the action of \(H\) on the components. Adjoin a name for each
component to the permutation representation, with its induced action,
and take the pointwise stabilizer of all the names. Restricting back
to vertices gives generators for
\[
                             N=\prod_D\Aut(D).
\]
Indeed, every factor acts independently on its component. On each
side restrict the generators of \(N\) and adjoin transpositions of
consecutive components in an arbitrary ordering of each type on
that side. For the transposition of \(D,D'\) use \(f_{D'} f_D^{-1}\)
and its inverse. These permutations generate the entire action on
the components of that side. The restricted kernel supplies all
internal automorphisms, so the combined generators give the full
group. This part of the construction works for unequal counts as
well. Empty graphs give the empty product, and isolated vertices
are components of size one.
\end{proof}

\subsection{Which symmetries can we afford to enumerate?}

Think of \(x\) as the factor we want to save in the exponent.
We aim to spend \(O(K^2/x)\) in the logarithm of the running time.
We choose \(x\) to be a power of two, at least two, and defer the
choice of its size. Two different kinds of symmetry affect this
calculation.

\paragraph{Large alternating actions.}
A section of a group is a quotient of one of its subgroups.
When a subgroup maps onto a
large alternating group, we work on the letters of that quotient.
These letters need not be vertices of the graph. On each such alphabet
we test small sets of letters. Testing several disjoint sets
\emph{together} tells us whether their symmetries lift independently.
If all the tests agree, we either have a small set of new positions
to inspect or obtain automorphisms of the whole coloring.
In the latter case the automorphisms let us fix coordinates and
restore the missing maps at the end.

A disagreement provides a nonconstant coloring of tuples.
We use that coloring to restrict the group or pass to a smaller
alphabet. Some of the resulting neighborhoods overlap. In the
dense case we give each local problem a copy of the points reached
so far and require all its permutations on these points to agree
with a single reference permutation. This is our first use of
the distinction between solving a local problem and choosing a
particular solution to it.

\paragraph{Large classical groups.}
After the alternating reduction, the action on the nonzero
vectors in the introduction illustrates what can remain.
We fix one normal series and follow it as the group shrinks.
For each large simple factor we identify the orbits on which
it acts nontrivially modulo lower layers. On these orbits we
record its conjugation action separately. This removes the
corresponding simple group from the kernel. The sum of the
logarithms of the orders of the large factors visible on an
orbit measures progress even if every position survives.

The remaining comparisons have a normal kernel described by
relations, together with a specified action of the quotient.
On a path through a hierarchy of blocks, the primitive actions
that exceed our order threshold have an elementary abelian
regular normal subgroup. Choosing an origin identifies such a
block action with affine maps of a vector space. Each map is
determined by its linear part and the image of one point.
The algorithm records enough information to recover this map
wherever the block reappears.

\subsection{What do the local solutions have to share?}

Suppose several pieces share data on which they must induce the
same map \(h\). Write \(W_i(h)\) for the private witnesses that
extend \(h\) on piece \(i\). Once all common choices are included
in \(h\), the desired condition is
\[
        \exists h\quad \forall i\quad \exists w_i\in W_i(h).
\]
Changing the order of the first two quantifiers would allow
different pieces to use incompatible maps. Choosing a single
private witness for all pieces would impose an extra constraint.
We implement the displayed order by keeping the entire set of
admissible maps as a coset and equating their actions on the
shared data. This avoids enumerating the possible \(h\)'s.

\begin{figure}[htbp]
\centering
\begin{tikzpicture}[x=1.32cm,y=.64cm,font=\normalsize]
 \foreach \i/\t in {1/u,2/u,3/v,4/{v+w},5/w}{
  \node at (\i,2) {\(r_{\i}\)};
  \node at (\i,1.18) {\(\t\)};
  \draw[black!22] (\i,.82)--(\i,-.83);
 }
 \node[anchor=east] at (.38,2) {Displacement};
 \node[anchor=east] at (.38,1.18) {Private change};
 \node[anchor=east] at (.38,.23) {First piece};
 \node[anchor=east] at (.38,-.62) {Second piece};
 \draw[ink,line width=1.2pt] (1,.23)--(4,.23);
 \draw[accent,line width=1.2pt] (4,-.62)--(5,-.62);
 \foreach \i in {1,2,3,4} \fill[ink] (\i,.23) circle (2.65pt);
 \foreach \i in {4,5} \fill[accent] (\i,-.62) circle (2.65pt);
\end{tikzpicture}
\caption{The pieces share the fourth coordinate. Each can cancel
its entries using its own private choices once the first two
entries agree. A single choice for all five coordinates also has
to satisfy a parity constraint on the last three.}
\label{fig:private}
\end{figure}
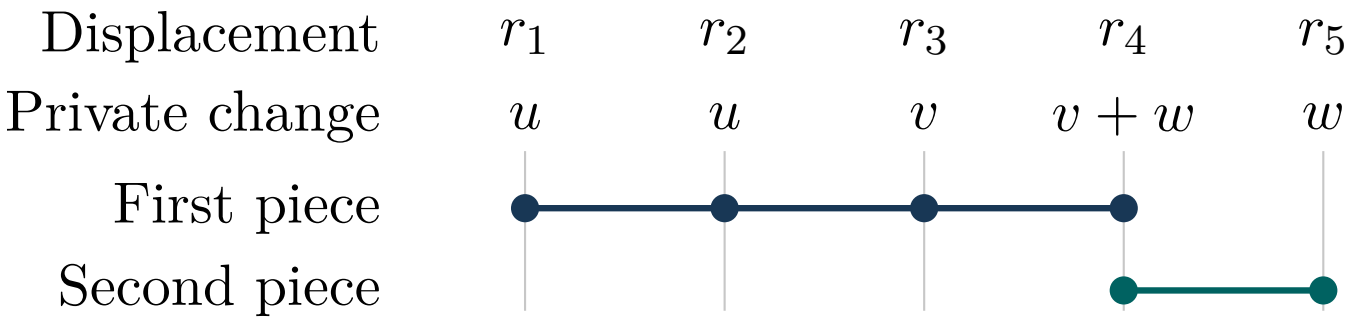

\paragraph{An example with five coordinates.}
A \emph{lift} of \(h\) is a map on the original data inducing \(h\).
At an affine step its \emph{displacement} is the image of the
chosen origin in target coordinates. Fix \(h\). Suppose one lift has
displacement \(r=(r_1,\ldots,r_5)\) over \(\F_2\) and the private
choices \(u,v,w\) change this vector by
\[
                     (u,u,v,v+w,w).
\]
For the moment, set aside an earlier restriction that forces
\(w\) to vanish. Compare coordinates one through four in one
piece and coordinates four and five in a second piece, as in
Figure~\ref{fig:private}. Each piece must use one choice of
its private variables throughout that piece.

The first piece can cancel its four entries precisely when
\(r_1=r_2\), because \(u\) changes both and \(v,w\) can then
cancel the other two. The second piece always succeeds. Choose \(w\)
to cancel the fifth entry, then \(v\) to cancel the fourth.
For a single witness on all five coordinates we also need
\[
                         r_3+r_4+r_5=0 .
\]
This sum is invariant under every private change. Conversely,
the third and fifth entries determine \(v\) and \(w\), and the
sum guarantees that they cancel the fourth entry as well.
Finally, reinstating the earlier restriction requires \(r_5=0\),
since \(w\) is the only variable that changes that entry.

Thus there are three distinct sources of equations. One equation
is detected within a piece, one is detected only on joining the
pieces, and one comes from the earlier restriction. The distinction
persists in arbitrary dimension.

\paragraph{The general calculation.}
Let \(U\) be the linear space of all private changes before earlier
restrictions are restored. Its annihilator \(U^\perp\) consists
of the linear functionals that vanish on every such change.
A piece with coordinate set \(J\) sees the projection of \(U\)
onto \(J\). The dual operation is to keep exactly the equations
of \(U^\perp\) supported inside \(J\). Indeed, a functional on
the projection vanishes there precisely when its extension by
zero vanishes on \(U\). Simply truncating the coefficients of
a global equation would be incorrect. In the example it would
turn the three-term parity equation into an invalid two-term
test on the first piece.

\subsection{How symmetry controls the remaining equations}

An equation may involve many positions. What matters is whether
a small amount of linear data controls \emph{all} its positions
and coefficients simultaneously. For example, in a vector space
with a chosen basis, fix a few basis vectors and the corresponding
dual vectors. The special linear group on the complement
acts transitively on its ordered bases of any prescribed nonzero
determinant. We use such a pair of subspaces, with
nondegenerate pairing, as a \emph{frame}. The number of paired
coordinates is its rank.

We prove that the equations admit generators for which a single
lift of a complementary group fixes every position and every
coefficient of the generator. The lift here is a subgroup acting
on the original records and mapping onto the complementary
group. Choosing a different subgroup at each position would
give no common control over a row. The proof has to handle
relations among local equations as well. A collection of
prescribed values on local generators gives a functional on
their span precisely when it respects every linear dependence
among them. The finite-field and homological arguments in
Appendices~\ref{app:R}--\ref{app:W} show why checking these
dependencies on bounded ranks suffices in the systems we reach.

The algorithm distinguishes two cases according to the action
on the classes of positions defined by a normal subgroup.
If some classes move, we mark small lists of vectors and dual
vectors. For the enlarged space of private
changes, we can choose generators of its annihilator so that each
is supported in one selected set of classes. If every class is fixed, we select
positions by the drop in their orbit sizes after fixing a
second position together with the earlier maps on its path.
A quotient of the equation space can survive. Over a splitting
field, we bound how many disjoint coordinate cycles can have
eigenvalue different from one on the same common eigenvector
of this quotient.
This is the width bound used by the remaining linear comparison.
In both cases the algorithm works with spaces of equations by
linear algebra. Decompositions of rows into generators serve
only in the proof.

\subsection{Why a sixth root?}

The rank needed to prove local generation can grow each time an
earlier affine condition is used. Let \(b\) bound these ranks
and the associated list lengths. The cost of processing these
lists is polynomial in \(b\) in the \emph{logarithm} of the
running time. Consequently we must control the growth of
\(\log(2+b)\).

A comparison has an ordered sequence of stages at which it
prescribes more images. A \emph{prefix} specifies the images
through a given stage. One complete sequence costs \(O(x^6)\)
in log rank. There can be \(O(\sqrt{x})\) successive dependencies
on earlier comparisons. Applying the full estimate separately
at every dependency would give only \(O(x^{13/2})\) by multiplication
of these bounds. The following observation removes that extra
factor. The \emph{direction space} of an earlier comparison
consists of the changes of displacement available on its whole
selected set while its shared data stay fixed.

\begin{quote}
\itshape
As soon as a prefix determines the whole affine map of an earlier
comparison, it determines whether the displacement belongs to the
earlier direction space. Every extension of that prefix gives the
same answer.
\end{quote}

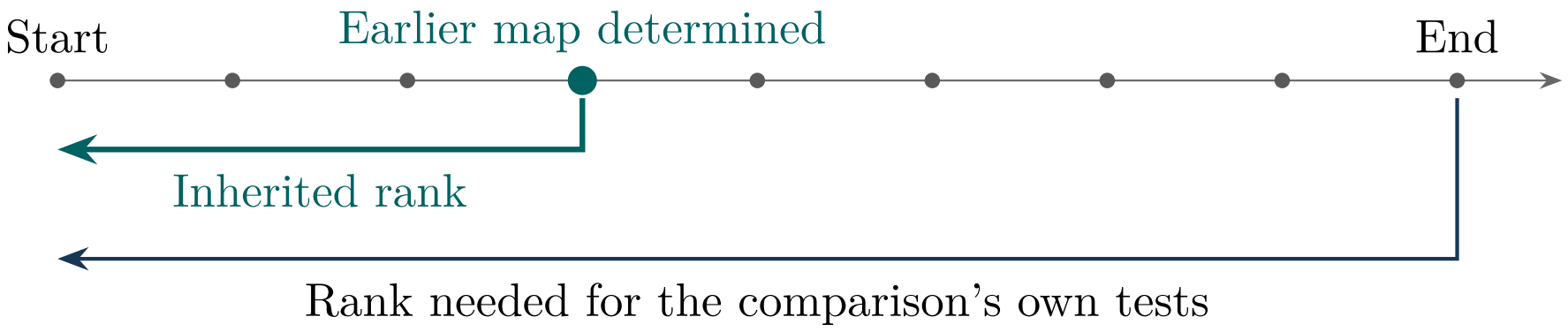
\begin{figure}[htbp]
\centering
\begin{tikzpicture}[x=1.31cm,y=.63cm,>=Stealth,font=\small]
 \draw[black!60,->] (0,0)--(8.6,0);
 \foreach \i in {0,...,8} \fill[black!65] (\i,0) circle(1.65pt);
 \fill[accent] (3,0) circle(3.1pt);
 \node[above] at (0,.12) {Start};
 \node[above,text=accent] at (3,.12) {Earlier map determined};
 \node[above] at (8,.12) {End};
 \draw[accent,very thick,->] (3,-.21)--(3,-.82)--(0,-.82);
 \node[below,text=accent] at (1.5,-.9) {Inherited rank};
 \draw[ink,thick,->] (8,-.21)--(8,-2.12)--(0,-2.12);
 \node[below] at (4,-2.2) {Rank needed for the comparison's own tests};
\end{tikzpicture}
\caption{Images are prescribed from left to right. Rank bounds
propagate from right to left. The inherited requirement enters
at the first stage that decides the earlier condition, whereas
the comparison's own bound traverses all stages.}
\label{fig:first}
\end{figure}

We must still impose the earlier equations on their original
domain. What changes is the number of stages through which
their rank bound propagates in a backward induction
(Figure~\ref{fig:first}). The proof that the entire earlier map
is available at the claimed stage occupies Appendix~\ref{app:X}.

The shared height counts levels of prescribed maps along a
path of blocks. Write \(\Delta\) for the drop in shared height
when we pass to an earlier comparison. It is a positive integer.
Section~\ref{sec:cost-earlier} bounds the added log rank by
\(O(x^5(1+\Delta)\sqrt{x})\) per dependency, even if the field
changes. Both the number of dependencies on a path and the sum of
their drops are \(O(\sqrt{x})\), since the heights decrease.
Thus the path contributes \(O(x^6)\) in all. The recurrence takes
a maximum over paths, each with just one independent full cost.
This gives
\[
                          \log(2+b)=O(x^6)
\]
by adding the path cost and that one independent term. The number
of copies of the local problems is accounted for separately.
Taking \(x\) of order \((\log K)^{1/6}\) with a sufficiently small
constant now absorbs the list costs within the target
\(O(K^2/x)\). This is the origin of the saving in
Theorem~\ref{thm:graph-isomorphism}.

\paragraph{How to read the proof.}
Section~\ref{short:exact-state-returns} gives the rules for
combining sets of maps. Sections~\ref{sec:outer} and~\ref{sec:layers}
explain the two reductions by simple factors.
Sections~\ref{sec:affine} and~\ref{sec:locality} derive the
equations and the two choices of local tests.
Section~\ref{sec:ordinary-dependency-closure} assembles the
algorithm and proves correctness. Section~\ref{short:ledger}
derives the running time. Table~\ref{tab:guide} connects
these arguments to the detailed proofs, and the
\hyperref[sec:appendix-map]{appendix guide} lists their starting pages.

\section{Combining isomorphism cosets}
\label{short:exact-state-returns}

A permutation group is given by generators. We compose maps from
right to left, writing \(fg\) for the map that applies \(g\) first.
For tables acted on from the right, \(z^{ab}=(z^a)^b\), we write
the source group on the left of a representative. All maps between
different objects have specified source and target sets.

Each comparison specifies a source, a target and a family of
maps satisfying the restrictions imposed so far. After identifying
the underlying sets by any one permitted bijection, we work with
permutations of one set. Further restrictions must preserve
composition and inverses among the objects being compared.

For an object compared with itself we compute its automorphism
group within the allowed group. For two objects we compute the
set of isomorphisms respecting the restrictions. If this set
contains \(g\), it is the coset \(gH\), where \(H\) is the
source automorphism group. Indeed \(g^{-1}g'\) belongs to \(H\)
for any other isomorphism \(g'\), and \(gh\) is an isomorphism
for every \(h\in H\). Conjugation by \(g\) gives the target
group \(gHg^{-1}\). Thus a representative and generators for
one group specify all three answers. If the set is empty and
the groups are required, we compute them separately. These are
the usual coset operations for string isomorphism, with left
actions here~\cite[\S2.2.4]{cm:GNS}.

For groups acting on explicitly listed sets we use orbit traversal,
point stabilizers and constructive membership~\cite{FHL80,cm:LM,BLS97}. For a group represented
as a quotient \(G/N\), we keep the generating permutations of \(G\)
and \(N\) and operate on preimages. Appendix~\ref{app:A} gives the
permutation algorithms and their costs.

\subsection{Three ways of combining answers}
\label{short:completed-covers}

\paragraph{Preimages.}
Suppose the next condition depends on a projected action \(\pi\).
An answer in the projected group restricts the current comparison
to its full inverse image. For a nonempty answer, lift one
representative and a generating set of the projected stabilizer.
Adjoin generators for the kernel of \(\pi\) in the group being
restricted. These elements suffice, since any element with the
prescribed image differs from a word in the lifts by a kernel
element. If further conditions act inside this kernel, we impose
them in the inverse image. In particular, after a test on a smaller
set, the kernel to be restored is the kernel in the group that
passed that test.

\paragraph{Covers.}
Suppose the completed branches of a comparison have answers \(g_iH_i\)
in the original coordinates. Assume every map in every branch is a
solution and every solution belongs to at least one branch. If the
union is nonempty choose any \(g\) in it. The full source group is
\[
                    \left\langle H_i,\ g^{-1}g_i:
                              \text{nonempty branches }i\right\rangle .
\]
Every displayed generator preserves the source data. Conversely, if
\(h\) preserves them, then \(gh=g_i h_i\) in some branch, proving the
claim. The branches may overlap. An empty union decides the
comparison once every branch has been resolved or excluded by a
necessary condition.

A useful instance is a change of coordinates that restricts our
search to a family \(\mathcal N\). If a known group \(L\) of source
automorphisms moves every solution into this family by composition,
the full answer is \(\mathcal N L\). For \(\mathcal N=gH_0\)
it suffices to return \(g\langle H_0,L\rangle\). We refer to this
operation as \emph{normalization}.

\paragraph{Shared actions.}
Suppose two pieces have group homomorphisms
\(\pi_i:H_i\to P\) recording their actions on common data. The combined
group is the fiber product
\[
              H_1\times_P H_2
       =\{(h_1,h_2):\pi_1(h_1)=\pi_2(h_2)\}.
\]
This definition keeps precisely the pairs whose two restrictions
induce the same permutation. For maps between different pieces,
we identify the two copies of the common data before comparing
the restrictions. This formula applies
when the common action includes all the information needed to join
the two maps. For example, we may need the entire permutation of a
set of colors, including its value at colors absent from one of the
two pieces. Any additional incidence between the pieces gives a
further condition. We specify how to impose these equalities at each
use of the rule.

\subsection{Reusing a comparison}
\label{short:reference-arrows}

When we compare several objects of a common kind, choose one reference
\(r\) in each isomorphism class. For a new object test one reference
per class until a test succeeds. If none does, start a new class.
Store a map \(f_i:r\to i\) for each object \(i\) of the class and
the automorphism group \(H_r\) of the reference object. The full set of maps from \(i\)
to \(j\) in the class is
\[
                               f_j H_r f_i^{-1}.
\]
This follows by composition with the reference maps in both
directions. The comparison must use the same allowed actions for
the whole class. In particular, if a point has been fixed in a
comparison, forgetting it requires a cover over its possible images.

Suppose \(D_r\) is a distinguished subset preserved by \(H_r\),
\(D_i=f_i(D_r)\), and \(d_i=f_i|_{D_r}\). For a specified bijection
\(a:D_i\to D_j\), test membership of \(d_j^{-1}ad_i\) in the image
of \(H_r\) on \(D_r\). If it belongs, lift it to an element \(h\).
All maps with this restriction form the coset
\(f_jhK_rf_i^{-1}\), where \(K_r\) is the pointwise stabilizer
of \(D_r\) in \(H_r\). This deals with repeated tests at a
boundary without enumerating \(H_r\).

\paragraph{Trying images of a tuple.}
For a fixed ordered tuple \(a\), group solutions \(w\) by their
label \(w(a)\). A known subgroup \(J\) of target automorphisms acts
on the labels. Take one eligible image in each orbit. For a
prefix-closed search whose eligible extensions are invariant under
the stabilizer of the current prefix, one may take one next point
per orbit of this stabilizer. An induction on the prefix length
shows that every eligible tuple is represented. More generally one
can compute a least image successively in point stabilizers, retaining
one eligible tuple for each least image.

There is a further saving after the first successful comparison.
Suppose the entire fiber of its label is \(Fw\), with \(F\) a
subgroup of the target automorphism group. Adjoin \(F\) to \(J\)
and, for each new witness \(w'\), adjoin \(w'w^{-1}\). Then
\(Jw\) contains the full fiber of each label it reaches. Indeed
if \(u(a)=jw(a)\), then \(j^{-1}u\in Fw\). An empty fiber also
excludes every label in its current \(J\)-orbit. At exhaustion
the answer is \(Jw\) with source group \(w^{-1}Jw\), or is empty
if no fiber succeeded. Only automorphisms of the permanent conditions
are used here. Testing an image uses a stabilizer chain on the
existing permutation representation. Storing all exclusions for one
point, or just a most recent exclusion for longer tuples, suffices
since repeating an old trial can always be avoided by traversing
the original list in order.

\subsection{Testing a condition on a restricted action}
\label{short:whole-table-invariance}

We give the precise test used below when a new table often leaves
a previously computed group unchanged. Write \(A,B\) for the old
source and target groups on a base set, and \(cA=Bc\) for the
allowed maps there if they exist. Let \(N\) be the kernel on the
base in the group preserving the new source data. Suppose we can
test a specified base map by finding a lift that satisfies all the
new conditions or proving the entire fiber empty. For a table on
the base itself this just evaluates the table. More generally, if
the old kernel \(W\) is known and its generators preserve every new
condition then \(N=W\). In this case testing any one old lift decides
its entire fiber, since all the other lifts differ by \(W\).

If generators of \(A\) lift, their lifts and \(N\) give the new source
group. It suffices to test \(c\) once, since a solution over \(ca\)
can be composed with a lift of \(a^{-1}\). A successful lift of \(c\)
also gives the new target group by conjugation. Conversely, if the
whole old image on one side lifts but a specified element on the
other side has no lift, no isomorphism exists. Such an
isomorphism would conjugate the two images.

For the remaining case let \(L\) be a known subgroup of source
automorphisms containing \(N\) and let \(P\le A\) be its image.
When \([A:P]\) is at most the number of letters of the entering
action, list the cosets \(aP\) by generator traversal and membership.
Test one representative \(r=ca\) of each. Use the preceding
tuple argument on the inverse maps with labels \(r^{-1}\).
Initially \(J=L\) acts on these labels. For two representatives
\(r,r_0\) the orbit test is \(r_0^{-1}r\in\pi(J)\), where
\(\pi\) is restriction to the base. The first successful inverse
fiber is \(Nw\), and updating \(J\) gives the full answer after
exhaustion. Invert it to recover the original direction. A
self-comparison uses \(c=1\). If a required kernel or fiber test
is unavailable, or the index is larger, we use the full comparison
procedure for that table. Thus this preliminary test never discards
an unresolved fiber.

\section{Reduction at a large alternating section}
\label{sec:outer}

For a permutation group \(P\), let \(a(P)\) be the greatest
\(r\ge5\) for which \(\Alt(r)\) is a section of \(P\), with
\(a(P)=0\) if the set is empty. A section is a quotient of a
subgroup. Thus \(a(P)\) is nonincreasing under both restriction to
a subgroup and passage to a quotient. For \(U\triangleleft P\),
\[
                         a(P)=\max\{a(U),a(P/U)\}.
\]
Indeed, if \(L/M\) is simple, the image of \(L\cap U\) in \(L/M\)
is trivial or full. In the first case the section is visible in
\(P/U\), in the second in \(U\).

Use the nominal size bound \(N=4n\) to accommodate both copies of
the disjoint union in a self-comparison. Put
\(K_g=\lceil\log_2(N+2)\rceil\), the corresponding outer scale.
Then \(K\le K_g\le K+1\). The first inequality is monotonicity.
The second follows because doubling the unshifted size increases
its shifted binary logarithm by at most one, also after rounding.
Fix an absolute bound \(A\) for the exponents of our permutation
degrees and a sufficiently small positive dyadic constant \(c_A\)
depending only on \(A\). We use the parameters
\[
 \eta=\rho=c_A x^{-3},\qquad \delta=\Theta_A(x^{-3}),\qquad
 Q=\lceil N^\delta\rceil,\qquad B=2^{\lceil x/\delta\rceil}.
\]
The common value of \(\eta\) and \(\rho\) sets the thresholds
for alternating and nonalternating sections, respectively.
We choose \(\delta\) of the indicated order to allow padding at
the first entrance below. Rounding up the resulting degree
threshold gives \(Q\). The choice of \(B\) makes the product
of \(\delta\) and the logarithm of the reduction factor at least
\(x\), as needed to count recursive calls. We fix the constants and
handle the initial range of sizes in Section~\ref{short:ledger}. We use \(K_g\) for
the outer reduction, called \(K\) locally in Appendices~\ref{app:C}
and~\ref{app:D}.

\subsection{What a recursive call retains}

Keep a faithful permutation action on a set \(X\) of at most \(N^2\)
letters and an invariant list \(\Omega\) of positions to be colored.
The group is the full group satisfying the relations already imposed.
Many positions are tuples. A tuple can be represented by a record
with links to the first, second and subsequent operands, each link
carrying its coordinate number. The address also gives the role of
the tuple and any further data distinguishing copies. A permutation
of the operands forces the permutation of these records. The color
to be tested is a value at the record, and is excluded from the
address. The construction in Appendix~\ref{app:D} preserves both
the comparison and its group by projection in either direction.

Initially the letters are the vertices of \(J\) and the records are
the ordered vertex pairs. A constant off-diagonal adjacency table
returns the symmetric group. Otherwise we can first preserve degrees
and components by matching the degree counts in corresponding
components and the degree classes inside them. If this gives a strict
restriction, continue to compare the adjacency table under the
restricted group. If the restriction is trivial, the table itself
serves as the first local coloring, of arity two.

\subsection{Small tests on a large factor}

Suppose the current group \(P\) has \(a(P)\ge Q\). In a chief
series choose the highest factor of the form
\[
                      P_1/P_0=\Alt(q)^I,\qquad q\ge Q.
\]
The existence and recognition argument in Appendix~\ref{app:C}
uses the order bound for nonalternating simple sections in
Appendix~\ref{app:B}. Call the copies of the \(q\)-letter set
\emph{axes}. Conjugation permutes the axes and acts between their
alphabets. Record this permutation and the sign of each of its
alphabet maps together, in a group \(C\). Since \(C\) is an image
of \(P/P_1\), \(a(C)<Q\). Over its identity we have all independent
even motions of the alphabets. A specified list of destinations and
signs can therefore be lifted by one lift of its element of \(C\)
and a correction by those even motions.

We need to read this action from \(X\). For a triple of letters
project its stabilizer in \(P_1\) to each simple factor. A proper
projection has index at most \(|X|^3\). On the large alphabet it
leaves a nonempty set of \(O(K_g/\log q)\) letters outside its
largest orbit. Mark these letters. Every axis occurs, by the
three-point argument of Appendix~\ref{app:D}. Independent even
motions give two triples whose sets of marks intersect in any one
prescribed letter. Thus a partial map from \(X^6\) onto the
alphabet letters suffices. Its graph specifies the induced action,
including in all later stabilizers.

On one axis take disjoint sets of \(\kappa\) letters, where
\(\kappa\) is a sufficiently large absolute constant. A test at such
a set remembers the positions already inspected and their values.
Let \(H_i\) preserve its set, act evenly there and preserve its
history. Let \(K_i\) be the kernel on the set in \(H_i\). Classify
ordered placements of exactly \(m_0\) disjoint tests with their
histories. Here \(m_0=O(1+K_g/\log q)\) by the choice in
Appendix~\ref{app:C}. We obtain shorter lists by completing them to
this length and restricting the resulting simultaneous placements. Compare the tests at a given stage
together, in the group retained from the preceding stages.

If the resulting colors of the placements differ on one axis, we
have obtained a nonconstant coloring of injective \(t\)-tuples,
where \(t\le\max\{12,\kappa m_0\}\). We describe that case below.
Otherwise all the prescribed simultaneous placements are possible.
In particular \(H_i/K_i=\Alt(\kappa)\). Call an orbit of \(H_i\)
\emph{visible} if the kernel fixing the orbit pointwise fails to
project onto this quotient. One can test visibility by membership
in the action of \(K_i\) on the orbit. Indeed, the image of the
pointwise kernel in the simple quotient is trivial or the entire
quotient. It suffices to test the image of one lift of a nonidentity
3-cycle.

The next comparison reads just the uninspected visible positions.
The estimate proved in Appendix~\ref{app:C} is
\[
 \left|\bigcup_{i\text{ in one placement}}
      \{\text{new visible positions at }i\}\right|
                     \le q^{-1/2}|\Omega|.
\]
The estimate follows by summing the per-test bound of
Appendix~\ref{app:C} over the placement. The fraction for one
test is at most \(q^{-3/4}\) times a fixed polynomial in \(x\).
The number of tests is also polynomial in \(x\), so the indicated
bound follows because \(q^{1/4}\) dominates their product at
the chosen threshold. The key to the per-test bound is that uniform placements
give independent lifts on every sufficiently short sublist. A
centered function for one quotient, multiplied over the tests of a
sublist, is orthogonal to the analogous product for any different
sublist of the same length. The dimension of the function space
bounds how often their supports can intersect. The proof applies
this to single tests and to swaps of two tests, then uses centered
functions on triples to cover the case of transitive kernels.
Because the coordinate kernels are normal and the quotient is
perfect, a tuple is visible precisely when a coordinate is visible.
This proves the estimate on the list that is actually compared.

When no visible positions remain, the pointwise stabilizer of all
uninspected entries still projects onto \(\Alt(\kappa)\). In fact,
each orbit kernel does, and their iterated commutator lies in their
intersection and projects onto the perfect quotient. These lifts
preserve the entire coloring. When every test terminates in this
way, take the group they generate. Its image over \(1_C\) projects
onto every alternating factor. Appendix~\ref{app:C} proves this
by comparing six-tuple orbits. This image is a subdirect product
of simple groups, hence a product of diagonal copies, each acting
in parallel on a set of axes. The matching of letters in these copies
is read from the orbits on pairs of axes. Impose common coordinates
on each diagonal copy and use its known automorphisms to normalize
every map to the prescribed signs. This gives one strict reduction.
Restoring the diagonal groups by Section~\ref{short:completed-covers}
gives the whole answer.

\subsection{The nonconstant coloring}

Use one palette on the objects being compared. Refine tuple colors
through length \(t+3\) by equality patterns, permutations and
deletions of coordinates, and counts of one-letter extensions.
Lemma~\ref{short:stable-pointed-palette} gives a deterministic
implementation taking \(q^{O(t+1)}\) operations per pair of axes.
After fixing a prefix, the pair-color matrices on the remaining
letters are closed under multiplication in their span. The entry
of a product is a count of extensions of the pair, hence constant
on each pair color. In particular connectivity of a union of these
colors can be read in the same palette.

If a nontrivial partition by unary colors or by connected components
is obtained without fixing a point, preserve this partition and
resume the unfinished query. Otherwise, fix the prefix specified in
that lemma and try all eligible images. The following are the main
steps of the local comparison in Appendix~\ref{app:D}.

\begin{itemize}
\item In a connected relation with small neighborhoods, fix one
point and expose the succeeding neighborhoods using their
incidences with the points already reached. The successive kernels
on the distance layers act through products of the neighborhood
actions. For the intermediate-degree graph, the maximum degree
is at most \(q/(32B)\). The index calculation in Appendix~\ref{app:C}
then bounds the alternating degree after the point is forgotten.
For the low-degree route, the bound \(q/B\) is used on the
point stabilizer while the chosen root stays fixed. New comparisons
of this kind have at most \(q^2\) moving letters and alternating
degree at most \(q/B\).
\item In the sparse case a short list of columns distinguishes
the remaining rows. Try the possible images of the list, recover
the unique remaining bijection when it exists, and check the
original coloring on every entry.
\item In the dense case, use the weighted triple relation and the
site construction of Appendix~\ref{app:D}. Starting with a set
\(U\) already compared, the construction either grows the reached
mass by a prescribed factor per mark or supplies a collection of
parts, called sites, with a small group on the site names. Each
site contains a private copy of \(U\). Its own comparison uses
all the permitted permutations on that copy. A joint comparison
then identifies the copies with one common \(U\), including the
incidences with their sites.
\end{itemize}

A vertex obtained as the completion of several pairs can occur
many times on the lists of local neighbors. Test equality of
the outputs of any two occupied entries in both directions, along
with occupancy, the old vertex names and all prescribed roles.
This induces a unique bijection on the reached vertices. Conversely,
a vertex map preserving the lists and their values induces admissible
maps on the occurrences. Applying these tests on every round and
checking the selected coloring in full establishes the required
cover after the temporary prefixes are forgotten.

Finally compare local types with the signs encoded in \(C\).
A local map of one sign determines the maps of the other sign
exactly when the corresponding local group contains an odd element.
The two oriented names of each axis encode these possibilities.
Lift the resulting joint restriction, all permitted even local
motions and the kernel on the alphabets. Since \(\Alt(q)\) is
transitive on injective \(t\)-tuples here, the nonconstant coloring
or the nontrivial partition gives a strict restriction on the
original group. Continue with the remaining original conditions.

\subsection{The two entrances to the rest of the algorithm}

When \(a(P)<Q\), use the same positions and relations at scale
\(k=aK_g\), with \(a\) an absolute integer large enough to cover
their description. Choose \(\delta\le a\eta\). Thus the alternating
sections have degree at most \(2^{\eta k}\). Unused letters introduced
for this size bound can be fixed individually. We call this the
\emph{padded} case. Section~\ref{sec:layers} explains why further
reduction is needed even at this point.

The other entrance is the joint comparison in the dense case.
For a selected alphabet of size \(q\), use an absolute constant
\(c_0\) and the scales
\[
             k_q=\lceil\log_2(q+2)\rceil,\qquad k=c_0(t+1) k_q .
\]
The first is the rounded logarithmic size of the alphabet. The
second allows one address of length \(t\) together with the
incidences that determine its action. The induced group on
the sites has a faithful action of degree at most \(2^{Ak}\)
and log order \(O_A(k^2)\). Its kernel in the original group
has small simple sections.
Appendix~\ref{app:D} establishes both assertions before the
identifications with \(U\). It also proves that the incidence
relations and the complete selected coloring fit at this scale.
Thus this case can go directly to Section~\ref{sec:affine}.
In both cases \(k=O_A(K)\) and \(k\ge\delta K-O(1)\).

\paragraph{The recursive choice.}
Algorithm~\ref{alg:outer} summarizes how the calls fit together.
Here \(P\) denotes the source group of the current comparison.
We use a fixed representative to put both inputs on the same set,
so a restriction can change both that representative and \(P\).
A continuation resumes the untested conditions of the parent.
If a necessary comparison fails, its branch returns the empty set.
When a temporary choice admits several images we combine all
successful branches by the cover rule of
Section~\ref{short:completed-covers}.

\begin{pseudocode}{Comparing a coloring under a prescribed action}\label{alg:outer}
\begin{tabbing}
\hspace{1.87em}\=\hspace{1.4em}\=\hspace{1.4em}\=\hspace{1.4em}\=\kill
\pc \textbf{procedure} \(\proc{Compare}(P,\Omega,a,b)\)\\
\pc \>Pull the target back by the current representative and retain it for the return.\\
\pc \>\textbf{if} the list is empty \textbf{then return} the whole allowed coset.\\
\pc \>\textbf{if} there is no alternating section at the cutoff \(Q\) or above \textbf{then}\\
\pc \>\>Use the padded representation and the normal series of Section~\ref{sec:layers}.\\
\pc \>\>Solve at the resulting kernels by Sections~\ref{sec:affine}--\ref{sec:locality} and lift the answer.\\
\pc \>\> \textbf{return} the full lifted answer in the entering coordinates.\\
\pc \>Select the highest large alternating chief factor and recover the action on its axes.\\
\pc \>\textbf{repeat}\\
\pc \>\>Compare simultaneous placements with their inspected histories.\\
\pc \>\>Check the axis roles and test statuses. Reject an incompatible branch.\\
\pc \>\>\textbf{if} these checks restrict the group \textbf{then return} the restricted continuation.\\
\pc \>\>\textbf{if} the induced colors differ on an axis \textbf{then}\\
\pc \>\>\>Compare the selected coloring by the reduction of Appendix~\ref{app:D}.\\
\pc \>\>\>Impose the resulting restriction with the axis permutations and signs.\\
\pc \>\>\>\textbf{return} the continuation on the original list under that restriction.\\
\pc \>\>For each unfinished test, compare the newly visible positions recursively.\\
\pc \>\>Record each completed answer in its history.\\
\pc \>\textbf{until} every test realizes all even permutations of its set\\
\pc \>\>by automorphisms of the whole coloring.\\
\pc \>Normalize the diagonal actions and finish under the resulting restriction.\\
\pc \>Restore the normalizing automorphisms and lift the answer to the original set.\\
\pc \>\textbf{return} the resulting coset or the empty set.
\end{tabbing}
\end{pseudocode}

The nonconstant case can itself require neighborhood comparisons
or a dense comparison over a common set. The former decrease the
alternating degree. The latter use the second representation above
and go directly to the kernel comparison. Neither returns an answer
to the parent until its original conditions have been enforced.

\section{Separating the remaining simple factors}
\label{sec:layers}

A small alternating degree need not make a coloring easy to compare.
For example, the natural action of a classical group on its projective
points can have degree exponential in the dimension and order
exponential in its square. We next separate such factors from those
on which a general color comparison is already fast enough.

\subsection{Scale and width}

Two size bounds govern the group algorithms. At scale \(k\)
we retain a permutation representation on a set \(\Omega\)
after removing the temporary coordinates used by a comparison.
We specify this representation by generators. The relevant
bounds on its degree and on the order of the group \(G\) are
\[
                    |\Omega|\le 2^{Ak},\qquad
                    \log |G|\le Ck^2 .
\]
The first bound limits the size of the permutations we store.
It imposes no such limit on a temporary table of tuples.
The second bound controls the cost of passing to subgroups by
enumerating cosets. The constants depend on the application.
In the graph algorithm \(C\) is at most a fixed polynomial in \(x\).

Let \(\mathfrak C=\mathfrak C(k;A,C)\) be the class of
finite groups for which we are given a faithful action satisfying
both bounds. We suppress the parameters when the scale is fixed.
A projection to a group in this class will often be one of two
projections that we have to keep together. We write
\(\mathfrak C\) next to a coordinate, action or comparison
to specify which group is involved. The \emph{retained domain}
is the set on which the permutations act after removal of the
temporary coordinates. It satisfies the first size bound. Accordingly the degree bound
applies to that domain at the scale of the current comparison,
even if its temporary tables are larger.

Choose the absolute constant \(D_{\rm cut}\) large enough that
\(\log |S|\le D_{\rm cut}\log^2\mu(S)\) for every nonalternating
nonabelian simple group \(S\), as justified in Appendix~\ref{app:B}.
Here \(\mu(S)\) is the least index of a proper subgroup of \(S\).
For a parameter \(u\ge\eta\), with the lower bound ensuring
coverage of the input threshold, call a group \emph{low} if its
alternating sections have degree at most \(2^{\eta k}\) and all its
nonalternating nonabelian simple sections have log order at most
\(\lambda=D_{\rm cut}u^2k^2\). Inside a group satisfying the
alternating bound, call the nonalternating simple factors above
this threshold \emph{high}. We will also use the following bounds.
\[
\begin{array}{lll}
\toprule
 \text{Use} & \text{Parameter} & \text{Log-order bound}\\
\midrule
 \text{Input kernel} & \rho=\Theta_A(x^{-3})
                      & D_{\rm cut}\rho^2k^2\\
 \text{Fine comparison} & \gamma=1/x
                      & D_{\rm cut}\gamma^2k^2\\
 \text{Groups along a path} & \alpha=\Theta_A(x^{-1/2})
                      & D_{\rm cut}\alpha^2k^2\\
 \text{Intermediate comparison} & \alpha
                      & C_{\rm test}\alpha^2k^2\\
\bottomrule
\end{array}
\]
The input threshold uses the choice in Section~\ref{sec:outer}.
The fine threshold makes a general comparison affordable on the
original positions. The path threshold limits the number of affine
levels that must be treated separately. At the intermediate
threshold choose \(C_{\rm test}>256D_{\rm cut}\), leaving room
to restrict a classical group to a subspace while retaining the
order separation proved in Appendix~\ref{app:O}. We call groups
satisfying this last bound and the alternating bound \emph{medium}. We retain the
same scale when an orbit or a subgroup becomes smaller.

The general comparison in Appendix~\ref{app:A} allows a different
one of the following three descriptions for each nonabelian
composition factor. It embeds in \(\Sym(D)\), has order at most
\(M\), or is a section of a finite matrix group in dimension at
most \(R\). Define the width parameter
\[
             h=\log(D+2)+\sqrt{\log(M+2)}+R .
\]
The three summands correspond, in order, to the bounds on
permutation degree, group order and matrix dimension. With this
parameter, a comparison on \(m\) positions costs
\((m+2)^{O(h)}\) times a polynomial in the input length
(Lemma~\ref{cm:MR}). A low group has \(h=O_A(1+uk)\). Thus at
the fine threshold the logarithm of this cost on retained positions
is \(O_A(k+k^2/x)\), apart from the input polynomial. The rectangular
version, Lemma~\ref{cm:rect}, allows arbitrary permutations in
prescribed blocks of rows over the identity of the column action.
It will let us test several related tables without forgetting which
row of one corresponds to a row of another.

\subsection{A normal series and the positions on which a factor acts}

Write \(K_{\rm vert}\triangleleft E\) for the current kernel, and
\(H=E/K_{\rm vert}\) for its quotient in \GroupClass{}. Denote the positions
to be tested by \(Y\). We start the padded case with
\(K_{\rm vert}=E\). Both the kernel and the quotient have specified
actions. In particular the kernel is the full group preserving the
given tuple relations on the original letters. Keeping these
relations lets us test membership even after we restrict the
group acting on the letters.

Fix a normal series of the initial kernel by successively taking
the largest low normal subgroup, the socle of the quotient and the
solvable part of the action on its factors before passing to the
permutation of the factors. Intersect this same series with the
kernel obtained after each restriction. Write \(M_i\) for the
resulting terms. Take the first term that is not low. It has normal
subgroups \(B_i\le L_i\) such that \(B_i\) and \(M_i/L_i\) are
low and
\[
                          L_i/B_i=\prod_{a\in I_i} S_a
\]
is a product of high simple groups. The construction, including the
assertions after intersection, is given in Appendix~\ref{app:E}.

The \emph{star} of \(a\) is the union of those \(M_i\)-orbits on
\(Y\) on which the action of \(L_i\) sees the factor \(S_a\).
Equivalently the kernel of the action on the orbit does not map
onto the pure factor there. Outside the star, the preimage of the
pure factor acts through low groups. Compare corresponding stars
while fixing the source and target indices. Move the conjugation
action on the chosen factor from the kernel to the quotient in \GroupClass{}.
This operation, called a promotion, adds one faithful representation
of the factor action. It has the following progress measure.

Write \(w(P)\) for the sum of the log orders of the high composition
factors of \(P\), with multiplicity. At layer \(i\) use
\[
           b_i=\max_{O\in Y/M_i}
                   \left\lfloor w(M_i^O)/\lambda\right\rfloor ,
\]
where the maximum is zero if there are no orbits. This counts
whole units of \(\lambda\) in the heaviest orbit action, so a
drop larger than one unit survives rounding. On a star orbit
the conjugation
action is a quotient of the orbit stabilizer action fixing the
chosen index. Indeed an element acting trivially on the orbit
induces an automorphism centralizing the visible inner simple group,
so induces the identity. The action removed from the kernel
contains \(S_a\), of log order greater than \(\lambda\).
The weight is additive on normal series and nonincreasing on
subgroups and sections. Hence at the same first layer a promotion
decreases \(b_i\). In other cases the first layer advances.

\paragraph{How the separate answers constrain the group.}
In a completed star comparison use the kernel over the \emph{old}
quotient to see which inner automorphisms are available. If the
image misses some inner automorphisms, its orbit coloring on
six-tuples gives a strict necessary restriction by
Lemma~\ref{dr:probe}. A link between two simple factors gives a
diagonal constraint. It too has a test on bounded tuples, using
six letters from one action and one from the other. Inconsistent
links or an inner image supplied from above the layer produce a
second action. Lemma~\ref{dr:beta} recovers its abstract simple
group from the transported orbit partition, and the comparison
of the two actions again gives a strict restriction.

When none of these restrictions applies, the inner motions can
be realized one factor at a time. To see the key point, consider
the largest remaining factor. If it is missing as a pure subgroup
in a group projecting onto it, intersect with the coordinate kernels
one at a time until its projection disappears. At the first such
step it is a quotient of a subgroup of the other coordinate.
By the ordering of the factors the two orders must be equal,
forcing a diagonal link. This is precisely the case already tested.
The action outside the star is low, so the kernel on its complement
still projects onto the high simple factor. Thus the correcting
motions preserve the full query. Normalize by them, compare above
the layer, and restore them. Proposition~\ref{dr:nostar} proves the
construction including the temporary comparisons on higher layers.

At the first low kernel, keep the full relations defining it. A
map from tuples to extra positions is represented by its graph
as a relation for the kernel. Equivariance forces the action on the
extra positions. The ambient group \(E\) acts on both sets by its
specified actions and may move this graph. Normality suffices for
the tests described in Section~\ref{sec:affine}.

\subsection{The comparison procedures used at the leaves}

We record where the separate group algorithms apply. This will
also specify the order in which we use them.

\paragraph{Groups in \GroupClass{}.}
By Proposition~\ref{cm:CRP}, after passing to a quotient of small
width, the remaining normal subgroup of a group in \(\mathfrak C\) is a product
of commuting perfect subgroups \(R_p\), one for each defining prime.
Modulo \(O_p(R_p)\) each \(R_p\) is a central cover of a product
of classical simple groups. For a small orbit the stabilizer
contains the pointwise stabilizer of a short list of vectors,
covectors and, in the cases with a form, the specified additional
coordinates (Lemma~\ref{cm:classical}). Pull the orbit coloring
back to the orbit of that list and extend it by blanks outside
the orbit. This is an exact linear comparison, since the map
from the list orbit to the given orbit is equivariant and onto.

Appendices~\ref{app:F}--\ref{app:H} give the reductions through
the normal \(p\)-groups, the linear and affine comparisons and the
assembly across different primes. They handle lists of colored
cosets by processing the entries of positive multiplicity, called
the occupied entries. In particular, for a subgroup of \(C\times L\)
with \(C\) in \GroupClass{} and \(L\) low, Lemma~\ref{cm:CLI2} compares
such lists while retaining the given subgroup. It also compares
tables of allowed maps at prescribed positions. This is useful
when a value has several possible lifts in \(C\) over one image in
\(L\). The comparison of a fiber is pulled back to the whole group
before the next condition is imposed.

\paragraph{Medium groups.}
In the last line of the table the general width estimate alone
would give a term of order \(k^2/\sqrt{x}\). We instead apply the
same normal-series procedure with \(u=\gamma\) to the medium group.
Here the quotient after each promotion remains medium because it
is a section of the entering group. At a fine kernel we can use
the version specified by generators in
Proposition~\ref{rate:mediumextension}. The constructions of
Appendix~\ref{app:M} turn this comparison into the tests on
prescribed positions used later. In this version there is no
need to recover an earlier relation from a larger set of maps.
At a single affine position its first coordinate in \GroupClass{} is
medium and its second coordinate is fine. This comparison is
Proposition~\ref{rate:mixedmedium}, in the case of
Lemma~\ref{rate:mediumascent}. Lemma~\ref{cm:CLI2} then joins
the completed answers on the occupied positions. This order will be important when comparing
the more general kernels described by relations.

\section{Shared maps and affine equations}
\label{sec:affine}

We now have \(K_0\triangleleft E\), where \(K_0\) is low at the
input threshold and is specified by relations. The supplied action
of \(E/K_0\) embeds in \(C\times L\) for \(C\) in \GroupClass{} and \(L\)
low. We call this induced action of \(E/K_0\) the \emph{top action}.
Its two maps are the restrictions of the coordinate projections
of \(C\times L\). Either image may be a proper subgroup of
the corresponding factor.
Both entrances of Section~\ref{sec:outer} have this form
after the reduction of Section~\ref{sec:layers}. We explain how to
test a further coloring in this situation.

A useful way to recognize \(K_0\) is to keep all its orbits on
the operand tuples of the given relations. Include the translates
of the tuple domains under \(E\). An element \(g\in E\) belongs to
\(K_0\) exactly when \(a\) and \(ga\) are in the same \(K_0\)-orbit
for every such tuple \(a\). The forward implication is immediate.
For the converse the orbit condition preserves the value of every
defining relation. Normality makes the equivalence of two tuple
addresses equivariant under \(E\), even if \(E\) permutes the orbit
names. Appendix~\ref{app:Y} bounds the number of operands in this
test at both entrances.

\subsection{Paths of blocks}

Construct a hierarchy of blocks separately on each original
transitive family before narrowing the comparison. Work inside
the \(K_0\)-orbits. Call an invariant equivalence \emph{stationary}
if each class stabilizer induces a low action on its class at
threshold \(\alpha\). The join of two stationary equivalences is
stationary. Indeed, join points in a common class of either relation
and consider the successive balls about one point in a connected
component. The kernels between successive balls act through products
of low groups. The component stabilizer is generated by the point
stabilizer and its part in \(K_0\), since the component lies in one
\(K_0\)-orbit. This proves the assertion.

Pass to the greatest such equivalence. If the orbit has not been
exhausted, take a minimal coarser equivalence inside it. The finer
classes in each coarser class are its \emph{children}. The
action on these children is primitive, with a low transitive normal subgroup,
and is itself above the threshold. The argument in
Appendix~\ref{app:I} shows that this action is affine. In fact,
a nonabelian minimal normal subgroup would be a product of low
simple groups. The number of factors and the action on them are
small enough to make the entire group low, a contradiction. The
minimal normal subgroup is therefore a regular elementary abelian
group \(V\). With an origin chosen, every child map is of the form
\[
                              v\longmapsto Lv+t.
\]
Here \(L\) denotes an invertible linear map on \(V\) and \(t\) a
translation vector. Write \(d\) for the dimension of \(V\) over
the prime field \(\F_p\).
Then \(d^2\log p\gg_A\alpha^2 k^2\) because a section above
the threshold must occur in the linear part, whose order is at
most \(p^{d^2}\). Hence \(\log|V|\gg_A\alpha k\) by taking
square roots and using that the logarithm of a prime is at
least one. The resulting height satisfies
\[
                              H=O_A(1/\alpha)=O_A(\sqrt{x}).
\]
For the first bound, the product of the numbers of children
along a path is bounded by the original degree. Its logarithm
is at most \(Ak\), and stationary and affine levels alternate.
The second bound substitutes the path threshold.

There is a small additional choice of linear coordinates in the
kernel at an affine step. Appendix~\ref{app:I} records it in a
stationary label \(a\). The linear map \(\ell\) determined by the
top action then gives, in the coordinates \(u=av\),
\[
                 a'=\ell aL^{-1},\qquad u'=\ell u+a't .
\]
The first formula chooses the target coordinates so that
applying \(L\) followed by \(a'\) has the same effect as applying
\(a\) followed by \(\ell\). The second follows by applying \(a'\)
to \(Lv+t\) and distributing. Thus the top action determines the
linear part in the new coordinates. A single child image then
determines the translation.
The old value \(a^{-1}u\) is retained at all its occurrences, so
the change does not introduce independent choices of the original
letters.

\subsection{What is shared}

A prefix specifies the first \(s\) levels of the shared paths.
We call \(s\) its height. Write \(h(g)\) for the action of \(g\)
on all the shared data, including the top action and the maps
along every path of this prefix. On a self-comparison \(h\) is
a homomorphism. Here \(h\) is distinct from the width parameter
of Section~\ref{sec:layers}. On stationary
alphabets these are entire permutations. On an affine alphabet the
linear map and one specified child image suffice. Let \(\Gamma\)
be the current group on the reference object, with the restrictions
already obtained. Some of these restrictions are earlier affine
point equations. Each prescribes the image of a specified point
at a preceding affine level. Their order matters, since a later equation is
defined on the group satisfying the earlier ones. Denote by
\(\Gamma^\circ\) the group obtained by omitting just these equations,
keeping the other specified relations, including the required
common maps. The reference carrying the equations remains part of
the comparison. Put
\[
       A_0=\ker(h|_\Gamma),\qquad B=\ker(h|_{\Gamma^\circ}).
\]
The first kernel describes changes invisible to the common map
under all the restrictions. The second allows such changes after
omitting the earlier point equations. Thus \(A_0\le B\), since
every change allowed by the first set of conditions also satisfies
the second. The two images of \(h\) may differ.

When several pieces have to agree, take their product with the
reference and require equality of \(h\) on all copies. This imposes
an existential condition on the common map. For each common image
we may take one lift in each piece, and over the identity we have
all the remaining kernels. If two pieces share an additional
map we include it in \(h\) before this operation. Lemma~\ref{ex:P}
implements the product by comparing the successive maps on strictly
shorter prefixes. On return we keep the induced condition and its
full preimage on the reference. Only there do the earlier point
equations have to be restored.

\paragraph{The order of comparison.}
At one prefix height we use three tasks. A common linear map may
be required at several siblings. Impose their conditions over one
map at the parent and compare the remaining local maps there. A
local map must belong to a specified table of allowed maps. Process
a chief series of its remaining ambiguity. A nonabelian section
gives projection and diagonal constraints, or a strict refinement
of the allowed table. On elementary abelian sections use the affine
equations below after separating the action on the coefficients.
The details for the chief sections are in Appendix~\ref{app:J}.
The coefficient tests, including the case where a kernel still
acts nontrivially on a coefficient space, are in
Appendices~\ref{app:K} and~\ref{app:L}. The direction of these
reductions is from the common linear map to local maps to
translations. At height zero only the top action is shared.

\subsection{Eliminating private translations}
\label{sec:eliminate}

We give the linear argument underlying the translation step.
All coordinates in one step are over a prime field \(\F_p\).
Index the coordinate spaces \(M_i\) by a finite set \(I\) and put
\(M=\bigoplus_{i\in I}M_i\), so each displacement records all
coordinates at once.
The affine map at \(g\) has linear part \(m(g)\), including its
permutation of the summands, and offset \(d(g)\). Thus
\[
                     d(ba)=d(b)+m(b)d(a).
\]
Indeed, applying \(b\) after \(a\) transforms the first offset
by the linear part of \(b\) and adds the offset of \(b\). Thus
\(d\) is a \emph{derivation} for this left action
in the terminology of Grochow and Qiao~\cite[\S6.2]{GQ17}.
For the right action convention see~\cite[\S6.2]{short:Luks-soluble}. In particular, the
equations below are linear in the displacement of a lift. We
do not assume linear dependence on the common permutation.

We have reached a \emph{translation step} when \(m(B)=1\), that
is, every element of the enlarged kernel acts by translation.
Appendix~\ref{app:J} treats any nontrivial linear action first.
By the composition formula, \(d\)
is additive on \(B\) and on its subgroup \(A_0\). Over the prime
field their images are the linear spans of the displacements of
their generators. In the dual \(M^*\), define
\[
             D=d(A_0)^\perp,\qquad D'=d(B)^\perp\subseteq D .
\]
The two spaces consist of the equations unchanged by the
respective private translations. The inclusion reverses that of
the translation images because a functional vanishing on the
larger image vanishes on the smaller one. For a set of indices
\(J\), write
\(D'[J]=D'\cap\bigoplus_{i\in J}M_i^*\). This is the space
of equations supported on \(J\).

\begin{lemma}[Elimination of private translations]\label{lem:elimination}
Fix a permissible common map and one lift \(g\). In target
coordinates let \(J_F\) be the sets of positions selected for
local comparisons. For each \(F\) allow a different lift of the
common map in the enlarged group. All these comparisons can attain
zero simultaneously with this common map if and only if \(d(g)\)
vanishes against
\[
                               D_+=\sum_F D'[J_F].
\]
The sum collects the equations seen by at least one of the local
tests and all their linear combinations. For the original comparison, take
\(g\) on the original reference. A zero lift with the given
common map exists exactly when \(d(g)\) vanishes against \(D\).
\end{lemma}
\begin{proof}
Work in target coordinates. Write \(\pi_F\) for projection to
\(J_F\). All lifts of the same common map in the enlarged group
are of the form \(bg\) for \(b\) in the target kernel \(B\).
Their displacements satisfy
\[
        \pi_F d(bg)=\pi_F d(b)+\pi_F d(g).
\]
In the composition rule, \(m(b)\) is the identity for
each \(b\in B\). Its displacement \(d(b)\) may be nonzero. Thus a lift cancels the
selected entries precisely when \(-\pi_F d(g)\) belongs to
\(\pi_F d(B)\). By finite-dimensional duality, membership is
equivalent to vanishing against every functional that annihilates
this image. Extending those functionals by zero gives precisely
\(D'[J_F]\).

Each set may choose its own \(b\). Consequently we require
vanishing on every one of these subspaces, equivalently on
their sum. On the original reference the allowed changes are
\(d(A_0)\) and we impose the condition on the entire index set.
The same argument then gives \(D\). Identifying source and
target by the chosen lift proves the assertion also for maps
between different objects.
\end{proof}

The lemma explains why it matters that one element of \(B\) act
on all coordinates of a selected set. Its image can be a proper
subspace of the product of the separate images. Once
the whole common map has been fixed, different sets have
separate witnesses. Each local test thus removes a subspace of
equations from the final comparison. The remaining space fits
in the exact sequence
\begin{equation}\label{eq:residual}
 0\longrightarrow D'/D_+\longrightarrow D/D_+
                         \longrightarrow D/D'\longrightarrow0 .
\end{equation}
The injection is induced by inclusion. The projection takes a
class modulo \(D_+\) to its class modulo \(D'\). It is onto,
and its kernel consists exactly of the classes represented by
elements of \(D'\). This proves exactness.

In Figure~\ref{fig:private}, write \(e_i^*\) for the functional
reading coordinate \(i\). The three successive spaces are
\[
\begin{aligned}
 D_+ &= \langle e_1^*+e_2^*\rangle,\\
 D'  &= D_+ + \langle e_3^*+e_4^*+e_5^*\rangle,\\
 D   &= D' + \langle e_5^*\rangle.
\end{aligned}
\]
The first line records the only equation supported in a piece.
The second adds the invariant parity of the last three entries,
which suffices because the third and fifth entries determine
the two private changes there. The third line fixes the fifth
entry when the earlier restriction is restored. Thus each end of
\eqref{eq:residual} has dimension one in this example.

We form these spaces before applying the local restrictions and
then restrict their actions to the group that passed. The first
term measures the equations missed by the chosen sets. The last term records the earlier
equations retained on the reference.

The next section proves the structural bounds used for the first
term. For the last term, restore the previous point conditions in
their original order, with the compatible lifts of
Appendix~\ref{app:O}. On each step the difference between the
translation images before and after the condition is a quotient
of the displacement image at that condition. The dual calculation
in Appendix~\ref{app:O} therefore uses the previously established
bounds for those images. With one common group of commuting elements
of order prime to \(p\), taking a given character space is exact.
The bounds for the two ends of \eqref{eq:residual} then apply to
the middle as well.

Finally, once the remaining equations hold, solve for a correction
in \(d(A_0)\) by linear algebra. Express it in the displacements of
the generators, and use the corresponding word in \(A_0\).
Correct the chosen isomorphism this way, and apply the
same procedure to each generator of the stabilizer image
on its own side. Adjoin the kernel
of \(d|_{A_0}\). The preimage argument of
Section~\ref{short:completed-covers} proves that the resulting
answer includes every solution.

\section{Which equations can be tested locally?}
\label{sec:locality}

We describe how the sets in Lemma~\ref{lem:elimination} are chosen.
There are two different uses of local information. When the
classical factors permute orbits, we can test all the equations of
\(D'\) by restricting to marked sets. When they fix the orbits, we
use pairs of positions. Some equations may then remain, and we
bound how many independent coordinate changes a remaining equation
can detect.

\subsection{The field action at a translation step}

Let \(p\) be the coefficient prime. Apply Proposition~\ref{cm:CRP}
to the \GroupClass{}-projection of the current enlarged group at the
threshold \(C_{\rm test}\alpha^2 k^2\). For its perfect part \(R\)
of defining characteristic \(p\), let \(Z=O_p(R)\) denote the
largest normal \(p\)-subgroup. Write \(Q=R/Z\) for the quotient
by this subgroup, using \(Q\) locally in this section. It is a
central image of a product of the natural perfect classical groups.
If \(R\) is trivial, take \(D_+=0\) because there are no local
tests from such factors. In this case we use the coefficient
comparison in Appendices~\ref{app:I}--\ref{app:M} directly.

Otherwise the top projection contains \(R\times1\). Indeed, the
quotient of its \GroupClass{}-projection by the elements paired with 1
is a section of the other projection. Any nontrivial image of
\(R\) has a selected high simple section. The other projection
excludes this by its order bounds, or by comparing the orders of
its Sylow \(p\)-subgroups with those in defining characteristic.
Appendix~\ref{app:N} gives this comparison for the attained
groups. With \(\nu\) the projection to the top put
\[
    \mathcal R=\nu^{-1}(R\times1),\qquad
    T^+=\nu^{-1}(Z\times1),\qquad T=\ker\nu .
\]
The first two preimages allow, respectively, the defining group
and its largest normal \(p\)-subgroup on the \GroupClass{}-coordinate,
fixing the other top coordinate. The last group fixes both
coordinates. By the quotient isomorphism, \(Q\) therefore acts
on the set \(I/T^+\) of orbits of the displacement indices. A whole alphabet map evaluated at
one index is an observation there and adds no new index.

Two operations will be used on the classical factors. In a linear
factor select paired vector and covector coordinates. In the other
classical groups use a hyperbolic part with its specified form
and orientation data. In either case we obtain a supported special
linear group on a large space \(V\) over \(\F_q\). The associated
dual coordinates transform by the inverse transpose. A
\emph{frame} specifies a pair of subspaces on which the pairing is
nondegenerate. The complementary special linear group fixes those
subspaces pointwise and acts on the remaining coordinates. Given
any list of vectors and covectors, we can enlarge their spans to a
frame by adjoining dual partners to the radicals of the pairing.
The rank required is at most the sum of the two dimensions.

Appendix~\ref{app:O} supplies a group mapping onto this
special linear group with a \(p\)-group kernel. The projection
to it records the full matrix. In the field comparisons of
Appendices~\ref{app:N}--\ref{app:X}, the term \emph{scalar}
in a group projection refers to this action on the common
space. It can act on several coordinates at once. Take disjoint coordinate
cycles of length three, or five if \(p=3\). They generate a
group of order prime to \(p\), so the Schur--Zassenhaus theorem
gives a simultaneous lift preserving their orders and commutation
relations.

We use a second notion of width, distinct from the group parameter
\(h\) in Section~\ref{sec:layers}. A module has
\emph{width at most \(d\)} for these cycles if
\[
                       (t_1-1)\cdots(t_{d+1}-1)=0
\]
for every \(d+1\) different cycles. On each simultaneous eigenspace,
this identity requires at least one of the differences to vanish.
Indeed the commuting operators diagonalize over a splitting field
because their orders are prime to the characteristic. On a common
eigenvector each factor acts by its eigenvalue minus one. Thus
each simultaneous character can be nontrivial at most \(d\) times. The test also works for finite abelian \(p\)-groups. Replace
each difference by the projection off the fixed subgroup, using
the average of the powers of the cycle. The difference is invertible
on the image of the projection. Products of these commuting
idempotents are idempotent, so the width across a filtration is
bounded by the maximum of the widths of its successive factors.

\subsection{Local generation of equations}
\label{sec:local-generation}

Here is the common structural fact used in both cases. A row means
one element of an annihilator, regarded as a list of coefficients
at positions. On the actions constructed in
Appendices~\ref{app:N} and~\ref{app:O} the row group has generators
such that, for each generator, \emph{one subgroup} covering the
complementary special linear group of a bounded frame fixes every
position in its support and the value at each of them. This holds
inside the required subgroups and for restrictions to invariant
supports. It is essential that the subgroup be chosen for the
whole row. A separate choice for each position would put no
useful bound on the support of an equation. We summarize the
argument here and give the complete construction in
Appendices~\ref{app:P}--\ref{app:W}.

\paragraph{Witnesses on a frame.}
After the coprime reduction of Appendix~\ref{app:N}, consider the
original records whose stabilizers contain the prescribed
complementary action with the specified lifts. The records
include their earlier incidences. A local solution on such a
collection specifies source images and witnesses for the required
lists. No restriction to the same frame is imposed on the targets.
Appendices~\ref{app:P} and~\ref{app:Q} construct compatible lifts
and the preceding records needed to recover the lists. At each
step either the values are free with independent corrections or
their differences form a finite abelian \(p\)-group. Several
coordinates of a difference may be linked.

\paragraph{Annihilators and extensions.}
For finite abelian \(p\)-groups we use additive characters with
values in the \(p\)-primary part of \(\mathbb Q/\mathbb Z\).
The annihilator of a subgroup consists of the characters that
vanish on it. At an abelian step on a frame \(X\), write \(U_X\) for the
realizable differences after agreeing on the preceding values,
and \(D_X=U_X^\perp\). Suppose an assignment extends on the frame
exactly when it extends on a collection of smaller tests indexed
by \(Z\), with restriction maps \(r_Z\). Write \(U_Z,D_Z\)
for the corresponding local groups and \(r_Z^*\) for pullback
of characters. The equivalent statements for differences and
equations are
\[
                 U_X=\bigcap_Z r_Z^{-1}U_Z
         \quad\Longleftrightarrow\quad
                 D_X=\sum_Z r_Z^*D_Z.
\]
Indeed the intersection on the left is the kernel of the map
to the sum of the local quotients, and duality for finite abelian
groups is exact. The same calculation with fixed copies and one
additional subgroup of constraints at each position is proved
in Appendix~\ref{app:S}. This stronger form is needed when
relations among tests are themselves tested.

The proof has two indices. First order the steps from the last
prescribed value back to the first. At an abelian step count the
moving vector or covector constituents still present on a position.
Passing to the prescribed subgroup on a smaller collection of
records decreases this count by the orbit calculation in
Appendix~\ref{app:W}. Local extension at the smaller count gives
the displayed generation identity at the current count. To prove
extension at the current count, the local witnesses give character
values on local rows. These define a character on their sum if they
respect all relations among the rows. Appendix~\ref{app:S} proves
this by showing that the necessary relations are generated within
the allowed rank. The argument uses the finite-field array estimate
of Appendix~\ref{app:R}, the complexes of nested frames in
Appendix~\ref{app:T}, and the generation and moment calculations
in Appendix~\ref{app:U}. Appendix~\ref{app:V} supplies the width
estimates in that calculation. Character extension now gives one
tuple of values. The next step, already proved, realizes the full
tuple. At the last step one checks the original lists themselves.

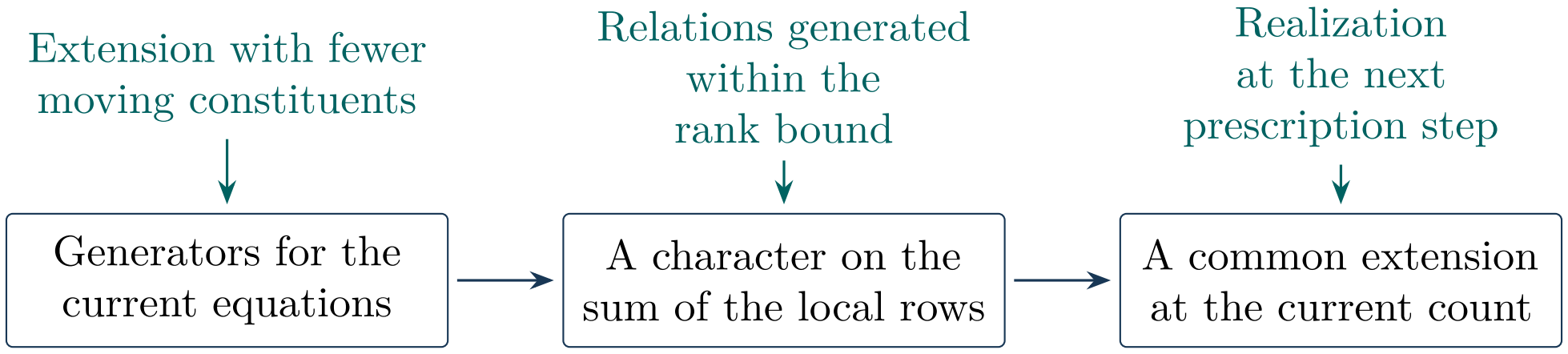
\begin{figure}[htbp]
\centering
\begin{tikzpicture}[font=\small,>=Stealth,
 task/.style={draw=ink,rounded corners=1.5pt,align=center,text width=3.40cm,
 minimum height=1.10cm,inner sep=3.5pt},
 premise/.style={align=center,text width=3.35cm,inner sep=2pt,text=accent},
 implies/.style={->,semithick,ink,shorten >=2pt,shorten <=2pt}]
 \node[task] (gen) at (0,0) {Generators for the\\current equations};
 \node[task] (char) at (4.6,0) {A character on the\\sum of the local rows};
 \node[task] (ext) at (9.2,0) {A common extension\\at the current count};
 \node[premise] (smaller) at (0,1.68) {Extension with fewer\\moving constituents};
 \node[premise] (rel) at (4.6,1.68) {Relations generated\\within the rank bound};
 \node[premise] (next) at (9.2,1.68) {Realization at the next\\prescription step};
 \draw[implies] (gen)--(char);
 \draw[implies] (char)--(ext);
 \foreach \a/\b in {smaller/gen,rel/char,next/ext}
   \draw[implies,accent] (\a.south)--(\b.north);
\end{tikzpicture}
\caption{The two inductions in the local extension argument.
At each box the hypothesis above it is already available.
The next prescription step is known because the outer induction
runs backwards. The arrows describe proof dependencies.}
\label{fig:induction}
\end{figure}

Figure~\ref{fig:induction} shows the order of these implications.
At a fixed abelian step, the induction on the number of moving
constituents supplies generation. At the same count one must
still prove that the values prescribed on the generators agree.

The only other calls in this argument concern
already completed, earlier comparisons. Appendix~\ref{app:W}
shows how one recovers an earlier witness on its entire selected
set, and Appendix~\ref{app:X} determines exactly when its
direction space can first be tested.

\subsection{When the classes move}

Suppose \(Q\) moves some \(T^+\)-orbit. Separate the permutations
of the simple factors and their outer automorphisms by taking
cosets, as in Appendix~\ref{app:N}. Mark a transported ordered
list \(F\) in the classical coordinates, including dual and form
data when applicable. Write \(P^\infty\) for the last term of the
derived series of a finite group \(P\). Let \(Q_F\) be the stabilizer
of the ordered list \(F\) in \(Q\). Use the sets
\[
            J_F=\{y\in I:(Q_F)^\infty
                               \text{ fixes the class }T^+y\}.
\]
This choice retains a whole orbit whenever the last derived
subgroup of the list stabilizer fixes its name. Appendix~\ref{app:O}
gives the list lengths and converts frames to such lists. We
claim that
\[
                               D'=\sum_F D'[J_F].
\]

Here is why the coprime reductions used to prove this span do not
lose equations. Fix one simple factor and a union \(Y\) of classes
invariant under it. For each \(i\in Y\) the construction yields
a subgroup \(A_i\) of a common group \(R'\) of order prime to \(p\).
It fixes the \(i\)-summand and \(R'\le T\). Averaging commutes
with projection onto \(Y\). On the \(A_i\)-fixed part the row
argument gives generators supported on classes fixed by one
complementary group per generator. Let \(e_i\) be the averaging
idempotent of \(A_i\). In the semisimple algebra \(\F_p[R']\)
the two-sided ideal generated by the \(e_i\) has a central identity
\(e\). Since \(ee_i=e_i\), \(e\) acts identically on the dual
of the \(i\)-summand, hence on the entire dual on \(Y\). It follows
that \(D'[Y]\) is spanned by translates of the invariant rows.
Translation by \(R'\) preserves their class supports. Apply this
argument to each factor in turn, keeping the full union of classes
allowed by the previous frames. The factors commute on the class
set. The conversion for spaces with a form in Appendix~\ref{app:O} gives the
required \(F\) for each resulting row. This proves the claim.

Compare each selected set with its entire prescribed tuple, and
join over the common \(h\). By Lemma~\ref{lem:elimination} the first
term of \eqref{eq:residual} is now zero.

\subsection{When the classes are fixed}

Suppose \(Q\) fixes all the classes. Use a position \(a\) with its
prescribed observations \(a^*\), including the preceding maps on its
path. We call the position with these observations a \emph{pin}.
For \(\epsilon=c^\star_A\alpha^2\), set
\[
   J_a^+=\{y\in I: |T^+y|\ge 2^{\epsilon k}|(T^+)_{a^*}y|\},
          \qquad D_+=\sum_a D'[J_a^+].
\]
The inequality selects precisely those positions whose log orbit
size drops by at least \(\epsilon k\) when the observations are
fixed. The sum collects the equations tested on these sets, by
Lemma~\ref{lem:elimination}. In the measured cover of the
supported special linear group, the stabilizer of \(a^*\) maps
onto that special linear group. So does its joint
stabilizer with any \(y\notin J_a^+\). The proof in
Appendix~\ref{app:O} uses the full orbit ratio and the minimum
proper-subgroup index on the original large rank. The decorations
are kept in these stabilizers, while the summands are still indexed
by the original \(I\).

The pair argument of Appendix~\ref{app:V} bounds the width of
\(D'/D_+\). One first filters by support on orbits of the
\(p\)-kernel. For a selected orbit and a pin over it, projection
onto the complement of the pin's set kills only rows supported
on that set, which already vanish in the quotient. On this
complement the joint stabilizers just described give the required
single-position property in the pin stabilizer. The single-position
width estimate applies to its coinvariants. The common fixation
of each row then puts the first moving coordinate of its support
in a small coordinate space. On the complementary group both
stabilizer properties persist. For a position \(a\) in this
support, let \(u(a)\) be its first moving coordinate and \(s\) an element of the
complementary special linear group. A lift of \(s\) fixing \(a^*\)
preserves \(u(a)\). Its translation there is \(u(a)-s u(a)=0\),
since \(s\) fixes the small coordinate space pointwise. We can
therefore remove this moving coordinate. Induction bounds the width using the remaining
coordinates. This proves the required estimate on the original
joint cover, with the same sets \(J_a^+\). After the compatible
return to the prime field, the coefficient comparison of
Appendices~\ref{app:K}--\ref{app:M} applies to the remaining
space in \eqref{eq:residual}.

\subsection{Termination of the subset comparisons}

Keep the same coefficient prime, scale, abelian layer and reference group
during a chain of subset comparisons. For a retained position write
\[
                 v(y)=\log|\mathcal R y|,\qquad
                 w(y)=\log|T^+y|.
\]
The first quantity measures the full orbit, and the second
measures the orbit under the preimage of the \(p\)-core.
Initially \(v(y)\le C_A k\), by the address count in
Appendix~\ref{app:O}. The new defining part lies in the old one,
so \(v\) never increases. In the moving case, after imposing a
marker the child satisfies \(v_1=w_1\le w\) on the retained set.
Indeed the new perfect part fixes each retained old class. Modulo
the intersection of the new part with the old \(p\)-core it
centralizes a transitive \(p\)-group there. This centralizer is a
\(p\)-group, so its perfect image is trivial. In the fixed case
\(v=w\) and \(w_1\le w-\epsilon k\), since the new \(p\)-core
acts through the old decorated stabilizer. The proof of the last
containment is in Appendix~\ref{app:O}. Thus one fixed step,
followed by a moving step if needed, decreases \(v\) by at least
\(\epsilon k\) throughout the retained set. Apart from a possible
initial moving step there are \(O_A(\alpha^{-2})\) steps in all.
The bound holds simultaneously for all positions in this layer.

\subsection{Recovering the maps after the local tests}
\label{sec:translate-return}

Algorithm~\ref{alg:translations} collects the operations for one
elementary abelian step. Its inputs are the restricted reference
group \(\Gamma\), its enlargement \(\Gamma^\circ\), the shared
action \(h\), and the affine data of Section~\ref{sec:eliminate}.
For a comparison between different objects these data are supplied
on both sides, together with the permitted maps between them.
The output consists of all allowed maps satisfying the current
translation condition. We use the coefficient comparisons of
Appendices~\ref{app:K}--\ref{app:M} on the residual equations.
They act on the induced representation of the surviving group.
The row generation argument justifies those calls and the choice
of the local subsets. The algorithm never searches for a
decomposition of a row.

\begin{pseudocode}{One translation step with a common action}\label{alg:translations}
\begin{tabbing}
\hspace{1.87em}\=\hspace{1.4em}\=\hspace{1.4em}\=\hspace{1.4em}\=\kill
\pc \textbf{procedure} \(\proc{Translations}(\Gamma,\Gamma^\circ,h,m,d)\)\\
\pc \>On each side compute \(A_0,B\) and the annihilators \(D,D'\) before restriction.\\
\pc \>Find the defining-characteristic part \(R\) and its action on the classes.\\
\pc \>\textbf{if} \(R\) is trivial \textbf{then} use the empty family of subsets.\\
\pc \>\textbf{else if} some class moves \textbf{then} use the marked subsets \(J_F\).\\
\pc \>\textbf{else} use the subsets \(J_a^+\) defined by the drop in orbit size.\\
\pc \>Form \(D_+\) by summing the subspaces of \(D'\) supported on these subsets.\\
\pc \>\textbf{for each} prescribed local comparison \textbf{do}\\
\pc \>\>Compare the selected positions recursively in the enlarged group.\\
\pc \>\>\textbf{if} the answer is empty \textbf{then return} the empty set for this branch.\\
\pc \>\>Keep all local lifts and their action on the shared data.\\
\pc \>Join the answers to the reference over the same \(h\) and restrict the actions.\\
\pc \>\textbf{if} the product is empty \textbf{then return} the empty set for this branch.\\
\pc \>Test \(D/D_+\) using \eqref{eq:residual}, restoring the earlier conditions in order.\\
\pc \>\textbf{if} a required comparison fails \textbf{then return} the empty set for this branch.\\
\pc \>Correct the representative and the stabilizer generators using \(d(A_0)\).\\
\pc \>Adjoin generators for the kernel of \(d\) on \(A_0\).\\
\pc \>\textbf{return} the lifted answer on the original reference.
\end{tabbing}
\end{pseudocode}

The distinction between the first and last lines of the computation
is important. The two annihilators describe the freedom available
\emph{before} any local restriction. We then restrict the action on
these spaces, keeping their original definitions. Recomputing the
annihilators in the restricted group could change the very equations
whose sufficiency we have proved. On a failed comparison between
different objects we still compute either required stabilizer
by a self-comparison.

\section{The graph algorithm and proof of correctness}
\label{sec:ordinary-dependency-closure}

Algorithm~\ref{alg:root} gives the root computation. Each call
to \(\proc{Compare}\) uses the set of allowed maps, the positions and the two
colorings described in Section~\ref{short:exact-state-returns}.
The notation \(\proc{Compare}\) includes the prescribed lift of
the result to the original permutation action of the call.

\begin{pseudocode}{Graph isomorphism}\label{alg:root}
\begin{tabbing}
\hspace{1.87em}\=\hspace{1.4em}\=\hspace{1.4em}\=\hspace{1.4em}\=\kill
\pc \textbf{procedure} \(\proc{GraphIsomorphism}(G_0,G_1)\)\\
\pc \>\(J\gets G_0\sqcup G_1,\quad V\gets V(J)\)\\
\pc \>\(a(u,v)\gets (\one_{u=v},\one_{uv\in E(J)})\) for all \(u,v\in V\)\\
\pc \>\textbf{if} \(|V|\) lies in the fixed initial range \textbf{then}\\
\pc \>\>\(H\gets\) stabilizer of \(a\) by the general string comparison on \(V^2\)\\
\pc \>\textbf{else}\\
\pc \>\>Choose \(x\) by \eqref{eq:dyadic} and use it throughout the recursion.\\
\pc \>\>\(H\gets\proc{Compare}(\Sym(V),V^2,a,a)\)\\
\pc \>Compute the \(H\)-orbits of components and maps from an orbit representative.\\
\pc \>\textbf{if} some orbit has unequal counts from the two sides \textbf{then}\\
\pc \>\>\textbf{return} \(\textsc{No}\)\\
\pc \>Match the components in each orbit and combine their maps into \(f\).\\
\pc \>Compute \(H_0=\Aut(G_0)\) from the component kernel and the swaps on the first side.\\
\pc \>\textbf{return} \((f,H_0)\)
\end{tabbing}
\end{pseudocode}

\begin{lemma}[Termination and exactness]\label{short:ordinary-dependency-closure}
Every recursive comparison reached from the graph input,
including those at the padded and dense entrances, terminates
and returns the entire isomorphism coset or the empty set. A self-comparison returns
the full stabilizer.
\end{lemma}

\begin{proof}
We check the order of the reductions, including the uses of
completed comparisons. The cost bounds and the size required for
the common choice of parameters are proved in
Section~\ref{short:ledger}.

\paragraph{The outer recursion.}
Order the calls by the bound on alternating degree, the number
of active positions and the order of the current group, in that
order. A new neighborhood comparison has alternating degree at
most \(q/B\). A recursive call on newly visible positions
(a prefix call) uses at most \(q^{-1/2}|\Omega|\) positions.
A restart on the same list strictly restricts the group.
The temporary trials for a fixed tuple are a finite cover. A true
map transports all its histories, so supplies one of the attempted
placements. A strict necessary restriction leaves the question
on the original list to be finished. An answer on a selected
color is used only after its entire table has been compared.
For the axis action, projection to the permitted permutations and
signs is followed by the full preimage. For the diagonal
normalization we restore the source automorphisms that realize
the common corrections. The preimage and cover rules of
Section~\ref{short:completed-covers} thus apply at each return.

At the padded entrance use the fixed series of
Section~\ref{sec:layers}. The first nonlow layer advances, the
integer weight at that layer drops, or the group strictly decreases.
A temporary comparison at a later layer finishes there or gives a
single necessary restriction of the caller. Its temporary choice
of coordinates is removed before the caller continues. A low kernel
then has the defining relations and the supplied quotient in \GroupClass{}
of Appendix~\ref{app:I}. The dense entrance supplies these data
directly, with all occurrences and the common \(U\) still present.
Neither operation repeats the original search at a new graph root.

\paragraph{The independent comparisons.}
The only calls within the recursion to the general string
algorithm of Hajiaghayi and JafariRaviz are at the fixed-arity
step of Appendix~\ref{app:A}, implemented in
Section~\ref{sec:fixed-arity}. Comparisons in \GroupClass{} use the
original faithful representation and the separate auxiliary
list construction in Appendices~\ref{app:F}--\ref{app:H}. In
the medium case the generated-kernel comparison uses
\(\Gamma^\circ=\Gamma\). Its affine tests at a single position
use Proposition~\ref{rate:mixedmedium} and
Lemma~\ref{rate:mediumascent} with a fine second coordinate.
Lemma~\ref{cm:CLI2} assembles their answers. In particular
the comparison on prescribed positions in Appendix~\ref{app:M}
can use this version of the normal-series recursion without calling
itself. For its separate product calculation with \(t\) coordinates,
the recursive call removes a coordinate or passes through the
split with \(\lceil t/2\rceil+1<t\) in the recursive range of
four or more coordinates. Indeed, the part omitted by rounding
up half the coordinates still has at least two elements. The smaller
cases are handled directly. Marginals depending on one projection
are imposed on that projection and lifted to the coupled group
before the joint table is tested.

\paragraph{Comparisons with a specified kernel.}
For these calls use the shared height and the three tasks of
Section~\ref{sec:affine}. Equality of earlier maps takes place at
smaller height. A strict refinement on the current representation
reduces the group, a permanent table of permitted maps, or the
number of remaining abelian layers. At a translation step of the same
height and layer, we use the two-step decrease of
Section~\ref{sec:locality}. A moving step makes the two orbit
measures coincide on the retained positions. A fixed step, followed
by a moving step if necessary, strictly reduces the first measure.
Thus even a chain beginning with a moving step terminates. On completion the original
reference and its full common action are retained. The product
of witnesses is projected to the reference only after the common
maps have been equated.

There is a further induction on completed comparisons in this
argument. Its base consists of the original path records with no
earlier private witness. At any subsequent step a previous
comparison which is still open has its own reference and its
full shared maps. A completed marked comparison contributes the
condition of Lemma~\ref{lem:elimination} on each whole selected
set. An earlier comparison of decorated pairs retains its
original product, with the pins and equations already imposed.
The construction of Appendix~\ref{app:N} realizes these
conditions on one system of records with the prescribed action
on all data retained by the comparison. Lemma~\ref{rate:qkernel} provides the kernel bound in
that system. Appendix~\ref{app:O} then gives the required lifts
for the current field, including the case of a change of field.
These operations precede the comparison of any new subset.

For the local generation argument use first the bounded list
tests on this system, with the earlier witnesses retained.
The induction on the number of moving constituents in
Section~\ref{sec:local-generation} is internal to that argument.
When a previous projected test must be restored, use only the
generation and extension statements of an already completed
comparison at a strictly earlier shared level. The construction
in Appendices~\ref{app:W} and~\ref{app:X} uses the same selected
set and the same supported lifting subgroup for the positions
and values of each term. It obtains one correction on the whole
set. In particular the test of a previous direction during an
extension argument does not require the conclusion of the
current extension argument.

This proves that the two cases of Section~\ref{sec:locality}
apply before the new subset comparisons are made. On their
return Lemma~\ref{lem:elimination} gives exactly the conditions
of \(D_+\). The two ends of \eqref{eq:residual} are tested on the
retained common action. Lifting the final corrections and the
kernel gives the original coset. Only a completed product with
these properties is used as a previous comparison later. This
closes both inductions.

Each comparison is restricted to the maps allowed on entry.
Failure of a necessary test excludes every map in that branch.
A successful isomorphism identifies the two stabilizers by
conjugation. If no isomorphism exists, the separate comparisons
of each object with itself still yield both stabilizers.

\end{proof}

\begin{table}[htbp]
\centering
\caption{Where the proof uses the detailed constructions.}
\label{tab:guide}
\begin{tabular}{@{}lll@{}}
\toprule
Appendix & Construction & First page\\
\midrule
\ref{app:A}--\ref{app:B} & Group operations, width, classical actions & \pageref{app:A}\\
\ref{app:C}--\ref{app:D} & Alternating reduction and local colorings & \pageref{app:C}\\
\ref{app:E} & Progress of the normal-series recursion & \pageref{app:E}\\
\ref{app:F}--\ref{app:H} & Groups in \GroupClass{} and affine comparisons & \pageref{app:F}\\
\ref{app:I}--\ref{app:J} & Prefixes, local maps and translations & \pageref{app:I}\\
\ref{app:K}--\ref{app:M} & Coefficient spaces and medium groups & \pageref{app:K}\\
\ref{app:N}--\ref{app:O} & Earlier witnesses and the two field actions & \pageref{app:N}\\
\ref{app:P}--\ref{app:Q} & Lifts and earlier records on a frame & \pageref{app:P}\\
\ref{app:R}--\ref{app:U} & Arrays, relations, flags and their generators & \pageref{app:R}\\
\ref{app:V}--\ref{app:W} & Width and local generation on subgroups & \pageref{app:V}\\
\ref{app:X} & First determination of an earlier affine map & \pageref{app:X}\\
\ref{app:Y} & Original representations and numerical choices & \pageref{app:Y}\\
\bottomrule
\end{tabular}
\end{table}

\section{Running time and the sixth-root saving}
\label{short:ledger}

We count bit operations on explicitly represented permutations,
tables and field elements. The estimates below use logarithms of
costs, so independent enumerations along one path contribute
additively. We first account for the general string comparisons,
then bound the number and size of the other calls.

\subsection{The fixed-arity comparison}
\label{sec:fixed-arity}

In the large alternating step of Lemma~\ref{cm:MR} the map onto
\(\Alt(\Omega)\), \(|\Omega|=q\), has already been computed. The
required comparison is on the disjoint union of ordered
\(\kappa\)-tuples and ordered pairs of six-tuples. The first table
gives the colors of the recorded tests. The second records whether
the two six-tuples lie in the same orbit under the action on the
alphabet generated by the full test certificates.
The same label permutation acts on both
tables. Give missing entries a separate color and name colors
jointly. When a sign is prescribed between the two alphabets,
start with a bijection of that sign. The remaining allowed maps
are even.

Apply \cite[Proposition~7.2]{dr:HJ} to these two strings with
their simultaneous induced generators. The number of positions
is \(O(q^\kappa+q^{12})\), where \(\kappa\) is fixed. This gives
the full coset or emptiness with log cost \(O(\log^2(q+2))\)
apart from a polynomial in the explicit input. Recover the label
maps on the repeated tuples or by tracing generator words.
Before lifting, retain a generating set on the \(q\) letters by
testing successive generators for membership in the group already
generated. Keep a generator only when it increases the group.
Each increase at least doubles the order, so at most
\(\log(q!)\) generators remain. Lift the representative and each generator in the original projection
and adjoin its kernel. This is precisely the restriction used in
Lemma~\ref{cm:MR}. The same calculation applies to the two
self-comparisons.

For accounting, charge a call on \(q_i\) letters the amount
\(\tau_i=2^{\lceil\log^2(q_i+2)\rceil}\). The width proof pays
this amount since \(\log^2(q_i+2)=O(h\log(m+2))\) at its
primitive step on \(m\) positions. If \(S\ge2\) bounds the sum
of these charges and the remaining work, each input is of length
\(S^{O(1)}\). For one absolute \(a\ge1\) the real work of the
calls is at most
\[
                S^{O(1)}\sum_i\tau_i^a
              \le S^{O(1)}\left(\sum_i\tau_i\right)^a
              \le S^{O(1)} .
\]
The first inequality uses superadditivity of the power function
on nonnegative arguments for the chosen exponent \(a\). The second
uses the bound \(S\) on the sum of the charges and absorbs its
fixed power into the polynomial. It therefore suffices to bound
\(\log S\). This use of general
string comparison is independent of the algorithm of
Theorem~\ref{thm:graph-isomorphism}. The variable-arity colorings of
Section~\ref{sec:outer} use their own reduction.

\subsection{Counting the outer calls}

A simple section of a permutation group of degree \(d\) has a
faithful action of degree at most \(d\), as proved in
Appendix~\ref{app:C}. Consequently the starting alternating
degree is at most \(N\). At any stage \(q^{O(t+1)}=N^{O(1)}\)
bounds the size of the selected table and its refinements.
The tuples introduced by the next comparison are over the new
alphabet. Earlier tests stay on their existing positions.

Consider a chain of strict restrictions on the same list. There
is one continuation at each step and at most \(\log((N^2)!)\)
steps, since the group has degree at most \(N^2\) and each
proper subgroup has index at least two. If the two stabilizers
must be found separately, start those computations at the
head of the chain, once for each side. Failure ends the
comparison between the two objects. Each comparison of an object
with itself contains the identity. Consequently a failure never
starts a new pair of stabilizer computations at every link of
the chain.
A prefix call reduces the number of positions by at least
\(q^{1/2}\ge N^{\delta/2}\), so there are \(O(1+1/\delta)\)
prefix levels between changes of alphabet. A fresh alphabet
reduces the alternating bound by a factor at least \(B\), giving
\(O(1+K/\log B)\) such changes. With polynomially many calls
per level after contracting the strict chains, the logarithm of
the number of outer calls is at most
\[
          O_A\bigl(K(1+1/\delta)(1+K/\log B)\bigr)
                          =O_A(K^2/x)
\]
for \(K\) above a sufficiently large fixed polynomial in \(x\).
Indeed, \(\log B\ge x/\delta\) by the ceiling in the definition
of \(B\). The product of the two depth terms therefore contributes
at most a constant times \(K^2/x\) after multiplication by \(K\).
The lower-order terms fit the same bound since \(1/\delta\) grows
only cubically in \(x\).
The local sparse and dense constructions have log cost
\(O_A(K^2/x)\) including the attempts at images of chosen points
(Appendix~\ref{app:D}). Their completed answers are returned as
permutations on the entering sets.

In the normal-series recursion Lemma~\ref{rate:driver} gives
\(O_A(u^{-1})\) layers and \(O_A(u^{-5})\) promotions or advances.
There are \(2^{O_A(u^{-5}k)}\) dependent nodes, and the quotient in \GroupClass{} gains at most \(O_A(u^{-5}k^2)\) in log order.
Both \(u=\rho\) and \(u=\gamma\) give a polynomial in \(x\)
times \(k\) for the log node count. The \GroupClass{} and
medium comparisons have log cost \(O_A(k^2/x)\) at their
specified parameters, by Appendices~\ref{app:F}--\ref{app:H}
and Lemmas~\ref{rate:mediumtime} and~\ref{rate:mediumthreshold}.

\subsection{How far does an earlier rank bound propagate?}
\label{sec:cost-earlier}

Write \(b\) for a common upper bound on the ranks and lengths of
lists needed in the field argument, including the coefficients of
the logarithms of the sizes of auxiliary sets in units of \(k\).
The main quantitative point is
\begin{equation}\label{eq:allowance}
                           \log(2+b)=O_A(x^6).
\end{equation}
The bound follows by summing the costs of the prefixes in
Figure~\ref{fig:first}. We separate the cost of a complete local
calculation from that of carrying one earlier requirement into it.
Appendix~\ref{app:X} proves the first-determination property that
allows this distinction.

\paragraph{A complete local calculation.}

The proof prescribes images in stages. One \emph{transfer} in
the backward induction converts a rank required at a later
stage into a rank sufficient at the preceding one. We group
these stages by the \emph{grade} of a record, the sum of its
ordinary rank, its moving rank and its copy depth
(Appendix~\ref{app:Q}).

At comparison \(v\) let \(q_v\) be the field order and
\(z_v=\log(2q_v)\) its shifted logarithm. We have
\(1\le z_v\le C_A x\). The lower bound uses positivity of the
field order. The upper bound is the field-size estimate of
Appendix~\ref{app:O}. Write \(M_v\) for the bound on the
rank of one record and \(c_v\) for the number of successive
levels needed at one rank. Appendices~\ref{app:O}, \ref{app:Q}
and~\ref{app:W} give
\[
 M_v=O_A(x/\sqrt{z_v}),\qquad
 c_v=O_A(1+M_v^2z_v+HM_v)=O_A(x^2).
\]
The first bound is the rank estimate for an individual record.
The second counts successive levels and uses the field size in
the contribution of each pair of coordinates. For the last bound,
\(M_v^2z_v=O_A(x^2)\) by squaring the record estimate, and
\(HM_v=O_A(x^{3/2})\) by the height bound and the lower bound on
\(z_v\). Over a full comparison the number of transfers is
\[
 O_A\bigl((M_v+H+1)(c_v+M_v+1)\bigr)=O_A(x^3/\sqrt{z_v}).
\]
Indeed the first factor counts grades and the second counts the
transfers within one grade. The upper bound on \(z_v\) lets us
absorb the height into \(O_A(x/\sqrt{z_v})\), and the second
factor is \(O_A(x^2)\) by the preceding calculation.
Let \(J\) now bound the incidence and homological orders in
one transfer, including its horizontal order. We can take
\(J=x^{O_A(1)}\) by the bounds in Appendix~\ref{app:S},
equation~\eqref{eq:s12}. In particular, \(J\) does not count
the copies of an earlier test. The logarithm of the multiplier
in a single transfer is at most
\[
 O_A\bigl(1+(M_v+1)^2((M_v+1)z_v+\log(2+J))\bigr)
                        =O_A(x^3/\sqrt{z_v}).
\]
For this equality the cubic term in \(M_v+1\), multiplied by
\(z_v\), has the stated order by the record bound. The quadratic
term times \(\log(2+J)\) fits as well because \(J\) is polynomial
in \(x\) and \(z_v\) is at least one. Multiplying by the number
of transfers, a calculation on the explicit local lists with no
earlier bound as input contributes \(O_A(x^6)\) to the logarithm.
The initial bound of Appendix~\ref{app:O} costs \(O_A(x^5)\)
in the logarithm.

\paragraph{The cost of one dependency.}
Now consider an earlier completed comparison \(c\) used at \(v\).
Let \(\delta_{v,c}\) count the intervening shared levels, including
the step to that comparison. This is a positive integer. The
earlier affine action is known in full by the end of grade
\(g_{v,c}\), where Lemma~\ref{lem:early-grade} gives
\[
        g_{v,c}\le C_A\left(1+H+
                  (1+\delta_{v,c})\sqrt{x/z_v}\right).
\]
Here the first term pays for the initial data, the height term
accounts for the shared path, and the last term bounds the
additional coordinates needed to read the earlier block. At that
grade one can test membership of the required source
displacement in the old direction space on the entire earlier
selected set. Later requirements of the current comparison remain
in force. By Lemma~\ref{lem:early-test} they do not have to be
applied to this old rank bound again. Thus the earlier bound is
multiplied only through \(O_A((1+g_{v,c})x^2)\) transfers. The
two uses of that bound, for a row and for an extension on its
support, add their ranks. At every edge include one further
setup factor for this addition and the restored marks, even
when the earlier map is known at the initial stage. The
logarithmic contribution on the edge from \(v\) to \(c\)
is consequently at most
\[
                           C_A x^5(1+g_{v,c})/\sqrt{z_v}.
\]

\paragraph{Why a path pays the full cost only once.}
Let \(L_v\) be the logarithm of two plus the rank allowance at
comparison \(v\). Let \(I_v\) bound its independent log cost and
\(E_{v,c}\) the log cost just obtained for the edge to \(c\).
The backward recurrence of Appendix~\ref{app:X},
equation~\eqref{eq:first-time}, has the form
\[
             L_v\le \max\bigl(\{I_v\}\cup
                         \{L_c+E_{v,c}: c\text{ used at }v\}\bigr).
\]
Indeed each transfer is linear in the incoming ranks up to an
independent term. We bound a sum by its largest summand times the
number of summands and include this multiplicity in the transfer
factor. An earlier rank enters at the first stage that determines
its map, so only the factors preceding that stage multiply it.
Taking logarithms gives the displayed inequality. It also covers a
comparison with no earlier input.

Expanding the recurrence now follows one path. At each node we
either stop and pay \(I_v\), or continue and pay only \(E_{v,c}\).
Consequently a path contains just one full \(O_A(x^6)\) term.

A path has \(O_A(H)\) edges and the sum of the positive gaps
\(\delta_{v,c}\) is \(O_A(H)\), since the shared heights decrease
strictly. With \(H=O_A(\sqrt{x})\) this gives
\[
 \begin{aligned}
       \sum_{(v,c)}\frac{1+g_{v,c}}{\sqrt{z_v}}
       &\le C_A\bigl((1+H)^2+\sqrt{x}(1+H)\bigr)\\
       &=O_A(x).
 \end{aligned}
\]
For the inequality, divide the grade bound by \(\sqrt{z_v}\)
and use that \(z_v\) is at least one. The constant and height
terms occur once per edge. The other terms sum to at most a
constant times \(\sqrt{x}\) times the number of edges plus
\(\sqrt{x}\) times the sum of the gaps. For the final equality,
substitute the height bound in both terms. This calculation
allows the field to change along the path. It proves
\eqref{eq:allowance} after adding the independent term. The argument
uses the full value of \(M_v\) for a comparison with no earlier
input. Only the distance to the first determination of the earlier
map is shortened.

\subsection{Choice of parameters and total cost}
\label{sec:parameters}

At a comparison with a list of length at most \(b\) in a retained
alphabet of size at most \(2^{P_0 k}\), where \(P_0\) is its
logarithmic size coefficient, the number of partial lists is at
most \((2^{P_0 k}+1)^{b+1}(b+1)\). Indeed each position is
a letter or a blank, and the last factor allows a choice of
length. A copy of an earlier set
acquires its copy index. The logarithm of its new degree is
therefore at most the old logarithm plus the logarithm of this
count. Temporary products are removed after each comparison.
The height bound, the simultaneous decrease of
Section~\ref{sec:locality} and the fixed task order now give an
additional log cost of at most
\[
                         \poly_A(2+x+b)\,k\log(2+k)
\]
by Appendix~\ref{app:I}. This includes the populations of copies
whose ranks were bounded by a maximum. The groups in \GroupClass{} on retained
sets still have polynomial coefficients in \(x\). The larger
quantity \(b\) occurs only in the separate auxiliary estimates.

Fix a sufficiently large absolute integer \(C_*\). Choose the
largest power of two \(x\ge2\) satisfying
\begin{equation}\label{eq:dyadic}
                      \lfloor\log_2 K\rfloor\ge C_* x^6 .
\end{equation}
This is an integer test for the common scale. We now justify
that a single absolute \(C_*\) works for every comparison.

At either entrance \(k\ge\delta K-O(1)\) by the padding or the
lower bound on the selected alphabet, and \(k=O_A(K)\) by the
arity bound. Since \(\delta\) has order \(x^{-3}\), taking
logarithms gives
\[
               \log k\ge C_*x^6-O_A(\log(2+x)).
\]
The leading term comes from \eqref{eq:dyadic}, and the loss is
the logarithm of the reciprocal of the entrance fraction, with
a constant for rounding.

To see explicitly how the auxiliary costs fit, write \(P\) for
the fixed polynomial in the additional log cost above. Choose a
constant \(C_1\) such that
\[
              \log\bigl(xP(2+x+b)\bigr)\le C_1x^6 .
\]
The fixed degree of \(P\) and \eqref{eq:allowance} allow us to
choose \(C_1\) independently of \(C_*\).
\par\Needspace{7\baselineskip}
The lower bound on \(\log k\) now lets us choose \(C_*\) large
enough that \(C_1x^6\le \tfrac12\log k\) for all sufficiently
large inputs. Consequently
\[
  P(2+x+b)\,k\log(2+k)
        \le \frac{k^{3/2}\log(2+k)}{x}
        = O_A(k^2/x).
\]
The inequality exponentiates the bound on \(\log(xP(2+x+b))\).
The last step uses that the logarithm grows more slowly than
the square root. The same choice, enlarged by an absolute factor
if necessary, covers the initial thresholds, the dense construction
and the subsidiary choices in Appendix~\ref{app:Y}.

Finally,
\[
       C_*x^6\le\lfloor\log_2 K\rfloor<64C_*x^6 .
\]
The left inequality is our test. The strict right inequality is
its failure at the next power of two, since doubling the argument
multiplies its sixth power by \(64\). Hence
\(x=\Theta((\log(2+K))^{1/6})\) by taking sixth roots and
absorbing the floor. Multiply the number of nodes by the largest
local cost to bound all completed work. Their logarithms add,
and the fixed-arity calculation absorbs its polynomial overhead.
The result is \(2^{O_A(K^2/x)}\) bit operations.

\begin{proof}[Proof of Theorem~\ref{thm:graph-isomorphism}]
For sufficiently large \(K\), Lemma~\ref{short:ordinary-dependency-closure}
applied to the equality and adjacency coloring returns exactly
\(\Aut(J)\). The preceding count bounds the full computation on
this input. In the fixed finite initial range, including the
sizes for which \eqref{eq:dyadic} has no solution, apply
\cite[Proposition~7.2]{dr:HJ} to this same coloring under the
diagonal symmetric action. The permutation on vertices is read
from the diagonal pairs. The \(2^{O(K^2)}\) bound in that fixed
range is absorbed in the constant of the stated estimate.
Lemma~\ref{lem:components} now supplies the vertex bijection
and the source automorphism generators, or the negative answer, with
only polynomial additional work. All construction constants, including
\(A\), are absolute. Since the union has \(2n\) vertices,
\(K=\Theta(\log n)\). Substituting the chosen \(x\) proves the
claimed bit bound.
\end{proof}

\phantomsection
\pdfbookmark[1]{References}{references}

\clearpage
\phantomsection
\pdfbookmark[1]{Guide to the appendices}{guidebook}
\section*{Guide to the appendices}
\label{sec:appendix-map}
\markboth{Guide to the appendices}{Guide to the appendices}

For the reduction from graph isomorphism start with
Appendix~\ref{app:C}. For the linear obstruction start with
Lemma~\ref{lem:elimination} on page~\pageref{lem:elimination} and
follow Appendices~\ref{app:N} and~\ref{app:O}. For the exponent,
read Section~\ref{sec:cost-earlier} together with
Appendix~\ref{app:X}. Its recurrence~\eqref{eq:first-time}
separates the cost of one complete comparison from the cost
of using its answer later.

\medskip
\renewcommand{\arraystretch}{1.08}
\noindent\begin{tabular*}{\linewidth}{@{}l@{\hspace{1em}}l@{\extracolsep{\fill}}r@{}}
\toprule
& What the argument establishes & Page\\
\midrule
\guidegroup{Group algorithms and the outer recursion}
\guideentry{A}{Comparison with three bounds on the composition factors}
\guideentry{B}{Natural representations and small-index subgroups}
\guideentry{C}{Simultaneous tests on disjoint sets of letters}
\guideentry{D}{Reduction of a nonconstant tuple coloring}
\guideentry{E}{Progress along a fixed normal series}
\guidegroup{Comparisons under the remaining groups}
\guideentry{F}{Comparing lists under a group in \GroupClass{}}
\guideentry{G}{Linear and affine comparison over a prime field}
\guideentry{H}{Scalar tables and the cost of auxiliary alphabets}
\guideentry{I}{Extending a comparison through a kernel given by relations}
\guideentry{J}{Common maps, local constraints and translations}
\guideentry{K}{Coefficient modules, subspaces and products}
\guideentry{L}{Linear comparison on a single constituent}
\guideentry{M}{Prescribed positions at the intermediate order bound}
\guidegroup{Transferring earlier conditions to the current field}
\guideentry{N}{A common representation for the field action}
\guideentry{O}{The moving and fixed cases for translation equations}
\guideentry{P}{Compatible lifts of the field action}
\guideentry{Q}{Simultaneous choices of earlier witnesses}
\guidegroup{Why local tests suffice}
\guideentry{R}{A covering bound for arrays over a finite field}
\guideentry{S}{Relations among local equations}
\guideentry{T}{Exactness of the complexes of nested frames}
\guideentry{U}{Generators for normalizers and bounds on moments}
\guideentry{V}{Width of the equations that survive the local tests}
\guideentry{W}{Generation and extension after restricting the group}
\guidegroup{Closing the running-time bound}
\guideentry{X}{The first stage that determines an earlier affine map}
\guideentry{Y}{Initial representations and a common choice of parameters}
\guideentry{Z}{A degree-sensitive consequence (proof sketch)}
\bottomrule
\end{tabular*}\par
\renewcommand{\arraystretch}{1}

\medskip
\noindent
The letters index appendices. The numbered sections of the main
text give the algorithm and its analysis. The PDF bookmarks also
list the individual subsections within each proof.
\clearpage
\appendix

\section{Permutation groups and comparisons of bounded width}
\label{app:A}\label{cm:foundation}

\paragraph{Conventions for the appendices.}
The \emph{permutation domain} is the set on which the given
generators act. When passing to an induced action we keep the
original permutations. This allows us to lift a solution of
the induced problem to a solution in the given group.

Throughout the appendices an automorphism must satisfy all
conditions already imposed. The group acting on the original
positions may have a kernel in its action on an auxiliary set.
Whenever we return to the original positions we retain that
kernel. Comparing an object with itself gives the homogeneous
problem. In a comparison between two objects the allowed
maps may instead form a coset. We compute the group of these
automorphisms on each side and, when possible, a map between
the two objects. A projected map is \emph{attained} if a
permitted map induces it. For a tuple of projected maps one
must prove that all entries have a common preimage. Finding a
separate preimage for each entry would give a weaker statement.

We use a \emph{chart} for a chosen identification of an action
with a standard action, carrying the identification back when
giving the answer. A \emph{pin} prescribes a point image. A
\emph{role} distinguishes sets of arguments that can be carried
to one another. The positions occupied by records in the input,
or their specified translates, can be much fewer than all the
possible records. The distinction matters when we construct
actions on tuples, matrices and functions.

\paragraph{How to follow a change of representation.}
Three objects recur in the proofs below. The \emph{original
action} is the faithful action in which the answer must be
returned. A \emph{projected action} may lose a kernel.
An \emph{auxiliary action} may introduce extra positions or
copies of the original letters. Whenever we use a projected
answer, the lifts must belong to the group of the current
comparison, with all earlier conditions in force. Whenever
we use copies, we specify the data on which the copies must
agree. In particular, the separate images of a group in
several coordinates do not specify its image in their product.

In the cost estimates, distinguish the degree of the original
permutation action, the number of occupied positions in a
table, and the size of the set of all possible entries. A table
can be sparse even if the original group acts transitively.
Enumerating that last set requires a separate size bound.
Lemma~\ref{dr:occupied} gives a way of avoiding the enumeration.

The principal comparison bound of this appendix is
Lemma~\ref{cm:MR}. It is used both before and after the
reductions involving a large alternating group. Appendix~\ref{app:B}
supplies the facts about simple groups needed in that proof.

We specify the algorithms used on permutation sections.
They are deterministic; polynomial bounds include the permutation degree and,
for modules, the dimension, characteristic and field degree. Represent a
quotient by its permutation cover and a normal denominator; represent a
subgroup by its full preimage. Use constructive membership with straight-line
programs, stabilizer chains, orbits, blocks, normal closures, composition
and chief series, and products with a normalized subgroup
\cite[Theorem 3.1 and \S3.2]{cm:LM}.
Composition and chief series project to quotients after deleting
repetitions. Module decomposition uses \cite[Theorem 3.13]{cm:LM}.

For a homomorphism to a permutation quotient, generate the lifted
generator pairs on disjoint domains and adjoin the target denominator
on the second domain. Fixing that domain pointwise and projecting
computes the kernel. When lifting a transporter, lift its witness and
generators and adjoin the kernel. Align an input coset by pulling back
by its representative. Impose successive comparisons in the current
answer. If the union of successful branches is known to be a coset,
take one witness and generate by all transported branch groups and
the differences of witnesses. None of these operations is an unrestricted
intersection algorithm.

\subsection{Sylow operations}
\begin{lemma}\label{cm:SYD}
For a group \(G\) given by permutations on \(m\) letters and a prime
\(p\), we can construct generators of a Sylow \(p\)-subgroup in
deterministic polynomial time. Given two Sylow \(p\)-subgroups by
generators, we can find a conjugating element in the actual \(G\) at
the same cost. The algorithms apply also to sections represented on
their supplied permutation covers, with explicit lifts.
\end{lemma}
\begin{proof}
On a permutation domain these are Kantor's Main Theorem and
Corollary~3.5~\cite{cm:Kantor}. Take the initial \(p\)-subgroup to be
trivial for construction. The algorithms use the classification of
finite simple groups and return permutations of the input domain;
they do not require a matrix chart or enumerate \(G\). If \(p\) does
not divide the group order, use the trivial subgroup and the identity.

For a section \(G/D\) given by its permutation cover and normal
denominator, write \(\pi:G\to G/D\). For a subgroup \(P\le G/D\), a
generating list for \(\pi^{-1}(P)\) consists of generators of \(D\)
and actual lifts of generators of \(P\). If \(P\) is Sylow, any Sylow
\(S\) of \(\pi^{-1}(P)\) has order \(|G|_p\) and projects onto \(P\):
its order is \(|D|_p|P|\), while its intersection with \(D\) has order
at most \(|D|_p\). Here \(|J|_p\) denotes the largest power of \(p\)
dividing \(|J|\). Thus construction is by taking a Sylow of the cover
and projecting; for conjugacy, construct the two Sylows in the full
preimages and conjugate them in \(G\). The actual conjugator projects
to the desired one, and can be used without changing domains when
the later computation needs an actual lift. These reductions add
only ordinary generating-list and permutation operations. They have
an absolute polynomial cost in the supplied degree and explicit
data, hence no new logarithmic scale or reciprocal-accuracy factor.
\end{proof}

\subsection{The solvable affine comparison}
\label{cm:SVG}

Let \(G\) be given on a permutation domain of degree \(b\).
Suppose its specified affine action on the row space \(V\) has a
solvable linear image and is given by generator matrices and
displacements. We give the exact original coset transporting any
\(v\) to \(w\), with polynomial cost in the explicit input size.
In particular this solves \(f(g)=u\) for a derivation with
a right action. Use the affine action with displacement \(f\)
and choose \(v=0,w=u\) as the two points.

Homogenize the affine action on \(V\oplus\mathbb F\); let
\(\phi:G\to L\) be its matrix image. It is solvable
(abelian translations over the solvable linear image).
Every prime dividing \(|L|\) is at most the given permutation
degree \(b\), as \(L\) is a quotient of \(G\le\Sym(b)\).
For explicit finite-field arithmetic use
\cite[Theorem 3.2(2),(5) and \S6.2]{short:Luks-soluble};
the polynomial is in matrix dimension, field bit length and
largest non-characteristic prime dividing the order. In the
right-action convention \S6.2 solves the equation
\[
       f(A)=(v,1)A-(v,1)=(w,1)-(v,1),\qquad A\in L.
\]
Compute also the stabilizer of \((v,1)\) by Theorem 3.2(5),
even on an empty cross. To lift any attained matrix, sift
through a permutation stabilizer chain for \(G\).
At each level try actual transversals and, by Theorem 3.2(2),
keep a choice whose residual matrix belongs to the image of
the next stabilizer. This uses at most \(b^2\) membership
tests, in solvable images with the same prime bound; the
actual generator images are evaluated via their Schreier words.
Adjoin all of \(\ker\phi\) by the matrix-kernel operation
in Section~\ref{cm:EK}. The lifted witness and the lifted
stabilizer generators with that kernel are the full answers
on the original domain, without enumerating the matrix
group or its affine vector orbit.

\subsection{A nilpotent supplement with its exact kernel}
\label{cm:Frattini}
Given \(N\triangleleft G\) on the same permutation domain, start with
\(G_0=G,N_0=N\) and maintain \(G_iN=G,\ N_i=G_i\cap N\).
Test nilpotence by testing whether each actual Sylow subgroup
of \(N_i\) is normal in \(N_i\). The candidate primes are at
most the permutation degree. If some Sylow \(P\) is not normal,
set
\[
 G_{i+1}=N_{G_i}(P), \qquad N_{i+1}=N_{N_i}(P).
\]
Use Kantor's Sylow normalizer algorithm~\cite{Kantor90} inside
\(N_i\), where \(P\) is Sylow. It need not be Sylow in
\(G_i\). To compute \(G_{i+1}\), for each generator \(g\) of
\(G_i\), both \(P\) and \(gPg^{-1}\) are Sylows of \(N_i\).
Find by the constructive Sylow conjugacy algorithm an element
of \(N_i\) correcting \(g\) to normalize \(P\). Use the corrected
generators and all generators of \(N_{i+1}\) to generate \(G_{i+1}\).
They cover \(G_i/N_i\), and any other element of the normalizer
differs from a generated lift by an element of \(N_{i+1}\).
Thus the actual kernel is \(N_{i+1}\); no arbitrary subgroup
intersection is used. The order of \(N_i\) drops at least twofold.
After polynomially many steps return the current \(G_i\) and its
nilpotent kernel.

\begin{lemma}[Constructing a minimal cover in a given real preimage]
\label{short:constructive-minimal-cover}
Let \(G\) be an explicit permutation group of degree \(D\), and let
\(N\triangleleft G\) be given by generators. One can deterministically
find \(L\le G\) minimal by inclusion among subgroups with \(LN=G\).
The cost is polynomial in \(D\) and the explicit generating data.
The generators are permutations of the original domain, with actual
lifts in all specified homomorphisms. The assertion also holds when
the covering group is a section on a supplied permutation cover.
\end{lemma}

\begin{proof}
First use Section~\ref{cm:Frattini} to pass to a subgroup \(G_0\)
with \(G_0N=G\) and nilpotent kernel \(N_0=G_0\cap N\).
A subgroup minimal inside \(G_0\) is also minimal among its own
subgroups in \(G\); no return of the omitted kernel is claimed
at this step. If a specified Sylow-normalizing preimage is required,
take it \emph{before} using the lemma; every subsequent subgroup
lies in that same preimage.

We use presentations with explicit generator lifts, not membership in
a black-box matrix quotient. For a permutation cover \(J\) on \(D\)
letters fix a point-stabilizer chain \(J_i\) in base order. For each
level retain one actual left-coset transversal \(\mathcal T_i\) of
\(J_{i+1}\) in \(J_i\), including identity. There are at most \(D^2\)
transversal symbols and each is found by an actual orbit traversal.
A normal form for an element of \(J_i\) is one symbol at each level
\(i,i+1,\ldots\), obtained by sifting. For each \(t\in\mathcal T_i\)
and each signed symbol \(g\) of level at least \(i\), impose
\(gt=\operatorname{NF}(gt)\), with the appropriate identity
relations. There are \(O(D^4)\) such relations of length \(O(D)\).
They suffice: by descending induction on levels, prepend \(g\) to
a current normal form \(t u\), use this relation, then reduce the
remaining word at deeper levels. Thus every word has a normal form,
and the number of these forms is the order of the group
onto which the presented group maps. For a section \(J/K\) append
the sifted words of a generating list of the normal denominator \(K\)
as relations. This constructs an exact polynomial-length
presentation of the section on genuine generator images. Every
relation can be evaluated on actual lifts by word multiplication.

To split a given elementary extension \(1\to M\to E\to Q\to1\)
test each generator image of the constructed presentation of \(Q\).
Choose a genuine lift \(e_i\) and write its unknown correction on
the left as \(u_i e_i\), \(u_i\in M\). The quotient action on
\(M\) is given by conjugation by the \(e_i\), since \(M\) is
abelian. The value of a relator on the corrected lifts is its known
value on the \(e_i\) in \(M\) plus a linear combination of the \(u_i\)
with these action matrices. At a product one transports the
second displacement by the first base element; at an inverse one
negates and transports by the inverse base element. This gives a
linear system over the prime field of \(M\), also by evaluating
straight-line relators gate-by-gate if used. A solution satisfies
\emph{all} relations, hence gives a section of \(E\to Q\) and its
actual complement. Conversely a section gives exactly these
corrections, so inconsistency excludes every complement. This test
does not assume the extension splits.

Take an elementary series of \(N_0\), normal in \(G_0\): take its
characteristic Sylow subgroups one at a time, with the lower
exponent-prime central series of each. A next term is generated by
commutators with the Sylow and the prime powers of the current
term, using normal closure of the generator commutators and powers.
The series decreases strictly until trivial: for any nontrivial
current normal term \(U\) in a finite \(p\)-group \(P\),
\(U/\Phi(U)\ne0\) and its coinvariants under \(P\) are nonzero
(the augmentation ideal of \(\mathbb F_p[P]\) is nilpotent).
This ensures polynomially many steps. Use the retained permutation
cover and the quotient coordinates on every elementary
grade. A prime-module basis and coordinates can be found by
membership along a flag, with at most \(p\le D\) trials at each
coordinate.

Process down from \(G_0/N_0\). At one elementary grade \(M\)
work in the full preimage of the already attained subgroup
in the quotient above the grade. Refine \(M\) by a composition
series for that group's conjugation action, using the deterministic
module algorithm in Theorem~3.13 of \cite{cm:LM} as cited in
Section~\ref{cm:foundation}. During descent through this grade
all restrictions still surject onto the chosen group above it,
and \(M\) acts trivially on \(M\), so this refined flag stays
invariant with the same simple factors. At the next original
grade compute a new flag for the attained group.

For each simple elementary extension apply the exact split test.
If split, replace the current preimage by the actual complement.
If nonsplit it is already minimal over the quotient: the kernel
intersection of any subgroup surjecting onto the quotient is
invariant under the quotient (that subgroup covers it) and is
therefore either zero or the full simple kernel. Zero would give
a complement, and the full kernel gives the entire group.
At each step minimality over the original \(G/N\) follows by
composition: a proper subgroup mapping onto \(G/N\) would first
have to map onto the already minimal preceding attained quotient.
When no kernel grades remain, the result is the required subgroup
on the original domain. In a represented section perform these
operations on full preimages and return generators modulo its
denominator; actual lifts are retained by sifting.

All elementary dimensions and the number of refinements are
bounded by \(O(D\log(D+2))\); the relevant primes are at most
\(D\), and the presentations, linear systems and standard section
operations have absolute-polynomial size. If the explicit
physical degree at the invoking visit is \(2^{bk}\), the new
logarithmic charge is \(O(bk)\) apart from a polynomial in the
explicit input and no new shared level is used. This bound uses the
installed physical degree only for this auxiliary calculation,
not as a new retained exponent or a new rank floor.
\end{proof}

When \(G/N\) is a perfect displayed scalar, \(L\) is perfect and
\(L\cap N\) lies in \(\Phi(L)\): a proper subgroup whose product
with \(L\cap N\) is \(L\) would contradict minimality. If two
specific scalar images have been verified in the same preimage,
the desired nested prime-cover step is obtained by taking its
actual preimage \emph{inside the chosen field cover}, provided
the prescribed \GroupClass{} prime lift is contained in the attained
\GroupClass{} field lift. No claim follows about a prime lift chosen
earlier in a different preserving group.

\subsection{Kernels and normal-group ingredients}
\label{cm:EK}
All groups here are supplied on permutation domains or as
sections of such groups. Retain and compute full preimages whenever
a subgroup of a section is produced. Use Kantor and
Luks~\cite{KL} for constructive membership and the section
algorithms P1--P8, P9(i), P10--P12 and P14--P16. For P4 we
use the indicated normality or subnormality. The matrix-kernel
assertion P9(iii) is proved by Luks and Miyazaki~\cite[Lemma~3.16]{cm:LM}.
Apply it on the full permutation cover. Indeed,
a homomorphism from a section has the same recorded matrix images on
lifted generators, and its cover kernel already contains the
denominator. This needs no solubility of the cover.

For clarity we give the separate kernel computation for an action
of a section \(A\) by automorphisms on a section \(B\). The actions
are specified by the images of generators. Build an
\(A\)-invariant normal series of \(B\) inductively: in the next
quotient find a minimal normal subgroup and close it under the
acting generators. Distinct minimal normal subgroups commute.
The generated layer is either elementary abelian or a direct
product of isomorphic nonabelian simple factors. In the latter
case, separate the factors of the chosen minimal normal subgroup
by a composition series; its first nontrivial term is one factor.
Close the factor list under conjugation by \(B\) and by \(A\).
The resulting list contains each simple factor of this layer and
has size at most \(\log_2|B|\). Translated elementary normal
subgroups of the same prime instead generate one elementary layer.
Repeat after projecting to the quotient. Straight-line membership
words in the indicated sections evaluate the generator
automorphisms and their inverses.

On an elementary abelian layer find a prime-field basis by
successive generator adjunction and constructive membership;
extract coefficients by testing its at most \(b_B\) possible
prime-field values per coordinate, using
\(x e_i^{-j}\in\langle e_\ell:\ell\ne i\rangle\) for the
coefficient \(j\) of \(e_i\), where \(b_B\) is the
permutation cover degree of \(B\). Apply the matrix-kernel
algorithm to this action. On a nonabelian layer first
fix the factor list pointwise as a list of subgroups. For a
factor \(T\), P10 gives a faithful permutation action of degree
at most \(b_B\). Pick a nontrivial proper subgroup \(U<T\) of
index at most \(b_B\): a nontrivial proper point stabilizer suffices,
and if every nontrivial orbit is regular, use a nontrivial cyclic
proper subgroup since \(|T|\le b_B\). Close the conjugacy class of
\(U\) under the relevant acting automorphisms. Its size is at most
\([T:U]|\operatorname{Out}(T)|\le b_B^2\), by
Glasby, Praeger, Rosa and Verret~\cite[Lemma~2.3(a)]{cm:GPRV}.
The action of \(T\) on the resulting subgroups is faithful:
the normal kernel is proper since \(U\) is not normal.
An automorphism in this action that fixes every subgroup conjugates
the action of every \(t\in T\) to itself, so is identity.
Thus a kernel on this explicit list gives the true automorphism
kernel. It also gives the inner-automorphism test and an actual
conjugator. Include the tested automorphism in the list
closure, test its image by constructive membership in the embedded
conjugation image of \(T\), and evaluate a straight-line lift in
the generators of \(T\). This list construction does not enumerate
\(\operatorname{Aut}(T)\).

Ascend the series without conflating the graded kernel with
the full one. If the current subgroup acts trivially on \(M\)
and on \(L/M\), impose the equations \(x^{-1}a(x)=1\), one per
generator \(x\) of \(L\), to force identity on \(L\).
The displacement \(x^{-1}a(x)\) centralizes \(M\), since
\(a\) fixes \(M\) and \(x\) normalizes it. These maps into
\(Z(M)\) are homomorphisms since the acting subgroup fixes
\(M\) pointwise. Use P9(i) to compute their
actual kernels before continuing. This proves the kernel of the
full action, rather than just its action on the chief factors.

Centers, socles, solvable radicals and permitted-factor residuals
are among P14--P16, including the costs of recognizing the permitted
named simple factors. In the abelian part of P15(i), obtain
\(\Omega_1 Z(O_p)\) as the true kernel of \(z\mapsto z^p\) by P9(i),
then use its module-socle step. For the Fitting subgroup intersect the
kernels of the actual conjugation actions on all chief factors.
The resulting normal group has a central series induced by the
chief series. Conversely each normal \(p\)-subgroup centralizes
every chief factor: a nonabelian or different-characteristic
factor \(\overline L\) meets the image \(\overline N\) of
the normal \(p\)-subgroup trivially by chief minimality and type.
Normality gives
\([\overline N,\overline L]\le\overline N\cap\overline L=1\).
On a characteristic \(p\) elementary factor the subgroup has a
nonzero fixed space; normality makes it invariant under the full
group, hence it is the whole factor. Thus the intersection
is precisely the Fitting subgroup. Each intersection in this
argument is with a genuine normal kernel, not a general
permutation group intersection.

\subsection{Comparing multisets without listing every possible label}

A label is \emph{occupied} when it has positive multiplicity.
There is a useful tradeoff. An occupied label with a large
orbit admits only a few target images among the occupied labels,
and choosing an image sharply reduces the current group. If no
such label exists, we can afford to list the orbits of all
occupied labels and compare multiplicities directly.
\begin{lemma}[Occupied transport]\label{dr:occupied}
Suppose the supplied permutation group, or a known quotient
through which its label action factors, has logarithmic order
at most \(c k^2\).
Suppose at most \(2^{ak}\) different labels are listed in either
multiset. Traversed labels have length \(2^{O_{\rm fixed}(k)}\)
and images and equality are computable within that scale. One-label
transport is an exact original-coset operation. An explicitly
listed transported label set admits the ordinary string solver on
the same group, with full lifting from any effective image.
Then for any cutoff \(D\ge1\), where the lower bound sets the
minimum orbit threshold, one can compute the entire multiset
transporter or certify emptiness. Beyond the greater of the
one-label cost and the explicit comparison cost on at most
\(2^{(a+D)k}\) labels, the additional logarithmic cost is at most
\[
                   ack^2/D+O((a+D)k+\log k).
\]
The first term counts the branching at large orbits. The second
pays for bounded orbit traversals and the search depth.

\end{lemma}
\begin{proof}
Normalize the given coset by a witness in the given group; at a recursive
node work in its source group, using the child witness
to return target labels to source coordinates. For a listed source label
traverse its orbit under the current generators, stopping at
\(2^{Dk}+1\) distinct labels. If this threshold is reached, fix
that source label and try its image among the listed target labels
of the same multiplicity and, if available, an action-invariant type. Use actual one-label transport
for each child. A nonempty child has a group of index greater
than \(2^{Dk}\) in the parent, also in the quotient because every label
stabilizer contains its kernel. Its coset represents exactly
the imposed image. Therefore every path has fewer than \(ck/D+1\)
large-orbit branches, with at most \(2^{ak}\) children per node.
The extra logarithmic search factor is at most
\(ack^2/D+O(ak)\).

If every listed orbit is small, take their union. It is a genuine
invariant set of size at most \(2^{(a+D)k}\).
A target label outside it is a certified incompatibility.
Otherwise record the multiplicity of every label there, including
zero multiplicities, and use the explicit string solver.
This yields all and only the actual transports on that child.
Take the full preimage of a computed answer before leaving a child.
Merge nonempty child cosets by one witness difference per child
and all its homogeneous generators; if the set of isomorphisms is empty,
solve the source self-comparison for its stabilizer when needed.
No unlisted target is ever guessed as an image of an occupied label.

For an allowed quadratic coefficient \(\varepsilon\), choose
\(D=\max(1,\lceil4(a+1)(c+1)/\varepsilon\rceil)\). The log running time is at most
\[
ack^2/D+O((a+D)k+\log k)+
\max\{\log T_{\rm one},\log T_{\rm explicit}\},
\]
where the two times are upper bounds at the degree.
For instance, if the explicit call has log-degree at most
\(C(a+D+b)k\), with \(b\) the original-domain coefficient,
fix its accuracy \(\delta\) after \(D\) so that
\(\delta C^2(a+D+b)^2\le\varepsilon/4\), and charge it once. One-label operations may not recursively use this same occupied
descent unless the original finite nesting charge applies. When
\(a,c,1/\varepsilon\) are polynomial in the original parameter,
so is the coefficient of \(k\) in the inflated orbit bound.
The traversal's log size is \(O((a+D)k)\), not a list of
all implicit labels. A string call on the increased explicit
degree is charged with its actual squared-log scale.
A polynomial-degree copy or a fixed number of additional
literal coordinates does not alter the rate when the caller
satisfies its stated threshold.

\smallskip\noindent
\emph{Implementation for coset labels.}
In the right-multiplication action on subgroup cosets, different
subgroup names cannot match. An equal-name image condition is
intersection of two actual right cosets. To compute it using
ordinary \GroupClass{} string transport, use the product of the two
given cosets on two faithful copies of the common permutation
domain. Preserve the diagonal of its Cartesian square as a
binary relation. This enforces equality of the two actual
permutations, so projection of the resulting coset to either
copy is precisely the desired intersection, including its
generators. If an auxiliary \GroupClass{} factor acts trivially
on the label it is kept as the corresponding preimage kernel.
\end{proof}

\subsection{Three bounds on the complexity of a permutation action}

Different parts of one representation can have different
sources of small width. A small permutation degree may suffice
for one composition factor, whereas for another we only have
a small matrix representation or an order bound. We need a
single comparison procedure that allows these choices to be
made separately and survives restriction to a subgroup.
\begin{definition}\label{dr:width}
For $D\ge6$, $M\ge2$, $R\ge1$ impose the following promise on
each nonabelian composition factor, allowing a different option
at each factor:
\begin{enumerate}
\item it embeds in $\Sym(D)$;
\item its order is at most $M$;
\item it is a section of a finite subgroup of $\GL_r(F)$ for
$r\le R$, over some field $F$.
\end{enumerate}
Call $h=\log(D+2)+\sqrt{\log(M+2)}+R$ a mixed width bound.
Increasing a bound by an absolute factor is immaterial. Abelian
factors are unrestricted.
\end{definition}

\begin{lemma}[String comparison with mixed width]\label{cm:MR}
The promise is hereditary on sections and extensions. On $n$
positions, ordinary string transport for mixed width $h$ costs
$(n+2)^{O(h)}\operatorname{poly}(\text{input length})$. It suffices
that the active image have this bound; supplied covering actions
may be retained. Moreover the primitive order and recognition
alternative in Lemma~\ref{dr:dichotomy} holds for every primitive
section.
\end{lemma}

\begin{lemma}[Coupled row and column actions]\label{cm:rect}
Let a supplied permutation cover $A_0$ have a structural
projection $p_0$ of mixed width $h$, through which it permutes
$n$ columns, and an action $b_0$ on $m$ rows. Suppose that
\[
 b_0(\ker p_0)=\prod_{B\in\mathcal B_0}\Sym(B)
\]
for a partition of the row set. Then transport of a rectangular
color table by these coupled actions costs
$(n+m+2)^{O(h)}\operatorname{poly}(\text{input length})$,
returning the full coset in the cover. Neither column nor row
actions need be faithful.
\end{lemma}

We will also need to compare tables with ordered entries.
A column may now carry its own set of indices. The cost depends
on the following measure of the action on the indices. Fix an
absolute $\kappa\ge5$ large enough for the budget below.
Write $a_\kappa(J)$ for the maximum number of steps of the form
$L\triangleright L'$ with $L/L'\cong\Alt(\kappa)$ in any
descending subgroup chain of $J$, allowing arbitrary intervening
restrictions. This statistic counts steps for a \emph{fixed}
alternating group. The parameter \(a(P)\) of
Section~\ref{sec:outer} instead measures the largest alternating
degree. The step count is monotone on sections, by lifting chains.
A normal such step decreases it by at least one.

\begin{proposition}\label{cm:ordered}
In Lemma~\ref{cm:rect} call the columns slots. A slot $S$
may carry a set of internal indices, permuted by its stabilizer
with image $J_S$ having $a_\kappa(J_S)\le a_0$. Compare a whole table
at every cell. The action on these indices and the transformation
of table values are through $p_0$ and common to all rows at that
slot. After fixing slot and indices the remaining action on tables
there has solvable image. Assume these are actual actions with
polynomial-time image and kernel operations, taking the expanded
description as input. Suppose the complete comparison on a
bounded number of slots is available for every inherited subgroup
and active rectangle with the row-kernel property below, at cost
at most $K_0$. Then the cost of the full comparison is at most
\[
 (1+K_0)\operatorname{poly}(\text{expanded input length})
 \,2^{O(h(\log(n+m+2)+a_0))}.
\]
One slot suffices for the base case. This includes line
evaluations with affine scalar maps; the special one-slot
algorithm for those tables is provided when applying the
proposition. All letters outside the current rectangle are
retained in the cover.
\end{proposition}

\subsection{The primitive bound}

Intersection with a composition series proves heredity, using
\cite[Lemma~2.4]{cm:GNS} for the permutation option (abelian
parents may just be treated separately), and transitivity of
sections for the matrix option. The extension assertion follows
by concatenating series. All alternating sections have degree
at most
\[
              L=C\max(D,\lceil\log(M+2)\rceil,R,6)
\]
for a sufficiently large absolute integer $C$. Only the matrix
case needs proof. Choose $\ell=3$ outside characteristic three,
and $\ell=2$ otherwise. In degree $u$, $\Alt(u)$ contains
an elementary abelian $\ell$-group of rank $\lfloor u/3\rfloor$
or $\lfloor u/4\rfloor$, respectively, from disjoint triples
or double transpositions. A Sylow $\ell$-subgroup of its
preimage maps onto it by the index formula. A finite
$\ell$-subgroup of $\GL_r(F)$ in cross characteristic is
monomial over the algebraic closure. Indeed split into
irreducibles and induct on group order in a faithful irreducible
image. If nonabelian, enlarge the center by one element central
modulo it, obtaining an abelian normal subgroup with more than one
weight. Its weight spaces are transitive by irreducibility, and
the stabilizer acts irreducibly on one of them. Induct there and
transport the basis; the abelian case is immediate. The diagonal
kernel requires at most $r$ generators as a subgroup of a product
of $r$ cyclic $\ell$-groups. The permutation image has order at
most $\ell^{r/(\ell-1)}$ by the factorial valuation. This proves
$u=O(r)$. We have $\log L=O(h)$ and by
\cite[Lemma~2.2]{cm:GNS} any permutation image of degree $s$
in this class has order at most $L^{s-1}$.

For a classical simple section $T$ of natural dimension $d$ and
matrix field of size $Q$ one has, in faithful permutation degree
$b$,
\begin{equation}\label{dr:classical}
 d=O(h),\qquad \log|T|=O(d\log(b+2)).
\end{equation}
For $d$ large take $u=\lfloor d/3\rfloor$. Use $\SL_u(Q)$ on a
coordinate space in linear type, or on paired isotropic spaces
by a matrix and its contragredient (conjugate in unitary type).
The remaining space is fixed, so the projective kernel on this
copy is trivial, and the orthogonal copy lies in $\Omega$ by
perfection. Its unitriangular group and even permutation matrices
give $\log|T|=\Omega(d^2)$ and $\Alt(u)\le T$. Its last column
translations give $\mathbb F_Q^{u-1}\rtimes\SL_{u-1}(Q)$.
In the complex permutation representation some nontrivial
translation character occurs, hence all do by the transitivity
of the linear group, so $b\ge Q^{u-1}-1$. This proves the order
bound. Apply it with $b=D$ in the permutation option to get
$d=O(\log D)$; in the other two options use the order lower
bound and the matrix alternating estimate respectively.
For bounded $d$ the order bound follows also from
\ref{cm:RCR}: a bounded-dimensional chart gives polynomial
order in $b$, as does the small-order alternative. Equivalently
use the rank-one subgroup $\SL_2$ modulo central scalars on a
linear or symplectic plane, $\operatorname{SU}_2(\sqrt Q)$ on
a unitary plane, or $\SL_2(Q)$ on two paired hyperbolic planes.
Diagonal conjugation by squares on the upper unipotents gives
at least $(\sqrt Q-1)/2$ nontrivial characters in any faithful
complex permutation representation. The small orthogonal types
of dimension three or four reduce to $\operatorname{PSL}_2$
over the field or its quadratic extension, or are not simple.

\begin{lemma}\label{dr:dichotomy}
For a primitive group $P$ of degree $b$ and mixed width $h$,
either $|P|\le b^{C_0 h}$ for an absolute constant $C_0$, or
the socle is $\Alt(q)^j$ on the product of $j$ copies of the
$r$-subsets of a $q$-set, where
\[
 q_0<q\le L,\qquad 1\le r<q/2,\qquad
 q>4\log\binom qr,\qquad
 [P:\operatorname{Soc}(P)]\le 2^j L^{j-1}.
\]
Here $q_0$ is any chosen sufficiently large absolute constant,
by increasing $C_0$. In the latter case the chart, coordinates
and actions are obtained deterministically in polynomial time.
\end{lemma}
\begin{proof}
For affine type write $P=V\rtimes H$. When $H$ is primitive
linear, \cite[Theorem~3.2]{cm:GNS} gives bounded base size,
a classical quasisimple subgroup of dimension $d$ and base
size $O(d+1)$, or an alternating subgroup of degree $u$ and
base size $O(\log(u+2))$. These refer to base size of $P$.
Use \eqref{dr:classical} and $u\le L$. If $H$ permutes
summands, take a system with smallest summands. On one summand
the induced stabilizer is irreducible and primitive linear:
a proper invariant subspace translates to a proper invariant
sum, and a finer decomposition translates to a refinement.
Its affine group still satisfies the promise. Multiply the local
bounds and the permutation order $\le L^{j-1}$ on the
$j\le\log b$ summands.

Otherwise choose a minimal normal $S^j$ of $P$. For a regular
one $b=|S|^j$ and its centralizer has order at most $b$.
The induced automorphisms have order at most
$|\Aut(S)|^j L^{j-1}=b^{O(h)}$, since
$|\operatorname{Out}(S)|=O(\log |S|)$
\cite[Lemma~3.5]{cm:GNS}. For a nonregular one the centralizer
is trivial. If the point stabilizer inside $S^j$ projects
onto every factor, the diagonal-strip description in
Section~\ref{dr:triple} gives $b\ge |S|^{j/2}$ and the same
bound. Otherwise the action of $S^j$ is a product of coset
actions of $S$, as in that lemma. The induced coordinate
stabilizer on one coordinate is almost simple and primitive:
it lies in $\Aut(S)$, since the coordinate point stabilizer
is self-normalizing in $S$ (otherwise its normalizer product
gives an intermediate block system, or the stabilizer is trivial
and $S^j$ regular). A nontrivial block system for this coordinate
group would translate to a product block system. Write $v$ for
the coordinate degree, so $b=v^j$.

By \cite[Theorem~3.6]{cm:GNS}, the coordinate order is at most
$v^9$, or its socle is classical in the specified subspace
actions, alternating on equipartitions, or alternating on subsets.
The classical case uses \eqref{dr:classical}. In the nontrivial
equipartition action on $q$ labels one has $v\ge2^{\Omega(q)}$:
for example independently permute the assignments of the
letters across the blocks in each row of a rectangular listing
of the blocks, keeping the first row fixed. For $c$ blocks
of size $e\ge2$ this gives $(c!)^{e-1}$ partitions. Thus
$q!\le v^{O(\log L)}$. The same holds in the subset case
if $q\le4\log v$ or $q$ is bounded. Multiply the coordinate
bounds and the order $\le L^{j-1}$ of the actual axis image.
In the remaining case the coordinate index above the alternating
socle is at most two, giving the stated index.

Compute the socle and its factors, and each coordinate set via
orbits of all other factors. The natural action on $q$ letters
is obtained from \ref{cm:RCR} for each simple factor in that
coordinate action. Its small-order alternative can be absorbed
in the first bound by choosing $C_0$ large. The stabilizer of
a coordinate point on the $q$ letters has a unique smaller
orbit of size $r$, providing the subset chart (for $q>6$ the
only automorphisms are from $\Sym(q)$). Check all bijections
and the generator actions, and retain lifts. This
recognition uses neither enumeration of an entire large
socle nor an enlarged coordinate group.
\end{proof}

\subsection{One budget for visible simple quotients}
For a permutation group \(J\) and a letter \(z\), in any descending
subgroup chain mark a step \(U\triangleright V\) with nonabelian simple
quotient \(S\) if \(V\) is transitive on \(Uz\) and \(V\) contains
the pointwise kernel of \(U\) there. Let \(\sigma_\omega(J,z)\)
be the maximum sum of \(\omega(S)\) for such marks. Use either
\(\omega_1(\operatorname{Alt}(d))=d\) for \(d\ge\kappa\) and zero
otherwise, or \(\omega_2(S)=\log_2|S|\). Write
\(\sigma=\sigma_{\omega_1}\), the visible-quotient budget of
\cite[Definition~A.2]{dr:HJ}.

\begin{lemma}\label{dr:budget}
Both budgets depend only on the faithful image on \(Jz\), do
not increase under restriction, and drop by at least the weight of
a marked step. With \(b=|Jz|\), they are respectively
\(O(\log b)\) and \(O((\log b)^2)\), with absolute constants.
\end{lemma}
\begin{proof}
A mark survives taking the faithful image: the original
pointwise kernel fixes every later orbit pointwise. Conversely
lift a chain by full preimages. Prefixing a chain proves
monotonicity and decrease. For \(\ell=3,5\) the first budget is
at most \(10v_\ell(|J|)\), and at most \(5v_3(|J|)\) at \(3\):
each weighted step spends the indicated factorial valuation.
The second is at most \(\log|J|\), by telescoping indices.

We give the common localization. In one mark put
\(\Delta=Uz\), \(\phi:U\to U/V\). If \(K\triangleleft U\)
surjects under \(\phi\), the pointwise kernel of \(K\) on each of
its orbits in \(\Delta\) is killed by \(\phi\). Otherwise all
those conjugate kernels surject, and so does their intersection
by iterated commutators and perfection, contradicting visibility.

For a preserved block system let \(K\) be the kernel on
the blocks meeting \(\Delta\), and let \(B\) be the block of
\(z\). If \(\phi(K)=1\), charge the mark on the blocks, where
it is visible and the image of \(V\) is transitive on the
current block orbit. Otherwise charge on the slice
\(\Delta\cap B=U_Bz\) in the chain of block stabilizers.
The commutator of its pointwise kernel in \(U_B\) with \(K\)
lies in \(K\) and fixes the slice, hence fixes \(Kz\) and
is killed by \(\phi\). Centerlessness kills the pointwise
kernel as well. Also \(V_B\) is transitive on the slice. Thus
the two budgets add across blocks and inside a block.

For a product action on \(s\) axes let \(K\) be the kernel on
these axes. Since \(U=VU_z\), \(\phi(U_z)=S\). If \(\phi(K_z)=1\),
charge the quotient to the axis image in the chain of point
stabilizers. Otherwise \(\phi(K_z)=S\). The kernels on all the
coordinate projections of \(Kz\) intersect in the kernel on
\(Kz\), so one coordinate kernel is killed; call the coordinate
\(i\). The commutator of the pointwise kernel in \(U_i\) on
\(U_i z_i\) with \(K\) lies in \(K\) and fixes \(Kz_i\), so
centerlessness kills that pointwise kernel too. Here \(U_i\)
fixes the axis \(i\); \(V\cap U_i\) is
transitive on \(U_i z_i\) because \(K_z\) fixes \(z_i\) and
surjects. Charge within that coordinate. The two bounds are
thus sums of the respective coordinate budgets plus, respectively,
at most \(5v_3(s!)\le3(s-1)\) and \(\log(s!)\).

Induct on the faithful transitive degree, then on the group
order. Use bounds \(C\log b-4\) and \(C(\log b)^2\) for
\(b\ge2\) and zero for \(b=1\). The block charge preserves both
by \(b=|B|\cdot|\text{blocks}|\). A primitive affine group of
degree \(p^r=b\) lies in \(\operatorname{AGL}_r(p)\), with log
order \(O((\log b)^2)\). Choose \(\ell=3\) or \(5\) different
from \(p\); only multiples of \(d=\operatorname{ord}_\ell(p)\le4\)
contribute to \(\sum_{j\le r}v_\ell(p^j-1)\), with value
\(v_\ell(p^d-1)+v_\ell(j/d)\) by the binomial formula.
The total is \(O(r\log p)\).

Otherwise a primitive minimal normal \(T^s\) is transitive.
Its centralizer is semiregular and
\(|\operatorname{Aut}(T)|\le |T|^2\)
\cite[Lemma~2.3(a)]{cm:GPRV}. If \(b\ge|T|^{s/2}\), bound the
order and the \(3\)-valuation by the centralizer and
\(\operatorname{Aut}(T)\wr\operatorname{Sym}(s)\). These give
the two required bounds; in particular this covers the regular
case and the case where the point stabilizer has all factor
projections full, when it is a product of diagonal strips of
length at least two. Otherwise the product of its proper
projections is invariant under the full point stabilizer and
must equal the normal group's point stabilizer by primitivity.
This is a product action on the factor coset sets. If \(s\ge2\)
and their common size is \(a\ge2\), then \(b=a^s\), each
coordinate orbit has size at most \(a\), and the product charges
fit the two inductive bounds. Indeed the deductions of \(4\)
absorb \(3(s-1)\), and \(\log(s!)\le s(s-1)\).
For \(s=1\) the remaining group is almost simple: the
nonregular normal simple has trivial centralizer. Its transitive
normal subgroups contain the simple socle, and its outer group
is solvable, so no first step at this group is marked. Apply
induction at the first strict restriction, using smaller order
if the orbit has not shrunk. This proves both bounds.
\end{proof}

\subsection{One recursion for the three bounds}

\begin{proof}[Proof of Lemmas~\ref{cm:MR}, \ref{cm:rect}
and Proposition~\ref{cm:ordered}]
We give the common algorithm; the base-case dependencies will be
in the order of the statements. Work on an invariant rectangle
$C\times R'$ of slots and rows with a subgroup $A$ in the actual
cover. For ordinary strings take a single fixed row and no internal
action. Denote the corresponding restrictions by $p,b$; $p$ is
the active slot permutation alone. Carry the target twist in
the original cover, on all coordinates.

\paragraph{Row kernels and leaves.}
Throughout the recursion
\begin{equation}\label{dr:rowkernel}
 b_0(A\cap\ker p_0)=\prod_{B\in\mathcal B}\Sym(B)
\end{equation}
on the \emph{original} row set. These parts are permuted by $A$
and $R'$ is a union of parts. All slot-only restrictions are
preimages and retain this kernel. Whenever one imposes a source
table on an invariant rectangle, the kernel acts on that table
by row permutations alone; the new parts are obtained by refining
the old ones by the row profiles there, including a separate
mark for absence. Thus equality, not just containment, holds
in \eqref{dr:rowkernel}, including after several conditional
restrictions. Inactive actions need not be trivial.

Empty rectangles require no comparison. For one slot ordinary
strings compare directly. For fixed-color tables take each
active row's type to be its value in that slot. Compare the
histograms of types within the parts, with a separate inactive
mark. The part permutation factors through $p_0(A)$, so ordinary
mixed-width string transport applies to the list of parts
colored by their histograms. For an aligned witness and for
each homogeneous generator correct its row map inside the parts
to send the actual profiles, using \eqref{dr:rowkernel}. Include
the kernel of $p_0$ in the current group preserving the profiles:
lift within-profile symmetric generators and include the kernel
of the row action there. This computes the entire transporter,
not only its projection on parts. For general ordered payloads
use the stipulated leaf comparison on the subgroup.

\paragraph{The inherited hierarchy.}
Store a nested chain of invariant partitions of $C$, from one
part to singletons. On a transitive slot domain let $b_i$ be
the common ratio at an interval (number of subparts inside a
part), and store $c_i$ bounding alternating caps in the action
of the part stabilizer on its subparts. Initially on each orbit
use the single interval capped by $\min(L,|C|)$ with $C$ that
orbit. Under restriction keep the old bounds until passing to
a transitive suborbit; then intersect the partitions with it,
discard trivial intervals and clamp each cap by its new ratio.
The ratios cannot increase; caps remain valid by the section
rule. A refinement into invariant intermediate partitions
multiplies ratios back to the old ratio and uses at most the
old cap, since the new actions are sections. If intransitive,
process the slot orbits with all rows in succession, imposing
each exact answer; earlier restrictions can further split later
orbits. Preserve the inherited partitions and bounds under all
these operations.

In a transitive state refine the first interval as necessary
to obtain a primitive top action. This is just a maximal proper
block system on the first set of parts, or that set itself.
Let its degree be $s$. In the small case of
Lemma~\ref{dr:dichotomy} enumerate the quotient and
continue in its kernel under each twist. If there is a large
product with $j\ge2$, enumerate the cosets over its socle,
inserting the $j$ coordinate intervals after this restriction
with caps at most the old cap and $q$. In the single-factor
case normalize to the alternating subgroup with at most two
cosets. If intransitive process orbits, otherwise run the
following comparison immediately. The normalized group still
has a slot projection transitive on $C$, with an epimorphism
$\pi:A\to\Alt(\Gamma)$, $|\Gamma|=q$, and an actual equivariant
map $C\to\binom{\Gamma}{r}$.

\paragraph{Local comparisons.}
For each $\kappa$-set $T\subset\Gamma$ work inside its preimage
$P_T$ preserving $T$ and acting evenly on it. Let $\phi$ be
restriction to $T$. For each input maintain a transcript of
increments, recording their entire masks and tables, with exact
stabilizer $A_i\le P_T$ after $i$ increments. Initially
$A_0$ here means $P_T$; the structural projection and original
cover are unchanged. If $\phi(A_i)<\Alt(T)$ stop with a nonfull
test. Otherwise put $N_i=\ker(\phi|_{A_i})$.

The checked set is a union of products $\Delta\times\Lambda$
of a current slot orbit and a current row orbit: this is true
initially and is preserved by refinement. For each unchecked
product consider
\begin{enumerate}
\item $E^+(\Delta)$, fixing the slots and all internal indices
in $\Delta$ pointwise, with all remaining table transformations
there the identity;
\item the kernel on $\Lambda$.
\end{enumerate}
They are normal in $A_i$, and a product is eligible if at least
one kernel has trivial image under $\phi$. If none is eligible,
intersect both kernels over all unchecked products (use $A_i$
for an empty intersection). They all surject, and so does
their intersection by commutators. This is an actual certificate
subgroup in the full source stabilizer, since it fixes all
unchecked cells including their data. Stop with a full test.

Otherwise the next increment is the union of all eligible
products, with the given entries. To compute its stabilizer
enumerate the $\kappa!/2$ cosets of $N_i$ in $A_i$ and impose
the products successively, by recursive comparisons under the
current subgroup of $N_i$, lifting and twisting the whole table.
Each product is invariant under $A_i$. Merge after imposing the
whole increment; this yields exactly $A_{i+1}$. As the increment
stores no ordering of its products the transcript is equivariant.

On the two copies and for all ordered $T$, compare the nonfull
transcripts by the existence of a map in $A$ carrying the
ordered labels and the entire transcript. Begin with that
ordered-label coset. A matched prefix has source group
$A_i\cap\ker\phi$: indeed its elements fix all ordered labels
and hence lie in $P_T$. Every prefix witness conjugates the
made-even groups, their successive stabilizers and kernels.
Consequently the next eligible union is transported automatically,
and one imposes its disjoint products after the witness twist
as above. Halt statuses must agree. This computes genuine
equivalence classes, by composition and inversion; if all
orderings of a nonfull $T$ were equivalent, every even
permutation would occur in its final stabilizer, impossible.
Use these classes on nonfull ordered tuples and a common
distinguished color on full ones.

\paragraph{One fixed-arity comparison.}
For each input let $F$ be generated by the full
certificates, $\bar F=\pi(F)$. Compare on $\Gamma$ under
$\Alt(\Gamma)$ the following two relations:
\begin{itemize}
\item the ordered $\kappa$-tuple coloring just obtained;
\item on two ordered six-tuples, equality of their
$\bar F$-orbits.
\end{itemize}
All true maps transport both by equivariance, without naming
orbitals. Compute the \emph{exact} answer to this comparison
using \cite[Proposition~7.2]{dr:HJ} on their disjoint union, of
size $O(q^{\kappa}+q^{12})$. The log of the nonpolynomial part
of this cost is $O(\log^2 q)=O(h\log(n+2))$ since
$q\le\min(L,n)$. Take its full preimage and twist. Write $D_0$
for the resulting source group on $\Gamma$. It contains $\bar F$.

We next show how to use these two relations.
If $D_0$ has any alternating section of degree $u>3q/4$, it
contains a pure $\Alt(\Phi)$ on a subset of size at least $u$.
Indeed allocate the simple section to an orbit as in the
commutator argument of Section~\ref{dr:triple}, using the
section numerator. Equivalently one can filter by the successive
kernels of the $D_0$-orbits. The induced group on that orbit is
primitive: a proper system would put the section in a block
or in the block permutation group of degree at most $q/2$.
For this primitive action use Lemma~\ref{dr:dichotomy} with
permutation parameter $q$, so width $O(\log q)$.
The small alternative cannot contain this section by order.
In the product alternative the outer coordinate permutation
degree is at most $\log q$; a Johnson coordinate must have at
least $u$ labels, which forces just one coordinate on singletons.
Thus the orbit action contains its full alternating group. Its
pure copy lies in $D_0$, since the kernel on the other letters
has normal image there and the action on the other letters is
too small to account for that alternating group.

Every $\kappa$-set in $\Phi$ is full: otherwise even reorderings
(with parity adjusted on spare letters) contradict the transcript
test. Hence all of $\Phi$ lies in a single $\bar F$-orbit
$\Delta$, since the corresponding certificates map onto the
alternating groups on these sets. The $\bar F$-translates of
$\Phi$ cover $\Delta$ and overlap in more than two points, so
$D_0$ contains pure $\Alt(\Delta)$. Here one uses that the
alternating groups on two sets meeting in two points generate
the alternating group on their union, by the three-cycles
through that pair. The kernel in $D_0$ of its action on the
parts of the six-tuple orbit partition contains $\bar F$.
Its projection on $\Delta$ within the set stabilizer is normal
in a group containing $\Alt(\Delta)$, and nontrivial because
$\bar F$ is transitive there. It therefore contains
$\Alt(\Delta)$. Thus $\bar F^\Delta$ is six-transitive, and
\cite{cm:PraegerSaxl} implies $\bar F^\Delta\ge\Alt(\Delta)$.

There is no need to find the hypothesized section. Check directly
for a $\bar F$-orbit $\Delta$ of size $>3q/4$ with this last
property. If absent, continue under the preimage of $D_0$ with
the selected interval cap lowered to $\lfloor3q/4\rfloor$;
the argument proves its validity. Otherwise every member of
$D_0$ preserves $\Delta$, the unique large orbit, by the orbit
partition. Split according to parity on $\Delta$ (at most two
cosets) and normalize in each to a fixed restriction there.
This loses no solution up to restoration of the corresponding
source subgroup of $F$, which realizes all even restrictions.
The new kernel fixing $\Delta$ pointwise has all slot orbits
of size at most $|C|/2$: the Johnson subsets have equal-size
fibers, and a prescribed intersection with $\Delta$ is either
empty (fraction at most $(q-|\Delta|)/q$) or contains a
prescribed letter (fraction at most $r/q$). Process those orbit
chains and restore the full certificates, merging in the
cover. This proves exactness of the giant comparison.

\paragraph{Even correction and exact negative returns.}
After a nonempty fixed-arity comparison carry its whole
lift as the target twist. The large orbit \(\Delta\) is then
common to the two label descriptions, since equality of the
diagonal six-tuples reads the orbit partition on letters.
For a nonempty allowed parity part choose one actual
reference map \(w_\epsilon\) in that part. Let \(F_+\) be
the subgroup of the recorded \emph{source} full certificates
whose restriction to \(\Delta\) is even. This restriction
covers all of \(\operatorname{Alt}(\Delta)\), regardless of
its possible accompanying actions outside \(\Delta\) or
inside a row/index fiber. If \(g\) is a whole solution in
the parity part, lift
\[
     \bigl(\pi(g)|_\Delta\bigr)^{-1}
                      \bigl(\pi(w_\epsilon)|_\Delta\bigr)
\]
in \(F_+\). Right-composing by this \emph{one whole} source
automorphism normalizes the restriction to \(w_\epsilon\), while
preserving the entire comparison, including all active cells.
Conversely composing a normalized whole solution with any
such automorphism stays a solution in the same parity part. Hence
the full solution set in that part is its normalized exact
solution set times \(F_+\). No independently corrected
slot, row, or inactive action is used. An empty normalized
part contributes no map; neither an empty part nor an
empty ideal cross is an answer to a homogeneous comparison.

Compute the full source and target homogeneous returns by
their own versions of this tree at most once at the entry,
if not already recovered using a successful whole map between the objects. A failed child cross stops that branch, and does not
spawn two new homogeneous recursive trees. The local
single-side certificate computations for the ideal tables
are, of course, still present and already among the
\(q^{O(1)}\) disjoint families. A nonempty branch provides its
exact automorphism generators; to merge whole branch cosets use one
whole representative, differences with all other successful
representatives, and the successful branch automorphism groups, all
in the original cover. Thus the two required homogeneous
answers add only constant root multiplicity to the tree
bound, even when the full cross is negative.

\paragraph{Bounding the tree.}
Put $u(J,z)=\log(|Jz|+2)+\sigma(J,z)$, and take the maximum
over active cells $(S,x)$ of
\[
     u(p(A),S)+u(b(A),x)+a_\kappa(J_S(A))
\]
as $\psi$, using the current actual stabilizer image on the
internal indices. It never increases under inherited
restrictions. Each recursive product in a local comparison
loses an absolute positive amount at \emph{every} cell. For
a slot or row orbit with pointwise kernel in $N_i$, its
faithful image has quotient $\Alt(\kappa)$ over the image
of $N_i$. If the latter is transitive, use the marked step;
otherwise its orbits are equal in size and at least $\kappa$
in number by simplicity and order. Thus either the budget
or the log term drops.

For the remaining possibility let \(D'\) be the pointwise
kernel on the whole slot orbit \(\Delta\), and let \(E'\) also
fix every internal index at these slots. Both are normal in
\(A_i\). The image of \(E'/E^+(\Delta)\) embeds in the product
of the permitted solvable fixed-index table actions on these
actual slots: the transformations are common to all rows
and are not independently chosen at cells. Hence trivial
\(\phi(E^+(\Delta))\) implies trivial \(\phi(E')\), since the
only other possible normal image is the perfect
\(\operatorname{Alt}(\kappa)\). Suppose \(\phi(D')\) is full.
For \(S\in\Delta\), put \(L_S\) equal to the kernel in \(D'\)
on all internal indices at \(S\). These kernels are normal
in \(D'\), are \(A_i\)-conjugate, and intersect in \(E'\).
If one of them filled the quotient, their iterated commutator
would fill it in \(E'\), a contradiction. For the kernel
\(Q_S\) on those indices in \((A_i)_S\) we have
\([Q_S,D']\le L_S\): \(D'\) is normal in \(A_i\) and both
groups preserve the full index set of \(S\). As \(\phi(D')\)
is full and centerless, \(\phi(Q_S)=1\). Consequently the
image of \((A_i)_S\) on its actual internal indices has
quotient \(\operatorname{Alt}(\kappa)\) over the image of
\((N_i)_S\). This is a genuine normal step in
\(J_S(A_i)\), dropping \(a_\kappa(J_S)\), for every \(S\in\Delta\).
Later restrictions may only decrease that bound.

All restrictions fixing ordered test labels factor through
the structural projection \(p_0\). At a matched transcript
prefix the source group is precisely \(A_i\cap\ker\phi\),
not a subgroup inferred from separate slot and row matches.
Because the source kernel \(A_i\cap\ker p_0\) acts on its
rows alone, imposing one product refines its row
parts by the whole row profiles on the product (including
absence). The refined product of symmetric groups is still
its exact image: within-part permutations preserving those
profiles lift, with the same allowed actions on inactive
letters. This applies also when an earlier product splits
a later one into smaller orbits.

With the stored interval bounds put
\[
 u_0=\sum_{b_i>1}(2\lfloor\log b_i\rfloor-1),\qquad
 v_0=\sum_i\log b_i\log\max(2,c_i),\qquad
 \Psi=A_*\big(h(\psi+u_0)+v_0\big)
\]
for a sufficiently large absolute $A_*$. Initially
$u_0\le2\log(n+2)$ and $v_0\le\log(n+2)\log L$.
Both are nonincreasing; splitting an interval into $j$
nontrivial ones lowers $u_0$ by at least $j-1$. A cap change
from at least $q$ to $\lfloor3q/4\rfloor$ on its Johnson
interval lowers $v_0$ by at least $\log q\log(4/3)$.
These estimates apply before any further restriction.
For a conditional subrectangle after selecting a slot subset
which is already an orbit of the group of maps allowed so far, first restrict the
hierarchy to that orbit at that group and retain those bounds
until the next transitive suborbit. This uses only nested
partitions on actual slot sets.

Use weight $(s_0+2)^3 2^\Psi$, $s_0=|C|\,|R'|$.
Orbit chains, including conditional refinements, call disjoint
cell sets; for at least two nonempty children the sum of the
cubic prefactors is at most $(s_0+1)^3+27<(s_0+2)^3$.
A single proper subset also leaves slack at least one.
At an enumerated primitive quotient of degree $s$ there
are at most $s^{C_0h}$ children, and $\psi$ drops by at
least $(\log s)/3$ since every slot orbit shrinks by a factor
at least $s$ in a transitive slot domain. Here
$(l+2)/(l/s+2)\ge s^{1/3}$ for $l\ge s\ge2$.
At a product refinement the index is at most
$2^jL^{j-1}$, paid by the loss of $j-1$ in $u_0$.
At a single-factor normalization either the normalized
group is intransitive on slots, with equal orbits at most
half as large, or there are at most two immediate giant steps.

In a giant step there are at most $q^{O(1)}$ disjoint
families of local children. For one test and fixed coset
label in $\Alt(T)$ all its increments are disjoint; each
ordered comparison is likewise one disjoint family, regardless
of the number of rounds. Each child lost at least a constant
in $\psi$. The large-orbit split has the same loss; the other
continuation loses $\Omega(\log q)$ in $v_0$. Thus, since
$\log q=O(h)$, $A_*$ can make the total child weight at
most one eighth of the parent weight at a giant step, and
at most one half at enumeration, product, or intransitive
normalization. On paths the exponent strictly drops by a fixed
amount except for disjoint restrictions decreasing the domain
and the immediate passage to a giant step. This proves
termination.

Use a common overhead $K$ bounded by
$(1+K_0)(n+m+2)^{O(h)}$ times a polynomial in the expanded
input. It pays for the leaves, all additive structural work,
and the fixed-arity comparisons. At a node enumerating $I$ cosets
the polynomial factor in $1+I$ in the local work is absorbed
by $2^\Psi$ by enlarging $A_*$: $\psi\ge\log(s+2)$ at
primitive enumeration, and $u_0\ge j-1$ at product enumeration.
Take the local bound to be $K/8$ without enumeration and
$K2^\Psi/8$ with enumeration, increasing $K$ by a fixed
factor if needed. Induct on the finite tree with $K$ times
the weight and one quarter of this at an immediate giant step.
The preceding inequalities pay each case, including the unit
slack in an intransitive chain. Apply this separately to the
initial orbits. At the root
$\psi=O(\log(n+m+2)+a_0)$, yielding the stated costs. The
ordinary case has $a_0=0$ and no special leaf cost; its
histogram application in the next case is thus noncircular.
The same is true when a leaf of the last case invokes the
ordinary rectangular case.

One may supply integer bounds on $h$ and $L$, since the
bounds enter only the cost. The charts and projections used
for coverage are computed as above. The width and potential themselves
need never be evaluated on the input.
In particular at a giant step require $q\ge\max(\kappa+2,12)$,
check the actual equivariant Johnson map, the images on $T$ of
the certificate subgroups and their action on the full tables.
When normalizing on $\Delta$ check $D_0$-invariance and the
actual alternating image. Check the inherited row-kernel property
by inclusion and order before using it. The lowered cap is used
only for cost, never to discard maps.
\end{proof}

\begin{lemma}[A low quotient above arbitrary block terminals]
\label{dr:boundary}
Let a supplied permutation action on $n$ physical positions
preserve a given block partition. Suppose only its induced
block group has mixed width $h$. On each physical block assume
a string transporter in time $F(n)$ times a polynomial in the
input, for every subgroup of the supplied block stabilizer.
Then full string transport costs
\[
         F(n)(n+2)^{O(h)}\operatorname{poly}(\text{input length}).
\]
No independence between the blocks is required.
\end{lemma}
\begin{proof}
Use the ordinary case above, with physical positions as slots
and the given partition in place of the singleton bottom of the
hierarchy. On a transitive orbit contained in one block, stop:
the current source group stabilizes that block. Having twisted
the target, pad unused block positions by a common blank,
call the hereditary terminal and restore the whole restriction
kernel. At every other transitive stage the bottom partition
restricted to the orbit is nontrivial, and every interval used
for a primitive choice is a coarsening or refinement above that
partition. Thus the action at the interval is a section of the
block image, including after restriction and clamping. All local
comparisons, kernels and visible-step charges $\sigma$ still
refer to original positions. The map to the Johnson
set in a giant step is constant on the bottom parts, so the
orbit shrink and cap update apply unchanged. Ratios multiply
to at most the physical degree; no credit is needed below the
boundary. This is exactly the same tree bound, with the stated
terminal time in its common overhead.
\end{proof}

\subsection{Comparing occupied cosets modulo a common normal subgroup}
\begin{lemma}[Implicit transport in a low group]\label{cm:implicit}
Let \(H\) be supplied on \(b\) faithful points, and \(N\triangleleft
H\) have quotient of mixed width \(h\). A list contains at most
\(m\) occupied weighted right cosets \(L_i x\), colored by \(i\),
with \(N\le L_i\le H\). Under any set of allowed maps, full comparison
costs \((b+m+2)^{O(h)}\operatorname{poly}(\mathrm{input})\).
The same holds for any complete system of local map cosets
with \(N\) in the object kernels. \end{lemma}
\begin{proof}
For the latter, choose a base
object in each connected class, and encode an occurrence by a
right coset of the base automorphism group using its actual reference
map. Mark the physical position as part of the map test
whenever the index itself must be transported. This parametrizes
every map by its source and target coset, since two reference
maps differ by exactly an automorphism at the base. Both homogeneous
sides and maps between the objects are used.

\paragraph{Testing all positions simultaneously.}
\label{short:one-position-gate}
The same test applies to groups of low width and to medium
groups. It uses ordinary string comparisons in the appropriate
class and comparisons on the diagonal of two faithful copies. For an
invisible normal denominator \(N\) take a supplement \(D\)
by Section~\ref{cm:Frattini}. It belongs to the class by
nilpotent extension; an allowed subgroup \(J\) uses
\(D\cap JN\), with lifts modulo \(N\) and final preimages in
\(J\). Move a supplied offset by its actual witness.

Align connected-class colors and transport the target
charts by that actual witness. Keep references in \(D\) even
when the remaining tag motion is class-preserving. On one
faithful copy per tag use the true tag action and independent
reference automorphisms \(U\) at the tags of each class. Restoring the
two side charts gives exactly \(t_y^{-1}Ut_z\) at a tag move
\(y\to z\). This group belongs to the class by extension.
Intersect its chart coset with the actual diagonal action and
restore the preimage. Even trivial automorphisms retain their tagged
domain. Its size is polynomial in the degree of the retained action and uses no
implicit-list call. Here use Lemma~\ref{cm:MR}; the medium
use below uses Lemma~\ref{rate:mediumordinary}.

We first reduce to an acting group of width \(h\). By
Section~\ref{cm:Frattini} find a supplement \(H'\) of \(N\) with
nilpotent \(H'\cap N\). Work with \(H'\cap L_i\) and
representatives lifted into \(H'\) modulo \(N\). A restricted
acting group \(J\) is represented by \(H'\cap JN\); find these
generators by lifting \(L_i\) or \(J\) through \(H'N\) and
adjoining \(H'\cap N\). At the end lift to the actual \(J\)
and adjoin \(J\cap N\), after normalizing a candidate coset by
its witness. These are normalized product and kernel
computations, not general subgroup intersections. The actual
\(H'\) has width \(h\); rename it \(H\). Intersection of any
pair of its cosets is the faithful diagonal test.

\paragraph{A fixed refinement for one subgroup.}
Process the colors successively. For its subgroup \(L\), refine
\(H\) to \(L\) by a static chain. At \(C>L\) choose consecutive
\(D>E\) in a \(C\)-chief series with \(LD=C\), \(LE<C\). Put
\(S=D/E\) and \(K=(L\cap D)E/E<S\). Choose an \(L\)-invariant
\(K\le P<S\) as below; the next subgroup is \(L\) times the
preimage of \(P\) in \(D\). The children over a \(C\)-prefix are
then \(P\backslash S\); for \(c=lu\), \(l\in L,u\in D\), the
transition sends \(Px\) to \(Px^l\bar u\), with \(x^l=l^{-1}xl\).
For a prefix move \(Ca\to Ca'\) apply it to \(ag(a')^{-1}\).
Changing the decomposition changes the resulting representative
by a left factor in \(K\), so the transitions are exact and
compose. Compute the coarsened lists and multiplicities directly.
Every refinement strictly decreases \(C\) and keeps \(L\);
choose and test the chain once independently of the sets of allowed maps.

If \(S\) is elementary abelian, \(K=0\) by chief minimality:
the subgroup is \(L\)-invariant and \(D\) centralizes \(S\).
Take \(P=0\). At each aligned tag use the ordinary chief-section
affine comparison (Lemma~\ref{as:ACS}) on the transition
and occupied list. Its linear part comes from \(C\) on its
genuine chief section of the original domain. Compute the
complete local table and impose with the same simultaneous
test. This finishes the level, since there is one symbol per
child.

For nonabelian \(S=\prod T_j\), use the simple factors found by
conjugating a first simple normal term. The full projections of
\(K\) form diagonal strips: adding a full coordinate to a
subdirect product either adds an independent simple factor or
links by a simple-group isomorphism to one earlier strip, by
the kernel of the old projection. Recover the links by pair
projections and actual lifts. The remaining projections
\(U_j<T_j\) have no composition factors isomorphic to \(T_j\)
by order and successive coordinate kernels, so their product
has no nontrivial common quotient with the full strips.
Use the strips unchanged in \(P\); on the proper coordinates
use \(U_j\), except that on large natural alternating charts
take the subgroup \(U_j^+\le T_j=\operatorname{Alt}(q)\) preserving
each \(U_j\)-orbit on ordered eight-tuples. It is proper since a
proper subgroup cannot be eight-transitive there (Praeger--Saxl,
\cite{cm:PraegerSaxl}). Compute it by the explicit low solver
on the tuple colors under this same actual alternating action. These choices are transported across each
chief type, so the product \(P\) is \(L\)-invariant and proper
also when only the strips occur.

Represent \(Px\) by its proper-coordinate cosets and its pair
symbols \(\varphi_{ij}(x_i)^{-1}x_j\) for ordered pairs in
each strip. This is injective because equality of these symbols
means difference on the left by precisely \(P\). Tags are
prefix-coordinate or prefix-pair. The transition makes
each a transported symbol. In the alternating case represent a
proper-coordinate coset by the graph
\(v\mapsto\operatorname{Orb}_{U_j}(v x_j^{-1})\) on ordered
eight-tuples, and the pair symbol by the graph of the letter
bijection \(x_i^{-1}\delta_{ij}x_j\), where \(\delta\) realizes
the strip link. These graphs are injective representations
(definition of \(U_j^+\) in the first case). Recover the natural
chart and its transported permutations using the original
section chart bound and the fixed letters of point stabilizers.
Concretely if \(x'_{j'}=\sigma_j^{-1}x_j\tau_j\), the tuple
positions move by \(\tau_j\) and the orbit names by
\(\sigma_j\), while the pair graph moves by \(\tau_i,\tau_j\).
The equality
\(\delta_{i'j'}=\sigma_i^{-1}\delta_{ij}\sigma_j\)
is the true transport of the strip, and changes by \(U_j\)
do not move its orbit names. The names and graphs thus live on
polynomial size tagged sets.

For every other simple type, the retained section and order
cutoffs give \(\log |T_j|=O(h\log(b+2))\) by the classical
order bound of \eqref{dr:classical} and the section charts of
Lemma~\ref{cm:RCR}. At a fixed tag the local maps are bounded
by \(|\operatorname{Aut}(T_j)|\,|T_j|^2=b^{O(h)}\):
an isomorphism and one or two translations suffice. Traverse
this local image after aligning tags, with true lifts.
Compare occupied symbol marginals, take the full preimage of
successes and enforce all such tables by the simultaneous test
on copies of the original domain. After alignment the actual
occupied alphabets, of at most \(m\) symbols per tag, are
transported exactly. No width-dependent solve is called on the
enumerated simple-group alphabet.

\paragraph{Combining the subproblems and bounding the cost.}
Marginals only prepare the retained symbol actions. Encode one
row per occupied child by all its proper-coordinate and pair
entries on those alphabets or graphs, with its prefix marked and
all other prefixes blank. Multiplicity is a row color. Compare
by the explicit rectangular solver (Lemma~\ref{cm:rect}) with
its column group and row permutations within each color.
This enforces the joint list because the entire row identifies
the child. Project and keep all actual kernels. Repeating over
the static levels reaches the supplied cosets; imposing each
color on its completed set of allowed maps yields exactly the overall answer.
There are logarithmically many levels in the original group
order, and all gated degrees and number of local calls are
polynomial in \(b+m+2\). Traversed larger local images contribute
only additive \((b+m+2)^{O(h)}\) work per tag. The algorithms
above construct the charts and the actions on symbols at each
proper cut. Empty lists and trivial layers require no tests.
\end{proof}

\section{Simple groups, classical frames and groups in \GroupClass{}}
\label{app:B}

This appendix explains how a small permutation degree constrains
a large classical action. First we recover a natural representation
from the supplied permutations. We then use the index of a point
stabilizer to find a large subspace on which the full special
linear group acts while fixing that point. In applications
the complementary coordinates specify a short list of vectors
and covectors. The last step, Proposition~\ref{cm:CRP}, separates
the perfect groups of different defining characteristics so that
these lists can be used one prime at a time.

\subsection{Finding a natural representation}
\begin{lemma}[Constructive replacement]\label{cm:RCR}
Let \(T\) be a nonabelian simple group supplied as permutations on
\(n\) letters. In deterministic polynomial time one can obtain its
natural alternating action on \(m>24\) letters, its natural classical
chart of dimension \(d\ge64\) over a matrix field \(\mathbb F_q\) with
\(q^d<n^2\), or its full enumeration, which has polynomial size in
the last case. The chart includes the form when applicable, its
perfect linear cover, and the constructive projective map to the
original group.
\end{lemma}
\begin{proof}
Compute the order. If \(|T|\le n^{128}\), enumerate by generator
traversal. Otherwise use Kantor's Replacement Theorem
\cite[Theorems~9.1--9.3]{cm:Kantor}. One may first take a nontrivial
orbit and a primitive quotient, which is faithful by simplicity and
has degree at most \(n\). The order condition of the published
theorem is only \(|T|>n^8\). Its first action is computed on the
given generators. If their image is alternating, it is the natural
action, detectable by evenness and the order test. Then \(m>24\),
since \(m!/2\le24!/2<2^{128}\) otherwise.

Otherwise the Linear Replacement Theorem gives the space and form
(including the quadratic refinement in even orthogonal type), the
action of the actual \(T\) on projective points, and a perfect linear
subgroup inducing that action with \(|V|=q^d<n^2\). Use the
symplectic model for odd orthogonal groups in even characteristic.
If \(d<64\), then \(|T|\le |\mathrm{GL}_d(q)|\le(q^d)^d<n^{2d}\le n^{126}\),
contradicting our cutoff. The
matrix field here is the field of the returned vector space, also
in unitary type.

The returned perfect subgroup is exactly the natural perfect
cover. Indeed let \(E\) be the full inverse image of the indicated
projective group in \(\mathrm{GL}(V)\). If \(P\) is any perfect
subgroup mapping onto it, \(E=PZ\) for the scalar group \(Z\), so
\(E'=P\). Both the returned and the natural perfect linear groups
therefore coincide with \(E'\). Kantor's Corollary~12.6 gives matrix
lifts in this group of the original generators. Conversely act by a
cover matrix on the displayed projective points, express that action
in the original projected generators by constructive membership, and
evaluate the same word on the original domain. This gives the true
quotient map and its inverse-image operations on the supplied
domains. For the alternating chart the identical paired-generator
method lifts any element of its new action directly. If the input
simple group was itself realized from a section, compose with the
original section map and lift by constructive membership in that
cover. The degree of the vector domain is strictly below \(n^2\),
and all operations have absolute polynomial cost.
\end{proof}

\subsection{Supported classical frames}\label{cm:frames}
The key case is the special linear group. A small index gives
a bound on the rank of the data one must fix. The proof first
turns a rank bound on a space of maps into two small exceptional
subspaces, then applies it to the off-diagonal blocks of matrices.

\begin{lemma}[A large special linear subgroup]\label{cm:SLsupport}
For \(J\le\SL_m(q)\) of index \(B\) there is a decomposition
\(\F_q^m=A\oplus C\) with
\(\dim C=O(\log_q B/m)\) and supported \(\SL(A)\le J\)
for \(m\) above an absolute constant.
\end{lemma}
\begin{proof}
We first record an additive rank fact. A family of maps from \(U\)
to \(W\), closed under addition, of ranks at most \(r\), maps a
common subspace of codimension at most \(2r\) into a common subspace
of dimension at most \(2r\). Start with domain \(U\) and target
subspace zero. For a nonzero remaining restriction modulo the target
choose such a map \(Z_i\) of compressed rank \(b_i\), shrink the
domain to its compressed kernel and enlarge the target by its
compressed image. In bases along these successive choices the
trailing block on indices \(\ge i\) of \(Z_i\) is zero except
for its nonsingular \(b_i\)-square block. In reverse order add
\(Z_i\) or zero: extend a maximal nonsingular minor on the later
indices by block \(i\). The Schur complements for the two choices
differ by an invertible matrix, so one has rank at least \(b_i/2\).
The resulting sum has rank at least \(\sum b_i/2\), proving the fact.

Partition the coordinates into three nearly equal blocks \(V_i\).
In each shear group \(i\leftarrow j\) the allowed additive space has
prime-field codimension at most \(L=\log_p B\). For distinct
\(i,s,j\), allowed \(X:i\leftarrow s,\ Y:s\leftarrow j\) give
allowed \(XY:i\leftarrow j\) by commutation. For \(Z\) in the trace
annihilator of the latter, using the field trace of the matrix
trace, \(ZX\) therefore belongs to the annihilator for \(s\leftarrow j\).
As \(X\mapsto ZX\) on the full space has prime-field rank
\(f\dim(V_s)\rk_q Z\), we get \(\rk_q Z\le 2L/(f\dim V_s)\).
Apply the additive fact to the annihilator. By double annihilation
all shears into a large subspace of \(V_i\) killing a small subspace
of \(V_j\) are allowed, with both losses \(O(L/(fm))\).
In each block intersect the large spaces, discard the intersection
with the sum of the small ones and choose a complement containing
that sum. The cross shears on what remains and their commutators
give the asserted special linear group. Use this construction for
\(L<cfm^2\), with \(c>0\) small enough that all three retained
parts are nonzero, and take \(A=0\) otherwise.
\end{proof}

\begin{lemma}[Classical frame bound]\label{cm:classical}
Let \(C_i=\SL,\mathrm{SU},\mathrm{Sp},\Omega\) in natural dimension
\(n_i\) above an absolute constant, with full matrix field
\(q_i=p^{f_i}\), and \(H\le\prod C_i\) of index \(b\).
There is a product frame of cost \(O(\log_p b)\) whose pointwise
stabilizer lies in \(H\), with \(\sum n_i f_i=O(\log_p b)\)
over factors not contained in \(H\). In one factor the frame may
be chosen as a basis of a complement of dimension
\(O(\log_{q_i} b/n_i)\), with its dual for \(\SL\), plus one
orientation vector for a proper subgroup of \(\mathrm{Sp}\) in
characteristic two. Its stabilizer is perfect. For supplied matrices
and an actual orbit of size \(b\), the frame and oracle
\(gF\mapsto gH\) on its orbit can be constructed in polynomial
time in the input and \(b\). The conclusion pulls down along any
central quotient.
\end{lemma}
\begin{proof}
Write \(n,q,B\) for one factor's parameters and \(h=\log_q B/n\).
If the subgroup is proper, \(h=\Omega(1)\). Indeed its core lies in
the center, so the coset action is nontrivial on the translations
of an embedded \(\F_q^{m-1}\rtimes\SL_{m-1}(q)\), \(m=\lfloor n/3\rfloor\),
in a supported \(\SL_m(q)\) on ordinary coordinates or hyperbolic
pairs. A nontrivial complex translation character occurs, hence all
\(q^{m-1}-1\) do by conjugation. If \(h\) is at least a sufficiently
small constant times \(n\), fix a full basis. Otherwise in type
\(\SL\) use Lemma~\ref{cm:SLsupport} and fix primal and dual
bases of \(C\) (the latter zero on \(A\)).

For each other type use a Witt basis with hyperbolic halves
\(E=E_1\oplus E_2,\ F=F_1\oplus F_2\), where the two sections
are nearly equal, and remainder of dimension at most two. Use two
special linear subgroups, the first on \(E\) with its dual on \(F\),
the other on \(E_1\oplus F_2\) with its dual on
\(F_1\oplus E_2\). Use conjugate duals for the unitary group and the
negative partner of the exchanged half in the symplectic case.
They lie in the natural perfect group by perfection.
Apply Lemma~\ref{cm:SLsupport} to each intersection. Intersect in
each quarter the two resulting active summands, each of
codimension \(O(h)\); on the dual side use the annihilator of
the discarded complement. The pairing between the retained parts
has rank at least the original dimension minus both losses.
Select perfectly paired subspaces of this rank. They span a
hyperbolic space \(W\) of codimension \(O(h)\). Both special
linear groups on the corresponding smaller halves now act with
support \(W\) in the given subgroup, since their complements in the
active halves can be taken as annihilators of the paired subspaces.

Here is the generation detail. Use paired coordinates \(x,y\) on
\(W\) of common dimension \(m\). In even symplectic characteristic
temporarily use the quadratic form \(x^t y\). The two groups generate
a perfect group \(J\), containing the first Levi
\(L_A=\operatorname{diag}(A,A^{-*})\) for \(\det A=1\)
and the upper and lower shears \(X(M),Y(M)\) with off-diagonal
blocks \(M\). Here \(*\) denotes transpose or conjugate transpose,
and \(M\) is alternating for quadratic, symmetric for odd symplectic,
skew-Hermitian for unitary. Indeed elementary matrices between the
two sections of the second Levi supply every linked off-diagonal
pair, and signed permutations of the first Levi move the pair.
Conjugating by \(I+tE_{ij}\) in the first Levi and subtracting gives
diagonal entries \(2t\) in odd symplectic type and
\(\bar t-t\) in unitary type, covering all allowed entries;
use the dual operation for lower shears. Conversely the second
Levi is generated by within-section and cross-section elementary
matrices of these types.

In odd symplectic and unitary type the single-pair exchange
\(X_i(a)Y_i(-a^{-1})X_i(a)\) exists for each allowed nonzero
diagonal \(a\). Ratios give the allowable diagonal pairs,
including all fixed-field determinants in unitary type.
Thus \(J\) contains the stabilizer of the first half.
For any maximal totally isotropic space, straighten its
projection to the second half by the first Levi. Its
intersection with the first half is the annihilator of
that projection. Modulo that intersection it is the
graph of an allowed shear by the form condition; clear
the graph by this shear and exchange the projected pairs.
Hence \(J\) is the actual supported symplectic or special
unitary group, respectively.

In the quadratic case the same argument for singular
spaces, with single-pair swaps and scalings adjoined,
generates \(O(W)\). Those extras normalize the linked
elementary types, so \(J\) is normal. In \(O(W)/J\) the
classes of swaps coincide by signed Levi permutations,
as do classes of scalings with equal parameter. They
commute by taking representatives on distinct pairs.
Since \(J\) is perfect, this gives \(J=O(W)'\).
By \cite[Theorems 11.43, 11.50 and 11.51]{short:Taylor},
\(\Omega\) is the simultaneous determinant and spinor-norm
kernel in odd characteristic and the Dickson rank-parity
kernel in even characteristic. Extending by identity on
\(W^\perp\) preserves these tests: spinor norm is the product
of the norms of the same supporting reflections, and rank
parity is unchanged. Thus the pointwise stabilizer of \(W^\perp\)
in the ambient \(\Omega\) is exactly this \(J\).
In the unitary case use determinant, and in odd symplectic
type no extra condition is needed.

It remains to orient the even-characteristic symplectic action.
Fix a split quadratic refinement \(Q_0\) extending the chosen one
on \(W\), with polar \(B_0\). Define \(c_g\) by
\(Q_0(ga)+Q_0(a)=B_0(ga,c_g)^2\), possible since the polar vanishes.
On the extension with form \(Q_0(a)+u^2+uw\) use
\[
 (a,u,w)\longmapsto
 (ga+c_g w,\ u+B_0(ga,c_g)+t w,\ w),\qquad
 t^2+t=Q_0(c_g).
\]
The trace to \(\F_2\) of the right side is zero: for
\(\chi=(-1)^{\mathrm{Tr}}\) the sum of \(\chi(Q_0(a))\)
is \(q^{n/2}\), and changing variables and completing the square
multiplies it by \(\chi(Q_0(c_g))\). These lifts preserve the form
by expansion and compose within the family since
\(c_{gh}=gc_h+c_g\). They differ by the odd map \(u\mapsto u+w\).
Taking the unique even lift gives a homomorphism. Fixing
\((0,0,1)\) forces \(c_g=t=0\), exactly even orthogonal orientation.
Together with the basis of \(W^\perp\) this gives the perfect
subgroup \(J\). The extra cost \(f(n+2)\) is absorbed by \(h=\Omega(1)\).

For a product let \(A_i,B_i\) be the projections of the part
of \(H\) trivial on all earlier, respectively later, factors,
and \(D_i=A_i\cap B_i\). The two projection chains and the
commutator of two one-sided lifts give
\begin{equation}\label{cm:twochains}
 \sum_i\log[C_i:D_i]\le 2\log b,\qquad D_i'\le H\cap C_i .
\end{equation}
The one-factor stabilizers obtained in \(D_i\) are perfect and hence
lie individually in \(H\). This proves both cost bounds.
The subgroups \(D_i\) above are used only for existence and the
total frame-cost bound. Search independently per pure factor in
increasing tuple length, requiring a paired complement for \(\SL\)
or the indicated nondegenerate complement in the form cases.
Use the paired action of that factor's actual matrix generators
on the old coset orbit and on the tried frame tuple orbit.
Schreier stabilizers of the tuple in this paired action give all
its induced stabilizer generators on the old orbit. Test that they fix
the original coset point. If not already supplied, construct that
coset orbit by bounded traversal with membership in the given
\(H\), not by computing any of the auxiliary \(D_i\)
intersections. Keep the genuine generator lifts. The orientation
coordinate uses the unique even lift with the original split
refinement used by the two Levi groups. Enumerating one factor's
tuples at a time up to cost \(O(\log_p b)\), with that coordinate
if needed, costs \(b^{O(1)}\) times polynomial input. Propagate
the orbit map by the same generators. No faithfulness on
the frame itself is required of the projected action.
\end{proof}

\subsection{Selecting the components and testing small modules}

We use base two logarithms unless specified. For a simple group
\(S\), let \(\mu(S)\) be its minimum proper subgroup index.
Nonalternating simples satisfy \(\log |S|=O(\log^2\mu(S))\):
by the primitive action on minimum-index cosets and
\cite[Theorem 3.6]{cm:GNS} one need only treat the classical
families, where \(n\log q=O(\log\mu(S))\) by the translation
character argument above in large dimension and by
\cite[main theorem]{cm:LS} in bounded dimension. In bounded
dimension also \(\log |S|=O(\log\mu(S))\).

\begin{lemma}[Linear components]\label{cm:PM}
Let \(G\le\GL_d(p)\), \(G_0=G/O_p(G)\). There is a normal
central product \(E\) in \(G_0\) of quasisimple components in
defining characteristic, with simple central quotients \(S_i\),
satisfying
\[
 \log[G_0:E]=O(d\log(d+2)+d\log p),\qquad
 \sum_i\log\mu(S_i)\le 2d\log p.
\]
Fix \(p,A\), let \(d\le Ak\), and keep only components with
\(\log |S_i|>\eta k^2\), for fixed \(0<\eta<1\). Their product
\(T\) has
\[
 \log[G_0:T]\le O_{A,p}(\sqrt\eta\, k^2)+O_{A,p}(k\log(k+2)).
\]
For sufficiently large \(k\) they have natural charts of dimensions
\(n_i=\Theta_{A,p,\eta}(k)\) with
\(\sum_i n_i f_i=O_{A,p}(k)\) and a map from the product of
their natural perfect matrix groups onto \(T\). The groups \(T\)
and the maps can be computed with lifts in
\(p^{O_{A,p,\eta}(k)}\) times polynomial input. On any nonzero
module for the matrix product of dimension at most \(k^a\) in
characteristic \(p\), some product of perfect supported groups fixing
a bounded number of coordinate blocks fixes a nonzero vector.
\end{lemma}
\begin{proof}
Semisimplifying the natural module gives a faithful \(G_0\)-module:
normal \(p\)-groups fix simple sections and the remaining kernel
is unitriangular. Apply \cite[Theorem A]{cm:Collins} after extension
of scalars. For \(d\ge71\) the product of \(E\) with an abelian
normal subgroup has index at most \((d+2)!\). An abelian normal
subgroup has order prime to \(p\) and at most \(p^d\): on each
simple summand of dimension \(u\) of the restriction to that
abelian subgroup it acts via \(\F_{p^u}^\times\).
This also bounds \(Z(E)\). For smaller \(d\) use \(E=1\)
and the trivial order bound.

Restrict the faithful module to the product of the components and
take composition sections. Each component acts nontrivially on
some section by perfection. On such a section of dimension \(u\)
it fixes no nonzero vector, since its fixed space is invariant.
Apply \eqref{cm:twochains} to the stabilizer of a nonzero vector,
using the direct product before mapping to \(E\). Each active
\(D_i\) is proper by perfection, and even its image modulo center
is proper, so the sum of \(\log\mu\) on this section is at most
\(2u\log p\). Summation proves the bound. The Lie-type exceptions
isomorphic to alternating groups form a bounded list. Thus the
discarded log orders sum to at most
\(O(\sqrt\eta\, k)\sum_i\log\mu(S_i)\). The classical estimates
give the claimed ranks, field sizes and sum for those retained.
Their product \(T\) is the residual of the order cutoff, since
\(G_0/E\) itself is below the cutoff and the retained components
are perfect. Use Section~\ref{cm:EK}; in \(T/Z(T)\) take the
simple direct summands by conjugating the first simple term of
a composition series and then using centralizers. Derived inverse
images give the quasisimple components. Use Lemma~\ref{cm:RCR}
on the natural permutation cover of degree \(p^d\).

For the remaining assertion work first on the product of universal
perfect central extensions, which dominate all the required covers.
By \cite[Lemma 6.3]{cm:GKKL} the natural matrix covers are
universal except for the possible odd-characteristic orthogonal
spin involution, which lies in every lifted large nondegenerate
supported subgroup. In each component take \(\SL_{\lfloor n_i/3\rfloor}\)
on coordinates or hyperbolic pairs; it lifts uniquely as a perfect
subgroup by central closedness, compatibly on smaller large subblocks.
Use \(\ell=3\) unless \(p=3\), then \(\ell=5\).
Take \(b_i=\Theta(n_i)\) disjoint \(\ell\)-cycles there leaving
two spare coordinates. In a nonzero module of dimension at most
\(k^a\), over an algebraic closure choose a simultaneous character
of these cycles with maximum number of nontrivial entries, say
\(h_i\) in each component. Block permutations and independent
inversions, correcting parity on spare coordinates, show that
\(\prod_i 2^{h_i}\binom{b_i}{h_i}\le k^a\).
First \(\sum h_i=O_a(\log k)\), then \(\sum h_i=O_a(1)\) by
\(\binom{b_i}{h_i}\ge (b_i/h_i)^{h_i}\).

Mark the selected blocks, including paired halves. The lifted
perfect groups on the complements commute with the selected cycles
(disjoint supports, then perfection for a central commutator).
They preserve the eigenspace imposing just the selected entries.
There every remaining cycle acts trivially by maximality. Each
complement contains one such noncentral element, whose normal
closure is the entire quasisimple complement. The resulting
nonzero fixed space descends by linear equations. In particular
an odd spin involution cannot act nontrivially on the faithful
semisimplification pulled back to the universal product: apply
the same proof to its negative eigenspace. Thus the natural
matrix product suffices. To realize each map, generate the fiber
product of its matrix group and the corresponding component over
\(S_i\) by paired lifts and central kernels. Its derived subgroup
is the desired graph, since the graph is perfect and the additional
kernel central. The frame search, when needed, is by increasing
numbers of blocks and linear equations. The cutoff for small \(k\)
can instead be handled by enumeration of the matrix group.
\end{proof}

\paragraph{Choosing accuracy after fixing the degree.}
With \(d\log p\le Pk\), the component proof bounds the loss by
\[
 P_0(\sqrt{\eta}\,k^2+k\log(k+2)),
\]
with \(P_0\) depending on \(P\) but not on \(\eta\). Choose
\(\eta^{-1}\) polynomial in the desired retained accuracy and \(P\)
only after this bound. For \(k\) above their polynomial floor, the
order threshold \(\eta k^2\) and the size bound \(n_i\log q_i\le Pk\)
give \(n_i\ge k/P_1\) and \(\log q_i\le P_1\), with \(P_1\)
polynomial in those parameters. In particular bounded-rank
exceptions are absent, and the minimum-index bound is
\(2^{k/P_2}\). The same disjoint cycle count applies with
\(b_i\ge k/P_2\). In dimension at most \(k^{5/2}\), total weight
three is impossible: if it occurred then three selected cycles
already contribute \(\gg k^3/P_2^{O(1)}\) conjugate weights
(or use the full product bound for larger weights). In dimension
at most \(Pk\), weight two is impossible by the same argument.
These assertions are at the polynomial threshold in true retained
coefficients, not for a group in \(\mathfrak C\) rescaled by an auxiliary
degree. Larger coefficient corners need their separate
rank-decrease test before using the subcubic comparison.

\begin{lemma}[The actual chief-factor witness]\label{as:witness}
Let \(A\le\Sym(t)\) and let \(V=E/F\) be an elementary abelian
\(p\)-chief factor. A subgroup \(X\le A\) with the full linear
image of \(A\) on \(V\) can be found, on whose restriction both
\(V\) and \(V^*\) are subquotients of the letter permutation
module. One can compute linear lifts to \(X\) of the generators
of \(A\).
\end{lemma}
\begin{proof}
Take \(S\) Sylow in \(E\) at \(p\). Correct the generators of \(A\)
by elements of \(E\) normalizing the choice of Sylow subgroup:
conjugate each transported Sylow back to \(S\), using
\ref{cm:SYD}. Generate \(X\) by these corrected lifts and \(S\).
Then \(A=EX\), and \(E\) acts trivially by conjugation on \(V\).
In particular \(V\) is irreducible for \(X\), and \(S\) maps
onto \(V\).

On the current faithful domain for the image of \(S\) form the
orbits of the elements of order dividing \(p\) in its center.
These orbits are permuted by \(X\). On each orbit the induced
central group is elementary abelian regular; its centralizer on
the orbit is the same translation group. Thus the kernel of \(S\)
on the set of orbits embeds into the direct sum of these
translation spaces. For an elementary abelian regular group \(D\)
the translation space is the first augmentation quotient
\(I/I^2\) of \(\F_p[D]\) via \(d\mapsto[d]-[1]\):
additivity holds modulo the square and a basis of \(D\) gives a
basis there by the truncated polynomial description of the group
ring. Changing the origin is immaterial modulo \(I^2\). This gives
an equivariant subquotient of the permutation module. If the
kernel has nonzero image in \(V\), its image is all of \(V\).
Otherwise pass to the orbits as letters; their module is a
quotient of the preceding one and the degree decreases strictly.
The claim for the dual follows by self-duality of a permutation
module.
\end{proof}

\begin{lemma}[Sparse affine comparison]\label{as:ACS}
For \(A,V,t\) as in Lemma~\ref{as:witness}, with mixed width
\(h\) for \(A\), compare two multisets of at most \(m\) vectors
of \(V\), with given genuine affine offsets, in
\[
       (t+m+2)^{O(h)}\operatorname{poly}(\mathrm{input\ length}).
\]
The result is the full transporter. The same applies to a
subgroup, or another supplied permutation cover of comparable
degree and width whose linear action lies in that of \(A\).
Row colors and binary multiplicities are allowed.
\end{lemma}
\begin{proof}
Take one absolute simple constituent of \(V^*\) over its
endomorphism field. Apply Lemma~\ref{as:span} to the group
\(X\) of Lemma~\ref{as:witness}, also taking \(B=X\). The orbit
of the resulting covector line separates rational vectors, since
its common rational kernel is proper and \(X\)-invariant.
Use slots indexed by \(X/X'\), each carrying the corresponding
translate of the \(X'\)-orbit of lines, retaining copies. The
actual comparison group is the fiber product of the candidate
affine group and \(X\) over their linear maps on \(V\).
For \(A\) use the corrected lifts of Lemma~\ref{as:witness}
and the linear kernel in \(X\). For any other allowed cover, to
find lifts first use this same algorithm on \(X\) with no offsets,
restricting successively to prescribed images of individual basis
vectors. That use already has the required slot action and needs
no additional cover. Restricting the fiber product never discards
the kernel over the candidate group. For a line spanned by \(\lambda\)
sent to a line spanned by \(\lambda'\), the scalar rule for an
affine map \((g,\delta)\) is
\[
       \lambda'(gv+\delta)=c\lambda(v)+\lambda'(\delta),
              \qquad \lambda' g=c\lambda .
\]
Store all line evaluations. The table entries of a column are
therefore transformed by one affine scalar map common to all
rows. An independent symmetric group initially matches rows;
multiplicities may instead be recorded as colors on distinct rows.

Apply the ordered comparison in \ref{cm:ordered}. Its outer
degree is polynomial in \(t\), its internal line images have
log order \(O(h\log(t+2))\) and \(a\)-value \(O(\log(t+2))\)
by Lemma~\ref{as:span}. The residual column kernel on affine
scalars is solvable, so the extra action is permitted: after fixing
the line indices, test the affine maps on generators in homogeneous
coordinates using \ref{cm:EK}. This kernel change cannot create a
new simple alternating quotient. At a constant-slot leaf enumerate
the joint permutation image on the active slots and their lines,
of size \(t^{O(h)}\), keeping actual lifts. We detail the
remaining leaf comparison since applying a mixed-width test to
all the expanded tables would lose the asserted exponent.

Work only on the active rows and slots of the leaf, under the
actual current subgroup; give inactive rows a separate empty
type for the final histogram. Ignore row identities temporarily.
At each fixed scalar
coordinate match the marginal distribution, first prescribing
images of two distinct occupied values, or the only one if
there is only one. There are at most \(m^2\) choices. Each pair of
prescriptions is solved successively under the current subgroup
by \ref{cm:SVG}: the affine scalar image is solvable and we
restrict scalars to the prime field. A pair determines the map
on all occupied values; a singleton already suffices in the
one-value case. Check the marginal and merge the successful
cosets. Empty lists require no prescriptions. After aligning
each marginal, the action on all occupied coordinate-value pairs
is explicit and solvable, as a section of a product of affine
scalar groups. Encode each row as the hyperedge of its values
and use \ref{cm:rect} with a fresh independent row permutation.
This is polynomial in the expanded tables because the acting
column image is solvable. Pull back the result.

For the original row constraint, the kernel on rows of the
structural projection is the product of the symmetric groups
on its current parts, by the ordered comparison. After alignment
both the part action and the action on the occupied row types
factor through the structural projection. Compare the histogram
on pairs (part, type) with these two coupled actions by
\ref{cm:MR}; there are only polynomially many such pairs in
\(m+t\). Correct the resulting witness and each subgroup generator
on the rows by permutations within parts and adjoin the whole
kernel preserving the refined profiles, including inactive
actions. Thus the coset is exact. In using the ordered procedure
the leaf cost is an additive local cost, not a factor in the
degree raised to the recursion depth. All table and extension
sizes are within the stated bound. Projecting the answer is exact
by separation of the rational vectors.
\end{proof}

\subsection{A common supporting path for ordinary and relative actions}
\begin{lemma}[Line span, with its relative form]\label{as:span}\label{rate:relativespan}
Let \(B\triangleleft X\le\operatorname{Sym}(t)\), and let the
absolute simple \(B\)-module \(Y\) occur in the permutation module
of the letters in characteristic \(p\). The supplied
projective extension \(J\) is required to satisfy
\begin{equation}\label{as:conjugation}
 J(b)\sim R(b),\qquad J(x)R(b)J(x)^{-1}=R(xbx^{-1}),
\end{equation}
where \(R\) is the true \(B\)-representation. In particular the
second equality is exact. There is a line \(l\) and
\(X'\le X\) of index \(t^{O(1)}\), and its span
\(Y'=\langle X'l\rangle\) can be computed by generator closure,
without enumerating its orbit. When \(X\) has mixed width \(h\)
the projective \(X'\)-image on this span has log order
\(O(h\log(t+2))\) and alternating-step potential
\(O(\log(t+2))\) in the sense of Proposition~\ref{cm:ordered}.
The same order bound holds for its ordinary \(B\cap X'\)
image. When only \(B\) is fine at scale \(\rho\),
\(t\le2^{Ak}\), the required bound on the image of \(B\cap X'\)
alone, projective or genuine ordinary, is
\[
 \left(O_A(\rho k)+O_A(\log(k+2))+o_{\rm fixed}(k)\right)\log(t+2).
\]
The latter does not bound the auxiliary normalizer on this span.

\end{lemma}
\begin{proof}
If \(B\) is intransitive, stabilize a supporting \(B\)-orbit of
size \(t'\), at index at most \(t/t'\). The \(B\)-representation
factors through that orbit, so its pointwise kernel in the
stabilizer of the orbit commutes with \(R(B)\) by
\eqref{as:conjugation}. The external kernel is scalar; the \(B\)-kernel on its
supporting orbit acts identically. Factor the projective action
and the ordinary \(B\)-action accordingly, then pull back. In the transitive case,
take a maximal block system for \(X\), possibly singleton
blocks, and its primitive action \(P\) on \(s\ge2\) blocks.
Let \(\pi:X\to P\), \(K=\ker\pi\), \(B_0=K\cap B\).
The \(B\)-translates of a simple \(B_0\)-submodule span \(Y\),
so the restriction is semisimple. Choose one isotype
\(U\otimes W\); let \(X_1\) and \(B_1\) be its stabilizers,
\(e=[X:X_1]=[B:B_1]\) by transitivity, and \(w=\dim W\).
It is simple for \(B_1\) because the conjugates of an invariant
proper subspace of the isotype would span a proper
\(B\)-submodule. Intertwining \(U\) by the exact conjugation
identity leaves a matrix commuting with the full matrix
algebra on \(U\). This gives the two projective factors, with
the same exact identity on \(U\); \(W\) is projectively
irreducible for \(B_1\), with \(B_0\) invisible. Recurse once
on a supporting block for \(U\), first stabilizing it at
index at most \(s\). Do not recurse on \(W\).

The projective image of \(K\cap X_1\) on \(W\) centralizes the
projective \(B_1\)-image since \([K\cap X_1,B_1]\le B_0\).
Its commutator scalars give characters distinguishing its
elements by Schur's lemma, and distinct characters have
linearly independent matrix eigenvectors. Hence it is abelian
of order at most \(w^2\); on \(B_1\) the kernel over the block
projection is already projectively trivial.

\paragraph{Primitive quotient without large alternating factors.}
For a faithful transitive product of nonabelian simples \(T_i\)
on \(s\) points,
\begin{equation}\label{as:product}
             \prod_i\mu(T_i)^{1/2}\le s
\end{equation}
with \(\mu\) the least proper index. Indeed apply the two
one-sided projection chains \eqref{cm:twochains} to the point
stabilizer \(H\): each \(D_i\) is proper, as otherwise its
derived group \(T_i\) would be a normal subgroup inside \(H\)
and in the action kernel. This replaces a separate strip count
for the minimum-index sum.

For the width-\(h\) conclusion outside the large alternating
case below, the primitive order estimate of
Lemma~\ref{dr:dichotomy} gives \(O(h\log s)\) in log.
Its alternating-step count is \(O(\log s)\). In the affine
case use a prime \(3\) or \(5\) different from the characteristic
and the linear group order formula: grouping \(q^i-1\) by
the order of \(q\) modulo that prime and then by the
valuation of \(i!\) bounds this valuation by \(O(d\log q)\).
The same formula in a classical simple factor bounds it by
\(O(\log\mu(T_i))\) by the minimum-index bound. Exceptional and
bounded alternating types have \(\log|T_i|=O(\log\mu(T_i))\).
Apply \eqref{as:product}; outer groups are solvable and factor
permutations on \(j\) factors cost \(O(j)\) in that valuation.
For regular nonabelian socle, its centralizing regular action
has order at most \(s\) and the ambient holomorph has
outer and factor-permutation log allowance
\(O(\log s\log\log(s+2))\); its alternating-step potential is
\(O(\log s)\) by the same count. The width-\(h\) order bound
follows directly: the base and any second regular socle
have log order \(O(\log s)\); the outer action per simple
factor is \(O(\log |T|)\) in log and the permutation
image on \(j\) factors has log order \(O(hj)\) by the section
order estimate of Lemma~\ref{cm:MR}.

For the fine-only conclusion meanwhile apply the count to
\(N=\pi(B)\triangleleft P\), which is transitive. In the
affine case \(N\) contains the regular elementary abelian
socle \(V\) and its linear quotient has trivial core in the
defining characteristic. Such a normal core fixes a nonzero
vector, and its fixed space is invariant under the entire
irreducible point stabilizer, hence the core is trivial.
Use Lemma~\ref{cm:PM} on \(N/V\le\operatorname{GL}_d(\ell)\)
where \(d\log\ell=\log s\). The sum of minimum-index logs is
at most \(2\log s\); for a nonalternating fine factor its
log order is \(O_A(\rho k+o_{\rm fixed}(k))\log\mu\) by
the cutoff and the squared-log index bound. The bounded
alternating coincidences and the residual quotient of PM
cost at most \(O_A(\log s\log(k+2))\).
For the nonabelian nonregular case the unique socle is contained
in \(N\), so apply the same bound to its simple factors by
\eqref{as:product} and add the outer/permutation allowance.
The regular case follows from its holomorph count, independent
of the width of \(X\). In all these cases choose any line in
\(W\). Add \(2\log w\) to the first bound for the projective
kernel, and none for the relative kernel.

\paragraph{A largest weight in the large alternating case.}
For the unique nonregular socle \(S=\operatorname{Alt}(b)^r\),
\(b\ge24\), use
\(S\le\pi(B)\), \(r\log b\le2\log s\), and
\(H=S\cap\pi(B_1)\) of index at most \(e\). Choose in each
factor the largest support \(C_i\) of size \(>b/2\) whose
pure alternating is in \(H\); take it empty if absent.
It is unique by generation on overlapping supports, and
these supports are permuted by \(X_1\). Their total deficit
is \(O(\log e)\). Indeed each proper projected action without
a large orbit preserves a middle-sized union of orbits,
paying \(2^{\Omega(b)}\) in index. For a large orbit not
carrying its full alternating use the same index bound
by a direct order bound. For a transitive imprimitive
action on \(n=rt\) points with \(r,t\ge2\), a block system
restricts the orbit of a union of \(\lfloor r/2\rfloor\) blocks
to at most \(\binom r{\lfloor r/2\rfloor}\) subsets.
On the whole symmetric group its orbit has size
\(\binom n{t\lfloor r/2\rfloor}\); their ratio is
\(2^{\Omega(n)}\), since the selected fraction is in
\([1/3,1/2]\) and \(r\le n/2\) (the binomial entropy lower
bound loses at most a factor \(n+1\)). In primitive type
without the alternating group, Maróti's bound \(3^n\)
\cite[Corollary 1.2]{short:Maroti-orders} likewise gives
index \(2^{\Omega(n)}\).
If it carries the alternating, the complement is too small
to have that section, so the alternating is pure on the
large orbit in the projection. The binomial indices pay for
omitted letters. Let \(Q_i\) be the alternating group on each
such supported orbit in the projection. It is normal in that
projection. Thus \(H\cap\prod Q_i\) is \(H\)-normal and its
projections to the \(Q_i\) are normal in \(Q_i\), since the
projection of \(H\) contains \(Q_i\). Apply the two one-sided
chains to \(H\cap\prod Q_i\). The two one-sided kernel
projections in coordinate \(i\) are normal in its full-or-trivial
projection to \(Q_i\), hence either full or trivial.
If no pure \(Q_i\) is present, the intersection in the
two-chain bound cannot be full: its derived group would give
that pure copy. Thus the intersection is trivial and
\(\log |Q_i|\) is paid by the two-chain bound. This pays to
discard the entire corresponding support.

Take \(m_i=\lfloor|C_i|/\ell\rfloor\) disjoint cycles of
prime odd length \(\ell=3\) or \(5\) not equal to \(p\).
In the projective action on \(W\), each such cycle \(c\)
has a canonical linear normalization. If \(M\) lifts \(c\)
and a supported inverter conjugates \(M\) to \(\alpha M^{-1}\),
write \(M^\ell=\beta I\). The supported centralizer of
\(c\) is generated by \(c\) and a perfect group off its
support, so centralizer lifts commute with \(M\).
The inverter scalar is well defined and
\(\alpha^\ell=\beta^2\); Bézout gives the unique multiplier
\(z\) with \(z^2=\alpha^{-1},z^\ell=\beta^{-1}\).
Then \(zM\) has order dividing \(\ell\) and the exact
inversion law. These lifts commute across disjoint supports:
the centralizer calculation applies in the same factor,
and distinct factors are perfect. Conjugation and nonzero
powers respect this normalization. This permits simultaneous
diagonalization.

Take a nonzero vector in a weight of maximum total nonzero
support \(j=\sum j_i\), with \(D_i\) the selected cycle supports.
Inversions and permutations of cycles give
\(2^{j-r}\le w\) and \(\prod_i\binom{m_i}{j_i}\le w\);
inversions on even subsets suffice, and an odd cycle-block
permutation has its sign corrected by a multiplier in a
cycle normalizer. Any additional \(\ell\)-cycle supported
off \(D_i\) fixes the vector, or a simultaneous weight
nonzero there and on the chosen cycles contradicts
maximality after moving the cyclic groups back to the list.
Let \(X_2\) stabilize the \(D_i\) family, allowing the real factor
permutations. Its index is \(2^{O(j+r+\log w)}\) using
\(\binom{|C_i|}{\ell j_i}\le(2\exp(1))^{\ell j_i}
\binom{m_i}{j_i}^{\ell}\) and at most \(\binom{j+r}{r}\)
size lists. The perfect residual on \(C_i\setminus D_i\)
fixes every line in the orbit; take only sizes at least five
(and at least \(\ell\), which is no stronger). It is normal
in the attained block projection. Its projective action on
the orbit span is diagonal in an orbit-line basis, hence
trivial by perfection. The remaining action uses only
\(O(\log e+\log w+r)\) exceptional letters, parities and
factor permutations. In each factor \(\log b=O(h)\) for
the ordinary width, or \(O_A(\rho k)+o_{\rm fixed}(k)\) for
the fine \(B\)-width since \(S\le\pi(B)\). The corresponding
factor permutation images of degree \(r\) (for the relative
case, that of \(\pi(B\cap X_2)\) alone) have log order
\(O(hr)\) (or the fine width in place of \(h\)) by
Lemma~\ref{cm:MR}'s section order bound. The factorial
valuation gives the stated ordinary potential. Nothing here
requires a width bound on the external normalizer in the
relative case.

\paragraph{Finish and constructivity.}
Intersect the pulled-back \(U\)-subgroup with the group just
found on \(W\) and use the tensor line. Log indices and image
orders add. The product of supporting domain ratios is
at most \(t\), and the product of the \(ew\)'s telescopes by
dimension to at most \(\dim Y\le t\). A generator of an
ordinary scalar kernel acts with a scalar eigenvalue present
on the original permutation module, so its order divides a
cycle length and is at most \(t\). This proves the bounds.

Use constructive module decomposition on the true
finite-field matrices~\cite[Theorem~3.13 and Lemma~3.15]{cm:LM},
linear intertwiners and stabilizers on the
polynomial-index orbits. The simple endomorphism field is
computed in its matrix algebra, and an absolute type is the
simultaneous eigenspace on which each endomorphism has its
own field value. At a Clifford step the extension degree
is at most \(e\), by the number of conjugate absolute
types, so the tower costs at most \(t\); adjoin the cycle
roots only once at degree at most four. Separable factoring
here uses the fixed algebra of the \(p\)-power map modulo
the polynomial and gcd against the \(p\) ground-field
values. No extension field is traversed. Evaluation on
\(U\otimes\operatorname{Hom}_{B_0}(U,Y)\) locates isotypes;
one nonzero block determines tensor factors up to scalar.
Use the constructive section charts for the primitive alternating
blocks. When the primitive image is small enough to enumerate, a
large alternating factor \(\Alt(d)\), \(d\ge7\), can also be
recognized directly. Compute \(d\) from the order. Among the
elements of order three, the single three-cycles have largest
centralizer. For \(j\) disjoint three-cycles the order of the
centralizer is \(3^j j!(d-3j)!/2\). The factor \(1/2\) follows
from a transposition of fixed points or the interchange of two
cycles. For \(j=2\) compare at \(d=7\), and for \(j\ge3\) use
\((3j-3)!>3^{j-1}j!\), by induction from \(j=3\).
Increasing \(d\) only increases the ratio in favor of \(j=1\).

Use the \emph{cyclic subgroups} generated by the single three-cycles
as vertices, identifying each cycle with its inverse. Join two
distinct vertices if together they generate a group of order
twelve. Disjoint supports generate order nine, and supports meeting
in one letter give a product of order five. Two common letters
give the alternating group on the four letters, since the two
cycles act transitively and the order is divisible by both four
and three. The graph is therefore the Johnson graph on triples.
A clique of triples containing two adjacent triples either has
their common pair throughout or is contained in their four-letter
union. Indeed a third triple omitting one member of the common
pair must contain both different letters, ruling out any outside
letter in a common neighbor. Hence the maximal cliques of size
at least five are exactly the pair stars. Recover them by extending
all five-cliques to their common closed neighborhoods. Two pair
stars meet precisely when their pairs meet. In this graph on pairs
the maximal cliques of size at least four are exactly the point
stars, recovered in the same way. The induced action recovers the
natural letters. Test faithfulness and order in this action.
These operations are polynomial in the enumerated group size.
In the relative argument use the section chart of
Lemma~\ref{cm:RCR}.
Find the supported factors by pure generator membership,
and the nonzero weight spaces by successive eigenspace
intersections (at most \(w\) at a time). Only the ordinary
statement needs to enumerate the final line orbit, within
its stated order bound. The relative statement uses matrix
span closure. The polynomial degree in input, \(p\) and
initial field degree, and the exponents in the index bounds,
are absolute.
\end{proof}

\subsection{Residual subgroups of groups in \GroupClass{}}
Fix \(A>0\). Here we take the two constants in
Section~\ref{sec:layers} equal. Thus a group \(G\) in
\(\mathfrak C(k;A,A)\) satisfies \(\log |G|\le Ak^2\) and
comes with a faithful action on at most \(2^{Ak}\) points.
We may work with a group mapping onto \(G\) if the kernel
and this faithful action of the quotient are specified. Constants called fixed below
may depend also on the cutoff \(\eta>0\).
A nonabelian simple factor is high if it is nonalternating and
\(\log |S|>\eta k^2\).

\begin{proposition}[Residual subgroup for \GroupClass{}]\label{cm:CRP}
Let \(R\) be the least normal subgroup of \(G\in\mathfrak C\) whose
quotient has no high composition factor. For sufficiently large
\(k\) the following hold.
\begin{enumerate}
\item \(R\) has no nontrivial quotient without a high factor,
and \(G/R\) has hereditary mixed width
\(O(\sqrt\eta\,k)+O_A(\log(k+2))\) as in \ref{cm:MR}.
All high factors, at most \(A/\eta\), are classical of dimensions
\(\Theta_{\rm fixed}(k)\) over bounded fields.
\item \(R=\prod_p R_p\) is a product of commuting characteristic
perfect subgroups indexed by defining prime, not necessarily
direct. With \(P_p=O_p(R_p)\), the group \(T_p=R_p/P_p\)
is a perfect central cover of the corresponding high simple
product, with \(p'\)-center, and is covered by the product of
the natural perfect matrix groups.
\item In each factor one can mark a family of \(\Theta_{\rm fixed}(k)\)
disjoint prime-to-\(p\) coordinate cycles and lift them simultaneously
to \(R_p\). On each invariant elementary abelian section of \(P_p\)
every simultaneous character over the algebraic closure is
nontrivial on at most two cycles. On a normalizer-invariant section
each cycle moves an \(O_{\rm fixed}(1/k)\) fraction of the dimension.
Each lifted cycle has \(2^{O_{\rm fixed}(k)}\) conjugates in \(G\).
\item These groups, maps, cycles and centralizers of bounded
tuples of cycles can be constructed in \(2^{O_{\rm fixed}(k)}\)
times polynomial input with actual lifts.
\end{enumerate}
\end{proposition}
\begin{proof}
Existence and computation of \(R\) follow from Section~\ref{cm:EK}.
If \(R\) had a nontrivial quotient without a high factor, intersect
the conjugates of its kernel; subdirect closure and extensions
contradict minimality. This uses normal-subgroup closure, not
closure of the order cutoff under all subgroups. In particular
\(R\) is perfect. Alternating factors have degree \(O_A(k^2+1)\)
by order, giving the width claim by \ref{cm:MR}. Lemma~\ref{cm:RCR}
and the minimum-degree argument in Section~\ref{cm:frames}
give \(n\log q=O_A(k)\), \(n^2\log q>\eta k^2\) for the high
classical groups, proving the parameter bounds. A map of \(R\)
to a symmetric group of polynomial degree in \(k\) is trivial:
a high simple section there would itself have such permutation
degree by Section~\ref{cm:foundation}.

\paragraph{The radical.}
Write \(F\) for the solvable radical and \(P\) for the Fitting
subgroup of \(R\). The socle of \(R/F\) is a product of
nonabelian simples, at most \(Ak^2\) of them. The factor action
is trivial by the preceding observation and the actions on each
factor are inner by perfection and Schreier. The centralizer of
the socle is trivial, since otherwise it contains a minimal
normal subgroup. Thus \(R/F\) equals this product and all factors
are high. We claim
\begin{equation}\label{cm:rad}
 [R,F]\le P .
\end{equation}
On an elementary \(R\)-chief layer in \(F\), take an absolutely
simple constituent after scalar extension (the extension is
semisimple by the endomorphism-field description). Use the same
letters for the images on this constituent \(V\). If \(F\) is
not centralized, take its last derived term \(D\) not centralized
by \(R\). Then \(M=[R,D]\ne1\) has \(M'\le D'\) central in \(R\),
so is nilpotent. Its Sylow subgroup in the module characteristic
is normal and trivial by the fixed-space argument. Thus on
\(\End V\) conjugation by \(M\) gives an abelian coprime action,
since central elements act by scalars. Its character spaces are
permuted by \(R\), hence fixed individually as there are at most
\((Ak^2)^2\) of them. This forces \([R,M]\) to act by scalars on
\(V\). But \(M=[R,M]\): modulo \([R,M]\) commutation with a
fixed member of \(D\) gives a homomorphism from perfect \(R\)
into a central subgroup. Thus \(M\) would be central and equal to
one. Consequently \([R,F]\) centralizes every such layer;
intersecting the chief series with it gives a central series,
proving \eqref{cm:rad}.

For each \(p\) take \(R_p\) to be the stable derived subgroup of
the preimage of the defining-\(p\) subproduct in \(R/F\).
These are characteristic, since the defining prime is intrinsic
in the ranks under consideration. Their product is \(R\) by
perfection. Modulo \(P\) they are perfect central covers by
\eqref{cm:rad}. For \(b\ne p\), on the Frattini quotient of
\(O_b(R)\) the entire \(P\) acts trivially. In the defining-\(p\)
product the large special linear subgroups on ordinary or paired
axes lift perfectly to the central cover by central closedness.
They cannot act nontrivially in characteristic \(b\) in dimension
\(O(k^2)\), by the same translation character argument as in
Lemma~\ref{cm:classical}, now over a splitting extension in
characteristic \(b\). They normally generate the perfect cover.
The Frattini automorphism kernel of a finite \(b\)-group is a
\(b\)-group: it acts freely on the lifts of an ordered basis,
which all generate, and the number of lifts is a \(b\)-power.
Thus \(R_p\) centralizes \(O_b(R)\).

Distinct \(R_p,R_q\) commute modulo \(P\), since they commute
modulo \(F\) and a central commutator is killed by perfection.
Project their commutators to each Sylow component of \(P\):
at least one group centralizes this component, so fixing a member
of the other gives a homomorphism or antihomomorphism from a
perfect group into a prime-power group, hence zero. Likewise for
\(x\in R_p\cap F\), \([R_p,x]\) lies in \(P\) with all non-\(p\)
components trivial, hence lies in \(P_p\). This proves the central
cover assertion; its center has order prime to \(p\) by
\cite[Lemma 6.3]{cm:GKKL} and is bounded at these field sizes.

\paragraph{Coprime probes.}
Fix \(R_*=R_p,\ P_*=P_p,\ T=T_p\). In each component take
\(A_0=\SL_m(K)\) on all ordinary axes or a maximal hyperbolic
half, acting dually (conjugate dually in unitary type) on the
other half, fixing the remainder of dimension at most two.
The map lifts to \(T\) by central closedness; different lifts
of perfect subgroups on separate factors commute. Use
\(a=\lfloor(m-2)/\ell\rfloor\) disjoint \(\ell\)-cycles on these
axes with \(\ell=3\) unless \(p=3\), when \(\ell=5\). The
product of the elementary abelian families embeds projectively.
Lift it simultaneously through \(P_*\) by a Sylow \(\ell\)-subgroup
of its preimage. Its normalizer induces independent inversions
and permutations within each family, by parity correction on
spare axes and Sylow conjugacy of lifts. Denote the individual lifts
by \(s_i\).

On chief layers inside \(P_*\) the disjoint-cycle proof of
Lemma~\ref{cm:PM} gives weight at most two since dimension is
\(O(k^2)\). This passes to invariant elementary sections by
intersecting the flag and coprime semisimplicity. Averaging
over each family proves the moved fraction. On the full
\(P_*\) this gives \(\log[P_*:C_{P_*}(s_i)]=O_{\rm fixed}(k)\):
fixed points lift past invariant kernels since a stable coset
of \(p\)-power size has an \(\ell\)-fixed point. On the simple
product each cycle has rank difference bounded in its chart,
hence \(2^{O_{\rm fixed}(k)}\) conjugates by rank factorization.
Bounded center, outer groups and factor permutations and conjugacy
of coprime lifts give the asserted orbit size in \(G\).

For the matrix epimorphism only spin involutions of orthogonal
factors in odd characteristic need attention. On \(P_*/\Phi(P_*)\) their images in \(T\) act
trivially by the supported fixed-vector argument of
Lemma~\ref{cm:PM} applied to a putative negative eigenspace.
Thus an involutory lift centralizes \(P_*\) by the Frattini
kernel argument; it is unique over its image and central in
\(R_*\). In the faithful permutation presentation every point
stabilizer in \(R_*\) projects to a subgroup of \(T\) of index
at most \(2^{Ak}\). Its preimage in the universal product
contains the spin involution: intersect with that universal
factor, project to the natural group and use
Lemma~\ref{cm:classical} to find a supported large orthogonal
subgroup. The derived preimage of this supported group is
contained in the intersection by centrality of the kernel and
contains the spin involution by \cite[Lemma 6.3(7)]{cm:GKKL}.
A lift in that same genuine point stabilizer over the projected
involution has order \(2p^a\); its \(p^a\)-th power is the unique
involutory lift and still fixes the point. Thus every stabilizer
contains that lift if the image is nontrivial, impossible. This proves that the
natural product covers \(T\). Even without faithfulness on a
particular auxiliary orbit, the unique lifts just described
are invisible in the conjugation action.

For effectiveness use Section~\ref{cm:EK} and Lemmas~\ref{cm:RCR} and
\ref{cm:SYD}. The graph of the natural covering map is the
derived fiber product over the simple product, exactly as in
Lemma~\ref{cm:PM}. Tuple centralizers use orbit traversal and
Schreier generators, not enumeration of their elements.
\end{proof}

\paragraph{A generating list for the residual.}
\label{short:actual-derivative-generator-list}
Let \(C\) be the current actual \GroupClass{}-projection, of faithful
permutation degree at most \(2^{Ak}\) and log order at most \(Bk^2\).
Use the fine high-factor cut \(\eta k^2\), \(\eta\asymp_A x^{-2}\).
For the residual \(R\) of Proposition~\ref{cm:CRP}, take one of its
prescribed coprime cycle lifts in each high simple factor. The whole
\(C\)-conjugacy lists of these \emph{actual lifts} generate \(R\).
They can be traversed with actual representatives in
\(2^{\operatorname{poly}_A(2+B+x) k}\) times an absolute polynomial
in the explicit data, at a polynomial floor in \(2+B+x\).
Here we use the already priced original \GroupClass{} structural charts, not
a faithful permutation domain for a newly formed tensor or linear image.

Indeed, on each of the at most \(O_A(Bx^2)\) retained factors,
\(n\log q=O_A(k)\) and \(n^2\log q\gg_A k^2/x^2\), so
\(n\gg_A k/x^2\), \(\log q=O_A(x^2)\). The genuine cycle family has
\(a=\Omega_A(n)\) members on ordinary or paired axes. Thus one
\(P=\operatorname{poly}_A(2+B+x)\) bounds \(B\), the factor count,
the field logarithms, and \(k/a\). Take the order-\(\ell\) lifts
of the selected disjoint family simultaneously through its actual
\(p\)-core \(P_p\), with \(\ell=3\) or \(5\), different from \(p\),
as in Proposition~\ref{cm:CRP}. Its genuine permutations and inversions
are induced by the supported special linear normalizer, with the spare
determinant corrections. They lift after a Sylow correction in the
preimage of the same elementary abelian family. Thus they act on the
\(C\)-chief layers inside \(P_p\) as symmetries of the lifted
cycle family, not just as permutations of chart names.

On one such elementary layer of dimension \(d\le Bk^2\), diagonalize
this family over a splitting field. A nonzero weight of support \(j\)
has at least \(2^j\) distinct sign choices, so \(j\le\log_2 d\).
At the polynomial floor \(a>2\log_2(Bk^2+2)+6\) and
\(\binom a3>Bk^2\). A weight of support at least three would yield
at least \(\binom aj\ge\binom a3\) distinct nonzero weight spaces by
family permutation, a contradiction. The total moved dimension over
the family is therefore at most \(2d\), and symmetry bounds the
codimension of the fixed space of any single member by \(2d/a\).
These dimensions are unchanged by the splitting extension. For a
selected lift \(s\), fixed points lift through each invariant normal
\(p\)-group kernel: an \(s\)-stable coset has \(p\)-power size, hence
has a fixed point under the prime order \(\ell\) action. Multiplying
centralizer indices along the chief flag gives
\[
 \log_2[P_p:C_{P_p}(s)]\le \frac2a\log_2|P_p|\le 2Bk^2/a.
\]
The first bound sums the codimensions on the elementary
layers, weighted by the logarithm of the prime. The second
uses the order bound for the kernel. The lifting argument is
what makes this an estimate on the full kernel.

Let \(t\) be the image of \(s\) in the perfect central cover
\(T_p=R_p/P_p\). Inside \(T_p\), the conjugates of \(t\) are images
of the natural-matrix conjugates of its prescribed cycle. On the
active natural factor every difference from the identity has rank at
most \(2(\ell-1)\), and the other factors are unchanged. Factoring a
matrix of bounded rank into a bounded number of column-row products
bounds this inner class by \(q^{O(n)}\). Automorphisms of the perfect
\(T_p\) inject into those of its central simple product \(T_p/Z(T_p)\):
an automorphism inducing the identity there differs from the identity
by a homomorphism into the center, necessarily trivial. The whole
ambient orbit in \(T_p\) has at most the product of the actual simple
outer orders and the factorial of the factor count many inner
classes of this size. The outer bounds of Section~\ref{dr:small}
therefore add only \(\operatorname{poly}_A(P)\log(2+k)\) bits.

For a fixed image \(t'\) of order \(\ell\) in \(T_p\), all
order-\(\ell\) elements above it are \(P_p\)-conjugate: in the real
preimage of \(\langle t'\rangle\) their subgroups are Sylow
\(\ell\)-subgroups; the conjugator can be chosen in \(P_p\), and
there is exactly one generator over \(t'\) in each such subgroup.
Consequently the preceding kernel index times the projected orbit
bound bounds the actual \(C\)-class of \(s\) in \(R_p\).
There is no such inference for an arbitrary lift through another
cover. Multiplying the number of marked probes by the largest class
size gives the stated exponential-in-\(k\) bound. Traverse the
classes by generator conjugation on the supplied faithful action or
actual permutation section with its known denominator; store genuine
conjugating words. No entire \(p\)-core, matrix factor, or cover fiber
is traversed. The normal closure projects onto the product of the
nonabelian simple factors; its quotient in \(R\) is solvable, since
the kernel of that projection is solvable. It is also perfect, so
trivial. Whole-family products and a bounded derived length of
\(P_p\) are unnecessary here.

At either singleton return, after the actual \(B_2\)-translation removal,
use the full attained image \(G\) on the retained faithful
\(D_c\) of Section~\ref{short:compact-slot-cover}; the affine grade
factors through it. In its actual companion preimage in \(C\times L_1\),
use the current projection \(C\). The common quotient is a section
of fine \(L_1\), hence the newly computed \(R\) occurs as the actual
pure subgroup \(R\times1\). Lift its generators through the image in \GroupClass{} of the actual kernel of the \(L_1\)-projection using constructive
membership words. The image \(R'\) on \(D_c\) is injective on this pure
subgroup because the \GroupClass{}-coordinate is retained. Moreover \(G/R'\)
is fine as an image of the quotient of the genuine companion preimage
by its pure \(R\). Since \(R'\) has no nontrivial high-free quotient,
it is exactly the residual of \(G\). Conjugation on it is induced by
the \GroupClass{}-coordinate. In particular the kernel of any further
factorization of this action through the old joint \GroupClass{}-linear
image conjugates no residual tags, and all original preimage kernels
are kept for restoration. There is no call of this construction on
an auxiliary list without the retained \(D_c\) port.

For a prescribed coset use one true pre-derivative coset representative
to put both operands in the same group, transporting the source list
to the target rather than independently choosing chart lists. If there
is no map between the two objects, run the two homogeneous sides separately.
The list is empty for \(R'=1\). This construction is identical for the
mixed and opposite-only returns: it uses neither a new physical
affine point observation nor a full-family product. The list size charges
only the existing auxiliary occupied derivative comparison; the
fine width, \GroupClass{} profile and later physical floors
do not use it. Its log preparation is absorbed by the original
polynomial auxiliary floor at the \(O_A(k^2/x)\) singleton charge.

\subsection{Transfer of large chief types through tuple palettes}
\begin{lemma}\label{cm:transfer}
If \(P\le H\le\operatorname{Sym}(Z)\) have identical ordered
\(36\)-orbits, every nonabelian simple chief type \(T\) of \(H\)
with \(|T|>|Z|^3\) and minimum index above the three-point
threshold is a section of \(P\). In particular, on degree
\(2^{O(k)}\), two groups with the same \(36\)-orbits have the
same simple section types of log order \(>\nu k^2\) for fixed
\(\nu>0\) and large \(k\).
\end{lemma}
\begin{proof}
For the chief section \(A/B=\prod T_i\), project to \(T_i\)
with kernel \(B_i\). Section~\ref{dr:triple} gives nonfixed
labels in \(Z^3/B_i\). Their stabilizers are nontrivial proper
subgroups of \(T_i\), because the label set has fewer than
\(|T_i|\) points. A pair of triples differing in exactly one
of the \(B_i\)-labels, with its first label nonfixed there,
reads that index \(i\) and its first stabilizer. This is
equivariant and onto the corresponding stabilizer list:
a pure move in \(T_i\) lifts to \(A\) and leaves the other
labels unchanged.

On the subgroups read at index \(i\), let \(J\) be the actual
image of \(P_i\) in \(\operatorname{Aut}(T_i)\). An inner move
on six names is realized by a pure move in \(A\), and matched
by \(P_i\) on the \(36\) witness coordinates; hence \(J\) and
\(JT_i\) agree on six-orbits. Restrict to a nontrivial
\(T_i\)-conjugacy orbit, then to a primitive quotient of the
action on it, using the induced stabilizer from \(J\).
Every matching element still belongs to that set stabilizer:
it sends one of the names into the same \(T_i\)-orbit and
normalizes the \(T_i\)-action. Six-orbit equality passes to
the block quotient by lifting entries. The image of \(J\) on
that quotient is primitive by pair-orbit equality.
The \(T_i\)-image is faithful and transitive by simplicity;
the kernel of the whole image centralizes \(T_i\) and is
therefore trivial in \(\operatorname{Aut}(T_i)\).
Praeger--Saxl's primitive six-closure theorem
\cite{cm:PraegerSaxl} gives equal socles of the two primitive
groups. The larger has \(T_i\) as a simple normal subgroup,
so \(J\) contains it.

For two groups with the same orbit partition use their generated
group as \(H\); the partition is invariant under both. Any
simple section of an original subgroup is a section of a single
chief factor of \(H\), by intersecting the chief chain with the
section numerator and noting where the image drops. The same
argument through coordinate kernels puts it in one simple
constituent. Such a large constituent has unbounded minimum
index by simplicity. Apply the first assertion to the other
group and take sections again.
\end{proof}

\section{Simultaneous tests for a large alternating section}
\label{app:C}\label{sec:short-driver}

The reduction of Section~\ref{sec:outer} faces a choice. If two placements
of a short list of tests give different answers, the answers color
tuples on an axis. Appendix~\ref{app:D} uses this coloring to restrict
the group. If all placements agree, their agreement has to imply
progress on the original positions. The proof below obtains two
consequences of agreement. It bounds the number of new positions
read in a recursive call and, once those positions are exhausted,
produces automorphisms of the full coloring.

A test retains a set of alphabet letters and the history of the
positions it has inspected. We call a list of tests on pairwise
disjoint sets a \emph{pack}. A setwise comparison allows permutations
within each set. An ordered comparison specifies every image.
The distinction matters when we ask for several independent
permutations of the test sets to lift to a single group element.

\subsection{Parameters and recursive instances}

Write \(K=\lceil\log_2(N+2)\rceil\) for the original scale, \(x\ge2\)
for the requested dyadic reciprocal accuracy, and
\[
 \rho=\eta=c_Ax^{-3},\qquad
 0<\delta\le a\eta,\quad \delta\asymp_A x^{-3},\qquad
 \log_2 B=\lceil x/\delta\rceil .
\]
The first choice fixes the common exponent for the two input
thresholds. The upper bound on \(\delta\) ensures that padding
respects the alternating threshold, and we keep \(\delta\)
within a constant factor of that threshold exponent. Rounding
the logarithm of \(B\) upward ensures the required decrease
at every change of alphabet.
Here \(a\) is the absolute padding exponent and \(A\) covers the retained
domains of both the padded and dense extensions. All logarithms below
are binary. Increasing an absolute constant in a lower scale bound
allows integer rounding. The charged comparisons in this section
are the algorithms for low groups, groups in \GroupClass{},
and extensions with a low kernel specified by relations and
quotient in \GroupClass{}. We use their actual preimages, not a
comparison on a projected witness. For the fixed-arity comparison of Lemma~\ref{cm:MR} on \(q\)
labels use Section~\ref{sec:fixed-arity}. The selected-color
tables of this section have variable arity and are treated separately.

\paragraph{Exact cosets and presentations.}
Use Section~\ref{short:exact-state-returns} for exact preimages
and merges of fully tested covers, after restoring the actual
temporary charts. Use the addressed positions of
Section~\ref{short:forced-query-position}. This adds at most
\(q^{O(t+1)}\) letters for \(t\)-tuple data on \(q\) vertices,
with binary incidences and no unfolded search history. All alphabets, tuple roles, marks, and
comparisons below are actual finite data on the two inputs.

\subsection{The synchronized alternating tests}
\label{dr:alt}

At a node retain its faithful active set \(X\), \(|X|\le N^2\),
the full literal group of the earlier relations on it, and the
query values on an invariant list \(\Omega\) of actual tuples,
the target pulled back by the current twist. Auxiliary decoder
letters have a unique action and are not new members of \(X\).
We show how to obtain one strict continuation, prefix children
on at most \(q^{-1/2}|\Omega|\) positions, or the selected-color
comparison on a fresh \(q\)-letter alphabet. We use the
three-point lemma in its two forms: a simple quotient is detected
on kernel-orbits of triples, and a product of transitive
alternating factors admits a nonzero real function on triples
invariant under the quotient kernel and centered under each
factor. The latter is applied only with an absolute, sufficiently
large alternating degree \(\kappa\). See Section~\ref{dr:triple}
for the proof. The six-orbit argument uses the closure theorem
of Praeger and Saxl~\cite{cm:PraegerSaxl}.

\paragraph{The chart and parent tests.}
Fix the integer \(Q=\lceil N^\delta\rceil\). For the actual
positive rational \(\delta=a_\delta/b_\delta\), compute it by
integer comparisons with \(u^{b_\delta}\ge N^{a_\delta}\).
The prescribed numerator and denominator have polynomial
size in \(x\); this work is polynomial in \(K\) and \(x\).
From a chief series select the highest
product \(G_1/G_0=\operatorname{Alt}(q)^J\), \(q\ge Q\).
Every large enough chief factor above the alternating order
threshold is recognized in its natural alphabet (large
nonalternating simple sections on the actual \(X\) have only
\(O(\log^2 N)\) log order). If no such product exists the cap
is below \(Q\), by the simple-section extension rule. In that case invoke
the capped literal admission of Subsection~\ref{short:outer-handoff};
otherwise continue with the recognized chief product. Conjugation on the factors supplies the alphabets, their
transitive axis action, and independent even motions on all
axes. Let \(C\) be the quotient recording axis motion and
each map parity. It is a quotient of \(G/G_1\), hence has
cap below \(Q\).

Here is a literal decoder, not a separate faithful realization
of an unspecified quotient. For each triple of \(X\) project its
\(G_1\)-stabilizer to each factor. Its index is at most \(|X|^3\).
A proper transitive subgroup of \(\operatorname{Alt}(q)\) has
index exponential in \(q\): two ordered six-tuples in distinct
subgroup orbits which are alternating-equivalent are joined by
an even map on a support of size at most \(14\). Greedily take
\(\Omega(q)\) disjoint translates of that support by the transitive
subgroup, by averaging. Independent products of the translates
give distinct cosets, since a nontrivial discrepancy moves one
of its two tuples outside its subgroup orbit on that support.
The needed orbit fact follows from Praeger--Saxl: a proper
subgroup of a faithful simple transitive group cannot share
its six-tuple orbits. Indeed pass to a nontrivial orbit and
a primitive quotient; equality on pairs makes the smaller action
primitive and equality on six-tuples would force the same socle
as the simple group. If a proper factor projection is intransitive
with no orbit of size \(>q/2\), a union of its orbits of size
in \([q/4,3q/4]\) likewise forces exponential index.
Thus for a proper projection the complement of the largest
orbit is nonempty and of size \(O(K/\log q)\), by
\(\binom{q}{u}\le |X|^3\) and the binomial lower bound. Mark
that complement, or nothing for a full projection. Each axis
occurs by the three-point test. The union \(S_x\) of marks
for a triple \(x\) is equivariant. Every letter occurs as
a singleton \(S_x\cap S_y\): place a mark there and use
independent even adjustment on the axes to move all other
marks off themselves, with spare letters for parity.
Thus singleton intersection is a surjective partial decoder
from \(X^6\). Store its graph and the axis-name links; each
allowed physical motion extends uniquely. New charts always
use \(X\), not earlier decoder products.

For a lift \(a\) of an element of \(C\), any prescribed
alphabet tuple \(b\) with its destinations and signs lifts
by correcting the tuple \((a_i^{-1}b_i)_i\). Sift it in
the independent even image of the current parent
kernel over \(C\), retaining the physical correction word.
This is a parent lift, not an unfinished-query test.

For a literal alphabet restriction, its exact \(C\)-condition
asks whether an allowed tuple exists. Lift one such tuple
for the coset representative and each stabilizer generator
of that condition. Over \(1_C\) lift the generators
of the allowed alphabet group and include the whole
physical alphabet kernel of the current parent. Removing
a \(C\)-word, then an alphabet word, proves fullness.
If the set of isomorphisms on \(C\) is empty, compute the two stabilizers separately.

To compare under \(C\), apply this correction with chart
maps \(1\) (even) or \((12)\) (odd). Color every unpaired
letter by its chart name and give the pair one shared name.
This retains the full \(C\)-image. If the kernel still has a
high factor, take a chief series through it and repeat inside
it, using the independent evens of the current layer
in that kernel. Strict physical decrease gives one chain of
length \(\le\log|G|\). On the final literal set of allowed maps of cap
below \(Q\), compare the axis and oriented-axis tables by
Subsection~\ref{short:outer-handoff}. Project the exact answer
to \(C\) and take its full original preimage. Check these
actions and surjectivities on actual generators.

\paragraph{The synchronized prefix state.}
Use a test on each \(\kappa\)-set of each axis in each copy.
For an ordered test \(i\), \(H_i\) preserves its set, acts
evenly on it and keeps its literal inspected history;
\(K_i\) fixes its test letters pointwise. No other evenness is required.
For retained histories classify just the packings of
\(m_0\) disjoint tests on one actual axis, where
\[
 r=\lceil8\log N/\log q\rceil+1,\quad
 h=\lceil18\log N/\log q\rceil+6,\quad
 m_0=\max(2h,h-2+4r).
\]
These are the sample size for the packing estimate, the number
of tests in the simultaneous orbit argument, and the number
needed to cover both uses. In the maximum, the first term
allows two lists of tests. The second allows the fixed context
and the disjoint pairs used to test swaps.
For the ceilings compare \(q^j\) with \(N^8\) or \(N^{18}\)
at the candidate lengths; their bit lengths are \(O(K)\).
Keep histories on the test sets. Inductively their
earlier literal data determine the even and pointwise
groups, unread visible slice and status, independently of
the enumeration. Preserve the physical ordered addresses
and all prescribed roles. An internal order specifies only
a placement, not a new literal history predicate.

A fresh family without any retained test-specific clause or
status uses the actual parent directly, not an atlas.
Otherwise compare the ordered lists with their histories and
statuses, each block kept setwise. In the original parent
sift one ordered assignment. Every blockwise bijection
can be adjusted to that assignment by the independent
evens, correcting parity on two spare letters outside the pack
at the standing \(q\ge\kappa m_0+2\) floor.
Thus an empty bare sift is exact. Lift the star swaps
in each block paired with that spare transposition and
adjoin the full pointwise pack stabilizer: these give the entire
setwise pin set of allowed maps. On it use the chronological comparisons below.

Keep actual setwise charts and one full stabilizer per
reference type, by a self-comparison on the same data if needed.
Pull an ordered concatenation to its reference and name its
least tuple in the orbit of this joint group, by successive
actual point sifts. With the type, this is the exact ordered
color; keep the physical words and use its tuple stabilizer
for the self-comparison with the prescribed order. This uses
the joint image on all blocks. An axis is uniform exactly when it has one
setwise type and the actual reference image contains every
within-block star swap fixing the rest of the pack. Otherwise
complete the injective \(\kappa m_0\)-table on the prescribed
axes and use the old selected return. Keep all old parent
role and status tests and the separate individual test results.

On the same parent and block-list family, appending
clauses refines the old setwise types. Pull the whole new addressed records
to their old reference, with all domains, qualified
stages, pins, roles, statuses and absence. Equal pulls
supply charts but need not supply a full stabilizer. If the completed
old reference group is present, unequal tallies of fixed
literal values on its orbits of the same complete qualified
address list exclude the cross. If the group fixes every new pull, equal pulls and the old groups
supply the whole new types. Otherwise finish the exact
unresolved comparisons. Dropped or replaced clauses
supply no such certificate.

A placement of at most \(m_0\) disjoint tests on an axis
comes from the parent evens on the fresh path, correcting
parity on two spare letters. An axis change or a cross there
first needs an actual parent lift. On the uniform atlas path
pad both placements with disjoint tests, keeping the given
orders and context. The actual packing maps supply the
desired word. In both cases \(H_i/K_i=T_0=\operatorname{Alt}(\kappa)\).

Keep the exact individual \(K_r\): sift its pointwise stabilizer in the fresh parent or use the same-scope comparison
later, not a packing stabilizer. The same placements lift
\((a_1\,a_2\,a_j)\); these and \(K_r\) generate \(H_r\).
Actual charts transport both groups. Keep the old parent
roles and both stabilizers, and read the real visibility slices.

An \(H_i\)-orbit \(D\) is \emph{visible} if its pointwise
kernel \(P_D\) does not project onto \(T_0\). Write \(\pi_D\)
for its action. Then \(K_iP_D\) is normal in \(H_i\)
and contains \(K_i\); by simplicity of \(T_0\) it is \(K_i\)
or \(H_i\). At the reference take one actual lift \(u\)
of a nonidentity test 3-cycle. Invisibility is exactly
\(\pi_D(u)\in\pi_D(K_r)\): membership is \(u\in K_rP_D\),
forcing the second case. This uses one image sift per orbit,
not a comparison of point orbits or a full pointwise kernel.

On the ordered tuple list this test can be made on
letter orbits, without forming each position orbit. A
tuple's orbit projects onto the orbit of each of its
coordinates. Thus its pointwise kernel is the intersection
of the pointwise kernels of those coordinate orbits, provided
the action is coordinatewise, with every moving qualifier
included as an actual operand and all other tags fixed.
If any coordinate kernel has proper image in \(T_0\), so
does their intersection. If every coordinate kernel projects
onto \(T_0\), their intersection does too: they are normal
in \(H_i\), and their iterated commutators project onto the
perfect group \(T_0\). This also allows fixed addresses with
no moving operands. Hence an actual tuple is visible exactly
when it has a visible coordinate. Compute the membership
tests for the letter orbits and scan the prescribed
list for those coordinates. For an address not so presented,
use its whole position action.

The exact reference maps transport the decision; take the
uninspected visible addresses at the reference and transport
the addresses to its members. The membership tests do not
give the common physical unread kernel used below, or any
separately required kernel.
Read the new values separately; a history map does
not yet preserve those values. At the next prescribed
visibility check for this same test on the same
literal list, suppose its exact even setwise group is
unchanged and the whole preceding visible slice is now in
its retained inspected history. No visible uninspected
orbit remains, since the orbits and their pointwise kernels
have not changed.
This avoids another visibility computation, not the old
classification or the terminal kernel for the new unread
set. If no visible uninspected
orbits remain, the common pointwise kernel on the other
orbits still projects onto \(T_0\): their normal kernels do
individually, so iterated commutators do jointly. For the
coordinatewise ordered addresses just described, fixing
every unread tuple pointwise is exactly fixing every actual
letter occurring in those tuples. Obtain the full physical
group by sifting on that union of letters in \(H_r\); impose
any other unread-position constraints on their whole original
actions. Keep every separately required kernel. Transport
the actual reference kernel, not its image on the letters,
to each corresponding test.
Each transported automorphism preserves the already matched history
and fixes every remaining position pointwise, so the subgroup
recorded at that test consists of true full-color automorphisms.

Otherwise extend by that one slice, retaining the exact
answer. At the next frozen round reclassify the extended
histories, rather than carrying forward their old classes.
The following estimate proves that each slice is small; the subgroup image and
all recorded full-color actions are checked directly.

\paragraph{Why the synchronized tests can use exact smaller answers.}\label{short:synchronized-actual-returns}
Freeze the actual parent, its invariant role list
\(\Omega\), and the inspected addressed data and
statuses of each test. Use its prescribed blockwise
or individual pin set of allowed maps. For a type check, test one
given map by equality of the complete frozen
records under its action. Check every full domain,
shape, ordered role, pin, qualified status and stored
value, including absence. This makes no new read or
lower call on their union. A pass supplies a true chart;
if a whole answer is required, use the complete same-scope
reference group of Section~\ref{short:reference-arrows},
obtaining it only by its old required comparison if
absent. The chart alone does not give the group.
If this fails, repeat the exact comparisons in order.

Start with the prescribed images of the marked points. Distinguish
ordered from setwise stabilizers. Reuse a completed answer only
on the same parent and
when every old literal clause is retained. Read the
whole stored answer through its actual reference maps
if needed. For a retained subconfiguration with
set of isomorphisms \(cA\) and stabilizers \(A,B\), sift extra prescribed
ordered pins \(a\mapsto b\), including all overlaps:
\(u(a)=c^{-1}(b)\) gives \(cuA_{(a)}\) and the pointwise
stabilizers \(A_{(a)},B_{(b)}\). A failed sift or certified
empty retained term excludes only the cross. For two
aligned exact archives on the same domains, under
verified \(H\le J\), the term \(cH\) is included in \(dJ\)
if \(d^{-1}c\in J\), and otherwise disjoint. Use the
smaller stabilizer only after inclusion in that operand.
Keep unresolved comparisons in their old
order. The argument uses only previously computed groups for which
all the original conditions are still present.

Replay in synchronized historical levels. First impose
all preceding clauses of the involved tests on the same
parent. The candidate maps transport each next recorded
domain, even when these domains overlap: they conjugate
its official \(H_\nu,K_\nu\), position orbits, kernels and
inspected sets. A narrower archive does not redefine them.
Check each full domain, shape, status and role separately.
Once every domain is transported by this same exact set of allowed maps,
compare the union of the level's fully qualified value
addresses on the original \(\Omega\) in one smaller query. Omit a value only
if already tested with the identical qualification, or on
both complete paired address orbits with agreeing constant
literal values. Use Section~\ref{short:whole-table-invariance}
where available. Then record every complete slice. This
does not give the individual or earlier stabilizers.

The bound below is \(O(th^2r q^{-3/4})|\Omega|\) per slice.
Even the union of \(m_0\) such slices is at most
\(q^{-1/2}|\Omega|\) at the standing floor, since
\(m_0,t,h,r=O(1+\delta^{-1})\). Thus the same prefix cap
and independent exact return requirements apply.

A true map with the stated block or single-test placement
preserves all these frozen records. Thus the replay and the
actual reference maps give the exact same-scope answers.
Use them for the independent lifts in the visibility proof
before adding any new slice. A terminal test contributes the
actual full-color subgroup proved above, not a choice of
status made by its generator words.

\paragraph{One packing estimate, including pair swaps.}
Let a family of \(M\) finite quotient actions of subgroups
of \(G\) have independent lifts for every subfamily of at most
\(2r\) actions in the intersection of their domains. A point
is affected if its stabilizer does not fill that quotient.
Suppose the affected sets have equal mass \(\epsilon\) in
a \(G\)-invariant probability on \(X\). On each affected orbit
choose a nowhere-zero function constant on quotient-kernel
orbits and centered on the whole orbit, and use zero elsewhere.
Thus the average over the quotient vanishes. Products for
distinct \(r\)-subsets are orthogonal in the counting inner
product: vary a factor used in just one, fixing the others.
A product is nonzero precisely when the corresponding affected
sets intersect. If \(s(x)\) counts affected memberships, then
\[
 \binom{\lfloor M\epsilon\rfloor}{r}
       \le\mathbb E\binom{s(x)}r\le|X|,\qquad
 M\epsilon\le 1+r+r|X|^{1/r}.
\]
The first inequality uses discrete convexity and the second
uses the dimension bound on nonzero orthogonal products.
For the last bound, if the upper argument of the binomial
coefficient is at least \(r\), each factor in the product formula
is at least that argument divided by \(r\). Take the \(r\)th root
and allow one for rounding. For a smaller argument the bound
already follows from rounding alone.
This applies to \(\lfloor q/\kappa\rfloor\) disjoint single
tests and bounds their affected mass by \(O(r q^{-3/4})\).

Fix now \(h\) disjoint tests \(I\) on the axis. The group
\(P_I\) permits permutations of these tests and even maps
relative to their fixed orderings, transporting their
histories. Write \(H_I\) for separate test fixation and \(K_I\)
for pointwise fixation of their letters. Simultaneous
placements give
\[
 P_I/K_I=T_0^I\rtimes\operatorname{Sym}(I),\qquad
 H_I/K_I=T_0^I.
\]
Indeed, the permitted placements realize the even actions
independently and realize every permutation of the tests.
The pointwise kernel acts trivially on both data, and fixing
the tests separately removes the permutation of the tests.
A physical point is bad if its \(K_I\)-orbit is smaller than
its \(P_I\)-orbit. For each pair \(a,b\in I\), \emph{fix all
other test letters pointwise} and allow both even actions and
the swap on \(a,b\). The quotient on this pair is the
single group \((T_0\times T_0)\rtimes C_2\). A point unaffected
for every such pair has in its \(P_I\)-stabilizer image all
these pair-supported quotients, which generate the entire
image; hence it is not bad. With \(h-2\) context tests fixed,
take \(M=\Theta(q)\) disjoint fresh pairs including \(a,b\).
Their affected masses agree by synchronized placements with
the context fixed. Up to \(2r\) such pairs lift independently
using at most \(h-2+4r\) tests, including the context: use
parent maps fixing its letters pointwise and preserving every
selected pair, with even internal orders relative to their prescribed
identifications and with all the test histories and statuses retained.
These lifts are counted, not enumerated. Apply
the packing bound to this one quotient for each pair and
sum over \(\binom h2\). The bad mass is \(O(h^2 r q^{-3/4})\).
No combination of separate inner and swap projections is needed.

\paragraph{Visibility on letters, then on tuples.}
An \(H_i\)-orbit on which \(K_i\) is not transitive is
already accounted for by the single-test affected bound.
On a remaining visible orbit \(D\) every element outside
\(K_i\) moves at least \(|D|/3\) points. Indeed choose one
of least support size \(u>0\), and a conjugate with
noncommuting quotient image (otherwise its normal closure
in \(T_0\) is abelian). Conjugate this second element by a
uniform \(K_i\)-element; the mean support intersection is
\(u^2/|D|\). The commutator is still outside \(K_i\) and
moves at most three times the intersection: except at that
intersection and its preimages under the two maps, their
two orders agree. This gives \(u\ge |D|/3\).

Choose \(I\) containing \(i\). If fewer than one third of
the points of \(D\) were bad, at least one good \(H_I\)-orbit
inside \(D\) would have pointwise kernel with trivial
projection to the \(i\)-factor: otherwise normal kernels
and their iterated commutator would yield an element fixing
all good points and moving the \(i\)-factor, a contradiction.
A good orbit is simultaneously a \(K_I\)- and \(P_I\)-orbit,
so factor transitivity makes the kernel projection trivial
on every factor. The three-point lemma gives on this orbit
a nonzero \(K_I\)-invariant function on triples centered
under every factor; extend it by zero on \(X^3\).
Synchronized placement transports such a function to
every \(h\)-subset of \(\lfloor q/\kappa\rfloor\) disjoint
tests. Two of them are orthogonal, by varying an exclusive
factor in the configuration on their union (\(\le2h\)
tests). This contradicts
\(\binom{\lfloor q/\kappa\rfloor}{h}>|X|^3\).
Thus every such visible orbit has at least a third bad
points. Invariant mass is uniform within an orbit. Combining
the bounds, visible letters have mass \(O(h^2r q^{-3/4})\)
for every invariant probability on \(X\). The ordered tuple
criterion above makes each visible position on the actual
tuple list contain a visible coordinate. Sum the letter bound
over the at most \(t\) coordinate positions,
using their invariant marginals. At \(q\ge N^\delta\)
this gives \(O(th^2r q^{-3/4})\le q^{-1/2}\) for the new
slice. This supplies the strict prefix decrease; the
geometric comparison of \(\binom{\lfloor q/\kappa\rfloor}h\)
with \(|X|^3\) follows from the displayed \(h=O(K/\log q)\)
and \(q\gg \kappa h\).

\paragraph{Returning a selected-color restriction.}
When a first nonconstant synchronized configuration color is
found, use that selected table and its prescribed roles.
In the parent set of allowed maps \(C\) for the oriented axes, use
Section~\ref{short:whole-table-invariance} on the images
of the full supplied lists and the actual coset representative
if present. Its return is only the specified \(C\)-condition.

Use Lemma~\ref{short:stable-pointed-palette} on the actual
selected tables and roles. Retain its common palette and
any prescribed unary or component rule for the local return.
Use the same parent status test, including all
old statuses, roles, the exit type and any selected palette
color name. A surviving strict
restriction restarts on its full preimage, keeping the
old kernel. An empty cross still leaves the required self-comparisons;
with no strict result the viable type is uniform by axis transitivity.

Catalogue the local objects before parity. A unary partition
uses named cell sizes; a component partition uses the counts
by prescribed type and size. Actual block bijections, all
within-block permutations and allowed equal-block swaps
supply the whole partition group. A nonsingleton block gives
both signs; discrete names give their unique chart. This is
only the necessary partition. For full color use the complete
parity-free subroutine on its literal data, roles and statuses.
Apply Section~\ref{short:reference-arrows} on the candidate
two-copy family, or independently on the two families of self-comparisons.

With actual reference \(g_i:r\to i\) and full \(H_r\), name
\((i,\epsilon)\) by its type and
\(\epsilon\operatorname{sgn}(g_i)\operatorname{sgn}(H_r)\).
The names match at \((i,\epsilon)\mapsto(j,e\epsilon)\)
exactly when \(g_jH_rg_i^{-1}\) contains sign \(e\).
Choose its map by a true reference automorphism of the needed
sign. The even automorphisms on \(i\) are
\(g_i(H_r\cap\operatorname{Alt})g_i^{-1}\).

For the unmarked stable \(s=1\) component exit, those labels
need no new comparison. The actual pair color in the already
tested status projects to the same stable empty-tuple color.
By the empty-pin case of Lemma~\ref{short:stable-pointed-palette},
it fixes the valencies and product constants, hence the
component color union and its common block size. The
components contain an edge, so both signs occur in their
partition group. Thus every surviving parent map already
matches the oriented partition type when there is no
additional block role to test. Use the components and
local lifts, not a copied component correspondence.

In other cases use the same parent table test on the common
fixed oriented-axis labels, not independently renamable
partitions. This includes any extra prescribed block role not
already forced by the status. Either way the local lifts and
the physical restriction still follow.

Use the joint alphabet pullback with the product of those
even local groups over \(1_C\). When a needed parent comparison
uses discrete name charts, its returned physical lifts
already give the allowed tuples: in those charts the tested
adjusted sign is even. This needs no further comparison.
Retain the chosen literal partition or complete selected
color. The corresponding transitivity of
\(\operatorname{Alt}(q)\) on letters, pairs or injective
\(t\)-tuples (\(t\le q-2\)) makes the restriction strict.
Restart the unfinished original query once on its full
physical preimage. A certified empty necessary cross does
not complete either original self-comparison.

\paragraph{Returning after all tests terminate.}
If there is no selected color and all tests have terminated,
each actual \(\kappa\)-set has its recorded subgroup of true
full-color automorphisms, with the full alternating action on that
set. Work separately in each copy. On axis \(j\) let \(F_j\)
be generated by these subgroups for its tests; preserving an
actual test set preserves its axis. To realize a 3-cycle on
a test with even action on the entire axis, square a recorded
lift of its inverse. Hence the even axis image of \(F_j\)
already realizes every even test permutation.
Two ordered six-tuples of distinct letters fit together in a
tested \(\kappa\)-set, with the existing sufficiently large
fixed \(\kappa\ge12\). Their assignment extends to an even
permutation of that set, using spare letters. Thus the even
image is six-transitive on the axis and shares all six-tuple
orbits with \(\operatorname{Alt}(q)\), including equality
patterns. By the six-orbit fact above it is the full alternating
group. Keep the old prescribed parent role and status tests
and their original strict or empty returns on the current set of allowed maps.
There is no new selected-color table or palette status here.

Let \(F=\langle F_j:j\in J\rangle\), and form its actual
alphabet image \(\rho(F)\), retaining physical generator words.
Here \(C\) is read on the oriented axis names of this image.
If a required \(C\)-action cannot be read there, use the
whole physical calculation. Write \(M=\rho(F\cap\ker C)\)
for the kernel in the image, without computing it separately.

The image \(M\) is subdirect in \(\operatorname{Alt}(q)^J\).
On axis \(j\), the even part of \(F_j\) projects onto
\(\operatorname{Alt}(q)\), and its intersection with \(\ker C\)
has normal image there. A trivial image would give
\(\operatorname{Alt}(q)\) as a section of \(C\), contrary
to the cap. A subdirect product of nonabelian simples
is a product of diagonal strips. On two distinct axes,
\(M\) has one orbit of size \(q^2\) if unlinked, and
orbits of sizes \(q,q(q-1)\) if linked, by 2-transitivity
and the natural linking bijection for \(q\ge12\).

Walk ordered pairs under \(\rho(F)\) once and read each
orbit on each ordered pair of axes. A connecting
word between two pairs there preserves the two axes and
normalizes \(M\), so it cannot mix its different-sized
orbits. Conversely \(M\) lies in \(\rho(F)\).
Thus the \(q\)-point reads between distinct axes are
exactly the link bijections. Read and check the common
letter columns from these actual pairs. The pair records
are polynomial and not new acted letters. Whole maps transport the defining
tests and hence these columns; their adjusted alphabet
actions agree throughout each matched strip.

For the old \(C\)-test put an equivalence on oriented
names: \((i,\epsilon)\) and \((j,\epsilon')\) agree
when their strip agrees and
\(\epsilon\sigma_i=\epsilon'\sigma_j\), with the actual
chart signs. The orientation involution pairs the two
classes of each strip, with no fixed class name. Preserving
this relation tests exactly strip transport and agreement
of the adjusted signs \(\sigma_j e\sigma_i\).
Use the common chart names, with only \(\{1,2\}\) sharing.
The allowed tuple is \(1\) or \((12)\) per strip by its
sign. The joint physical pullback has trivial alphabet
action over \(1_C\), but keeps the whole physical alphabet
kernel. This strict normalization excludes nonidentity
even strip motions.

For each strip sift its whole diagonal alternating
generators in \(\rho(F)\), identity elsewhere. Their
physical words give a true source automorphism group \(L\)
in \(\ker C\) with image \(M\). Keep the old calculation
if a chart or a sift is unavailable. Every true full
map can be normalized by one even motion per strip
from \(L\), not by the independent parent evens.
For the whole candidate query \(\mathcal Q\) this gives
\(\mathcal Q=\mathcal N L\) with \(\mathcal N\) its true
maps in the literal normalization.
Compare \(\mathcal N\) once and restore by
Section~\ref{short:completed-covers}, including each
independently required self-comparison. Keep the full physical normalized
answer, including true alphabet-invisible automorphisms. There are
no additional trials of alphabet images.

\subsection{Alternating degree and the number of recursive calls}

\paragraph{Inheritance of the alternating degree bound.}
If a finite permutation group of degree \(d\) has a nonabelian
simple section \(H/M\), that simple group has a faithful action
of degree at most \(d\). Indeed, if \(H\) is intransitive and
every orbit kernel surjects onto \(H/M\), their iterated
commutator still surjects and is in their trivial intersection.
So an orbit kernel is killed and the section occurs on that
orbit. If \(H\) is transitive and \(M\) is transitive,
\(H_y\) maps onto the section and acts on the other \(d-1\)
letters. If \(M\) is not transitive, the nontrivial action on
the \(M\)-orbits is a faithful action of the simple quotient.
These alternatives induct on \(d\). A simple section of a
group with a normal kernel and quotient already occurs in
one of the two: intersect its numerator with the normal
kernel, and the image in the simple section is trivial or
full. This proves inheritance under extensions, and
subgroups and quotients give it directly from the definition.

For \(H\le G\) of index at most \(I\), a simple section
\(S=L/M\) of \(G\) has \(T=(H\cap L)M/M\) of index
at most \(I\) in \(S\). Each section of \(T\) occurs in
\(H\). If \(P=\prod_i S_i\le S\) is a product of simple
groups forbidden as sections of \(H\), every projection
of \(T\cap P\) is proper. Thus
\(I\ge[P:T\cap P]\ge\prod_i\mu(S_i)\), with \(\mu\) the
least proper subgroup index. For \(\operatorname{Alt}(a)\),
\(a\ge5\), this index is \(a\), by its natural action and
the same order bound.

In particular the alternating degree of any section on the
initial \(N\) letters is at most \(N\): a faithful action of
\(\operatorname{Alt}(r)\), \(r\ge5\), has degree at least \(r\)
by the order bound. Every subsequent local set of allowed maps lowers
this hereditary cap, and restrictions never increase it.
Thus \(q\le N\). The faithful domains and completed child
returns are those of Section~\ref{short:forced-query-position}.

\paragraph{Comparisons with a distinguished root.}\label{short:direct-rooted-distance}
Keep the prescribed root, earlier fixed roles and the
original eligible target images. Use the whole occurrence
rounds below on their old capped set of allowed maps. Complete the required
original color or adjacency and roles, not just a partition
by distances. Do not introduce new rooted trials elsewhere.

\paragraph{Removing the temporary point in a component.}
\label{short:component-unpointing}
In a connected local graph on at most \(q\) actual points, of
maximum degree \(\Delta\), the point stabilizer has cap at most
\(\Delta\): successive pointwise stabilizers of balls act on the
next layer through the product of neighbor actions of fixed old
points, and the last kernel is trivial. For each old
eligible root trial use Section~\ref{short:direct-rooted-distance}
on the original local graph, with neighbor sizes at most
\(\Delta\) and the original roles. An unpointed query chooses
one actual eligible source point and tests its full old
target image list. Merge by Section~\ref{short:completed-covers}
only after the original predicates pass. A prescribed root stays
fixed for its comparison. Compute the required self-comparisons as well.

The unpointed component bound is used for the intermediate-degree
construction of Appendix~\ref{app:D}, where
\(\Delta\le q/(32B)\). The scale assumption gives \(q>16B^2\)
and \(q/B>20\). If the component group had a section
\(\Alt(\ell)\), \(\ell>q/B\), that section would contain a product
of two alternating groups on disjoint sets of
\(r=\lfloor\ell/2\rfloor\) letters each. Now
\(r>q/(4B)\), so \(r\ge5\), \(r>\Delta\) and \(r^2>q\).
The section-index bound applied to the point stabilizer gives
index at least \(r^2\), contradicting the component size. Thus the
unpointed group has alternating degree at most \(q/B\). Adjoining
permutations of equal components preserves this bound since there
are at most \(q/B\) components in this construction. In the separate
low-degree case, where valency can be as large as \(q/B\), it is
the rooted comparison that uses the degree bound. The rooted answers
are merged only after the full selected-color test.

The new local construction below either returns an exact terminal
answer, gives the branchless intrinsic partition restriction, or
uses independent fresh calls of cap at most \(q/B\), on at most
\(q^2\) active letters. All actual calls on a layer or component finish
before any further constraint uses their answer. There are at most
\(q^{O(t+1)}\) such calls, with an absolute exponent. In particular the
new construction preserves the bound on the outer calls.
The faithful action has degree at most \(N^2\) by
Section~\ref{short:forced-query-position}, so strict continuation
chains have length at most \(\log((N^2)!)\).
Prefixes keep subsets of \(N^{O(1)}\) existing positions, so there
are \(O(1+\delta^{-1})\) prefixes between fresh calls; and each fresh
edge drops the cap by a factor at least \(B\). At one level
\(q^{O(t+1)}\) pack and table entries, decoder work and all
independent tests have size \(N^{O(1)}\). Thus the log number of
external nodes is
\[
 O_A\!\left(K(1+\delta^{-1})(1+K/\log B)\right)
       =O_A(K^2/x).
\]
To obtain the last estimate, expand the product. Its mixed
term is bounded as claimed because \(\delta\log B\) is at
least \(x\) by the definition of \(B\). The terms with just
one depth factor fit the same bound since \(K\) dominates
the fixed polynomial in \(x\) at the chosen threshold.
Branches inside a completed terminal contribute to its own cost.

\section{Local colorings and the two reductions on small alphabets}
\label{app:D}

We start with a nonconstant coloring of ordered tuples on one
alphabet. An additional choice of a point can reveal a partition
of the remaining letters. Any map found with the point fixed must
therefore be returned with its hypothesis on the image of that
point. We keep the choices on both sides in one refinement so that
equal colors have the same meaning for every choice.

The first reductions use the components and neighborhoods of
the resulting binary relations. When these reductions fail, we
encode the letters by rows of a matrix. A short list of columns
may distinguish the rows. In the other case the correlations of
the rows give a relation with few completions per pair. Several
pairs may yield the same letter. The comparison on occurrences
below enforces exactly these coincidences before we return to
letters. Section~\ref{short:outer-handoff} specifies which group
and which relations enter the next comparison.

\subsection{Entering the local comparison}
\label{short:selected-entry-coverage}

\begin{lemma}[Stable colors after fixing a prefix]\label{short:stable-pointed-palette}
Let a selected axis carry a nonconstant color of injective ordered
\(t\)-tuples. Prepare all ordered tuples through length
\(t+3\), on each involved axis in each copy, with a common palette.
There is a deterministic refinement at cost \(q^{O(t+1)}\) per axis
pair (and polynomial overhead in the number of actual axes) with
the following consequences. Either the intrinsic unary or
component restriction is available, or the actual, possibly pointed,
remainders below have the indicated genuine coherent algebras.
In the imprimitive pointed case the small-block completion law is
exact. These statements precede any positive comparison between the two objects.
\end{lemma}
\begin{proof}
Record equality, the original values and prescribed roles.
Use labeled arcs for the old elementary reads on actual
tuples: adjacent swaps, deleting the last position and
appending one letter. Start all initial color cells pending.
Pop one pending cell \(S\) and split each cell by its complete
vector of labeled outgoing counts into the frozen \(S\),
using the incoming arc lists. Replace a split pending cell
by all its pieces; for any other split enqueue all but a
largest piece. Use the common literal names and count
vectors to order the splits and ties, not vertex numbers.

Indicators of processed splitters and pending cells span
all current cell indicators: recover an omitted largest
piece by subtraction from its parent. At exhaustion counts
into every final cell are constant on each cell. Conversely
each old stable class survives every split, since counts
into a union of old stable classes are constant there.
Thus this computes the same coarsest stable equality.

These elementary reads give the same stable equality as
inspecting all ordered sublists. Swaps and deletion can put
any distinct selected coordinates in order and remove the rest.
To repeat a coordinate, the unique extension appending its
actual value has its color determined by the extension histogram:
that extension is singled out by equality with the indicated
coordinate. First keep one copy of each required coordinate,
then append repetitions without exceeding the permitted length
and reorder. Thus at a fixed point the elementary reads
determine every sublist color. Conversely they are among the
all-sublists reads, with the same extension histograms.
The two criteria have the same coarsest stable refinement.

Keep this one palette and its common deterministic order on
the same selected tables, axes and roles. Pointed reads are
slices of its tuples, not a separately renamed
refinement. Changed inputs require a new palette.
With \(M\) actual tuples there are \(O((t+1)M)\) arcs:
each longer tuple is one extension of its prefix.
Count touched predecessors with an implicit zero part.
After a tuple's pending piece is processed, its next enqueue
is into a piece of at most half that size; replacing a
pending piece alone does not process it. Thus each tuple
occurs in logarithmically many processed splitters, within
the same cost. Use one palette for every comparison of the same data.
A true map transports the common palette. Iterating extension counts shows that
the number of continuations with any specified longer color
depends only on the starting color.

For any fixed ordered pins \(p\), with \(|p|\le t\), use the
pair colors of \((p,i,j)\) on their remaining letters. In the
homogeneous cases below the diagonal is one color. These
pair-color matrices contain the identity and are closed under
transpose. For two such colors \(a,b\), the \((i,j)\) entry of
their product counts the \(z\) with colors \(a,b\) at
\((p,i,z),(p,z,j)\). It is a sum of extension counts of
\((p,i,j,z)\) and is constant on the color of \((p,i,j)\).
This proves closure under ordinary matrix multiplication.
Thus row valencies, column valencies, and powers of an
intrinsic adjacency matrix are read in the same algebra.
For equal-colored pins these structure constants and
nonzero colors are the same (successive extension counts).
For the same prescribed symmetric union \(A\) of pair colors,
the support of \(I+A+\cdots+A^{m'-1}\) is the component
equivalence on its \(m'\) actual points. Equal-colored pins
have the same \(m'\) and the same product coefficients, so
connectivity and this support use the same color names.
Test once and, if disconnected, record the union of
component pair-color names on one actual representative per
equal-color pin family and prescribed role. On another such pin,
read this union in its own actual pair table. Do not copy the
representative's component names or points. In the homogeneous
case the squared equivalence matrix gives the constant physical
component size on the diagonal.

Let \(s<t\) be the last length with constant injective color.
If \(s=0\), use the named unary color partition. If \(s=1\),
use the first nonempty off-diagonal color in the common
refined palette order whose symmetrization is disconnected.
Its components give the intrinsic restriction. If none is
disconnected, the homogeneous pair coloring is primitive
in the required sense, with no extra pin.

If \(s\ge2\), use one ordered source prefix \(p\) of
length \(s-2\), and try its target images. On the
unpointed remainder \(Q\), distinct ordered pairs have one
color. At any \(z\in Q\), the pair coloring with pins
\((p,z)\) on \(Q\setminus\{z\}\) has constant diagonal and
nonconstant off-diagonal. Indeed all injective \((s-1)\)-prefixes
have the same extension counts through two more letters;
the different injective \((s+1)\)-colors occur and therefore
occur over every such prefix. Its structure constants are
the same at every \(z\). In the primitive case pin one more
actual source point \(z\) and use the pointed primitive remainder
as \(Q\) for the following scalar comparison. Otherwise take
the first disconnected color by the common palette order for the
pin family, and read its recorded color union at each actual \(z\).
This gives that \(z\)'s literal equivalence \(E_z\) on
\(Q\setminus\{z\}\), with
\(b_0\) classes of size \(m\) where \(b_0m=v-1\), \(v=|Q|\),
and \(b_0,m\ge2\). The role or color of this rule is recorded
among the parent statuses; it is not a guessed correspondence.

If both \(m,b_0\le q/B\), pin \(z\) and use the genuine
class wreath constraint as a fresh set of allowed maps. Its cap is at most
\(q/B\) by its base and top degrees. The new comparison
imposes the whole remaining selected color on that set of allowed maps.
Otherwise \(b_0>q/B\) or \(m>q/B\), exclusively at the
standing floor \(q>B^2\). For distinct \(y,y'\), whether
\(yE_z y'\) is decided by the common color of \((p,z,y,y')\).
The number of different \(z\) satisfying it is consequently
constant across the distinct unpointed pairs, by extension
counts. Summing over \(y'\ne y\) gives \((v-1)(m-1)\),
so the count is precisely \(m-1\). If \(b_0>q/B\) then
\(m<B\). In this case take
\[
 w(x,y,z)=\frac{[yE_xz]+[xE_yz]+[xE_zy]}{3(m-1)}
 \quad(x,y,z\text{ distinct}),
\]
with \(w(x,x,x)=1\) and other repeated entries zero.
At a prescribed distinct input pair each of the three
summands has exactly \(m-1\) completions, by the just-proved
count and the two fixed classes. Marginal sums are one,
the law is symmetric, and there are at most \(3(m-1)\)
positive completions per pair (the bound \(6(m-1)\) also
suffices). Use this exact-weight input to the common closure.
When \(m>q/B\), use the unpointed \(Q\), its coherent one-color
pair algebra, and the prescribed pointed equivalences.
In either remaining case \(v=q-O(t)\). All refinements and
choices are deterministic on the source; target choices
are tried only for prescribed source pins, on their actual
domains. No selected-color map has yet been asserted.
\end{proof}

\paragraph{Whole returns from addressed copies.}\label{short:address-copy-return}
Keep the old set of allowed maps, ordered input addresses, local data and
padding of the caller. An output has its genuine occurrence at
its address; the output is not an entering slot name.
On known points and nonnull copies let \(\pi_i\) be identity on
the known points and send a copy to its actual output. Its range is
the reached physical set, not an assertion of full coverage.

After a cover map \(g:i\to j\) passes the prescribed address, null,
alias and other tests, put
\(\bar g(\pi_i z)=\pi_j(gz)\). Tested equality, including equality
with known points, and the inverse give one physical bijection.
Keep any separately requested old roles. For a complete
physical table use the full ordered syntactic addresses on
the actual cover letters, with the original roles and qualifiers,
and a distinct blank where the decoded tuple is not an entry.
These addresses are forced before endpoint equality; do not
choose a representative of an untested alias. Surjectivity
onto the required physical domain makes this full pullback
equivalent to the original table after the equality and inverse
checks. If the same literal set of allowed maps admits every such predicate
and no exact intermediate result is needed separately, test
them together. Read the coset representative and both exact
automorphism generator lists by this formula; first restore any
tested cover lifts and kernels and undo normalizations in their
own coordinates. Only the kernel invisible on the requested
returns is discarded.

A value already proved to be an equivariant read of
complete literal data needs no second equality test
when those data are imposed in the same comparison.
An actual map carrying the full data carries the read
by the very same rule on its transported addresses.
Omit only that repeated value test. Keep the original
domains, actions on addresses, roles, marks and aliases,
and every independent test and requested result.

For independent local extensions a physical map preserving the
prescribed data sends an occupied copy \((a,y)\) to \((ga,gy)\).
It uses the exact local coset in the neighbor comparison and the
stated independent slot bijections in a raw round, with compatible
padding in its actual fibers and roles. This gives the converse
on those independent sets of allowed maps, not on arbitrary separate projections.
With a coupled set of allowed maps use descent only after its full joint tests.
Reading one actual occurrence per class for an already completed
map, on existing explicit data, adds no comparison or addresses.

In a supplied exact local set of allowed maps, whole source transpositions
through one point of \(C\), supported only on \(C\),
give its supported symmetric group. If a whole map \(f\)
carries \(C\) onto \(C'\), prescribe \(b:C\to C'\)
by precomposing \(f\) with the source automorphism
\((f|_C)^{-1}b\) supported on \(C\).
Images outside \(C\) stay fixed; \(b\) must respect any
images already prescribed inside \(C\). Disjoint classes
can be corrected together. A comparison between the two objects needs only
these source automorphisms; an independent self-comparison uses its
own source. A projected class image does not certify support.

\paragraph{Reduction by a small strongly connected component.}
Use the actual homogeneous coherent pair coloring on the primitive
remainder, or the one-color unpointed pair coloring in the case
\(m>q/B\). Extension counts give the coherent matrix algebra and
all valencies. A nonempty union of off-diagonal colors is strongly
connected: each color has equal in- and out-degree, so no arcs join
distinct strongly connected components, and a disconnected color
union would fail the primitive test. For a nonempty
off-diagonal color of valency \(\le q/B\), use its actual
out-neighbor sets and their allowed bijections. Use the
prescribed root or choose one source root, and try
only its old eligible images. Grow by actual neighbors
from the held data, using the whole occurrence test below.
The medium-component exit uses this same outer sweep
with its own actual local graph comparisons.
\paragraph{Candidates at the frontier.}
In the original rooted propagation keep the exact reached
set of allowed maps and prescribed local graphs on the transported neighbor
colors. Use the complete local cosets and original
restriction by their types. For a small neighbor set of
size at most \(q/B\) the old arbitrary-bijection cover
suffices when all pending graph and role tests enter its
literal comparison. Require the actual reached generators
on both sides and coset representative to transport the
candidate types. Keep the original exact type preparation
if needed, not a negative from a failed chart. Retain
independently required local exact results.

Use one actual template and charts \(d_z\) for each
transported type of copy. The charts are from the exact
local references or actual shape partitions, respectively.
Lift each reached generator \(a\) on a copy at \(z\) by
\(d_{az}d_z^{-1}\), and use the same rule for the coset representative. In either set of allowed maps verify these lifts on the
prescribed copy addresses and actual role actions of each
generator and the coset representative. If the charts
cannot realize them, keep the old comparison. The charts
cancel under composition, so
adjoining the independent template groups gives the entire
candidate extension, with exactly their product over the
identity. Its cap is at most \(q/B\). These are the old
reached letters and at most one actual occurrence per
center and neighbor, at most \(v^2\) letters in \(v\) rounds.
The charts are not additional marked roles.

Use a cover only when the old literal occurrence comparison
admits all these tests on its same alphabet. A graph bit at
\(z\) is read at the ordered pair \(((z,x),(z,y))\), not on
another acted letter. Impose every pending local graph,
role, pin and history predicate with the original occurrence
tests in that call. A true physical map lifts by
\((z,y)\mapsto(gz,gy)\); every pass reads back by Section~\ref{short:address-copy-return}. No separate
local comparisons are needed merely to make a covering
set of allowed maps, and no independently required local result is
inferred from this stricter joint test.

When these letters cover the whole remaining alphabet,
include the full selected table in the same admitted
pullback, without a second comparison. If a separate
intermediate answer is required, keep the old comparisons.
Apply the derived-read rule of Section~\ref{short:address-copy-return}
to a common palette bit only after its complete literal
base, including roles, equality and pins, is imposed here.
The actual alias readback sends \((z,y)\) to \((gz,gy)\),
so every refinement round is transported. Keep all other
predicates and independently required outputs.

Now assume all nontrivial pair colors have valency \(>v/b\),
where \(b=8B\). Put \(b'=4b^2\). A symmetric graph at anchor \(z\)
defined by anchored triple colors is biregular between any two
endpoint cells (including one cell against itself), by extension
counts. If a directed cell degree lies in \([b',v/b']\), the reverse
degree lies in \([b'/b,bv/b']\). On the union of the two cells,
the corresponding graph has maximum degree
\(\Delta\le bv/b'\le q/(32B)\) and at most \(q/B\) connected
components by its minimum degree.

Compare these components with their original roles
and marks by Section~\ref{short:component-unpointing}.
The pointed calls use physical neighbors of size at most
\(\Delta\); they do not assume the unpointed group as a
set of allowed maps. Merge all eligible rooted terms and catalogue the
whole component types with their actual reference maps.
Their full groups and the same-type component swaps give
the exact old local graph cosets. The component cap proof
and component-count bound certify this candidate action.
Use it in the same rooted propagation. Keep both
stabilizers even when type counts differ or the cross is empty.
The original polynomial number of local calls suffices.

\subsection{Distinguishing rows and constructing an anchored distribution}

In the primitive case take an off-diagonal directed color of
valency \(d\le v/2\), and for uniform \(c\in Q\) put
\(Z_i(c)=[(i,c)\text{ has that color}]-d/v\).
In the remaining pointed-imprimitive case \(m>q/B\), take a uniform
center \(z\) and a uniform subset of the \(b_0<B\) classes of \(E_z\).
Let \(Z_i\) be its membership bit (zero at \(z\)) centered by the
mean across rows. This is a transported domain of \(v2^{b_0}
\le q^2\) columns; subsets do not use an ordering of classes.
For each distinct pair of rows, the uncentered bits disagree with
probability at least \((v-m-1)/(2v)\ge1/8\). In both cases
\(|Z_i|\le1\) and \(\sum_i Z_i=0\).

For \(r=2,4\), sum the product of the \(r\) integers
\(a_j=vZ_{i_j}\) at the ordered row positions, including
repetitions. Divide by \(v^r\) times the number of scalar columns.
In the primitive case the one-letter extension by \(c\) fixes
\(a_j=v[(i_j,c)\text{ has the color}]-d\).
In the block case, an extension by \(z\) identifies the row positions
equal to \(z\) and the \(s\) classes of \(E_z\) touched by the others.
For each inclusion assignment to these classes and each count \(h\)
of other included classes, use multiplicity \(\binom{b_0-s}{h}\).
Writing \(e\) for the total number of included classes and \(\beta_j\)
for the membership bit (zero at \(z\)), use \(a_j=v\beta_j-me\).
Multiply these contributions by the actual one-letter extension
counts. No class order is used. The pinned prefix has length at most
\(t-2\), so all \(r\) positions and the extension are in range.
The counts and products have \(O(\log q)\) bits on the stated
column domains. In particular the second moments give a Gram
matrix \(M\) in the coherent pair algebra. Its diagonal is at least
\(\lambda=(16b)^{-1}\), using primitive variance or the constant
diagonal and imprimitive separation.

For any centered matrix in the coherent algebra, nonzero spectral
projections of its product with its transpose belong to the algebra.
Such a projection, of rank \(r\), has constant diagonal, rows
orthogonal to the all-ones vector, and distinct rows: row equality
would otherwise be a nontrivial intrinsic equivalence of pair
colors. It cannot equate all rows, since it annihilates all ones.
Its rows have at most \(b\) distinct off-diagonal inner products.
For each row \(u\), the polynomial
\(\prod_\theta(\langle u,X\rangle-\theta)\), over these off-diagonal
values, vanishes on the other rows and not on \(u\). The resulting
\(v\) delta functions give
\(v\le\binom{r+b}{b}\le(r+b+1)^b\); hence \(r\ge v^{1/b}/2\)
at the floors used here. For \(M\) the trace is at most \(v\),
so \(\|M\|\le2v^{1-1/b}\). With every nontrivial color having
valency \(>v/b\), the diagonal of \(M^2\) now gives, for \(i\ne j\),
\[
 |M_{ij}|\le (2b)^{1/2}v^{-1/(2b)}.                         \tag{D1}
\]
Indeed the squared norm of a row is at most the spectral norm
times the corresponding diagonal entry, by positivity of the
Gram matrix. That diagonal entry is at most one. The chosen
off-diagonal entry occurs more than \(v/b\) times in the row,
so dividing by its multiplicity and taking a square root gives
the estimate.
In particular squared row separation is at least \(\lambda\).

Put \(n=2^{\lceil6\log(q+2)\rceil}\), \(\beta=\lambda/16\),
\(r_0=\beta/x\), \(a_0=r_0/8\),
\(u=(r_0/x)/(10^4(1+\lceil\log(2/\lambda)\rceil))\), and
\(\tau=2^{-\lceil32/(\lambda u)\rceil}\).
Call a quartet with \(i\ne j\) and \(k\ne l\) heavy if
\(|\mathbb E Z_iZ_jZ_kZ_l|>\tau\).
Put \(J=\lceil2/\tau^2\rceil\).
Any three roles admit at most \(J\) heavy completions, including
when they repeat. Indeed the corresponding product \(f\) has norm
at most one. If \(d'\) rows have \(|\langle f,Z_i\rangle|>\tau\),
the signed sum of those rows has squared norm at most
\(d'+(d')^2\tau^2/4\) by (D1). Cauchy--Schwarz implies \(d'<J\).

\paragraph{Selecting the source observations.}\label{short:finite-source-selector}
Given current source records and a finite list of actual readings,
suppose one distribution on that list leaves each record surviving
with probability at most \(\theta\). Scanning the list for a minimum
survivor count leaves at most a \(\theta\) fraction, by summing the
indicator expectations. The distribution proves the bound; it is
not sampled or tested. A common conditional distribution on any
nonempty supported sublist suffices. Repeating the scan multiplies
these bounds on the successive remaining lists.

For a fixed source list of actual readings or roots, try all
eligible target lists in its ordered roles. Retain equality of
actual addresses, repeated entries, known overlaps and prescribed
correspondences. A genuine map transports the literal data and
supplies one of these lists; the target need not minimize the
source rule or choose any preferred list of its own. This covers
the candidates, not the final predicate. Each use still makes its
specified whole comparison.

\paragraph{Sparse decoder.}
Suppose there are at most \(v^2n^{a_0}\) heavy quartets. Replace
each scalar reading by its binary sign against the midpoints of
a fixed rational grid of \(\lceil16/\lambda\rceil\) equal
intervals on \([-1,1]\), with a fixed sign at equality. The resulting sign
columns have row separation at least \(\beta\), since
\(\mathbb E|Z_i-Z_j|\ge\mathbb E(Z_i-Z_j)^2/2\).
All scalar and sign columns number at most \(n\).
Use Section~\ref{short:finite-source-selector} on the heavy
quartets whose two pairs still lie in cells. A random actual
sign read separates the first pair with probability at least \(\beta\),
so the whole-quartet survival bound is \(1-\beta\).
Scan the actual sign columns and refine the cells by the
chosen sign.
After \(\lceil(\log n)/x\rceil\) such reads the number is at
most \(v^2n^{a_0}(1-\beta)^{\lceil(\log n)/x\rceil}
\le v^2n^{-7r_0/8}\). Freeze these named cells on the source.

In a block of \(\ell=\lceil u\log n\rceil\) actual scalar
samples, write \(w_i(I)=\prod_{j\in I}Z_i(j)\) for
\(|I|=l=\lfloor\lambda\ell/4\rfloor\). On each named cell
replace the list of \(\langle S,w(I)\rangle\) by \(G_CS\).
With integers \(a_i(j)=vZ_i(j)\), compute
\[
 G_C(i,i')=[T^l]\prod_{j\le\ell}(1+a_i(j)a_{i'}(j)T)
          \quad(i,i'\in C)
\]
by multiplication truncated at \(l\). This is the sum of
the scaled witness outer products, whose common kernel
is the Gram kernel by the sum of squares. For paired
keys at the same old sizes and ordered sample roles,
use the disjoint union of the matching actual cells and
extend each sign column by zero on the other side.
Re-key both sides together, not by independent matrices.
This preserves precisely all old profile equalities.
Concatenate keys over the chosen blocks. Entries have
\(O(1+\ell+l\log v)\) bits, and the polynomial calculation
adds no acted letters.

For the estimate take independent actual scalar samples.
If two columns have equal block keys, their half-difference
\(f_i\) satisfies, for each \(I\),
\[
 0=\sum_i f_i^2w_i(I)^2+V_I,\qquad
 V_I=\sum_{i\ne j\ \mathrm{in\ the\ same\ cell}}
             f_if_jw_i(I)w_j(I).
\]
For the first equality, square the vanishing inner product in
each cell and sum over the cells. The diagonal terms give the
first sum. The second equality collects all ordered pairs of
different rows in the same cell.
Independence bounds \(\mathbb E V_I^2\) by
\(v^2n^{-7r_0/8}+v^4\tau^l\), and averaging over \(I\)
gives the same second-moment bound on \(\overline V\)
by Jensen. Thus \(|\overline V|>v n^{-r_0/4}\) has
probability at most \(n^{-r_0/3}\): Markov gives
\(n^{-3r_0/8}+v^2n^{r_0/2}\tau^l\), with \(\tau^l\le n^{-4}\).

For one random block let \(E\) be the event that at most
\(v n^{-d_1}\) rows have fewer than \(l\) samples with
\(Z_i^2\ge\lambda/2\), where \(d_1=\lambda u/64\).
The binomial lower-tail bound and Markov give
\(\Pr(E)>3/4\), since each row has this inequality with
probability at least \(\lambda/2\) per sample.
Call an actual pair of sign columns far if its row distance
is at least \(v n^{-d_1/2}\). On \(E\), for a far pair its
diagonal sums over \(I\) add to at least
\(v n^{-d_1/2}(\lambda/2)^l/2>2^\ell v n^{-r_0/4}\).
Dividing by \(\binom{\ell}{l}\) leaves more than
\(v n^{-r_0/4}\), so on the good event for \(\overline V\)
the average identity fails and the keys differ.

Consequently, conditional on \(E\), any remaining far pair
has equal profiles after this block with probability at most
\((4/3)n^{-r_0/3}\le n^{-r_0/4}\) at the standing floor.
Use Section~\ref{short:finite-source-selector} on the far pairs
still equal in the accumulated profiles. Permuting a block
leaves its profile equality unchanged. Scan the actual scalar
multisets with multiplicity, one fixed ordering per multiset,
and no filter \(E\). Keep that order for its later target trials. Repeat \(b_1=\lceil40/r_0\rceil\) times. At most \(n^2n^{-b_1r_0/4}<1\) far pairs remain in
one complete profile class. The exact test for distance \(D\) is
\(D^s n^a\ge v^s\) for \(d_1/2=a/s\). Its exact integer
size is polynomial in \(q\) at (D4), since
\(d_1/2=1/(2^{19}\cdot10^4 b^2x^2(1+\lceil\log(2/\lambda)\rceil))\).
There are at most \(b_1n^\ell\) such trials with polynomial
work per block, not a product of source choice lists.

Group sign columns by their profile. Give each row its modal
sign on each profile class, with a fixed sign tie rule. Averaged
over the actual sign-column distribution, replacing each class
by any one of its members makes fewer than \(v n^{-d_1/2}\)
errors summed over rows, by the established pair guarantee
inside each class. Modal signs minimize this weighted error.
Because full signs of two rows differ with probability at
least \(\beta\), rows of error \(<\beta/4\) have distinct
modal names among themselves. Each nonsingleton modal name
can therefore discard at most one good row per discarded
bad row. The loss is at most \(8v n^{-d_1/2}/\beta<\lambda v/8\).
Transport the fixed sign and scalar list by
Section~\ref{short:finite-source-selector} on its column
addresses, with the ordered roles and repeats. Re-key both
operands jointly on these paired lists. In the block
case a scalar entry is a center and a subset of its true
classes, with no chosen order of classes. The list has length
at most \(2(\log n)/x+O(1+1/r_0)\) and at most \(n\) choices
per entry. A genuine map transports the modal profile
dictionary and singleton names along its list. Discard
a trial if the named partitions disagree on the prescribed data.

For the primitive scalar column, two source rows differ on
at least \(\lambda v\) actual tests of the selected binary
color, since the squared difference of the two \(Z\)-rows
is that binary disagreement. Fewer than \(\lambda v/8\)
columns have been omitted, so the tests on the matched
physical letters distinguish all as-yet unmatched rows.
For the block scalar column and distinct \(y,y'\), at least
\(v-m-1\) actual centers away from \(y,y'\) do not identify the
rows; their \(E_z\)-classes of the two rows differ.
Some such center was matched, since \(m\le(v-1)/2\). Each
class at that center has a matched vertex, since
\(m>q/B>\lambda v/8\). The tests \(yE_z w\) on
matched \(z,w\) therefore distinguish these two rows.
Thus each surviving tuple admits at most one original
permutation, recovered by these finite signatures. Test the complete original coloring and check
membership in each prescribed set of allowed maps. Merge all successes; perform the same exact
self-comparisons independently when required, including
after a negative cross. No additional entropy recursion
or projected answer is used in this exit.

\paragraph{Dense anchored law.}
Otherwise count the distinct heavy quartets by stored
extension sums. Discard repeated positions by equality: each of the six repeated
pairs costs at most \(v^2J\) by the completion bound.
The symmetric remaining \(\mathcal H\) has size
\(>v^2n^{a_0}/2\). Keep the original source anchor
\(z\) and its tried target image. At that anchor put
\[
 d_z(i,j)=|\{k:\mathcal H(z,i,j,k)\}|,\qquad
 M_0=\sum_{i,j}d_z(i,j).
\]
Thus \(d_z\) counts completions of one pair at the anchor and
\(M_0\) counts the resulting ordered triples, each according to
its first two entries.
Write \(p\) here for the complete earlier pinned prefix.
Use the stored \((p,z)\)-slice of the common palette.
Threshold the one-step sums \(d_z\) on the ordered
pair colors to get the masks \(d_z>0\) and \(d_z>2bb'M_0/v^2\). Read directed degrees on the same old endpoint cells by
extension counts in the old order. Form an actual graph
only for a triggered intermediate-degree exit.

Otherwise the first mask has a degree \(>v/b'\), since
by homogeneity it has \(>vn^{a_0}/(2J)>vbb'\) ordered
pairs. Its cell has size \(>v/b\), giving
\(M_0\ge v^2/(bb')\). The original vertex degree is
\(\le bM_0/v\). The second mask then has row degrees
\(<v/(2b')\) and, without the intermediate exit, each
directed cell degree is \(<b'\). Remove triples using any
of its pairs. This costs at most \(3vbb'J\le M_0/4\).

For the remaining relation, with a union of endpoint colors
retained in all three roles, compute a vertex degree by the
two successive extension sums on accepted triple colors.
It is constant on each old endpoint color. Delete all cells
below \(M_0/(12v)\) simultaneously, recomputing on the
retained cells at each round. This is exactly the old
vertex peeling, with total further loss at most
\(3v\cdot M_0/(12v)=M_0/4\). Use the masks again only at equal
\((p,z)\)-prefix colors of the same complete palette, roles and rule.
For each tried anchor read the surviving triples on its
actual vertices, not on a quotient of colors. The held
anchor remains a correspondence. The uniform law on the
surviving raw triples \(\mathcal R\) on \(V\) has marginal
\(\pi\) and pair mass at most \(4bb'/v^2\), hence
\[
 (12v)^{-1}\le\pi(i)\le2b/v,\qquad
 \Pr(i,j)/(\pi(i)\pi(j))\le G_0:=576 b b'.                  \tag{D2}
\]
The lower marginal bound uses the final minimum degree and
the original triple count. The upper bound uses the original
maximum degree and the fact that at least half the triples
survive. Dividing the pair-mass bound by the product of two
lower marginal bounds gives the third inequality and the
displayed choice of \(G_0\). Deletions preserve the bound \(J\)
on the number of completions per pair.

Let \(R\) be the current symmetric triple law of marginal
\(\pi\), with pair transition \(Q\). An actual marker \(c\)
has reversible move
\[
 M_c(i,j)=\frac{R(i,c,j)}{2G_0\pi(i)\pi(c)}\quad(i\ne j),
\]
with the missing mass on the diagonal. The off-diagonal
sums are at most \(1/2\); \(2M_c-I\) is reversible stochastic
and \(0\le M_c\le I\). Applying the move independently in
all three roles preserves \(\pi\); the transition \(M_cQM_c\) has density at
most \(G_0\) by reversible averaging.

At each step put \(r_i(j)=Q(i,j)/\pi(j)\), the density of
the current transition row relative to the marginal, and compute
\(D_{ij}=\|r_i-r_j\|_{L^2(\pi)}^2\), the squared distance
between two such densities. Use this one distance matrix for all
candidate markers at the current step. Stop when
\(\mathbb E_{\pi Q}D_{ij}\le\epsilon^3\), the required bound
on the mean squared distance.
Otherwise accumulate
\[
 S_c=\frac{\sum_{i,j}R(i,c,j)D_{ij}}{4G_0\pi(c)}
\]
for each marker, using the current triple law and including
repeated positions. This is the Dirichlet form for the row
densities, obtained by substituting the off-diagonal transition
probabilities above. Choose one maximizing marker by the fixed
source order and apply its move. Recompute the rows and distances
for the new law.

To see the decrease, right multiplication by the reversible
contraction cannot increase the Hilbert--Schmidt norm. On the
left, \(M_c^2\le M_c\) since the eigenvalues lie in the unit
interval. Thus the decrease in squared norm is at least
\(\langle Q,(I-M_c)Q\rangle_{\rm HS}=S_c\), where the
equality is the row Dirichlet formula. The \(\pi\)-average is
\(\mathbb E_{\pi Q}D_{ij}/(4G_0)\).
Every applied move decreases the energy by more than
\(\epsilon^3/(4G_0)\). Its initial value \(\le G_0\) bounds the
number of marked moves by \(O(G_0^2/\epsilon^3)\). The small rational tolerances
here are fixed for the site theorem, not for the literal solver.

Mark an actual center \(i\) with \(Q(i,I)\ge1-\epsilon\),
where \(I=\{j:\|r_i-r_j\|_{L^1(\pi)}\le\epsilon\}\);
Markov and averaging give such a center.
Then \(\pi(I)\ge(1-\epsilon)/G_0\). Rows on \(I\) leave
with probability at most \(2\epsilon\). Their average row
is \(\pi(y)Q(y,I)/\pi(I)\), by reversibility; its \(L^1\)
distance from \(\mu=\pi(\cdot\mid I)\) is at most
\(4\epsilon\). Each row is within \(2\epsilon\) of the
average, hence within \(6\epsilon\) of \(\mu\).

Restrict the triple law to \(I^3\) and divide by \(\pi(I)\).
The loss is at most \(4\epsilon\), and the positive pair
excess over \(\mu\otimes\mu\) is at most \(3\epsilon\)
per pair. Clip each triple by the maximum of one and
its three pair density ratios; the total further loss is
at most \(9\epsilon\).

Deleting \(\mu\)-mass \(d<1\) in a pair-dominated law costs at
most \(2d\mu(i)\) per retained row by the two pair bounds.
Dividing both restrictions by \(1-d\) leaves a factor
\(1-d\) in pair domination and adds at most \(2d\) to row
deficits. Both bounds sum under the same partition in all roles.

The vertices of clipped marginal below
\((1-\epsilon_1)\mu\) have mass \(d\le13\epsilon/\epsilon_1\).
Remove them by this rule. On the surviving support \(L_0\) the
resulting \(\nu,T\) satisfy
\[
 T(i,j,L_0)\le\nu(i)\nu(j),\qquad
 T(i,L_0,L_0)\ge(1-e)\nu(i),\quad
 e=\epsilon_1+26\epsilon/\epsilon_1 .                       \tag{D3}
\]
The pair bound follows from clipping and the common
renormalization. The row bound loses the initial deficit and
at most twice the deleted mass. Substituting the preceding
upper bound on that mass gives the stated choice of \(e\).
Thus \((12v)^{-1}\le\nu(i)=O(bG_0/v)\). Use exact rational
arithmetic for all scores and tests. Try the images of
the marked source list, not preferred target choices.
The closure uses only unsmoothed \(\mathcal R\) for its
physical slots.

\subsection{Closure of the two dense relations}

The inputs are a symmetric support relation with at most \(J\)
completions per pair, its genuine physical data, and (D3), with
all transition markers already named. Keep the anchored input's
actual \(z\)-correspondence even if it lies outside the pruned
support domain; this does not add it to the analytic reached
set. In the exact-weight case
take \(V=L_0=Q\), \(\nu\) uniform, \(T=w/v^2\), \(e=0\), and
\(J=3(m-1)\); no smoothing or pruning is performed.

\paragraph{Positions in the original action and low kernels.}
Over the actual reached action and actual seed correspondences,
apply Section~\ref{short:address-copy-return} to the ordered pair
slots, or triple slots for the four-relation. Use independent
slot bijections and retain the preceding predicates and each
input--completion incidence at its physical stage. This is
precisely the projected literal fixed-top kernel. Each round
grows or stops; the named stage list has size \(q^{O(1)}\).
Whenever the old set and all prescribed new seeds are fixed, the
successive pointwise stabilizer quotients embed in products of
\(\operatorname{Sym}(J)\). Impose the full resulting support,
weights where present, and recorded subsets, before dropping any
temporary marks. For the groups below only a one-point
release needs an index estimate. Let \(k_q=\lceil\log(q+2)\rceil\).
If a subgroup of index \(\le q\) has all its simple sections
of permutation degree \(\le J\), its image in any simple
section of the given group, after intersection with the
numerator, has index at most \(q\) and the same degree
bound. In an alternating section \(\operatorname{Alt}(\ell)\)
pack disjoint factors on \(a=J+5\) letters. The section-index
test gives \(a^{\lfloor\ell/a\rfloor}\le q\), hence
\(\ell\le(2k_q+1)(J+5)\).
For a nonalternating section use the large classical chart
alternative and its supported \(\mathrm{SL}_{\lfloor d/3\rfloor}(Q_1)\).
Here \(d\log Q_1=O(\log q)\), and the small-order alternative
already gives \(O(\log q)\). If \(d^2\log Q_1\) is not
\(O(k_q)\), the small-index supported-subgroup lemma
in the classical toolbox gives an \(\mathrm{SL}_{d'}(Q_1)\),
\(d'\gg d\), in the lifted subgroup of that chart. Its simple
quotient has permutation degree at most \(J\). In a proper
coset action of this quotient the additive shear group
\(Q_1^{d'-1}\) acts nontrivially, and its normalizing
\(\mathrm{SL}_{d'-1}(Q_1)\) conjugates all nontrivial additive
characters. All these characters must appear, so
\(Q_1^{d'-1}-1\le J\). Thus its log order is \(O(\log^2(J+2))\)
in this case. In degree \(q^{O(1)}\) its log order
is \(O(k_q+\log^2(J+2))\). No \GroupClass{} set of allowed maps is required.

\paragraph{Growth or reduction to fixed sites.}
Initialize \(U\) as the raw closure of the held smoothing
markers and one point of \(L_0\), with its tried
correspondence. The units are \(U\) and the components on \(V\setminus U\)
of edges \(xy\) from an original triple \(uxy\), \(u\in U\).
Any raw-closed enlargement contains whole units it meets,
by their anchored paths. At this visit scan the original raw positive entries
once and project to all actual units, including \(U\) and
units of zero analytic mass. Each projected ordered entry
requires a true raw witness, also for repeated unit names.
A unit union containing \(U\) is raw-closed exactly when
its names are closed in this table: all physical inputs
of a projected witness are then present. Thus raw closure
of a seed set with \(U\) is the physical union reached
from its unit names. Use this for sets and masses, not
for literal slot or role actions. Rebuild at a changed \(U\).

Every raw triple with an entry in \(U\) has its other
two in one unit. This controls the projected smoothed
support too. Inductively each positive analytic triple
has a raw unit witness. For a move with marker in \(U\),
its positive entries therefore stay within units. The
move in every role preserves the witness property, and
clipping and restriction only delete support.

For the actual units put \(a_C=\nu(C\cap L_0)\), \(m_1=a_U\).
By the unit property and pair bounds \(T(C,U,*)\le
a_C\min(m_1,a_C)\). Its sum is at least \((1-e)m_1\),
so units of mass \(<m_1/2\) total at most \(2e\).
Keep \(U\) and the other units of mass \(\ge m_1/2\).
Let \(D=2^{\lceil x\rceil}\). Scan the old ordered
eligible seed lists, reusing one closure mass per source
unit roster. Keep \(r=1,2\) as the list length.
If the mass is \(>m_1D^r\), keep that source choice,
try its full old images permanently and continue by
physical slots. Unit names do not replace pins.
Otherwise normalize the restriction to the kept units and
project in all roles. Their omitted mass \(d\le2e\) gives
deficit \(\le e+2d\le5e\), within the old tolerance.
Every projected output has a raw unit witness in the
closure of its two input units. This closure uses at most
two seeds and has mass \(\le m_1D^2\); hence at most
\(2D^2\) kept units can complete the input pair.

Apply the lemma of Section~\ref{dn:slow} to the projected
distribution. Its gain parameter is \(4D\), again a power of
two. The preceding count bounds the number of positive completions
of a pair by \(2D^2\). Choose \(e\) so small that \(5e\) is at
most the absolute deficit allowed in that lemma. This choice
covers the loss from projecting to the retained units.
In its finite growth exit, the indicated set has \(>(4D)^r\)
large units when \(r\ge1\) units were marked. Adjoining all of
them and closing has mass \(>m_1D^r\). The target set is determined
by the transported markers and numerical level and round of the
site rule. Try the marked unit images permanently. Use the executable
return below on the raw closure of \(U\) and the selected
units, retaining the complete table and recorded sets.
A permanent choice therefore buys a factor \(D\)
per mark in the potential \(m_1\), starting \(\ge1/(12v)\).

In the site exit use the actual visible classes and their
necessary top action supplied by the site lemma. For a visible
site \(s\), let \(X_s\) be the union of its actual exterior units.
Both finish routines start from the one physical set
\[
                  V_{\rm vis}=U\cup\bigcup_s X_s .
\]
Its physical readback uses the prescribed joint comparison;
the raw addresses may be prepared in that same set of allowed maps.
The set contains the entire old physical preimage of the visible classes,
of mass greater than \(3/4\) of the retained mass. Count the global
\(U\) once, not its private copies. True maps in the fixed
history transport this union with the supplied site data.

At \(s\) use \(X_s\) beside the actual private copy of \(U\),
with its local \(U\)-history and the full colored edges \(uxy\)
for \(u\in U\), \(x,y\in X_s\). If the \(U\)-unit is visible,
distinguish its site and handle the exterior part as usual.
If it is invisible there is no top site for \(U\). In either
case global \(U\) retains its exact old low set of allowed maps; the necessary
site action is not a completed physical return.

\paragraph{One visible-site host.}\label{short:visible-site-host}
A site object retains its actual exterior units, private copy of
\(U\), and all local incidences, history, roles and marks. Use the
same attained old \(U\)-set of allowed maps on the private copies, with its true
automorphism groups and its actual cross coset if present. A representative
may align that set of allowed maps; it is not a pointwise pin of \(U\).
Local whole maps preserve these data and restrict to maps
of that set of allowed maps on \(U\). Thus within this one aligned family
they compose and invert. If the old cross on \(U\) is empty,
the two local catalogues are independent and no cross host term
uses them.

\paragraph{Initial candidates for the units.}
For an unresolved literal site, catalogue its actual
exterior units. This same construction applies to the
selected units of a growth step. A unit object is \(U\)
with its old set of allowed maps, and the unit \(C\) with the prescribed
anchored \(uxy\) data on \(C\) and old unit roles and marks.
Use the complete anchored restrictions of the required
whole stage, not new predicates.
Compare these objects by Section~\ref{short:fixed-root-growth-return}
with one actual root, and the old completed sweep of its
eligible images, within the literal unit scope only. Use just \((u,x)\) for \(u\in U,x\in C\):
all exterior completions stay in \(C\), and its actual
paths reach the unit. Keep the full unpointed unit group
and the actual charts of Section~\ref{short:reference-arrows}.

For each exact unit type use the restriction of its reference
group to the physical exterior. On the union of the units allow these actions independently.
Also allow permutations of units of the same type, using the
reference maps to identify those units. Include one
old \(U\)-set of allowed maps on the same letters, not independent private
copies of \(U\). A true stage map restricts to the unit
catalogue, so is covered. Type-count mismatch excludes only the cross.
These restrictions give only candidates, since the maps witnessing
them on \(U\) need not agree.

Use Lemma~\ref{cm:MR} on the complete literal addresses
of these physical letters by Section~\ref{short:forced-query-position}.
Keep all values, blanks, unit roles, marks and aliases. It imposes the one common \(U\)-action. Unmarked
unit equivalence is read from the complete anchored records,
and needs no separate value test. This returns the full
local site maps, even if no isomorphism exists. Retain the required stabilizers. If this is inapplicable, or for a
separately required rooted result, keep the old site trial:
one actual root per indicated unit, the eligible image
tuples without naming unmarked units, and only \((u,x)\)
reads. Impose the whole prescribed site before merging
and forgetting roots. Retain the same-scope reference reuse.

Use the references of Section~\ref{short:reference-arrows} in
this family. For each site \(s\) keep its whole object and
its genuine reference map \(r_s\). Restrict the actual \GroupClass{}
site set of allowed maps by the common types. Over an allowed top map \(g\),
\(r_{gs}r_s^{-1}\) is an allowed local lift; all other local lifts
are obtained by the full local automorphisms. At top identity, before
identification, the acting group is the product of these full site
automorphisms and the old global \(U\) group. Keep the actual site copies
and their addresses and add the stated slot fibers. Write
\(\iota_s\) for the actual inclusion of \(U\) at \(s\).
For the candidate \((g,u,(f_s)_s)\) the joint comparison requires
\(f_s\iota_s=\iota_{g(s)}u\) at each site \(s\), using its chosen
\(f_s:s\to g(s)\) and the one chosen global map \(u\).
For example, actual local reversals can agree with a global
reversal; fixing private \(U\) beforehand may lose them.
Keep all other prescribed tests. These are tests on the product
set of allowed maps, not consequences of local type.

Pass this actual pre-identification set of allowed maps to the one whole
literal comparison at the dense admission of
Subsection~\ref{short:outer-handoff}. Keep its actual top group in \GroupClass{}, all private and global \(U\)-actions and represented
slot factors. Include the complete literal predicates of
the requested scope, in particular the common-\(U\) links,
ordered roles, nulls, aliases, marks and raw values. Any
later test not represented here retains its original scope.
No particular fixed top or \(U\)-image need be guessed for
this comparison. Compute both stabilizers independently
even when the set of isomorphisms is empty.

If a fixed-base answer is separately required, take an actual
restriction of a completed whole result only at the identical
scope. Otherwise make its old literal comparison on the
admitted prescribed base. A result on a larger set of conditions can exclude maps
that preserve all the conditions required here.

After the completed joint comparison, glue on the admitted
identifications. A genuine physical map had a restriction to
every actual site and to global \(U\), and the passing local maps
now agree on their whole overlap. The visible top motion is
forced by exterior incidences and the distinguished \(U\)-only
site if there is one. Thus descent is exact for these host
predicates on \(U\) and the visible exterior union, with the
site roles and actual old kernel retained. As in
Section~\ref{short:address-copy-return}, later pair or triple
reads and whole raw or selected-color predicates not tested here
are still tested on their original joint domains.

\subsubsection{Executable dense stages and removal of temporary roots}
\label{short:dense-stage-executable}
Let \(Q\) be an actual selected alphabet of size at most \(q\)
at the common scale (D4). This is a statement about the
\emph{capped low} preparation of the exact-weight or anchored
dense comparison, followed by the already indicated final
\GroupClass{}/extension call when there is a site top. It does not
claim a comparison on a specified expanded alphabet with an
arbitrary subgroup of candidate maps.

At a growth visit retain the true closed physical set \(U\),
its full literal history group, and the already prescribed
permanent marks. The raw rule for closure is the original
positive completion incidence (before smoothing), on the pruned
actual \(V\) for the anchored branch and all \(Q\) for the exact
weight branch. The full anchored four-relation is used only in
its final continuation. The displayed analytic law controls only
mass and choice. In the (F) exit fix the
actual successful source unit list and numerical rule. For
each tried image tuple of its permanent unit marks, run this
same transported rule on the target unit set, with the
saved level, round and ball rule. Exclude a trial if the data
needed by that rule fail to match or its specified size or
mass condition fails. These are necessary checks for a true
transporter, not tests for the existence of an arbitrary
target-preferred witness.

Write \(\mathcal A\) for the set of exterior units specified by
this rule, after including marked exterior units, and define
\[
             U^+ = \operatorname{cl}_{\rm raw}
                             \left(U\cup\bigcup_{C\in\mathcal A} C\right).
\]
Compute this set in each copy with the same raw unit
projection, not the analytically retained tensor. The
seed union need not already be closed. Generate the
actual addressed rounds as before, not from unit records.
The reached set \(U^+\), the selected units and their
marked roles depend only on the permanent choices.

Use the initial set of allowed maps for the units of
Section~\ref{short:visible-site-host} on
\(S=U\cup\bigcup_{C\in\mathcal A}C\).
A whole permanent map transports the selected units and
their literal data by the marked rule. Compare the
restriction of the original stage to \(S\), and start the
old slot propagation on that exact physical set of allowed maps. Its closure is \(U^+\); the final
test still imposes all original data there. No simultaneous
root tuple is needed for this preparation.

If an admission fails or a rooted answer is required, use
the old ordered root comparisons. One root per indicated
unit reaches it along its actual anchored paths, so the raw
closure from those roots and \(U\) is still \(U^+\).
Try only the old eligible image tuples, without naming
unmarked units. Rooted histories are dropped only after the
corresponding complete return.

\paragraph{The fixed-root return.}\label{short:fixed-root-growth-return}
Start the original literal slot progression with the
actual prescribed input set of allowed maps and root correspondences.
Retain earlier incidences, roles and held marks. Prepare
the source's physical reached sets and raw completion
lists once at this fixed scope; form the target lists for
each actual eligible trial.

Use the ordered address and copy comparison of
Section~\ref{short:address-copy-return} at each real round.
The old slot bound and caps apply to this very set of allowed maps.
Check both directions of occupied and null addresses,
actual raw values and weights, equality among outputs
and with held points, and every original role and
history predicate. Every true trial map transports
these stages by raw closure and lifts; each completed
round descends to its exact physical answer. Only
complete literal results continue.

For the unit and site scopes use only their prescribed
anchored \((u,x)\) rounds and full local predicates.
In a whole growth return impose all old \(U\)-history,
predetermined sets and unit roles on \(U^+\), including
the complete selected table if that is the old required
whole scope. A coincidence of domains does not add or
complete another predicate. Keep each separately required
rooted or intermediate result, slot action and independent
stabilizer on its original domain. The joint comparison of
the visible sites is still required.

On each \(U^+\) object with its literal permanent history use
Section~\ref{short:completed-covers}. Every true map supplies
eligible roots; forget them and their records only after a
whole return. Use a previously computed stabilizer only for the
identical unpointed comparison. It lets
the first restored whole witness complete the unpointed query
by Section~\ref{short:reference-arrows}. Keep every still
required stabilizer, separate rooted or intermediate answer and all
groups needed at entrance. The next acting group is the full
literal structure; one- and two-seed growth needs no
auxiliary roots.

In the fixed-site branch use the whole host of
Section~\ref{short:visible-site-host} with the attained old \(U\)
set of allowed maps. Only after its prescribed joint tests use the raw final
pair or triple read for the required physical coverage.
The forward return is Section~\ref{short:address-copy-return},
not a relabeling of sites or private orders.

Choose a constant \(C_W\), depending only on \(A\), and put
\(W=2^{C_Wx^4}\). We use \(W\) to bound the number of units in
\emph{one} set produced in case (F) or in \emph{one} part in
case (Q). Enlarge \(C_W\) to cover the extra marks and final
pairs at this comparison, and \(\log_2(J+2)\). The number of
parts in the entire partition can be larger. Permanent marks
along a path are counted separately by the increase in \(m_1\).
Use the following bounds on sections
\[
 D_*=\max(6,W,(2k_q+1)(J+5)),\qquad
 \log M_*=C_A(k_q+\log^2(J+2)),\qquad R_*=1
\]
with a sufficiently large constant. Its mixed width is
\(O_A(W+\sqrt{k_q})\).
The initial closure with its seeds held, and later permanently
marked one- or two-seed extensions, use only the slot factors
over their old action. Releasing the extra initial point, if
not held, costs one point index, not the other fixed marks.

In a unit the \(U\)-stabilizer with one root held has only anchored
slot factors. Forgetting this root uses the same one-point
estimate, giving the promise for this stabilizer. The whole unit
group extends it by a subgroup of the old group acting on \(U\).
Exterior images inherit the bound; actual unit permutations
add only symmetric factors of degree at most \(W\).
Thus the initial set of allowed maps for the units has this promise. The same factor
bounds give alternating degree at most \(D_*\) and nonalternating
log order \(O_A(k_q+W^2)\): slots are the index-one case and
a unit top has order at most \(W!\).

Even after an old root sweep the complete physical return
transports \(U\) and its seed union \(S\). The anchored rows
carry the units and any eligible root tuple meets the whole
recorded roster. Fixing \(U\) and the unit top leaves an
action on \(S\) in the product of the actual \(U\)-fixing
unit groups. At a site \(S=U\cup X_s\) is the whole physical
domain; in (F) its raw closure is \(U^+\), so fixing \(S\)
leaves only slot factors. The promise passes to each completed
site and new \(U\), not to a wider set of allowed maps, an independently
acted role, or the top group in \GroupClass{}. Keep all permanent marks
until their full scope is completed.

Unit preparation uses polynomially many one-root comparisons
with at most \(q\) images each. There are at most \(q\) later
physical rounds on \(q^{O(1)}\) letters and \(q^{O(t+1)}\)
literal positions. An old sweep on refusal or for a separate
rooted comparison still tries at most \(q^{s'}\) terms, \(s'\le W\).
Any wider candidate
cover retains its original measured admission and charge.
In particular the old bound on log work still suffices:
\[
 O_A\!\bigl(W k_q+(t+1)k_q(W+\sqrt{Wk_q})\bigr)=O_A(k_q^2/x)
\]
under (D4). To verify the last estimate, choose the constant
in (D4) \emph{after} \(C_W\), large enough that
\[
                       k_q\ge x^2(t+1)^2W .
\]
This follows from the exponential bound defining \(W\) and
the polynomial bound on \(t\). Taking square roots gives
\((t+1)\sqrt{Wk_q}\le k_q/x\), which bounds the largest term
after multiplication by \(k_q\). The same lower bound on
\(k_q\) gives \((t+1)W\le k_q/x\), since \(x(t+1)\ge1\).
This accounts for both linear terms. We resume the recursion
only after completing this comparison.

For the number of permanent histories, each growth step
with \(r\ge1\) permanent choices increases the actual mass
potential by more than \(D^r\). It starts at at least
\(1/(12v)\) and is at most one, so the total \(r\) along a
path is at most \(\log_D(12v)\). A history can be encoded
by the images in an alphabet of size at most \(q\) and
delimiters, since the next genuine source choice is determined
by the already completed state and the saved rule. This gives
log multiplicity \(O(k_q^2/x)\). All one-time marker, endgame
and other prescribed finite trials contribute at most
\(O_A(W k_q)\) additional log multiplicity, already within
that bound. The fixed-site law and its actual \GroupClass{} or
extension terminal are still used at their stated original scales; no call to this proof is needed to justify their own
local field or \GroupClass{} structural theorems. Thus the
existence, termination, exact preimages and charged size
of this dense preparation follow for either genuine raw
input and for both independent homogeneous runs.

\paragraph{One terminal coverage bound.}
For a fixed output take a nonnegative table on its genuine
ordered input tuples on \(V\), of mass \(p\), with each
marginal at most \(c_j/|V|\). Its mass on \(S^d\) is at least
\(p-(\sum_j c_j)|V\setminus S|/|V|\) by the union bound.
A positive bound supplies an actual occurrence, not a map.

\paragraph{Returning to the original vertices.}
At the exact-weight growth stop \(|U|\ge v/4\), take
\(S=Q\) if \(U=Q\). Otherwise choose one actual
\(x\notin U\) and try its original target images.
Complete the first weighted read on the original
qualified pair addresses on \(U\cup\{x\}\), with all
their real roles, holds and known-output predicates.
For coverage the addresses \((u,x)\), \(u\in U\),
already contribute total weight \(|U|\) outside
\(U\cup\{x\}\): symmetry and raw closedness exclude \(U\)
and the repeated cases exclude \(x\). Each output
receives at most unit weight, so the returned \(S\)
has size at least \(2|U|+1>v/2\).

At the visible-site exit the uniform weight case has
\(S=V_{\rm vis}\) from the same actual host, with
\(|S|>3v/4\). Keep its full old roles and current
physical set of allowed maps. In either case, if \(S\ne Q\) do the
original full pair read on \(S^2\). For every missing
\(z\), \(w(i,j,z)/v\) has mass one and both marginals
\(1/v\), so the coverage bound supplies a real
completion. Keep the old weights, qualified addresses,
all held points and any separately required occurrence
actions. Finish the whole tests also when no
additional coverage is needed.

For the anchored input use \(U\) when growth stops at \(m_1\ge1/4\)
and \(V_{\rm vis}\) at the site exit. The retained mass there is at
least \(1-2e\), so either physical set has \(\nu\)-mass bounded
below by an absolute constant. Since \(\max\nu=O(bG_0/v)\),
its size is \(\ge v/W_0\) for \(W_0=O(bG_0)\).
\subsubsection{The final comparison with an anchor}\label{short:anchored-physical-read}
To finish return to the full four-relation \(\mathcal H\).
Let \(P_{xy}\) be the probability, for independent uniform
\(a,b_2\), that a uniform completion of \((x,a,b_2)\) is \(y\),
with zero contribution when no completion exists. This is an
\emph{unconditional} substochastic transition, not a sampling
conditioned on successful completion. The reciprocal of the
triple-completion degree is a function of its tuple
color, by extension counts. Thus
\[
     P_{xy}=v^{-2}\sum_{a,b_2}
       \frac{[\mathcal H(x,a,b_2,y)]}
       {\#\{u:\mathcal H(x,a,b_2,u)\}}
\]
(with \(0/0=0\)) is constant on each pair color; sum the
two successive extension counts starting at \((x,y)\),
using coordinate reorderings. In the pointed primitive case
there are \(s-1\le t-2\) original pins; the moment and degree
calculations require at most five further positions.
All these counts are therefore on the degree-\(t+3\) palette
of Lemma~\ref{short:stable-pointed-palette}; none requires
coherent refinement at a new arity. In the unpointed large-block
case the same reasoning applies with the original shorter prefix.

Each row sum is the same \(p\ge1/(bb')\): for the anchor
\(x\), at least \(v^2/(bb')\) ordered input pairs have a
completion. The column sums are constant and equal to \(p\)
by the coherent algebra and balance of total mass. Also
\(P_{xx}=0\), and \(P_{xy}\le b/v\) for \(x\ne y\), since
the off-diagonal color has valency \(>v/b\).
For \(A=P-p\boldsymbol1\boldsymbol1^{\mathsf T}/v\) we have
\(\|A\|_{\rm HS}^2\le b\). A nonzero spectral projector of
\(AA^{\mathsf T}\) has rank at least \(v^{1/b}/2\), by the
previous coherent row-separation proof; symmetry of \(P\)
is not required. Thus \(\|A\|^2\le2b v^{-1/b}\).
For \(S\) reached with \(|S|\ge v/W_0\), the sum of squared
errors of \(\sum_{y\in S}P_{xy}\) from \(p|S|/v\) is
at most \(2b v^{-1/b}|S|\). There are consequently at most
\[
 8bW_0^2p^{-2}v^{1-1/b}
       \ <\ \frac{pv}{8(b+2)}
\]
rows with \(\sum_{y\in S}P_{xy}<p/(2W_0)\) at (D4).
Freeze \(S_0=S\) and put \(\epsilon=pv/(8(b+2))\) and
\(r_0=p/(2W_0)\). For each ordered pair \((a,b_2)\) form
\[
 C_{a,b_2}=\{x\notin S_0:\exists y\in S_0\
                         \mathcal H(x,a,b_2,y)\}.
\]
The fraction of these sets containing \(x\) is at least
\(\sum_{y\in S_0}P_{xy}\). Fewer than \(\epsilon\) outside rows
lie in a fraction \(<r_0\). On the other rows use
Section~\ref{short:finite-source-selector}: scan the ordered
pairs, with survival outside their fixed \(C_{a,b_2}\) at most
\(1-r_0\) in the uniform draw. Stop at at most \(\epsilon\)
uncovered good rows, after
\(m=O(W_0p^{-1}\log((b+2)/p))\) picks. Productive pairs do not
repeat.

Use the fixed-list transport of
Section~\ref{short:finite-source-selector} in the full reached
set of allowed maps. Fix the new marked letters in each trial, keeping their
actual overlaps with reached points. The first triple-slot
read has addresses
\((y,a,b_2)\), \(y\in S_0\) and \((a,b_2)\) listed, with their
transported target addresses. Symmetry of \(\mathcal H\) puts
each covered row in a genuine slot. The set \(S_1\) of \(S_0\),
the actual pair marks and the nonnull first outputs misses
fewer than \(2\epsilon\) points. For each missing \(x\)
the summands in \(P_{xy}\) give a table on \((a,b_2,y)\)
of mass \(p\) and coordinate bounds \((1,1,b)/v\):
the first two from the uniform inputs and the last from
\(P_{xy}\). Its positive mass on \(S_1^3\) and symmetry
give one final read covering \(Q\). Pinning only restricts
the old candidate action.

Each round has at most \(v^3\) addresses and the same genuine
\(J\) slots per address. The list is a polynomial scan of the
actual table, and its at most \(q^{2m}\) target trials are within
the existing endgame allowance.

Complete the first read on \(S_0\) and the actual
pair marks, keeping the original addressed slots, all
nulls, roles and aliases, and each required first result.
Then do the original second read on actual \(S_1^3\)
from that full restored physical set of allowed maps. The first
coverage count does not supply the set of allowed maps. Keep old
held references, including the anchor \(z\) when
outside the reached set, as equality constraints,
not extra inputs. These are the old two literal
scopes on the full four-relation \(\mathcal H\),
with the same padding and bounds. Carry the actual
literal history between them.

\paragraph{Complete either physical return.}\label{short:ordinary-dense-full-return}
Read each admitted round by Section~\ref{short:address-copy-return},
including alias equality in both directions to all original held
letters (also \(z\) outside the reached set). Keep every requested
occurrence action and any independently required earlier result.
Before merging finish the original pins, selected coloring, literal
raw values and history. If these were all imposed in the admitted
pullback, its readback is the complete comparison; otherwise finish
the remaining original comparison on its own admitted set of allowed maps.
Splitting a joint test could admit incompatible maps. Keep both exact
homogeneous returns even on an empty cross.

Physical coverage alone is not the test. Every final coset map
is on the vertices. All source images tried in these constructions
are choices of actual vertices, units, or explicit scalar/sign
columns on them, not new hidden labels of maps. Other than the necessary branchless or small-cap restrictions
above, the comparison never submits its candidate lists to the
alternating descent.

\paragraph{The common numerical scale.}
All the inequalities used in these two alternatives are
uniform at (D4). For example
\(\log_2(1/\tau)\), \(b\), \(a_0^{-1}\), \(d_1^{-1}\),
\(G_0\), the fixed powers of these quantities and the numbers
of actual smoothing and terminal marked-pair moves are
bounded by \(2^{O_A(x^4)}\). Thus the standing \(k_q\) makes
\(k_q/(2b)\) larger than
\(2\log_2(1/\tau)+O(\log_2(2+b))\) with arbitrarily large
fixed slack, and \(a_0\log_2(n)/8\) larger than
\(\log_2 J\), again with slack. The same comparison with the
finite reciprocal lower-tail exponents bounds the loss of
singleton names and all rounding losses in the sparse
samples. No numeric parameters are selected by inspecting a set of isomorphisms. The analytic arguments prove that the
stated finite source tests succeed in their respective cases.

\subsection{A common size threshold and the cost of the local comparisons}

The preceding combinatorial arguments all apply under the single
size condition
\[
                   k_q=\lceil\log(q+2)\rceil\ge 2^{C_{\rm floor}x^4}.
                                                               \tag{D4}
\]
The equality defines the local logarithmic scale. The lower
bound fixes the range in which we use the reduction. We choose
\(C_{\rm floor}\) sufficiently large in terms of \(A\) and
\(C_W\). To see that one choice suffices, recall that \(B=2^{O_A(x^4)}\) by the choice of
the reduction factor and \(t=O_A(x^3)\) by the bound on tuple length.
Consequently
\(\lambda^{-1},r_0^{-1},u^{-1},b,b',G_0\) and all their fixed
powers are \(2^{O_A(x^4)}\). The same holds for
\(\log(J+2)=O((\lambda u)^{-1})\), the smoothing marker count,
the final-pair count and the sample-rounding allowances.
Taking \(C_{\rm floor}\) larger gives (D1) below \(\tau^2/4\),
\(J\ll n^{a_0/8}\), the sparse lower-tail and deletion inequalities,
and \(v\gg bb'J\) with the slack used in the dense pruning.
The weighted site lemma uses \(O((1+x)^3)\) anchors/levels here,
and the log of every individual site or first-ball size is
\(O((1+x)^4)\): its stopping size is
\((4D)^{O((1+x)^3)}\), and its degree bound is the sum of
three probability-test bounds and the \(2D^2\) support bound.
Rational arithmetic stays at absolute-polynomial bit length
in the explicit domains: smoothing common denominators satisfy
\(s_{j+1}\le4s_j+q^{O(1)}\), and at (D4) the \(4^f\) factor
from \(f\) moves is at most \(q\). The clipping and site-tree
calculations use a fixed number of rational stages on polynomial
supports. Sample products have length \(O(\log n)\). The cap
descent and the comparisons use integer and rational arithmetic.
The real inequalities are used only in the analysis.

The permanent-history count and completed preparation have
the charge of Section~\ref{short:dense-stage-executable}.
At the end of the site comparison the \GroupClass{} group acts
faithfully on the site table. Its action has \(q^{O(1)}\) letters and
log order \(O(k_q^2)\). Adjoining physical slots and ordered
incidences to the literal kernel does not multiply that order.
For a dense extension use scale
\(\widehat k=c_0(t+1)k_q=O_A(K)\), with \(c_0\) absolute,
the same \(x,\rho,\eta\), and an absolute faithful-degree
exponent. The kernel promises become only weaker when passing
from \(k_q\) to \(\widehat k\). The original physical rows,
slots, and site domains are never resized by an auxiliary
order coefficient. The \GroupClass{} and extension calls complete
individually and charge \(O_A(K^2/x)\) in the logarithm.

\subsection{The initial coloring and the two terminal comparisons}
\label{short:outer-handoff}

At the root we compare \(J\) with itself on the unmarked
alphabet \(V(J)\), with \(q=|V(J)|\) and the full symmetric group.
If the off-diagonal adjacency is constant, the answer is
\(\Sym(V(J))\). Otherwise group the components by their multisets
of degrees and preserve the degree classes inside each component.
If this restricts the group, continue on the same list with the
new group. Otherwise use adjacency and equality as the complete
\(t=2\) table without any parent condition. The partition alone
does not complete the comparison.

A state keeps its generators and literal set of allowed maps, an
attained coset representative or its pullback if present,
and its invariant unfinished table. A necessary strict
restriction resumes the query on that same list. A prefix
compares existing positions and imposes all their values.
Compute the self-comparisons on both sides as required.

\paragraph{Faithful domains and addressed positions.}\label{short:forced-query-position}
A fresh child uses only its own original alphabet and
prescribed roles. In ordinary propagation there are at most
\(q\) reached vertices and one neighbor occurrence per
ordered distinct center--neighbor pair, giving at most
\(q^2\le N^2\) active letters. Keep the measured active size
and cap \(q/B\) at the fresh boundary, including any stated
combined-domain test. Private copies and slots can carry their own actions until we
impose equality of occurrences.

On the given invariant list add one record per complete
actual address, with its old role, distinguishing qualifiers
and fixed ordered operand links. Its entering address
does not include an unfinished value or pending output
equality. Use existing decoder incidences for named operands.
Each whole old map forces the record images, and the
incidences force the same images back. The extension is
bijective on both old self-comparisons and the comparison between the two objects. It changes
neither their orders nor their caps. Reading the value on
the record is exactly the old literal test.

A local covering set of allowed maps is not a completed comparison.
Use Section~\ref{short:address-copy-return} for descent:
impose the joint occurrence data with both directions of
equality before resetting to reached vertices. An occupied
neighbor copy then reads \((z,y)\mapsto(gz,gy)\). Retain any
separately requested slot or earlier action. Complete the
whole selected color in that pullback, or once on its
returned physical set of allowed maps, with all pending predicates.
Only then merge the actual root trials. These fresh calls
keep the nominal scale and use the local comparisons.

\paragraph{The input when the alternating degree is small.}
Use this terminal operation when the alternating test finds no
section of degree at least \(Q=\lceil N^\delta\rceil\), including
prefix and fresh nodes and the capped comparison on \(C\).
Keep \(X\), its whole old set of allowed maps, and its actual unfinished positions
by the addressed-position rule. A reference to an already decoded
letter, including an axis or oriented axis, uses its existing
decoder and incidences; on this literal set of allowed maps the action on
auxiliary sorts is forced by \(X\). Do not add the whole padded
tuple space. The query is blank outside the positions.
Read their induced action, including on generators, by the
incidence map or the identity decoder on that sort.

For the size bound a new selected-color table on a section alphabet
of size \(q\) has arity
\[
      t\le\max(12,\kappa m_0)=O(K/\log(q+2)),\qquad q\ge Q.
\]
The alternatives are the comparison of two six-tuples and
the placement of a pack of tests. The estimate follows from
the choices of \(r,h,m_0\) in Appendix~\ref{app:C}, since the
test size is fixed. The last inequality is the condition for
using the large alternating reduction.
Its preparation and refinement through arity \(t+3\) use
\(q^{O(t+1)}=N^{O(1)}\) entries with an absolute exponent,
including ordered tuples with repeats. The pack atlas
has no separate overlap-pattern family. The natural
chart decoders use constant-length tuples of the \emph{active}
letters, of size \(N^{O(1)}\), not tuples of earlier decoders. The preceding strict and prefix bounds and at most
\(|\Omega|+1\) actual slices per test keep all live histories
and their incidences at an absolute power of \(N\). Compress
common names by equality. There is no product of two expanded
histories. This proves one absolute padded degree bound.

Fix an absolute \(a\) larger than this exponent and use the nominal
original scale \(k=aK\). If padding is used, add uniquely named fixed
letters, with blank query. Since \(\delta\le a\eta\), the absence
of the large alternating section implies the inherited exclusion at
\(2^{\eta k}\) (the ceiling in \(Q\) is harmless for integral section
degrees). Apply Proposition~\ref{dr:nostar} in its literal mode
with \(E=K_{\rm vert}=G\), the exact padded set of allowed maps, trivial initial
parent and the position query just described. Not every such \(G\)
is low; the shared star descent is needed. Its later low-kernel
entrance has a genuine \GroupClass{} parent, with disjoint faithful chart
domains and the log-order bound of Lemma~\ref{rate:driver}; the
low quotient coordinate may be trivial. At a later literal star
decoder use the actual short supplement bases of
Section~\ref{short:physical-entry-bases}, of length at most \(202\)
on each indicated retained decoded chart. The oriented occurrence and
palette decoders use only their bounded list of genuine chart indices
and these bases through the six-coordinate decoders; the terminal
controller uses the indicated two charts. The other cuts use their
fixed-coordinate orbit and literal tests. Successive tests are a
conjunction on their own operands, not a new tuple of their formulas.
Thus at this padded entrance use a fixed bound on the literal operand
lengths, not the coarser \(O_A(\rho^{-2})\) decoder-arity allowance.
For a decoder adjoin only its actual output set \(Y\) to the
retained letters. Keep the graph of the \(K_{\rm vert}\)-equivariant
decoder as a direct tuple predicate in the literal \(K_{\rm vert}\)
set of allowed maps only. Equivariance and surjectivity make the kernel action
on \(Y\) forced and give exactly the old kernel on projection.
The supplied \(E\)-action on \(X\sqcup Y\) is its action
on both sorts; it need not preserve this particular decoder graph.
The predicate may have auxiliary length
\(2^{O_A((1+\rho^{-2})k)}\), but its possible input tuples are not a
new retained sort. This is a literal input of
Lemma~\ref{alg:extension}. Its path and coefficient routines use
the original degree and the actual literal predicate, not the
predicate length as a degree. Compare the unary query, then undo all
temporary cuts by their prescribed source corrections and
actual quotient kernels. Projection onto \(X\) now returns precisely
the original answer. For a parent-\(C\) test project further onto its
supplied joint axis/parity action and take the full preimage in the
original appropriate set of allowed maps; the purpose of its cuts was to retain
that entire image, not to replace the original kernel.

\paragraph{Where the variable-arity selected comparison goes.}
Run the selected reduction on the actual \(q\)-letter axes
with the common palette above. Its strict and fresh
returns use the same domain and
complete tests of Section~\ref{short:forced-query-position}.

The sparse completed exit has a direct original-vertex answer.
For a dense completed exit keep the actual \GroupClass{} site-table
action and the real low fixed-site kernel, with the shared old
\(U\) and the given physical slot relations. At any one pair (or
triple) read there is one occurrence per real completion; pad the
lists only to their actual maximum length, at most \(q\).
The site table, private copies, slots, vertices and their histories
use \(q^{O(1)}\) retained letters. If a selected-color reading is
pulled back through these incidences, it is evaluated on every
actual addressed occurrence required by that reading. Its table
has at most \(q^{O(t+1)}\) entries because its source domain has
an absolute-power size in \(q\). They may be stored by the bounded
literal incidences of Section~\ref{short:dense-addressed-incidence}.
The quotient in \GroupClass{} acts faithfully on its actual site domain,
not on a rearrangement of the pullback. Use the pre-identification
host of Section~\ref{short:visible-site-host} for this same dense
preparation. Keep its actual top group in \GroupClass{} and the reference
lifts over its allowed site motions. Its identity-site-top kernel
uses the full local automorphisms and old global \(U\) group, extended by
the slot fibers at their actual addresses. In its joint comparison
keep nullness, the private/global \(U\) links,
occurrence equality and all prescribed history and readings.
Do not replace the local automorphisms by their private pointwise stabilizers.
After those tests, Section~\ref{short:address-copy-return} identifies
full color pullback with the comparison on physical vertices.
The transport of that whole set of allowed maps in
the literal entrance uses Section~\ref{short:actual-cross-chart-start};
Section~\ref{short:dense-stage-executable} gives the physical stage
returns and their independent charge.

For this dense request use the nominal scale
\(\widehat k=c_0(t+1)\lceil\log(q+2)\rceil=O(K)\) with one absolute
\(c_0\); the actual degrees just bounded satisfy the degree bound at this scale.
The completed local automorphisms and old global \(U\) have the
section and separate order bounds of
Section~\ref{short:dense-stage-executable}. They pass
through the product and the bounded slot extensions,
so the old low cuts hold at \(k_q\) and \(\widehat k\).
The \GroupClass{} site log-order coefficient remains bounded absolutely
on this scale. Use the same \(x,\rho,\eta\) on this dense call and on
the padded call, with one fixed exponent in the degree bound. The
three entering coefficients are the \GroupClass{} log order divided
by retained squared scale, the literal arity, and the log explicit
presentation length divided by original scale. The padded bounds
are \(O_A(1+\rho^{-5})\), \(O_A(1+\rho^{-2})\) and
\(O_A(1+\rho^{-2})\), respectively; the dense bounds are
\(2^{O_A(x^4)}\) by the site order, direct incidences and
arithmetic estimates above. All three are \(\le2^{x^5}\) for
sufficiently large \(x\). Lemma~\ref{alg:extension} applies to both
kernels by the construction of Section~\ref{short:actual-field-receipt}.
Lift a representative and its source generators and adjoin the
homogeneous kernel. For an empty set of isomorphisms compute the two
self-comparisons independently at the same scale.

\paragraph{Incidences in the selected dense table.}
\label{short:dense-addressed-incidence}
Write \(q_{\rm sec}\) for the selected ordinary alphabet size.
Use Section~\ref{short:forced-query-position} on the actual dense
selected entries, with the binary link \(L_j(v_a,x_j)\) on the
physical or occurrence sort. Keep the genuine slot and old role
qualifiers even when their eventual physical outputs agree.
The entering address is not the selected value or pending output
equality. The rule preserves the old kernel and image in \GroupClass{} and tests the whole selected color as the unary query.
No test uses all \(t\) links at once. One literal check uses the same \(v_a\)
with at most one coordinate endpoint; a completed map
uses that same \(v_a\) in all its checks. Fixing \(v_a\)
and its indicated old qualifier already forces its ordered
operands under the induced action. The one record then has
log orbit \(O_A(\widehat k)\), not a new mark per endpoint.
The genuine raw whole-map and occurrence-equality tests stay separate.

On \(q_{\rm sec}^{O(t+1)}\) actual entries this adds at most
\(t\) times that number of coordinate links. The old address
relations are retained separately. This satisfies the degree bound at
\(\widehat k=c_0(t+1)k_q\) with an absolute domain exponent;
the link records are not an independently permutable alphabet.
In a raw-slot forgetful projection of such an entry retain its
indicated ordered input addresses, not an otherwise forgotten
slot choice encoded in its tuple vertex. Thus this incidence
form does not add an independently moving raw operand or a
new relative rank charge.

\paragraph{Cost of the joint computation.}
Let \(F(x)=2^{C_A x^6}\) with a sufficiently large absolute
constant. Since \(k_q\ge\delta K-O(1)\), \(K\ge F(x)\) dominates
the dense preparation floor, the shared star and \GroupClass{}
floors, and the bounds for extension and the initial representations in
Lemma~\ref{alg:extension} and Section~\ref{short:native-start-ledger}.
Use the same integral bounds at both entrances. The number of
numerical parameters is polynomial in \(x\). For each parameter
we take a common bound over the fields and ranks in use. Each
comparison computes its own charts, witnesses, cuts and source
placements. Increasing the constant in the exponent of \(F(x)\)
absorbs the number of parameters and the factor \(1/\delta\).
Their common description therefore has length \(O(K)\) bits.

The external cap/prefix count above is \(2^{O_A(K^2/x)}\).
The local comparison's permanent growth and its completed
temporary and terminal work have this same charged bound.
Lemma~\ref{rate:driver} bounds the cost of the star comparisons, including its
separate temporary comparisons; a completed child returns a
compressed exact answer, not more branches of its caller.
Consequently the log of the ordinary trial charge is
\(O_A(K^2/x)\): add the log node count and the largest completed
local log charge, with the absolute polynomial preparation.
The calls to the general string algorithm are on the fixed \(\kappa\)- and 12-arity
tables of the mixed-width recursion, Lemma~\ref{cm:MR} and
its shared proof. At one such call on \(q_{\rm id}\) labels, the
primitive scale satisfies
\(\log^2(q_{\rm id}+2)=O(h\log(n_{\rm slots}+2))\).
Its recursion therefore already pays the specified quadratic
charge. Section~\ref{sec:fixed-arity} gives the cost of these
calls. The variable-arity tables use the local reductions above.

\subsection{A weighted site lemma}
\label{dn:slow}

Let \(I\) be finite with positive probability weights \(\mu\).
Let \(T\) be a symmetric nonnegative triple law, of mass
\(\ge1-\delta\), with pair marginals dominated by \(\mu\otimes\mu\).
Suppose each pair has at most \(L\) positive completions.
For a power of two \(D\ge2\), and an absolute sufficiently small
\(\delta\), there is a deterministic, transported choice of
\(O((1+\log D)^3)\) marked points giving either
\begin{description}
\item[(F)] A named set containing the marks, of size \(>D^r\) when
  \(r\ge1\) points were marked.
\item[(Q)] A partition into sites of bounded size and a group in
  \(\mathfrak C\) containing the induced permutations of
  visible sites of total mass \(>3/4\).
\end{description}
Each site and the set in (F) have size at most
\(\exp(O((1+\log D)^4+\log(L+2)))\).
Once a source choice is made, the target uses its transported
markers and numerical choices, not its own search order.
The group acting on the sites comes from a finite abelian table with at most
twice the square of the number of sites as entries in its
permutation domain. We give the proof with absolute small
constants rather than estimating their decimal values.

\paragraph{Small saturated partitions.}
Fix an absolute small positive rational \(\xi\).
Take an integer \(S=C(1+\log D)/\xi\) rounded up, with \(C\)
a sufficiently large absolute constant, \(M=D^{S+8}\),
\(\tau=\xi/(2M\log M)\), and \(J>2(S+3)\log M/\xi\) the
least such integer. At levels \(j=0,\ldots,J\) retain anchor
lists \(A\) of length at most \(S+6+3(J-j)\).
At \((A,j)\) adjoin a formal neutral vertex \(*\), link it to the
anchors, retain all equivalences of the preceding level at \(A\),
and link a pair if it merges at the preceding level with
probability at least \(\tau\) on adding one, two, or three
independent \(\mu\)-anchors. At level zero omit the preceding-level
rules. Saturate by joining \(xz\) whenever \(T(x,y,z)>0\)
for a neutral \(y\), recomputing the neutral component after
each parallel round. Stop at the first component exceeding
\(D^{|A|+1}\) actual points. At this round the union graph has
maximum degree at most
\[
 D^{|A|+1}+3(D^{|A|+4}+1)/\tau+|A|+L D^{|A|+1}.
\]
For the probability edges use the expected size of the earlier
component; for saturation use the preceding neutral component.
Mark \(A\) and one point of the offending component and take
the first ball about that point exceeding \(D^{|A|+1}\), with
the marks adjoined. This is (F), with \(r=|A|+1\); the previous
ball and the degree bound give the size claimed. The specified
level, round and ball rule reproduce it after transporting its
marks. A nonfinal saturation round increases the neutral set,
so all searches are explicit and finite.

If no violation occurs, let \(P_j(A)\) be the partition of \(I\)
induced by the components. Remove \(*\) from its part and
discard that part if it becomes empty. This convention matters
when \(A\) is empty. Each remaining part has positive \(\mu\)-mass.
We still use \(*\) in constructing the graphs at subsequent levels.
The partitions coarsen as anchors are added or \(j\) increases,
by induction on the generating edges. At a fixed \(A,j\), let
\(p\) be the site mass distribution. Let \(\pi_B\) be coarsening
to \(P_j(A,B)\). For \(K(X,Y;Z)\) divide the full projected output row by
\(p(X)p(Y)\) and put its missing mass at \(Z=X\).
This equals conditional averaging over two independent
representatives: their repair projects to \(X\).
For a fixed actual \(y\) put
\(M_y(X;Z)=K(X,[y];Z)\), not the kernel at a fixed second
representative. The actual \(y\) chooses \(\pi_y\).
Symmetry cancels the missing row mass, so \(M_y\) preserves
\(p\). Every representative of \([y]\) becomes neutral
after adjoining \(y\); hence \(M_y\) fixes \(\pi_y\) exactly
for every \(y\).
The law \(p(X)p(Y)K(X,Y;Z)\) is symmetric up to \(O(\delta)\)
in total variation (only \(\delta\) mass was added).
For \(|A|\le S+2\), the fibers of \(\pi_B\) for \(|B|\le3\)
have size \(\le M\); so does the list of possible endpoints
of a tree with at most four fixed input sites. For the latter,
add one representative per input site; all the inputs and
every possible subsequent output are neutral in that partition.

\paragraph{A recovery and an exchange estimate.}
Choose a level \(j<J\) as follows. For fixed \(A\), \(Z\) of
law \(p\), a random list \(\mathcal L\) of at most \(M\) sites
containing \(Z\), and up to three independent fresh anchors
\(B\) independent of \((Z,\mathcal L)\), write \(Z^+\) for
projection to \(P_{j+1}(A)\). The entropy in \(Z\) left by
\((\mathcal L,B,\pi_B Z)\) is at most
\[
 c(A)=H(Z\mid Z^+,A)+M\tau\log M.                              \tag{S1}
\]
For each competitor with a different \(Z^+\), its probability
of merging under \(\pi_B\) is \(<\tau\) by construction. Unless
some such competitor merges, \(Z^+\) is recovered; on the
ambiguity event there are at most \(M\) choices. The ambiguity
event is determined by the decoder data, which proves (S1).
Sum the first term over \(j\): it telescopes and is at most
\(\log M\) since the final fiber has bounded size. After
averaging over \(|A|=s\) independent anchors and
\(s=0,\ldots,S+2\), one level \(j\) gives
\(\mathbb E_A c(A)\le\xi\) for all those \(s\).
Entropy in bits bounds modal decoding error.

At this \(j\) put
\[
 f_s=\mathbb E_{A,x}\log\frac{\mu([x]_A)}{\mu(x)},\qquad
 h_s=H(Z\mid A,X,Y)
\]
for independent \(p\)-site inputs and a kernel draw.
Then \(0\le f_s\le(s+1)\log D\) and
\(h_s\le f_{s+1}-f_s\). For the second inequality, draw a fresh
conditional representative \(y\) of \(Y\), independently of the
kernel draw given \(X,Y\), and predict \(Z\) by \(p\) in the
\(\pi_y X\)-fiber. Its cross entropy is exactly the displayed
difference, using stationarity.
There is \(s\le S\) with \(h_{s+1},h_{s+2}\le h_s+\xi\).
Otherwise jumps of length one or two increasing \(h\) by
\(>\xi\) give a sum \(\Omega(\xi S^2)\), contrary to telescoping.
For \(l=1,2\) compare the law of \(\pi_B Z\), \(|B|=l\),
given \(A,B,X,Y\) with its law given \(A,B,\pi_B X,\pi_B Y\).
The coarse conditional law is the actual kernel at \(A,B\),
by conditional sampling within sites. Its entropy is \(h_{s+l}\);
the fine law has entropy at least \(h_s-\xi\) by (S1) on the
list of possible outputs. Their mean relative entropy is their
entropy difference, so their mean variation distance is
\(\le\sqrt{\xi}\). Choose an actual \(A\) for which the sum of
the two errors and \(c(A)\) is \(O(\sqrt{\xi})\).
Below \(o(1)\) denotes uniform error as \(\delta,\xi\) tend
to zero. These choices prove existence; the algorithm can
just try the finite anchor lists and check the group table at
the end. No entropy computation is required.

\paragraph{A conditional comparison on the full list of operands.}
\label{short:weighted-site-critical-pairs}
Fix the chosen \(A,j\), its site law \(p\) and the same
site-averaged \(M_y\), with \(\pi_y\) from the actual anchor.
The three consequences of the preceding estimates are:
each \(M_y\) preserves \(p\) and fixes \(\pi_y\) exactly;
the \(p\)-input triple law is within \(\eta\) of each of its
permutations; and both the error in the decoder (S1) and the two
mean coarse-comparison errors (one or two independent anchors)
are at most \(\eta\), where \(\eta=O(\delta+\sqrt{\xi})\).
All bounds below are absolute multiples of \(\eta\) until the
fixed numerical cuts at the finite group construction. We compare
joint laws in total variation. If an argument is stationary
conditional on the old representatives and the next representative
is independent, the coarse-comparison bound applies even when the
past history is kept. This follows by integrating the distance of
the two conditional kernels against that history, not by assuming
independence of the argument and the history.

For independent retained representatives \(y,z\) and an independent
\(X\sim p\), draw \(U\sim M_y(X)\) and \(V\sim M_z(X)\) independently
given these inputs. In the order \(y,z\) draw \(W\sim M_z(U)\).
The second coordinate of \((\pi_yW,\pi_zW)\) is exactly \(\pi_zU\).
For its first coordinate use the coarse transition at \(y\) from
\(U\) and from \(X\): their starting projections agree, both
arguments have law \(p\) given \(y\), and \(z\) is fresh. Thus
the pair of projections is within \(2\eta\) of
\((\pi_yV,\pi_zU)\), retaining \(X,y,z\). Reverse the roles to
get the same intermediate law for the order \(z,y\).
In each order the endpoint has law \(p\) conditional on \(y,z\).
Use in (S1) the candidate list that is the \(\pi_z\)-fiber through
the endpoint. Because its endpoint law is \(p\) also conditional
on both representatives, this list and its endpoint are independent
of the other anchor \(y\) before the two projections are observed.
The same decoder from the projections, \(y,z\), works in the two
orders. Their endpoint laws are consequently within \(O(\eta)\),
including all the starting data.

\paragraph{Joint subset patterns and their gluing.}
On up to four independent \(p\)-leaves choose any ordered binary
tree with kernel \(K\). Its total, together with its leaves, has a
law independent of the tree up to \(O(\eta)\): the preceding
exchange compares \(((Xy)z)\) and \(((Xz)y)\), and swapping a
single gate costs \(O(\eta)\) by the symmetry of the triple law.
These moves give a rotation (swap the first two leaves of one
comb, exchange the last two, then swap inputs at its root).
Use rotations and swaps inside the larger tree. The subtrees
entering any one move have independent \(p\)-totals because the
leaves used by them are disjoint and \(K\) is stationary. The
conditional comparisons retain those totals, so their true internal
leaf data can be carried along; subsequent kernels contract error.
The number of moves needed here is bounded absolutely.

In a tree containing a prescribed proper subtree \(J\), put its
total \(Z_J\) first, and append the outside leaves successively
above it. This does not change the preceding comparison, keeping
\(Z_J\) as one input leaf of the upper computation. The candidates
for \(Z_J\) form a list of size at most \(M\) determined by its
own leaves. Append fresh retained representatives for the outside
leaves, conditional on their sites, as a list \(B\) of at most
three anchors. They are otherwise unused by the averaged
transitions and are independent of \(Z_J\) and its candidate list.
By neutrality every appended transition preserves \(\pi_B\), hence
the total reveals \(\pi_B Z_J\). The decoder (S1) has error at most
\(\eta\). The modal decoder from the leaves and total alone is
at least as good: after their sites are given, the auxiliary
outside representatives are independent of the transition draws.
Trees containing \(J\) have the same joint law of the leaves,
total and \(Z_J\) up to \(O(\eta)\), by comparing first inside
\(J\), then above it. One may use the decoder computed from a
single fixed such tree. On undefined inputs or a modal tie,
use a fresh \(p\)-draw. A tie costs at most twice the mean
modal error. Both the conditional distribution and this tie rule
are functorial under any transported isomorphism of the data.

Draw the leaves and total by one fixed tree, and each subset label
\(P_J\) by its own decoder on these same leaves and total. The
pattern can thus be coupled to any specified tree on all its
labels at once: couple the leaves and total first, then use the
decoder success for each of the finitely many labels. This also
proves the required \emph{joint grafting} statement. For a
partition of the leaves into disjoint blocks, take independent
patterns in the blocks and a pattern on their totals. A label
inside any block, or on a union of whole blocks, can be placed
in a tree respecting the blocks. In that tree the two experiments
have the same leaf-total law up to \(O(\eta)\); the specified
label is predicted by the same decoder in both. Couple on the
leaves and total, and apply the fixed finite union bound. This
gives the joint comparison for any collection of such labels,
without trying to glue separate marginals with no common decoder.
It also permits taking a marginal on fewer leaves.

\paragraph{Orientation and decorrelated input labels.}
Take a genuine independent site \(R\sim p\) and mark it by a retained point in it. With up to three other leaves set
\[
  H_J=(P_J,P_{\{R\}\cup J}),\qquad
  p_R(u,v)=p(u)K(R,u;v).
\]
We may use the left chain from \(R\) for the total. To obtain
independence of the decorated leaves, augment the leaves by their
independent retained representatives \(x_1,\ldots,x_d\)
(\(d\le3\)), use \(M_{x_i}\) in order starting at \(R\), and
write \(W\) for the last state. Let \(\pi_{-i}\) append all
representatives except \(x_i\). Jointly with \(R,x_1,\ldots,x_d\)
one has, up to \(O(\eta)\),
\[
   (\pi_{-i}W)_i\ \stackrel{\rm law}{=}\
   (\pi_{-i}U_i)_i,\qquad U_i\sim M_{x_i}(R)
   \text{ independently given these data}.
\]
Indeed, when the last step is added, all the earlier projections
are coarsenings of the old ones, unaffected by that step. The
new last projection is compared to the same coarse kernel at
the preceding state and at \(R\), with the at most two earlier
representatives as anchors. The projections of those starting
states agree, and both are stationary given these representatives.
This comparison keeps the earlier history and replacing the last
projection by its fresh conditional law is followed by the
induction on the earlier projections. In the tree starting with
\((R,x_i)\) the label \(P_{Rx_i}\) has exactly the projected
total \(\pi_{-i}W\), by neutrality. The pattern construction
transfers that identity with its stated error. Recover that label
and the independent \(U_i\) via (S1) on their candidate lists
from \(R,[x_i]\), with the other representatives fresh in the
corresponding tree. Taking the finite union of these comparisons
proves that the decorated leaves are independent with law
\(p_R\) conditional on \(R\), up to mean \(O(\eta)\).

Define the decorated product by the conditional law of \(H_{XY}\)
given \(R,H_X,H_Y\). On undefined inputs use \(p_R\); redirect
outputs of zero \(p_R\)-mass to \(p_R\). The latter change has
mean cost \(O(\eta)\): grafting identifies the law of \(H_{XY}\)
given \(R\) with \(p_R\) up to that error. Replacing the input
pair's law by two independent \(p_R\)-draws costs \(O(\eta)\).
This product is predictable. Given \(H_X=(X,U)\) and
\(H_Y=(Y,V)\), augment the two leaves by fresh representatives
\(x,y\) independently conditional on their sites. The total
\(W=P_{RXY}\) has projections \(\pi_yU,\pi_xV\) except on
\(O(\eta)\) mass, by the trees starting with \(RX\) and \(RY\).
In the left chain from \(R\) the total is stationary conditional
on \(x,y\). Therefore (S1) on one projected fiber recovers the
total, and the decoder already proved recovers \(O=P_{XY}\) from
the leaves and total. Using randomized auxiliary representatives
can only upper-bound the error of a modal predictor from the
two decorations themselves.

There is one further critical pair. For the old pattern keep
\((R,X,Y,W;U,O)\), where \(U=P_{RX}\), \(O=P_{XY}\). In the
new pattern use leaves \((R,X,W)\), total \(Y\), and the labels
\(P_{RX},P_{RW}\). For the marginal keeping \(U\), in the
tree starting at \(RX\) reverse the triple \((U,Y,W)\).
Its first input has law \(p\); conditional \(R,X\) given \(U\)
are retained on the same side of the comparison. For the marginal
keeping \(O\), start from the density
\[
 p(R)p(X)p(Y)K(X,Y;O)K(R,O;W).
\]
Reverse \((X,Y,O)\) to replace its part by
\(p(X)p(O)K(X,O;Y)\), retaining the remaining draw. Then
reverse \((R,O,W)\) to obtain
\[
 p(R)p(X)p(W)K(R,W;O)K(X,O;Y),
\]
the new tree for \(P_{RW}\). Each reversal costs \(O(\eta)\).
These comparisons alone would be only two marginals. In the new
pattern both retained labels are predicted by its actual decoders
from \((R,X,W,Y)\); transfer that success to each old marginal.
The union bound then replaces both old labels by those same
decoders on the common leaf-total data. This proves the \emph{joint}
comparison. In particular \((X,U)\) and \((W,O)\) have the
independent decorated law in the reversed pattern. The swap
\((W,O)\mapsto(O,W)\) changes \(p_R\) by mean \(O(\eta)\)
by the symmetry of the original site triple. Thus the two
input-output pairs, as well as the input pair, are within mean
\(O(\eta)\) of independent \(p_R\)-pairs.

Finally, apply the grafting comparison on \(R\) and three
other leaves. At a disjoint-block gate, the joint law of the
two decorated inputs and decorated union is the just established
decorated product triple to \(O(\eta)\). Thus both the pattern
output and a fresh conditional product draw agree with the modal
value to that error. Coupling the decorated leaf inputs with
independent \(p_R\)-draws and replacing the finitely many gates
gives the same endpoint in both bracketings and in both orders
of a two-input product, including its input labels, up to mean
\(O(\eta)\). Choose one actual \(R\) with the sum of the pair,
prediction, commutativity and associativity errors at most this
absolute bound. No estimate at an arbitrary fixed \(R\) is
asserted.

\paragraph{Finite canonical completion.}
Write \(p=p_R\) on its actual support of decorated letters.
Let \(t(a,b,c)\) be the stochastic decorated triple on independent
\(p\)-inputs. Divide its entries by the maximum of one and the
three pair densities relative to \(p\otimes p\). The resulting
sublaw is dominated on all three pairs and loses at most the sum
of the three pair excesses, \(O(\eta)\) mass. Below write
\(k_a(b,c)=t(a,b,c)/(p_a p_b)\) for this clipped law. Prediction
from independent inputs and the loss estimate imply, for every
fixed \(\gamma>0\), that the measured output has
\(k_a(b,c)>1-\gamma\) except on \(o(1)\) mass (by Markov's
inequality on the clipped predicted masses).
The pair domination at that triple gives
\(p_c\ge (1-\gamma)\max(p_a,p_b)\). Moreover the output marginal
is still within \(O(\eta)\) of \(p\). Uniformly in \(r\), for
\(Q(r)=\Pr_{a\sim p}(p_a\ge r)\) this yields
\[
    Q((1-\gamma)r)\ge 1-(1-Q(r))^2-o(1).
\]
Indeed, the two independent inputs both have weight below
\(r\) with probability \((1-Q(r))^2\). Outside that event
the output has weight at least \((1-\gamma)r\), up to the
prediction error and the change in its marginal.
Take the least weight \(m\) with cumulative mass at least
\(1/2\) from below. Then \(Q(m)\ge1/2\) and \(Q(r)\le1/2\)
when \(r>m\). Iterate downward \(j\) times from \(m\) for the
lower tail. Iterate downward \(j\) times from
\((1-\gamma)^{-j-1}m\) to a value above \(m\) for the upper tail.
Their masses are at most \(2^{-2^j}+o_j(1)\) and
\(1-2^{-1/2^j}+o_j(1)\), respectively. First take \(j\)
large and then \(\gamma\) small so both cutoffs lie inside
\([.99m,1.01m]\). Thus the set \(I_0\) in that interval has
mass \(1-o(1)\), uniformly over the finite alphabet.

For each \(a\in I_0\) retain the entries \(k_a(b,c)>.9\) with
\(b,c\in I_0\). These make a partial injection from \(b\) to
\(c\): two inputs at the same \((a,c)\) would contribute more
than \(.9p_a(2\cdot .99m)>p_a p_c\). The same computation
with the other input fixed shows that at one \((b,c)\) there
is at most one retained \(a\). There is at most one output at
each input pair by its pair bound. Complete each partial injection
to a permutation \(R_a\) of \(I_0\) by closing each directed
path, with isolated vertices fixed. Directed cycles are already
complete, so this rule is unique and transported. The missing
input-pair fraction on \(I_0\) is \(o(1)\), by prediction,
clipping, and the concentration of \(p\). Replacing the
stochastic operations by these permutations changes each of the
bounded two-step comparisons by \(o(1)\): extend by identity
off \(I_0\), so the distribution of an output from a
\(p\)-draw under any substituted permutation is dominated by
\((1.01/.99)p\). The unused independent leaf is still independent.
Restricting to uniform inputs on \(I_0\) changes the bounds only
by a constant factor. In normalized Hamming distance \(d\), the
following quantities are consequently \(o(1)\) in the uniform
mean over \(a\): missing input fraction,
\(\Pr_b(R_ab\ne R_ba)\),
\(\mathbb E_b d(R_aR_b,R_{R_ab})\), and
\(\mathbb E_b d(R_aR_b,R_bR_a)\). For the last use the two
associativity comparisons and the preceding commutation equality.

Keep \(a\) only if all four quantities are at most
\(\zeta=10^{-5}\). Write \(G\) for this set, and check
\(|I_0\setminus G|\le\zeta|I_0|\) and \(p(G)>3/4\).
For a signed word \(w\) of length at most six in the \(R_a\),
\(a\in G\), including the empty word,
\[
             \mathbb E_b d(wR_b,R_{wb})\le 6\zeta .
\]
Telescope from the right; each new argument is uniform. For an
inverse letter substitute \(b=R_a u\) and translate the distance
on the left by \(R_a\). Thus on a set of at least \(.98|I_0|\)
witnesses \(b\), both \(b,wb\) are kept and
\(d(w,R_{wb}R_b^{-1})\le .005\). If two such words are within
distance \(1/2\), they agree at at least one common witness,
so their distance is at most \(.01\). The threshold \(1/2\)
therefore defines an equivalence on these words. Bi-invariance
of Hamming distance and the gap imply compatibility with
multiplication whenever the unreduced words being compared have
length at most six.

Let \(E\) consist of equivalence classes of words of length at
most two, multiplying by concatenation and choosing any reduced
representative using a witness. These choices give the same class.
On three factors both bracketings agree with the unreduced word
of length at most six, proving associativity. The empty word and
reversal with sign change give the identity and inverses.
Two different kept letters differ at \emph{every} argument
covered for both; there are at least \((1-2\zeta)|I_0|\) such
arguments. Thus they give distinct positive elements of \(E\).
Different classes cannot share a witness pair \((b,wb)\),
so \(|E|\le |I_0|/.98\le 2|I_0|\). For any kept \(a\),
all but a \(3\zeta\)-fraction of indices \(b\) are kept and
commute with \(a\) as classes. For each \(w\) choose a witness
with both \(b\) and \(wb\) in this set, which is possible since
\(w\) is a permutation. The representative
\(R_{wb}R_b^{-1}\) then centralizes \(a\). The positive letters
generate \(E\), so \(E\) is abelian.

\paragraph{Recovering every permissible labeling.}
On this explicit finite group table compute its abelian structure
as follows. Trial division of the table size gives its primary
parts; element orders and these parts can be found by iterating
the table operations. For one primary group \(B\) of
exponent \(\ell^e\), compute the elementary groups
\(W_i=\ell^iB/\ell^{i+1}B\) and the kernels of the onto maps
\(W_0\to W_i\) induced by multiplication by \(\ell^i\). They are a
nested flag of subspaces. Choose a basis of \(W_0\) adapted to
this flag. For a basis vector first killed at \(i\), any lift
\(x\) satisfies \(\ell^ix=\ell^{i+1}y\) for some \(y\) in the
actual table. Replace it by \(x-\ell y\), of order exactly
\(\ell^i\). These lifts generate since they generate modulo
\(\ell B\) and \(\ell^eB=0\). Their cyclic orders multiply to
\(|B|\) by \(\sum_i\dim W_i=\log_\ell |B|\) and the adapted basis count.
This gives exact cyclic coordinates, verified on the whole
table, in polynomial time in its explicit size. Matching cyclic
primary orders gives one full table isomorphism when one exists.
Use unit scalings, swaps of equal cyclic orders and all allowed
elementary homomorphism additions for its full automorphism
group. To check generation, on cyclic factors of largest
\(\ell\)-power order the diagonal block is invertible modulo \(\ell\)
by the action on the last nonzero \(\ell\)-power of \(B\). Gaussian
elimination over that local ring reduces the block; the off-diagonal
blocks in both directions clear by the allowed homomorphisms.
Induct on the remaining exponent. Coordinate choices do not
fix an isomorphism: the full group is used after aligning any
two coordinate systems. Its logarithmic order is at most
\((\log_2 |E|)^2\).

The target's anchor and orienting site are those specified by the
tried images of the source marks. It does not choose a new
anchor or orienting site by a new search order. The true transport
preserving the chosen source markers carries
the rational pattern, all distance classes of signed words, and
the marked set of positive elements of \(E\) to the corresponding
target objects. In particular it preserves equality of the
first coordinates of positive elements. All computations defining
the table are equivariant: path completion, probabilities, tie
distributions and distance classes use only their indicated data.
Choosing some witness to compute a product or some cyclic
coordinates to compute the group does not designate either as
an extra mark. Run the comparison in \GroupClass{} on the full table
isomorphism coset for the occupied positive elements and their
equivalence by equality of first coordinates. Take its actual
image on the equivalence classes. These are the visible old sites;
their old mass exceeds \(3/4\) because \(p_R\) projects exactly
to the original site distribution. Every original transporter
consistent with the tried source marker images is retained in
this necessary coset. These site maps do not by themselves
certify any original graph map. Use their full preimages and
the later exact original-domain tests for the true answers,
on each homogeneous side as well as on the comparison between the two objects.
The probabilistic constructions above are computations of
rational laws, not random choices in the algorithm: enumerate their
bounded number of arguments and sum or condition on the indicated
events. Ties use their stated rational laws. The word tables and
commutation, decoding and probability comparisons have fixed
polynomial cost in the explicit site and input tables once the
markers are fixed. In particular the finite table has at most
twice the square of the number of sites as its degree. Its order
and paid comparison in \GroupClass{} do not require a larger
parameter or a new independent search over data-dependent labels.

All stages use only polynomial tables for fixed \(D,L\)
apart from that comparison in \GroupClass{}. Tree laws have at most
four leaves, and only a fixed number of rational arithmetic
stages; the initial partition search enumerates
\(O((1+\log D)^3)\)-long lists. Check the exact size, table,
injection, mass and generator guards. The uniform \(o(1)\)
proof supplies fixed sufficiently small rational constants
independent of \(D,L,\mu\), and a successful tried list if
no finite growth exit occurs. Transport never depends on
independent target tie-breaking except for fixed rational
choices (or the prescribed tie distributions). This proves
the lemma at the precision used by the procedure.

\subsection{Detecting a simple quotient on triples}
\label{dr:triple}

Let \(K\triangleleft H\triangleleft P\le\operatorname{Sym}(X)\),
with \(K\) normal in \(P\) as well, \(H\) transitive, and
\(\pi:H\to\prod_i T_i=H/K\) a quotient by isomorphic nonabelian
simple factors transitive under \(P\). If their least proper
index \(\mu\) exceeds an absolute constant, some ordered triple
has stabilizer image containing no pure factor. For
\(T_i\simeq\operatorname{Alt}(\kappa)\), there is moreover a
nonzero real function on \(X^3\), invariant under \(K\) and
centered under each factor. An epimorphism to one such simple
group is detected on kernel-orbits of triples even if the
given action is intransitive.

\paragraph{Induction and the piece rule.}
We induct on the degree. With a transitive \(P\) but possibly
intransitive \(H\) in a smaller degree, we can instead
four-color the domain so that the color stabilizer excludes
every pure factor, using at most three positive marks per
\(H\)-orbit of size \(\ge\mu\), none on smaller orbits.
For each factor, its quotient map on \(H\) factors through the
action on some orbit: otherwise all orbit kernels map onto
the factor and their iterated commutator in their intersection
does too. Such an orbit has size \(\ge\mu\): a quotient onto
the simple group in smaller permutation degree would give a
proper subgroup of smaller index by the first stabilizer drop.
On one orbit select a \(P_O\)-orbit of available
factors and transport that choice to all orbits. This covers
all factor indices by transitivity. Apply the smaller-degree
transitive assertion to that selected quotient and put three
distinct positive colors on the triple (using fewer for
repetitions). The same orbit argument reduces the arbitrary
intransitive single-factor claim to a transitive one.

More generally take pieces permuted transitively by \(P\),
with \(B\) the kernel in \(H\) on their names. If \(B\) maps
onto the full quotient and the common kernel on their
contents is killed by \(\pi\), each factor on \(B\) is
available on some piece by the same commutator argument.
It is then available on the whole \(H\)-stabilizer of that
piece: its pointwise kernel commutes with \(B\) modulo the
kernel of the selected factor, so its factor image is
central and hence trivial. Transport the selected orbit of
available factors as above. Only one piece per \(H\)-orbit
is needed, since \(H\) acts trivially on factor indices.

For a nontrivial block system of \(P\), the block kernel in
\(H\) has either trivial or full quotient image. In the first
case use induction on the block action and lift the three
blocks to points. In the second, \(H\) is transitive on the
blocks, so the piece rule makes all factors available on
one block, whose \(H\)-stabilizer is transitive inside it and
whose \(P\)-stabilizer remains factor-transitive. Apply induction
there. Hence assume \(P\) primitive.

\paragraph{Nonabelian minimal normal subgroup.}
Choose \(N\le H\) minimal nontrivial normal in \(P\);
it is transitive. If \(N=S^I\) is nonabelian and \(\pi(N)\ne1\),
then \(N\) maps isomorphically onto the full quotient,
\(H=NK\) and \([N,K]=1\). For \(K=1\), a point stabilizer
cannot contain a whole normal factor, by faithfulness.
Otherwise \(K,N\) are commuting transitive groups, hence
opposite regular copies. Identify the domain with \(N\);
fix its identity and an element with nonidentity entry in
every factor. Conjugation by the point stabilizer then
excludes every pure factor.

Now \(N\le K\). If \(C_H(N)\ne1\), it is an opposite regular
copy, also minimal normal in \(P\): the point stabilizer
permutes its simple factors as it does those of \(N\).
If this opposite copy has nontrivial image under \(\pi\), the
preceding case applied to that copy finishes the proof. Otherwise
it is killed by \(\pi\). The kernel of the action on \(I\), modulo
\(NC_H(N)\), embeds in \(\operatorname{Out}(S)^I\), so is
solvable by Schreier; the quotient \(\pi\) therefore factors
through the action on \(I\).

Fix \(o\in X\) and set \(D=N_o\). Since \(P=NP_o\), the
factor projections of \(D\) are all proper or all full. If
proper, their product is \(P_o\)-invariant and must equal
\(D\), by maximality of \(P_o\). Identify \(X\) with the
product of these factor coset spaces. Apply the four-color
assertion on \(I\), whose degree is smaller, and encode its
two bits by the coordinates at which two more points differ
from \(o\). Their triple stabilizer preserves the coloring.
If the projections are full, \(D\) is a product of
diagonals on equal-size strips of length at least two
(faithfulness excludes singleton strips). Here
\(|X|=|S|^{|I|-\#\mathrm{strips}}>|I|\).
If the strip kernel is killed by \(\pi\), use the two-bit
coding on the product of strip coset spaces. Otherwise the
piece rule on \(I\) selects one strip per \(H\)-orbit.
Four-color its axes for the selected factors by the
smaller-degree assertion; at most \(3|J|/\mu<|J|/2\) axes
in strip \(J\) have nonzero color. Represent the two bits in
each strip coset by the identity and a fixed nonidentity
element in its coordinates. Fixing \(o\) preserves coordinate
entry-equality partitions within a strip: an automorphism
preserving a diagonal applies common automorphisms in the
identified coordinates, and a change of coset representative
is common translation. The majority class recovers the zero
bit. Each selected strip has some nonzero bit and is alone
among selected strips in its \(H\)-orbit. Thus fixing the
two cosets and \(o\) imposes the intended color restrictions.

\paragraph{Affine case.}
An abelian \(N=V\) is regular elementary abelian. Write
\(P=V\rtimes L\), \(H=V\rtimes J\); \(L\) is irreducible
and \(V\) is killed by \(\pi\). We seek the origin and two
vectors. If \(L\) permutes a nontrivial direct decomposition
transitively, use the two-bit zero/nonzero code on summands
when the summand kernel is killed. Otherwise the piece rule
selects summands, one per \(J\)-orbit. Induct on their
affine spaces with the induced linear stabilizers and their
translations. Translate the first point to zero. In each
selected summand at least one of the remaining vectors
is nonzero (the whole stabilizer maps onto the selected
quotient). Their direct sums, zero on the other summands,
therefore enforce the required restrictions at once.

Assume \(L\) linearly primitive. Restriction to a normal
subgroup is homogeneous: translates of a simple submodule
span, and multiple isotypic parts would be a permuted
decomposition. Each constituent is faithful. Thus an
abelian normal subgroup is cyclic, acting inside an
endomorphism field. Choose a maximal abelian normal \(Z\)
and begin with \(C=C_L(Z)\), so \(\pi(J\cap C)\) is full
since the discarded action is abelian. Choose minimal
nontrivial normal \(D/Z\) of \(L/Z\) inside \(C/Z\);
\(D\) is nonabelian and \(Z(D)=Z\).
While \(J\cap C_C(D)\) still has full image, replace
\(C\) by \(C_C(D)\) and repeat. This is a strict descent
with \(Z\le C\), which cannot reach \(Z\) with full image.
At termination \(\pi(J\cap C_C(D))=1\), by factor
transitivity (the affine translations act trivially there).

Write \(V=U^m\) for \(D\), \(E=\operatorname{End}_D U\),
\(Q_1=|E|\), \(d=\dim_E U\). Density identifies the image
algebra of \(D\) with \(\operatorname{End}_E U\).
The subgroup \(L_0\) fixing \(E\) has cyclic quotient;
on \(d\)-by-\(m\) matrices its elements act by left and
right multiplication, since automorphisms of the
left matrix algebra are inner and its centralizer is the
right algebra. Write \(\sigma\) for its left projective
action. Then \(\ker\sigma=C_{L_0}(D)\), and \(\pi\) on
\(J_0=J\cap L_0\) factors through \(\sigma\) and is onto:
\([J_0\cap C_L(D),J\cap C]\le J\cap C_C(D)\) has trivial
image, so that kernel centralizes the full centerless
quotient. It suffices to find a line in \(E^d\) whose
\(J_0\)-stabilizer has no pure factor in its image, then take
a rank-one matrix with that column space. The cyclic
quotient cannot introduce a pure perfect factor on passing
to its full stabilizer.

If every \(\operatorname{rk}(g-\lambda I)\ge d/6\), a
projective matrix \(g\) fixes at most a \(2Q_1^{1-d/6}\)
fraction of lines, by counting its eigenspaces.
For \(D/Z\) elementary abelian, representatives are
conjugation eigenvectors with different characters by the
nondegenerate commutator pairing; thus \(|D/Z|\le d^2\).
The conjugation action fixes \(Z\) pointwise in \(L_0\);
the kernel on \(D/Z\) has size \(\le|\operatorname{Hom}(D/Z,Z)|
\le |D/Z|\). Hence \(\log|\sigma(L_0)|=O((1+\log d)^2)\),
and \(d\) grows with \(\mu\). Each noncentral matrix of
\(D\) has all eigenspaces of dimension \(\le d/2\) because
some conjugation rescales it nontrivially. For a nonidentity
\(g\) in \(\sigma(L_0)\), take \(a\in D\) with
\(gag^{-1}\ne a\). The difference \(gag^{-1}-a\) has
rank \(\ge d/2\): apply the eigenspace bound to
\(gag^{-1}a^{-1}\), or use full rank for a nonidentity
scalar. Its rank is \(\le2\operatorname{rk}(g-\lambda I)\).
The union bound finds a line avoiding all nonidentity \(g\).

Otherwise \(D/Z=S^e\) for a nonabelian simple \(S\):
the perfect derived preimages of the individual factors
commute and generate \(D\) modulo \(Z\). Over the algebraic
closure, \(U\) is a tensor product of their nontrivial
irreducibles (density gives absolute irreducibility;
separate each commuting factor and its multiplicity space).
Their common dimension is \(d_0\ge2\) by transport,
so \(d=d_0^e\) and each factor algebra over \(E\) has
dimension \(d_0^2\).
If \(\pi(J\cap D)\ne1\), minimality gives
\((J\cap D)Z=D\) and \(D'\cap\ker\pi\le Z\).
Elements of \(J_0\cap\ker\pi\) centralize \(D'\) modulo
\(Z\), hence exactly by perfection; they also fix \(Z\).
Thus \(\sigma(J_0)=\sigma(D')\simeq T^h\), with its pure
factors from these perfect groups. None can fix a line:
its action there would be trivial by perfection, while
its restriction on the tensor is a sum of nontrivial
irreducibles. Any line works.

If \(\pi(J\cap D)=1\), the image factors through the
permutation of the \(e\) axes. Indeed \(\sigma(L_0)\)
embeds in \(\operatorname{Aut}(D/Z)\) since
\(\operatorname{Hom}(D/Z,Z)=1\). Commutators of two inner
preimages in \(J_0\) act as commutators of the first with
a member of \(D\), killed by \(\pi\). Hence the inner
preimage has abelian image and the axis kernel modulo
it is solvable by Schreier; the normal image of that
kernel is trivial. Thus \(e\ge\mu\), and the action
on the factor algebras gives
\(\log_{Q_1}|\sigma(L_0)|\le ed_0^4+\log(e!)=o(d_0^e)\).
For an axis mover choose a rank-\(\lfloor d_0/2\rfloor\)
idempotent \(F\) in the moved tensor factor over the
algebraic closure. Its conjugate lies in a different
factor. With \(a=\lfloor d_0/2\rfloor/d_0\),
\[
 d/3\le2a(1-a)d=\operatorname{rk}(gFg^{-1}-F)
                           \le2\operatorname{rk}(g-\lambda I).
\]
The first inequality uses the range of the rounded half-rank
fraction. For the equality, the commuting idempotents act on
different tensor factors, so the difference has rank equal
to the sum of the two dimensions where exactly one of them
acts as the identity. For the last inequality, multiply the
difference on the right by \(g\) and write the result as
the commutator of \(g-\lambda I\) with \(F\). Each of the
two products has rank at most that of \(g-\lambda I\).
The union bound excludes all axis movers on some line.
This completes the induction.

\paragraph{The centered witness.}
Let \(U_0\) be the quotient image of the triple stabilizer.
On each proper coordinate projection choose a nonzero
centered function on its coset set. The joint projection
to full coordinates is a product of diagonals, independent
of the proper projections: a common nontrivial quotient
would have a simple factor \(T\), which cannot be a
section of the product of proper projections. The
diagonal strips have length \(s\ge2\), by the triple
property. On a strip written in its common alternating
chart use
\[
 (g_1,\ldots,g_s)\longmapsto
 \sum_{j=1}^{\kappa}\prod_{i=1}^s
 \bigl([g_i(j)=1]-\kappa^{-1}\bigr).
\]
It is right-diagonal invariant and centered under each
factor. At the identity its numerator is
\((\kappa-1)^s+(\kappa-1)(-1)^s\ne0\).
Multiply the coordinate and strip functions, pull back
from the quotient cosets to the triple orbit, and extend
by zero. This is the required nonzero centered witness.

\section{Recursion on the nonalternating factors}
\label{app:E}\label{dr:stars}

A local comparison at a simple factor determines which of its
inner automorphisms can be realized on the corresponding star.
Even if every inner automorphism occurs, the choices at two factors
may be linked. Proposition~\ref{dr:nostar} tests first for a missing
inner automorphism, then for such a link. When neither gives a
restriction, the proof constructs the corrections on the whole
list of positions and uses them to normalize the comparison.

The count in Lemma~\ref{rate:driver} depends on using a single
normal series. Each time the group changes we intersect that series
with the new kernel. This lets us measure two successive comparisons
on the same layer even if the orbits have split.

Keep the original tested log scale \(k\), with \(n=2^k\), and the
actual faithful set \(|X|\le n^A\). In particular the medium-group procedure
does not reset \(k\) on a smaller effective faithful domain.
Write \(D=D_{\rm cut}\) as in Section~\ref{sec:layers}.
A nonalternating nonabelian simple factor is high at \(u\)
when its log order exceeds \(\lambda=D u^2 k^2\). We retain
the bound \(2^{\eta k}\) on alternating degrees, with \(\eta\le u\).

Under this bound it suffices to test the composition factors.
Indeed, any simple section of a group is a section of some
composition factor. Intersect a composition series with the
subgroup mapping onto the simple section and take images.
One step must account for the entire simple quotient.
A section of a nonalternating factor of log order at most
\(\lambda\) has log order at most \(\lambda\). For an
alternating factor of degree \(a\), every nontrivial section
\(S\) has \(\mu(S)\le a\). To see this, in a subgroup mapping
onto \(S\) fix the \(a\) points one at a time. At the first
step where the image becomes proper its index is at most the
index of that point stabilizer, hence at most \(a\). Thus for
a nonalternating nonabelian simple section of such a factor,
\[
      \log |S|\le D\log^2\mu(S)\le D\eta^2k^2\le\lambda .
\]
Here the first bound is the choice of \(D\), the second uses
the alternating degree bound and the third uses \(\eta\le u\).
The same argument with a normal series of length two shows that
the section bounds are preserved under extensions. They are
preserved under sections by transitivity. The simple group bounds in Appendix~\ref{app:B} give high minimum index
at least \(n^{c_A u}\), log order \(O_A(k^2)\), and for a classical
chart \(d\log q=O_A(k)\), \(d^2\log q\gg_A u^2k^2\).
In particular \(d\gg_A u^2k\), \(\log q=O_A(u^{-2})\).
Fixed powers of the original degree \(n^{O_A(1)}\) are allowed without changing
the inherited cut.

An ordinary task has \(K\triangleleft E\le\operatorname{Sym}(X)\),
\GroupClass{} parent \(H=E/K\) on a supplied faithful retained domain, and a
query on a supplied \(E\)-set \(Y\). In the procedure for groups specified by relations retain the
actual literal set of allowed maps of \(K\) on \(X\) and the partial \(K\)-equivariant
bounded-tuple decoders onto \(Y\) (separate roles allowed). At a low
\(K\) use the direct decoder incidence of
Subsection~\ref{short:outer-handoff} and Lemma~\ref{alg:extension},
restoring the preimage. In the medium-group procedure \(E\) is a subgroup of
the original medium group, and each promoted \GroupClass{} parent is a
quotient of such a subgroup, hence medium. Keep the same supplied
actions and dispense only with literal certification and the decoders
of \(Y\). At a low \(K\) use Proposition~\ref{rate:mediumextension}
instead. No medium prescribed-position subroutine occurs inside
the star descent. Both cases start with \(E=K\). All pair comparisons
below include both homogeneous sides and use whole preimages.
If an intermediate necessary cross is empty, it proves the original
cross is empty, not that its attained overgroup is an original
stabilizer. Complete the original self-comparisons on both sides
under their attained necessary homogeneous restrictions, restoring
the harmless source corrections in any normalized cut. Equivalently,
compute the exact self-comparisons independently from the start;
they use the same cost.

\begin{lemma}[Packing and a transitive kernel]\label{dr:pack}
If \(P\le\operatorname{Sym}(\ell)\) surjects onto a product \(T=\prod S_j\)
of nonabelian simples, then \(\sum_j\mu(S_j)\le\ell\), where \(\mu\) is
least faithful degree. If a normal subgroup in the kernel is transitive,
then \(\log |T|=O(\log^2(\ell+1))\).
\end{lemma}
\begin{proof}
The quotient has no nontrivial abelian normal subgroup.
Kov\'acs and Praeger~\cite[Theorem~1]{KP} bound its least
faithful degree by \(\ell\). Easdown and Praeger~\cite[Theorem~3.1]{EP}
show that the degrees of the simple factors add. These bounds
do not require constructing the quotient representation.

For the second assertion, delete the pure factors of \(T\) one at
a time and take full preimages in \(P\). This is a descending
normal-step chain with quotient \(S_j\) for each deletion.
All preimages contain the given transitive normal subgroup and
act faithfully on the same orbit, so every step is marked for
the quadratic budget of Lemma~\ref{dr:budget}. Their total
weight is \(\log|T|\), giving \(O(\log^2(\ell+1))\).

\end{proof}

\begin{lemma}[Six-point probe]\label{dr:probe}
On a faithful set \(Z\) of a nonabelian simple \(S\), a proper
subgroup has different six-tuple orbits. A nontrivial proper
subgroup's orbit partition on \(Z^6\) is not even preserved by \(S\).
If \(S\le F\le\operatorname{Aut}(S)\) acts compatibly on \(Z\)
and \(|Z|<|S|\), any \(P\le F\) whose six-orbits contain the
\(S\)-orbits contains \(S\).
\end{lemma}
\begin{proof}
Restrict to a nontrivial \(S\)-orbit and pass to a nontrivial primitive
quotient. In the first claim orbit equality persists and makes the
smaller group primitive; Praeger--Saxl's six-closure theorem gives
equal socles. If the orbit partition of a nontrivial subgroup were
preserved, its permutation kernel on the parts would contain that
subgroup and therefore all of \(S\), giving forbidden orbit equality.
For the last claim instead take a primitive quotient under
\(\langle S,P_\Delta\rangle\) of a nontrivial \(S\)-orbit \(\Delta\).
Tuple matching within \(\Delta\) uses \(P_\Delta\); its tuple
orbits already contain the \(S\)-orbits there, so they equal
those of the join. This descends to the quotient.
This primitive action is faithful (its kernel missing \(S\)
centralizes \(S\)) and \(S\) is transitive nonregular by order.
Thus \(S\) is the unique minimal normal subgroup, since any
other would centralize it and be transitive. The descended
\(P_\Delta\) has the same six-orbits and hence the same socle.
\end{proof}

\subsection{Choosing compatible coordinates}
For normal \(B\le L\) in \(E\) with \(L/B=\prod_{a\in I}S_a\)
high, put \(N_a=\ker(L\to S_a)\). In \(X^3/N_a\) take the stabilizers
\(U_a\) of the nonfixed \(S_a\)-labels. They exist by three-point
visibility (Section~\ref{dr:triple}), are proper and nontrivial
since \(|S_a|>|X|^3\). Two triples differing in just the \(a\)th
orbit label, the first nonfixed there, decode its index and that
stabilizer. Every such label is exposed by lifting one pure inner
move. The decoder is equivariant and uses six coordinates of \(X\).
The chart maps \(\theta_a(g):S_a\to S_{ga}\) are read faithfully on
the \(U_a\)'s: a normal kernel not containing \(S_a\) centralizes it
in \(\operatorname{Aut}(S_a)\). Transport charts across each axis
orbit and let \(F_a\) be its automorphism group, containing all inners.

Here is the small supplement in a chart
\(\bigl(\log |W_a|=O_A(u^{-2})\bigr)\) used below.\label{dr:small}
Use the genuine chart with dimension at least \(20\), as ensured by
the dimension inequality at the polynomial floor.
Use the classical automorphism and order formulas in high
rank~\cite{Steinberg,Kleidman}.
The outer maps are the indicated field, graph and diagonal maps:
for linear type use one diagonal entry with primitive value, field
and inverse transpose; for unitary use one primitive norm-one entry
in an orthonormal basis and field maps; for symplectic use the
Lagrangian multiplier and field maps. In orthogonal type use all
similarities on one hyperbolic plane and the anisotropic part,
extending their multiplier on one half of every remaining
hyperbolic pair, with field maps in split/norm coordinates.
In odd dimension use isometries, as multipliers are squares.
These maps supply the two components of the orthogonal isometry
quotient (reflection or Dickson component and, in odd characteristic,
the spinor class obtained by a diagonal on the hyperbolic plane).
Even-dimensional multipliers are all realized, using multiplication
on the anisotropic norm plane when present. This gives the standard
projective indices: for \(\operatorname{PSL}_d(q),\operatorname{PSU}_d(q),
\operatorname{PSp}_{2m}(q),\operatorname{P}\Omega_{2m+1}(q)\)
(\(q\) odd), and \(\operatorname{P}\Omega_{2m}^{\pm}(q)\), respectively,
the outer orders are
\(2f(d,q-1),\,2f(d,q+1),\,f(2,q-1),\,2f,\,
2f(4,q^m\mp1)\), \(q=p^f\).
The listed maps generate a bounded group: off the bounded block
they are common scalars or multipliers, field maps and the stated
graph involution. Compute their group, intersect with \(F_a\),
and check the whole outer image. Containment of the inners in
\(F_a\) ensures no outer class is lost. For constructive inners
and automorphisms, close the conjugates of a proper stabilizer
from \(U_a\) under these maps; at most \(|X|^3|\operatorname{Out}(S_a)|\)
labels suffice and the action is faithful by the same centralizer
argument. Use the full listed outer supplement before its
intersection with \(F_a\) when an extra chart isomorphism is needed.
This uses retained group and chart operations, not a regular action
of \(S_a\).

The \(W\)-cut requires \(\theta_a(g)\in W_a\) in the transported
charts. Correct the \(E\)-generators by independent inners to
preserve \(E/L\), and include \(B\) and lifts of the independent
\(W_a\cap S_a\). This is the full cut and exact remaining kernel.
In the literal case color the \(W_a\)-orbits of ordered tuples on
\(U_a\) of one more than its base length, with common charts across
the axis orbit. Fixing a base and one extra point at a time forces
the same allowed chart map on the entire role; pull back through
the six-coordinate decoder. For an ordinary literal comparison
the normalization of maps between charts and the actual correction tuples are
proved in Section~\ref{short:actual-cross-chart-start}. For medium
scope use the cut itself, without that certification.

\begin{lemma}[Invisible factors]\label{dr:invisible}
Suppose the \(K\)-action on a supplied \(E\)-set is low. One can
restrict \(E\) to a low intersection with \(K\), preserving the
entire joint image on this set and \(E/K\). If \(K\) is literal
the new intersection is literal. Restore the full original
joint kernel on return.
\end{lemma}
\begin{proof}
In an \(E\)-chief series through the joint kernel choose a high
product there. The \(W\)-cut loses some pure inner but preserves
the joint image because all correcting lifts are in that kernel.
Repeat inside the attained group. There are at most \(\log_2|E|\)
strict drops. The original kernel is obtained from the two
supplied actions, not inferred from the restricted group.
\end{proof}

\begin{proposition}[Shared retained comparison]\label{dr:nostar}
After the alternating cap, an ordinary task with the stated
literal set of allowed maps and decoders reduces to the \GroupClass{}, low
and literal extension terminals. With a medium group the same
reduction uses the generated-low-kernel medium extension and
does not need those decoders. Both return the complete exact
original answer, with the quantitative requests in
Lemma~\ref{rate:driver}.
\end{proposition}

\noindent\emph{Proof of Proposition~\ref{dr:nostar}.}
The proof occupies the following subsections. We first bound the
number of layers and the number of times a factor can be moved to
the quotient at a given layer. We then prove that the tests used to
find a restriction are invariant under the allowed maps. Finally,
we show how to lift the answers if all the tests succeed.

\subsection{A fixed normal series and its progress measure}
At the root build \(1=N_0\le\cdots\le N_d=K\): take the low
radical, the socle modulo it, the additional solvable outer layer
in the socle-factor kernel, then repeat on the factor
permutations. The radical is computed by successive low minimal
normals. The quotient with no low radical has faithful
conjugation on its socle. Lemma~\ref{dr:pack} reduces the degree
by at least \(n^{c_Au}\) per new socle step. Thus \(d=O_A(1/u)\);
each interval is low or embeds in a product of fixed, not
permuted, groups of log order \(O_A(k^2)\).

Keep the series; for a changed kernel intersect to obtain \(M_s\).
Write \(B_s/M_{s-1}\) for the low radical and
\(L_s/B_s=\prod_{a\in I_s}S_a\) for the socle of \(M_s/B_s\).
Each high chief product in an interval is a section of a single
fixed coordinate: intersect its numerator with the low base and
successive coordinate kernels, whose normal images drop in one
step from full to trivial. Consequently the \(M_s\)-orbits of
simple factors have \(O_A(u^{-2})\) factors, and \(M_s/L_s\) is low
by the solvable outer base and their factorial bound. The \(W\)-cuts
through \(s\) make the intersection with \(M_s\) low, preserving
the image modulo \(L_s\); earlier cuts leave the full later inner
images because they preserve the image modulo the earlier layers.

Let \(w(A)\) be the sum of log orders of high composition factors;
it is additive in normal series, monotone on restrictions and
sections by intersecting a series, lowness and order. On a
transitive image \(P\) of one interval on at most \(n^C\) points,
with its inherited low-base-by-fixed-coordinates presentation,
\(w(P)=O_C(u^{-2}k^2)\).\label{dr:orbitweight}
Indeed, put \(R\) equal to its low radical. Each minimal normal
in \(P/R\) has log order \(O(k^2)\). At most \(O_C(1/u)\)
such normals move the \(R\)-orbits: the stabilizer of one orbit
omits a pure factor of each mover; the projection must be
proper, as a full projection without the pure factor requires
index at least its order \(>n^C\). Multiply the proper
projection indices. The other normals are seen on each
\(R\)-orbit: one not seen there would be invisible on all by
normality, contradicting the commutator argument on the pointwise
kernels. The induced quotient on one orbit kills the transitive
\(R\)-action; Lemma~\ref{dr:pack} bounds its log order by \(O_C(k^2)\).
Each seen normal contributes a simple of order \(>2^\lambda\).
The full socle has log order \(O_C(u^{-2}k^2)\), at most
\(O_C(u^{-4})\) simple factors, and its automorphisms add only
low outer/axis contributions. This gives the bound.

The first nonlow \(M_i\) of an ordinary task has low \(B_i\).
Measure progress by advancing \(i\), then decreasing
\(b_i=\max_{O\in Y/M_i}\lfloor w(M_i^O)/\lambda\rfloor\),
with the empty maximum zero. At this first layer \(M_i\) has
the interval hypothesis above (all earlier part is low).
Indeed \(M_i/M_{i-1}\) lies in its frozen interval and the
orbit images retain the low-base-by-fixed-coordinates form.
Strict restarts retain just one continuation, replacing the
kernel by its intersection, and cannot worsen this measure
(weight is hereditary). Temporary comparisons at a later layer
either complete their own comparison or produce one necessary
strict restriction of the ordinary caller. The caller must keep
its own actual group, not a temporary cut used inside a comparison.

\paragraph{Above a layer and oriented occurrences.}
At layer \(t\), compare data blind to \(L_t\) by the \(W\)-cuts
through \(t\), followed by an ordinary call at an advanced
layer, and restore the entire projected answer and its preimage.
The basic domain is
\(\Sigma_t=(X^3/M_t)\sqcup I_t\) with the orbit and
axis decoders. For bounded-tuples of axis occurrences \(e\),
a supplied groupoid may require
\begin{equation}\label{dr:groupoid}
 ((gK),\sigma_e(g))\in\Theta_{e,ge},
\end{equation}
where \(\sigma_e\) lists actual outer chart maps. Orient each
occurrence by \(\omega\) in the product of its bounded outer groups;
\(g\) sends it to \((ge,\sigma_e(g)\omega)\). Between \((e,\omega)\)
and \((e',\omega')\) allow the \GroupClass{} parent map \(h\) iff
\((h,\omega'\omega^{-1})\in\Theta_{e,e'}\). On formal \(H\)-translates
identify \(h_1x\) with \(h_2y\) exactly when \(h_2^{-1}h_1\)
is the indicated map from \(x\) to \(y\). Composition and inverse
make this an equivariant equivalence, and the reference automorphisms give
the exact \GroupClass{} objects. Align their occupied multiset
by Lemma~\ref{dr:occupied}, then impose the actual assignment
of attained palette objects to the oriented occurrences, not its
marginals. This graph is blind to \(L_t\) and uses the advanced
call. For the literal pullback choose a representative of each
kernel orbit after the cuts; an ordered tuple decoding its
indices and their \(W\)-bases fixes the oriented occurrence,
and the kernel fixes its palette value through \(H\). The
orbit of the tuple thus decodes that orbit equivariantly.
Use actual role names, with no claim of an equivariant choice of
bases. This returns the required whole answer modulo \(L_t\);
a general outer constraint itself is not asserted to be literal.

\subsection{Stabilizers of small sets of coordinates}
Abbreviate \(B=B_t,L=L_t\) and let \(T_a\) be the preimage
in \(L\) of pure \(S_a\). At the ordinary layer \(t=i\), the
star \(D_a\) is the union of \(M_t\)-orbits of \(Y\) whose induced
\(L\)-action sees \(S_a\). Outside it \(T_a\) acts through a
product of images of \(B\), hence low: the pointwise orbit
kernel surjects onto pure \(S_a\) there. For each axis pair first
require its actual move (or return empty); twist the target back
and compare the stars in \(E_a\), with kernel
\(K_a\cap\ker\theta_a\) and parent in \(H\times F_a\).
In the literal case pin \(U_a\) to make the new kernel literal.
This promotion advances: on a star orbit an element of
\((M_t)_a\) fixing the orbit pointwise commutes modulo its pointwise
kernel with \(L\), so its \(\theta_a\) centralizes \(S_a\).
The \(\theta_a\) action is thus a quotient of the orbit action
and contains \(S_a\); its kernel loses weight at least
\(\log|S_a|>\lambda\), even after passing to each new orbit.
Promotions only adjoin the one genuine chart domain. Empty
stars need just the axis test. For temporary tasks the stars
and their direct solves are specified below. The star group \(A_a\)
is the kernel over the \emph{old} parent \(H=E/K\) in its completed
homogeneous answer in \(E_a\), not the kernel over the promoted
parent in \(H\times F_a\). It is the full stabilizer of the star
inside \(K_a\), so its inner image can be nontrivial. Impose role statuses
and align by the explicit above-layer comparison; strict results
restart once. Later cuts are necessary on the full original set of allowed maps.

Two cuts will be reused. For a chart groupoid on
\((gK,\theta_a(g))\) whose automorphisms over parent identity miss
\(S_a\), replace those automorphisms by their orbit-color stabilizer
on \(U_a^6\). The cut still misses the inner group by
Lemma~\ref{dr:probe}. Enlarge crosses by the same automorphism actions,
which are transported by all original maps. First solve for
the outer classes by \eqref{dr:groupoid}; then independently
correct the allowed charts by pure inners. Include \(B\)
and all allowed pure homogeneous kernels. In the literal case
the orbit colors are the equivalence classes of the original
maps over parent identity, on the selected axes and their
six-tuples. Enforcing their transport is precisely the enlarged
condition on the kernel; pull back to \(X\). This is strict.
In particular apply this cut when \(\theta_a(A_a)\) misses
\(S_a\).

For a transported partition of axes with consistent links
\(\varphi_{ab}:S_a\to S_b\) in each class, first impose the
partition and the required outer classes by the same comparison.
Normalize one root chart per class, and solve the others by
\(\theta_b=\varphi'_{ga,gb}\theta_a\varphi_{ab}^{-1}\);
the prescribed outer classes allow the independent corrections.
The homogeneous inner kernel is diagonal per class. Its literal
test is the orbit partition of the diagonal graph on
\(U_a^6\times U_b\) on each linked pair. Its stabilizer inside
the inner direct product is the diagonal: otherwise it is the
whole product by diagonal maximality. The conjugates of the
diagonal would then force the product to fix each orbit part.
Fixing a nonfixed point of \(U_b\) would give a proper subgroup
of \(S_a\) with the same six-orbits, contrary to the probe.
The identical proof works for two different genuine \(S\)-actions,
with a nonfixed point on the second. The partition is a binary
relation on the tuple roles. Both cuts restore their entire
attained group, and any nontrivial link makes the cut strict.

\paragraph{Exhausting the stars.}
After the first cut is unavailable, \(\theta_a(A_a)\) contains
\(S_a\), and \(\theta_a(A_a\cap L)\) is either trivial or contains
\(S_a\). In the first case the kernel in \(K\) on \(\Sigma_t\)
is low modulo \(L\). In \(M_t/L\) this was proved above; a
high chief product above \(M_t\) invisible on \(X^3/M_t\)
would have numerator and denominator with the same triple
orbits, contradicting three-point visibility. The normal
\(\theta_a\)-image of this kernel in \(A_a\) factors through the
low quotient since \(\theta_a(A_a\cap L)=1\). It is normal in
the almost simple image and therefore trivial. On \(\Sigma_t^3\)
use the nonfixed orbit labels of the
kernel of the resulting map onto \(S_a\) from the preimage of
\(S_a\). They supply a faithful second action \(Z_a\), transported
by genuine original maps with chart maps \(\theta_a\).

Otherwise read all pair projections of \(A_a\cap L\) linking
its \(a\)-factor by an isomorphism to another coordinate.
Include inverses and automorphisms, and square the diagram, retaining
old links, until consistent complete or the first disagreement
(including incompatible original directions). Consistency
with a nontrivial link gives the linked cut. In the inconsistent
case take the sets of values of closed walks of length at most
four in the current diagram; a nonidentity value occurs.
The current links have explicit endpoints and roles even
when produced by squaring. Compare their occurrences/equalities
on \(\Sigma_t\), and on each nontrivial axis compute the full
chart maps conjugating its \emph{set} of values. Use \GroupClass{}
occupied comparison; one automorphism is its graph on the
faithful chart. If a homogeneous image misses \(S_a\), make
the deficient cut. Otherwise these value sets give faithful
second actions \(Z_a\) by conjugation (an automorphism
centralizing every inner is identity).

If there are no links, all pure inners have actual source
correctors fixing the whole original query. Prove this in
decreasing \(|S_a|\): previously obtained larger pure factors
occur in the image of \(A_a\cap L\) and can be removed. If its
pure \(S_a\) is missing, intersect with successive kernels of
the remaining coordinates. At the first disappearance of the
projection to \(S_a\), it factors through the current coordinate
on the preceding intersection. That coordinate has order
\(\le|S_a|\), so is isomorphic, and the pair is a graph there.
Conjugating the intersection by the full subgroup and using
the trivial center forces the same graph on the whole pair,
a forbidden link. Thus the group on the star contains the
required pure inner image. The kernel of its off-star action
still surjects since that action is low, giving genuine
whole-query corrections in \(T_a\). For an ordinary task use
these to normalize the \(W\)-cut at \(i\), recurse above \(i\),
and adjoin these source groups on return. The same
choice of inner representatives never needs enumeration.

\subsection{A second permutation action}
The following shared argument uses the 36-orbit transfer
lemma (Lemma~\ref{cm:transfer}), not a separate high
orbit-closure algorithm.
\begin{lemma}\label{dr:beta}
For a faithful action of a high \(S\) on retained \(Z\), bijections
preserving the unlabeled 40-orbit partition induce functorial
simple-group maps \(\beta\) (between corresponding actions).
They agree with true conjugation when given. On an actual
supplied map groupoid, a retained quotient of \(Z\) realizes
the \(\beta\)-action with \(S\) still faithful.
\end{lemma}
\begin{proof}
For proof only let \(C\) preserve each individual 40-orbit.
On a primitive quotient \(\Delta\) of a nontrivial \(S\)-orbit
it has the same six-orbits; its socle is \(S\) by Praeger--Saxl,
nonregular by \(|S|>|Z|\), so the image is almost simple.
Let \(D\) be the action kernel. A block stabilizer in \(C\)
has the same 36-orbits on \(Z\) as in \(S\), by first adjoining
one point of the preserved block. By Lemma~\ref{cm:transfer},
each simple chief type of that stabilizer of order \(\ge |S|\)
would be a section of the proper stabilizer in \(S\).
The order and minimum-index hypotheses hold at the threshold for the original scale. Thus \(D\) is the largest normal subgroup of \(C\)
with all composition factors of order \(<|S|\), independently
of the block choice. Transporting the partition transports
\(C,D\) and the socle of \(C/D\), identified by \(S\).
For the actual algorithm generate \(R\) by transported simple
groups at one object using reference maps and normal closure
under automorphisms on both sides. Then \(S\le R\le C\). Compute its
kernel on \(\Delta\), \(R\cap D\), and take its orbits on \(Z\).
They retain the faithful simple action, and differences between
a transported generator and its \(\beta\)-value are killed
there. Check the quotient actions and kernel transport.
No computation of \(C\) is needed.
\end{proof}

For the constructed \(Z_j\)'s compare all occurrences,
equalities, and equality of orbit parts of pairs of ordered
40-tuples on \(\Sigma_r\), where \(r\) is the layer just tested.
Restart if strict, otherwise identify by a genuine diagram
witness \(e\). The new maps \(\beta_j\) are trivial on \(L_r\)
which fixes \(\Sigma_r\) pointwise. Writing an original solution
as \(eg\) in these charts, require
\(\theta_j(g)=c_{gj}\beta_j(g)\) with
\(c_b=\theta_b(e)^{-1}\beta_b(e)\), using the same endpoint
conventions on every diagram. If \(\beta_j(K_j)\) misses the
inner for some selected axes, use the deficient cut on the
projected \((gK,\beta_j(g))\) maps adjusted on both ends by
the \(c\)'s and intersected with the actual \(\theta\)-charts.
The over-parent-identity automorphisms cannot increase; the \(c\)'s
need not belong to the chart sets of allowed maps. Otherwise
first impose equality of outer classes on some nonempty
invariant selection as below. Independent \(L_r\) corrections
then enforce the full equation, including its relative target
adjustments, since \(\beta\) there is trivial. The resulting
restriction is literal by the diagonal partition test on
\(U_j^6\times Z_j^*\), using nonfixed points; a pure earlier
inner misaligns the two actions, so the restriction is strict.
Outer classes are not presumed detectable by bounded tuples
of an arbitrary simple action.

\subsection{Control by a higher layer}
The needed outer equation is transport of the identity to
\([c_j]\) in the torsor with action
\(z\mapsto[\theta_j(g)]z[\beta_j(g)]^{-1}\).
Let \(t\) be the first index with
\(\beta_j(M_t\cap K_j)\supseteq S_j\), and choose the invariant
nonempty subfamily with a common such \(t\). These images are
normal in an almost simple image, hence trivial or containing
the inner. The low intervening factors and triviality on \(L_r\)
give \(t>r\), \(\beta_j(B_t\cap K_j)=1\) and
\(\beta_j(L_t\cap K_j)\supseteq S_j\).

There is a unique controlling \(a\in I_t\): on \(L_t\cap K_j\)
the map \(\beta_j\) factors through \(S_a\). Otherwise the
coordinate kernels would all have images containing \(S_j\)
and their iterated commutator would as well. If two coordinates
carried that image, their joint projection would lie in a fiber
product of index at least \(|S_j|\), exceeding the bound on the index of \(L_t\cap K_j\). The control is equivariant and \(K_j\)
fixes \(a\). For \(g\in K_j\cap\ker\theta_a\), its commutators
with \(L_t\cap K_j\) stay there and kill \(\theta_a\), hence
kill \(\beta_j\). Thus \(\beta_j(g)\) centralizes \(S_j\)
and is trivial. The subgroup
\(R_a=K_a\cap\ker\theta_a\) induces well-defined links along its
orbits of controlled \(j\)'s via \(\beta\). If any moves an index,
impose the linked cut at \(r\) on these orbits: a link
\(\varphi_{jl}\) is transported with target adjustment
\(c_l\varphi_{jl}c_j^{-1}\) by the \emph{full} equation. This is
a strict necessary restriction of the original task.

Otherwise \(R_a\) fixes its controlled indices with trivial
\(\beta\). Use the tags at the indices controlled by \(a\) as
its temporary star at layer \(t\). Off this star, \(T_a\) lies
in the other controllers' \(R_b\)'s, so it has only the bounded
outer action there, which is low. To solve a prescribed temporary
star, work under \(E_a\) with kernel \(R_a\) and the promoted
parent. Make the \(W\)-cuts strictly below \(t\). These preserve
the whole joint image on the tags and parent: they are inside
\(B_t\), which fixes every controlled index with trivial \(\beta\)
and acts on its tags only through a product of bounded outer
groups. The parent is fixed. The kernel on the tag family still
supplies all the simple inner corrections at each cut, because
the lost tag quotient is low. Lower cuts are themselves inside
the preceding layers, so the corrections remain available at
subsequent cuts. In the cut kernel, \(j,\beta_j\) are fixed and
the remaining \(\theta_j\) lies in \(W_j\) at layer \(r\);
\(W\)-bases give the literal decoders if needed. Use
Lemma~\ref{dr:invisible} and the appropriate extension
terminal. Restore the exact joint answer in the pre-cut set of allowed maps,
including the lower kernels fixing the queried family.

Apply the same deficient, linked and second-action cases to
those completed stars at \(t\). A strict restriction is made in
the original group, not an individual temporary star's cut;
every implication is necessary for the original full equation.
A new second action leads only to a still later layer. In the
no-links case, its whole-tag source correctors at \(t\)
allow the \(W\)-cut at \(t\), followed by lower corrections fixing
the family. For the literal caller bases of the two charts
\(U_a,U_j\) in the cut kernel decode the tag, by the controller
factorization. An advanced ordinary comparison now solves the
temporary query; adjoin the whole-tag correctors and the original
lower kernel. Its completed outer answer gives the earlier strict
full-equation restriction by the two-action cut in the original
\((E,K)\), where the original task restarts. Thus on each exit the
algorithm either returns an exact result or makes one necessary
literal (or actual, for the medium caller) strict restart.
This proves Proposition~\ref{dr:nostar}, with the progress
and scale verified next.

\subsection{Cost of the recursion}
\begin{lemma}[Cost of the recursion on stars]\label{rate:driver}
With the preceding original parameters, a star path has
\(O_A(u^{-1})\) frozen layers and \(O_A(u^{-5})\) advances or
promotions. \GroupClass{}-parent log order increases by at most
\(O_A(u^{-5}k^2)\), and literal decoder arity is \(O_A(u^{-2})\).
There are \(2^{O_A(u^{-5}k)}\) dependent nodes, up to the
direct literal arithmetic of log size \(O_A((1+u^{-2})k)\) per
node. Width calls use absolute-power retained degrees.
\end{lemma}
\begin{proof}
The degree division in the frozen series and the orbit-weight
bound give \(d=O_A(u^{-1})\) and \(b_i=O_A(u^{-4})\); a promotion
adds only one retained chart to the disjoint parent domain.
Repeat strict restarts at most \(\log_2(|X|!)\) times between
advances, with one continuation. A temporary comparison uses
only increasing layers and either finishes or yields the single
restart; its ordinary subcalls in the explicit above-layer
comparison have already advanced. The number of strict
locations, diagrams and pair tests per advance is a fixed
power \(n^{O_A(1)}\): a star is a subset, and a fresh domain
uses only fixed-length tuples of \(\Sigma_t\), named charts
or bounded outer torsors with their occupied palette graph.
The outer sizes, including their fixed powers, are \(2^{O_A(u^{-2})}\),
within a retained power for \(k\) above a fixed polynomial in \(1/u\).
There is no product of a fresh query and an older active domain.
Base relations may have arity \(O_A(u^{-2})\), but are kept directly
as predicates, not iterated as new permutable domains. Direct
comparison and kernel calculations have fixed polynomial
overhead on these explicit data, and completed branches return
recompressed groups on the invoking domains.

The ordinary procedure takes \(u=\rho\asymp x^{-3}\) and the
medium-group procedure \(u=1/x\); thus the displayed nonterminal log
overhead is within \(O_A(k^2/x)\) at the polynomial scale.
Pure low comparison has \(h=O(1+u k)\). For a \GroupClass{}
occupied list of log size at most \(Ak\) under log order
\(Ck^2\), use cutoff \(2^{D_1k}\) with
\(D_1\ge 4x(A+1)(C+1)\); its branching log is
\(O(Ak+AC k^2/D_1)\). Only a completed \GroupClass{} call sees the
small-orbit union; width calls do not. Use the true \GroupClass{}
profiles and the distinction between the retained and auxiliary domains where required.
Section~\ref{sec:short-driver} gives the number of outer calls
and the scale of the dense comparison. Each correction above
uses a lift in the indicated projection, with the kernel on
the invisible coordinates retained. Both the deficient image
and the linked partition give strict cuts on the original
permutation action. The two self-comparisons are available
even when there is no map between the objects.
\end{proof}

\section{Comparing lists under groups in \GroupClass{}}
\label{app:F}\label{short:compact-core}

The faithful action of a group in \(\mathfrak C\) may be much smaller than the
list to be compared. We keep generators and lifts on the faithful
set. This distinction lets us change the list, or pull it back along
a surjection, without changing the degree used in subsequent group
computations.

Proposition~\ref{cm:CRP} separates the perfect residual subgroups
by characteristic. For a single prime, we first analyze the action
on a Frattini quotient. Three successive differences then reduce an
affine comparison to one at a smaller depth. At depth zero,
Lemma~\ref{cm:classical} allows us to lift each orbit to a space of
frames and apply the linear and scalar comparisons of
Appendices~\ref{app:G} and~\ref{app:H}. For several primes, the
remaining group can still couple the separate actions. We keep
this group when comparing the resulting arrays. The final step,
Lemma~\ref{cm:CLI2}, handles the further coupling to a group of
small width. We use the low-width comparisons of
Appendix~\ref{app:A} and the detection of simple quotients on
triples from Appendix~\ref{app:D}.

Write $k$ for the common scale and $v$ for the requested reciprocal
accuracy.
The total retained log degree and log order, in units of $k,k^2$,
and $v$ are at most $u^{O(1)}$, $u\ge2$; all powers are absolute.
A restriction of a projection always means its full preimage in the
allowed group. Twist the target by an actual lifted witness and
compress returned generators on the invoking domain.

\subsection{The Frattini quotient}
For a genuine normal prime residual $R=R_p$ let $P=O_p(R)$ and
$T=R/P$. The natural product $M\to T$ is a central cover,
and the universal perfect central cover of the simple product under
$T$ has $p'$-center. Put $V=P/\Phi(P)$. Then $[V,T]=V$: a
trivial one-dimensional quotient would give a perfect central
extension of $T$ with kernel of order $p$. It is central also
over the simple product, since for $z$ central modulo that kernel,
$g\mapsto[z,g]$ is a homomorphism to the kernel and vanishes.
This contradicts the universal multiplier condition.

Make the old outer cut, requiring inner action on $T$; factor
permutations and outer groups cost $u^{O(1)}$ in log. The induced
group on $R$ is $\operatorname{Inn}(R) C$, with $C$ fixing $T$
pointwise. Choose one genuine noncentral supported cycle $s_i$ in
each high factor and let $Y_i=(s_i-1)V$. The short-cycle moved
fraction $u^{O(1)}/k$, $\log|P|\le u^{O(1)}k^2$ and the polynomial
factor count give $\sum_i\log|Y_i|\le u^{O(1)}k$. The cycles
normally generate $T$ by perfection and centrality; their
$T$-translates of the $Y_i$ therefore span $V$. The action of $C$
on $V$ commutes with $T$, because $P$ is trivial there. Consequently
the kernel $U$ of $C$ on $Y=\bigoplus_i Y_i$ fixes $V$. Its image
on $P$ is a $p$-group: automorphisms fixing $V$ act freely on
the $p$-power number of lifts of an ordered basis, all generating
$P$. The remaining automorphisms fix both $P$ and $R/P$
pointwise; their generator displacements $g^{-1}d(g)\in Z(P)$
multiply coordinatewise. Thus $U$ is a $p$-group.

The triples $(r,c,m)\in(R\rtimes C)\times M$ with $rP=\mu(m)$
map onto the restricted conjugation image and have matrix map
$(m,c|_Y)$ with kernel $P\rtimes U$. No $p^j$-layer cut is needed.
Compute $\Phi(P)$ from the derived group and generator $p$-powers;
membership along a basis flag and at most $p$ exponent tests per
coordinate yield the linear action without listing $V$
($\log p\le u^{O(1)}$). To construct $\mu$, take the
fiber product of $M,T$ over the simple product using paired lifts
and both kernels. The natural-cover theorem guarantees this is
the graph of a surjection times a central subgroup on the $T$
coordinate; its derived subgroup is precisely the graph since
$M$ is perfect.

Here $G_0$ is the pre-anchor total or full block stabilizer
containing $R_{\rm all}$; let the allowed $J$ fix the
block anchor $z$, and put
$B=\ker(G_0\to\operatorname{Aut}T)$ in the original ambient group.
After enumerating the actual outer cosets restrict to
$J^\circ=J\cap RB$. For each generator $j$ lift $j=rb$ by
normalized-product operations and choose $m$ over $rP$. Adjoin to
these triples $(j,b,m)$ the triples $(1,b_i,m_i)$ for generators
$b_i$ of $B\cap R$ and $m_i$ over $b_i^{-1}P$, and $(1,1,z_i)$
for generators $z_i$ of $\ker\mu$. These generate the full
preimage: at $j=1$ we have $r=b^{-1}$. Only now pass to the
induced image, with joint kernel $(b,b,1)$ for
$b\in J^\circ\cap C_{G_0}(R)$. It can have other primes but fixes
$Rz$ since both conjugation and $z$ are fixed; an unanchored
central scalar need not fix $z$. Conversely a nonidentity central
element of $\ker\mu$ is still seen by $m$. For all primes use
the same anchored subgroup after all outer cuts, compatible lifts
per generator, and each individual kernel in its own coordinate.
Restore original kernels on projection.

\subsection{A common action of the factors}
Start with the supplied faithful retained group, its actual string
domain, and the specified subgroup or coset. Use the residual subgroup for \GroupClass{} of Proposition~\ref{cm:CRP} at a first inverse-polynomial
cutoff, chosen from the given original order and degree bounds and
\(v\). Write \(R_{\rm all}=\prod_p R_p\) for this residual.
The log charge for the \(R_{\rm all}\)-orbit boundary is a
pre-cut polynomial coefficient times
\(\sqrt\eta k^2+k\log(2+k)\); choose this first cutoff to fit its
fixed fraction of \(k^2/v\). This charge does not use the number of
later prime factors or their frame sizes. If the residual is trivial
that boundary has only singleton bottom blocks and the low solver
finishes the comparison.

In a full residual block \(R_{\rm all}z\) try every attained image of
\(z\) in the current set of allowed maps. Undo its whole representative. The
full pre-anchor block stabilizer \(G_0\) still contains all the old
\(R_p\); the allowed anchor group \(J\) need not contain any of
these residuals. Take the simultaneous actual outer cosets of \(J\)
for the actions on all \(T_p=R_p/O_p(R_p)\), not one independently
chosen coset per prime. Undo each such representative before working
in the attained inner subgroup. It is precisely the restriction of
\(J\) to \(\bigcap_p R_pB_p\), where \(B_p\) is the kernel on
\(T_p\) in \(G_0\). Factor each generator in each of those ambient
products but with the same anchored original \(j\). One compatible
tuple for each original generator and the separate lifting kernels at
\(j=1\) therefore generate the entire jointly lifted set of allowed maps. In a
single prime the induced map sends \((j,b,m)\) to
\((jb^{-1},\operatorname{conj}_{R_p}(b),m)\) in the semidirect
cover described above.
It is a homomorphism because \(b\) fixes \(T_p\); use its actual
image, not the whole ambient semidirect product. The physical
kernel at this stage can have several primes; after removing it
from the indicated coordinate action the matrix kernel is a
subgroup of the proved \(p\)-group kernel, as required at that prime.

Each \(R_pz\) is acted on by this true coordinate action, since
\(j\) fixes \(z\). Commutation gives an equivariant surjection
\[
            \prod_p R_pz\longrightarrow R_{\rm all}z,
       \qquad (r_pz)_p\longmapsto\Bigl(\prod_p r_p\Bigr)z.
\]
An alternative representative in one coordinate changes the product
by an element fixing \(z\) after commuting it to the end. Thus the
joint kernel fixes the whole old block, including any central overlaps,
and comparison of the two full pullbacks is exact. Use the actual
coupled tuple, then pull back its complete answer and project to the
original allowed anchor group. Restore every block and cover
kernel and the true anchor and outer representatives. Branch counts
are the explicit retained block size and actual outer index; the log
of the latter and the additional original cover coefficients are
polynomial in the original bounds and the chosen cutoff
reciprocal. Source and target self comparisons remain separate if
there is no cross. No producing field, affine point, or separator
comparison enters this construction.

At the single-prime terminal cut the effective matrix image modulo
its $p$-core to its high product once. Its full preimage has
$p$-group kernel $N$ over that product. No composition flag need
be packed. If $|N|\le2^{ck^2}$, its derived chain has length
$L\le1+\lceil\log_2(2+ck^2)\rceil$: a group of order $p^e$ has
class at most $e$, and derived term $i$ lies in lower central
term $2^i$. Compute the chain once; arbitrary later subgroups
need not contain its terms. This deletes only the initial prime-terminal
packing, not the separate unitriangular flag of the translation/twist
solver. On each orbit of an abelian $p$-layer its regular quotient
has exponent $p^{b_i}$ dividing the orbit size. Thus their common
exponent $p^b$, $b=\max b_i$, is at most the current domain size.
With a primitive $p^b$-th root, rotations of a nonzero Fourier
vector act freely; its chosen phase is unique modulo $p^b$, even
for characters of smaller order. The resulting phase equation is
exact, with cyclotomic degree and rotation search at most the
orbit-domain size.
At depth $i$, let $A=N^{(i-1)}/N^{(i)}$ in the fixed
group $P_0^*$ after the initial matrix cut. The current action
kills $N^{(i)}$. Choose origins on the $A$-torsors and transform
all color indicators there. Their character tags are permuted
with $N^{(i-1)}$ invisible; at $z$ the phase $a(g,z)$ is the
target character on the origin displacement. It satisfies
$a(gh,z)=a(g,hz)+a(h,z)$ and $a(u,z)=\lambda_z(u)$ for $u\in A$.
Compare Fourier vectors up to rotation at depth $i-1$. After
normalizing let $Z$ be the common nonzero support with exponents
$b_0,b_1$ relative to the common local representative. Fourier
invertibility makes $b_1(gz)=b_0(z)+a(g,z)$ on $Z$ the exact
remaining condition.

In each fresh matrix-cut coset work under its subgroup $B$, so
$B/R'$ is a natural high product with $R'$ a $p$-group. Enumerate
the matrices in $\rho(B)$ of order $\ell$ with the allowed short rank difference
($\ell=3$, or $5$ if $p=3$). Lift by a power congruent to $1$
modulo $\ell$ killing the effective $p$-part. This requires
order $\ell$ in the effective group modulo the physical denominator,
not upstairs: conjugacy of these lifts over one matrix follows by
Sylow conjugacy in the effective cyclic preimage. For each
retained lift enumerate its $P_0^*$-conjugacy orbit \emph{modulo}
$N^{(i-1)}$, keeping only completed short orbits. Their union
$\Lambda$ is a genuine $P_0^*$-set and contains all simultaneous
genuine disjoint-cycle classes. For the size estimate all
elementary sections of the entire original matrix kernel have
total dimension in bits $O(ck^2)$; coprime fixed points lift on
each stable coset, so that the moved dimensions add even under
an intervening restriction.

\subsection{Three successive differences}
Keep the full fixed $P_0^*$-set $Y\times\Lambda^3$.
For $y=(z,\bar s_1,\bar s_2,\bar s_3)$ with $z\in Z$
and all classes represented in $B$, set
\[
 \theta_y b=\sum_I(-1)^{3-|I|}b(s_Iz),\qquad
 \alpha(g,y)=\sum_I(-1)^{3-|I|}a(g,s_Iz).
\]
These definitions apply the same third difference to the table
and to the offset. Each subset of the three indices contributes
its composite action with the sign given by the omitted indices.
Use the increasing written order in $s_I$. These values depend
only on the tags, and conjugation on the cycle classes makes
$\alpha$ a cocycle on this $B$-invariant subset. A $B$-orbit
is usable when the cocycle vanishes on generators of a point
stabilizer; exactly then propagation defines
$r(gy)-r(y)=\alpha(g,y)$. For the true affine action,
\[
 (g*b)(gz)=b(z)+a(g,z),\qquad
 \theta_{gy}(g*b)=\theta_y b+\alpha(g,y).
\]
The first equality is the given affine transformation rule.
Apply it to the eight arguments of the difference and sum with
their signs. Conjugation transports the arguments in their
specified order, giving the second equality.
Consequently compare $\theta b-r$ at depth $i-1$, blanking
all other entries of the full fixed domain. Merge the full
surviving coset. No $P_0^*$-invariance of $Z$ is needed.

Every simultaneous genuine disjoint triple at every $z\in Z$
is usable. For $g$ fixing its tags put
$\mu_I=s_I^{-1}g s_Ig^{-1}\bmod N^{(i)}\in A$.
The cocycle gives $a(g,s_Iz)=a(g,z)+\lambda_z(\mu_I)$;
appending $j$ gives $\mu_{Ij}=s_j^{-1}\mu_I+\mu_j$ in
additive conjugation notation. Since $g s_1g^{-1}=s_1\mu_1$
and $s_1$ both have order $\ell$ in the effective group,
$\mu_1$ has cyclic norm zero. On the actual finite abelian
$p$-group $A$, the norm divided by $\ell\ne p$ projects
onto the fixed points and has kernel $(s_1-1)A$: on its
kernel the difference is inverted by a weighted geometric
sum divided by $\ell$. The signed sum is therefore
\[
 \lambda_z\big((s_3^{-1}-1)(s_2^{-1}-1)\mu_1\big)=0 .
\]
In fact the three commuting moving idempotents multiply to
zero on $A/pA$ by weight two. Their product is idempotent and
sends $A$ into $pA$, so it is zero on $A$ as well.
The norm uses the real coprime lifts in the effective group,
not an arbitrary stored representative.

\paragraph{The residual phase.}
After a real matching witness, the remaining allowed group
preserves the affine translate of
$D_0=\bigcap_{y\ {\rm usable}}\ker\theta_y$. The linear
action is literal tag permutation: for $g\in B$,
$\theta_{gy}(g\cdot d)=\theta_y d$, so $D_0$ is
$B$-invariant even though its affine translate need not be.
All genuine disjoint triples of cycle differences vanish
on $D_0$. Intersect
$D_0$ with $p^j(\mathbb Z/p^b\mathbb Z)^Z$; refine each
elementary layer by the $R'$-fixed spaces on successive
quotients. Normality makes these refinements $B$-invariant
and the $p$-group fixed-space lemma makes them nonzero on
nonzero layers. Each resulting linear grade is a module of
$T'=B/R'$ and retains the three-difference law. Use abelian
congruences (successive minimum $p$-valuation pivots) and
ordinary linear algebra. There are at most $b|Z|$ pieces.

\begin{lemma}[Hereditary weight two on an earlier matrix representation]
\label{short:inherited-weight-two}
Let $C$ be the old natural perfect matrix product in
characteristic $p$, with total prime-bit width $Pk$ and
each rank at least $k/P$. Let an explicit $\mathbb F_p C$-module
$M$ have the three-difference law for all simultaneous
conjugates of the old disjoint cycle family. In each actual
$J\le C$, every fresh high component cut in $J/O_p(J)$
with polynomial reciprocal cutoff has weight at most two
on every invariant subquotient of $M|_J$ on which it acts
through that quotient. The same holds on the height-one
homogenization of an affine action with such a linear part
once the affine action itself factors through the quotient.
All thresholds are polynomial in the true width, old rank
reciprocal and fresh cutoff. There is no dimension bound on $M$.
\end{lemma}
\begin{proof}
The new natural cover's disjoint $\ell$-cycles inject as a
family under its central map to the new retained product:
each product fixes spare axes in every factor, so a central
(scalar) product must be the identity. This allows a central
kernel with $\ell$-part. Lift the image family to $J$ by
taking a Sylow $\ell$-subgroup of its full preimage under
$J\to J/O_p(J)$. The kernel is a $p$-group, so this projects
isomorphically. Thus the lifts commute on the old
natural matrices. No lift across the old central map was
asserted.

On the old faithful natural block sum, the fresh family has
weight at most one. The normal $p$-core fixes every simple
section of a $J$-composition flag. On those sections use
the new quotient's block permutations and independent
inversions, with spare parity corrections. For cutoff
$\xi k^2$, the retained bound $n_i\log q_i=O(Pk)$ and
$\log|S_i|=O(n_i^2\log q_i)$ give $b_i=\Omega(\xi k/P)$
disjoint blocks in every fresh factor. Independent
inversions first bound a character's weight by
$\log_2(Pk)$; in that range the binomial count for weight
at least two is $\Omega((\xi k/P)^2)$. This exceeds
$Pk$ at $k\gg P^3/\xi^2$. Coprime semisimplicity passes
the weight bound through the flag. In each family conjugate
cycles have equal moved dimensions, and weight one bounds
their sum by $Pk$; hence the rank moved by one lift is
$O(P^2/\xi)$. This also leaves disjoint split boxes and
spare rooms in old ranks at least $k/P$. In every
old factor the three actual moving spaces are disjoint;
for a space with a form each is nondegenerate and perpendicular to
the other two. Indeed the moving space of a coprime isometry
is the perpendicular of its fixed space, and weight one
places the other moving spaces in that fixed space.

Use the standard nonsingular symplectic model on the
quotient by the fixed polar radical for an odd-dimensional
quadratic space in characteristic two (equivalently its
natural symplectic cover), not a Witt step on a degenerate
polar space. Enlarge the three supports simultaneously.
In linear type
align their direct sum and common fixed complement by
basis extension and correct determinant on a spare fixed
axis. For a space with a form isometrically embed the three small
spaces into distinct split coordinate boxes by the graph
of a linear map into the paired half. A triangular matrix
gives $Q(x)=x^tLx$ in quadratic type (also in characteristic
two); for Hermitian or alternating forms fill off-diagonal
entries and use the diagonal trace or the zero diagonal,
respectively. Apply Witt extension to their orthogonal
direct sum, then correct the orientation on spare split
pairs perpendicular to these boxes. The corrections are
by a norm-one determinant, odd-orthogonal reflection
classes, or even-orthogonal Dickson parity, as in
Section~\ref{cm:graphs}. In every case a lifted cycle acts
trivially on the complement of its own box. Its action
inside the box belongs to the supported perfect group:
its determinant, spinor/sign, or Dickson quotient is the
same as on adding the identity complement. Reserve
absolute additional pairs in each box to avoid all small
rank exceptions. The old ranks suffice at the polynomial
floor. This construction does not replace any group by
an unrestricted isometry or projective group.

In the three boxes take a noncentral old standard cycle
in each. They are a single simultaneous conjugate of old
cycle positions, by the same paired extension and spare
correction. Each normally generates its local quasisimple
group. Expanding their words with $xy-1=x(y-1)+(x-1)$
shows that three differences in these disjoint supported
perfect groups vanish on $M$: cross-support prefixes
commute and each summand contains the difference product of
a simultaneous old conjugate triple. If a new cycle moves
multiple old factors, expand its difference into one
factor difference times its partial products; all factors
belonging to different new cycles commute across their
disjoint supports. This proves the law for the new family
and any simultaneous conjugate, hence weight two by
coprime semisimplicity. Restriction and invariant
subquotients preserve it. Homogenization adds only a trivial
height quotient, so coprime semisimplicity gives the same
weights there and in the dual. The smaller affine fibers
after any witness realignment have inherited linear
subquotients, so the same argument applies after every
actual later restriction.
\end{proof}

Apply the lemma on each inherited linear grade with the
old natural matrix product $C\to T'$. Before a new cut take
the consistent pairs $(h,c)$ over $T'$ with $h$ in the
actual surviving physical group. Generate these pairs by
one compatible old-cover lift per physical generator and
the entire central-map kernel on the matrix side. Projecting
to the physical side is onto; the matrix image is literally
a subgroup of $C$. Before restricting to this subgroup, make
the linear matrices of the standard old family on the
grade: lift the images of its cycles to $B$ and restrict to
the computed grade. The choice of lift is immaterial because
the linear grade kills $R'$. Test the product of the three
actual difference matrices for every distinct standard triple;
conjugating the resulting identities gives the full family law.
These are polynomially many matrix products in the explicit
grade size. The short-family bound proves these identities
at the indicated parameters.

The matrix-map kernel on an affine grade acts by translations.
Use the shared affine-kernel reduction (actual
$p$-fixed spaces or quotient by the translation span and
restore the exact kernel), retaining the paired old matrix
domain throughout.

In Proposition~\ref{cm:subcubic}, the numerical dimension
bound is needed only for the weight test on the fresh cut
of a linear module or its homogenization. Here the lemma
gives that test at every actual cut, including after the
affine-kernel reductions. The same literal triple-product
test can be run on the fresh homogenized matrices before
using the charts.
With trivial old matrix product only the translation
comparison is needed. Otherwise use the same invariant dual
span, true marked frames, ordered Gram equations and
congruence, and the same merge before proceeding to its
next affine fiber. The time in the coefficient length
is polynomial; marked charts and congruence use the
retained matrix widths, not the grade dimension. On a zero-dimensional space the entire group acts trivially.
If only the quotient space is zero, the corrections of
Section~\ref{short:coprime-shared} are still required. Merge the completed
answers and restore the physical witness and source group
through the pairs (with a separate same-side run if cross
is empty). No cyclic-span refinement or polynomial-dimension
subroutine is required at this terminal.

\subsection{Comparing the explicit residual action}
Use the fixed full \(P_0^*\)-set of the call, with inherited blanks.
At depth zero its action kills \(N\), so it is an action of the
fixed matrix-cut group \(T=P_0^*/N\). This is the depth-zero condition,
not a claim that the later fresh matrix-cut kernel \(R'\) is trivial
or that killing it kills the original \(T\). The presently allowed group
\(J\) may project to a proper subgroup. Use the \emph{full} \(T\)-orbits
in that explicit set, not orbits of a separately chosen set of allowed maps. They
are fixed as sets by every allowed map after normalization of the set of allowed maps. If \(T=1\), compare the literal strings, and return
the full candidate preimage if they agree.

For one explicit \(T\)-orbit \(O=Tx\), take the natural product
\(\widetilde T\to T\) of the existing cut. Its preimage of \(T_x\)
has index \(|O|\) in that product, with actual coset action \(O\).
Apply Lemma~\ref{cm:classical} to this preimage. The resulting actual
paired or frame for the form \(F\) has pointwise stabilizer contained in it,
so
\[
             \widetilde T F\longrightarrow O,\qquad
                    mF\longmapsto \overline m x
\]
is well defined, equivariant and surjective. Compute it by generator
traversal. The ambient ordered frame space is a genuine linear
prime-field space: use the literal natural/dual slots and the linear
extra orientation coordinates where the frame theorem requires them.
The dimension \(d_F\) satisfies
\(d_F\log_2p=O(\log_2(|O|+1))\): only factors not already in the
stabilizer need slots, and the full frame cost includes their paired
partners and indicated orientation. Thus the padded space has at most
\((|O|+1)^{O(1)}\) points. Pull both word tables back by the full
surjection and pad off the \emph{full} frame orbit with the same fresh
blank. A singleton orbit needs only its literal color test.

Compare under the linear image of the consistent pairs of
\(J\) and \(\widetilde T\) over \(T\). One actual lift per generator
and the entire kernel of \(\widetilde T\to T\) give those pairs;
lift also the prescribed offset between the two objects if present. The orbit of the
frame is invariant under the whole product, but only these attained
pairs are allowed maps. The table answer is exact on \(O\) by
surjectivity. Pull its whole coset back through the matrix image to
the pairs, with the full kernel, and project onto the original \(J\).
Then impose the next orbit under the attained whole answer and a
true realignment. This is not an extra primitive assumption on the
shorter-prime action. A negative cross still leaves the independently
computed exact homogeneous answers on their old sets of allowed maps.

All these orbits are already explicit; their counts and the sum of
the padded sizes are at most a fixed polynomial in the entering set
size. In particular, if its log degree is at most \(a'k\), every
padded log degree is \(O(a'k)\). At a sufficiently small dimension
enumerate the actual affine image: for the prescribed leaf reciprocal
\(v_{\rm loc}\) do this if
\(C_1(d_F^2+d_F)\log p\le k^2/(64v_{\rm loc})\), where the absolute
\(C_1\) bounds its log order. Otherwise \(d_F>0\) and
\(d_F>k/\sqrt{128C_1v_{\rm loc}\log p}\). In the latter case use
Lemma~\ref{cm:tables} at its real dimension, with reciprocal at
least \(64v_{\rm loc}\max(1,d_F/k)^2\). The dimension ratios
\(d_F/k\), the field logs and this requested reciprocal are
polynomial in the already bounded retained leaf parameters
\(u+M+\log(k+2)\); the dimension lower bound ensures the same threshold at the original scale covers the scalar theorem. The orbit comparisons and full
preimages finish successively; their costs add. There is no fresh
structural input on a non-explicit prime-coordinate action.

\paragraph{Cost at the original polynomial floor.}
Choose a fresh cutoff $\eta$ at positive depth with
$P_0\sqrt\eta\le1/[64v(L+1)]$, where
$P_0(\sqrt\eta k^2+k\log(k+2))$ bounds one phase cut
and $P_0$ is fixed before $\eta$. Keep the original
initial $k^2/(16v)$ matrix budget. In
$w=2+u+\log(k+2)$ the reciprocals of these cutoffs and
the short-orbit log sizes divided by $k$ are polynomial.
For the latter, weight three would exceed the whole
$ck^2$-bit matrix kernel, and in matrix dimension even
weight two exceeds the bound. Count the moved ranks
jointly on all elementary kernel sections. Consequently
on one path the extra log degree is at most
$3Lw^{O(1)}k$; apart from the indices the two calls give
at most $2^{L+1}$ nodes.

The cover $C$ has width $w^{O(1)}k$. Choose the additional
coefficient cut $\xi$ after that width is fixed, with
$Q_0\sqrt\xi\le1/[64v(L+1)]$, where $Q_0$ depends
polynomially on that width coefficient but not on $\xi$.
The individual log index is
$Q_0(\sqrt\xi k^2+k\log(k+2))$. All other local charges
are polynomial explicit arithmetic (including the family
tests), with faithful log degrees $w^{O(1)}k$ and
coefficient slots already explicit. At one Fourier node the
at most $b|Z|$ grade solves and their additive dimension
splits cost a sum after merging each whole group, not a
branch for every accepted cut coset. Thus their common cut
index is paid once in the log of that sum. The rotation
child is solved before the phase cut, and each branch of
that cut has one difference child and a separate local
grade solve. Upon expanding costs a term accrues at most
$L$ phase cut indices and at most one coefficient cut
index. Even allowing $L+1$ copies of the latter, the total
leading fresh cut and terminal allowance is at most
$2k^2/(64v)$, aside from the original initial cut. No
lower-depth call occurs within the grade solve. Scalar
leaves keep their original precision and the square of
the scale-ratio correction. The additive $w^{O(1)}k\log(k+2)$
charges and original leaf terms $w^{O(1)}k^{3/2}$ fit in
the old slack at $k\ge u^D$ for an absolute $D$. No
angle, tag domain, or auxiliary dimension is fed back to
an original parameter or subsequent comparison. The relative
translation equations use the flag in Section~\ref{cm:twist}.
For the polynomial coefficient comparison see Proposition~\ref{cm:poly}.

For palette transfers use Lemma~\ref{cm:transfer} on the
actual ordered \(36\)-orbits. A bounded least proper index
bounds a simple group's order by a fixed factorial, so that
lemma applies above the original fixed minimum-order guard.
It does not infer a bound for an invisible \GroupClass{} kernel from
the orbit test on its projected palette.

\subsection{Combining different characteristics}
Split the original $m$ primes into two nearly equal lists. For
the actual $H\le A\times B$ with those projections put
$A_0=H\cap(A\times1)$, $B_0=H\cap(1\times B)$, from the
coordinate kernels. The quotient by $A_0B_0$ is both $A/A_0$
and $B/B_0$ and hence low at the cutoff below. Use the low
boundary on its $A_0B_0$-blocks. On a block anchor $z$ by trying
its possible images. For an arbitrary allowed subgroup fixing $z$,
\[
  (A_0z)\times(B_0z)\longrightarrow A_0B_0z,\qquad
                  (a_0z,b_0z)\mapsto a_0b_0z
\]
is a well-defined equivariant surjection by commutation; the left
action is through the left projection since
$h a_0z=(h a_0 h^{-1})z$, and similarly on the right. Compute
these kernels modulo the supplied denominators: commutators of
pure physical lifts lie in the joint invisible kernel. Thus it
suffices to compare two arrays $F,F'$ on $X\times Z$ under the
still coupled group. At this point directly run the array step
below under the anchored restriction; do not call the same-list
block reduction recursively on $K$, which need not contain either
pure kernel from the original group.

Here the two effective projections and their pure kernels are the
actual ones before anchoring. The anchor restriction may omit both
pure kernels: retain their old orbit domains and conjugation actions,
and carry just the one attained subgroup on their product. At each
shorter-list call use the projection of that subgroup with its old
prime-coordinate covers and its stated kernel on the queried action.
No new residual tuple or physical chart is extracted from a list of
formal rows.

Align row equality on $X^2$ under the left projection; normalize.
Also align the two sets of distinct full rows under the right
projection. Each single row map under any subcoset is ordinary
string transport on $Z$ under the shorter prime list. For a set
of occupied objects with such maps and orbit cutoff $2^{dk}$,
branch from a large-orbit source to every occupied target and
continue under its stabilizer; when all are small enumerate their
orbit union, reject targets outside it, and compare the membership
(or multiplicity) string there under the shorter list on this
\emph{arbitrary} explicit action. Orbit images here are actual
rows. Merge all true alternatives. Pull back the resulting entire
right coset and twist by a joint witness, including its left move.

The source and target are now bijections $f,g:D\to S$ from the
common row classes to the common literal row set. A joint pair
must satisfy $bf=ga$. Compare on $D^{36}$ the current right orbit
colors pulled back by $f,g$, under the left projection; restrict
and normalize. Reverse roles with current left orbit colors and
$f^{-1},g^{-1}$. Both are necessary. Repeat until a whole sweep
has unchanged order (at most $1+\log|H|$ sweeps). Then all
left motions preserve the source right-orbit colors and conversely;
thus the two images have identical $36$-orbits via $f$. The
common-name fact and prime separation show both images are low.
Finish by exact low string transport of the graphs of $f,g$ on
$D\times S$ under the \emph{actual joint image}, restoring every
kernel. This final equality checks every array cell, not just
the two projected names.

The two orbit colorings are recomputed on the whole aligned used sets
of the \emph{current} original joint set of allowed maps. Normalize by the entire
attained witness at each half-sweep and pull back its full group, not
an independent motion on the other coordinate. If the source
group has unchanged order throughout the sweep, both attained
images preserve the other orbit partition. Each orbit partition
then refines the other. This is only the low-class certificate on
those actual used-set images; final equality of the joint bijection
is still tested. Source row-class and right literal-row kernels
invisible on this final equality are restored in the original
coupled group, including both homogeneous sides on a negative cross.

For the complete count put $j=1+\lceil\log_2(m+1)\rceil$,
$v_1=Cvj$, and $M=(2+a)[C'(2+c)(2+v_1)]^j$ for covering log
order at most $ck^2$ and starting log degree at most $ak$. These
cover orders stay fixed through the induction. At log degree $a'k$,
use $d=8v_1(c+1)(a'+1)$. An occupied large branch spends $dk$
bits of order and has at most $2^{a'k}$ choices; its whole
search has log branching $\le a'ck^2/d+O(a'k)$. The small union
has log degree $\le(a'+d)k$ and the tuple tests $\le36a'k$.
Each such increase leads to a proper half-list, giving the bound
$Mk$ throughout; original matrix dimensions do not increase.
Only after computing $M$ choose one $\nu=[C''v_1(1+M)]^{-2}$. A simple section larger than
$2^{\nu k^2}$ of a subgroup of a $p$-coordinate goes through its
matrix image. On the subgroup surjecting onto the section, the log
index of the defining components modulo the $p$-core is
$O(d_0\log(d_0+2)+d_0\log p)<\nu k^2$ for original matrix
dimension $d_0$. Thus a component surjects, and its large rank makes
its defining prime intrinsic. Such a section cannot come from both
lists. Also $\nu k^2>3Mk+\log c_0$. The low quotient and joint
row images have width $O(\sqrt\nu k+\log(2+ck))$, using the
order cutoff and the alternating degree bound. Each boundary or
low finish costs $O(k^2/v_1)$ in log. The anchors, scans, saturation
prefixes, sweeps and other explicit local work obey the same budget.
Each complete shorter-list answer is a compressed coset: there is
one such exponent per level in the expanded running-time sum, never
one copy of a previous search transcript as input. Single-prime
leaves have parameters polynomial in $u+M+\log(k+2)$.
Since $m,a,c,v\le u^{O(1)}$, $M\le\exp(O(\log^2(2+u)))$.
At $k\ge\exp(C_0\log^2(2+u))$ all indicated strict inequalities,
leaf thresholds, and linear-log overheads hold, and total time
is $2^{k^2/v}$ times an absolute polynomial in input. For two
primes the floor is polynomial in $u$.

\subsection{Matching positions and the corresponding \GroupClass{}-actions}
\label{short:mixed-address-fibers}

Work under the current set of allowed maps in \(G\le C\times L\), with
right actions and real offset witnesses. Mixed diagonals
impose the two coordinate equalities successively, keeping
preimages. Here \(C\) belongs to \GroupClass{} and \(L\) is low or medium;
use its ordinary solver, the matched \GroupClass{}-palette map
solver on explicit \(L\)-addresses, and the same position test.

\paragraph{Positions through \(L\).}
\label{short:mixed-address}
In each class use its reference automorphism group \(U\) and maps
\(t_y\) on both sides. Formal marks \(Ut\) have address
\(y_0^t\) because \(U\) fixes the reference address \(y_0\).
For the ambient \(B=\ker\pi_C\), the name
\((\mathrm{class},(\pi_C U)\pi_Ct_y)\) identifies exactly
\(Ut_yB\), since this is the preimage of the \GroupClass{} coset.
Align occupied names with multiplicities by \GroupClass{} transport
(single maps are \GroupClass{} diagonals). Align their assignment
on actual addresses using the whole attained palette; include
occupancy or blanks. On a nonempty cross, pull the target back
along the actual assignment representative; use \(J\) for the
resulting homogeneous group of the aligned assignment. For
each homogeneous side use its own assignment, even if the
cross is empty. In this \(J\), let \(T=\ker\pi_L\)
and let \(Z\) be its intersection with all source automorphisms,
computed by true diagonals. The group \(T\) commutes with
ambient \(B\), so \(Z\) is its kernel on the entire union of
the indicated \(B\)-orbits. The fixed address and its typed
name imply each such orbit is \(T\)-invariant. Their union
is \(J\)-invariant and
contains the target marks by the aligned assignment. Thus
\(Z\triangleleft J\) is invisible. The image of \(T/Z\)
embeds in the centralizers of the transitive \(B\)-actions,
which are the opposite groups of \(N_B(B_y)/B_y\).
As \(B\le L\) and \(J/T\le L\), use the position test in
\(L\)'s class modulo \(Z\). No \(B\)-orbit is enumerated.

Here \(B\) is the kernel in the ambient \(G\) in which the right
coset marks are represented, not the kernel in the narrowed set of allowed maps
or \(\ker(\pi_C|_J)\): the latter need not have the same name
orbits. To compute \(Z\), first take the genuine \(L\)-kernel of
each source automorphism on the candidate cover, then intersect its image in \GroupClass{} with the corresponding restriction of \(T\), retaining all
preimages. The medium assignment uses only the aligned \emph{occupied}
palette and its retained addresses. If \GroupClass{} transport temporarily
saturates other names to compare that palette, discard that orbit-union
domain before any medium, low-width or address test. The only
persistent outcome of that transport is the complete coset in the
original set of allowed maps.

\paragraph{Fibers of exposed prefixes.}
\label{short:mixed-fibers}
For marks \(K(z,\ell)\) put \(A=\pi_C K,\ E=\pi_L K,\ U=K\cap C\).
Assume the occupied prefixes \(E\ell\) are now an explicit
aligned \(L\)-address set. Choose \(t_\beta\) at each.
With \(\ell=e t_\beta\) and \((b,e)\in K\), use \(Ub^{-1}z\):
its full mark is \(K(b^{-1}z,t_\beta)\). Thus at that prefix
it recovers also the original position, when prescribed.

Choose each \(t_\beta\) as a representative of its occupied
right coset in \(L\); it need not be in the projection of the allowed
row group. This is a chart, not a candidate row move. The two choices
of \(b\) over \(e\) differ by \(U\), normal in \(A\). Changing the
original representative by a left factor from \(K\) changes \(b\)
by its corresponding left factor and leaves the \GroupClass{} residue
unchanged. Conversely \(Uz\) recovers \(K(z,t_\beta)\), and its
position is recovered because the reference automorphism group \(K\) fixes that
position. This is why a weighted list is sufficient here: its typed
marks already determine the row. Without the index-fixing reference,
an unaddressed multiset would not suffice.

Compute complete maps of fiber lists, on each side and across.
After aligning the assigned prefixes with one actual representative,
use the attained whole group on the common occupied prefix set.
Its action is explicit there. Find a true \(\beta\to\beta'\) move by
traversal on this set, or return empty at that pair. Untwist the
\emph{whole} target fiber, including its original row movement, by
that representative. This gives the full allowed stabilizer
\(G_\beta\). Define
\[
  J_\beta=\{(g,b):g\in G_\beta,\ b\in A,\
       (b,t_\beta\pi_L(g)t_\beta^{-1})\in K\}.
\]
The homomorphism to the prefix transition uses the label
map, and every element of \(G_\beta\) has a compatible lift. One
lift per generator through \(K\to E\), together with \((1,U)\),
generates this whole group. The auxiliary kernel \((1,U)\) fixes
the labels. The action on the \GroupClass{} residues is
\[
  Uz\ \,\longmapsto\ \,Ub^{-1}z\pi_C(g).
\]
Use its paired image in \GroupClass{} under
\((g,b)\mapsto(\pi_C(g),b)\). The ambient stabilizer of \(U\) in
\(C\times A\) is \((U\times1)\operatorname{diag}(A)\), and the
right coset representative \((z,1)\) encodes \(Uz\).
Pull the whole occupied answer back through this image in \GroupClass{},
adjoining its entire kernel
\(\{(g,1):\pi_C(g)=1,\ (1,t_\beta\pi_L(g)t_\beta^{-1})\in K\}\)
in \(J_\beta\). Then project onto the actual \(G_\beta\), where
only the auxiliary \((1,U)\) is forgotten; in particular an original
map invisible on \GroupClass{} residues is not forgotten. Restore the
real prefix move and the original cover preimages. This produces
complete fiber maps, not independent witnesses for a chosen row
or projections to the two coordinates. Join these maps by the
address step over one original acting group. The acting image in \GroupClass{}
has the retained disjoint \(C,A\) domains and order at most
\(|C|^2\); the occupied prefix pairs are polynomially many in the retained degree.
This uses fixed nesting and neither an unoccupied implicit prefix
nor a discarded witness choice as a position.

\begin{lemma}[Retained mixed occupied comparison]\label{cm:CLI2}
Let \(H\le C\times L\) have a coordinate in \GroupClass{} and a low coordinate
on supplied faithful retained domains, with \(L\) of width \(h\).
For lists of retained size of colored weighted right cosets, and
for complete retained positioned map tables, full comparison
under any set of allowed maps costs the comparison in \GroupClass{}
charge plus \(O(h\log n_0)\) in log, with \(n_0\) the given faithful and list-size bound. It also performs full coset
intersections. Preserve the original preimages,
including both homogeneous answers.
\end{lemma}
\begin{proof}
Use Section~\ref{short:mixed-address-fibers} with low \(L\);
its \GroupClass{}-palette map uses the low boundary with \GroupClass{} string terminals. This covers low-addressed tables and
mixed diagonals. For other prescribed positions use the
typed formal marks as an unaddressed weighted right-coset
list below: the reference automorphism fixes its base address, so a
mark determines its position. Process one color \(K\) at a time. Align the occupied low
prefixes \((\pi_L K)\ell\) with summed weights using
Lemma~\ref{cm:implicit}. If a representative is outside
\(\pi_L G\), use whole \(L\) there, then intersect its answer
with the true projection and lift. Apply the common fibers
and address comparison; for pure \GroupClass{} use just occupied
marks. Fixed retained polynomial expansions give the stated
\GroupClass{} charge plus \(O(h\log n_0)\), with true preimages.
\end{proof}

\paragraph{Parameters in the graph algorithm.}
In the two reductions of Section~\ref{short:outer-handoff} and the
representation of Section~\ref{short:compact-slot-cover}, the coefficients
of the retained log degree and log order and the requested reciprocal
accuracy are $(2+x)^{O_A(1)}$. This polynomial dependence matters.
For example, substituting $2^{x^5}$ as an original parameter into a
quasipolynomial threshold could give $\exp(O(x^{10}))$.
Only the auxiliary degree coefficient $b$ can be this large.
The reduction of Section~\ref{short:auxiliary-boundary} sends
$\log n_0\le c_0(a+c+1)k$ to retained comparison at reciprocal accuracy
$O(v)$. A node sums at most $4n_0^2$ complete child
map calls and one assembly; a clamped low child also intersects
on its original domain (order coefficient at most $2c$ on the
diagonal). Expanding these sums charges a single maximum retained
comparison per term, with the separately priced fanout and low
counts. Neither $b$ nor the internal $M$ is returned as a new
retained coefficient. The orbit sets constructed here never occur
in an outer low toll, physical installation, or later slot:
only the same witnessed coset on original domains is returned.
Consequently the former auxiliary polynomial floor in $2+a+b+c+v$
is unchanged; its additional threshold at the original scale is
$\exp(O_A(\log^2(2+x)))$, also after the fixed-polynomial
mixed reductions. All shared parameter entries cost at most a
fixed polynomial in $u+M+\log(k+2)$ bits, not one entry per
tree node. These bounds and the polynomially many genuine
profiles fit $K$ with slack at $K\ge2^{C_Ax^6}$, including
the polynomial loss from $K$ to the dense original scale.
When the two objects differ, their stabilizers are computed
by the same algorithm on the two self-comparisons.

\section{Linear and affine comparison over a prime field}
\label{app:G}\label{cm:forms}

A change of variables can act linearly on the arguments of a
polynomial and affinely on its remaining coefficients after some
coefficients have been matched. The first proof exhibits this
phenomenon for quadratic forms in characteristic two. The cost
of matching the remaining coefficients depends on the dimension
of their space. Proposition~\ref{cm:subcubic} gives the basic
comparison below cubic dimension. Proposition~\ref{cm:poly}
reduces larger coefficient spaces using the part moved by a
short cycle. The last subsections apply these comparisons to
rows carrying affine actions.

We use the reduction for a kernel acting by translations, the group
operations of Appendix~\ref{app:A} and Lemma~\ref{cm:PM}.
This argument is independent of the scalar-table algorithm of
Appendix~\ref{app:H}. Throughout, polynomials represent reduced
functions in prime-field coordinates.

\subsection{Ordered form comparison}
\begin{lemma}\label{cm:orderedforms}
An ordered list of bilinear and homogeneous quadratic forms on
\(\mathbb F_p^n\) can be compared for simultaneous congruence in
\(p^{O(n)}\) times polynomial input, with a witness and generators
of the entire source stabilizer. The constant in this exponent is
absolute.
\end{lemma}
\begin{proof}
Polarize the quadratics. At \(p=2\), after matching their polars,
the residual errors are linear forms. Under right multiplication
they transform affinely by
\(e\mapsto e\circ h+q\circ h-q\) for the corresponding source
quadratic \(q\). Use successive orbits on \(2^n\) linear forms,
retaining the exact source group after each test. It remains to
match the ordered lists of bilinear forms \(B_j,C_j\).
We use a matrix algebra with involution, as in the isometry
problem for tuples of forms~\cite{IQ19}. We give the argument
here because we need the stabilizer generators in all
characteristics, including characteristic two.

Make diagrams \(X,Y\) with parallel arrows
\((B_j,B_j^t)\), \((C_j,C_j^t)\). A map \(t=(g,h)\) obeys
\(hB_j=C_jg,\ hB_j^t=C_j^tg\) and its reverse adjoint is
\(t^\dagger=(h^t,g^t)\). Hence congruence is precisely
\(t^\dagger t=1\). For either required endomorphism algebra,
in a faithful
\(N\)-dimensional representation find a composition series by
scanning all vectors for a proper cyclic submodule on each
subquotient. Distinguish simple types by intertwining equations;
their endomorphism rings \(K_i\) are fields. If the representatives
have \(K_i\)-dimension \(r_i\), the map to
\(\prod_i\operatorname{Mat}_{r_i}(K_i)\) is onto. Indeed the
tuple of \(K_i\)-bases generates the sum of \(r_i\) copies of each
simple: a simple quotient of a proper generated submodule's
cokernel would give an endomorphism-field dependence. The kernel
\(J\) lowers the composition flag. It is the Jacobson radical,
since it is nilpotent and the quotient is semisimple.
In particular \(J^N=0\) by the length of the flag, and
\(\sum_i r_i[K_i:\mathbb F_p]\le N\). All maps and lifts are
linear systems. The two summand idempotents in \(\operatorname{End}(X\oplus Y)\)
must have equal ranks in every factor. If so, lift inverse
matches in their two corners; the composites are units by
nilpotence, giving an actual diagram isomorphism \(t\).

In \(A=\operatorname{End}(X)\) it remains to solve \(x^\dagger a x=1\),
\(a=t^\dagger t\). In its semisimple quotient an exchanged pair
of factors leaves one unit free and determines the other. A fixed
factor has involution \(x\mapsto H^{-1}x^{\sigma t}H\): after
composing with transpose and the center's automorphism, the
images of matrix units give a basis by applying the first column
to an image of its diagonal unit. Thus \(H^{\sigma t}=\lambda H\)
with \(\lambda^\sigma\lambda=1\);
when \(\sigma\ne1\) rescale to Hermitian by norm-one enumeration.
Compare \(Ha\) and \(H\) by forming bases. Alternating forms use
hyperbolic pairs; Hermitian forms split norm-one lines by
trace and norm; odd symmetric forms diagonalize and two
nonsquare entries become squares since every field element is a
sum of two squares. In characteristic two separate alternating
from nonalternating: a unit line \(e\) and hyperbolic plane \(u,v\)
convert to the orthonormal triple \(e+u,e+v,e+u+v\).
Successively enumerate images of one line or one ordered pair,
check its Gram and complementary form and extend by the same
normal form. The resulting transversals generate the full
isometry group and cost \(|K_i|^{O(r_i)}\). Lift the units and
adjoin \(1+J\) using bases of \(J^i/J^{i+1}\).

At precision \(i\ge1\) the current group is
\(H_i=\{h:h^\dagger h=1\bmod J^i\}\). On the symmetric part
\(S_i\) of \(J^i/J^{i+1}\) the error acts on the right by
\(d\mapsto h^\dagger d h+(h^\dagger h-1)\).
The subgroup \(1+J^i\) translates by the trace subspace
\(T_i=\{z+z^\dagger\}\), which is all of \(S_i\) at odd \(p\).
At \(p=2\), \(S_i/T_i\) is a right module for \(A/J\) via
\([d]b=[b^\dagger d b]\); additivity follows because the two
cross terms are a trace. Split by matrix units: a basis of
\((S_i/T_i)E_{11}\) over its factor field, extended by \(E_{1l}\),
gives row summands of prime dimension at most \(2n\). The affine
test can therefore impose zero one summand at a time by orbits
on \(p^{2n}\) points. Correct the witness and every generator
of the stabilizer of zero modulo \(T_i\) by \(1+z\) using the
trace equation. Adjoin its exact kernel in \(1+J^i\), given by
a lifted kernel basis and \(1+J^{i+1}\). This generates the whole
group at the next precision. There are at most \(2n\) such
precisions, and the largest faithful algebra representation
above has dimension \(4n\). The permutation operations and the
remaining linear algebra have the claimed bound.
\end{proof}

\subsection{Polarization and restriction to the given table}

Let \(K\) be a finite extension of the prime field \(\mathbb F_p\).
In a space with a form, let \(B\) be the polar form of a quadratic
form, a Hermitian form linear in its first argument, or a symplectic
form in odd characteristic. We use the models of
Appendix~\ref{app:B}, in which \(B\) is nondegenerate. The
\emph{cone} consists of the singular vectors, including zero.
For a symplectic form it is the whole space. We require enough
hyperbolic pairs for the constructions below. In type \(A\) use vectors and covectors with their
evaluation. A permitted pair of directions is a pair of
perpendicular cone vectors, or an incident vector and covector;
in unrelated factors and in one variance of type \(A\) it is
unrestricted. The reserve is absolute for a bounded number of
directions or columns. Linearity, bilinearity and polynomial
degree in both lemmas are over \(\mathbb F_p\), not over \(K\).

\paragraph{Completing the prescribed pairings.}
Solve the indicated linear pairing constraints first, then
complete any missing bounded Gram table in a fresh split
summand perpendicular to all the data. Add independent \(e_i\)
and triangular coefficients on their partners \(f_j\):
one off-diagonal coefficient fixes each mixed entry, and
one diagonal coefficient fixes the quadratic value or solves
the Hermitian trace equation. In type \(A\) fill the residual
entries on opposite-variance partners. This is the same
operation for a single singular direction or an entire table.
The polarization tests use at most four columns before a
fresh padding of at most two; even in the common annihilator
of two singular directions the original ten-pair reserve
suffices. A span of \(u\) columns completes to a nondegenerate
space of dimension at most \(2u\), losing at most \(u+1\)
split pairs in the complement (anisotropic dimension at
most two over a finite field).

\begin{lemma}[Polarization on directions]\label{cm:polar}
A function linear on each totally singular space extends
uniquely linearly from the cone. A function bilinear on permitted
pairs in every such space extends bilinearly, uniquely modulo
\(\operatorname{Tr}_{K/\mathbb F_p}(\mu B)\), \(\mu\in K\);
for the incidence version require bilinearity on spaces times
their annihilators and use evaluation instead. For two independent arguments without incidence constraints
the extension is unique.

For a single argument, a symmetric polar form on the permitted
pairs admits a symmetric extension in odd characteristic. In
characteristic two, assume that the prescribed polar form
vanishes on the diagonal. In the quadratic case make the
following additional compatibility assumption. In each subspace
spanned by two hyperbolic pairs, there is one function \(f\) on
its singular vectors, with \(f(0)=0\), whose polar form on every
permitted pair \(u,v\) there is the prescribed value
\[
                     f(u+v)-f(u)-f(v).
\]
This expression defines the polar form. The same values of
\(f\) must be used when the totally singular subspaces intersect.
Under these assumptions the extension can be chosen alternating
in characteristic two.
\end{lemma}
\begin{proof}
For the linear assertion put \(\beta(v)=Q(v)\) in quadratic
type, choose \(\beta(v)\) by a fixed additive section of
the Hermitian trace with trace \(B(v,v)\), and put
\(\beta(v)=0\) in symplectic type. Write \(v=x+x'\)
with \(x,x'\) in the cone and \(B(x,v)=\beta(v)\):
prescribe the last equation and pad \(x\) to the cone,
so \(x'=v-x\) is also in the cone. Define the candidate
linear value to be \(f(x)+f(x')\). For two choices of \(x\),
first add two separate fresh perpendicular pivots to make
them independent together with \(v\), then pad one \(y\)
perpendicular to both and with \(B(y,v)=\beta(v)\).
Each move changes \(x\) and \(x'\) by opposite singular
increments perpendicular to both, so their sum of values
is fixed. For \(v=0\) it is zero by line additivity.
This definition agrees with \(f\) on the cone by taking \(x=0\).

For independent \(v,w\) choose decompositions \(x+x'\)
and \(y+y'\), prescribing \(B(x,w)=r,\ B(y,v)=s\)
and padding \(x,y\) to be perpendicular and singular.
Require \(r+s=\beta(v+w)-\beta(v)-\beta(w)\). Then
\(x+y,x'+y'\) are a permitted decomposition of \(v+w\)
if also \(B(x',y')=0\). This last condition is \(r+s=B(v,w)\)
in quadratic type, \(r+\bar s=B(v,w)\) in Hermitian type,
or \(r-s=B(v,w)\) in symplectic type. These are compatible,
respectively by polarization, surjectivity of \(s-\bar s\)
onto trace zero, and odd characteristic. Now perpendicular
additivity gives additivity of the extended value \(F\).
For dependent nonzero \(v,w\) choose \(t\) outside their line:
\[
 F(v)+F(w+t)=F(v+w+t)=F(v+w)+F(t).
\]
The first equality uses independence of \(v\) and \(w+t\).
The second uses independence of \(v+w\) and \(t\) when the sum
of the first two vectors is nonzero. Otherwise it follows from
\(F(0)=0\), already established by line additivity.
Expand \(F(w+t)\) by independence of \(w\) and \(t\), then
cancel \(F(t)\) to obtain additivity. This gives prime-field
linearity; the decompositions span, proving uniqueness.
In an annihilator first split off its singular radical.

For bilinearity represent the section at \(v\) by
\(\operatorname{Tr} B(x,L(v))\) on \(v^\perp\), so
\(L(v)\) is defined modulo \(Kv\); use the identical argument
on an evaluation hyperplane. Additivity on the common
annihilator gives
\[
 L(v+w)-L(v)-L(w)=a(v,w)v+b(v,w)w
\]
for independent permitted \(v,w\).
For a mutually perpendicular independent triple the differences
\(a-b\) are the differences of the corresponding coefficients
of its three-term defect, so they add along that triangle.
Choose one base vector \(u\). Define \(\theta(v)\) as the sum
of these differences along \(v,z,u\) through a spare independent
perpendicular \(z\). Comparing two choices through a further
spare proves independence; one common spare for \(v,w,u\)
gives \(a(v,w)-b(v,w)=\theta(v)-\theta(w)\).
After replacing \(L(v)\) by \(L(v)+\theta(v)v\), the defect is
\(c(v,w)(v+w)\). Express the three-term defect via the two
bracketings of \(v+w+z\) and compare its \(v,w,z\) coefficients:
this forces \(c(v,w)=c(w,z)=0\). A spare also reduces
dependent sums, including a zero sum, to independent ones.
Use the linear assertion on each coordinate of \(L\).
A difference of extensions has \(L(v)\in Kv\), and
additivity along an independent pair makes the scalar the
same at both vectors; a spare connects all pairs. The
unrestricted separate-space case follows by unique linear
extension successively in each variable.

Write \(D\) for the bilinear extension. For odd \(p\), averaging
\(D\) and its transpose preserves the prescribed values and
gives a symmetric extension. Suppose now that \(p=2\). Then
\(D+D^t=\operatorname{Tr}(\mu B)\) for some \(\mu\in K\),
since the sum vanishes on all permitted pairs and we have
just determined the ambiguity in the extension. For Hermitian \(B\),
\(\mu\) is in the fixed field and subtracting
\(\operatorname{Tr}(\lambda B)\) with
\(\lambda+\bar\lambda=\mu\) symmetrizes.
For quadratic \(B\) compare the two expansions of the actual
primitive at
\[
 (e_1+\alpha f_2)+(e_2+\alpha f_1)
       =(e_1+e_2)+(\alpha f_1+\alpha f_2)
\]
for hyperbolic pairs \(e_i,f_i\) and \(\alpha\in K\).
The equality merely regroups four summands. Every addition in
either grouping is a sum of perpendicular singular vectors.
Expand the same function \(f\) by both groupings. The four
individual values cancel. Expand the remaining terms by
bilinearity. The terms involving \(\alpha f_1\) and
\(\alpha f_2\) occur in opposite orders and agree by symmetry
on this permitted pair. The only terms still to compare
involve \(\alpha f_2\) and \(e_2\). Thus
\[
              D(\alpha f_2,e_2)=D(e_2,\alpha f_2).
\]
The equality follows because the two evaluations at the total
sum agree. Applying the formula for \(D+D^t\) gives
\(\operatorname{Tr}(\mu\alpha)=0\) for every \(\alpha\), since
\(B(f_2,e_2)=1\) by the hyperbolic pairing. Nondegeneracy of
the trace pairing forces \(\mu=0\). In both cases the symmetric
extension has additive diagonal in characteristic two. The
diagonal vanishes on the cone by hypothesis, hence on its span.
\end{proof}

\paragraph{Why the compatibility assumption is needed.}
Over \(\mathbb F_2\), take the split quadratic form
\(Q(a,b)=a\cdot b\) on pairs of vectors of the same dimension,
at least two. Define a bilinear form by
\(D((a,b),(c,d))=a\cdot d\). On every totally singular
subspace its diagonal vanishes, since it is \(Q\). Its
restriction there is therefore alternating and is the polar
form of some quadratic function, obtained by taking the strictly
upper triangular part in a basis. Yet the prescribed values
on perpendicular singular pairs have no symmetric extension.
Indeed let \(e_i,f_i\) denote the two coordinate bases.
For any symmetric extension \(S\), the two values
\[
       S(e_1+e_2,f_1+f_2),\qquad S(e_1+f_2,e_2+f_1)
\]
would both be \(S(e_1,f_1)+S(e_2,f_2)\). This follows by
expansion, since the other terms vanish on the prescribed
pairs and \(S\) is symmetric. Both displayed pairs are
permitted, but \(D\) gives zero on the first and one on the
second. Thus separate choices of quadratic functions on the
individual subspaces would be insufficient.

\begin{lemma}[Exact table restriction]\label{cm:gram}
Take a bounded column list in each sufficiently large classical
factor, with a prescribed nondegenerate Gram table, including
quadratic values where applicable, or an invertible primal-dual
evaluation table. A function on these tables killed by
three group differences on disjoint bounded split blocks is
the restriction of an ambient polynomial function of degree
at most two. On the space of polynomial functions of degree at most two,
the kernel of restriction consists exactly of
linear combinations over \(\mathbb F_p\) of the following functions.
Subtract the prescribed value from each Gram entry and apply any
\(\mathbb F_p\)-linear functional on its field of values. Equivalently,
take the coordinates of these differences in a basis over
\(\mathbb F_p\). This kernel is detected on the ordered Cartesian
powers of a single paired split frame per factor, not
necessarily on members of the table.
\end{lemma}
\begin{proof}
Align a bounded independent configuration with prescribed pairings
by Witt extension, also for a degenerate span. For type \(A\),
extend first the primal kernel of the dual list and then a
paired quotient basis. Determinant, norm-one determinant or
orthogonal spinor/Dickson corrections can be made on the
unused split complement: use a free axis or a norm-one
line, the two odd orthogonal reflection square classes,
or an even orthogonal symmetry. Apply the spare padding
outside the given actual support.

First, three mutually perpendicular singular additions to
slots at a base perpendicular to them have zero third
difference, including repeated slots. For independent increments,
put one pivot for each addition in a separate split block
at a copy of the base. A supported elementary matrix adds
its prescribed increment there. Align this configuration
as above. For dependent
increments use fresh perpendicular independent \(w_i\) and
\(\Delta_{u_i}=\Delta_{w_i}+\tau_{w_i}\Delta_{u_i-w_i}\),
where \(\tau\) is forward translation. Each term now has
independent directions perpendicular to its shifted base.
In type \(A\) independence is checked separately in
each variance and perpendicularity is incidence.

Second, bases perpendicular to any fixed bounded set of
mutually perpendicular cone directions are connected by
perpendicular single-column additions retaining those
directions. To see this, add fresh perpendicular independent
pivots to two bases so that together they are independent
modulo the fixed directions. Solve for a third base whose
cross tables with both equal the prescribed table, by
those independent linear conditions and pad its internal
table. The differences
from either padded base are mutually perpendicular singular
columns perpendicular to that base, so add them one by one.
Use the two opposite cross constraints in type \(A\).
This argument also gives connectivity with no fixed directions.

Now the second difference in any permitted pair of slots
is independent of the perpendicular base, by the first
property and the second. It is additive on permitted sums
by the difference identity. Extend it using
Lemma~\ref{cm:polar}. For a repeated argument in characteristic
two the second difference in the same direction twice is zero,
since translation by that direction has square the identity.
For the extra compatibility condition in quadratic type, fix a
subspace spanned by two hyperbolic pairs. Choose a single base
table \(b\) perpendicular to this subspace, using the unused
hyperbolic pairs. For the table function \(F\) put
\[
                          f(u)=F(b+u)-F(b),
\]
where \(u\) is added in the specified column. The definition
makes sense for every singular \(u\) in the subspace, since
the prescribed pairings and quadratic values are unchanged.
The polar form of \(f\) is the second difference at \(b\).
Independence of the base shows that this is the required
value for every permitted pair there, including on intersections.
Integrate the diagonal polar using half its diagonal at odd \(p\) or
upper triangular terms at \(p=2\), and the mixed terms
bilinearly. After subtraction the first differences
are independent of the perpendicular base, extend
linearly by the same lemma, and the remaining constant
is global by connectivity.

If a polynomial of degree at most two vanishes on the table, its second
differences vanish on permitted pairs, as a base can be put
on a perpendicular spare support. The lemma leaves exactly
mixed trace pairings, trace multiples of a quadratic value,
and trace from the fixed field of a Hermitian norm
(the symmetric coefficient lies in that field).
An odd symplectic diagonal polar cannot contribute.
Subtract these defining entries minus their values; all
remaining linear parts vanish on spanning directions,
and the constant is zero. Conversely those entries
vanish by definition. For detection in the claimed frame,
vary two slots separately to isolate each pairing, one
slot for each quadratic value or Hermitian norm, and
use the zero tuple for the constant. A split pair
realizes every field pairing and every scalar quadratic
value or fixed-field norm. Trace is nondegenerate, so
no nonzero ambiguity evades this common detector.
All this takes place in the actual component spaces. A later
chart with fixed projections uses the specialization of the
already fitted polynomial on its genuine supported completions;
there is no assertion of the same kernel on a degenerate
table of projected columns.
\end{proof}

\subsection{Comparing coefficients below cubic dimension}

\begin{proposition}\label{cm:subcubic}
Fix \(p,A\). A permutation cover mapping onto a subgroup of
\(\operatorname{GL}_d(p)\), \(d\le Ak\), acts on an explicit
affine \(\mathbb F_p\)-space \(M\) of dimension \(o(k^3)\);
the kernel acts by translations. Point transport, including
a full lift and generators of the source stabilizer, costs
\(2^{o(k^2)}\) times polynomial input. In particular the
retained matrix-coset comparisons of dimension \(O(k)\) are
available at this port.
\end{proposition}
\begin{proof}
Apply the reduction of Section~\ref{short:coprime-shared}
for the inverse image of the largest normal \(p\)-subgroup
\(O_p(G)\) of the matrix image \(G\). If the common fixed
space of its linear action is proper, compare the quotient
first and then the fiber. Once this inverse image acts by
translations, divide out the space of translations it realizes.
The action on the resulting quotient factors through
\(G_0=G/O_p(G)\). Here and below we retain lifts to the given
group. If the quotient space is zero, every element succeeds
\emph{on the quotient}. We still correct the representative
and the stabilizer generators on the original space, as
described in Section~\ref{short:coprime-shared}.

For the rest of this argument write \(M\) for the remaining
nonzero quotient space, with the induced action of \(G_0\).
Apply Lemma~\ref{cm:PM} with cutoff \(\eta k^2\) and retained
natural matrix product \(\widetilde T\to T\). If it is
empty, enumerate \(G_0\). Otherwise on the homogenized
\(M^\sharp=M\oplus\mathbb F_p\) and on \(M^*\) every
character of its disjoint cycles has weight at most two.
The binomial bound first makes the weight \(O(\log k)\).
Retaining any three of those weight positions in the
increasing binomial range costs \(\Omega_{A,p,\eta}(k^3)\).
Mark two cycle blocks per factor with their paired partners;
write \(F\) for the ordered frame, \(H_1\) for its perfect
complementary stabilizer. By the fixed-vector proof of
Lemma~\ref{cm:PM}, every nonzero \(T\)-submodule has a
nonzero \(H_1\)-fixed vector (move the selected cycle
blocks into the marked ones in each factor).

Starting with \(V=M^*\), replace it by the largest
\(G_0\)-invariant subspace of \(\operatorname{span}_T V^{H_1}\)
via generator translates and intersections. The \(G_0\)-invariant
\(T\)-socle survives, generated by its fixed vectors, so
at stability \(0\ne V=\operatorname{span}_T V^{H_1}\).
Compare modulo \(V^\perp\), merge, then continue on the
fiber. Each basis covector \(\theta\) of \(V^{H_1}\)
lifts to an \(H_1\)-fixed \(\theta^\sharp\) on \(M^\sharp\):
its displacement is a constant homomorphism on a
perfect group.
At input \(a\) (last coordinate one) its chart is
\(f_a(sF)=\langle s\theta^\sharp,a\rangle\).
The exact frame stabilizer is \(H_1\); the chart is
well-defined, \(f_{ha}(z)=f_a(h^{-1}z)\), and all
chart equalities are precisely the comparison modulo
\(V^\perp\). Enumerating the bounded frames with lifts
costs \(p^{O_{A,p,\eta}(k)}\) times polynomial input.

Replace even-characteristic symplectic factors by the even
orthogonal group of a refinement split in the chosen paired
basis, of index at most \(2q_i^{n_i}\) by counting refinements.
For the resulting product \(S\), try the actual outer
cosets of its image with aligned target. Subdivide tables
by the new quadratic values; Witt extension gives exactly
those orbits. Three disjoint supported differences kill
\(M^\sharp\): coprime cycle triples do by weight two, and
each cycle normally generates its supported perfect block
(also in the converted split blocks). Expand differences in
the generated ideals; the supports commute and conjugations
are simultaneous. Lemma~\ref{cm:gram} now permits a fit by
linear equations on each entire table.

Take the common detector within the marked paired support
(split also for the refinement) and enumerate its actual
images with lifts. In each pin fiber field linearity determines
the restriction of \(Q_b\circ h-Q_a\) to that detector.
Test for its unique lift \(D\) in the kernel of \emph{table
restriction}. The table equation is then precisely
\(Q_b\circ h=Q_a+D\). This one pin serves all ordered
equations, independently of the noncanonical polynomial fits.

Encode this single ordered congruence on enough labeled
copies of each natural factor and its prime dual, at
least two of each. Label all opposite pairings in a
factor, zero on other types. The radical intersections
of the pairings not incident to a specified copy isolate
that copy, and the pairings then force one common action
and its contragredient. Label pairings with multiplication
by a field basis to enforce field linearity; use trace
to identify the field dual. Label the defining
forms as well, by prime component forms for field
entries. Thus the acting product is exactly the product
of full linear or isometry groups. Add the fitted
equations in the prescribed slot copies, compare
constants, and impose each vector pin by a linear
form against the paired dual. At \(p=2\) express
linear forms by diagonal squares. At odd \(p\) multiply
linear equations by one additional scalar coordinate
with its paired copies, preserve its square, and
restrict its action to sign \(+1\) after the ordered
congruence. The ordinary congruence sum has dimension
\(O(\sum_i n_i f_i+1)\), independent of the number
of chart rows.

Apply Lemma~\ref{cm:orderedforms} and restrict the
answer to the actual \(S\) through its coset action
in the full product (the index is bounded by the
field determinant, spinor and parity quotients).
Merge all accepted pins in the original comparison,
project with the full preimage/lift information, then
merge all outer branches before continuing on
\(V^\perp\). Every merged nonempty set is the full
retained transporter: differences of witnesses for
its coset pieces, together with their source groups,
generate the whole homogeneous group. Thus the
dimension splittings partition dimension; no later
solve is run separately on different earlier pins.

Only the retained component cut has quadratic-scale
logarithmic cost, \(O_{A,p}(\sqrt\eta\,k^2)+O_{A,p}(k\log(k+2))\).
For the separate qualitative claim one may let \(\eta\) tend to
zero subject to its rank margin. In the live quantitative retained
call prescribe one adequate cut as in
Section~\ref{short:canonical-numeric-setting}. Here
\(d\log p\le Pk,\ \log p\le P\), and
\(\dim M\le k^{5/2}\); the same weight exclusion applies
after one homogenizing dimension. Total marked and
detector width times \(\log p\) is \(O(Pk)\).
All costs except the cut are therefore \(O(Pk)\) in
logarithm plus polynomial explicit input; the cut is
bounded by the same
\(P_0(\sqrt\eta\,k^2+k\log(k+2))\), with \(P_0\) independent
of \(\eta\). The construction gives the component lifts,
invariant spans, frame tables, polynomial fits and the
kernel of restriction to the tables, together with its
detection as above. For the
matrix-coset use, left and right multiplication act
on square matrices by \(X\mapsto aXb^{-1}\); comparing
the identity with the offset is the required paired
coset test on \(O(k^2)\) coefficients and the faithful
block-sum domain.
\end{proof}

\subsection{Small positioned graphs with a \texorpdfstring{$p$}{p}-group of directions}
\label{cm:graphs}
Let the retained matrix group $H$ over $\mathbb F_p$
act by automorphisms of $U\ltimes M$ as
$(u,y)\mapsto(hu,hy+c_h(hu))$. Here $U$ is an explicit finite
$p$-group with $\log_2|U|\le ak$, and $M$ an explicit linear
coefficient space with its stated $U$-action. Source and target
are subgroup graphs $(u,f(u)),(u,f'(u))$, one value per direction.
The physical matrix width in bits is at most $ak$. Suppose the
actual source graph points have orbits at most $B\le2^{bk}$.
For each reciprocal $v$ the complete graph comparison costs
$2^{k^2/v}$ times an absolute polynomial in the explicit input
at a sufficiently large polynomial floor in $a,b,v,\log p$.
This construction uses the subcubic comparison of
Proposition~\ref{cm:subcubic} and the classical frame and component
bounds. We will use it to prove Proposition~\ref{cm:poly}.

\paragraph{Pass the displacements to elementary heads.}
Put $\delta_h(u)=h f(h^{-1}u)+c_h(u)-f(u)$. It is a derivation in
$u$ by subtraction of two derivations and is a cocycle in
$h$ with the indicated linear action on the family of values.
Let $D$ be the linear $H$-span of the values for physical
generators. This equals the span for all $h$ by the cocycle
law, including inverses. The identity
$\rho(u)\delta_h(w)=\delta_h(uw)-\delta_h(u)$ makes $D$
$U$-stable. Reject a target difference outside $D$; if $D=0$
only literal equality remains. Otherwise $I(U)D$ is proper,
where $I(U)$ is the augmentation ideal over $\mathbb F_p$.
This ideal is nilpotent: quotient out the ideal of $z-1$ for
a central element $z$ of order $p$, use induction, and use
$(z-1)^p=0$ and centrality to lift the nilpotence. Choose a
simple $H$-quotient $S$ of $D/I(U)D$ by module operations.
The displacements in it are additive on $U$ and thus descend
to $A=U/\Phi(U)$ with $\Phi(U)=[U,U]U^p$. The actual
positioned action on $A\oplus S$ has source the zero
section and shifts the projected
displacements. On the original orbit union its quotient map
is $(u,y)\mapsto(u\bmod\Phi(U),[y-f(u)])$. This is defined
there and equivariant by the displacement formula. Every
source position of the head is the image of an actual
original source point, so its orbit is still at most $B$;
$f$ itself is not required to descend. Check that the target
displacement really lies in the image of the head map.

After a complete head answer, normalize by one true witness.
All remaining original displacements belong to the proper
kernel in $D$, giving strict descent. Inside a head one can
split an invariant subspace of $A$ by comparing restriction
then the residual on the quotient (zero on that subspace),
or one of $S$ by comparing its quotient then the fiber.
After each comparison keep the full coset and recompute
reducibility in the current group. The orbit bound is retained
by restriction and projection of the source positions
at each split. The dimension products partition at a split
and the old $D$ decreases after a completed head. All such
comparisons add their times. Hence assume now that $A,S$
are simple for the pre-cut group $H$.

\paragraph{Finding a subgroup of the original product.}
The normal $p$-core $P$ is trivial linearly on $A,S$ (take
fixed vectors and use normality). On positions it translates
by an explicit stable code $C\le\operatorname{Hom}(A,S)$.
Put $R=\max_{x\in A}\dim C(x)\le\log_p B$. The bounded-rank
additive lemma in Lemma~\ref{cm:SLsupport} applied to the
maps $c\mapsto c(x)$ gives $U_0\le C$ of codimension at most
$2R$ whose value span has dimension at most $2R$. For
$W\le C$ let $I(W)$ be the span of all values of its maps.
The defect $\dim W-\dim I(W)$ is supermodular, since $I$
preserves sums and $I(W\cap W')\le I(W)\cap I(W')$.
Its maximizing subspaces close under sums; the largest is
$H$-invariant and satisfies
$\operatorname{codim} W+\dim I(W)\le4R$ by comparison with
$U_0$. By simplicity $I(W)=0$ or $S$, and in the former
case $W=0$. Thus $\min(\dim C,\dim S)\le4R$. This is an
existence argument; only the two dimensions must be checked.

If $\dim A\dim S\le k^{5/2}$ use Proposition~\ref{cm:subcubic}
on the genuine affine space of additive maps. Otherwise
$\dim S> k^{3/2}/a>4R$ at a polynomial floor, so $c=\dim C$
is small. For each nonzero $c_0\in C$ the combined images
of its $H$-orbit span $S$ by simplicity; choose at most $c$
orbit maps spanning their map space. They have the same
rank, proving $\operatorname{rk} c_0\ge\dim S/c$. Thus
$t=\lceil c(c+1)/\dim S\rceil$ independent uniform arguments
simultaneously distinguish all $p^c$ codewords with positive
probability: each nonzero map vanishes on the tuple with
probability at most $p^{-t\dim S/c}$. Find the tuple
deterministically by enumerating all tuples and testing the
single evaluation matrix for injectivity. Take $t=0$ when
$C=0$. In particular $t\le P_1\sqrt{k}$ for a fixed
polynomial $P_1$ in the bounds.

Use Lemma~\ref{cm:PM} to cut once to the preimage of the
retained product $T$ in $H/P$. In each outer coset take
consistent pairs with the genuine natural covering product
$G=\prod G_i\to T$. The fiber over the identity of $G$ is
the action of the original translation kernel on this head. No
complement is asserted. For $T=1$ this part is a direct
translation solve. Otherwise pin each of the $t$ \emph{whole}
positioned source points to the target graph, trying its
target argument and checking the determined target pair by
the small true orbit. Keep the whole pin fiber each
time. The image $J\le G$ of the final point stabilizer has
index at most $B^t$. Its kernel on the natural domain now
acts trivially on the whole head: its translations vanish
on the separating tuple. Keep that kernel in all lifts.
Consequently $J$ acts genuinely on the positioned head using
arbitrary actual generator preimages. It is a subgroup of
the old product, not a newly re-extracted high section.

Construct the actual $G/J$ coset orbit and apply the
classical frame bound to get a full supported product
$G_1\le J$, with frame log cost $O(\log B^t)$ and with proper
primal/dual complements in type A. Enumerate $J/G_1$ and
pull back each real branch before working in $G_1$. This
charges $O(P_1 k^{3/2})$ log and removes at most
$P_1\sqrt{k}$ natural axes per factor (frame log cost
divided by its natural rank times $\log q_i$). Retained
ranks therefore stay above $k/P_2$ at a polynomial floor.
In odd orthogonal and unitary type split off the bounded
anisotropic remainder if needed by naming it. In even
symplectic characteristic take one split quadratic
refinement and its Dickson kernel, costing index at most
$2q_i^{r_i}$; quadratic refinements differ by squares of
linear forms. Use the standard symplectic model for
odd-dimensional characteristic-two orthogonal groups.
These extra actual cuts cost a polynomial times $k$ in log.
These are cuts by the full current preimages: for any named anisotropic
remainder or quadratic refinement take all attained image cosets, and
for the Dickson kernel take all attained Dickson cosets as well. Pull
the whole target back by each genuine branch witness, not just its
formed word. Recompute the necessary source-union test in that
branch and merge completed branches on the old domain. Their log
cost is linear in the retained rank times the field log, not a new
matrix width.
At this point a full split product really acts on the
head and no invisible code acting group remains. The source point
orbits are still bounded by $B$ (restriction cannot enlarge
them). Reject target positions outside the source
orbit union of this full product in the normalized branch.

\subsection{Short supports in the original coordinates}
\paragraph{Minimal supports.}
In a classical factor preserving a form let $G_L$ be the pointwise stabilizer of a short subspace $L$ of its natural space. In a
linear factor use simultaneous primal and dual pointwise stabilizers $G_{L,D}$. In a sufficiently large full chart
the stabilizers of two such supports generate the stabilizer of
their intersection (coordinatewise in type A). We include
both arguments because the subspaces need not be
nondegenerate or have a perfect mutual pairing.

In $\mathrm{SL}(V)$ the simultaneous pointwise stabilizer
$G_{L,D}$ is generated by
$1+x\alpha$ for $x\in D^\perp,\ \alpha\in L^\perp$,
$\alpha(x)=0$: in bases adapted to $L\cap D^\perp$, $L$ and
$D^\perp$, the stabilizer is the full elementary upper-block
radical and determinant-one middle block. More explicitly,
write $L=L_0+L^\circ$, $D^\perp=L_0+R_0$, and complement
$L+D^\perp$ by $Q_0$. The $L^\circ$ block separates; in the
order $(L_0,R_0,Q_0)$ the diagonal is $(1,A,1)$ with
$A\in\mathrm{SL}(R_0)$ and all three upper blocks are free.
If $1+x\alpha$ is admitted at the intersection of two
supports, write $x=x_1+x_2$, $\alpha=\alpha_1+\alpha_2$
with $x_i\in D_i^\perp$, $\alpha_i\in L_i^\perp$ by
annihilators. Choose $w$ in both dual annihilators and both
$\ker\alpha_i$, outside $L_1+L_2+\langle x_1,x_2\rangle$,
and $\beta$ vanishing on this last space with $\beta(w)=1$.
There is room since each dimension is short. The products
of $1+x_i\beta$ and of $1+w\alpha_i$, respectively, give
$1+x\beta$ and $1+w\alpha$. The commutator of these two
is $1+x\alpha$ since their squares off identity and the
reverse matrix product vanish. This proves generation.

For a factor preserving a form work over $B_0=L\cap D$ for the two
short supports $L,D$. Use the bipartite incidence of
\emph{marked} embeddings of $L,D$ fixing $B_0$, with edges
the orbit of the simultaneous original embedding. Two
embeddings intersecting exactly in $B_0$ and with the
prescribed cross Gram table give an edge by Witt, including
the actual quadratic diagonal. The full isometry may be
corrected to the given perfect group on a spare hyperbolic
pair perpendicular to the marked span (determinant in
unitary type, sign/spinor or Dickson class in orthogonal
type). Such a pair exists by intersecting a singular half
with the perpendicular to that span, choosing an outside
singular vector and adjusting its partner's norm. On that
pair, diagonal $a,\bar a^{-1}$ gives all norm-one
determinants in unitary type; the swap and inverse diagonal
scalings give the indicated orthogonal classes.
For two
marked $L$-images meeting only in $B_0$, adjoin a fresh copy
of $D$ freely over $B_0$ with the prescribed cross pairings
to each. They agree on $B_0$ and on its known internal form,
so define a genuine small extension preserving the form. Any such
extension embeds over the original span: in hyperbolic
coordinates on the graph $(x,Mx)$ the form matrices are
$M-M^t$ for alternating or $M+M^{\sigma t}$ for Hermitian
forms (up to the choice of paired convention), or the
quadratic value is $x^tMx$. A triangular $M$ and, for the
Hermitian diagonal, the field trace supply any such data.
Apply Witt to its copy of the original span. Hence the two
$L$-images have a common neighbor. For a larger intersection
first freely adjoin a third $L$ copy over $B_0$, prescribing
arbitrary allowed cross terms on complements. It meets each
only in $B_0$. Connectivity follows, each edge step is a
move in one of the two marked stabilizers, and the subgroup
reaches every marked $L$-image containing its stabilizer. It
is therefore the full stabilizer of $B_0$.

For a point of actual orbit at most $B$, the classical
frame bound on its true stabilizer supplies a support of
dimension $h\le O(\log_{q_i}B/r_i)$ in each coordinate.
Enumerate supports of that size, testing their actual
pointwise stabilizer generators on the actual positioned point.
The intersection lemma gives the unique smallest valid
support (minimize total dimension; a contrary competitor
could be intersected to improve it). It is equivariant.
For the additive graph $z_x=(x,f(x))$ write $L_x$ for any
one support coordinate. It has $L_0=0$, $L_{-x}=L_x$ and
$L_{x+y}\le L_x+L_y$: the sum of supports fixes both points,
hence their product, so intersect with the small minimum.
Use spare rank for witnesses of size $2h$ as well. In a
product compute these under each independent full
factor, not under marginal actions on guessed positions.

\paragraph{Narrow or align one linear packet.}
Put $h=\max_x\dim_{q_i}L_x$ for the current support coordinate,
and select greedily disjoint rank-$h$ spaces $E_i=L_{e_i}$
whose sum is direct, until $m=6h_*+6$ have been chosen, where
$h_*$ bounds all initial coordinate ranks. If this fails,
their sum $D$ has dimension $<mh$, and every support has
projected dimension $<h$ modulo $D$. Pin an ordered
complement frame containing $D$, with a paired primal/dual
frame in type A or a nondegenerate split extension in a
space with a form. The latter exists in at most $h m$ hyperbolic
pairs by the same graph embedding and Witt and is split;
its complementary part with a form in the split chart remains
split. In type A choose a complementary subspace and its
annihilator partner (dualize this prescription for a dual
narrow coordinate). The actual
frame stabilizer is the full supported group. Projection of an
old support into the remaining summand is valid, since the
pinned part is fixed pointwise, so its new minimum is
contained there. This also holds for the other variance in
type A and for the other factors which commute. Thus the
failed coordinate's maximum strictly decreases and the
others cannot increase. Recompute all minima after each
pin, taking all true image frames and keeping all branches.
The total number of axes pinned is polynomial in $h_*$
and the number of factors, and the large rank guard remains.
Do these narrow refinements before cutting by any packet
comparison. Rank zero has empty support.

In the wide case define the intrinsic packet
$\mathcal R=\{L\in\operatorname{Hom}_{\mathbb F_p}(A,V):
L(x)\in L_x\ \forall x\}$ (use the dual space for a dual
coordinate). It has dimension $h$ over $\mathbb F_{q_i}$
and $\mathcal R(x)=L_x$. To see this, subtraction as well as
addition shows all three pairwise joins of $L_x,L_y,L_{x+y}$
are equal. With $E_1$ as common coefficient space,
$L_{e_1+e_i}$ is the graph of an isomorphism
$J_i:E_1\to E_i$. Comparison in the direct sum of three
anchors shows $L_{e_i+e_j}=\{J_ic+J_jc\}$, with $J_1=1$:
the two pair graphs force both coefficients and the join
property gives surjectivity on the first. If $E_i$ is
disjoint from $L_x$, the same join property gives
$L_{x+e_i}=\{T_i(x)c+J_ic\}$ with $T_i(x)$ onto $L_x$.
Two anchors whose sum is disjoint from $L_x$ give identical
$T_i(x)$ by the three-sum comparison; for two individually
disjoint anchors use a spare one disjoint from their sum
and $L_x$. Indeed at most the dimension of a subspace many
of the direct $E_i$ meet it nontrivially. Thus $T(x)$ is
independent of the good anchor. For $x,y$ take two anchors
whose sum avoids $L_x+L_y$. The support of $x+y+e_i+e_j$
lies in $L_{x+e_i}+L_{y+e_j}$; reading the two anchor
coordinates yields $T(x+y)=T(x)+T(y)$. The maps
$x\mapsto T(x)c$ therefore form a prime-linear packet,
of full dimension $h$ as witnessed at the anchors. Every
member of $\mathcal R$ uses one common $c$ at the anchors
by the pair graphs, then uses that $c$ at every $x$ by a
good anchor. This proves the description. Compute the
packet by the indicated explicit linear constraints.

On the target check the same packet dimension and
evaluation spaces, necessary for an exact match. Try the
common $q_i$-basis changes and compare all natural/dual
packet intertwiners $g_V L=L' g_A$ on the subgroup,
viewed over the prime field. Their direct sum is one
subcubic module (a polynomial times $k^2$ dimensions),
not separate unrestricted per-site equations. Retain each
actual answer and normalize the target. Source and target
supports then coincide at every address, and homogeneous
movers preserve every aligned packet. The independent
choices of bases are just finite global coset branches.

\paragraph{Pin the original anchor graph points.}
For every wide coordinate pin its source anchor points
$z_{e_i}$ themselves, trying the target direction and
testing its uniquely supplied target label by the actual
small orbit. Under the surviving coset and after
normalization, all source displacements and the target
displacement $d(x)$ are additive, vanish on these anchors,
and their value at $x$ is supported on the corresponding
common support(s): the value is the difference of two
positioned points with those supports. For any $x$ choose
an anchor $E_i$ disjoint from $L_x$. The graph description
above gives $L_{x+e_i}\cap L_x=0$. Additivity and the anchor
pin give $d(x+e_i)=d(x)$, so the corresponding minimal
support of this value is zero. Repeat for each primal,
dual or coordinate with a form, choosing anchors independently
only for this proof, not selecting different physical
maps. Zero-rank coordinates are already fixed. All
remaining discrepancies therefore lie in the fixed space
$S_0$ of the full acting product on the linear value
space. Check this on actual generators and the target.
At the zero argument the action on values is indeed
linear (the additive shifts vanish there).

The acting group is now a subgroup of that full product
with its true lifts; on $S_0$ its linear action is
pointwise trivial. Compare each coordinate of the actual
residual in $\operatorname{Hom}(A,S_0)$ in succession,
keeping the true affine shifts in the coordinate; one
coordinate has at most $p^{\dim A}$ states and gives its
whole answer by orbit search. Their number is polynomial
in the explicit input size. This finishes the primitive
head without a scalar/string oracle, and merging the
true branches before resuming the larger head restores
the original comparison and source stabilizer.

\paragraph{Cost and applicability.}
At each head the initial component cut costs
$P_0(\sqrt\eta\, k^2+k\log(k+2))$ with $P_0$ fixed
before the cutoff. Choose inverse accuracy for this and
the one independent subcubic comparison sufficiently
large (fixed polynomial); they are the only quadratic
scale cuts on a local path. The separating tuple search,
its target pins and the actual coset/frame search cost
$P_2 k^{3/2}$ in log. The true stabilizer orbits in the
remaining support stage have the \emph{old} $B$ bound,
not $B^t$. Their support dimensions are polynomial in
the retained width, $b$ and inverse accuracy. All further
frame/anchor enumerations therefore cost $P_3 k$ in log;
one coefficient packet module has dimension $P_3 k^2$.
The constants $P_2,P_3$ are fixed polynomials after the
cut, so increasing the polynomial floor absorbs these and
the linear-log overhead in $k^2/v$. Every explicit table
has an absolute polynomial input cost. Successive heads,
dimension splits and completed coordinate tests add; none
multiplies the cost of a past search. For a large graph
point before using this terminal pin the actual direction
image, solve its full label, then continue under the
returned graph intersection: each continuation loses the
full orbit index. Label and continuation are additive
siblings. In particular, for a multilinear array $F$ in
common slots of the original width, curry the first slot $U$ as the
additive graph $u\mapsto F(u,\cdot)$. For the true affine
array action $F\mapsto h F+C_h$, the graph action adds
$C_h(hu,\cdot)$ on that slice; it is an automorphism by
linearity in the slot and the cocycle law. A genuine
large-image pin leaves one fewer slot after normalization.
Arity zero is its stated actual label comparison (ordinary
when homogeneous, with the specialized corrections or
affine routine otherwise). This argument neither assumes
independent positions for the slots nor enlarges the
physical group. Check actual memberships, cover maps, ranks,
span and orbit coverage and every quotient action at use.
If every branch gives an empty set of isomorphisms, compute
the required stabilizers on their respective sides.

\subsection{Coprime actions in the coefficient and affine row tests}
\label{short:coprime-shared}
Use an actual prime-field matrix domain of width $Pk$, with
the cut and cycle families of Lemma~\ref{cm:PM}. The ordinary
operations on partial cosets always work with full preimages.
The all-small common graph solver used here has $p$-group
directions. Its proof uses the separate subcubic comparison,
not the polynomial-dimension extension below.

\paragraph{Affine quotients of the given cover.}
When a cover maps to $G\le\mathrm{GL}_d(p)$ and its kernel
acts by translations on a coefficient space $M$, the inverse
image of $O_p(G)$ has $p$-group linear image. Find its common
fixed space by the generator equations. It is nonzero when
$M\ne0$. If proper, first compare the quotient, normalize
by a witness in the given group, and compare the invariant fiber. Neither
requires a splitting. If it is all of $M$, this preimage acts
by translations, with a stable linear image $D$. Compare
modulo $D$ and correct a witness and the generators by true
preimages of their translation errors, adjoining the
translation kernel. This is linear algebra on generator
images and constructive group membership. The action on
$M/D$ factors through the $p$-core quotient; the original
action on $M$ need not do so. The quotient's genuine faithful
matrix domain is the sum of the composition factors of the original matrix module: the kernel on that sum is upper unitriangular and
normal, and the normal $p$-group kills each irreducible
section.

To spell out the return, let \(N\) be the inverse image that acts
by translations and let \(t:N\to D\) send a group element to its
translation vector. For a source point \(a\), target point \(b\),
and quotient solution \(g\), choose \(n\in N\) with
\(t(n)=b-g(a)\). The right side belongs to \(D\) by the
quotient test, so such an \(n\) exists. Then \(ng\) sends \(a\)
to \(b\). Apply the same correction with target \(a\) to a
generating set of the source stabilizer modulo \(N\), lifted
to the given group. Adjoin generators of \(\ker t\). These
elements generate the entire stabilizer, since they map onto
the quotient stabilizer and the kernel of the projection
restricted to the point stabilizer is exactly \(\ker t\).
This is the generator construction of
Grochow and Qiao~\cite[Observation~5.2]{GQ17}. This includes the case \(D=M\).
For example, all translations of \(\mathbb F_p\) preserve the
unique coset modulo \(\mathbb F_p\), whereas only the identity
fixes zero. A zero-dimensional original space has the whole
group as stabilizer. Each proper split partitions the dimension.
We compute the full quotient answer before comparing the fiber.

\paragraph{The two radical tests.}
Suppose the preimage of the retained product in the effective
quotient is the product of $T$ with a commuting $p$-group,
and all the tested cycle pairs are small. Cut to that
preimage and use consistent pairs with the natural product,
retaining the kernel of its map; bound the cost of the cut by the actual
index in the original effective group. It is enough to
compare the whole displacement graph on $T$; after it
matches the remaining displacement is fixed by $T$.
Use $D_a(f)=a\cdot f-f$ and the graph product rule of
Section~\ref{cm:twist}. One bounded physical frame per factor
is pinned by trying all its genuine images (log cost $Pk$).
There are two normalized $p$-radicals per factor, each of
log size $Pk$. In linear type, pin $(e,\lambda)$ with
$\lambda(e)=1$, and use $1+v\lambda$ with $\lambda(v)=0$
and $1+e\phi$ with $\phi(e)=0$. In an adapted basis the
two supply the first row and column transvections; their
commutators supply the others. In a factor preserving a form pin a
hyperbolic pair $(e,f)$, and use the radicals $U(e),U(f)$
on its two axes. In $\langle e\rangle\oplus Z\oplus\langle f\rangle$,
$U(e)$ fixes $e$, sends $f$ to $f+x+ce$, and adds the unique
$e$ corrections to vectors of $Z$ restoring perpendicularity.
Here $c$ is free in alternating type, is forced by the
quadratic value in orthogonal type, and satisfies the trace
equation in unitary type. These unipotent maps lie in the
perfect group by determinant, odd-order spinor norm, or
even orthogonal rank parity (the nonidentity difference
has rank two there). They act transitively on singular
lines not perpendicular to their axis by the displayed
formula. Conjugating gives all such radicals for lines
nonorthogonal to either marked axis. For a remaining
singular line $y$ perpendicular to both axes take a singular
$z=e+x+cf$ with $x$ pairing nontrivially with $y$; its required
$c$ always exists. Then $U(z)$ takes $f$ to $y$ and gives
$U(y)$. All line radicals together generate a noncentral
normal subgroup of the quasisimple factor and hence generate
that perfect group.

Here the pair-orbit budget is uniform in the field. In
$\mathrm{SL}$ a nonidentity transvection is conjugate to
every other one by extending the adapted frame and correcting
determinant on a spare axis. If $s$ is the listed cycle, take
$a=1+v\lambda$ with $v$ a moved axis and $\lambda$ off the
cycle support. The commutator $[s,a]=1+(sv-v)\lambda$ is a
nonidentity transvection, a two-letter word in the listed
conjugates and their inverses. In the radical for a group preserving a form the map
$u(x,0)$ for singular $x$ is the same transvection on a
supported split half containing $f,x$, with its genuine
partner action on the other half. Align the split system by
Witt with spare determinant/spinor/parity correction so the
word uses the same physical cycle class. Any $x$ is a sum
of at most three singular vectors: in a spare hyperbolic
plane perpendicular to $x$, add axes with the quadratic or
Hermitian value canceling its value and subtract those two
axes. In alternating type $x$ is already singular. The
projection $u(x,c)\mapsto x$ is additive. In orthogonal
type it has trivial kernel. In unitary and odd alternating
type the central errors are respectively the trace-zero or
arbitrary scalar values of the commutator pairing on two
scaled opposite axes, giving the correction by four
singular factors. In even alternating type use
$u(x,0)u(y,0)u(x+y,0)^{-1}$ on such axes; its central
coordinate is their pairing. Thus fourteen listed letters
suffice, including in the opposite radical. In the effective
commuting quotient each listed coprime-order lift has trivial
commuting $p$-component. The product orbit law bounds the
actual graph point on the projected radical by the true
word, not by an arbitrary representative moving a removed
denominator. An actual lift may also be found by membership;
the word bound only certifies its orbit in the effective
task.

Use the small common graph solver on these normalized
radicals in succession and keep all compatible actual
witnesses and stabilizers. They generate $T$, so the residual
affine action after normalization lies on $N^T$; its linear
action factors through a $p$-group. Take a fixed nonzero
covector of the dual by generator equations, impose its
one-dimensional affine orbit using its full preimage, and
continue after normalization on the covector kernel. This
is polynomial on the explicit module and on the original
matrix domain; affine offsets in the one-dimensional
action are actual additive characters. Merge the frame
and outer branches only after the whole task is solved.

\begin{proposition}[Polynomial-coefficient comparison]\label{cm:poly}
Under the affine-cover hypotheses of Proposition~\ref{cm:subcubic},
allow coefficient dimension $2^P k^a$ for fixed $a$ and
$P$ polynomial in the original parameters. For each
requested reciprocal $v$ the same exact output is obtained
in $2^{k^2/v}$ times an absolute polynomial in the explicit
input at a sufficiently large polynomial floor in those
parameters and $v$.
\end{proposition}
\begin{proof}
Apply the cover-kernel reduction first. The resulting
effective task factors through the genuine $p$-core quotient.
Use the cycle pair tests with full conjugate lists, as in
Section~\ref{cm:twist}; these tests precede any cut. In the
large branch, after pinning the actual conjugate, the label
fits the homogeneous comparison on $(a-1)M$ by coprime
averaging. Its dimension is at most $P'\dim M/k$ by the
disjoint-character estimate. The subgroup inherits the
physical cover bound including any central kernel in that
pin. Solve the label, normalize, and continue the original
task in its whole returned fiber, dropping the pair-orbit
index. In the small branch use the commuting terminal with
trivial effective $p$-group. Below dimension $k^{5/2}$ the
independent subcubic comparison is the small-dimensional
exit. For an exponential multiplier $2^P$, a character of
weight $h$ first gives $h\le P+a\log_2 k$; using the binomial
factor for the $\ge k/P'$ available conjugate cycles then
gives $h\le O(a+P/\log k)$ at a large polynomial floor.
Thus at most $O(a+1+P/\log k)$ dimension descents are needed
when $k\ge (P')^2$. The same-goal large directions spend
$\tau k$ in effective order. A path has at most polynomial
overhead per descended slot or dimension, and $Pk^2/\tau$
total log overhead in continuations. The additive trees of
quotient/fiber reductions between branching steps have
size polynomial in the coefficient dimension; choosing a
place in one such stretch contributes $O(P+\log k)$, not the
dimension itself. One uses fixed polynomial slack in the
individual cut accuracies; direction widths are chosen
before the large threshold. Cuts of the commuting terminal
and subcubic comparison are internal to completed tests,
and the all-small graph solver has its independent
subcubic base. All maps, rank drops, dimensions and invariant
spaces are checked on the actual domain. This proves the
polynomial threshold and the full source/cross assertions.
\end{proof}

\subsection{Local row rank and comparison of the affine phases}
\label{short:retained-affine-rows}
All directions, ranks and frame choices here are over the prime
field, also on a row with a separate extension-field structure.
Use the actual incoming coset on the unchanged physical group.
A local array is allowed if in every prescribed frame it has a
literal faithful encoding, transported by the true map of frames.
The ordinary base compares strings on the original horizontal
addresses $X$, padded off the selected strata. Keep one actual
witness and the whole source group at each step, and take full
physical preimages. On a negative cross compute the source
group by the same-side solve.

In every large graph-point step try \emph{all attained} images
of the actual pinned direction tuple. Compute each full
physical fiber and test the whole label there. After a genuine
witness the unchanged-goal continuation is under the entire
source stabilizer of the positioned graph point, not just
the direction stabilizer. Its index is the measured full graph
point orbit. Merge across target direction images only after
the complete graph test; the label and continuation costs
are additive in each branch.

\paragraph{A common procedure for marked translations.}
Suppose the marked choices have known linear difference spaces
$E_y$, with a genuine affine action over the moving positions
$y$. A position can include a legitimate local frame or tag.
Write the shifts in the chosen source origins, obtained by
applying the physical generators; composition gives their
cocycle. Embed $\bigoplus_y E_y$ by evaluation on all covectors
of the $E_y$. Its linear action is permutation of these actual
covector tags. The cocycle extends to an affine action on that
entire permutation function module by adding its evaluations.
Apply Section~\ref{cm:twist} with initial code zero. Its ordinary
calls, including pullbacks from orbit quotients, are padded
arrays on these same literal covector positions. If these are
associated data of an aligned rank-$r$ quotient bundle, use the
rank-$r$ comparison below for those ordinary calls. No affine
origin is assumed equivariant, and no independently affordable
row shift is accepted without the original common lift.
For a line such as a determinant line use all covectors, including
zero, so evaluation is faithful even when a label is zero.

\subsection{Aligned quotients, linear or affine}
\label{short:retained-affine-bundle}
\label{short:linear-bundles}
Let $Q_x$ be affine with direction a rank-$j$ quotient of one
common $Y$, with intertwining quotient maps. A linear quotient
is an instance with its linear maps. Compare rank tags,
pad separated strata and use the ordinary base at rank zero.
In rank $j>0$ put the serialization at every ordered affine
frame of $Q_x$, and one common fresh blank on nonframes.
Intern equal strings together before selecting bit columns.
For a bit on the ordered $(j+1)$-tuples use its displacement
graph under the additions of $U=Y^{j+1}$, normalized by the
physical group. This auxiliary group is transitive on each
tuple fiber and grants no additional physical maps. Use
Section~\ref{cm:graphs} on all-small positioned graph points.
\label{short:phase-shortcut}
After all derivatives of a bit match, its remaining difference
is constant on each tuple fiber, hence zero: the actual affine
map preserves nonframes and a repeated tuple has the common
blank bit. Successive bits recover the whole object.

For a large derivative pin the actual direction tuple and
normalize the target. At a site with all projections zero its
derivative is literally zero. At every other site let $e_x$
be the first nonzero projected direction. The physical pin
transports it without scaling. Put $\bar Q_x=Q_x/\mathbb F_p e_x$
of rank $j-1$. The local affine maps fixing $e_x$ and inducing
the identity on $\bar Q_x$ are exactly
\[
 z\longmapsto z+\lambda(\bar z)e_x,
 \qquad \lambda\in N_x=\operatorname{Aff}(\bar Q_x,\mathbb F_p).
\]
Indeed subtract the identity in one affine splitting; the
$e_x$-coordinate has no displacement change along $e_x$.
These maps add, and conjugation is substitution by the actual
quotient map. Their entire orbit of the derivative word is one
template: in a proposed lower frame lift the frame, append the
axis, and sort its local translations. The sorted word is
independent of the lift. Compare templates at rank $j-1$ and
normalize by a true witness. Compute the local period
$P_x\le N_x$ by trying the $p^j$ maps; template comparison
transports this period. A constant derivative on an active
site simply has whole period.

The marked differences are $E_x=N_x/P_x$. Their true shifts
are read from the transported derivative words after the true
template alignment; the local enumeration is only for encoding.
Use the common phase comparison. Its covectors are the literal
$P_x^\perp\subset N_x^*$. Evaluation at points of $\bar Q_x$
identifies the latter with its actual homogenized vector space.
Its height is $\lambda(1)$; height zero is the direction space
and each nonzero height a scaled copy of the affine points.
All are read in a lower affine frame, so ordinary calls
have rank $j-1$, even when $j=1$. The entire returned derivative-label coset gives
the original graph continuation with its full order drop.
This proves the rank induction for both fixed-zero and moving
origins; it never assumes that a zero can be chosen naturally.

\subsection{Unaligned direction spaces and short affine cosets}
\label{short:pinned-slope}
There is a shared slope encoding. Let $W$ be one common
prime space, $L_y\le W$ genuine aligned subspaces, and
$Q_y=W/L_y$ their rank-$s$ quotients. Write $\pi_y$ for the
projection. To compare a functional $b_y$ on $L_y$, extend it
in any way to $a_y$ on $W$ and use the tensor
\[
 B_y(v_0,\ldots,v_s)=\sum_i(-1)^i a_y(v_i)
     \bigwedge_{j\ne i}\pi_y(v_j)\in\det Q_y .
\]
An extension difference factors its alternating $(s+1)$-form
through an $s$-space, so contributes zero. Taking $v_0$ in
$L_y$ and the other projections a basis recovers $b_y$.
Transport and any added functional have exactly this same
encoding, by linearity in $a_y$. Embed determinant values
by evaluation on their actual dual lines before currying.
Writing $D_h$ for the tensor of the true shift gives
$D_{gh}=D_g+gD_h$. On an additive slot $U$ the graph map is
$(u,z)\mapsto(hu,hz+D_h(hu,\cdot))$, an automorphism by
slot linearity and the cocycle law. Use Section~\ref{cm:graphs}.
At arity zero all slots have
been aligned by actual lifts. The formula supplies the actual
affine displacement of a determinant-line label. Apply the
common phase comparison, with ordinary calls on the true
determinant covectors of the aligned quotient (or the stated
local tags containing it). The original physical action
supplies every shift, even on the final fiber after earlier
pins. Neither a separate arbitrary shear group nor a larger
horizontal chart is used.

For unaligned $K_x\le Y$ of rank defect at most $h$, compare
rank tags and then the bit $1_{K_x}$ with its common $Y$
additions, as above. The zero direction address gives the
known value $1$ after all derivatives match. At a large label
pin $u$ physically and normalize by the real direction
witness. Compare the two actual masks $u\notin K_x$ as
ordinary horizontal labels in that full direction fiber.
Normalize their full answer before projecting the active
subspaces. Inactive sites contribute the literal zero
derivative only; they impose no alignment of $K_x$ at this
label. Match
$\bar K_x=(K_x+\langle u\rangle)/\langle u\rangle$ inside
$W=Y/\langle u\rangle$ recursively, with defect at most $h-1$.
If $p=2$ the derivative is exactly $1_{K_x+\langle u\rangle}$.
Normalize this complete derivative label by one true witness
and continue the original incidence graph on $1_{K_x}$ with
the full graph-point loss, not the graph of the projected
subspaces. Otherwise the signs on its two disjoint cosets recover
$K_x$. In one splitting with the pinned $u$, the remaining
slope $b_x$ on $\bar K_x$ gains precisely the physical shear
$W\to\mathbb F_p u$. Use the shared tensor with $L_x=\bar K_x$;
its arity-zero calls have aligned rank at most $h-1$. This
proves the unaligned induction, including rank zero.

For an actual short physical affine coset $a_y+P_y$ of
direction $P_y\le Y$, use $W=Y^*$ and $L_y=P_y^\perp$.
Its slope is $b_y(\lambda)=\lambda(a_y)$, independent of the
representative, and determines the whole coset. In the common
physical splitting the true map is
$(x,v)\mapsto(\phi_hx,A_hv+t_h(x))$; the slope change is
evaluation against that same $t_h(x)$ for every local tag
over $x$. Compare the directions first using their
annihilators at the original addresses (in the payload case
$P_{x,b}=P_x$ is independent of $b$). The quotient in the tensor is $P_y^*$.
This compares both the initial short flats and the following
minimizing origin cosets, not their contents.

\subsection{Data retained on short supports}
\label{short:min-origins}
Keep the literal empty-error tag separate. Let the matched
support be $a_x+R_x$ with short direction $R_x$. In each
ordered prime basis $b$ of $R_x$ and origin $a$ on that flat,
read the faithful payload word $W_{x,b,a}$. For a subset use
membership; for a space with a form use coordinates inside and the
one-vector extension type outside (pairings with the
support and its required norm), blanking impossible types.
From the prime basis choose the first independent field
basis in order and retain the field and form data. The
original $q$-linear isometry chart and corrected Witt
extension on spare pairs, including the correct orientation,
give exact equality of row values on each type. Translating
the origin by $d\in R_x$ rereads the word after translation
by $d$: subtract its pairings and expand its norm by
polarization, with the actual Hermitian trace terms when
needed. For a subset the translated points are just those
of the same flat. Thus two readings differ by the actual
period of the payload in $R_x$ precisely when their words
are equal. Compute this prime period $P_x$, independent
of frame and origin.

Compare the minimum words over origins for all frames $b$,
and the periods, as ordinary data of the aligned linear
quotient $Y^*/R_x^\perp=R_x^*$. The minimizing origins for
each $b$ form one physical affine coset $C_{x,b}$ of $P_x$.
Compare these by the preceding slope tensor. Its ordinary
positions $(x,b,\mu)$, with $\mu\in(\det P_x^*)^*$, are
literal data of that same $R_x^*$; the common shear is
still the one from the original $x$, not a new function of
$(x,b)$. A match sends any minimizing origin to one on the
target and the equal faithful words decode the entire
payload. Conversely every true map matches those data.
This handles rank zero, a full period, and supports with or without a form.

\paragraph{Cost on the original representation.}
Widths stay on the original domain. Direction log
sizes gain at most $(j+1)\dim Y\log p$ and the local frame,
origin, period and covector registers gain
$O((j+1)^2\log p)$ bits. True raw payload/type slots keep
their own previous cost bounds. The coefficient labels are explicit;
intern them after the initial scans. Each genuine graph
label descent reduces slot count or rank, with a separate
same-goal continuation charged to its orbit loss.
With large threshold $2^{\tau k}$ and actual order at most
$2^{Pk^2}$, at most $Pk/\tau$ such continuations occur on an
expanded path. Trying direction images at polynomial retained
times $k$ log cost per continuation thus has a total
inverse-$\tau$ quadratic charge; choose $\tau$ after those
widths and internal precisions. The largest nested ordinary path has $O((h+1)^2)$ graph/slot
or rank/phase layers when the maximum short rank is $h$.
Choose the already proved graph and affine accuracies by a
fixed polynomial tightening after these widths and ranks;
one choice for their maximum widths and $O((h+1)^2)$
nesting levels suffices. The inner effective code size does
not become a width of any ordinary query or the next rank.
Completed cosets, strata and derivative-label versus
continuation costs add; the maximum ordinary query at each
strict rank descent is not multiplied across sites.
The local polynomial and flag costs fit the same retained
$2^{k^2/v}$ allowance at a sufficiently large polynomial
floor in the true parameters. Only the original procedure
removes a horizontal direction before a scalar call; the
present downward calls keep its one common smaller $X$.
This shared proof uses the general affine solver also on
fixed-zero inputs, and makes no better local or global
exponent claim.

\subsection{A common representation for the remaining phase}
\label{cm:twist}
Let the matrix group $G$ over $\mathbb F_p$ act on a set of
positions $\Omega$ whose size has logarithm at most $Pk$.
We distinguish the vector space on which the given matrices act
from the space of functions on these positions. Write
$M=\mathbb F_p^\Omega$, and form the quotient $N=M/C$ by an
explicit invariant linear code $C$. The affine action
$h\cdot f=h f+\alpha_h$ on the quotient has the indicated
permutation action as its linear part. In the scalar comparison
$C=0$ initially and $\dim C=O(Pk^2)$ after the transfers. Below
we also treat the more general coefficient bound $2^{P}k^{a}$
for fixed $a$. Keep a normal $p$-subgroup $K$ as denominator.
It acts trivially on $\Omega$ and its affine action on $N$ is
trivial. Initially $K=1$. Take full preimages in every comparison
and pull each query on an orbit quotient of $\Omega$ back to
$\Omega$. In a homogeneous comparison with $\dim C\le k^{3/2}$,
enumerate the additive offsets in $C$ and merge the answers to the
ordinary comparisons. The nonhomogeneous comparison avoids this
enumeration of arbitrary shifts.

Write $D_a(f)=a\cdot f-f$. It satisfies
$D_{ab}(f)=D_a(f)+aD_b(f)$ and
$D_{hah^{-1}}(h\cdot f)=hD_a(f)$. Thus equality of an entire
graph on a normalized subgroup $U$ is the condition
$h\cdot f-f'\in N^U$. Use $P_0=O_p(G)$ and the retained
perfect product $T$ in $G/P_0$. Take one prime-to-$p$ cycle per
factor, lift it with its order by powering, and list all true
conjugates and inverses $\mathcal L$. The same-order lifts of
a cycle are conjugate over its cyclic subgroup by Sylow.
The disjoint-cycle bound gives moved fraction $P/k$ on code
modules of the indicated dimension and log list size $Pk$ on
the physical domain. Indeed on each composition factor the
$p$-core is trivial; the total character support bound on the
conjugate disjoint family gives this fraction by averaging.
Since the elements have coprime order, their ranks add across
the flag. On the physical space each cycle has rank at most
$P$ away from the identity; two rectangular rank factors
specify its difference, giving the bound on the conjugate list.

Before making any outer cut, test the actual pair orbits of
$(a,D_a(f))$ for every $a\in\mathcal L$ up to $2^{\tau k}$,
with $\tau$ a polynomial chosen after the original widths. In a
large orbit try the actual conjugate of $a$, using the full
fiber of that pin; pull back the target. In $G_a$ the remaining
label comparison is homogeneous on $(a-1)N$. Both values lie
there: the norm of $\langle a\rangle$ kills them by telescoping,
and that norm is a scalar times the fixed-space projector.
The code is $(a-1)C$, since coprime averaging gives
$C\cap(a-1)M=(a-1)C$. Take any representative in $(a-1)M$
and keep the full centralizer preimage. Its rank bound
shrinks the code by $P/k$. In the scalar route this already
fits homogeneous enumeration, even after all code transfers.
For the more general coefficient bound recurse on this smaller
homogeneous comparison. Return to the unchanged main goal
after solving the label and pulling back its witness. Any
such continuation loses the full tested pair orbit index.

\subsection{The small-orbit terminal and relative flag}
When all these tests are small, let $E=\langle\mathcal L\rangle$
and $Q=[P_0,E]$. These are true normal subgroups. The quotient
$E/(E\cap P_0)=T$ is perfect; its abelianization before forming
this quotient is a quotient of a $p$-group generated by images
of coprime-order elements, so $E$ is perfect. If $Q\le K$, the
image of $E$ in $G/K$ centralizes $P_0/K$ and maps onto $T$
with central $p$-kernel. That kernel is trivial: the perfect
universal covers of the simple factors have $p'$-center. In
passing to the simple product, the full inverse image in a
perfect group of a central subgroup of a central quotient is
central (its commutators in the smaller central kernel give
homomorphisms to an abelian group). Thus the preimage of $T$
is a direct product with the effective commuting $p$-group.
Use the commuting case of Section~\ref{short:coprime-shared}.
After one cut and natural paired pins the two
small actual line radicals per factor generate the high
part, then the remaining affine comparison is under a
$p$-group on the fixed space. This includes $T=1$.

Otherwise compare the entire graph on $Q$. Enumerate the outer
cosets of the preimage of $T$ within this comparison. Take a
composition flag of the vector space on which the given matrices
act. Each $T$-active section has dimension $\ge k/P$ by the
minimum index bound for a nontrivial vector orbit. On any run of
consecutive inactive sections the listed lifts act trivially.
Indeed, their restrictions are unitriangular and have order
coprime to the characteristic. The preimage of $T$ therefore acts
on that run through a $p$-group.

Refine each such run by successively taking fixed vectors. Group
consecutive steps into invariant subquotients of dimension at
most $\delta k$ and intersect the kernels of the actions on
these subquotients. In the following estimate, the carrier of
the group is the original vector space of its matrix representation.
The logarithm of the index is
$O(\delta k\dim(G\text{ carrier})\log p)$.
Indeed, the logarithm of the order of each linear image is at
most the square of the corresponding dimension times the logarithm
of the field size. Sum these squares by bounding one factor by
the largest dimension and summing the other over the original
flag. The resulting group $G_1$ retains every listed lift and
$Q$, and $F=G_1\cap P_0$ is strictly block unitriangular on a
flag of length $e\le P$. Align the restrictions using lifts in
the given group.

We next bound the lengths of the words used to generate each
successive quotient. A bound linear in the grade will suffice.
We have $[F,E]=Q=[Q,E]$. Indeed modulo
$[Q,E]$, for each $z\in P_0$ the map $a\mapsto zaz^{-1}a^{-1}$
on $E$ takes values in a subgroup central in $E$, hence is a
homomorphism and vanishes by perfection. Put $V_1^g=Q$,
$V_{i+1}^g=[F,V_i^g]$, $V_i=V_i^g/V_{i+1}^g$, and let
$F_i=\gamma_i(F)$. Induction with the three-subgroup identity
gives $[F_a,V_b^g]\le V_{a+b}^g$: the next step uses the bounds
on $[F,[F_a,V_b^g]]$ and $[F_a,[F,V_b^g]]$. Also
$V_a^g\le F_a$. Hence these grades have the usual bilinear
brackets and Jacobi identity by collecting commutators modulo
the next grade (equivalently take the lower central grades
in $F\ltimes Q$ with a second copy of $Q$). In the graded
module $V/[V,V]$ the action of a degree-one $F$ bracket
commutes with $E$: conjugation changes its argument by the
image of $V_1$ and the resulting bracket with $V$ is zero.
These brackets generate all grades from grade one, which is
spanned by $E$-differences since $Q=[Q,E]$. Thus
\[
   V_i=(E-1)V_i+\sum_{a+b=i}[V_a,V_b] .
\]
The first summand is additively generated by differences with
one letter $t\in\mathcal L$, each lifting to the word
$tzt^{-1}z^{-1}$ of length two in the conjugate list. In a
bracket take a short generator from the lower grade and an
arbitrary representative for the other argument. A commutator
with a word of length $L$ is a product of $2L$ listed letters.
Thus induction gives generators of $V_i$ of length at most
$2i$. Enumerate and verify a spanning sublist by membership.
Refine each abelian grade by its characteristic power
subgroups $p^j V_i$. Each new elementary quotient is a true
$T$-module, since $F$ fixes the grade pointwise, and is generated
by powers $w^{p^j}$ of the preceding short representatives.
There are at most $1+\lceil\log_p e\rceil$ powers to consider:
$(1+A)^{p^j}=1+A^{p^j}$ and $A^e=0$. In the graph norm a power
does not increase a pair orbit, being equivariant for every
group automorphism of the semidirect product. Thus the pair
orbit log size of these elementary grade representatives is
at most $2e\tau k$. Neither the arbitrary elements in their
commutators nor every element of a grade is claimed to be a
short word.

\subsection{Comparison on an elementary abelian factor}
Work bottom-up. Within the current grade write $B$ for the
preimage of the already matched invariant subspace (including
the next denominator). The comparison group $H$
normalizes it. Normalize by a true witness so graph equality
on $B$ holds. If $y-f\in W=N^B$, then
\[
  \zeta_{aB}(y)=D_a(y)-D_a(f)=(a-1)(y-f)\in W
\]
is independent of the representative $a$ in the new elementary
quotient. The first equality defines the difference from the
base point. For the second, subtract the two affine displacement
laws, so the offsets cancel. The difference of the arguments
is fixed by $B$, and $a$ normalizes $B$. This proves both
membership in $W$ and independence of the representative. As functions of the class these maps satisfy the cocycle
identity. They also satisfy
$\zeta_{haB}(h\cdot y)=h\zeta_{aB}(y)+\zeta_{haB}(h\cdot f)$,
where $haB$ here denotes the conjugated class. Consequently
equality on an invariant generator span is exact.

For an actual equivariant multilinear map $q$ of arity $d$ to
this quotient, of retained width in each slot, curry its first
slot $U$. For remaining tuples $v$ use the graph of the cocycle
$R_u(y)_v=\zeta_{q(u,v)}(y)$ on the explicit value space $W^V$,
with action $\rho(u)z(v)=q(u,v)z(v)$. The cocycle identity gives
$R_{u+u'}=R_u+\rho(u)R_{u'}$. The action
$(u,z)\mapsto(hu,hz+R_{hu}(h\cdot f))$ is by genuine
automorphisms, by the same covariance; it sends the source
zero graph to the actual displacement graph. On a large
direction pin the true image and decrease arity for the label.
On an all-small graph call the $p$-direction test directly.
At arity zero the class \(aB\) must be fixed by the current
homogeneous group, although its chosen lift \(a\) can still move.
Indeed a constant equivariant chart defines a fixed class by its
value at the fixed zero; in currying, pinning the last direction
has the same consequence. For the separate fixed-quotient case this
is the quotient by \([T,A]\) after the actual outer normalization:
the remaining action factors through \(T\) on the elementary grade.
Use the earlier graph-on-\(B\) answer and one full normalizing
witness before using this fixed class. Thus \(H\) normalizes
\(\langle B,a\rangle\), and for any \(h\in H\) the tested equality
\[
      hD_a(f)= D_{hah^{-1}}(f')
\]
is equivalent to \(h\cdot f-f'\in N^{\langle B,a\rangle}\), since
it already lies in \(N^B\). The stated fixed subspace is invariant
under the linear action of \(H\); on the common affine fiber this is
therefore one whole equality coset, not a union of unrelated tests
on moving classes. Enumerate the true small orbit of \((a,D_a(f))\),
accept each attained pair whose value equals \(D_{a'}(f')\) at its
own conjugate \(a'\), and take its full stabilizer preimage. If there
is a success, generate the full answer using all transported pair
stabilizers and differences to one accepted witness. Do not impose
\(a'=a\). If no isomorphism exists, finish each comparison on its own side in
its own normalized set of allowed maps. A moving class in the elementary quotient
is not a valid use of this arity-zero merge.

For clarity, here is the supply of these maps. In an elementary
grade $A$ of dimension at most $Pk^2$, first match the spans
of the translates of the images $(s-1)(t-1)A$ for standard
disjoint cycle-pairs (in the same or distinct factors). Use
bases of these images. Their ordered supports with partners
have a perfect complementary stabilizer. A third disjoint
cycle acts trivially on the image by weight at most two;
conjugates in each perfect complement normally generate it.
Modulo these spans, do the same with $(t-1)A$ for one cycle
per factor; a second disjoint cycle now acts trivially modulo
the earlier spans. Together these give $[T,A]$ by normal
generation. Its fixed quotient is spanned by the short
grade-generators projected to it, already covered at arity
zero. Lifts of the selected images use commutators with the
actual cycles; the initial arbitrarily long input to the
commutator cancels by storing the two listed conjugate letters.

For each selected vector the support frame assigns its actual
translate consistently on the whole prescribed Gram table, by
the complementary stabilizer just proved.
The third-difference test is on the grade and its actual natural
product cover. Enlarge bounded moving blocks, with their real partners,
to disjoint split supports. In each choose a supported noncentral
cycle, which normally generates the supported perfect factor.
Conjugation inside three such supports gives a simultaneous conjugate
of three distinct cycles from the standard family, not separately
chosen lifts through a discarded denominator. The three differences
of these cycles annihilate the grade by the disjoint-weight bound.
Expanding \(gh-1=(g-1)+g(h-1)\), and using the commutation of the
three actual supported factors, gives the same law for their elements.
This is a vanishing argument, not a search for words in those factors.
Use the original spare axes and the actual even orthogonal orientation
in an even-characteristic symplectic chart.

For that even-characteristic case take one common cut before the
chart comparisons in each affected factor. Take all attained cosets of the
stabilizer of a genuine split refinement and of its Dickson kernel in
the current physical set of allowed maps, pulling back the whole target each time.
The orbit of refinements and the at most two Dickson cosets have log
size \(O(1+n\log q)\) on a natural \(n\)-space. Use all oriented
parts of the old frame table, separated by the actual quadratic
values. Corrected Witt makes each such table the appropriate genuine
frame orbit; keeping only one table with a selected quadratic value
would not prove generation of the old moving span. Keep the entire
physical preimage through the completed graph comparison.
By Lemma~\ref{cm:gram} the map therefore has an ambient quadratic
extension coordinatewise. Do not assume the extension is equivariant. Pin the image of a common
bounded split summand containing sufficiently many spare pairs,
using true lifts; this costs $Pk$ in log. For fixed
projections $\alpha_i$ to that summand and unrestricted
complement variables $z_i$, use fresh mutually paired pivots
and the chart
\[
    r_i(z)=\alpha_i+e_i+z_i+\sum_j b_{ij}(z) f_j.
\]
Choose the triangular corrections $b_{ij}$ from the missing
Gram entries. The polar pairings with $e_i$ correct the
off-diagonal entries once and the quadratic diagonal
prescribed value, or the Hermitian trace with a prime-linear
section, corrects each diagonal. In the primal/dual case use
disjoint opposite-variance pivots with zero cross pairings
and add the primal pivot partners to the dual slots. These
corrections are invariant under the remaining group, of
degree at most two, and zero on already correct Gram data.
The pivots certify independence. Take all projections and
choices of spare pivots; a bounded number of pairs per slot
suffices by nondegenerate completion. For any desired frame
$\alpha+z$ choose three mutually perpendicular singular pivot
packs independent together and orthogonal to its fixed
projections. At this frame each nonempty sum of these packs
is admissible without correction (extend to paired partners).
The third difference of the quadratic extension in the
three selectors vanishes, recovering the unmodified value
from the seven genuine corrected charts. Thus their values
span the needed translates. All frames, partners and true
translates are certified, and the entire frame orbit is used.

The composite quadruple-degree chart is equivariant and each
of its values has a true lift by the frame orbit. Extract the
top-degree multilinear difference at zero modulo the already
matched span, of arity at most four. Its actual lifts are
products of the at most $2^4$ signed chart values. Repeated
basis directions recover the reduced top coefficients with
factorials of exponents $<p$, so after this span is matched
the degree falls. At degree zero compare the actual class
as above. The maps can be verified on explicit tables over
slots of the original width (including equivariance and lift tests),
and the whole final span must be the grade. Merge chart pins
after the entire moving span and merge the flag/outer cuts
after the complete graph on $Q$. No such cut is repeated
around the subsequent residual target.

\subsection{Restoring the residual group and bounding the running time}
After graph normalization the generator displacements
and the target displacement lie in $Z=N^Q$. The subspace
$Z_0=(M^Q+C)/C$ is invariant and its codimension in $Z$ is
at most $(\log_2|Q|)\dim C$: on preimages of $Z$ the maps
$(a-1)$ for generators of $Q$ take values in $C$ and their
common kernel is $M^Q$. Solve the affine condition modulo
$Z_0$ by the finite-coefficient comparison. This intermediate
step matters in positive characteristic. A fixed coset need not
contain a fixed representative.
In the returned group $H'$
the action on the remaining displacement is the affine
action on $M^Q/(M^Q\cap C)$ normalized at the original $f$.
On coordinates (the actual $Q$-orbits), $K'=H'\cap KQ$ acts
trivially and on the displacement it translates by a stable
subspace $\Delta$. Enlarge the new code by the full preimage
of $\Delta$. Compare with denominator $K'$, then correct any
lifted witness and each generator by a preimage of its
translation in $K'$, adjoining the translation kernel.
This is an exact comparison, even if no linear section of
the quotient exists. Its effective order drops, and
\[
   \dim\Delta\le \log_p |K'/(K\cap H')|
       \le\log_p|G/K|-\log_p|H'/K'|.
\]
The first inequality holds because the translating group maps
onto the displacement space and its intersection with the old
denominator acts trivially. For the second, the product of the
two relevant indices is the order of the image of $H'$ in
$G/K$, which is bounded by the order of $G/K$.
Thus transfers add only $Pk^2$ dimensions along a path and
occur at most $Pk^2$ times; their completed calls add, not
multiply. In the scalar call a large child has code dimension
$O(P^2k)<k^{3/2}$ at the polynomial floor. For an initial
dimension $2^P k^a$, the same character count on $\ge k/P$
disjoint cycles first bounds the support weight by
$O(P+a\log k)$ and then by $O(a+P/\log k)$ using the binomial
lower bound. The moved fraction remains $P'/k$ for a fixed
polynomial $P'$. The code recurrence after each shrink is
$z'\le(P'/k)(z+Pk^2)$, reaching the homogeneous bound after
$O(a+1+P/\log k)$ shrinks. These are true child descents,
not an allowance for repeated enlargement of the physical
matrix domain. The fixed coefficient comparison has the
same dimension multiplier convention.

The outer cut has log cost $P_0'(\sqrt\eta\,k^2+
k\log(k+2))$ with $P_0'$ fixed before $\eta$; the flag cut
is $O(P\delta k^2)$, and the paired and chart pins and all
short-class orbits cost a polynomial times $k$. The
commuting case of Section~\ref{short:coprime-shared} uses the uniform 14-letter bound.
In all positive-arity graph tests use actual small orbit
bounds, choosing thresholds only after the widths. On a
path large continuations lose $\tau k$ in actual order, so
their total direction branching is at most $P k^2/\tau$;
the number of arity and rank descents per wrapper is
polynomial. Their overhead, and the inverses of all
accuracies needed in the separate completed graph and
coefficient calls, are polynomial in the prescribed original parameters. Choose $\eta,\delta$ by those accuracies and
$\tau$ after that width schedule, and take $k$ sufficiently
large polynomially. The graph tests and finite coefficient
calls each use their already proved polynomial threshold.
The total cost is $2^{k^2/v}$ times the largest ordinary
query cost and an absolute polynomial in the explicit
input, for reciprocal $v$ after tightening the internal
precision by a fixed polynomial. Sequential complete tests,
small-orbit preprocessing and coefficient basis work are
additive. Recompress the answers before continuing. The
group operations above also verify normality, the effective product and
intersection identities, exact kernel actions, terminal flag
zero, and every generation or orbit-coverage assertion on
the groups. Empty cross and source automorphisms are
handled by the ordinary same-side convention.

\section{Scalar tables and auxiliary alphabets}
\label{app:H}\label{cm:scalar}

A scalar table can be arbitrary. Replacing it by a polynomial
of uncontrolled degree would give no useful bound on the cost of
coefficient comparison. We instead work with binary rows. Each row
has an equivariant approximation by a majority on a partition,
together with the exact set of errors. When the error set is large
enough it gives a refinement of the underlying vector space. When
it is small we keep the errors as individual points. In both cases
the final comparison is exact.

The proof of Lemma~\ref{cm:tables} first describes the recursion
and its cost, then supplies the individual row comparisons and
the construction of the partition. The final subsection treats a
different issue, namely the cost of comparing a large alphabet
when we already have a small faithful action of the group.

\begin{lemma}\label{cm:tables}
On the genuine prime-field affine block of the \GroupClass{}
algorithm, compare the explicitly given finite-color tables
under the supplied affine set of allowed maps. If the original dimension is
$K$ and the field-bit length, retained width coefficients and
requested reciprocal $v$ are at most $u$, then for $K$
sufficiently large polynomially in $u$ the cost is
$2^{K^2/v}$ times an absolute polynomial in the explicit
input (with internal precisions tightened). At a retained log
scale $k$ with $K\le ak$ request reciprocal at least $a^2v$;
if $K$ is too small relative to $k$ all affine moves can be
enumerated within the retained allowance. The answer contains an actual
witness when one exists and the entire source stabilizer,
including every original invisible kernel.
\end{lemma}
Use common binary columns successively with the whole returned
set of allowed maps. Work on the current affine chart of dimension $n'$ with
an invariant direction flag, initially any full invariant
refinement of the supplied chart. Flags and their targets are
transported by the coset representative, not chosen
independently. The original $K$ stays the threshold scale.
In any exact empty cross get the source group by a same-side
run. Each successive test uses the full coset returned by the
preceding test.

\subsection{Reduction on small blocks and refinement by error sets}
If $n'<\delta K$, literal enumeration of the current affine
image fits the allowance; lift its whole answer. Otherwise
take the next bottom block of rank $b$ above a possible
pending frozen line $F$ (dimension at most one). Let $Y$
be its inverse image above $F$, so $b\le\dim Y\le b+1$.
Any genuine invariant proper refinement of the diagonal
block is free: transport its chosen flag to the target by
the actual coset representative. It lowers the sum of
squares of unfrozen block dimensions. A frozen-only last
line is tested directly.

For $b<\delta K$ or a frozen block, enumerate the actual
diagonal action if not already fixed, and the shear into
$F$. The former costs at most $b^2+O(b)$ and the latter
$b$ in base-$p$ log. The resulting direction group fixes
$Y$ pointwise. In dimension one set it pending and proceed.
Otherwise, in each actual affine $Y$-row count the value
one on the fibers of each covector $\lambda$ on $Y$.
For nonzero $\lambda$ compare these counts on the actual
quotient chart with coordinates the row address and
$\lambda(y)$, of dimension $n'-\dim Y+1$; for $0$ use just
the address. This action is affine on that chart because
$\lambda$ is fixed on directions. Counts are imposed
successively in binary, through their full actual
preimages. They determine the whole original table by
finite Fourier inversion on every row. The child inherits
the flag and its possible single frozen coordinate. A real
drop is at least $b/2$ without $F$, and at least $b$ with
$F$. The number of covectors and count bits contributes
only linear-log overhead per dimension consumed, not an
additional quadratic trial tree.

On a large bottom block prepare the actual literal binary
rows by Lemma~\ref{short:scalar-preparation}. Let $E_x$ be
its error mask; its identity is
equivariant on the row. If $|E_x|/p^{\dim Y}\ge p^{-R}$,
its bipartite grid supplies a real intersection of
translates of $E_x$ with size $M$ between
$p^{\dim Y-Rt^2}/2$ and $2^{1-t^2}p^{\dim Y}$. Name
one row and all its chosen ordered directions, and try
every target row/direction image in the current set of allowed maps.
In every branch construct the same intersection on the
target. Apply Lemma~\ref{short:scalar-sparse} with size $M$; this
tests a necessary restriction on the original table, not
an independently found structure on the target. If the
error density is smaller but $|E_x|>p^R$, use the error
mask itself for the sparse refinement. Use a row on either
side, or reject a measured mismatch of necessary tags.
The sparse threshold and grid cost are chosen so that
both required log ranks exceed the polynomial floor.

The resulting true pointwise direction or prescribed
quotient map of rank $d$ gives a flag refinement on the
diagonal block (use a kernel for a quotient map). A
setwise split preserves its subspace. Passing over the
pending line loses at most one effective rank, by adding
$F$ or intersecting its kernel before factoring it out;
if the named quotient does not kill $F$, discard its
one-dimensional image. Thus including one row image and
all grid choices, the logarithmic cost is an arbitrarily small
inverse-polynomial multiple of the fall of square
potential: it is at least a constant times $(\dim Y)d$
for pointwise rank $d$ (a controlled block no longer
counts as unfrozen), or $d(\dim Y-d)$ for a setwise split.
All required ranks have enough slack for the pending loss.
Impose the map or subspace transporter and restart
the original task in each normalized branch, retaining
the original table. These real rank refinements are the
only use of the large grid; one never stores a polynomial
with arity equal to the size of the canonical ray catalogue.

\subsection{A large orbit of a row reduces the group order}
If no sparse refinement is used, all the original rows
have $|E_x|\le p^R$ in their literal preparation. Test
the orbits of the \emph{original} positioned binary words
$(x,w_x)$ up to $B=p^{\tau K}$. Do not test only a truncated
error mask or a derived label. On a large orbit try its
original target row and compare this single row in
its genuine affine fiber by Section~\ref{short:prepared-row}.
Its template objects are available from the preparation,
and its single-row inverse accuracies are independently
priced. Pull back by a witness in the given group and continue on all
rows with the entire returned stabilizer. A successful
continuation loses $\log_p B$ in actual order because the
full row, not merely one flag piece, was stabilized.
There are at most $p^K$ target row choices. Solving the
label and continuing are additive siblings. Recompute the
invariant diagonal flag as needed in the smaller group.
If all positioned source orbits are small, every candidate
true target lies in their orbit union. Enumerate that union
and reject if any original positioned target is absent. This
uses only raw words, of which at most $p^K B$ are visited.

\subsection{A large natural direction in the bottom block}
Let $L$ be the irreducible actual image on the current
diagonal block; refine it freely if it is reducible.
Its normal $p$-core is trivial by simplicity. Use the
cutoff $\eta K^2$ of Lemma~\ref{cm:PM}. If the retained
product $T$ is trivial, enumerate $L$ at base-two log
cost
\[
 O\bigl(b\log(K+2)+b\log p+\sqrt\eta\,Kb\log p\bigr).
\]
This is the minimum-index sum bound, not a new fixed
quadratic cut per block. Freeze that diagonal and use the
same small-block Fourier step. Each such visit removes at
least $b/2$ directions.

Suppose $T$ is nontrivial. Restriction of the irreducible
$L$-module to this normal group is semisimple: its socle
is a nonzero $L$-invariant subspace. There are no trivial
summands since the fixed space would be $L$-invariant
and the action of $T$ is genuine. Over the algebraic
closure it remains semisimple (the finite-field semisimple
algebra image splits into matrix factors after scalar
extension). Use the actual universal classical covers.
By Steinberg restriction and tensor product
\cite[Theorems~2.2--2.3]{short:Luebeck},
\cite[Section~13, Theorem~43]{Steinberg} and
\cite[Theorem~5.1 and Table~2]{short:Luebeck},
in sufficiently large classical rank $l$ the only
nontrivial restricted dimensions below an absolute
constant times $l^2$ are the natural and, in type A, dual
dimensions. This includes the twisted classical models;
odd orthogonal groups in characteristic two use the
symplectic model. Two active tensor digits, in one
factor or across factors, already cost $\Omega(l_{\min}^2)$.
Since each retained rank is at least $K/P$ for a fixed
polynomial $P$ in the true parameters including the
cutoff, while $b\le K$, each absolute summand is a
single natural or dual field twist. All exceptional and
small ranks are below the retained margin.

This supplies an \emph{actual} prime-linear natural
direction. The standard charts are irreducible over
the prime field: $\mathrm{SL}$ and $\mathrm{Sp}$ are
transitive on nonzero vectors (and on the linear dual
in type A). For the other charts for spaces with a form restrict to a
split $\mathrm{SL}$ on a Witt half and its partners.
The natural and dual or conjugate-dual halves are
nonisomorphic simple prime modules, by their distinct
absolute highest-weight twists in rank at least three.
Any submodule meeting them nontrivially contains one
whole half, and the simultaneous exchange of two
hyperbolic pairs in the perfect group forces the
other. If the submodule is confined to the anisotropic
remainder, a nonzero vector there is taken by a corrected
Witt map to $e+cf$ of the same norm in a hyperbolic
pair (solve the quadratic value or Hermitian trace for
$c$). This gives nonzero projection on a half. With both halves
present, represent each tail vector using the singular
$e+z+cf$ with its norm canceled by $c$, and subtract
the known half terms. This forces the whole module.
Field twists of these charts become isomorphic after
prime restriction via Frobenius. Their absolute
decomposition is the sum over embeddings of the actual
matrix field. Therefore a prime simple constituent of
the block has nonzero Hom from a true natural/dual
chart by scalar extension of the generator equations.
Solve these equations over the prime field; a nonzero
map from the simple chart injects. Verify it on actual
generators. Do not select a graded summand that is not
a subspace of the present diagonal block.

Cut to the physical preimage of $T$. This costs only
$P\log(K+2)$ bits: over the closure the total multiplicity
is at most $b/(c l_{\min})$, and the centralizer algebra
has dimension at most its square. The remaining quotient
$L/(T C_L(T))$ embeds in $\operatorname{Out}(T)$, which
embeds in the outer group of its central simple product
by perfection (a central error is a homomorphism to the
center). The usual diagonal, field, graph and permutation
factor orders give the stated log bound. The lifts are
the genuine natural pairs.

If a pending line is underneath, do not assume the
extension splits. Choose a hyperplane complementary to
that line, try all its possible target images (at most
$p^K$), and normalize by the genuine domain. Keep the
whole physical setwise stabilizer of that complementary subspace.
Its induced linear action on $Y$ projects isomorphically onto its
attained action on $Y/F$, because the pending line $F$ is fixed
pointwise and the complementary subspace is preserved. Retain the
full original kernel, including its other role actions and affine
shifts. The subgroup image in the old natural product has
index at most $p^K$. Apply the genuine product frame
bound on these actual cosets, and align the remaining
cosets of the supported product. This loses at most
$O(K\log p/(l_i\log q_i))$ axes in any high factor.
Restrict the chosen slot to its true supported natural
summand in the selected factor.
With no pending line no hyperplane pin is needed. Before entering
the row comparison for spaces with a form on a symplectic direction in characteristic
two, including the symplectic model of odd-dimensional orthogonal
type in that characteristic, perform the following actual cut.
If the indicated supported action is already the full oriented
orthogonal action on a supplied split refinement, keep that action.
Otherwise the current direction image on the chosen natural
space \(S\) is the full \(\operatorname{Sp}(S,B)\) from the preceding
natural-product or supported-product step. This assertion is about
its image, not an independent factor in the full physical set of allowed maps.
Let \(H\) be the current full acting group after those steps, on its
original cover, and \(\alpha\) its genuine direction map on \(S\).

\paragraph{Choosing the orientation threshold.}
\label{short:even-oriented-scalar}
In this latter symplectic case, find a symplectic basis by linear
elimination and choose
\(Q_*(x,y)=x^{\mathsf T}y\). The quadratic refinements of \(B\)
are exactly \(Q_*+\ell^2\), \(\ell\in S^*\): the difference is
additive and homogeneous of degree two, so its unique square
root is field-linear. Traverse the orbit of \(Q_*\) under the
actual \(H\)-generators by their direction maps, recording genuine
words on the physical cover. The corresponding Schreier generators
are exactly the preimage of the split isometry group, not a selection
of isometries that need not lift to \(H\). In this stabilizer the
Dickson character is the parity of \(\operatorname{rank}(\alpha(h)-1)\)
(cf. Lemma~\ref{cm:classical}); take its true kernel
\(H_+=\alpha^{-1}(\Omega^+(Q_*))\). Keep the entire kernel of
\(\alpha\). The refinement transversals and the at most two
attained Dickson cosets give all actual cosets of \(H_+\) in \(H\).
This operates polynomially on the old group data and the at most
\(2q^{\dim_q S}\) temporary choices, not on an independent new
retained alphabet. Its log cost is \(O(1+\dim_q S\log q)\), at most
\(O(PK)\) in the already fixed original parameters.

After untwisting the incoming set of allowed maps by its actual representative,
pull the target back by the \emph{whole} representative of each
of these cosets, including its horizontal map and affine shifts.
Use the full \(H_+\) set of allowed maps in that branch; it still has the full
oriented direction image on \(S\). Recompute the raw target-slice
orbit-union test in this branch. The former source orbit bound can
only decrease. Complete the whole comparison after the ensuing
removal of \(S\), including the indicated horizontal comparisons,
then merge the exact answers on the original domain and keep
all kernels. An empty branch is not an empty original crossing;
finish the original homogeneous sides independently if needed.
There is no return to this cut at the same rank, and it does
not alter the rank of \(S\). There are at most the original
\(P_1\) paid high-slot removals along a path, so these extra
outer choices still have total log cost \(O(P_1PK)\).

In every
retained branch we now have an actual invariant bottom
direction $S$ of rank at least $K/P_1$, with one full
large natural group on it; $P_1$ depends on the
component cutoff and widths, not on $\tau$. This paid
operation must lead directly to removal of $S$.

\subsection{Comparing short row supports in the natural action}
Slice the original rows into actual affine $S$-fibers.
Their positioned orbits have size at most $B p^K$:
a slice is determined by its original positioned row
and a coset inside it. No majority or error certificate
is inherited by slicing. Before any target period/short-support
scan in this normalized branch, enumerate the genuine union of
the source slice orbits under the current physical subgroup,
applying it to full raw slice words and their addresses. Reject
if a positioned target slice is absent. This necessary test
has log size $O((\tau+2)K\log p)$ and proves the actual small
orbit premise for all target scans, including negative inputs.
Write $Y_0$ for the natural
space $S$ over its true field $\mathbb F_q$ and let
$X$ be the current affine quotient by $S$. In a common
physical affine splitting the permitted map is
$(x,y)\mapsto(\phi_h x,A_h y+t_h(x))$, with $t_h$ an
actual global affine function on $X$.

For a positioned row $w$, its genuine stabilizer has
image of index at most $B p^K$ in the full vertical
natural group. The classical frame bound supplies a
supported large split perfect factor $K_0$ on $W$
with complement $C$, $\dim_q C\le h$ for a common
polynomial bound $h=O(\log_q(Bp^K)/\dim_q Y_0)$.
Include the bounded anisotropic remainder in $C$, even
if the full natural image already stabilizes the row.
This yields one preserving affine lift per $k\in K_0$,
not every lift. Compute the actual additive period
$P_w$ of $w$. It is prime-linear and $K_0$-invariant.
On $W\oplus C$ the two types are the nontrivial
prime-simple natural module and trivial modules.
Hence either $P_w$ contains $W$ or $P_w\subseteq C$.
If the actual codimension is at most $h[\mathbb F_q:\mathbb F_p]$,
use the low period exit. It depends on the genuine
table and not on a chosen witness of $K_0$.

Otherwise the preserving translations are determined
modulo $P_w\subseteq C$, as a true cocycle over $K_0$.
The part in $C/P_w$ is zero by perfection. The natural
part is inner: in $\mathrm{SL}_m(q)$, commuting
$u_{ij}(a),u_{kl}(b)$ and choosing $k\notin\{i,j,l\}$
shows $c(u_{ij}(a))$ has zero $l$th coordinate for
every $l\ne i$. Denote its $i$th coordinate by
$s_{ij}(a)$. The affine commutator for distinct $i,j,l$
has translation $a s_{jl}(b)e_i$, so
$s_{il}(ab)=a s_{jl}(b)$. It follows that
$s_{il}(a)=a t_l$ with $t_l$ independent of $i$;
the vector with entries $-t_l$ is fixed. Dual and
conjugate dual actions follow by their automorphisms.
In the split case with a form use the two special linear Levis
of the classical frame proof: their genuine linked
shears generate the indicated perfect group preserving the form.
Each restriction on $W$ is a pair of the preceding
modules, and their intersection contains the two
quarter special linear factors with common fixed
space zero. Thus their centered origins agree. This
establishes a common preserving origin $a$ for $K_0$;
any difference from an actual preserving shift lies
in the row's true period, so this centered group really
preserves $w$. No arbitrary cocycle is declared inner.

In linear type $K_0$ is transitive on nonzero $W$.
The row is therefore a low-essential-rank generic row
$g$ except on the affine $C$-flat $a+C$. Construct $g$
by enumerating candidate prime period spaces of
codimension $\le h[\mathbb F_q:\mathbb F_p]$, taking
coset majorities, and verifying that the error hull
has this rank bound. The genuine candidate appears:
the affine $C$-flat has at most one point on each
$W$-coset. Two verified generic words differing
anywhere would differ on an entire coset of the
intersection of their periods, of size at least
$p^{\dim_p S-2h[\mathbb F_q:\mathbb F_p]}$, more
than both allowed small hulls together. Thus $g$ and
its true error hull are intrinsic; flag the empty
error separately.

For a space with a form call a short affine \(q\)-flat \(a+R\)
admissible if \(R\) contains \(P_w\) and its pointwise stabilizer in
\(Y_0\rtimes G\) preserves \(w\), where \(G\) is the full
actual branch direction image on the selected chart. In the
symplectic characteristic-two case this is the oriented group
from Section~\ref{short:even-oriented-scalar}, not the uncut
symplectic group. The local full affine chart in this predicate
only evaluates a raw word; it does not enlarge the globally
allowed shifts \(t_h(x)\) or supply original physical maps.
The centered split support \(a+C\) is admissible: the frame for the form has a nondegenerate supported split \(W\) and its actual
complement \(C=W^\perp\). Its exact pointwise stabilizer in this chart
is the centered copy of the supported perfect group on \(W\), by
Lemma~\ref{cm:classical} (in characteristic two, extension by
identity on \(C\) preserves the Dickson rank parity). The centered
preserving lifts established above therefore preserve every map
in this stabilizer, not merely some subgroup of it. Two such
flats meet: for $d=a_1-a_2\notin R_1+R_2$, freely
adjoin a copy $d'$ of the one-vector extension to
$R_1+R_2$ with its prescribed pairings and norm,
and $d'$ outside its span with $d$. The spare
extension preserving the form and corrected Witt map of
Section~\ref{cm:graphs} gives a genuine $g$ fixing
both directions and sending $d$ to $d'$. The two
centered preserving lifts then give the period
$(1-g)d$ outside $R_1+R_2$, impossible. At a common
point, the intersection lemma for stabilizers in groups preserving a form gives
admissibility of the intersection. Hence the
shortest support is unique and covariant. Enumerate
short flats and verify the true pointwise-stabilizer
generators on the raw row. In a chosen support
frame its value is determined by the one-vector
extension type: the inside coordinates or the
outside pairings and required norm. Correct the
extension to the actual oriented group on spare
axes. This is the literal payload test of
Section~\ref{short:min-origins}, not a change of
the original row's isometry group.

Align the actual intrinsic tags. On the low-period
and linear generic strata use the actual unaligned
period comparison and then the affine or linear aligned
bundle subroutine, as appropriate, from Sections
\ref{short:pinned-slope}, \ref{short:linear-bundles},
and \ref{short:retained-affine-bundle}. On the short
physical flats use the same direction and origin slope
comparison and then the actual payload comparison of
Section~\ref{short:min-origins}. Use the real common
$X$ across all masks, padding off a stratum. These
are exactly the original row conditions, and their
ordinary subcalls are on the horizontal quotient not
on any enlarged product of frame coordinates. This
allows a flag reset only after removing the rank
$K/P_1$ direction $S$.

\subsection{Counting changes of flag and choosing thresholds}
There are at most $P_1$ high-slot resets along a path;
all other flag steps inherit or refine their flag. Pay
the small-block/exhaustive allowance with $\delta$
small, and the empty-$T$ component allowance with
$\sqrt\eta$ small, using $\sum b\le2K+O(1)$ over actual
consumed blocks. This sets the original $P_1$. Choose
the sparse refinement accuracy small enough over at
most $(1+P_1)K^2$ potential decreases, then choose its
$R$ and the grid size $t$ in that order. Separately
choose $\tau$ large enough to absorb the $P_1$ resets'
monotone order allowance for positioned large rows.
The row support bound $h$ is now polynomial, and the
independent inner graph/phase accuracies are chosen
last for the polynomial number of falling rank/slot
depths, not fed back into $P_1$, $\eta$ or the original
row threshold. The exact preparation cost, occupied
object comparison, chart construction and finite
geometry scans contribute only $\operatorname{poly}(u)
K\log(K+2)$ bits of overhead apart from the separately
priced small cuts. Each completed label and continuation
is an additive pair; sequential siblings and raw tables
never store or exponentiate a search transcript.
At a sufficiently large polynomial $K$ all guards and
these independent allowances hold. This proves
Lemma~\ref{cm:tables} only for the retained
scalar setting and not a promise on the original
uncolored graph.

\subsection{Comparing a row by its occupied cells and errors}
\label{short:prepared-row}
The scalar construction below assigns to a binary row a canonical
sequence of sets of projective flat--quadratic rays, their occupied
cells with majority colors, and its error subset. Here ``canonical''
means equivariant under every genuine affine map, not ordered under
such maps. Suppose the total number of rays is $D$ and the number
of errors is at most $p^R$, with $\log_2(D+2),R,\log_2 p$ all
polynomial in the original parameters. This is the prepared case
at the large-positioned-row exit. We compare a single such row
under its given affine set of allowed maps without either a simultaneous
quadratic moment array or a common probe basis for the rays.

For each represented projective ray take all $p$ literal choices
of its phase (the normalized support amplitude depends only on
the size of the support), colored by construction stage; include
the original sparse error points as a different object type.
Use common labels, including stage repetitions if any. Each true
row map carries all these objects and their weights to the target,
and carries the occupied cells with their majority colors.
Conversely that simultaneous transport of objects and majority
colors is exact, since the row is the Boolean majority with the
specified error points flipped. There are at most $pD+p^R$
objects on either side. The universal action on them is literal:
an affine substitution carries the support and transports its
actual field-valued quadratic phase function, including constants.
It does not select a new projective gauge at a layer. Computing
canonical coordinates on a given flat uses only row reduction.

One prescribed object map is cheap. A point uses the actual
point transporter. For a ray first align its affine support.
For $F=v+W$ use its homogenized linear span
$(W\times\{0\})+\langle(v,1)\rangle$. The full linear
transporter of these spans is an explicit parabolic coset,
given by block matrices after straightening one span. This
coset may contain nonaffine matrices. Intersect it with the
actual incoming set of allowed maps fixing the last coordinate covector,
using Proposition~\ref{cm:subcubic}. That intersection is
exactly the actual transporter of the height-one flats.
Pull back by one real witness and keep the full stabilizer
of that flat. Compare the two literal degree-at-most-two functions
on it under the induced affine substitution on its coefficients,
of dimension $O(K^2)$ when $K$ is the initial row scale. In
characteristic two reduce squares to linear terms. This is the
genuine coefficient comparison on the actual domain, with the
whole preimage restored. Compare the constant coefficient as
well: the label on a literal ray is not just its polar form,
or its polynomial up to a global phase.

For a small inverse-polynomial cutoff $\nu$, take a threshold
$2^{\theta K}$ with $\theta$ a sufficiently small multiple of
$\sqrt\nu$. Every nonalternating simple section of log order
$>\nu K^2$ has minimum proper index above this threshold by the
absolute minimum-index estimate in the classical component
toolbox. Test all real occupied source object orbits to this
threshold. At a large one, branch only to occupied target
objects of the same type and weight, use the single map test,
and continue under its whole stabilizer after pulling back by
a true witness. A successful continuation loses the whole object
orbit index. The log order of the original affine group is
$O(K^2\log p)$, so the total log branching on this one-row solve
is at most a polynomial in the original parameters times $K$:
each node uses only $\log_2(pD+p^R+2)$ bits of choices, not the
entire ambient direction space for each ray. All tests and
conjugations stay inside the incoming physical set of allowed maps.

When the source orbits are all small, explicitly saturate their
union and reject targets outside it. The joint action on these
orbits is low. Indeed, if a simple section $S=B/C$ acts as a
section of a group on $d$ letters, follow a pointwise stabilizer
chain of $B$ to the first drop of its image in $S$. The index of
the resulting proper subgroup of $S$ is at most $d$. For a
subgroup of a product of disjoint orbit actions, intersect with
their coordinate kernels in succession. The projections of
these normal groups into a simple quotient first drop from
the whole quotient to one; hence the section comes through a
single orbit action. The threshold therefore excludes every
high nonalternating section, even of a subgroup. The mixed width
is $O(\sqrt\nu K+\log(2+K)+\log(2+\log p))$: an alternating
section $\operatorname{Alt}_m$ has log order $\Omega(m)$,
while the actual image has log order at most the affine-group
bound $O(K^2\log p)$, so $m=O(K^2\log p)$. All other
nonabelian factors are below the chosen size cutoff. Compare
the weighted occupied objects by
the explicit low string test (Lemma~\ref{cm:MR}) and take its full
preimage. Its degree is at most
$(pD+p^R+1)2^{\theta K}$.

The resulting action on the occupied majority cells factors
through this same low image: any element fixing the saturated
objects pointwise fixes every literal source phase, and every
literal target phase as well, so it fixes each cell of the
corresponding partitions. Choose one real witness of that
weighted-object comparison and pull back the whole target row
and its majority cell bits with it. The two partitions now
coincide because they are formed by the literal value predicates
of the now-aligned rays. Keep the entire homogeneous group of
the first comparison. Its action on the explicit cell
IDs is computed using representatives and the action
on row points; its lifts are consistent precisely by that
kernel argument. Compare the majority bit there by the low
string test under the whole surviving set of allowed maps. This domain has
size at most $p^K$; it does not contain all formal products of
the predicate alphabets. Combine the branches using one witness,
all homogeneous generators and differences of witnesses. If
needed compute the source group by a same-side run. Empty rays
give the literal constant partition, and empty errors give the
empty point list.

For any inverse accuracy, choose $\nu$ polynomially small to
pay the width times $K\log p$ log cost on the cell test, then
choose the internal subcubic precision. The ray map and all
remaining linear-log costs, scans, and solid counts fit the
same polynomial floor. On a path the final low action is
internal to this one-row comparison, as are its occupied
branches; no cost is compounded over all simultaneously
permuted original rows. This procedure will be used only after
selecting a single positioned row and trying its possible
physical target row, never to justify a free distinguished
row across the whole table.

\subsection{Energy and quadratic rays in the construction of a row partition}
\label{short:scalar-additive}
All spaces in this section are prime spaces. Use binary logarithms
unless a base is indicated, normalized averaging for functions,
and $e(t)=\exp(2\pi it/p)$. The $U^3$ norm is the eighth root
of the averaged product on an affine cube, conjugating odd
vertices. The cube bound used below follows by three successive
Cauchy--Schwarz doublings: for a distinguished factor $f(x+a+b)$
group the other bounded factors by a variable they miss;
at that variable's doubling the group missing it disappears.
It bounds the absolute average by $\|f\|_{U^3}$, allowing
additional fixed variables. The same proof for mixed cube
vertices bounds by the product of norms and gives their triangle
inequality by expansion.

\paragraph{Two small-difference facts.}
If an $M$-element set $A$ has pair multiplicities $r(u)$ with
$\sum r(u)^2\ge cM^3$, it has an equivariantly listed subset of
size $\ge c^{O(1)}M$ and difference doubling $c^{-O(1)}$.
For details set $\rho=c/2$, let $P$ be the differences with
multiplicity at least $\rho M$, and use the bipartite neighbor
relation $x-y\in P$ on copies of $A$. Its density is at least
$\rho$ and $|P|\le M/\rho$. Call left pairs bad if they have
fewer than $\lambda M$ common neighbors, $\lambda=\rho^3/1024$.
A random right neighborhood has expected size at least $\rho M$
and expected bad pairs at most $\lambda M^2$. With positive
probability its size is at least $\rho M/2$ and its bad-pair
count at most $\rho^2M^2/128$ (probabilities $\ge\rho/2$ and
failure $\le\rho/8$). List all such neighborhoods and delete
points with more than $\rho M/16$ bad partners. In a resulting
set of size at least $3\rho M/8$, any two points have
$(\rho/4)\lambda^2 M^3$ four-edge walks via good pairs:
among the retained intermediate vertices, at most
$2\rho M/16$ are bad partners of one of the two ends.
Labels in $P^4$ determine the walk from its starting point
and the alternating sum is the endpoint difference. Take one
pair per difference to get the claimed doubling. Only pair
counts and the original coordinates are used in the list.

For a set $A$ of size $M$ with $|A-A|\le LM$, $L\ge2$, there
exists a subspace $W\subseteq 2A-2A$ such that
\[
 Mp^{-J}\le |W|\le L^4 M,\qquad J=O((1+\log L)^4+\log p).
\]
We include the uniform-in-field argument. A minimizing
nonempty $X\subseteq A$ for $|X-A|/|X|=q\le L$ satisfies
$|X-A+C|\le q|X+C|$ by adjoining translates of $X$: if
$X'\subseteq X$ is the part already covered, the overlap
after subtracting $A$ contains $X'-A$ translated, of size
at least $q|X'|$. Iterate, and inject a chosen pair of
endpoints per difference, translated by each $x\in X$, to
obtain $|aA-bA|\le L^{a+b}M$. Model in a space of size
$N\le pL^{12}M$ using a linear projection whose kernel
misses $6A-6A\setminus\{0\}$: a random projection into the
first prime-power cardinality exceeding this set size
has expected collisions with zero less than one. Take
identity if the original space is smaller.

Write $\mu_D=N1_D/|D|$. In the model set
$F=1_{2A}*\mu_{-A}$, $G=F*\mu_{-A}$ for averaging convolution.
$G(0)=1$, $G$ is supported on $2A-2A$, and
$\sum|\widehat G|\le L$ by Cauchy--Schwarz and Parseval.
Take $m=d=\lceil 10(1+\log L)\rceil$ and $r=O(md^2)$
with a large absolute coefficient. At least half the
tuples $a\in A^r$ have empirical mean
$F_a(x)=r^{-1}\sum_j1_{2A}(x+a_j)$ satisfying
\[
 \|F_a-F\|_{2m,\mathrm{count}}
       \le C\sqrt{m/r}(L^3M)^{1/(2m)}.
\]
Indeed, for each $x$ the centered independent bounded
indicators give tail $2e^{-ru^2/2}$ by the exponential
moment bound $\cosh v\le e^{v^2/2}$; integrate for the
$2m$ moment, sum on $2A-A$ and use Markov. Group the
good tuples and a shift $b\in A$ by $a+(b,\ldots,b)$.
Some group has a set $D$ of at least $M/(2L^{2r})$
possible shifts. Differences of these shifts translate
the corresponding empirical means. The triangle
inequality and averaging over one copy of $A$ by Hölder
give $|G(x+b-b')-G(x)|\le1/(8d)$ uniformly. If
$Y=D-b_0$ for a fixed $b_0\in D$, telescoping gives
$\|G*\mu_Y^{*d}-G\|_\infty\le1/8$.

Annihilate the frequencies with $|\widehat\mu_Y|\ge1/2$.
There are at most $O(1+\log(N/|Y|))$ independent such
frequencies: each reading on a uniform member of $Y$
has entropy in bits at least an absolute constant below
$\log p$ since its distribution has total variation at
least $1/4$ from uniform, by Pinsker; extend the readings
to a basis and apply subadditivity. On their annihilator
the smoothed $G$ differs from its value at zero by at
most $2L2^{-d}<1/8$. Hence that subspace is in $2A-2A$.
Its unique inverse in that set is additive because a
defect lies in $6A-6A$ and projects to zero. This gives
the claimed $W$; at most $L^5M/|W|$ of its cosets meet
$A$. No algorithm searches for the model or for $W$.

An actual affine-equivariant short search nevertheless
finds a good rank and small occupied quotient. Increase
$J$ by an absolute factor and enumerate all lists of
$4J+2$ linear forms. For each list record directions
of the affine hulls of its largest nonempty cells in
$A$, including ties. Some forms vanish on $W$ and separate
every occupied $W$-coset: random independent forms on
the quotient miss a prescribed distinction with
probability $p^{-(4J+2)}$, and there are at most $p^{2J}$
occupied cosets. A resulting direction $W'$ is in $W$
and has dimension $\log_p M+O(J)$, and at most $p^{O(J)}$
$W'$-cosets meet $A$. The logarithm of the search cost is $O(nJ\log p)$
in ambient dimension $n$, with no undefined choice of
a basis in the nonconstructive model. When using the
energy condition apply the search to the listed
nonempty small-doubling subsets with the common polynomial
bound on $\log L$; they include the promised good one.

\paragraph{A lower bound for the quadratic correlation.}
If $|f|\le1$ on $V$ of size $N$ and $\|f\|_{U^3}\ge\lambda$,
put $W(h,\xi)=|\mathbb E_x f(x+h)\bar f(x)e(-\xi(x))|^2$.
Parseval and expansion give row sums at most one,
$\sum W^2=N\|f\|_{U^3}^8$, and
\[
 W(h,\xi)=N^{-1}\sum_{t,\ell}W(t,\ell)e(\xi(t)-\ell(h)).
\]
By inversion its weighted additive energy is
$N^2\sum W^4\ge N^3\lambda^{24}$ (Hölder and $\sum W\le N$).
Discard weights below $\lambda^{24}/8$, losing at most half
of this bound since each discarded position is determined
by the other three. The remaining set has size between
$\lambda^{O(1)}N$ and $8\lambda^{-24} N$ and relative energy
$\lambda^{O(1)}$. By the two small-difference facts it has
at least $N p^{-\operatorname{poly}(1+\log(1/\lambda),\log p)}$
pairs in one flat of size at most $\lambda^{-O(1)}N$.
Each first-coordinate row has at most $8\lambda^{-24}$
survivors, so the flat's vertical kernel has dimension
bounded by the same polynomial. Split into affine graphs
over its projection and extend their maps. One graph
$\xi=Mh+b$ then has mean weight at least
$\beta=p^{-\operatorname{poly}(1+\log(1/\lambda),\log p)}$.
The displayed identity and the triangle inequality give
$\mathbb E_h W(h,Lh)\ge\beta$ for $L=M^t$.

The unitaries $U_hv(x)=e(-(Lh)(x))v(x+h)$ have alternating
commutator form $L-L^t$. The average of the rank-one
projections as unnormalized operators $|U_hf\rangle
\langle U_hf|$ commutes with them, has trace at most one,
and Rayleigh numerator at $f$ at least $\beta$. The top
eigenspace has dimension at most $1/\beta$. Representatives
modulo the radical restrict there to independent
endomorphisms by their distinct conjugation characters;
thus the radical has index at most $\beta^{-2}$. In
characteristic two also kill the linear diagonal $h\mapsto
(Lh)(h)$ on the radical, costing index at most two.
Extend the resulting prescribed columns to a symmetric
map $D$ (alternating if $p=2$). On its remaining cosets
$L-D$ is constant, so some translated graph for $D$
has mean weight at least $\beta^3/2$; the same Fourier
identity removes its translation. Integrate $D$ to a
quadratic $Q_0$. The fourth Fourier moment of
$f e(-Q_0)$ is this mean weight, so Parseval gives a
linear character multiplying $e(Q_0)$ with correlation
at least $\beta^{3/2}/\sqrt2$. All that is needed from
this proof is the uniform lower bound on the log
reciprocal of an ordinary quadratic ray. No nonclassical
phase dictionary or search for an inverse-theorem
certificate is used.

\paragraph{Exact maximum list at that scale.}
The dictionary is the projective unit flat--quadratic
vectors $(p^n/|F|)^{1/2}1_F e(Q)$. At maximum correlation
$\gamma>0$ with a norm-at-most-one residual, at most
$2/\gamma^2$ pairwise $\gamma^2/2$-separated maximizing
rays are needed as centers: orient correlations and
apply Cauchy--Schwarz to their sum. Move a center to a
point by straightening the flat, canceling its quadratic
phase and Fourier transforming its free coordinates.
These operations preserve the dictionary projectively.
For a coordinate Fourier transform a graph fiber gives
a whole line with linear phase in the new coordinate;
a full line transforms to an affine constraint or a
quadratic phase by completing the square. In binary
characteristic a square is linear. In Euclidean
coordinates, a ray within the prescribed inner product
threshold of a point is supported on a subspace of
size at most $4/\gamma^4$ containing that point. The
residual values of magnitude at least
$(1-p^{-1/2})\gamma^3/2$ on that support must span it:
otherwise the normalized restriction to a hyperplane
containing them contributes at most $\gamma/\sqrt p$,
and the remaining values contribute strictly less than
$(1-p^{-1/2})\gamma$. Norm one bounds their number by
$O(\gamma^{-6})$. Count ordered bases of at most
$\log_p(4/\gamma^4)$ heavy coordinates and quadratic
coefficients on the resulting support. The log of the
number of all maximizing rays is polynomial in
$1+\log(1/\gamma)+\log p$, independently of $n$.

For a bounded residual, at a dyadic score threshold
$a>0$ enumerate all supports of codimension at most
$2\log_p(1/a)$ by short dual lists. On each, squaring
its conditional correlation shows that the polarization
map of every heavy phase belongs to the Fourier list
of the multiplicative derivative for at least an
$a^2/2$ fraction of directions: at those directions
the coefficient is at least $a^2/2$ in modulus, and
each list has at most $4a^{-4}$ entries. Recover all
linear maps agreeing with explicit lists of length
$L_0$ at density $\alpha=a^2/2$ as follows. Enumerate
directions of dimension
$d=\min(n,\lceil\log_p(4(n+1)/\alpha)\rceil)$ and
the map on that subspace. A uniform $d$-flat has
intersection mean $\alpha p^d$ with a witnessing
set and variance at most that mean (the conditional
second-point inclusion probability is
$(p^d-1)/(p^n-1)\le p^{d-n}$). Hence some direction
has a fraction at most $1/(\alpha p^d)$ empty cosets,
and some translate of an affine quotient basis meets
the witnessing set in every member. For each of that
basis's cosets try the at most $p^d L_0$ values after
subtracting the already guessed restriction, and
verify linear extension and actual agreement. In the
full-dimensional cap enumerate the restriction itself.
The log work is $O(n(\log(n+2)+\log p+\log(1/a)))$
plus fixed polynomial explicit arithmetic. Check
symmetry and binary alternation, integrate, try the
affine character, and test the exact scores. Descend
dyadically to a nonempty list and retain every true
maximum, not a prefix of tied rays. Comparisons reduce
to exact cyclotomic arithmetic with real squared
scores (the flat normalizing square cancels); all
field and coefficient costs on the explicit tables
are polynomial of absolute degree.

\subsection{Sparse refinement and the canonical bipartite grid}
\label{short:scalar-sparse-grid}
Here entropies and log sizes are in base $p$ unless a bit
entropy is specified. All maps below are actual affine
or corresponding contragredient maps under the supplied
set of allowed maps, and all branches are retained until a proved
restriction is imposed.

\paragraph{Prescribe one quotient from entropy.}
Suppose a transported coloring on an $n$-space has
entropy $s$, possibly after some named anchors. Append a
shifted copy of the entire current coloring whenever the
entropy gain is at least $L$, naming that direction.
There are at most $s_*/L$ such shifts for final entropy
$s_*\ge s$. Store colors by their occupied cell
IDs. For independent uniform $X,Y$ in that space and
the final color $P(X)$, the mean gain is
\[
 H(P(Y)\mid X-Y,P(X))
 =H(X-Y\mid P(X),P(Y))-(n-s_*)\le L.
\]
For the equality, expand the conditional entropy of the pair
consisting of the difference and the second color, given the
first color, in the two possible orders. The difference is
uniform and independent of the first input, while the two
colors are independent with entropy $s_*$ each. For the
inequality, condition on the difference. Each fixed difference
is a shift, and the stopping rule bounds the gain for every
shift by $L$.
Thus for the uniform cell variables $A_i$, weighted
by their masses, the mean difference distance
$d(A_i,A_j)=H(A_i-A_j)-(H(A_i)+H(A_j))/2$ is at most
$L$. This distance has the triangle inequality: two
differences through an independent middle point determine
the endpoint difference; their conditional entropy
given the endpoints is the middle entropy. Choose a
cell $A$ with mean distance to all cells at most $L$;
then $d(A,A)\le2L$.

Put $M=|A|$. The difference law of independent uniform
points has no atom heavier than $1/M$, so Markov on
its nonnegative excess surprisal gives mass at least
$.99$ on at most $Mp^{200(L+1)}$ differences, say $U$.
At least $.95M$ points have at least $.8M$ neighbors
via $U$; call them $D$. Each pair there has at least
$.6M$ common neighbors, so $|D-D|\le |U|^2/(.6M)$.
By the actual short flat list of
Section~\ref{short:scalar-additive}, some direction
$W$ has rank $\log M+O(J)$, and the uniform variable $Z$
on $D$ has quotient entropy $H(\pi Z)=O(J)$ modulo $W$,
with $J$ polynomial in $L,\log_2 p$. Conditional on
the second copy $A'$ belonging to $D$, then on its
quotient reading, the difference still determines
$\pi A$ and, after also revealing $A$, has mean
remaining entropy $H(Z\mid\pi Z)$. Off this event
condition on $A'$ to get $\log M$. As the first event
has mass at least $.95$, the bound on $d(A,A)$ yields
$H(\pi A)=O(J+L+1)$. The distance to uniform on $W$ is
$H(\pi A)+(\dim W-H(A))/2$. The triangle inequality
therefore gives mean distance from the cells to
uniform on $W$ at most $O(J+L+1)$. Each such distance
is at least half its absolute entropy--rank difference;
and their mean equals
$H(\pi X\mid P(X))+(\dim W-n+s_*)/2$. This gives
$b=\dim(V/W)=s_*+O(J+L+1)$ and conditional entropy
$O(J+L+1)$. Check these bounds on actual candidates.

To impose the whole affine quotient map, use the actual
conditional probabilities of the source quotient values
given cell color. A true inverse map on target points
has the corresponding mean negative log probability
$D_0=O(J+L+1)$ (round up, and check cell sizes). Some
translate of a fixed affine basis has total cost at most
$(n+1)D_0$. Enumerate the translates and reading
assignments whose prefix product of probabilities is
at least $p^{-(n+1)D_0}$; at each depth this bounds the
number of choices because probabilities sum to one.
Each assignment determines the required full affine
quotient map, imposed by ordinary orbits on affine
functionals of size at most $p^{n+1}$ each. Thus the
log search and branching cost after initial anchors is
$n(s_*/L+\operatorname{poly}(L,\log_2 p))+O(1)$.
On the dual use annihilators to transport the resulting
actual prescribed map back to the original flag. No
flat is silently required to be selected equivariantly:
direction lists are equivariant, while all true images
of chosen names are tried.

\begin{lemma}[Sparse refinement at polynomial thresholds]
\label{short:scalar-sparse}
Let the finite set $S$ on an $n$-space be required to
correspond under the current set of allowed maps. If its log size $r$
and deficiency $d=n-r$ exceed a sufficiently large
polynomial in $\log p$, inverse refinement accuracy
$1/\epsilon$ and the required minimum rank, obtain a
pointwise direction or prescribed quotient rank $b$,
or a setwise subspace split $b,n-b$. The relevant
rank(s) meet the minimum. The logarithmic cost is at most
$\epsilon nb$, respectively $\epsilon b(n-b)$, apart
from additive alignment and polynomial explicit work.
\end{lemma}
\begin{proof}
If $r\le\delta_0 n$ for small $\delta_0$, pin an affine
basis of the actual hull of $S$ by trying its images
in $S'$. This costs at most $(b+1)r$ with actual
direction rank $b\ge r$. Otherwise put $M=|S|$,
$J_0=p^{\beta r}$ for small $\beta$, and fix a large
gap $T$. Compute $S_u=S\cap(S+u)$ and
$P=\{u:|S_u|\ge Mp^{-T}\}$. If $|P|\ge Mp^{-T}$,
the energy is at least $p^{-3T}M^3$. The actual short
energy lists give some subspace direction of rank
$r+O(\operatorname{poly}(T,\log_2 p))$. Align one good
source direction to every corresponding rank candidate
on the target via matrix-coset intersection with the
parabolic coset, taking the full affine preimage. This
is a setwise split; the list log length has a coefficient
polynomial in $T,\log_2 p$, not a large-rank enumeration
of all linear maps.

Otherwise descend to $P$ or an $S_u$ if its size is in
$[J_0,Mp^{-T})$, naming $u$ in the latter case and
using the direction action on $P$. The canonical tests
are made on both sides with actual named images. Each
descent raises deficiency by $>T$, and while such a
step is taken $r>\delta_0 n$, so the last descent
retains rank at least $\beta\delta_0 n$. The bound
$Mp^{-T}>J_0$ holds until any small-hull exit by
the initial polynomial rank guard.

In the remaining case $|P|<J_0$ and $|S_u|<J_0$ off
$P$. If the action is affine, pin a primal origin by
all images. On the dual write
$\psi(a)=M^{-1/2}\sum_{x\in S}e(a(x))$ and
$E=\mathbb E|\psi|^4=M^{-2}\sum |S_u|^2\le2J_0$.
Parseval gives second moment one and
$\|\psi\|_{U^3}^8\le E/M$: the cube expansion counts
primal cubes divided by $M^4$ because affine
functions on the eight binary vertices are their own
orthogonal complement under the signed vertex pairing
(degree and dimension four). For each first increment
$u$ there are at most $|S_u|^3$ face parallelograms.
This proves the bound in every prime characteristic.

Let $h=\lceil\beta r\rceil+2$, $J_1=p^h$. Choose a
uniform linear $U:\mathbb F_p^h\to V^*$ and a
uniform cubic over $\mathbb F_{p^h}$ with four
independent coefficients, then take its values
$R(t)$ through a fixed nonzero prime-linear functional.
They are four-wise independent by Vandermonde. Set
\[
 \phi(a)=J_1^{-1/2}\sum_t e(R(t))\psi(a+Ut).
\]
The mean second moment is one and the mean fourth
moment at most $3+E/J_1\le5$: singleton labels
vanish, paired distinct labels have independent
uniform dual arguments, and the equal labels cost
$E/J_1$. Search the parameters for second
moment minus a tenth of the fourth at least $1/2$.
This gives an absolute positive first moment by
interpolation and bounded second and fourth moments.
Only the named $h$ dual columns are transported;
the same index phase $R$ is reused. The field and
parameters are enumerable at log cost $nh+O(n+h)$.
The triangle inequality gives
$\|\phi\|_{U^3}\le J_1^{1/2}(E/M)^{1/8}\le p^{-r/16}$
for sufficiently small $\beta$ and large $r$.

Take $t_0=\lfloor c\sqrt r\rfloor$ for a sufficiently
small absolute $c$. For each pair $i<j$ label the
sector (eight fixed sectors with fixed ties) of
$\phi(x+a_i+a_j)$. With $x$ and the anchor directions
uniform independent, any unit predictor of a
distinguished value from the anchors and the other
sector labels has correlation at most
$8^{\binom{t_0}2-1}\|\phi\|_{U^3}$: expand by the
other sector patterns and use the cube bound in
$x,a_i,a_j$, one of which every other factor misses.
If the prediction of the distinguished sector has
error $\gamma$, its real correlation is at least
$\cos(\pi/8)\mathbb E|\phi|-2\sqrt{\gamma\mathbb E|\phi|^2}$.
Thus best prediction error is absolutely bounded
below. This gives a constant conditional entropy
in bits for each label even given all the others.
The chain rule and averaging provide a real anchor
profile of entropy $\Omega(r/\log_2 p)$ in base $p$.
Find it by exhaustive actual anchor trials and
apply the entropy quotient step to that profile.

For the time bound, earlier descents cost at most $nd/T$.
Take $\delta_0$ small relative to $\epsilon$, then
$\beta$ a sufficiently small multiple of
$\epsilon/(1+\log_2 p)$, and take $L,T$ sufficiently
large polynomially in these reciprocals, with
$T\gg(1+\log_2 p)/(\epsilon\beta\delta_0)$.
At a small hull after descent $b\ge\beta\delta_0 n$;
at the energy exit $b(n-b)\ge rd/4$ once the log
size and deficiency exceed the polynomial rank
error and $r>\delta_0 n$. At the profile exit
the cost is $O(\beta nr+n\sqrt r+n^2/T+ns_*/L)$
plus a polynomial-in-parameters linear term, with
$b=s_*+O(\operatorname{poly}(L,\log_2p))$ and
$s_*\ge\Omega(r/\log_2p)$. These choices absorb
each priced term; raise the lower bounds on $r,d$
polynomially last for the square root, rank errors,
linear searches and bounded extra names. They also
allow one row image at $n\ge\delta K-1$ and the
one-rank pending loss, by tightening the chosen
accuracy before setting the bounds. All alignment
solves use fixed polynomial slack in their inverse
accuracies. Entropies and conditional thresholds may
be checked by integer products with slack, and
sector and moment comparisons use exact cyclotomic
scores; finite ties use a common convention.
\end{proof}

\begin{lemma}[Canonical preparation of each actual binary row]
\label{short:scalar-preparation}
Choose the sparse log threshold $R$ before its later
grid parameter $t$. There is an affine-equivariant
majority approximation of a binary row, using at
most $2^{\operatorname{poly}(u)}$ projective rays in
total, found at log cost $\operatorname{poly}(u)K+
O(K\log(K+2))$ for the intended original parameters.
If the error density is at least $p^{-R}$ its actual
grid has the dimensions and naming costs used in
Lemma~\ref{cm:tables}.
\end{lemma}
\begin{proof}
For the current partition let $F$ be the conditional
mean of the original row, $M$ its majority (fixed
tie), $E$ its error mask, $h=\min(F,1-F)$ and
$e=1_E-h=(1-2M)(f-F)$. Stop when
$\|e\|_{U^3}\le\lambda$, where the dyadic $\lambda$
satisfies $\lambda\le p^{-Rt^2}/(16t^2)$ and
$\log(1/\lambda)=O(Rt^2\log p+\log(t+2))$.
Otherwise use all maximizing rays supplied by
Section~\ref{short:scalar-additive} on $e$ and
refine by their value partitions. A maximizing
unit vector, multiplied by the old cell sign
$1-2M$, is measurable on the new partition and
detects $f-F$ with the same absolute score.
Thus the mean-square conditional mean rises by
at least its squared score. The inverse and
count bounds give at most $2^{\operatorname{poly}(u)}$
stages and total rays, exact score tests within the
stated log cost, and affine covariance throughout.
No expansion of the literal majority into a function
with one slot per ray is used.

If $\alpha=|E|/p^n\ge p^{-R}$, pick independent
uniform anchors $a_i,b_j$, $1\le i,j\le t$. Let
$Z$ be the density of their intersection of real
translates $\{x:1_E(x+a_i+b_j)=1\ \forall i,j\}$,
and $Z'$ the corresponding product average with
$h$ replacing $1_E$. Twice Jensen gives
$\mathbb E Z\ge\alpha^{t^2}$. Telescoping, using
the sign of $Z-Z'$ as a function of the anchors,
gives $\mathbb E|Z-Z'|\le t^2\lambda$ by the cube
bound in $x,a_i,b_j$ at the distinguished factor
(every other factor misses one). Since
$0\le Z'\le2^{-t^2}$, the contribution of
$Z>2^{1-t^2}$ to $\mathbb E Z$ is at most
$2t^2\lambda$. Thus some real intersection has
density between $p^{-Rt^2}/2$ and $2^{1-t^2}$.
Search all source anchors; try all images
of their ordered directions and the source row.
Its log deficiency is at least
$(t^2-1)/\log_2 p$ and log size at least $n-Rt^2-1$.
Take $t$ large polynomially after $R$, so at the
energy exit the deficiency dominates the new names
$2t+1$ times the prescribed charge reciprocal and
the inverse small-hull fraction (also allow $K/n$
for the row name). At the hull or profile exit the
rank is already linear in $n$ up to the chosen
inverse-polynomial factor and absorbs these names
at a polynomial floor: the grid's initial size
has $r\ge n/2$, and any first small-hull exit after
a descent still has $r\ge\beta\delta_0 n$. The
energy exit uses $b(n-b)\ge rd/4$;
retain the pending-rank slack. This proves the
claimed grid and its total actual charge.
\end{proof}

\subsection{Large alphabets with a fixed faithful action}
\label{short:auxiliary-boundary}

Let a supplied \GroupClass{} group \(G\) have a faithful domain of at
most \(2^{Ak}\) points and \(\log|G|\le Ck^2\), and let its actual
compared action have at most \(2^{Bk}\) letters. For reciprocal
accuracy \(s\), the full comparison with all original kernels
takes \(2^{k^2/s}\operatorname{poly}(\mathrm{input})\) at
\[
 k\ \ge\ \max\{F_{\rm nat}(O(A+C+1),c s),\
                       (2+A+B+C+s)^d\}
\]
for absolute \(c,d\), where \(F_{\rm nat}\) is the sufficient
floor of the original \GroupClass{} and mixed-list solvers.
The degree of the input polynomial is absolute. In this
argument the bound on indices and numbers of children at the
original scale is \(2^{c_0(A+C+1)k}\), with \(c_0\) absolute.
In particular \(B\) never becomes a parameter of \(F_{\rm nat}\).
Sets of allowed maps are imposed by actual faithful-domain intersection.

\paragraph{The two partition operations.}
We use a common complete-map assembly independently of the
origin of a partition. At a retained partition into \(m\) children,
compare every ordered pair of rooted blocks from the two strings,
including pairs on each side. Normalize the root movement by a
real witness and compare under the full stabilizer of the source
root. A root includes its position and any inherited tag.
Encode each equivalence class by the automorphism group at one base
object and a right coset to each of its occurrences. As the
parent permutes the roots genuinely, simultaneous compatibility
of these arrays is exactly a mixed occupied-list comparison
(Lemma~\ref{cm:CLI2}) with trivial low acting group. For this assembly at the original scale use its retained pure-\GroupClass{} coset base directly, not
a dispatch back to the present auxiliary reduction. It takes only the
\(4m^2\) child comparisons and one assembly at the original scale, with no
listing of child strings in the assembly. The action on their
original origins is retained. A subgroup step \(J\to J'\)
uses the same procedure on the induced set \(J\times_{J'}Y\)
for the selected \(J'\)-set \(Y\), provided its translates
surject onto the old physical set: pull back both strings by
\([g,y]\mapsto gy\). Transport of the pulls is equivalent to
transport of the originals in the same group. Coset partitions
of a chain give the successive retained nodes without a joint
enumeration of the possible maps.

At the original scale the base case for cosets in \GroupClass{}
compares the right marks of each type on the given faithful domain. A
single mark map is a \GroupClass{} diagonal intersection there. If this
base makes a small-orbit union, its entering list and cutoff have
only the original parameters, so the union's log-degree coefficient
is a fixed polynomial in those parameters. Its explicit-string
leaf is the ordinary \GroupClass{} theorem directly (with the
usual squared scale correction if it uses its own log-degree),
not another use of the present boundary. Absorb this fixed retained
composition in \(F_{\rm nat}\); it is independent of \(B\).

At a low boundary use the true physical partition and
Lemma~\ref{dr:boundary}. When a restriction of a terminal
asks about a clipped block string, pad that entire block with
a fresh blank outside the clipped set, align by the real root
witness and solve the new complete strings under the full block
stabilizer. Intersect the completed answer with the requested
subcoset on the original domain. Thus structural
invariants are required only for the full block stabilizers,
not the arbitrary internal groups of the boundary algorithm;
neither a previous answer for different strings nor a larger
auxiliary group is substituted.
For the low-boundary callback, use the full padded strings on the
actual block and apply the structural procedure to its \emph{full}
block stabilizer. Pull back its complete coset, and intersect it with
the actual requested restriction using two copies of the original
faithful domain. In particular a clipped group need not retain the
supported point-stabilizer image. No task on such a clipped group is
used to begin a new residual calculation on an expanded action.

\paragraph{The initial reduction.}
Write \(U=2+A+B+C+s\). Use the high residual \(R\) of \(G\) at
cutoff \(\eta k^2\) with \(\eta=U^{-c_4}\) for large absolute
\(c_4\). Use only the structural part of Proposition~\ref{cm:CRP}:
\(R\) is perfect, \(P=F(R)\) is nilpotent, \(T=R/P\) is covered
by the product of the natural perfect groups of the high
classical simple factors of \(\bar T=T/Z(T)\), and \(G/R\) has
mixed width \(h=O(\sqrt\eta\,k+\log(Ck+2))\). These
structural tests use the faithful original
domain: in particular, the natural cover after eliminating
the odd spin kernel is justified there, not on the auxiliary
letters. There are at most \(C/\eta\) high factors,
\(n_i\log q_i=O(Ak)\), \(n_i^2\log q_i\gg\eta k^2\);
hence \(\log q_i\le U^{O(1)}\) and \(n_i\ge k/U^{O(1)}\).
The structure operations and finite field computations take
\(2^{U^{O(1)}k}\) times polynomial input under this polynomial
floor: the exclusions of small alternating or linear actions
use the original order and degree and the high minimum indices
\(2^{k/U^{O(1)}}\). The natural cover and its section maps are
computed by the retained constructive group operations.

Use a low boundary on the \(R\)-orbits first. In the full set
stabilizer of \(X=Rx\), pass in one step to the
inner action on \(T\), using the outer and factor-permutation
bound \(U^{O(1)}\) on the log index. This group contains \(R\)
and has the actual inner map \(\pi\) onto \(\bar T\), extending
the residual map. An automorphism trivial modulo \(Z(T)\) is
trivial on \(T\) by perfection. In \(\pi(R_x)\) choose a
product \(\bar L\) of large split supported groups by the
classical frame bound and voluntary bounded exclusions.
Indeed \([\bar T:\pi(R_x)]\le |X|\le2^{Bk}\), so each support
omits \(O(Bk/(n_i\log q_i))\) axes, plus bounded orientation
data, and has dimension \(\Omega(n_i)\).
The subgroup and actual small-index coset action are explicit.
Compute the frames by traversal and test genuine containment.
For a space with a form choose a split complement and the extra
orientation vector where required by the classical frame lemma.
Pull back through \(\pi\) the chain of stabilizing one frame
entry at a time. Each index is at most \(q_i^{n_i+2}\) and
hence within the degree bound, including after central projection; pass to
\(G_2=\pi^{-1}(\bar L)\) through these induced-set partitions.
At stage \(G_i\) use the designated suborbit \(G_i x\),
ending at \(G_2 x\); induction from these actual suborbits
covers the old \(R\)-orbit, with no changed maps.
The total log index of this chain is \(U^{O(1)}k\).
The chain used here consists of the \emph{images of cumulative actual
frame stabilizers} in the retained natural covering product. Stabilize
the full next entry in the previous actual stabilizer and then
project; do not intersect separate stabilizers of projected entry
names in the central quotient. This gives the stated one-entry index
before projection, and its image index cannot increase. The last
image is precisely the prescribed \(\bar L\). At each induced-set
step retain the genuine surjection of the copies of the current
suborbit; overlaps in that surjection do not authorize differing
images of the same original letter.

If \(L\) is the supported perfect image upstairs in \(T\), then
\((G_2\cap R)/P=Z(T)L\). The image of \(G_2\cap R_x\) in this
quotient surjects modulo the center and consequently contains
\(L\) by taking commutators. Therefore the action of \(G_2\) on
the \(P\)-orbits in \(G_2x\) has width \(h\): the normal subgroup
\((G_2\cap R)'P\) fixes \(P x\), hence all its conjugate
\(P\)-orbits, and the remaining residual image is abelian.
Use a second low boundary on those orbits. On a full resulting
block stabilizer \(J\) we now have
\[
 P_J=J\cap P\ \text{transitive},\qquad
 \pi(J_x\cap R)=\bar L,\qquad (J\cap R)P/P\le Z(T)L .
\]
Descendants use these \emph{same} \(R,P\) and their maps, not new
residuals. If \(R=1\), the first low boundary is enough.

\paragraph{One primitive descent.}
On a nontrivial current orbit \(Y\) under \(J\), choose the
maximal proper block containing \(x\), and let \(m>1\) be the
number of translated blocks. The image \(D\) of \(P_J\) is
elementary abelian regular: a nontrivial characteristic
prime-torsion part of its center is transitive by primitivity,
hence regular; the centralizer of an abelian regular group is
itself. In particular \(D\) is an irreducible prime-field
module for the induced linear action. The abelian regular
image of \(P_J\) acts trivially on \(D\) by conjugation. The image of
\((J\cap R)'\) in \(T\) is \(L\), as above, and its action on
\(D\) factors through \(L\). Conjugation by \(J\) on \(L\) is
inner via \(\bar L\). If \(L\) acts trivially on \(D\), the
linear quotient is of width \(h\), since the remaining image
of the residual modulo \(P_J\) is abelian. When \(m\le 2^{c_0(A+C+1)k}\), use the assembly procedure
at the original scale. For larger \(m\) use the reduction
at the low boundary.

For the nontrivial \(L\)-action, the normal subgroup
\(S=(J\cap R)'\) of \(J\) has image \(L\) and acts through
that image, as just proved. The \(L\)-socle of \(D\) is nonzero:
a nonzero submodule of least dimension is simple. The socle is
\(J\)-invariant by normality, hence equals \(D\) by irreducibility.
Moreover for each \(g\in J\) the all-\(T\) inner cut gives an
\(\ell\in L\) inducing the same conjugation on \(L\).
The action of \(g\) on \(D\), composed with the inverse of that
of \(\ell\), centralizes \(L\). Thus each prime-field \(L\)-isotype
is \(J\)-invariant with no field, graph or factor motion.
Consequently \(D\cong M^a\) for one nontrivial simple prime type.

Write \(p\) for the prime of \(D\). Pull \(M\) back to the product of the actual universal classical
covers and extend the coefficient field. If a factor of defining
characteristic different from \(p\) acts nontrivially, its true
large \(\mathrm{SL}_r(Q)\) Levi has a nontrivial action of the
last-column subgroup: a nontrivial such subgroup has normal
closure the full perfect factor. The \(\mathrm{SL}_{r-1}(Q)\)
block moves any nontrivial character of the column group through
all its \(Q^{r-1}-1\) nontrivial characters. Their distinct
nonzero weight spaces already exceed \(Bk\) dimensions, since
\(r\gg k/U^{O(1)}\) at the standing floor. Thus these factors
act trivially.

In defining characteristic use Steinberg restriction and tensor
product and L\"ubeck's small-degree list
\cite[Theorems 2.2--2.3 and 5.1, Table 2]{short:Luebeck}.
The types are \(A,{}^2 A,B,C,D,{}^2 D\), with the actual natural
models; the supported chart for the form is split, using the quadratic
refinement for symplectic type in characteristic two. Odd
orthogonal type in characteristic two uses the symplectic model.
The retained ranks \(\gg k/U^{O(1)}\) exceed all bounded
exceptions, including rank 11 and the exceptional small-rank
covers, at the polynomial floor. A nonnatural nonzero digit
has quadratic dimension, and two active natural digits, within a
factor or across factors, multiply their dimensions. Both
exceed \(Bk\) at that same floor. Thus any nontrivial absolute
constituent is a single natural or dual field twist on one factor.

Let \(\mathbb F_q=\mathbb F_{p^f}\) be its matrix field.
The Frobenius orbit of its absolute type has size \(f\): the
restricted digit distinguishes the twists in split type. In the
unitary model, write \(f=2e\). Frobenius runs through \(e\)
natural digit types, then \(e\) dual digit types, since the
half-field Frobenius makes the Hermitian dual. These \(2e\)
types are all distinct. The image
algebra of a prime-simple module is a matrix algebra over its
finite endomorphism field. After scalar extension its simple
constituents occur once each, in the Frobenius orbit indexed by the
embeddings of that field. Hence \(\operatorname{End}_L(M)=\mathbb F_q\)
for the full matrix field, with
\[
        |M|=q^{n'},\qquad a n'\log q\le Bk .
\]

The size follows by counting the elements in dimension \(n'\)
over the endomorphism field. For the inequality, the regular
action of the direct sum of \(a\) such modules has degree at
most the number of letters of the auxiliary alphabet.
Construct a composition flag for the actual \(L\)-image:
in each successive quotient of \(D\), enumerate its nonzero
vectors, close each using the supplied generators, and take a span
of least nonzero dimension. That span is simple, by applying
the same rule to any of its nonzero submodules. The quotient
sizes are at most \(|D|\), the number of actual primitive blocks,
so these scans are polynomial in the explicit auxiliary domain.
Each \(J\)-motion is an \(L\)-motion followed by an element of
the actual commutant \(\operatorname{GL}_a(q)\). The former
fixes every \(L\)-submodule; the latter gives the flag orbit bound
\(q^{a^2}\), of log size \(U^{O(1)}\) so the index satisfies the original degree bound at the same threshold.

The flag stabilizer \(J'\) still contains \(P_J\)
and \((J_x\cap R)'\), which maps onto \(\bar L\); pass to it
by the induced-set comparison. Taking the distinguished block
as affine origin, pull the flag's invariant coset partitions on
the \(D\)-torsor back to \(Y\); each fanout is the retained
\(|M|\). Compare by assembly at the original scale. This uses the original
linear action and actual affine translations, not independent
origins on separate blocks.

In both cases continue in the full stabilizer of the selected
bottom block \(Y'\), of size \(|Y|/m\), in the attained \(J'\)
(or \(J\) in the branch without a flag), with the actual
transported \(x\). Its intersection with
\(P_J\) is transitive there and the point stabilizer
upstairs retains the image \(\bar L\). Thus the three displayed
conditions are preserved. At every step the subgroups, images
and invariant partitions are computed on the current action.

\paragraph{Cost.}
Normalize equality tables once; the work on each explicit
inflated set, table and permutation action after recompression
is \(2^{U^{O(1)}k\log(2+k)}\) times polynomial input. Initial
artificial fanouts have total log \(U^{O(1)}k\); true divisions
of sizes give total log fanout at most \(Bk\); additional flag
indices cost \(U^{O(1)}\) per primitive step, of which at most
\(Bk\). Expanding retained node costs as a sum of completed child
comparisons and one assembly at the original scale gives at most one retained
log-time toll on a path, not a product of solver times.
The auxiliary low boundaries are only the two initial ones
and at most \(B\) further branching steps on auxiliary domains, on genuine sets
of size at most \(2^{Bk}\), never an inflated set. Their log
overhead is \(O((B+2)(A+B+1)kh)\) plus the stated
\(U^{O(1)}k\log(2+k)\) overhead. Choose \(c_4,d,c\) so that
each fits within its fraction of \(k^2/s\), using the algorithm for \GroupClass{} at accuracy \(cs\), including retained
intersections on two copies of the faithful domain. Charge ideal-query tolls, where present, by the same tagged
node count. There are no new local settings independently
charged at each node.
Thus the only \GroupClass{}-group comparisons used at the leaves
are those already proved for the original faithful action. The
larger alphabet affects the number and sizes of the calls, while
the retained threshold still uses the original degree.

\section{Comparison over a kernel specified by relations}
\label{app:I}\label{short:extension-assembly}

Lemma~\ref{alg:extension} is the common conclusion for the two inputs
from Appendix~\ref{app:D}. In the padded case the normal-series
recursion supplies the quotient action. In the dense case the
site comparison supplies it directly. The common difficulty is
that a map surviving on the quotient may have many lifts through
the kernel. We need to test whether \emph{one} lift realizes all
the required identifications. We record the maps shared between
these tests along paths and use the height of the common prefix
to organize the recursion.

Recall the groups \(\Gamma\le\Gamma^\circ\) and their
kernels \(A_0\le B\) from Section~\ref{sec:affine}. The distinction
is needed whenever an earlier affine equation has to be imposed
on a new restriction. We first impose the relations specified by the input tables.
They include incidence, agreement and the local conditions
retained so far. In the appendices a \emph{literal} condition
is one specified by these relations on the given positions.
The remaining conditions prescribe the images of an ordered
list of affine points on the reference. We impose them in
order, preserving all earlier conditions at each step. A stationary step and an affine step along a path have
different tests for agreement. Their common feature is that
the projected answer always returns to the original reference.

Keep the original scale \(k\) and the dyadic accuracy \(x\).
Use \(\rho=\eta=c_Ax^{-3}\) for the input low groups,
the path parameter \(\alpha\asymp x^{-1/2}\), and \(\gamma=1/x\)
in the fine procedure. Let \(D_{\rm cut}\) be the original absolute
low-cut constant and choose \(C_{\rm test}>256D_{\rm cut}\).
On nonalternating simple sections the respective log-order bounds
are \(D_{\rm cut}\rho^2k^2\) for vertical-small groups,
\(D_{\rm cut}\gamma^2k^2\) at the fine cut, and
\(D_{\rm cut}\alpha^2k^2\) for the original stationary path
groups; keep the same alternating exclusion at \(\eta\).
For the physical star density and decrease use one number
\(\epsilon=c^\star_A\alpha^2\), with a fixed sufficiently small
positive dyadic \(c^\star_A\). The supported prime scalar at the
original large rank has \(h\gg_A\alpha^2 k\), by the actual
classical order/degree bounds on the constant-fraction support.
Its minimum proper-subgroup index has log \(\gg_A\alpha^2 k\);
the true minimal prime lift has no smaller index, since a proper
subgroup has proper scalar image. The same \(\epsilon\)
controls the density test and the decrease of \(\epsilon k\)
at a subset step. We use the term \emph{stationary} for the
order bound \(D_{\rm cut}\alpha^2 k^2\) on the indicated path groups.
The more generous bound \(M_*=C_{\rm test}\alpha^2 k^2\) is reserved
for intermediate comparisons. We specify separately when the action on
a set of orbits is trivial.

\subsection{The two field actions}
\label{short:extension-field-receipt}
Section~\ref{short:actual-field-receipt} constructs the field
action at each of the two entrances, independently on both
homogeneous sides. Its representation retains the earlier
exterior data, the retained rank bound and the inherited fixed
coordinates. The marked comparison uses the quotient
\(CL_i/A_i\) on the chosen part. The stationary comparison
uses the whole decorated pair action \(C^+L/A\).
Sections~\ref{ph:main} and~\ref{short:field-coverage} construct
the projections to earlier fields and perform the Hall reductions.
Section~\ref{short:physical-q-heredity} gives generators of the
relations in every required subgroup, preserving the root
displacement after the previous constraints have been imposed.
For the marked case use the averaging and support argument of
Section~\ref{short:field-coverage}. For \(D'/D_+\) in the
stationary case apply Section~\ref{short:q-private-width} on
the pair cover before returning to the prime field.
When the defining residual is trivial no such calculation
is needed.

\begin{lemma}[Extending a comparison through a normal kernel]
\label{alg:extension}
Let \(K\triangleleft E\) be supplied on a faithful retained domain,
where \(K\) is low at \((\rho,\eta)\) and is the full group of the
specified literal tuple set of allowed maps. The quotient map embeds
\(E/K\) in \(C\times L\), on supplied faithful retained domains, with \(C\)
\GroupClass{} and \(L\) low at the same cut. Use the two types of
input from Section~\ref{short:outer-handoff}, with the bounds of
Section~\ref{short:native-start-ledger}. In particular, the
\GroupClass{} log-order coefficient is polynomial in \(x\), and the
three initial bounds are at most \(2^{x^5}\).

The extension algorithm computes the complete comparison of
the strings in the given coset, with all preimages in the
original action. Its log cost is \(O_A(k^2/x)\), apart from
a polynomial in the input size. The required minimum scale
and the length of the parameter description are bounded by
\(2^{C_A x^6}\). A restriction of the quotient is imposed by
full preimage and preserves \(K\). Each step changing \(K\)
retains a full normal kernel described by its relations and the
corresponding data of Sections~\ref{short:extension-field-receipt}
and~\ref{short:actual-field-receipt}.
\end{lemma}

\begin{lemma}[The vertical kernel behind a stationary projection]
\label{rate:qkernel}
At the preceding entrances, the retained path expansion, actual
prefix products, literal envelopes and coefficient covers have low
kernel at the entering cut over the \GroupClass{}-coordinate \emph{alone}.
Stationary fixed-role readings of full automorphism groups need only
be stationary at the larger path cut.
\end{lemma}
\begin{proof}
At the root the kernel over \(C\) is an extension of a subgroup
of \(L\) by \(K\). The synchronized expansion is the unique action
specified by the original interpretation incidences
(Section~\ref{ex:paths}); an element at \GroupClass{} identity gains no
independent motion of a physical copy. Restrictions and quotient images
retaining the \GroupClass{}-coordinate preserve lowness. For an envelope
use the earlier system of relations as it stood before imposing
the affine point conditions on the reference. Imposing those
conditions here could shrink the group. The remaining
previous literal tests and projected narrowings are retained; their
top-identity group is a subgroup of the previous literal kernel.
Adjoining true top lifts contributes, at \GroupClass{} identity, only a
subgroup of the old low coordinate.

For a prefix product at \GroupClass{} identity map first to its reference,
forgetting just the pending old affine point clauses in the envelope.
This image is low by induction. In the kernel the indices moved
by the reference are fixed. At an open node also fix the projection
of its one actual extra pin, a low factor at \GroupClass{} identity since
it is a projected action of the earlier actual system. All now-fixed
copies contribute independent automorphisms in their own old low kernels,
or a subgroup of their product when further conditions are still
present. This controls the full copy-permutation kernel, not just
automorphisms after disregarding the indices. Returned products restrict or
project these groups. All extra local anchors, frame packets, links,
and maps in the active-kernel comparisons are projections of the
actual displaying actions; at fixed reference and indices their
\GroupClass{}-identity kernel lies in a product of those projections.
They add no freely chosen stationary permutations.

There is one extra step for a coefficient \emph{witness} cover.
The linear \(X\) of Section~\ref{short:coefficient-remainder} may
itself have stationary width. Before taking compatible pairs,
replace it by an actual permutation supplement to its module
kernel using Section~\ref{cm:Frattini}. The supplement has the same
full linear image and nilpotent kernel, and the genuine permutation
subquotient flag restricts to it. Use one such chart model per actual
orbit of coefficient roles, identifying each role with its representative
by a genuine occurrence map. For a physical map, express its
transported matrix in these source and destination charts, and require
the witness map in the copy to have exactly that matrix. Construct
the lift in the genuine supplement by the word procedure of
Section~\ref{short:coefficient-witness-lifts}, including its full
module kernel. These independent witness coordinates never replace the
first, physical group \(A\). Choose one lift per generator on the
disjoint transported copies and adjoin each independent nilpotent
kernel; they generate the whole compatible cover. Treat a
representative the same way and restore the full preimage. This gives
low kernels even over a coalesced stationary
alphabet, without asserting that the alphabet is fine-low.
Subsequent field copies and subquotients preserve the flag.
At the designated fixed-role projections the stationary bound
\(D_{\rm cut}\alpha^2k^2\) comes from the actual sections of the
stationary alphabets in Section~\ref{ex:paths} (built at
\(u=\alpha\)), and successive kernels on their whole maps at the
fixed parents. In a product the next
such image is a subgroup of the product of the actual parent
automorphism images; the section bounds persist by the induced
series of these groups. A covector reading at a fixed covector
has scalar coefficient. A merely medium local comparison is not
by itself such a stationary image.
\end{proof}

\begin{proof}[Proof of Lemma~\ref{alg:extension}]
Induct on the shared-prefix height, with the same-height task
order and finite decreases specified below.

\paragraph{Which covers are formed.}
The marked translation dispatch computes the actual \(R,Z,T^+\),
transported \GroupClass{} marker actions, and the stable terms of the derived series of
the genuine marker stabilizers on that top. The augmented dispatch
computes the real \(T^+\)-orbits and the actual decorated-star
stabilizer. Both compute \(B,A_0\), the spaces of original generator
displacements, the indicated support subspaces and their sum
\(D_+\), and solve the actual subset comparisons. To compute the stable term of the derived series of a
subgroup, iterate the commutator subgroup operation until the
order stops decreasing. This calculation requires no search
for a minimal cover. The preferred Hall/field and prime covers
of the unwound proof presentation, their virtual zero ratio covers,
and the many relative supported subcovers used to prove row generation
and width are structural proof objects. Their genuine transport
is proved, but the solver does not enumerate those proof objects or
turn all their augmented/virtual records into an independently
permutable input. In particular the program does not form a minimal
lift per hypothetical record in the private row or width proofs,
or claim the actual solvable-core, coefficient supplement or
fixed-frame procedures need any extra minimality.

For the singleton companion first take the real preserving preimage
on the original joint permutation cover with its actual stipulated
scalar map. Construct the indicated minimal lift by
Lemma~\ref{short:constructive-minimal-cover}. When transferring its
cycles with the paired \(p\)-kernel bound, use one Sylow in
the preimage of the whole prescribed cycle group as in
Section~\ref{short:prime-transfer}, testing its paired image.
For the later ordered return use the nested pair of
Section~\ref{short:compatible-field-prime-pair} in the real
preserving product, taking a normalizer only for a retained
true vertical Sylow required in that set of allowed maps, not for an
older proof choice. The normalizer and actual
generator corrections are those of Section~\ref{cm:Frattini}.
No preferred proof lift is recovered from the smaller true group
by assuming an envelope equality, and there is no implementation
search for the proof-only lifts at each earlier relative restriction.

The paid actual permutation domain of such a call has size at most
\(2^{bk}\), including the indicated existing auxiliary budget.
Thus the constructive step costs \(O_A(bk)\) in the logarithm,
apart from an absolute polynomial in the explicit input. The calls
are only at the already paid actual compared role, or the actual
single ordered return. Count them with the local explicit table
completions, not once per proof relative restriction. This is a
fixed polynomial factor in paid actual size, no new shared level,
no larger width or retained cutoff and no assumption of full field
coverage. If a rotation lift is already given by the computed
preimage, no minimalization is needed just to reproduce that data.

\paragraph{Enter at an actual family.}
The padded ordinary call uses its original literal \(K\), and the
dense call keeps the named sites, slots and actual literal fixed-site
kernel of Section~\ref{sec:short-driver}. Use the same \(x\) on their
respective original scales; the dense scale is
\(\widehat k=c_0(t+1)k_q=O_A(K_{\rm graph})\).
Build Section~\ref{ex:paths}'s synchronized paths on one
\emph{original} transitive family at a time before restrictions,
and compute its exact comparison before continuing to another.
Within a current task keep \emph{all} its designated active positions,
even if later restrictions split it into orbits. Neither a
successful restriction nor the auxiliary domain replaces the
original full literal coloring group in this construction.

At shared height \(s\), the state and the three task entries are
exactly those of Section~\ref{ex:state}. Retain one true reference
and its earlier point predicates, each on the domain left by its
predecessors. At a fresh literal subproblem omit those point tests
only when its literal comparison requires it, keeping the same
attained top and true single and paired observation images with
actual whole endpoint and path maps. In computing these narrowings,
the true projections are read from the \emph{attained} action;
they are not unsolved independent local witnesses. At identity
top use all permitted tuples of actual maps; adjoin genuine top
lifts. Use \(A_0=\ker h\) in the true reference and \(B=\ker h\)
in the envelope. Lemma~\ref{rate:qkernel} applies to both and to
the actual witness covers. A fixed role can have a stationary
medium action, so use the true two-diagonal comparison or
addressed medium comparison (Proposition~\ref{rate:mediumpositions})
on the fixed pair or the table, not on a free list of
maps. Fine-only cases use the fine solvers. Give blanks their
own occupancy when needed. Compute both homogeneous sides and
crosses at every used table.
The addressed medium resolver uses the same star recursion only
in its medium mode, whose terminal is the generated-kernel
extension, not this literal extension. Its affine leaves have
an actual fine second coordinate and join their completed slots
by the \GroupClass{}-by-fine operation; they do not call the larger
addressed medium resolver. Thus this terminalization is separate
from the shared-height induction.
At shared height zero there is only the genuine top reading;
the fixed-role tests and the stationary refinements below are
the base, with no shorter map-equality recursion. An empty
query returns the entire set of allowed maps.

\paragraph{Translation at shared height \(s\).}
Start this routine only when \(B\) acts linearly trivially on
the tested grade, with genuine readout \(d\) on the actual
prime coefficient \(p\). Take
\(D=d(A_0)^\perp\) and \(D'=d(B)^\perp\).
Use the selected defining-\(p\) residual \(R\) of the actual
\GroupClass{}-projection at the heavy cutoff, with
\(Z=O_p(R)\), \(\mathcal R\) its pure preimage, and \(T^+\)
the preimage of \(Z\), keeping all active positions \(I\).
There are exactly these cases:
\begin{itemize}
\item If \(R=1\), put \(D_+=0\). There is no physical producer.
The old affine remainder and any opposite-core test at the
actual fixed slot are still required.
\item If \(R/Z\) moves on \(I/T^+\), do the actual outer
factor-permutation split only for this marked projection.
In each twisted set of allowed maps use the full transported ordered marker
lists \(F\), including the prescribed covectors and refinements,
and the sets \(J_F=\{y\in I:\operatorname{term}(\operatorname{Stab}_{R/Z}F)
\text{ fixes }T^+y\}\), where \(\operatorname{term}\) is the stable term of the derived series. This includes stationary positions that satisfy the
test. The producing assertion gives
\(\sum_F D'[J_F]=D'\); check this rank equality on the measured
spaces. The marked child test pins its true tuple and destination,
not independently selected images at different positions.
\item If \(R/Z\) fixes \(I/T^+\), use the decorated
augmented stars \(J_x^+\) of Section~\ref{short:field-coverage}.
For the decorated pin \(x^*\), set \(L_x^+=(T^+)_{x^*}\)
and compare \(|T^+y|/|L_x^+y|\) with \(2^{\epsilon k}\) at each
bare \(y\), retaining every qualifying actual occurrence.
The proof uses the entire \(T^+\)-orbit and true augmented pair
action. Its width is on the real \(D'/D_+\),
\(D_+=\sum_x D'[J_x^+]\), not on a hypothetical product of
marginal translation images. If the coefficient prime changes,
reselect its own defining part. An older opposite-prime probe
remains a retained literal reading, not a new physical producer.
\end{itemize}
Each subset solves the original zero condition restricted to its
positions with the \emph{entire} prescribed \(h\) and actual
added pins. It is a literal child, not a copy of the earlier
sequence of affine point tests. Form the completed subset tables before
imposing them by Lemma~\ref{ex:P}, on one true reference.
Section~\ref{short:boundary}'s elimination identity says their
joint projected condition is exactly zero on \(D_+\), and leaves
the true \(A_0\) available. Forget only temporary choices.
Undo each outer twist and merge complete answers; preserve any
marks that are exterior in the next imposed condition.
For the separate originally medium-only entry \(B=A_0\) on
the unaltered cosets and use the whole affine quotient via
Proposition~\ref{rate:mediumextension}; this is not an instruction
to delete existing earlier predicates after a general physical
restriction happens to make \(R=1\).

In the attained fiber the remaining dual direction is \(D/D_+\),
with its ordered exact sequence
\[
 0\longrightarrow D'/D_+\longrightarrow D/D_+
           \longrightarrow D/D'\longrightarrow 0 .
\]
Within each genuine branch these are the spaces frozen before
merging its completed subset answers, restricted to the attained
set of allowed maps, not denominators recomputed from one selected witness.
The marked first term is zero, the augmented first term has the
proved field width on the actual pair cover, and in the trivial
case there is no tested heavy defining component. The last term
uses the old ordered predicates of Section~\ref{short:ordered-weight},
with their actual birth induction in Section~\ref{short:ordered-clause-inheritance}.
Use one common prescribed later prime scalar and the projected
preserving domains on both terms; Section~\ref{short:prime-transfer}
does not assert extension of an arbitrary prime lift to the full
field. Coprime character spaces are exact on this sequence.
On the quotient by \(d(A_0)\) use the fixed evaluations and
whole-map preimages of Section~\ref{short:literal-shared-return},
with the actual coefficient witnesses, applying the retained prime
filtration only at the genuine singleton comparison. For the trivial vertical
type compare through the true top; for the other types remove
the joint isotype translations before the singleton fixed-role
mixed comparison. The completed evaluation maps constrain the
same \(h\), and span the tested grade. Correct the actual entering
\(A_0\)-coset after these grade corrections: lift the destination
displacement of the coset representative and each source
generator's discrepancy on its own side, and adjoin the exact
translation kernel. Return the literal zero equations on the
entering group and all preimages. A smaller literal fiber is
not a new initial directed path.

\paragraph{Whole maps and shared linear readings.}
After shorter-prefix calls and the translation routine are available,
the prefix and nilpotent-blind comparisons of
Section~\ref{short:prefix-glue} impose the actual central grades
and pair marks. At a local-map task first intersect the actual legal
tables and impose \(A_i\mathcal L\) by the blind comparison. If
\(A_i\) lies in the legal automorphisms, the role is finished; otherwise
take its transported critical chief section and the proper next
enlarged table, witnessed strict by a genuine \(A_0\)-lift not
in it. On an elementary section process the current irreducible
grade. With linearly trivial \(A_0\) its retained nilpotent
ambiguity is prime to the coefficient characteristic by normal
irreducibility; the packet comparison of
Section~\ref{short:affine-packets} reduces to actual anchored
translation tests. If \(A_0\) acts nontrivially, use the anchored
active-kernel packets there with both actual exterior readings.
Their \(p'\)-claim is in the \emph{unpinned} inertia centralizer
after the paired narrowing, not on the unqualified envelope.
Strict tightening restarts on the smaller permanent table and
its new irreducible quotient; otherwise unique packet fixed
points and the joint translation correction finish the
grade. Nonabelian sections use Section~\ref{short:nonabelian-chief}:
transport the prescribed projection type, then the proper-anchor
or full-image link tests, weak arrival correction and common
inner preimages. Nontrivial holonomy leads to a strict necessary
table refinement, not to rejection. Keep actual attained links
and both homogeneous sides before projecting pins.

The shared-linear task at \((i,j)\) combines all requirements over
the one common map at \(i\), then uses the local-map solver at
\(i\), with strictly smaller task type at this height. The offset
map at \(j\) remains an actual separate reading. The general
local solver is not used to implement an anchored packet at the
same role; those are the lower blind, paired or translation tests.
For already aligned affine maps compare all covectors of their
actual difference. Thus the three tasks give the final literal
string comparison, including the dummy stationary level where
needed.

\paragraph{Termination, correctness and cost.}
Prefix calls for the next map equality decrease the shared height;
at height zero their higher tests have no such children. At fixed
height, translation uses only lower prefix calls and its own literal
subset continuations. The common potential for both cases in Section~\ref{short:field-coverage}
gives at most \(O_A(\alpha^{-2})\) nested subset continuations
along one fixed translation run at this height, after a possible
first marked step, simultaneously for all retained sites. This
keeps the coefficient characteristic, trial cutoff, literal entrance
and actual \GroupClass{} reference. Successive completed grades on the
true attained set of allowed maps cost additively on their fixed domains, not
as additional private tiers or nested temporary domains. Each
projection's fixed-role comparisons use the prescribed
medium/\GroupClass{} procedures, without re-entering the general
same-height local solver. Within the remaining task order, each
same-domain restart strictly reduces the group, a
permanent legal table or an untested grade. Each such chain has
polynomially many completed transitions on its explicit domains;
temporary products are projected away, not used as moving domains.

At \(H=O_A(\sqrt{x})\) shared heights use the charged ordered visits
of Section~\ref{short:field-coverage}. A new private template is born
only after its actual completed producing projection; reuse stays
on its old pre-zero boundary. Repeated same-height refinements,
completed anchors and central grades are not separate levels of the recursion. Pay the true hidden copy populations by the disjoint
product and prefix bounds there. Using the two field constructions in Section~\ref{short:actual-field-receipt},
the producing logarithmic path sum is \(O_A(x^6)\) by
Section~\ref{short:ledger}; the independent opening reserve of
Section~\ref{short:native-start-ledger} enters once. The largest
installed coefficient is \(b\le 2^{O_A(x^6)}\).
For the path cost let \(P\) bound the retained choice
coefficient and \(u_j\le b\) the length of the ordered
list at a fresh node. Its prefix nodes, required pairs and copy
indices have log count \(O_A((P(1+u_j)+\log(2+u_j))k)\).
On this designated product a new hidden point gains its copy
index, not an arbitrary tuple of old hidden points. Thus the
old log-degree coefficient plus this new log-count coefficient
bounds the next hidden one. Temporary square/linear domains
return a recompressed coset, not their degree as a new active set.
Strict order/table/grade chains use fixed domains and have one
continuation. Their log length is polynomial in \(2+x+b\) times
\(k\log(2+k)\). A path has polynomially many genuine nested
locations (the \(H\) heights, the \(O_A(\alpha^{-2})\) subset
steps at a height and the fixed tier order); hence the logarithm
of the total ordinary node and arithmetic overhead is at most
\(\operatorname{poly}_A(2+x+b)k\log(2+k)\). The active retained
addresses use absolute fixed powers of the original degree, not these hidden products.
The occupied and affine leaves use the fine, \GroupClass{} and
medium costs of Sections~\ref{short:compact-core},
\ref{short:auxiliary-boundary} and
Lemmas~\ref{rate:mediumtime},~\ref{rate:mediumthreshold}. In
particular no width or \GroupClass{} profile uses an installed
coefficient as its degree on the retained domain. A fixed increase in the
exponent constant of the \(k\)-floor absorbs this subquadratic
overhead and the setting lengths: use common maxima and integral
rounding, not a guessed transcript of hidden witnesses. Charged
leaves add their largest log charge to the log node count.

Each operation uses the specified kernel, transports and full preimages.
A comparison between the two objects is empty exactly when a necessary condition
fails for the entire family or every branch of a cover is empty.
Self-comparisons have their own original domains and use the same
construction. We count both members of each pair separately, so their
cost is included even when there is no map between the objects. The reconstruction
rules in Section~\ref{short:exact-state-returns} now give all the required
maps and generators.
\end{proof}

\subsection{Paths in the original permutation action}
\label{short:native-paths}\label{ex:paths}

Let \(E\) act on a retained set of size at most \(2^{Ak}\), with
original literal normal subgroup \(K_0\) low at the fine cut.
Use the intermediate cut \(u\) in this construction
(\(u=\alpha\) for the measured extension). We take one frozen
transitive \(E\)-orbit at a time. The paths on it are built
before other comparisons narrow the action; a later
restriction is not declared to be a new full literal normal kernel.

\paragraph{Subdivide stationary and moving levels.}
On the current transitive quotient, call an invariant
equivalence inside the original \(K_0\)-orbits stationary if
each class stabilizer induces a low action on its class. The
join of two such equivalences is stationary: join their
class edges, and in a connected component use the increasing
balls about \(x\). The stabilizer of a ball pointwise acts on
the next shell as a subgroup of a product of the two kinds
of local class actions. Thus the \(E_x\)-action is low. The
component stabilizer is \((K_0)_B E_x\), since \(B\) is a
block contained in a \(K_0\)-orbit. Its remaining action is
again low. Subrelations are stationary by restriction.
Testing the invariant equivalence generated by each pair and
joining the successful ones therefore finds the greatest
stationary equivalence \(P\).

If \(P\) is not the original orbit relation, select a minimal
coarser invariant equivalence still inside the original
\(K_0\)-orbits. The induced action
\(G_w\) on the \(P\)-classes within one new class \(w\) is
primitive and not low: a finer block would transport to all
classes, and the kernel on \(P\)-classes is low. The image
\(N_w\) from \(K_0\) is transitive, normal and low. If a
minimal normal subgroup \(T^a\) of \(G_w\) were nonabelian
it would be transitive. It lies in \(N_w\) or centralizes
it, in the latter case semiregular of size at most the
degree on the retained domain. Either makes \(T\) low. The minimum-index sum \eqref{as:product}
applied to its transitive action gives \(a=O_A(k)\).
The centralizer of
the transitive \(T^a\) is semiregular. Modulo it the inner
factors, solvable outer groups, and permutation of
\(O_A(k)\) factors would all be low, making \(G_w\) low.
Therefore the minimal normal group \(V\) is elementary
abelian and regular, and is contained in \(N_w\) (its
centralizer is itself). Choose an origin. We have
\[
             G_w=V\rtimes C_1,\qquad N_w=V\rtimes M,
             \qquad M\triangleleft C_1 ,
\]
where \(C_1\) and \(M\) are the stabilizers of the chosen origin
in the two groups. The decompositions follow from the common
regular normal subgroup. Normality of the second stabilizer in
the first follows by intersecting with the normal subgroup
\(N_w\). Primitivity gives irreducibility of \(C_1\), and
\(M\) is low by inheritance. Continue on the classes \(w\). This produces alternating stationary and
affine levels, with trivial steps allowed. If \(V=\mathbb F_p^d\),
\[
 c_Au^2k^2<d^2\log p,\qquad d\log p\le Ak,\qquad
 \sum_{\text{levels}}\log |V|\le Ak .
\]
The first inequality follows because the section above the
order threshold must occur in the linear part, whose order is
at most \(p^{d^2}\). The second uses the degree bound for the
regular action. The third uses that the product of the numbers
of children along a path is bounded by the original orbit size.
Each affine level therefore consumes at least a constant times
\(uk\) in logarithmic degree, by taking a square root in the
first inequality and using that the prime is at least two.
Thus there are \(O_A(u^{-1})\) affine levels and
\(\log p=O_A(u^{-2})\) at each. All equivalences, spaces and
maps are computed by their generators, regular translations
and actual bases on the explicit orbit.

\paragraph{Simultaneous small tags, not independent linear maps.}
Irreducibility gives \(O_p(C_1)=1\). By the linear component theorem, Lemma~\ref{cm:PM}, its nontrivial high residual \(R\) is a central
product of the indicated quasisimple factors. The low normal
\(M\) centralizes it: \([R,M]\le R\cap M\le Z(R)\), so
perfection kills the commutators. The simple \(R\)-types in
\(V\) are conjugate and their images are not low (otherwise
the product image of \(R\) would be low).
For a type of multiplicity \(b_i\) and dimension \(m_i\)
over its commuting field \(\mathbb F_{p^{f_i}}\), put
\(v_i=b_i f_i m_i\log p\). Then
\[
 f_i m_i^2\log p>c_Au^2k^2,\qquad
 b_i^2 f_i\log p\le \frac{v_i^2}{c_Au^2k^2}.
\]
The first bound compares the order of the image above the
threshold with the order of the full linear group over the
commuting field. For the second, square the definition of
\(v_i\) and divide by the quantity on the left of the first
inequality, using its lower bound.
These give \(\log|\!M|\le O_A(u^{-2})\); in fact the sum of
the logarithms of all such tag orders on one path has this
bound, since the \(v_i\)'s across its levels sum to at most
\(Ak\). This is a bound on the true commutants, not on
arbitrary independent hidden configurations.

Choose charts from one reference parent in a \(K_0\)-orbit
by actual \(K_0\)-transports. Over a given top map \(g\)
all resulting linear maps between those parents lie in the
same right \(M\)-coset, transporting \(M\) by conjugation.
Each \(a\ne1\) in \(M\) acts nontrivially on a genuine
commutant block \(M_{b_i}(\mathbb F_{p^{f_i}})\).
On the corresponding original isotype, its displacement
has prime-field rank at least \(f_i m_i\): the rank over
the commuting field of its multiplicity matrix minus one
is at least one. Since \(f_i m_i\log p\le Ak\) and
\(f_i m_i^2\log p\gg_A u^2 k^2\), we have
\(m_i\gg_A u^2 k\). Thus its fixed fraction on the \emph{actual}
direction space is at most \(p^{-c_Au^2 k}\), uniformly
over nonidentity \(a\). The union bound with
\(\log|M|=O_A(u^{-2})\) supplies a free vector at
\(k\ge C_A(1+u^{-1})^4\), a polynomial floor.
Use all their \(M\)-orbits as labels
\(j\), with fixed representatives \(s_j\). Over a top map
there is exactly one linear coset element \(\ell\) sending
\(s_j\) to \(s_{gj}\); these choices compose by uniqueness.
Duplicate a root by these labels for its affine levels, and
insert the stationary tag \(a\in M\) before the corresponding
affine child. For the original child \(v\) use \(u_0=av\).
Writing \(L,t\) for its old linear and translation parts, the
actual expanded action is
\[
             a'=\ell aL^{-1},\qquad u_0'=\ell u_0+a't .
\]
The first equation makes the change of coordinates commute
with the prescribed linear action. Applying the new tag to
the old affine image and substituting this first equation gives
the second.
Thus the affine linear part is a top action, and a single
child image with its actual parent and top determines the
whole affine map. Vertical motions on it are translations.
Root duplication costs at most \(\prod |V|\) and tags at
most \(2^{O_A(u^{-2})}\); the faithful degree remains an
absolute power at the floor. Interpret the old letters by
\(v=a^{-1}u_0\), keep their original tuple colors at identity
top and impose equality of every actual shared interpretation.
The displayed equations with those incidences are exactly the
unique expansion of the entering action, not a product of
unrelated automorphism groups. This supplies the path input of the
three literal comparison tasks.

\subsection{Transporting the allowed maps under changes of coordinates}
\label{short:actual-cross-chart-start}

The input specifies the two automorphism groups separately.
If there are allowed maps between the objects, we are given
one such map \(c\). All the allowed maps then form a coset.
Additional conditions may eliminate every map in this coset.
We obtain \(c\) from the preceding test on the roles or from
the preimage calculation in the quotient. Neither calculation
uses the condition still to be tested. Even when there is no
map between the objects, each automorphism group remains
available for the comparison on its own side. In the literal entry of
Lemma~\ref{alg:extension} each candidate map intertwines the two original
normal literal kernels. An arbitrary new restriction inside such a
kernel is not licensed by this change of chart.

\paragraph{Restoring a normalization.}
Let $G_i$ be the candidate automorphisms at side $i$, and write a
nonempty set of allowed maps from $0$ to $1$ as $cG_0=G_1c$. Suppose the
normalizing tests are transported to the other side, with automorphism
groups $N_i\le G_i$ and set $N_{01}$ of maps between the objects. To compute an
image on a specified joint reading, suppose every map $a$ can
be right-corrected into the normalized set of allowed maps by an automorphism fixing
the \emph{entire} specified reading (not its separate
marginals). Then the image is unchanged. To compare a query,
the corresponding condition is that the correcting subgroup
$Q_i\le G_i$ consists of true source query automorphisms. If
every candidate map can be corrected by $Q_i$, or just every
genuine solution can be so corrected, the resulting full answers
are
\[
 \mathcal S_{01}=(\mathcal S_{01}\cap N_{01})Q_0,
 \qquad
 \mathcal S_{ii}=\langle\mathcal S_{ii}\cap N_i,Q_i\rangle.
\]
Indeed multiply a genuine solution by its source correction
and multiply back; composing a normalized cross with any source
solution stays a solution. When only a joint image was compared,
take its entire inverse image in the original set of allowed maps, using the
original joint kernel from the supplied actions. These
identities also show why a negative comparison between the two objects says
nothing about completion of either homogeneous answer.

\paragraph{Restrictions on $W$.}
Use the groups and charts at the current step of
Section~\ref{dr:stars}, with its actual $L/B=\prod_a S_a$.
For each orbit of chart indices in the given groupoid choose
one reference index $a_*$ and genuine maps $r_a:a_*\to a$
to the other indices. Obtain these by traversal of the actual
generator moves on the indices and, for a nonempty set of allowed maps,
the supplied coset representative. If a particular axis pair is required,
first take its actual stabilizer coset, as in the star comparison;
an unavailable axis move is not an abstract chart isomorphism.
In these coordinates the matrix-chart map of $g:a\to b$ is
\[
              r_b^{-1}\theta_a(g)r_a\in F_{a_*}.
\]
In this formula the $r_a$ denote the induced genuine chart
maps. The displayed maps compose. The full supplement
constructed in Section~\ref{dr:small}, intersected with
$F_{a_*}$, covers the exact outer image of $F_{a_*}$:
a full-supplement representative of the outer class of
$f\in F_{a_*}$ differs from $f$ by an inner, and all inners
are in $F_{a_*}$. Thus the test that the displayed map is in
$W_{a_*}$ defines a subgroupoid. It does not assert that two
independently chosen charts of isomorphic simple groups have
compatible identity or outer labels.

For an actual $g$, choose on each index one allowed $W$-map
in its own outer class, and take the required source inner
ratio. It is the \emph{one whole tuple} of these ratios that
is lifted in $L\twoheadrightarrow\prod_a S_a$. The pure
factor lifts exist in this quotient; no assertion of
independent lifts in any earlier, already restricted, set of allowed maps is
used. For data blind to $L$, these corrections fix the whole
queried data and old parent. In the invisible cut take them
inside the joint kernel. At the no-link cut take the
whole-query source correctors of the star proof instead: each
has the required pure inner image, so the product of the
required corrections has the prescribed joint image and still
fixes the whole query. At a lower cut of a later controller
use the actual lower group with its image on the whole tag and
parent reading. Its kernel still covers the full product of
the selected high factors: the quotient of that product by
the image of this normal kernel is a quotient of the low
reading group, so a nontrivial quotient would retain a selected
simple factor. This applies on each successively attained
lower domain, not on separately computed tag marginals.

Correct the generators by these ratios to generate the normalized
image modulo $L$. Its full kernel in $L$ is the preimage of
$\prod_a(W_a\cap S_a)$ and is generated by $B$ and its lifted
factor generators. For a set of allowed maps between the objects correct its actual
representative the same way. The turn of one chart by an outer
map is handled by transporting its reference and this whole
coset, not by attempting to remove the turn by an inner. To
express the normalization literally, on each real chart domain
color all ordered tuples of length one more than the chosen
$W$-base by their $W$-orbit labels, using $r_a$ to read the
labels in the reference domain. A map preserving these
colors agrees with the action of a single allowed element of $W$ on the base;
that map is unique there. Applying the color test to the
base with each extra point forces it on the entire chart. Pull
back by the genuine decoder on the original coordinates. This
uses the bounded bases of
Section~\ref{short:physical-entry-bases}, not all maps of a
new permutable alphabet. The strict cuts repeat on the actual
remaining groups; an earlier completed computation retains
its own chart and its original full preimage. This proves the
joint-image preservation and the stated recovery of the whole
solution groups at the $W$-normalizations, not a claim that
the normalized group itself already contains every original
kernel element.

\paragraph{The two sides of the stationary/affine paths.}
In a nonempty root set of allowed maps, form the partitions of
Section~\ref{ex:paths} on one source, and transport them by the
admitted coset representative. This does not choose a query
answer. Every other candidate map differs from that representative
by an original automorphism; the partitions are invariant under these
automorphisms. Thus this gives the same family of relations on the
target for every coset representative. Greatest stationary
relations transport because their block actions are isomorphic.
At a minimal coarsening arbitrary deterministic choice on the
source is permissible, but one must transport that choice;
independently minimizing again on the target need not give the
same relation. Both homogeneous actions preserve these
transported relations, independently of any set of isomorphisms.
Keep these original paths, including when later histories or
cuts split an orbit. Carried, completed paths are not rebuilt
using a new kernel inferred just from a projected group.

Here is the tag calculation allowing different coordinate choices
on these same paths. At each affine parent the regular elementary
abelian group $V$ is the unique minimal normal subgroup of its
actual primitive group $G_w$: it centralizes only itself in that
permutation action, and a different minimal normal subgroup would
centralize it by trivial intersection. Every genuine map on the
transported block systems therefore conjugates these translation
groups, preserving their prime and the induced prime-field affine
structure. For an original normal-kernel orbit $I$ of parents,
choose the charts on both sides by genuine $K_0$ transports $k_w$
from their reference parents to $w\in I$, where $K_0$ is the
original normal kernel of Section~\ref{ex:paths}. Identify the
directions with $V_I$ using these transports. The linear part of
the reference-parent kernel is
$M_I$. If $e$ is an actual map over a top map $g$ and
$w\in I$, then $k_{ew}^{-1}ek_w$ sends the source reference
parent to the target reference parent. For another choice of
parent and map over $g$, the ratio of these two maps fixes
the source reference parent and belongs to the original
kernel. Therefore the full set of linear readings is exactly
one coset $L M_I=M_{gI}L$; all members occur by the
reference stabilizer. This computation uses the full top
map and the indicated old domain. It is not equality of the
joint map image of a further restricted set of allowed maps with the product
of the resulting local cosets.

The freeness estimate in Section~\ref{ex:paths} is a property
of every actual affine step, not of a chosen target direction.
Indeed the nonlow linear group has an actual defining residual
by Lemma~\ref{cm:PM}: its noncomponent log order is
$O_A(k\log(2+k))$ on the retained direction space and is below
the path cut; the total order of the linear group already
excludes an alternating section above the inherited degree
cut. The low kernel $M_I$ centralizes this residual.
The nontrivial rational isotypes are conjugate and their images
are nonlow; the displayed isotype bounds there give
$\log|M_I|=O_A(u^{-2})$ and fixed fraction at most
$p^{-c_Au^2k}$ for each nonidentity of $M_I$. At the actual
floor their sum is less than one. Find all free orbits by
traversal of the actual direction set; no preferred target
vector is required. Transport all the orbits $j$. In the
linear coset there is a unique $\ell_{g,I,j}$ sending the
chosen representative $s_j$ to $s_{gj}$, and these choices
compose. The old child is interpreted as $v=a^{-1}u_0$;
if its old affine map is $v\mapsto Lv+t$, the unique
formula on its displayed tag and coordinate is
\[
     a_{\rm new}=\ell_{g,I,j}aL^{-1},\qquad
     (u_0)_{\rm new}=\ell_{g,I,j}u_0+a_{\rm new}t .
\]
The first equation is forced by matching the linear parts
in the two coordinates. The second results from applying the
new tag to both the linear and translation terms.
It gives the stipulated original affine map on every
interpretation. The atom of data here is an original parent
and its child reading, not an arbitrary new tuple of maps.

For clarity the two tag presentations also admit a direct
change of coordinates. On the same transported affine spaces
let the old-to-new coordinates be $v\mapsto A_wv+t_w$;
fix $A_I$ at one parent. The linear part of every original
kernel transport belongs to the corresponding displayed $M$
in either convention. Comparing one such transport shows
$M_I'=A_I M_I A_I^{-1}$ and $A_w A_I^{-1}\in M_I'$.
The label $j$ then corresponds to $j'=[A_I s_j]$. Let
$C_{I,j}$ be the unique element of $A_I M_I$ taking $s_j$
to the newly chosen representative $s_{j'}'$. The coordinate
change at the displayed parent is
\[
        (j,a,u_0)\longmapsto
        (j',\,b,\,C_{I,j}u_0+b t_w),\qquad
                       b=C_{I,j}aA_w^{-1}\in M_I' .
\]
The new linear representatives satisfy
$\ell'_{g,I,j'}=C_{gI,gj}\ell_{g,I,j}C_{I,j}^{-1}$ by
the coset rule and uniqueness on the same free vector. The
coordinate change therefore intertwines the actions and
preserves the interpretation $v=a^{-1}u_0$ in its new
coordinates. Transport all subsequent role and history tests
along these very charts. On the entire path use the same
calculation at each actual affine parent; at stationary
parents use their carried whole maps. Impose the original
literal tests at top identity on their interpreted old
operands, the tag formulas with the corresponding real parent
maps, and the sharing of every actual interpretation. A
preserving map then restricts to an old map by the original
set of allowed maps, and the formulas give its unique lift on every displayed
copy. Thus these tests recognize exactly the expanded old
kernel. The same holds on true
preimages of restrictions. In particular no extra kernel
permuting copies was counted and no element of the original
kernel was lost. Generator maps and actual incidences suffice;
the cost is on the same retained expanded degree proved in
Section~\ref{ex:paths}.

\paragraph{Transporting the candidates at visible sites.}
For this dense admission apply the preceding two-side chart
operations to the pre-identification set of allowed maps already built in
Section~\ref{short:visible-site-host}, with the identical old
\(U\) and actual top group in \GroupClass{}. Its full local charts are inputs, not
completed shared-\(U\) maps. Keep all pending incidences, slot and
later raw tests, and every independent comparison. Neither a prepared
compatible cross nor a private-\(U\) pointwise stabilizer is needed.
Section~\ref{short:dense-stage-executable} pays for the local
preparation and any separately required rooted trial once.

\paragraph{Detecting a heavy start after a restriction.}
At a producing trace, compute the \GroupClass{}-projection of the
\emph{current whole} actual joint top, including its earlier
transported readings, not a product of factored chart images.
By Proposition~\ref{cm:CRP} the selected defining part is
intrinsic. Any nontrivial quotient of it contains a selected
simple factor: modulo the image of the $p$-core and center
it is a quotient of the actual simple product, and otherwise
it is solvable and trivial by perfection. For a joint top
$G\le C'\times L'$ with attained projections, the map
$L'\to C'/\{c:(c,1)\in G\}$ is well-defined and onto, by
using a genuine preimage of each element of $L'$. Hence the
absence of those factors from the actual other coordinate
implies $R\times1\le G$, by the order or valuation cutoff of
Section~\ref{short:field-coverage}. Compute the full inverse
images of $R\times1$ and $O_p(R)\times1$ in the genuine
envelope. They are normal here because the selected residual
and its $p$-core are characteristic in the \GroupClass{}-projection.
On its original joint public reading the trivial,
moving, and stationary cases are exhaustive: if $R\ne1$,
compute the $T^+$-orbits and test whether the indicated
generators move one of them. Artifacts of chart choice cannot
create or delete a producer. For maps between two objects the actual
transport conjugates these constructions; when no map between the objects is allowed, we compute them separately on the two sides.
This proves the startup and trigger at each legal history. It
does not assert that the later row or pair-width conclusion
follows from a detector, or change its separate field, rank,
stationarity and earlier-return hypotheses.

\subsection{The comparison state and its three tasks}
\label{ex:state}

An occurrence has a side, a bare address and its designated
local readings. Its maps carry whole actual maps with the
indicated higher coordinates, not only the images of their
endpoints. A completed pair table contains the two automorphism groups,
cosets of maps between the objects and actual preimages. At a fixed pair, use one
top map and a bounded tuple of whole local maps on a disjoint
retained union of their indicated alphabets, with their sorts.
A linear action read there can be carried by generator maps
and its exact kernel; no new faithful small representation of
a quotient is asserted. The low or retained mixed occupied
solvers impose all the map conditions on the same
permutation. Each occurrence includes its position.
If a comparison involves an action on an auxiliary list on one
primitive domain, project only the stipulated higher operation
and keep subsidiary fixed-list tests on the original coordinates.
A large list never becomes a low-width domain.

The attained group and shared action are
\[
 \Gamma\longrightarrow\Lambda\longrightarrow G\le C\times L .
\]
Here \(G\) is the actual top action, and \(h\in\Lambda\)
includes \(g\in G\) and the full maps on the specified family
\(Y\) of paths through height \(s\), with all ancestors.
A stationary map is the entire alphabet map; given the
parent and linear part, one actual child image specifies the
whole affine map. Bare addresses omit those maps; \(|Y|\)
counts physical parents, not choices or qualified copies.
Copies requiring common motion retain the same designation.
Write \(V=\ker(\Gamma\to G)\) and
\(A_0=\ker(\Gamma\to\Lambda)\). An occurrence \(i\) is a
bare parent with bounded extra qualifiers transported through
the higher data. At top identity its decorated kernel is
obtained by successive actual kernels: whole stationary
alphabet maps and child translations, followed by the local
reading. This makes it subnormal in \(V\), also for fixed
tuples by intersection. A bare stationary point stabilizer
alone need not be subnormal.

The induction parameter is the height of the shared prefix.
Creating auxiliary copies does not change it. We describe the
three tasks below. In the reduction, a shared linear map is
handled through local maps, whose elementary abelian factors
in turn give affine equations.
\begin{description}
\item[Local maps.]
At every indicated occurrence, require its map tuple
\((g,i\to i',x_i)\) to be in its actual legal table.
This includes equality of two whole stationary alphabet maps
at the same occurrence. Literal string comparison uses colors
at the terminal occurrence, adding a dummy stationary step if needed.
\item[Affine equations.]
At the prescribed points the local maps induce a
linear part \(m\) and offset \(d\) on a direct sum of the
transported coefficient spaces over a prime field. The
offset satisfies \(d(ba)=d(b)+m(b)d(a)\) by composition,
including the permutation of the summands in the linear part.
Require \(d=0\), the condition for preserving the chosen origins.
In a translation test the whole shared-identity kernel
\(B\) of the literal envelope acts linearly trivially.
Other tasks require this only of the true kernel \(A_0\),
or of neither. For equality of affine maps with known common
linear part, test the difference of their translations at
all covectors of the actual direction space, using their
transported dual action. No low-width linear endpoint is inferred.
\item[Shared linear map.]
Allow one extra immediate sibling \(j\). The common map
\(m_{ij}\) is read from the one whole tuple
\((g,i\to i',x_i)\) for all siblings over \(i\).
An offset may depend on a further actual map at \((i,j)\).
Enforce all sibling requirements over that same linear
reading and actual endpoint maps before calling the
local-map comparison at \(i\).
\end{description}
Process separate invariant coefficient characteristics
successively in the attained set of allowed maps.

At \(g=1\), the literal tests recognize the full physical
action by the actual sorts, parent incidence, bounded ordered
tuple colors, equality of interpreted physical copies, and
whole local map predicates. The affine translation
rule at top identity is checked on pairs of children; use
all transported choices of the reading child. For a
nonidentity top map use one actual lift and this whole
kernel. Keep one true reference carrying any earlier ordered
affine predicates on their own actual domains and attained
actions. Other witnesses are completed literal comparisons
without new independent copies of those predicates.
Once an earlier comparison has completed, retain its achieved
condition and preimage rather than asserting that the
projected group itself is recognized by a new bounded-arity
presentation. The witnessed conjunction of Section~\ref{short:prefix-glue}
and the literal envelope of Section~\ref{short:boundary} use
this same reference and all its original dependency domains.

\section{Shared maps and local constraints}
\label{app:J}\label{ph:main}

The prefix projection in Lemma~\ref{ex:P} combines the local answers
of Appendix~\ref{app:I}. The condition it imposes has a specific
order of quantifiers. There must be one map on the shared data,
and for each occurrence there must be a witness over that map.
In particular, we can choose the witnesses independently only
after identifying all the maps that they share.

We work on the reference and its literal envelope, omitting precisely
the earlier point predicates described in Appendix~\ref{app:N}.
Let \(T\) be the kernel on the top action and let \(B\) be its
normal subgroup fixing the \emph{whole} shared action. At a
translation test the linear action of \(B\) is trivial on the
grade under consideration. We use the homomorphism and row space
\begin{equation}\label{ph:measured}
 d:B\longrightarrow M=\bigoplus_{i\in I} M_i,\qquad
              D'=d(B)^\perp .
\end{equation}
Here the direct sum groups outputs by their indices, and the
annihilator consists of the linear forms that vanish on all
permitted changes. The displacement map is additive on \(B\)
by the affine composition law and is equivariant under transport
of the reference. If only a subset of the outputs is retained,
a linear form on that subset kills the projected image exactly
when its extension by zero kills the original image. Thus we
restrict the \emph{support} of the rows of \(D'\).

Read the original bare letters, addressed children, parent
and qualifier incidences, and the designated whole maps.
A map value is not a new bare alphabet; a needed covector
is a genuine letter. A copied child keeps its own true
reference. The joint literal recognition at top identity
and the ordered old point tests are those of
Section~\ref{short:boundary}, with equality across the
actual copies.

\subsection{Hall subgroups and the translation image}
\label{ph:central}
Use (L2)--(L3) on the full preimage of the specified scalar
(Section~\ref{short:field-observation-tower}). The marked
semicut uses its indicated point lift and Hall part on \(T\);
the augmented pair uses \(T^+\) and \(C^+\), with the actual
\GroupClass{} \(p\)-core retained. Keep the original top-identity
group \(K=C\cap B\le T\) using the \(C\) of that port.
The augmented marker comparison still uses the full \(T^+\)-classes.

\begin{lemma}[Literal centralizer]\label{ph:quot}
Use the \(A\)-orbits on the genuine bare records and letters,
with whole stationary maps at their indicated parents. The
simultaneous projected tests give a faithful literal presentation
of \(C\); imposing the same shared identity gives exactly \(K\).
The output is the actual \(d(K)=d(B)^A\) in the invariant
output module. Bare orbit size cannot increase and a stationary
reading of a quotient stabilizer is a section of the original
stationary reading on an actual old stabilizer.
\end{lemma}
\begin{proof}
Apply the one-orbit lifting and ordered-pair Sylow argument
of Section~\ref{short:coprime}, also to the disjoint union of
children tagged by their actual parents. Thus a quotient
candidate has a unique lift on each old orbit, agrees with the
actual simultaneous witnesses on the original tests, and is in
the recognized \(T\) before the Sylow condition is used. A
stationary alphabet at an orbit of parents is the orbit set of
this tagged union; equivalently it is the \(A_i\)-orbit set on
the alphabet of an old representative \(i\). Its whole map is
one of the prescribed readings, not an ordering of marginal
images. In particular a genuine joint tuple orbit is never
replaced by the product of its marginal orbit sets.

The invariant coefficient at the orbit of \(i\) is
\(M_i^{A_i}\) by evaluation and transport. Its readout is the
original joint readout at \(i\) lifted by the same uniqueness.
The fixed-preimage argument gives \(d(K)=d(B)^A\)
for the whole joint image. In the augmented case the actual
synchronized pair calculation in Section~\ref{short:field-coverage}
fixes all measured data by \(A\), giving the stronger equality
\(d(K)=d(B)\) there. It is \(C\cap B\) that realizes this
image, not intersection with a group whose only top constraint
is membership over the \GroupClass{} \(p\)-core.

Finally any element fixing a quotient parent can be adjusted
by \(A\) to fix an old representative, using one simultaneous
path representative for a joint reading. The preimage doing so
still surjects onto the quotient stabilizer, hence its stable term of the derived series maps onto the quotient's stable term of the derived series. For a
path take successive kernels of the already fixed readings
before applying this argument at the next parent. The
quotient actions on its stationary maps and invariant
coefficients are sections of the old fixed-parent actions.
This proves the asserted low-action transfer without any
bound on the orbit set of whole maps.
\end{proof}

\subsection{Records at the first field comparison}
\label{ph:source}
For this paragraph write \(\Gamma\to\operatorname{SL}_h(q)\)
for the actual field \(p\)-cover just constructed, \(P\) for
its whole \(p\)-kernel, and \(N=K\le P\) for the homogeneous
solution group. They need not be equal. At the marked producer
use \(CL_1/A\) with the indicated stabilizer at the measured
summand;
at the augmented producer use the same full decorated
\(\Pi^+\)-pair action and \(C^+\) as above. The producer of
this field group is the current high defining component and
its earlier preimage, as proved in
Section~\ref{short:field-coverage}. At medium-only or
nonproducing states this construction is not called. The outer augmented
width uses \(m_0\), the measured individual mover count
on the genuine \(T^+\)-orbit records in the whole pair
cover. It is not the refined raw-only mover count after
choosing a smaller \(CH_1\) and freezing old headings.

\begin{definition}[Physical tests]\label{ph:plant}
Use two transported lists. For records, observe bare endpoints
and the designated whole stationary maps. Bijections passing
the literal bounded tests are precisely the actions of \(N\).
For output positions \(x\), fixed as positions by \(N\),
use the transported abelian \(p\)-groups \(\mathcal A_x\)
and the actual homomorphism
\(\delta:N\to\bigoplus_x\mathcal A_x\), read by the same
joint tests, including alternatives and their equality.
The termwise row theorem needs the following further
conditions: a bounded ordinary mark on each position,
stationary thin kernel orbit on the complement of the
mark, trivial action of the perfect stabilizer on its
stationary maps, and a thin action on its coefficients
(stationary for the first measured output). Marks are
transported with all allowed choices. Adding an equal
copy imposes equality on the projected map.
\end{definition}

To make the arity absolute without changing the group,
encode a bounded or addressed long clause by its
\emph{one ordered packet} of actual operands. Its destination
is determined by the destinations of those operands; its
alphabet is the disjoint union of their old alphabets tagged
by ordinal and reader mode. Retain the binary incidence
with every operand, requiring both the indicated destination
and equality of its whole map, and impose the old test on
the resulting joint packet map. Thus every old solution
extends uniquely and a passing packet assignment yields the
same original group, same \(\delta\), and same kernel
identities. For a tested pair or alternative reading use the
corresponding simultaneous packets. Do not put a new identity
on an entire packet when only an old part was fixed, and do
not recast a true old joint kernel predicate as separate
translatable slots. After the Hall quotient use actual
simultaneous images of the old operands, as in
Lemma~\ref{ph:quot}. Packet coordinates are proof data,
not an instruction to enumerate a new orbit domain.

\paragraph{Size of the packets on the retained domain.}
Apply the actual one-packet address argument of
Section~\ref{short:literal-packet-entropy}. It proves
\eqref{short:whole-cover-packet-entropy} on the original whole
cover with the genuine observed predicates, before using a
vertical orbit or the Hall quotient. The ordinary raw packet
has its genuine operands and original slot tests. An arbitrary
new prime-only analytic mask is not an inherited literal record.

For clarity this entropy bound implies the needed thin
input directly. The stabilizer of a bare packet has
scalar index at most its orbit size, so the supported
small-index frame argument in Section~\ref{short:field-coverage}
gives a completion with \(O(\log|\Gamma z|/(h\log q))\)
axes, with prescribed columns also retained. Off this
frame the point stabilizer covers the complementary
scalar. For \(P_j\) in the original lower exponent-\(p\)
series, the grades of its \(P\)-orbit are
\[
             (P_j P_z)/(P_{j+1}P_z),\qquad P_z=P\cap\Gamma_z .
\]
They are elementary with total prime dimension
\(\log_p|Pz|\). The marked stabilizer acts through the
scalar on each grade, by \([P,P_j]\le P_{j+1}\).
On the original large support this dimension is below
the quadratic threshold of the stable simple list of
Section~\ref{short:old-kernel}; its signed Hom calculation
splits every elementary extension of those three types.
Each moving copy has prime dimension \(f\) times the
complementary \(q\)-rank, for \(q=p^f\). At the high
margin \(h\log q\ge c_A k\sqrt{z/x}\), \(z=\log_2(2q)\),
both the original mark and the moving count are
\(O_A(x/\sqrt z)\). Bounded reader arity gives the
same order for the formal common-mark allowance.
The potential extra stationary grades contribute no
moving axes.

Apply the observation-tower lemma at the fixed parent
of every tagged reading in its true prefix order. As proved
there, invisibility returns to the original stipulated
perfect stabilizer by normal generation, even if a temporary
common paired refinement was needed. This is only initial room,
not one new ordinary mark per tagged map. Scalar coefficients
at fixed evaluations are already fixed, and Lemma~\ref{ph:quot}
gives the same conclusion on the quotient. Smaller supports
inherit the original grades and stabilizers. This verifies the
row input, not bounded termwise support of its annihilator.

\paragraph{Short bases for the original entries.}\label{short:physical-entry-bases}
In the procedure using a supplement the decoded letters are the
actual proper nontrivial stabilizers of nonfixed simple
labels. The small supplement \(W\le F\le\operatorname{Aut}(S)\)
used for the literal cut, where \(S\le F\), is the one
from the natural chart, not an arbitrary supplement.
With form parameter \(q\) (matrix field \(q^2\) for unitary
type), \(|W|\le q^{100}\): for linear or unitary type
there is one entry of order at most \(q-1\) or \(q+1\)
and at most \(2f\) field/graph choices up to an absolute
factor; in symplectic type there are only a common
multiplier and field maps; in orthogonal type all
additional linear choices are on the one hyperbolic
pair plus anisotropic remainder (dimension at most
four), with just a common multiplier on the remaining
half and field maps of period at most \(2f\).
Projectivization and restriction to \(F\) can only
reduce these counts.

Fix one inner orbit of decoded letters. A nonidentity
\(w\in W\) not preserving it has no fixed letters
there. Otherwise \(G=\langle S,w\rangle\) acts faithfully:
the kernel misses \(S\), which acts nontrivially by
simplicity on the orbit of a proper nontrivial subgroup,
and its centralizer in \(\operatorname{Aut}(S)\) is trivial.
A maximal overgroup of a point stabilizer cannot contain
\(S\), by inner transitivity. The orbit therefore maps
with equal fibers to its faithful primitive coset action.
The Liebeck--Saxl fixed-point-ratio bound, as stated in
Guralnick and Kantor~\cite[Theorem~2.3]{GK}, bounds the fixed
fraction by \(4/(3q)\)
in the stable classical ranks here. Thus 202 independent
letters in that orbit have probability at most
\((|W|-1)q^{-101}<1\) of any nontrivial common stabilizer.
Use all base-plus-one tuple tests in the literal
\(W\)-orbit cut; a base and one further letter force
one element of \(W\) acting on the entire decoded list. A base may
also be found by constant-length enumeration on that
retained list. No equivariant base choice or artificial
regular alphabet is used. The fixed-length decoders
and bounded lists in the original cuts preserve
absolute arity; the dense tuple-vertex route retains its
actual degree and bounded incidence tests. This proves
the original-entry arity fact used in the packet bound.

\subsection{Computing the prefix product and its stationary refinements}
\label{short:prefix-glue}

\begin{lemma}[Prefix projection]\label{ex:P}
For completed map tables of the actual indexed comparisons,
impose the condition
\begin{equation}\label{ex:project}
 \text{one shared map } h \text{ admits a witness at every indexed destination.}
\end{equation}
It reduces to higher-group occupied tests, actual group
operations, and strictly shorter shared-height comparisons:
zero difference of affine shifts with common linear part,
or equality of a pair of actual stationary maps at one
earlier parent with an immediate sibling qualifier.
Only the final reference uses the old affine point tests.
\end{lemma}
\begin{proof}
Each leaf stores an exact local map table over its original
coordinates, including both homogeneous sides and the crosses.
The required answer is a single reference motion \(h\) with a
permitted witness at every transported index. Reveal each index
by addresses in order, and each address by its root and children.
Compute each prefix-pair table from its completed children.
At an internal node use the literal reference; only the final
merge uses the true reference with its earlier ordered affine point tests. If an extra map will be shared, include it at all places
that will share it. Removing a temporary designation means
projecting the completed answer, not erasing its proof tests.

Make the immediate siblings move through the higher action.
Top labels already do. At an affine parent prescribe one real
child image; checking and trying its alternatives has retained
size and determines the action on all children from the known
linear part. At a stationary parent include its whole
map in the higher coordinate instead; its action on its
alphabet is low at a fixed address, and only its specified
projection on the disjoint union of the coordinates is
used. Do not enumerate permutations of a stationary alphabet.
Compare the resulting projected occupied table on the true
higher action and take its exact preimage. Over that achieved
motion form the product of the reference and the genuine
child maps as in Section~\ref{short:boundary}. At nonidentity
it permutes the children with their maps, not independently
inside a list of fixed copies.

Suppose the common motion has been imposed through height
\(a<s\). At every occupied \(a\)-parent and immediate sibling
impose equality of its next map with that of the reference.
For an affine child subtract the two translations under the
known common linear map; its zero test is at height \(a\)
and can be given by all covectors. For a stationary child
the ordered pair of actual whole maps is the local tuple,
and the legal map table is equality, again at height \(a\).
These are the two strictly shorter comparisons. The current
completed coset is exactly the product over the now achieved
common motion, so no child motion is guessed independently
at a later prefix. At height \(s\) impose the true reference.
A table blind to the entire shared-identity kernel \(B\)
can be tested in the literal envelope and projected in this
way: two lifts over the same \(h\) in that envelope cannot
differ on it. Blindness merely to \(A_0\) does not prove this.

The product is literal at top identity: store the reference
and each copy's old alphabets, actual copy incidences, local
literal relations, interpretations and equality of the
specified complete maps. At an attained state take the actual
top image; at top identity impose the sibling/reference
equalities separately on the appropriate fixed pair of
physical path domains, using their low comparison and
keeping preimages, then adjoin the attained true top lifts.
At identity, a genuine affine-origin pin uses one child;
a stationary equality uses actual maps. Apply the true
single/pair narrowings on these domains as in the entrance
state. Old affine point tests stay on the one reference and
their old slots and domains. Active parents are the
unreplicated reference ancestors. A new sibling, including
the next letter of an old ordered marker list, is one extra
retained qualifier; other fixed maps use disjoint unions.
Hidden counts of old copies are population charges, not
new active arity. This also proves preservation of the
literal envelope after a successful projection.

\end{proof}

\paragraph{Why the remaining discrepancy is nilpotent.}
We use the following subnormal observation. If \(H\to U\)
is onto and each of a family of subnormal subgroups of \(H\)
maps onto \(U\), their intersection maps onto a subgroup
containing \(\gamma_\infty(U)\), the last lower central term.
Enlarge the family by its conjugates. Induct modulo a
minimal normal subgroup \(Z\) in the kernel; write \(H_i\)
for the family and \(J=\bigcap_i H_iZ\). The image of \(J\)
contains \(\gamma_\infty(U)\) by induction. For elementary
abelian \(Z\), restriction of its simple \(H\)-module along
each subnormal chain is semisimple by successive Clifford
theory. Therefore
\([Z,H_i]=[Z,H_i,\ldots,H_i]\le Z\cap H_i\), and \(H_i\)
is normal in \(H_iZ\). The quotient \(J/\bigcap H_i\)
embeds equivariantly in \(\bigoplus_i Z/(Z\cap H_i)\).
Over an orbit of indices this is a quotient of induction
from \(H_i\), which acts trivially on its summand. In a
normal step, restriction of such an induction is a sum of
conjugates, and restriction of a simple constituent is one
orbit of simple types. Induct along a subnormal chain using
exactness of induction. Every simple constituent thus has
an \(H_i\)-fixed vector for one \(i\); if it factors through
\(U\), that constituent is trivial. Hence successive
commutation with \(U\) kills
\(\pi(J)/\pi(\bigcap H_i)\), while
\([\gamma_\infty(U),U]=\gamma_\infty(U)\).
For nonabelian \(Z\), a direct product of simple factors,
\(Z\cap H_i\) consists of some pure factors. An omitted
factor cannot be permuted by \(H_i\), since its commutator
would have a nontrivial entry in that omitted factor. It
is centralized by \(H_i\): at its first omission
down a subnormal chain the commutators lie both in the
omitted factor and in the intersection with the next group.
For \(j\in J\), the action on every factor omitted somewhere
is inner, by writing \(j\in H_iZ\) at that omission.
One \(Z\)-element corrects all these inner actions together.
The corrected \(j\) lies in every \(H_i\), since the
remaining \(Z\)-entries at an omitted factor must be central
and hence trivial. This proves the observation.

At an actual endpoint \(i\) let \(A_i,B_i\) be the images
of \(A_0,B\) and \(F_i\) its true automorphism group including the
higher map. In the vertical decorated stabilizer
take the preimage of \(B_i\). Fixing each one complete
shared path gives subnormal subgroups there, still
surjecting onto \(B_i\) by its joint narrowing with \(i\).
Their intersection has image \(A_i\). The observation
gives \(B_i/A_i\) nilpotent.

\paragraph{Guard on bounded frame actions.}
A small letter action or a list of solvable chief factors
does not prove nilpotence of the acting group. Use the
actual nilpotent quotient just proved, or check the
claimed central series on the generators and its exact
kernel. For example an elementary coefficient whose
true shared-identity action is trivial uses a quotient
of \(B_i/A_i\). Its image is nilpotent; if that image
is normal in the full irreducible inertia group, its
characteristic Sylow \(p\)-subgroup fixes a nonzero
subspace in characteristic \(p\), hence acts trivially.
This is the prime-to-\(p\) guard, not an inference from
the sizes of the individual composition factors.

If a separate bounded \(p\)-action is present on an
actual local frame, keep its true projection on the
at most \(2M\) named letters of the one or two indicated
frames, with \(M\) the maximum actual frame size in that
comparison. To remove this action work on the exact kernel,
with a true preimage for each retained action; do not
enumerate a free permutation group on those letters
or silently treat a point stabilizer as the kernel.
For a needed correcting Sylow, use an actual normal
subgroup \(N\) in the allowed acting group (intersect with the
frame kernel if it is now fixed). For one
\(P\in{\rm Syl}_p(N)\) in this group, the Frattini argument gives
the actual projection of the normalizer,
\(H=N N_H(P)\). This supplies a lift, not a reason
to discard the other \(N\)-motions in the returned coset.
No Sylow subgroup is assumed normal just from its
order or its action on a bounded frame. In a weak
anchored frame comparison the retained data are exactly
the top, decorated anchor, named packets, and specified
tail-frame action; the terminal whole map is retained
only when the comparison actually specifies it.
These are the local irreducibility and anchored-frame
guards used in the translation and link steps, respectively.

\paragraph{Actual local equality on a central grade.}
For a legal table \(\mathcal L\) suppose a transported
\(F_i\)-normal subgroup \(C_i\le B_i\) lies in the
legal automorphisms and \(B_i/C_i\) is nilpotent. First impose
the larger table \(B\mathcal L\) by prefix projection; it
is blind to \(B\). Descend in a transported chief series
between \(C_i\) and \(B_i\) under \(F_i\). Each elementary
grade \(N_i=U_i/W_i\) is central in \(B_i/W_i\):
its nonzero intersection with the center is invariant under
the automorphism group. From \(U\mathcal L\) to \(W\mathcal L\),
take a legal \(y\) for the current candidate map \(x\) with
\(xy^{-1}\in U\). Its discrepancy in \(N\), modulo the
image of the legal destination automorphisms there, is independent
of \(y\) and is zero exactly for \(W\mathcal L\).
Composition gives the affine law by conjugation through the
candidate maps. At shared identity this conjugation is
trivial on the central grade, so the comparison is the
genuine translation test. Every attained congruence is a
literal condition on its original automorphism projection, not an
unresolved witness search. This proves in particular the
case of a table blind to \(A_0\) by taking \(C_i=A_i\).

For shared additional marks combine the actual pair tags
before comparing them. At a prefix merge first share \(h\).
Let \(m^j,m^0\) be the readings on the immediate sibling
and the node reference at \(i\), with \(A_i\) invisible on
them. The discrepancy \(\Delta=m^j(m^0)^{-1}\) belongs
to the genuine nilpotent \(m(B_i)\), since both are in the
same original envelope with the same \(h\). On each
successive elementary central grade,
\[
         \Delta(ba)=\Delta(b)\,m^0(b)\Delta(a)m^0(b)^{-1}.
\]
Expand both readings on the product and substitute the
definition of the discrepancy in each factor. The intervening
reference maps conjugate the first discrepancy, giving the
displayed identity.
The action is read on the reference tuple at \(i\) alone,
and is trivial at shared identity on that grade. Thus
one translation comparison on \((i,j)\) applies, with
one actual immediate sibling, not a second independently
moving bare parent. Completing the central grades shares
the entire marks; all conditions remain literal on return.

\subsection{Lifting affine answers to the shared action}
\label{short:literal-shared-return}

\begin{lemma}[Independent rational translations]\label{ex:indep}
Use the prime coefficient field throughout. Let a vertical group
\(U\) act affinely on a semisimple linear module \(M\) with
rational \(U\)-isotypes \(M_\lambda\). Write \(\rho\) for the
linear action and \(d(ba)=d(b)+\rho(b)d(a)\) for the offset.
Suppose the kernels \(L_\lambda\) of the rational isotypes have
equal index, and let
\[
 L_0=\bigcap_\lambda L_\lambda,\qquad
 W_\lambda=\operatorname{pr}_\lambda d(L_\lambda).
\]
Then \(d(L_0)=\bigoplus_\lambda W_\lambda\).
\end{lemma}
\begin{proof}
The simultaneous translation image \(d(L_0)\) is an invariant
prime-field subspace, so splits into the rational isotypes.
On \(L_\lambda\) the \(\lambda\)-offset is an additive
homomorphism equivariant for conjugation by \(U\).
If its image on \(L_0\) does not fill \(W_\lambda\), take a
nonzero simple quotient after removing that image. Intersect
successively with the other \(L_\mu\). The images remain
invariant, so there is a first drop from the whole simple
quotient to zero. Commuting the preceding intersection with
\(L_\mu\) lands in the new intersection, so \(L_\mu\) acts
trivially on the simple quotient. The latter has type
\(\lambda\), hence kernel \(L_\lambda\). The indices are
equal, forcing \(L_\mu=L_\lambda\) and contradicting the drop.
\end{proof}

\begin{lemma}[Offset-free fixed evaluations]\label{ex:fixed}
Suppose the offsets on one rational isotype vanish on its
linear kernel. For \(N\) subnormal in \(U\), the offsets
on \(N\) vanish when evaluated on its fixed dual vectors.
\end{lemma}
\begin{proof}
At a normal restriction, Clifford theory gives a semisimple
restriction of the simple type and a single conjugacy orbit
of types, whose kernels have equal index. The common kernel
has zero offset. Lemma~\ref{ex:indep} then gives zero projected
offset on every new kernel. Continue down the subnormal
chain in each rational type separately. On the final trivial
types every offset is zero. This proves the assertion on
the fixed dual space. The proof neither uses exactness of
modular fixed spaces nor splits over an extension field
before doing the translation calculation.
\end{proof}

\begin{lemma}[Spanning by decorated evaluations]\label{ex:detect}
On a semisimple subquotient \(Z\) of the actual raw dual,
at top identity use the decorated kernel \(N_i\) at each
specified occurrence, including all its transported qualifiers.
Then \(Z=\sum_i Z^{N_i}\).
\end{lemma}
\begin{proof}
Each \(N_i\) is subnormal in the vertical group \(U\).
At each stationary step fix the entire named alphabet map
and take its actual kernel. At an affine step the parent
and previous maps are fixed and the action on children is
by translations, so fixing its indicated child is a kernel.
Finally take the kernel of the local linear map.
At a fixed tuple intersect the corresponding subnormal
chains. This remains subnormal upon restriction to the
set of allowed maps and in an allowed image. A bare point
stabilizer at a stationary step is not used.

On an orbit of occurrences the raw module is induced from
the coefficient representation at its occurrence stabilizer.
Its \(N_i\) acts trivially on that local representation,
so this induced module is a quotient of a sum of copies
of \(\operatorname{Ind}_{N_i}^{U}1\). Every simple
constituent of this induction has a nonzero \(N_i\)-fixed
space: for one normal inclusion the restriction of an induced
simple is a sum of transported copies; the restriction of
any simple constituent upstairs is a full conjugacy orbit
and therefore contains the original inducing type. Iterate
by exactness of induction along the subnormal chain, applying
this observation to simple constituents at each stage.
In \(Z\), each simple summand thus contains a nonzero vector
in one \(Z^{N_i}\). Their sum is invariant because the
occurrences are genuinely transported, so the sum contains
every such summand.
\end{proof}

\paragraph{The exact algorithmic return.}
In the current attained affine fiber let \(U\) be the kernel
of the actual top map on the shared reading \(h\). On the
\(U\)-socle of its dual choose one full orbit of rational
isotypes under the homogeneous set of allowed maps. Compare its dual
first. On trivial type remove the actual translations
\(d(U)\), and compare through the true top. Otherwise the
conjugate rational types have equal kernel indices; remove
their one simultaneous translation image by
Lemma~\ref{ex:indep}. Each surviving nonzero isotype still has
its original kernel and now has zero offset on it. On the
retained dual space use the fixed evaluations of
Lemmas~\ref{ex:fixed} and \ref{ex:detect}. Only after this
joint translation correction may one split fields for the
individual retained comparisons. For example over \(\F_4\),
the two absolute characters \(\zeta,\zeta^2\) of \(C_3\)
can carry the invariant additive graph \((z,z^2)\); the
translation image need not split across them. They are one
rational type over \(\F_2\).

A prescribed occurrence map records the actual top,
destination, decorated path and its local linear map.
Two parallel lifts of this exact whole reading differ by
the tested kernel \(N_i\) on the appropriate side and have
the same evaluation, including offset. Use the actual
local-map preimages as stationary coordinates and the real
coefficient witness flags. Invoke
Proposition~\ref{rate:mixedmedium} only at this fixed role,
or at the genuine top in the trivial case, with the fine
or stationary-medium guards of the prepared set of allowed maps. No
retained two-coordinate presentation of the whole shared
movement is inferred. At a prescribed shared-linear query
first impose the sibling requirements over the same
linear reading at the indicated occurrence, with their
individually required endpoint maps. Do not infer their
offsets from that linear reading alone.

\paragraph{The fixed-role blind join.}\label{short:fixed-role-blind-join}
First combine the completed sibling evaluations at each specified role
by the fixed-role implicit or medium occupied comparisons of
Section~\ref{ex:state}, on their projected cosets over the same
\((g,x_i,\text{required reading})\); retain the original preimages.
If their table is blind to \(B\), impose it by Lemma~\ref{ex:P}.
In the prime-to-\(p\) packet remainder the resulting table
\(\mathcal Q\) need only be blind to \(A_0\).
Freeze the actual \(A_i,B_i\) at the narrowed reference for this join.
On a fixed decorated role the true and literal whole automorphism images
on \((g,i,x_i)\) are the same \(F_i\).
Thus \(A_i\) and \(B_i\) are normal images of the respective
shared-identity kernels restricted to their own role stabilizers;
\(A_0\) need not be normal in the enlarged envelope.
The paired narrowing gives \(B_i/A_i\) nilpotent.
On a nonempty entry with representative \(r\) and destination legal
automorphism group \(L\), the \(B\)-saturation is \((B_{i'}L)r\), formed
by adjoining generators of the actual fixed-role image of \(B\).
This saturation is \(B\)-blind and is imposed by
Lemma~\ref{ex:P} over the whole original \(h\).

Choose a chief series between \(A_i\) and \(B_i\) under \(F_i\)
and transport it along the allowed maps. Descend from \(B\mathcal Q\)
to \(A\mathcal Q=\mathcal Q\) through its factors \(U_i/W_i\).
Each is elementary abelian and central in \(B_i/W_i\) because
nonzero normal layers meet the center of this nilpotent quotient,
and the intersection is invariant under the local automorphisms.
For a candidate \(x=u y\) with \(y\) legal and \(u\in U_{i'}\),
read the class of \(u=xy^{-1}\) in
\[
 (U_{i'}/W_{i'})/((U_{i'}\cap\mathcal Q_{i'i'})W_{i'}/W_{i'}).
\]
Another legal choice changes only the denominator.
Legal transports carry the denominator, and conjugation by \(u\)
is identity on the elementary grade. Multiplication adds the
classes with the actual conjugation through the reference, and
zero is exactly \(W\mathcal Q\). Retain each attained congruence
literally on the same original readings: every subsequent literal
lift at shared identity projects into the frozen \(B_i\), and its
linear action on the next grade is trivial.
Use the lower translation test with the same full \(h\), on both
homogeneous sides even if the cross is empty. Its remainder reads
only \(B\)-blind paths and local linear maps, with strictly shorter
prefix comparisons as in Section~\ref{short:literal-shared-return}.
Thus the dependence on height is strict even when the current grade
has nontrivial prime-to-\(p\) symmetries. The span makes the completed evaluations jointly sufficient
on the quotient.
Lift in the joint translating group; correct the
coset representative at its destination and each
homogeneous generator on its own side, and adjoin the
exact translation kernel. Pass to the remaining fiber
under the attained group and repeat. The grade dimension
strictly decreases; no independent corrections on
projected tests are taken as a completed grade. The original fixed-pair and occupied costs, and their leaf/visit
counts, still bound the cost of these operations.

Finally, at the outer literal stage with \(m(A_0)=1\) the
lifts of a fixed attainable \(h\) are precisely a
destination \(A_0\)-coset. Their offsets differ by exactly
\(d(A_0)\). The medium-only set of allowed maps has \(B=A_0\), so
compare its whole quotient by this image without presuming a
physical restricted subset or an ordered affine point test.
Otherwise apply the comparison on the actual prepared
subquotient, retaining earlier literal and ordered tests
on their own domains. Return actual \(A_0\)-corrections
and the complete kernel; they are distinct from the
preceding isotype correction. Project temporary witness
copies only after completing the entire coset. Keep both
homogeneous answers independently of the existence of an isomorphism.

\subsection{When the kernel of the shared action moves coefficients}
\label{short:affine-packets}

Write \(A=\ker h\) in the true reference and \(B=\ker h\) in
its narrowed envelope. Both are actual groups on that state.
For a coefficient prime \(p\) process one transitive list of
irreducible coefficient spaces at a time, using the affine
fiber after previously imposed conditions. For an extra
immediate sibling \(j\) the common linear reading at \(i\)
is on the actual \((g,x_i)\); a new offset may also read the
specified map at \((i,j)\). No construction below moves a
second independent bare parent.

\paragraph{Prime-to-\(p\) ambiguity.}
First suppose \(A\) acts trivially on the linear parts and
the linear image \(N=m(B)\) is nilpotent of order prime
to \(p\). Let \(P_B\) be the true translations in the affine
image of \(B\). On \(M/P_B\) the \(B\)-action factors through
\(N\). This module and \(P_B\) split by the actual
\(N\)-isotypes. On any one nonzero occurrence of a type,
the kernel of \(N\) on its local reading equals its kernel
on that whole isotype, since both are sums of copies of
the same simple \(N\)-module. On the quotient by \(P_B\)
this kernel also has zero offset: an image of a \(p'\)-group
in translations in characteristic \(p\) is trivial.

For each \(i\) introduce one real local map \(v_i\), from
the specified local table over the identical top
map \(g\) and proposed destination of \(i\), shared
across every \(j\) at \(i\). For a displayed isotype ask
for a witness over the original \(h\) from the literal
envelope, with the whole linear map \(m_{ij}(u_i)=m_{ij}(v_i)\)
at the displayed occurrence and with exact zero displacement on
the \emph{whole} isotype, including its other occurrences.
Fix \((g,v_i)\) as higher pin and impose its local equality
first. The kernel at identity of \((h,v_i)\) acts linearly
trivially on this entire isotype by the preceding kernel
identity, so the zero condition is a genuine translation
test. Compute the packet maps on each side and between the two sides,
then use the prefix product first with \(v_i\) at
its shared occurrences and then with the reference at all
\(i\). Finally match the entire list of linear readings of
\(v_i\) to that of the reference map \(x_i\), in one legal
pair table at \(i\). In the product envelope at \(h=1\)
both lists have nilpotent image: each anchor entry belongs
to the corresponding \(B\)-image, without claiming a
\emph{joint} \(B\)-lift for the anchor list. The normal kernel
of this pair of list actions already satisfies equality;
thus the nilpotent-blind comparison applies.

Necessity of these packet requirements is obtained by
using \(v_i=x_i\) and correcting separately by \(P_B\).
For sufficiency each accepted zero witness differs from
the reference by a \(B\)-element linearly trivial at its
displayed occurrence, and hence trivial on its packet
quotient. Altogether the reference carries zero to zero
modulo the original \(P_B\), not an independently chosen
product of marginal translations. The remaining direction
dual is \(D/D'\) with \(D=d(A)^\perp,D'=P_B^\perp\).
Use Section~\ref{short:ordered-clause-inheritance} on this original
packet \(P_B\) and its true reference for \(D/D'\). For the exact
affine remainder use the \(A_0\)-blind fixed-role join of
Section~\ref{short:fixed-role-blind-join}, keeping that original
packet and reference, then apply the common \(A\)-correction.
The packet steps have not removed \(A\): it fixes the
anchored linear readings. Return the whole literal zero
condition and its kernels, not the individual packet lifts.

\paragraph{Where this case enters the local-map comparison.}
For each candidate role intersect with its genuine permanent
legal table \(\mathcal L\), and impose
\(\mathcal Q=A\mathcal L\), using the actual role image \(A_i\)
at that role. The fixed-role join of
Section~\ref{short:fixed-role-blind-join} first imposes
\(B\mathcal Q=B\mathcal L\), then descends to
\(A\mathcal Q=\mathcal Q\), not the unsaturated \(\mathcal L\).
The nilpotent quotients here are the actual \(B_i/A_i\) at these
fixed roles. At stability write
each local map as \(x_i=b_i y_i\) with \(b_i\in A_{i'}\)
and \(y_i\) legal over the same higher data. Put
\(S_i=A_i\cap\mathcal L_{ii}\). If \(S_i=A_i\), the
saturation is already the legal table and this role
is solved. Otherwise choose the critical chief section
\(U_i/W_i=N_i\) of \(A_i\) through the full automorphism group, with
\(A_i=U_i S_i\) and \(W_i S_i<A_i\). Obtain an actual
\(A\)-lift of a map in \(A_i\setminus W_iS_i\); it witnesses
strictness of imposing that next enlarged legal table on
the candidate action. The choice is transported from
one representative role. Put \(R_i=W_iS_i/W_i\).
For elementary \(N_i\) we have \(N_i\cap R_i=1\):
the intersection is preserved by legal automorphisms and the
elementary \(N_i\), which together induce the full automorphism group
action on the chief section. Use \(N_i\) as representatives
of \((A_i/W_i)/R_i\). The map obtained from
\(x_i n y_i^{-1}R_{i'}\) composes and is affine, with
linear part conjugation by \(x_i\); its offset zero is
exactly the next enlarged legal table. If \(A\) acts
linearly trivially, \(m(B_i)\) factors through the true
nilpotent \(B_i/A_i\). Its characteristic Sylow \(p\)-group
is normal in the full irreducible automorphism group, so fixes it
pointwise. Thus the prime-to-\(p\) case really applies.
This also proves the guard at \((i,j)\), with \(j\) fixed
at top identity. For nonabelian \(N_i\) use the separate
normal-section/frame comparison.

\paragraph{Genuinely active linear action.}
Suppose now \(A\) acts linearly nontrivially. By normal
restriction the \(A\)-types at an irreducible occurrence
are semisimple, all nontrivial and conjugate. The global
isotypes \(M_\lambda\) over this transitive family have
linear kernels \(A_\lambda\) of equal index in \(A\).
Put \(W_\lambda=\operatorname{pr}_\lambda d(A_\lambda)\)
and \(A_*=\bigcap_\lambda A_\lambda\).
The independent-translation identity gives
\(d(A_*)=\bigoplus_\lambda W_\lambda\).
The packet point now lies in \(M_\lambda/W_\lambda\)
and \(A_\lambda\) acts trivially on that affine quotient.
The type names move through the actual shared motion.

For each displayed occurrence \((i,j,\lambda)\), impose
the necessary condition that its local map \(v_i\) extend
to a true witness carrying the packet point correctly,
without imposing the separate offset map at \(j\).
To compute this condition on \((g,v_i)\) use one true
reference lift \(u\), with
\[
        u_i v_i^{-1}\in\operatorname{pr}_{i'}A_{\lambda'},
        \qquad
        d(u)|_{M_{\lambda'}}=0 .
\]
The first test is literal; the second is on the whole
packet. This projects to exactly the required condition:
an \(A_{\lambda'}\)-correction can make the offset in
\(W_{\lambda'}\) zero, and can alter the indicated local
map by its actual projection without affecting the
packet quotient. In particular a successful projected
packet condition has a witness fixing the packet point
with the exact prescribed local map.

At identity \((h,v_i)\) the true kernel is linearly trivial
on the packet, but that does not by itself justify using
the same test in the envelope. Use the original true pair
narrowings, before extra pins. At \(i\) an identity
envelope map now agrees with a projection from \(A_\lambda\).
At each other incident coefficient choose a true vertical
element agreeing on the pair of entire endpoint maps.
It acts trivially on the displayed linear representation
of \(A/A_\lambda\); this representation is faithful,
so that element centralizes \(A/A_\lambda\) and preserves
the other summand. At the other endpoint let \(D_a\) be
the type-preserving \(B_a\)-image and \(U_a\) the local
\(A_a\)-image in its full inertia group \emph{before}
pinning. The group \(D_a/U_a\) is nilpotent by the
actual nilpotent-ambiguity lemma. The permissible linear
image belongs to \(C_{D_a}(U_a)\), an extension of a
subgroup of that quotient by the central \(Z(U_a)\);
it is nilpotent and normal in the inertia group.
Inertia on the isotypic summand is irreducible: a proper
invariant subspace and its transported copies would
give a proper submodule at the original occurrence.
Thus this centralizer's normal Sylow \(p\)-subgroup
acts trivially, and the entire anchored envelope
ambiguity lies in a product of \(p'\)-groups. The
prime-to-\(p\) packet comparison just proved now applies
on the actual anchored group.

Combine all anchored requirements at the common \(i\)-map.
In a chief step intersect them with the permanent legal
tables and restart on a strict decrease; do not call the
general local solver at that same role. For the general
shared-linear input impose them by local-map comparison
at \(i\), not at \((i,j)\); a strict result restarts on the
genuine smaller coset. In either restart take the actual
irreducible quotient of the current fiber anew, if needed,
before forming its isotypes or pinning an anchor. No candidate
map is deleted merely
because a necessary table was strengthened.

If there is no decrease, fix a packet point \(z\) in
its quotient and in its vertical type stabilizer
let \(L_i\) fix a displaying decorated address and its
whole local map. This is subnormal. Since \(A\) lies in
the stabilizer of this address and \(L_i\) is the kernel
of its local-map action there, \([A,L_i]\le A\cap L_i
\le A_\lambda\). Thus their packet actions commute.
For each \(a\in A\) the anchored table supplies a lift
with its prescribed local map fixing \(z\); hence
\(az\in L_i z\). In the chief case first make the map
legal by an element of \(U_i\), possible by the chief
factorization. That correction belongs to \(A_\lambda\),
as the elementary chief group acts trivially by
conjugation on itself, so it does not change \(az\).

On the dual of the current packet direction take the
vertical socle. By the genuine address fixed-evaluation
lemma it is spanned by its \(L_i\)-fixed parts. Such a
part is \(A\)-invariant. On its dual quotient \(L_i\) acts
by translations commuting with \(A\); these translations
are zero because every \(A\)-type there is nontrivial.
The inclusions \(az\in L_i z\) fix \(z\) under \(A\) on
the entire socle quotient. The \(A\)-fixed point is
unique there, so the whole packet stabilizer preserves
it. Continue in its fiber; the same inclusions and
subnormal argument give that \(z\) is the unique
\(A\)-fixed point on the whole packet. This argument
is used on both homogeneous sides; every currently
candidate cross transports these unique points. Apply the
independent-translation identity to correct the exact
remaining offsets under \(d|_{A_*}\): for a coset representative lift the opposite of its displacement in
the destination \(A_*\), and for each source generator
lift the opposite displacement in the source \(A_*\).
Adjoin the entire translation kernel there, including
all previously invisible elements. The image modulo
\(A_*\) is covered and its homogeneous kernel is exact.
Compute both homogeneous sides separately when those
tables will be used later, even when the set of isomorphisms
is empty. Thus the correction returns all original maps
and generators, not merely a test of a prescribed box.

\paragraph{Medium-only specialization.}
In the medium extension there is no omitted affine point
predicate and \(B=A\) on the actual cosets. Blind and
pair tests use their direct actual projections; if \(A\)
is linearly trivial, use the medium translation comparison
directly, without the \(p'\) packet implementation. In the
active case the retained anchor is retained in the exact
group. Identity of its linear reading kills the
linear action on the entire indicated isotype, so the
packet zero equation goes straight to the medium
translation comparator. Keep the same fixed-point and
common correction argument. The nonabelian inner
images, weak anchor and link routine are unchanged.
There is no field producer, extra physical weight/order
test, or recognition of a projection as a coloring
group in this specialization. Prefix calls again
decrease shared height; each returned literal condition
is the exact coset on the entering group before
discarding temporary anchors.

The order of the calls is translation and shorter
prefix, then blind and shared marks, then the
\(p'\)-packet comparison, then the elementary chief
and nonabelian local-map steps, and only then the
general shared-linear comparison. Strict restrictions
are completed and merged before a sibling or subsequent
grade is tried; independent type calculations are
separate compiled calls, not multiplied unresolved
searches. The original group and table decreases and
the genuine same-domain translation bounds apply.
This is a full-coset construction once its required
lower comparisons are supplied, not a fixed-box
decision substituted for the homogeneous answers.

\subsection{Nonabelian chief sections on retained frames}
\label{short:nonabelian-chief}
\label{ex:simple}

Use the stable local preparation of Section~\ref{short:affine-packets}.
At role \(i\), modulo the lower normal term \(W_i\), write
\(\overline A_i=N_iR_i\), with \(R_i<\overline A_i\) the
legal vertical image and \(N_i\) the selected nonabelian
chief product of isomorphic simple factors. Every candidate
map factors into a legal map and a destination correction
in \(N_i\) for this enlarged condition. We compare actual maps
on factors, not a permutation alphabet of all elements of
the chief product.

\paragraph{Retained frames and common gauges.}
For one simple factor \(Q\), the first stabilizer drop in
its local permutation section gives \(P<Q\) of
index at most the retained letter count \(m\).
If \(P=1\), use the elements of \(Q\) as its frame.
Otherwise use the conjugates of \(P\) and close them under
the supplied factor isomorphisms and inverses.
There are at most \(m|\operatorname{Out}(Q)|\) frame letters
per factor: after choosing one connecting map, any other
differs by inner and outer automorphisms. This satisfies the degree bound by the finite simple outer-order bounds. The inner action
is faithful; an automorphism invisible on the frame
centralizes that action and is identity. Compute on
generator maps and true factor preimages. Reclose the
frames if new isomorphisms are supplied. Their disjoint
unions, fixed tuple powers and bounded pinned maps stay within the degree bound; the fixed role actions are low.

An incidence \(\beta\) is a role and an \(A\)-orbit of
its simple factors, where \(A=A_0\) is the true
shared-identity group. Write \(D_\beta\) for its
conjugation image and \(J_\beta\) for the product of
its independent inner groups. The latter is the unique
minimal normal subgroup of \(D_\beta\) and has trivial
centralizer there. Indeed the factors are transitive
and the simple inner groups are centerless. The
\(D_\beta\)'s have the same order in the transitive
family.

\begin{lemma}\label{ex:inners}
For
\[
       A_*=\bigcap_\beta
                 \theta_\beta^{-1}(J_\beta)\quad\hbox{in }A ,
\]
the image at each \(\beta\) is \(J_\beta\).
The full frame image is a product of independent
inner groups at vertices, with the incidences at a
vertex identified by actual frame isomorphisms.
\end{lemma}
\begin{proof}
Intersect \(A\) with the displayed normal
kernels successively. At a first trivial image at
\(\beta\), the newly imposed kernel centralizes the
preceding nontrivial normal image (commutators lie in
the intersection). That image contains \(J_\beta\),
so the new kernel alone would kill \(D_\beta\), impossible
as its quotient has order \(|D_\gamma/J_\gamma|<|D_\beta|\).
The full image of \(A_*\) in the simple inner factors
is subdirect, hence consists of diagonal strips.
Compute the strips by equal kernels and their charts by
lifting generators between the corresponding projections.
Call an \(A\)-orbit of these strips a vertex. Each
incidence on that vertex uses every strip once, and
two incidences of one role cannot share a strip: the
full \(A\), not \(A_*\), normalizes this strip product
and conjugates every simple factor of that role
independently. A repeated strip would give a diagonal
relation not preserved by such conjugation.
Identifying strip charts gives one
common frame at each vertex; its actual transport can
be read at any displaying role. The image of \(A_*\)
gives all independent inner changes at the vertices.
\end{proof}

Let \(H_\beta\) be the image of \(R_i\) at incidence
\(\beta\). It supplements \(J_\beta\), and all such
images are simultaneously proper or simultaneously full
in the current transitive comparison. Indeed the legal
choice in the factorization can be made with correction
in \(N_i\), which fixes the incidence names, and legal
maps transport these vertical subgroups. Necessary
conditions imposed on legal tables include both sides
and the crosses; a strict deletion alone does not yet
delete an untested candidate map.

\paragraph{Proper projections.}
At one vertex write \(D,J\) for its common groups,
and take the point \(b=(H_\beta)_\beta\) in the
product of coset sets \(D/H_\beta\), for the proof only.
The actual rule on each coordinate, with the legal part
of the map fixed temporarily, is its induced transport
followed by the left destination correction in \(D\).
It is independent of the legal choice because the
difference lies in the legal vertical group; it composes.
Thus \(A\) acts on this product by the one common \(D\).
At each displaying role require that its local map
extend to a true witness transporting \(b\) correctly
throughout this vertex. Align the genuine vertex and
pin the whole local \(x_i\) with its actual
occurrence: retain \((g,x_i)\) as higher coordinate
and \((h,x_i)\) as shared movement. At another
display the test is its legal groupoid table times
the preimage of \(H_\beta\) in the destination vertical
image. It is blind to the new shared kernel, whose
frame is fixed; the blind/prefix comparison computes
the required complete projected table. Use the genuine
vertex stabilizer, not pointwise fixation of every display.
Intersect at the original roles and restart on a decrease.

If no decrease occurs, the generated group is
\begin{equation}\label{ex:proper}
      P=\langle H_\beta:\beta\text{ at this vertex}\rangle<D .
\end{equation}
Indeed let \(N\) be the true
kernel of the top and of this frame in the vertex
stabilizer. It commutes with the \(D\)-action on \(b\)'s
product (the commutator with \(A\) is in the invisible
kernel there). The anchor tests show \(a b\in N b\)
for each \(a\in H_\beta\), by matching the same local
legal map of an actual \(A\)-lift. Hence \(P\) preserves
the transitive orbit \(Nb\). If \(P=D\), its stabilizer
at \(b\) is normal, and trivial since contained in
each proper supplement \(H_\beta\).
The subgroup of \(N\) preserving \(Db\) then induces
the full opposite regular \(D\) on it. Fix one
display's decorated address and whole map in this
subgroup; the resulting subgroup is subnormal and its
image in the opposite \(D\) is \(H_\beta\), by evaluating
that coset coordinate and the same anchor test.
A proper subnormal supplement of \(J\) in \(D\) is
trivial: the next-to-last proper normal overgroup
still supplements \(J\), intersects it trivially by
minimality, and hence centralizes \(J\). Therefore
all \(H_\beta\) would be trivial, contradicting \(P=D\).

The type \(P=1\), \(1\ne P\) with \(P\cap J=1\), or
\(P\cap J\ne1\) is transported by every solution.
Before using the three outcomes intersect each permanent
legal table with transport of this type by its actual
vertex map, on both homogeneous sides and the crosses.
Restart after any strict legal-table loss. If the
tables are unchanged, every candidate vertex map
also preserves type: choose its legal part at any
one displaying incidence; its destination correction
changes the frame only by an inner. There are now
three exact outcomes.
\begin{itemize}
\item If \(P\ne1\) but \(P\cap J=1\), every \(H_\beta=P\).
The allowed inner transports of this marker form a
coset of \(C_J(P)\), since a normalizing commutator
lies in \(P\cap J\). This is proper by centerlessness
of the whole inner action. Once one legal chart map
has been aligned, compute that centralizer by comparing
graphs of its supplied generators on the retained frame.
\item If \(P\cap J\ne1\), use one marker: the unnamed
orbit partition of \(P\cap J\) on ordered six-tuples
of the whole disjoint frame. It is transported by
every legal solution. This partition cannot be preserved
by all of \(J\). A proper coordinate projection has
strictly smaller six-tuple orbits by the six-orbit
theorem. If all are full, a nontrivial diagonal
identifies two factor actions; close the frames under
that isomorphism. A matched pair on a nontrivial
factor orbit is preserved by that diagonal but its
\(J\)-orbit also contains unmatched pairs. Both are
six-tuple observations by repetition.
The kernel of a putative \(J\)-action on the partition
would contain \(P\cap J\) and hence all of \(J\),
since the coordinate projections of \(P\cap J\) are
all nontrivial by \(PJ=D\) and transitivity. That would
force equal orbit partitions, a contradiction.
\item If \(P=1\), then \(D=J\) and all legal vertical
images at the vertex are trivial. The frame transport
of the legal part of a candidate map is independent
of the legal choice and blind to \(A\). Compare those
legal transports for all displayed pairs of roles;
the common actual frame transport cancels from their
discrepancies. Use the shared-mark comparison on the
actual pair tables. Then correct the common discrepancy
by one inner at each vertex.
\end{itemize}
In the first two outcomes compare the transported
marker at all its displayed roles, tightening legal
tables first if necessary. Once they agree, for any
candidate motion a legal part at one display supplies a
marker-preserving destination frame differing only by
inners. Correct the representative and each generator
using the independent \(A_*\) images. Adjoin the
actual preimage of the product of inner marker
stabilizers (the identity inner changes in the third
case). These corrections give a strict full-coset
restriction and are imposed literally on the
original roles. No simultaneous arbitrary normalizer
problem on a subgroup of the full reference is used.

\paragraph{Full projections and links between factors.}
If each \(H_\beta=D\), then \(R_i\cap N_i\) is either
subdirect in \(N_i\) or trivial. For its projections
at each incidence are normal in \(D\), hence full
inner or trivial, and the choice transports
simultaneously. In the subdirect case it consists of
diagonals, self-normalizing in \(N_i\) by centerlessness.
Transport of these diagonals is exactly the enlarged
legal condition, by comparison with a legal part.
Between any two incidences the factor matchings in
the diagonals are empty or full bijections, by
transitivity of the induced factor permutations.
They give links between distinct vertices.

In the trivial case let \(d_x\in N_{i'}\) be the
unique inner correction between a candidate map and
its legal part modulo \(R_{i'}\). The two maps
\(\theta^L(x)=\theta(x)\) and
\(\theta^R(x)=\operatorname{Int}(d_x^{-1})\theta(x)\)
compose: \(d_{zx}=\theta^L(z)(d_x)d_z\), by multiplying
the actual factorizations at the intermediate role.
Their equality is precisely the enlarged condition.
They agree on legal maps and have the
same outer/name actions. Apply the strip construction
to the doubled list: the equal-order and inner-image
argument still applies, and on each corresponding pair
there are independent full inners (vary \(N_i\) on the
left and use the full legal image on the right).
Use the identity bijection as its link. No independence
of all right actions at the same role is asserted.

Thus in both cases an oriented edge \(e:\lambda\to\mu\)
is an actual group isomorphism of the indicated simple
products. Write \(F_e\) for its whole frame bijection,
with inverse on the reverse edge. The desired equations are
\begin{equation}\label{ex:link}
                   \theta_\mu(x)F_e=F_{xe}\theta_\lambda(x).
\end{equation}
This equation expresses compatibility around a square. Mapping
the tail frame along the edge and then transporting its head
must give the same result as transporting the tail first and
following the transported edge.
The edge and packet names are read through actual
displayed maps and \(h\). Every edge separately is
already compatible modulo inners by legal factorization.
Check the closed-walk compositions on both input
sides by fundamental cycles of an arbitrary spanning
forest (no tree is imposed on a solution). If all
are identity, go directly to the correction below.

Otherwise do the weak anchor tests. For each oriented
displaying edge retain the true \(g\), the decorated
anchor and its earlier path, the actual transport of
the incidence and edge packet names at this role,
and the actual tail frame map. The named packets
are fixed by the old \(A_0\); do not pin the individual
factor permutations or the whole terminal map of the
display. For one specified alignment include all
these retained coordinates in both the higher data
and the shared movement. Ask for an actual lift
satisfying all this component's links. Grow reached
frames from the tail, retaining exact lifts at each
round. List the reached points at
themselves and all outgoing edge arrivals from them.
Equality of arrivals, with all displays retained,
is the pair-mark comparison on genuine maps blind
to the current shared kernel: reached frames are
already fixed there, and no unreached motion is
used as a mark. Each entering edge covers its
whole frame, so equality forces compatible new
frame maps. Their discrepancies are inner, by
the separate edge assertion. The independent
\(A_*\)-inners trivial on reached vertices fix all
retained higher coordinates and packet names, and
preserve the attained links and the tested arrival
equality. Use these inners only at the new vertices
to correct the coset representative on its
destination side and each homogeneous generator.
Adjoin the full preimage in that correcting group
of the kernel with the new frame changes forced;
this gives all lifts. Keep the new literal link
equations, which now imply the arrival tests.
Include all internal edges and project the result
to the weak anchor table. Intersect its preimages
with the permanent legal tables on both homogeneous
sides and on the crosses. A strict decrease is
progress and the comparison is restarted.

If there is no decrease, all closed-walk compositions
are identity. In the vertical group
satisfying a component's links, the subgroup fixing an
edge's decorated address and named packets is subnormal.
It induces full inners at that tail by the weak table
and the full legal projection, and at the head by
the link. To intersect two subnormal subgroups that
both cover a given perfect image, intersect their
chains pairwise: commutators of the adjacent two
preceding cells lie in the next cell and still cover
the perfect image. Along a connected set of edges
apply this at each reached endpoint. Thus a closed
walk admits all root inners while fixing its ordered
edges. Its composite group automorphism \(\phi\)
centralizes these inners, so
\(\operatorname{Int}(\phi(a))=\operatorname{Int}(a)\)
for every root element \(a\). The root product is
centerless, whence \(\phi=1\). The argument works
on both sides, so a genuine previously observed
nontrivial composition forces progress of the weak
tables, not a rejection without coverage.

Finally, in the trivial-closed-walk case keep one
given frame map at each root and propagate
the link equations. The forced further maps are
independent of paths, and differ from candidate maps
only by independent inners. Correct through \(A_*\),
and include the full preimage of the imposed kernel:
one arbitrary root inner per component and forced
transports elsewhere. This returns the precise
restrictions on each side and between the two sides. At least one
link joins distinct vertices in a proper chief condition,
so this is strict. The temporary anchor tests use the
retained fixed-role low/blind/shared-mark comparisons;
no recursive medium local-map call is used to implement
this nonabelian step.

\paragraph{Cost of the fallback.}
At fixed domain, measure the sum of the two homogeneous
log orders and \(1+\log|\mathcal L_{ij}|\) for all
nonempty permanent legal table entries (both sides and
crosses). Every strict group restriction or strict
proper coset reduction of an entry decreases this by
at least one, and an emptied entry loses its extra one.
Temporary map tables are recomputed and discarded.
Thus there are only polynomially many completed passes
in the explicit data. In each, group operations, retained
frame powers and all component-growth rounds are
polynomial in their original domains and tables.
The only lower comparisons required in a pass are
the fixed-role low, blind and shared-mark tests, followed
by actual generator corrections. They finish before
continuation and the formal shared-height descent or
genuine same-domain translation count is unchanged.
If the largest installed input has normalized log size
\(b\), these passages add \(O(bk)\) in the logarithm
per fixed transition, as usual with actual disjoint
copies. They use the auxiliary bound of Section~\ref{short:ledger}.
The degree on the retained domain stays fixed, and each table returns its
answer before the next test.

\section{Coefficient modules, subspaces and products}
\label{app:K}

The coefficient comparisons must return elements of the group
that acted on the original letters. We first realize an elementary
chief factor using permutation modules on those letters. We then
reduce subspace comparison to a sequence of affine point
comparisons. Matching the images in the successive quotients of a
flag leaves a choice of complements. These complements form an
affine space, on which a common projective scalar cancels.
Lemma~\ref{rate:mediumproduct} bounds the cost for a subgroup of
a product. Its dependence on the order bound for one coordinate
is polynomial with absolute exponent, even when the number of
coordinates varies.

\subsection{Realizing coefficient modules on the original letters}
\label{short:coefficient-remainder}

\paragraph{The coefficient cover.}
Let \(A\) be the local permutation group on \(m\)
letters, and \(E/F\) an elementary \(p\)-chief factor.
Choose \(P\in{\rm Syl}_p(E)\). For each generator of \(A\)
use an actual \(E\)-conjugator of the transported Sylow
group back to \(P\), and take the group \(X\) generated
by the corrected generators and \(P\).
We have \(A=EX\), since every original generator differs from
a corrected one by an element of \(E\). Conjugation by \(E\)
is trivial on the abelian quotient \(E/F\), so \(X\) and \(A\)
induce the same action there. The index of the image
of \(P\) in \(E/F\) divides \([E:P]\), which is prime to \(p\)
by the Sylow property. Since \(E/F\) is a \(p\)-group, the index
is one. Finally, a nonzero
proper \(X\)-submodule would lift to an intermediate normal
subgroup of \(A\), contradicting the chief-factor hypothesis.

On the current faithful action of the image of \(P\),
use the orbits of the elementary abelian group of
elements of order dividing \(p\) in its center.
They are permuted by \(X\). The image of this group on
one orbit is elementary abelian regular and has the same
group as its centralizer. Hence the pointwise kernel on
the orbit names in \(P\) injects into the sum of the
individual translation groups. For a regular elementary
abelian \(D\), its translation module is \(I/I^2\) in
\(\mathbb F_p[D]\), via \(a\mapsto[a]-[0]\), where \(I\)
is the augmentation ideal. Additivity follows modulo
\(I^2\), a basis follows from the truncated polynomial
description of the group algebra, and a new origin gives
the same map modulo \(I^2\). This identifies the translation
modules equivariantly as subquotients of the actual symbols
on the orbits. If the kernel just found has nonzero image
in \(E/F\), that image is the whole simple module.
Otherwise pass to the orbit names as letters, retaining
the map onto \(E/F\); the degree of the faithful \(P\)-image
strictly decreases. Eventually we obtain \(E/F\), and also
its dual by self-duality of the permutation module, as
subquotients of the original letter module for \(X\).

\paragraph{Constructing the compatible witness lifts.}
\label{short:coefficient-witness-lifts}
Let \(A_r\) be the local automorphism group at the representative
role of this coefficient orbit. Write \(\rho\) for the
conjugation action on its elementary chief factor \(E/F\).
The given coefficient construction corrects each original
generator \(g\) of \(A_r\) to a named \(x_g=e_g g\in X\)
with \(e_g\in E\). As \(E/F\) is abelian, \(E\) acts trivially
on \(E/F\), so \(\rho(x_g)=\rho(g)\).
Keep these matched generators. At the source and destination
roles \(y,z\), use the fixed genuine connecting maps from \(r\).
Conjugating the indicated physical map at its transported
role by those two maps gives an automorphism \(a\) in \(A_r\).
For a set of allowed maps between the objects do this after its genuine already supplied
type/role alignment; no additional crossing is inferred from a
matrix. Express \(a\) as a constructive-membership word in
the generators of \(A_r\) and evaluate that word on the \(x_g\)'s.
The resulting \(x\in X\) has the required matrix, regardless
of the word chosen. No linear-image recognition or membership
search is involved.

For the supplement let \(D_X=\ker(\rho|_X)\), computed on the
actual permutation cover by the routine in Section~\ref{cm:EK}, and retain the
actual \(X_0\le X\) with \(X=X_0D_X\) from
Section~\ref{cm:Frattini}. Express \(x\) by constructive
membership on the original permutation domain of \(X\), with
the combined generators of \(X_0\) and \(D_X\). Delete just the
letters of the latter list when evaluating this word in \(X_0\).
The resulting \(x_0\) has the required \(\rho(x_0)\). A different
lift differs by \(X_0\cap D_X=\ker(\rho|_{X_0})\), obtained
from the same actual matrix-kernel routine. Include this full
kernel in each transported witness coordinate. The
physical map and its entire offset stay in the first
coordinate. All these operations have absolute-polynomial cost
in the already supplied permutation degree, role list and
explicit coefficient data, with no enumeration of matrix values
and no arbitrary matrix-group constructive membership.

For the group \(A\) take compatible pairs inducing the same
matrix on \(E/F\). Before forming these pairs at the stationary cut,
replace only the witness \(X\) by its actual nilpotent-kernel
supplement over the module, as in Lemma~\ref{rate:qkernel}.
The first coordinate is still the whole physical \(A\).
Use one prepared chart model per actual orbit of coefficient roles
and transport it to the roles by chosen genuine connecting maps.
In each copy the matrix of an allowed physical map, read between
these charts, belongs to the representative's supplied linear image;
use the constructed lift and adjoin the independent module kernels. These
extra kernels affect only the witness flag and give no new physical
map. The construction uses the disjoint retained union of the
indicated alphabets, not a new low domain indexed by auxiliary
witnesses.

\subsection{Complement spaces and the subspace inclusion test}
\label{short:medium-product-subspaces}
\label{rate:subspace}\label{rate:subspacefast}

The input is the effective subgroup \(H\) of \(t\) bounded
coordinates, each of order at most \(M\), and the optional
solvable coordinate, all on the permutation preimage.
Its projective linear action is given by lifted matrices.
Each set of allowed maps and each intersection below uses only its own
actual preimage. Write \(S(t)\) and \(V(t)\) for projective
subspace and genuine affine point comparisons at this count,
respectively. We reduce \(S(t)\) to polynomially many
\(S(t-1)\) and \(V(t)\) comparisons. The bounded-coordinate
order factor occurs only in local work.

\paragraph{Complement fibers replace flag gaps.}
For any invariant flag \(0=V_0<\cdots<V_r=V\), first
align the images of the two subspaces on all graded pieces.
Compute full grade maps on the ambient sets of allowed maps before
intersecting them; an irreducible ambient grade need not
remain irreducible after the preceding restrictions.
Sweep \(j\) from bottom to top. At stage \(j\) the
intersections with \(V_{j-1}\) have already been aligned
to a common \(I\), and the equal grade images give a
common \(S=V_{j-1}+(W\cap V_j)\). Both are invariant
under the attained group. In \(S/I\), the old
subspace sought is a complement to \(V_{j-1}/I\).
It is the image of the unique section
\(S/V_{j-1}\to S/I\) of the quotient map with that
image. All sections are one affine space with direction
\(\Hom(S/V_{j-1},V_{j-1}/I)\). The action is
conjugation on sections, using the induced action on their
domain, so any common projective scalar cancels. Compare
the two section points by \(V(t)\), on the attained
group. Restore the full coset before moving to \(j+1\).
This works on ordinary invariant flags and on the
transported slope flags below; it needs no triangular
entries, chosen gap order or aligned splitting.

\paragraph{The one-coordinate type split.}
Use the composition flag and that fiber rule to reduce to
an irreducible ambient projective \(H\)-module. Let \(N\)
be the kernel of deleting one bounded coordinate, and
\(K\) the kernel of projection onto that coordinate alone.
If \(N=1\), just use \(S(t-1)\). Otherwise the algebra
spanned by the lifted \(N\)-matrices is semisimple:
its radical acts by an invariant proper subspace, hence
by zero, and this algebra is a faithful operator algebra.
Its rational simple blocks are permuted transitively by
irreducibility. They therefore have the same center degree,
at most \(\dim V\). Over the corresponding single finite
extension \(E\), use all the absolute blocks
\[
        V_E=\bigoplus_j A_j\otimes Y_j,\qquad
        Y=\bigoplus_jY_j .
\]
The first decomposition groups isomorphic simple modules
over the splitting field, with \(A_j\) the simple module and
\(Y_j\) its multiplicity space. The second collects the
multiplicity spaces. Below we describe the projective action
of the stabilizer of each block on its multiplicity space.
Compute them from the image algebra and intertwiners.
The actual normalizer maps permute the blocks with a
matrix \(a_j\otimes c_j\) on each: an isomorphism of the
full \(A_j\)-matrix algebras gives \(a_j\) by their simple
modules, and the remaining commutant map is \(c_j\).
The maps are determined up to inverse scalar changes on
their two factors. The \(Y_j\)-action in its stabilizer
is projective through the remaining coordinates, since
\(N\) acts only on the \(A_j\)'s. Equality after extending
scalars under a true map is equivalent to rational
equality.

\paragraph{Transported slopes and genuine contractions.}
For a tuple \(B=(B_j\le Y_j)\) put
\[
  |B|=\sum_j\dim B_j,\qquad
  W(B)=W\cap\bigoplus_j A_j\otimes B_j .
\]
The first expression measures the total dimension chosen in
the multiplicity spaces. The second selects the part of the
given subspace supported on those choices.
Take the largest tuple maximizing
\(\dim W(B)/|B|\) over nonzero tuples. The numerator
is supermodular and the denominator modular, so the
optimal tuples with zero are closed under sums and
intersections; the largest is unique. Repeat on the
quotient by this tuple. On each resulting grade, with
\(w=\dim W,\ r=\dim Y\), the induced subspace satisfies
\[
                    r\dim W(B)\le w|B| .
\tag{K1}\label{eq:k1}
\]
This holds for every tuple \(B\) in the grade by the
maximality at that stage.

For construction use the linear space \(\mathcal L\) of
contractions \(W\to Y\) generated by individual
\((u\otimes1)\) on one block. For integers \(u,v>0\) the
rectangular space of \(v\)-by-\(u\) independent
\(\mathcal L\)-blocks has maximum shrunk deficiency
\(\max_B(u\dim W(B)-v|B|)\). Indeed for a subspace
of \(W^u\) sum its coordinate projections to \(Z\le W\),
so its image span is \((\mathcal L Z)^v\), and it
lies inside \(W(B)^u\) for \(B=\mathcal L Z\).
Conversely \(W(B)^u\) has image in \(B^v\).
Use the constructive noncommutative rank theorem of
Ivanyos--Qiao--Subrahmanyam \cite[Theorem~1.5 and
Corollary~1.7(2)]{short:IQS}, including their small-field case:
it returns a maximally shrunk subspace and, for a
square space of deficiency zero, an invertible
polynomial blow-up over the given field. Rectangular
spaces use zero padding, subtracting any dummy-domain
deficiency. Test the polynomial list of possible slopes
\(v/u\) by whether the maximum is positive. At the
maximizing slope use the objective with coefficients
\(((r+1)u,(r+1)v-1)\) to select the largest \(|B|\)
among the equal-slope tuples. A zero subspace uses the
whole next tuple. This is a polynomial construction.

Form these flags on both sides. For each allowed block
pair use its actual transporter and impose the \(Y\)-flag
equalities by \(S(t-1)\) on the true stabilizer projection.
Complete all maps of flags on each side and between the two sides before
their static occupied assembly
(Section~\ref{rate:occupiedbase}). The surviving
set of allowed maps preserves the aligned common flags. Compare their
induced subspaces on the grades first, then use the
complement fibers. It remains to give the grade test;
disagreement of dimensions or flag lengths is negative.

\paragraph{Invertible contractions after taking direct sums.}
For a nonzero grade, take the block system above with
weight pair \((u,v)=(r,w)\). Its domain and range
have the same dimension and \eqref{eq:k1} gives zero deficiency.
The theorem supplies a contraction array
\(P:V_E^\ell\to Y^m\) invertible on \(W^\ell\),
with \(\ell=er,\ m=ew\). Write \(F_W(P)\) for its
inverse into \(V_E^\ell\). Obtain inverses of the same
sizes on both sides by repeating their blow-ups to a
common blow-up index; a polynomial product suffices.
The bounds are on these measured arrays, not on a
search over all first-factor maps.

Let \(\mathcal A_W\le\End_E(Y)\) be the unital algebra
generated by the block projectors \(e_j\) and all
coefficient matrices
\[
 (u\otimes1)\operatorname{pr}_{j,a}
      F_W(P)\iota_b \quad
      (u\in A_j^*,\ 1\le a\le\ell,\ 1\le b\le m),
\]
including their outputs in \(Y\). Compute on basis
covectors. This algebra is intrinsic at the chosen sizes:
for any contraction array \(D\),
\(D F_W(P)\in\operatorname{Mat}_m(\mathcal A_W)\).
If invertible, its inverse remains in that unital
matrix subalgebra by Cayley--Hamilton, and
\[
            F_W(D)=F_W(P)\bigl(D F_W(P)\bigr)^{-1}.
\tag{K2}\label{eq:k2}
\]
Indeed the right side maps into the required direct sum of
copies of \(W\), and composing on the left with \(D\) gives
the identity. The inverse on that sum is unique.
Interchanging \(P,D\) proves independence.

For the candidate first maps \(a=(\pi,(a_j))\)
transport a contraction \(D\) to \(D_a\) by sending
each \(j\) to \(\pi j\) and \(u\) to \(u a_j^{-1}\).
Require that \(P_a\) be invertible on \(W'^\ell\)
and that sending the projectors and coefficients of
\(F_W(P)\) to the corresponding ones of \(F_{W'}(P_a)\)
give an algebra isomorphism
\(\Phi_a:\mathcal A_W\to\mathcal A_{W'}\).
This is a polynomial word-basis and multiplication-table
test on the first maps alone. Any successful
\(\Phi_a\) carries \(D F_W(P)\) entrywise to
\(D_a F_{W'}(P_a)\); \eqref{eq:k2} gives the prescribed
images for every invertible \(D\). Thus the test is
independent of the contraction used, and the maps
compose and invert. Replacing \(a_j\) by
\(\lambda_j a_j\) replaces \(\Phi_a\) by
\(\operatorname{Ad}(D_\lambda^{-1})\Phi_a\),
where \(D_\lambda\) scales block \(Y_{\pi j}\)
by \(\lambda_j\). It does not affect admissibility.

Precisely \(M^{O(1)}\) local tests suffice. Compute
\(K_0\) as the matrix kernel of the \(K\)-conjugation
action on the actual span of the lifted \(N\)-matrices.
This is \(H\)-normal since both \(K,N\) are normal.
It acts trivially on first maps up to the permitted
scalars. To bound its index, in the projective
lifts the commuting \(K,N\) have scalar commutators,
multiplicative in each variable. They inject
\(K/K_0\) into \(\Hom(N,E^\times)\), of order at
most \(|N|\le M\); no character group is computed.
Since \([H:K]\le M\), enumerate the
at most \(M^2\) first-map cosets, just testing
admissibility. Take the full union as a coset
by the groupoid property above. No recursive
comparison is made in its enumeration.

\paragraph{Transport of the corner inclusions.}
For each side take the vector space of maps from
the algebra corners to the \emph{whole} ambient
corners,
\[
     \mathcal T_W=\bigoplus_{i,j}
       \Hom_E\bigl(e_i\mathcal A_W e_j,\ \Hom_E(Y_j,Y_i)\bigr).
\]
On the attained first-map set of allowed maps the maps act by
\[
                 T\longmapsto
                       \operatorname{Ad}(c)T\Phi_a^{-1}.
\tag{K3}\label{eq:k3}
\]
This is defined without first requiring \(c\) to
transport the algebras. Both outside maps carry the
ordered corner labels by the same permutation.
Changing tensor gauges scales the small target corner
and its full ambient corner by the same scalar,
which cancels in \eqref{eq:k3}; common projective scalars
also cancel. Thus \eqref{eq:k3} is a genuine linear action,
with arbitrary actual subcosets allowed.
Compare the two inclusions
\(j_W:\mathcal A_W\hookrightarrow\End_E(Y)\)
and \(j_{W'}\) by one \(V(t)\) call with zero offset.
Equality is exactly
\(\operatorname{Ad}(c)j_W=j_{W'}\Phi_a\).
By the prescribed matrix coefficients it is equivalent to
\[
      F_{W'}(P_a)=g^{\oplus\ell}F_W(P)
                                      (c^{-1})^{\oplus m}.
\]
Indeed \(P_a g^{\oplus\ell}=c^{\oplus m}P\),
and reconstruction from basis covectors is faithful.
Taking images gives \(gW=W'\), and any true subspace
map satisfies the displayed identity. This one
inclusion test implies all required algebra-corner
transports; no separate \(S(t-1)\) call on those
corners is needed.

All matrix and field sizes are fixed powers of
the input sizes, and only the flag calls decrease the
subspace coordinate count. Apply the complement
fiber rule on the aligned grades. Static merges
return whole maps on the original covers.
The use of \(V(t)\) in this proof is down one
dependency type, not a recursive \(S(t)\) call.

\subsection{Products of medium groups and the coupled tensor action}
\label{short:medium-product-main}

\begin{lemma}[One bounded-coordinate order charge]
\label{rate:mediumproductfast}\label{rate:mediumproduct}
Let a permutation cover of degree at most \(2^{Ak}\)
carry an effective group in the product of \(t\)
coordinates of order at most \(M\), and possibly one
solvable coordinate. Its coordinate maps and kernels
are supplied on the cover; the solvable coordinate
may be a faithful matrix image. The effective log
order is at most \(ck^2\), the field characteristic
at most \(2^{Ak}\), and the module dimensions and
encodings at most \(2^{Bk}\), with \(\log(2+M)\le Bk^2\).
There is a deterministic full transporter for
genuine affine points and projective subspaces under
these effective actions, in an arbitrary supplied
subcoset. Let \(\mathcal F_{\rm comp}\) be the
established \GroupClass{} floor. For \(s\ge2\)
the bit cost, besides an
absolute polynomial in the input, is
\[
    M^{O(1)}
    2^{O((1+\log(2+t))k^2/s)}
    2^{(2+A+B+c+t+s)^{O(1)}k\log(2+k)}
\]
at a polynomial floor in \(2+A+B+c+t+s\) plus
\(\mathcal F_{\rm comp}((2+A+B+c+t+s)^{O(1)})\).
Suppose the occupied entries have a supplied faithful action
in \GroupClass{} to which Section~\ref{short:auxiliary-boundary}
applies. In \(\mathcal F_{\rm comp}\) use only the coefficients
in the degree and order bounds for this action, together with
\(s\). The coefficient for the auxiliary domain does not enter
that argument. The graph algorithm uses this latter case.
There is no order bound on the original
permutation cover itself.
\end{lemma}
\begin{proof}
Keep the exact preimage of the \emph{current} set of allowed maps,
not the preimage in an enlarged ambient group.
In an affine comparison the effective-coordinate
denominator kills both the linear action and offsets.

\paragraph{Base and static comparisons.}
\label{rate:occupiedbase}
Intersect two effective cosets by equality in each
bounded coordinate, taking its diagonal by an
enumeration of at most \(M^2\) pairs and completing
its coset before the next coordinate. On an optional
solvable coordinate impose the diagonal on its
retained domains, or genuine left-right matrix equality
on its faithful matrix image, by the solvable linear
comparison. On projecting return exactly the
allowed original fibers. Thus a bounded number of
coordinates costs \(M^{O(1)}\). With only a solvable
image, the affine point case uses Section~\ref{cm:SVG}.
For a projective subspace \(W\) use conjugation on
\(\End(V)\) and the subspace of operators with
image in \(W\); this is faithful on subspaces and
is a solvable image. Miyazaki's theorem and its transporter
proof~\cite[Theorem~4.1.2(ii) and Chapter~4, Section~2]{Miyazaki}
apply with constant \(d=2\). All primes of the image
order are at most the original permutation degree,
and its field characteristic is within the degree bound. Construct
actual lifts by the solvable vector comparison on
multiplication matrices, and adjoin the actual
kernel. For \(t\le3\) first enumerate the attainable
joint bounded images, then use these bases and merge.

For completed groupoids use typed reference-automorphism cosets,
including the actual reference index, fixed by its automorphisms, and
every prescribed address. The resulting mark remembers its
address; no independent block or isotype permutation is added.
Their one-label maps are the coordinate intersections just proved.
Apply Lemma~\ref{dr:occupied} to their actual effective
action, choosing \(D\gg(1+b)^2s\) for log order \(bk^2\)
and log list size \(bk\). The small invariant union uses
ordinary comparison in \GroupClass{} on its permutation image at reciprocal
\(s\,O((1+b+D)^2)\) when there is no retained port, as in
Lemma~\ref{dr:occupied}. At a caller with the retained faithful action use the
distinction between the retained and auxiliary domains at original-scale reciprocal \(s\),
not its inflated degree as an original parameter. This costs
\(M^{O(1)}2^{O(k^2/s)+O_{b,s}(k)}\) times explicit
polynomials and uses no further vector or subspace call.
Both homogeneous sides and real crosses are retained.

\paragraph{Comparing cocycles with values in a group of units.}
\label{rate:unitfast}
The matrix comparison below uses two cocycle identities.
Let \(\pi:P\to B\) be a surjection and let \(Q\) be a group
given by a permutation group mapping onto it. Let \(C\) be a
finite-dimensional commutative algebra with identity over the
prime field \(\mathbb F_p\), with an action of \(Q\) by algebra
automorphisms. The actions of \(B\) on \(Q\) and \(C\) are
compatible. We are given the images of the generators of \(Q\)
under the generators of \(B\) as words in the generators of \(Q\).

For \(z\in Z^1(Q,C^\times)\) the first identity is
\(z(qr)=z(q)\,{}^qz(r)\). The group \(B\) acts on this
abelian group by
\(({}^bz)(q)={}^{b}(z({}^{b^{-1}}q))\).
Suppose \(f:P\to Z^1(Q,C^\times)\) satisfies the second identity
\[
                f(hh')=f(h)\,{}^{\pi(h)}f(h').
\]
This is the multiplicative cocycle identity in \(h\).
Given \(u\in Z^1(Q,C^\times)\), we seek all \(h\) with
\(f(h)=u\). The second identity implies that \(f\) restricts
to a homomorphism on \(\ker\pi\), since the latter acts
trivially on the coefficients.

Evaluations on a generating set are injective on
cocycles, and evaluations of words use their cocycle identity at straight-line-program gates. In particular
a change of a generator slot is a substitution on
\emph{genuine} cocycles, not a permutation of
unrelated entries. In a section \(Q=Y/X\) compute
the needed substitution words at the gates by
conjugation and constructive membership in the
actual \(Y\), killing words from \(X\); do not
expand nested substitution trees.

Here is the reduction to vector calls on \(B\).
Compute the radical of \(C\) as the stabilized kernel of
the iterates of the Frobenius map \(F(c)=c^p\). Indeed \(F\)
is linear over the prime field and the union of these kernels
consists precisely of the nilpotent elements. This is the
radical of a finite-dimensional commutative algebra. The
kernels form an increasing chain and equality at two successive
steps implies equality thereafter. A single application of
\(F\) need not suffice. For instance \(t\) is in the radical
of \(\mathbb F_2[t]/(t^3)\), but \(t^2\ne0\).

In the reduced algebra \(C_{\rm red}=C/\operatorname{rad}(C)\) the
Frobenius fixed algebra is a product of copies of the prime
field, one per field factor. Find its primitive idempotents
by simultaneously decomposing the multiplication maps of
a basis into eigenspaces over \(\mathbb F_p\). The common
eigenspaces on the fixed algebra are the individual factors.
A nonzero vector \(v\) in one such factor satisfies
\(v^2=cv\) with \(c\ne0\), so \(c^{-1}v\) is the required
idempotent. Multiplying \(C_{\rm red}\) by these idempotents
separates the field factors. Trying the \(p\) eigenvalues
costs a polynomial in \(p\) and the input dimension, which
fits the bound since \(p\le2^{Ak}\).
Let \(d_P,d_Q\) bound the degrees of the supplied actual
permutation preimages of \(P,Q\), respectively, and take
\(d=\max(d_P,d_Q)\). There is no order or regular-degree
assumption on the coordinate images themselves. Put
\(e=|Q|\operatorname{lcm}(1,\ldots,d)\).
This kills \(f(\ker(P\to B))\), since the restriction
there is a homomorphism and the element orders in the
permutation preimage of \(P\) divide the displayed lcm.
Compute \(|Q|\) from the orders of its actual numerator and
denominator. The lcm has \(O(d\log(2+d))\) bits; prime
factors and their valuations can be extracted by testing
primes up to \(d\), since \(Q\) is a section of its own
permutation preimage. No operation traverses the \(|Q|\)
elements just to compute or use this exponent. To see why this choice of \(e\) works, let \(z\) be a
cocycle with values in \(C_{\rm red}^\times\) and put
\(w=\prod_{q\in Q}z(q)\). For each \(r\in Q\),
\[
       w=\prod_{q\in Q}z(rq)=z(r)^{|Q|}\,{}^rw .
\]
The first equality reindexes the product and the second
applies the cocycle identity in \(Q\). It follows that
\(z^{|Q|}\) is the coboundary of \(w^{-1}\). The product
appears only in this proof. Thus \(u^e\) and all values
of \(f^e\) in the reduced algebra are coboundaries.
Moreover \(f^e(hn)=f^e(h)\) for \(n\in\ker\pi\), by the
second identity and the exponent bound. Hence \(f^e\)
induces a cocycle on \(B\).

Put \(R=C_{\rm red}^Q\). A coboundary is represented by a class
\([v]\in C_{\rm red}^\times/R^\times\). Given a coboundary \(z\),
solve the linear equations \({}^qv=z(q)v\) for the generators
of \(Q\) and let \(S\) be their solution space.
A unit solution \(v_0\) exists by the definition of a coboundary.
Dividing any solution by \(v_0\) gives a fixed element and
multiplying \(v_0\) by a fixed element gives a solution.
Thus \(S=v_0R\).

To recover a unit without knowing \(v_0\), compute the primitive
idempotents \(e_i\) of the reduced fixed algebra \(R\) by the
same procedure. For each \(i\) choose \(0\ne v_i\in e_i S\)
and put \(v=\sum_i v_i\). Since \(e_i S=v_0 e_iR\) and
\(e_iR\) is a field, the resulting \(v\) lies in \(v_0R^\times\).
In particular we must choose the vectors in the components
of the solution space. For example, if \(Q\) acts on
\(\mathbb F_4\) by the Frobenius generator \(\sigma\), and
\(z(\sigma)=\alpha\in\mathbb F_4\setminus\mathbb F_2\),
then \(S=\alpha\mathbb F_2\), whereas \(R=\mathbb F_2\).
The fixed element \(1\) does not solve the equation.
Multiplication
by \(v\) gives the faithful representation
\[
         [v]\longmapsto
         \operatorname{Ad}_{\End_R(C_{\rm red})}(M_v).
\]
Faithfulness holds because the center is precisely the
scalar multiplications by \(R\). The representation is
\(B\)-equivariant. This gives one linear comparison on \(B\).
Write \(\rho\) for the displayed representation and \(A_b\)
for the action of \(b\in B\) on \(\End_R(C_{\rm red})\). On the
endomorphisms of this last space over the prime field use
\[
        X\longmapsto \rho(f^e(h)) A_b X A_b^{-1},
        \qquad b=\pi(h).
\]
The map is independent of the lift \(h\) because \(f^e\)
descends to \(B\). Equivariance of \(\rho\) and the second
cocycle identity show that these linear maps compose according
to multiplication in \(B\). The image of the identity is
\(\rho(f^e(h))\). By faithfulness, comparing it with
\(\rho(u^e)\) imposes exactly the equation on the powers.
Take the full preimage and translate the problem by a
representative of the resulting coset if it is nonempty.

Now the reduced cocycle values in the comparison are
killed by \(e\). Keep just the cyclic subgroups generated
by the generator evaluations and their transports
under the joint \(Q\) and attained \(B\) actions on the
field factors. Their orders divide \(e\) and all
its primes are at most \(d\), since \(Q\) is a section of
a retained permutation group. Orders, generators in those
subgroups and cyclic coordinates are obtained by
prime-power tests and bounded-prime digit searches.
Use the actual field-factor orbits, transporting one
largest-order prime-power component per orbit; a cyclic
subgroup of a field of a given order is unique.
No unrestricted field unit group is searched.
The word substitutions give integer linear operations
on these cyclic coordinates. Close the tuples of
generator evaluations and the target under the \(B\)
generators and inverses, with Smith normal form:
this retains only true cocycles, so the induced action
is genuine. The kernel over \(B\) has invariant
translation image by commutativity. Remove that
image, solve the quotient derivation on the elementary
primary layers by affine calls over \(B\), and correct
all returned lifts in the kernel. At each attained
representative twist the remaining target and use the
new homogeneous subgroup. For the full correction
kernel of the map over \(B\) use multiplication
matrices of \emph{all} \(Q\)-generator evaluations,
an actual representation on that kernel subgroup.

After the reduced comparison twist again by the
actual representative. On \(1+\operatorname{rad}(C)^j\)
modulo its next power the same procedure uses
additive generator evaluations directly. Recompute
the current kernel image, twist after each attained
layer and restore its kernel at every return. All
computation is on actual words and spaces of polynomial
dimension; in particular the degree or dimension of a
recursive call never includes \(|Q|\). This proves the
required comparison of cocycles without a separate
comparison for each conjugation action on \(Q\).

\paragraph{Comparing two invertible matrices under a joint action.}
\label{rate:matrixfast}
In the affine tensor step we must find all pairs \((a,b)\) in
a given subgroup or coset of \(A\times B\) satisfying \(aL=L'b\).
Here \(L,L'\) are invertible and we are given matrices for both
linear actions. For equality up to scalars, let the maps act by
conjugation on the full endomorphism space. This preserves the
two coordinates and removes precisely the scalar ambiguity,
since only scalars commute with every endomorphism. In the
projective semilinear case we keep the endomorphisms over the
original field and view their space over the prime field.
Conjugation on scalar matrices then records the field automorphism.

Use the normal prefixes \(X_i=B\cap\bigcap_{j>i}
\ker(B\to B_j)\), \(X_0=1,\ X_t=B\).
For \(X=X_{i-1},Y=X_i\) let \(Q=Y/X\le B_i\),
whose conjugation action \(\eta_b\) uses only
the \(i\)-th coordinate. At the actual tensor call let \(P_{\rm in}\) be the homogeneous
aligned set of allowed maps when the prefix chain is formed, with its actual
\(B\)-projection and retained permutation cover. Pull
\(X,Y\) back in that set of allowed maps to give the denominator and numerator
of \(Q\) on the same retained cover. At the current prefix use the
actual attained subgroup \(P\) on this cover. That subgroup need
not still surject to the original \(B\); \(Q\) retains its indicated
preimage in \(P_{\rm in}\). At this step the surjection in
the cocycle comparison is the projection of \(P\) onto its
current image in \(B\). The degree used for \(P\) comes from
its current cover and the one for \(Q\) comes from the
original cover of \(P_{\rm in}\).
The coefficient or matrix modules built in the following
comparisons are not permutation preimages of either group. Put
\(c_{(a,b)}=aLb^{-1}(L')^{-1}\).
Maintain the exact coset in which \(c\) centralizes
the target copy \(X^{(1)}=L'X(L')^{-1}\).
Write \(X^{(0)}=LXL^{-1}\) and
\(U_\epsilon=C_{\End(W)}(X^{(\epsilon)})\).
The \(a\)-map \(\phi_a=\operatorname{Ad}(a)\)
carries \(U_0\) to \(U_1\). A lift \(y\) of
\(q\in Q\) defines
\(D_\epsilon(q)=\operatorname{Ad}(y^{(\epsilon)})
|_{U_\epsilon}\), independent of the lift. Let
\(\mathcal D_\epsilon\) be the algebra spanned by
these operators, found by word-basis closure.
The map \(\theta_b:D_0(q)\mapsto D_1(\eta_b q)\)
is an algebra isomorphism, by conjugating the
\(X,Y\) copies with \(L'bL^{-1}\). It is read from
the one bounded coordinate by genuine conjugation
words. Compare the inclusions
\(\mathcal D_\epsilon\hookrightarrow\End(U_\epsilon)\)
under \(T\mapsto\operatorname{Ad}(\phi_a)T\theta_b^{-1}\),
one genuine vector call on the actual \(A\times B_i\)
projection. A cross is handled by its genuine
representative. This is exactly the condition that
\(c y^{(1)}c^{-1}(y^{(1)})^{-1}\) lie in
\(C_1^\times\) for \(C_\epsilon=Z(U_\epsilon)\):
the error belongs to \(U_1^\times\), and the
inclusion equality says it centralizes \(U_1\).

For such \(c\), its \(Q\)-error is the cocycle
\(z_{\epsilon,c}(q)=c y^{(\epsilon)}c^{-1}
(y^{(\epsilon)})^{-1}\) with multiplicative
coefficients; here the juxtaposition is matrix
multiplication. It is lift-independent because
\(c\) centralizes \(X^{(\epsilon)}\).
Products of the relative matrices multiply these
errors, since they commute with the center.
For \(h=(a,b)\) in the source stabilizer use the source
matrix on both sides, so \(c_h=aLb^{-1}L^{-1}\).
Direct multiplication gives
\[
        c_{hh'}=c_h\,{}^{LbL^{-1}}c_{h'}
                \qquad(h=(a,b)),
\]
so \(h\mapsto z_{0,c_h}\) satisfies the multiplicative
cocycle identity in \(h\) of Section~\ref{rate:unitfast}.
Indeed the product of the relative matrices gives the product
of the errors, and conjugation of the second factor induces
the action of \(b\) on the coefficients together with the
substitution \(\eta_b\) on \(Q\).
For the current representative \(h_*=(a_*,b_*)\) put
\(D_*=L'b_*L^{-1}\) and \(c_{h_*}=a_*Lb_*^{-1}(L')^{-1}\).
Then \(c_{h_*h}=c_{h_*}D_*c_hD_*^{-1}\) by cancellation.
Conjugation by \(D_*\) sends the source copy of a lift of \(q\)
to the target copy of a lift of \(\eta_{b_*}q\).
Consequently the error of \(h_*h\) at \(\eta_{b_*}q\) is
the product of \(z_{1,c_{h_*}}(\eta_{b_*}q)\) and
\(D_*z_{0,c_h}(q)D_*^{-1}\). This product is one precisely
when \(z_{0,c_h}(q)=u(q)\), where
\[
             u(q)=D_*^{-1}z_{1,c_{h_*}}(\eta_{b_*}q)^{-1}D_* .
\]
This is the target in the source coordinates. Apply the
cocycle comparison to the current image in \(B\).
It gives the whole new coset centralizing \(Y^{(1)}\);
the next prefix is entered once.

At the final prefix the homogeneous \(h\mapsto c_h\)
is a homomorphism because \(c_h\) centralizes the
source copy of \(B\). The image of its kernel over
\(A\) lies in that copy of \(B\) and centralizes it,
so is abelian and commutes with the relative matrices
and the transported target. Take its commutant in
\(\End(W)\). Conjugation by \(c_h\) on this commutant
factors through \(A\): compare the identity to the
required target conjugation by one vector call there.
In the attained coset the remaining discrepancy lies
in the abelian units of the commutant center.
Apply the solvable vector comparison to this actual
image for exact matrix equality, and lift.
There are polynomially many calls, only on \(A\),
\(B\), or \(A\) plus one bounded coordinate, with
no coordinate-value enumeration enclosing a call.

\paragraph{Genuine affine tensors.}
\label{rate:affinetensor}
For \(V(t)\) first restrict scalars to the prime field,
even for a call submitted over an extension. The
translation image of a kernel is only prime-linear;
an extension-field simple grade need not suffice.
Take a top \(\mathbb F_p\)-simple quotient under the
actual current homogeneous group. Match it first, pull back
the full answer, and continue in the attained affine
fiber; this is a successive dimension descent.
On a simple grade split the bounded coordinates
as equally as possible into \(A,B\), keeping the
solvable coordinate on \(A\). The actual kernels
\(N_A,N_B\) over the two projections are commuting
normal subgroups \emph{in the effective product}.
Their chosen lifts on the permutation cover can
fail to commute, with commutator in the known
coordinate denominator. The latter kills the
whole affine action. Compute conjugations and
generator substitutions in the effective section,
using actual preimages and the denominator words,
which have identity linear action and zero
cocycle value. If \(N_A\) acts linearly trivially,
its offsets span either zero or the entire simple
module. In the first case solve through the \(A\)
projection; in the second correct from the actual
translations and adjoin their kernel.

Otherwise its fixed space is zero by simplicity.
The map
\[
       v\longmapsto J_v(n)=d(n)+(\rho(n)-1)v
                                  \quad(n\in N_A)
\]
is injective, with
\(J_{h\cdot v}(n)=\rho(h)J_v(h^{-1}nh)\).
Resolve the \(N_A\)-isotypes (their socle is invariant,
so the restriction is semisimple). Use each rational
type's own splitting field and all its conjugates.
On an absolute isotype \(U\otimes W\), the \(U\)
intertwiner is projectively through \(B\), since
\(N_B\) centralizes \(N_A\); after that intertwiner the
remaining matrix is on \(W\), projectively through \(A\).
An isotype component of \(J_v\) is thus a tensor in
\(Z^1(N_A,U)\otimes W\), with conjugation substitution
included on the \(B\) side. For a pair of aligned
isotypes start with the coefficient cocycles of the
two tensors and close their evaluation span under
the projected \(B\)-generators and their
inverses. The evaluation uses the effective \(N_A\)
generators and the genuine conjugation words just
described. All retained entries are true cocycles.
Evaluation is injective on those, so the projective
generator formulas compose on the closed span, and
dimensions are polynomial in the given data.

At an actual isotype alignment compare the two
flattening supports by \(S\) on their respective halves.
After alignment the tensor is an invertible map from
one dual support to the other, up to scalar. Use the
coupled matrix bridge, keeping the actual mixed subgroup.
Then impose the remaining scalar equality on
the source line by the solvable vector comparison.
Zero tensors need only the isotype maps; unequal ranks
are impossible. Complete all such maps of isotypes within each side and between the sides and assemble by
the static occupied rule. Their equality is equality
of \(J_v\), hence of the original affine point. No
half projection was allowed to make its own independent
choice of a transporter.

\paragraph{Prime width on a subspace chain.}
In a projective input over \(F\), measure coefficient
width by \(n_p=[F:\mathbb F_p]\dim_F V\).
At a coordinate deletion the field and width are
unchanged. At an irreducible ambient grade, a rational
block of the lifted \(N\)-algebra is \(\operatorname{Mat}_a(E)\)
with \(E/F\) of degree \(d\) and multiplicity \(m\).
Its summand has \(F\)-dimension \(dam\); after extension
each absolute isotype has multiplicity space \(E^m\).
The actual one-slot subspace child is on just that
space (or its subquotient), so
\[
        [E:\mathbb F_p]m\le [F:\mathbb F_p]\dim_F V .
\]
To see the inequality, use the tower law for the field degrees.
The multiplicity space contributes \(dm\) dimensions over \(F\),
whereas the whole block contributes \(dam\), with at least
one copy of each multiplicity coordinate.
Do not send the whole family of conjugate slots to a
recursive subspace call. Compare individual maps,
then merge them on the common group. A composition
grade cannot increase prime width; its irreducible
comparison uses its original ambient grade group.
Complement fibers and the inverse-algebra embedding
go to \(V\), not to subspace comparisons on larger
coefficient spaces. In particular there are no recursive
calls on the ambient corners.

Recompress the generators on their unchanged retained
preimages after each restriction, and reset the field
chart on each child. A subspace-only chain passes just
these generators and actions on its nonincreasing
prime-width module. Temporary full split spaces,
contraction arrays, word bases and completed map
tables are not fields, domains or dimensions of its
children. The optional solvable coordinate stays on
its original data. This bounds the entire chain by
one fixed polynomial in its entering width and original
static sizes, not by a fresh power per unit decrease.

\paragraph{The additive coordinate-order bound.}
In \(S(t)\) use Section~\ref{short:medium-product-subspaces};
its recursive \(S\)-edges delete a coordinate and an
unchanged-count edge enters \(V(t)\). From \(V(t)\)
each oracle takes at most \(\lceil t/2\rceil+1\)
bounded coordinates; for \(t\ge4\) this decreases
\(t-3\) by at least a factor of two. There are only
\(O(1+\log(2+t))\) vector levels and \(O(1+t)\)
total levels in a dependence path. All branching
into oracle work is polynomial in the original-size
parameters and dimensions, with no factor \(M\).
The local factors \(M^{O(1)}\), including the base,
therefore enter by their maximum times the number
of cells. Completed occupied sweeps add at most
one \(O(k^2/s)\) log charge per vector level and
at a terminal; none encloses another recursive
subspace call.

Only an \(S\)-to-\(V\) transition and the comparison
outputs at a \(V\)-cell enlarge the coefficient size
by a fixed power. At a \(V\)-cell its successive
affine grades return to their initial affine domain
and the matrix prefixes keep the old matrix spaces;
their setup is not a new module size at each step.
With \(L\) bounding the old cover, field degrees,
characteristics, auxiliary sizes and optional
solvable-coordinate data, every logarithmic size
along the path is at most
\[
 C^{O(1+\log(t+2))}\log(2+L)
                  \le (2+t)^{O(1)}\log(2+L).
\]
This bound uses that the base \(C\) is absolute, so raising
it to a logarithmic power gives a polynomial in the number
of coordinates.
The \(O(1+t)\) path length adds only a polynomial
log coefficient to the count of arithmetic cells;
each fanout is polynomial in the indicated sizes
apart from the separate, local \(M^{O(1)}\) factor.
Thus the auxiliary coefficient \(b'\) is
\((2+A+B+c+t)^{O(1)}\), not exponential in \(t\).
The static orbit cutoff exponent and auxiliary
log-size coefficient are polynomial in \(b'+s\).
Neither is a new retained width, field, \GroupClass{}
order coefficient or argument to a recursive
subspace comparison.

\paragraph{The size threshold for the terminal comparison.}
For a single position in the graph algorithm use the
compressed retained companion \(D_c\) of
Section~\ref{short:compact-slot-cover}, retaining
the \GroupClass{}-coordinate and the effective slot action.
After the actual \(B_2\) corrections its kernel
fixes the effective affine values. In the
projective-multiplicity pullback keep two genuine
copies of this image in \GroupClass{}, one for the candidate
coordinate and one for \(Z_0\). The inner maps
are read on the former, the projective slot action
on the latter. All subsequent coordinate
restrictions and linear actions use these same
preimages. On the tag action the artificial kernel
only permutes repetitions, already taken as its
orbits. Check the stated kernel inclusion on each
actual traversed union, including its tags: a kernel
generator must have identity permutation there.
The given faithful representation used here is that
of the indicated cover. Operations on the effective quotient
use preimages in this cover.

Apply Section~\ref{short:auxiliary-boundary}
on these given faithful \GroupClass{} domains.
Their true original order, fanout and reciprocal
coefficients have only the fixed polynomial
changes of that boundary. The expanded orbit size
and \(b'\) enter \emph{only} the polynomial
auxiliary lower bound of Section~\ref{short:auxiliary-boundary}.
In particular the minimum original scale is at most
quasipolynomial in the
original parameters, which are polynomial in \(x\)
on this path; the floor in an installed auxiliary
coefficient remains polynomial. For the stand-alone
case without this supplied port, use the actual
induced image on the small union. If the algorithm for \GroupClass{} measures its own log degree, give it
reciprocal \(s\,O((b+D+1)^2)\), with a large enough
constant, for accuracy \(s\) in scale \(k\).
This gives the
version in which the threshold at the original scale may also take
the polynomial auxiliary parameter.
These distinctions give the stated cost
\[
    M^{O(1)}
    2^{O((1+\log(2+t))k^2/s)}
    2^{(2+A+B+c+t+s)^{O(1)}k\log(2+k)}
\]
times an absolute polynomial in the input.
In particular \(\log M=O_A(k^2/x)\) and
\(s=\lceil x(t+1)\rceil\) give the required
\(O_A(k^2/x)\) log charge after the stated floors.
No numerical floor is iterated through sequential
calls.
A complete source stabilizer is returned even if the
cross is empty.
\end{proof}

\section{Linear comparison on a single constituent}
\label{app:L}

The input here is one constituent of the coefficient problem. Two
actions must be kept together. A normal subgroup acts on a simple
module, while the ambient group may also act on its multiplicity
space. Comparing the two projected actions separately could combine
maps that have no common preimage. We therefore keep the group
acting on the incidence data and take all restrictions in this group.
The resulting comparison is stated in
Proposition~\ref{rate:mixedmedium}. Lemma~\ref{rate:mediumascent}
isolates the case used in Appendix~\ref{app:M}, where the \GroupClass{}-projection already satisfies the intermediate order bound.

\subsection{A constituent and the \GroupClass{}-action retained with it}
\label{rate:relativeslots}\label{rate:slotcompanion}
Use the genuine aligned incidence cover \(D\) of an attained
\(G_0\le C\times L\), with original-degree witness domain.
The actual incidence kernel and \(B=\ker\pi_C\) are fine-low,
even if \(L\) is not. The fine preimage \(\widehat B\le D\)
acts on a simple type \(Z\) in the supplied witness permutation
flag. At a semisimple grade the isotype is \(Z\otimes W\).
Apply Lemma~\ref{rate:relativespan} to the whole original-degree
incidence cover and \(\widehat B\). It gives \(D'\le D\) with index bounded by the original degree bound and \(Z'\), the span of its chosen line orbit. The actual
set of allowed maps on the original coordinate is \(G'=\operatorname{im}(D'\to
G_0)\), not a saturation of its \(L\)-projection. The intersection
\(B\cap G'\) is precisely the image of \(\widehat B\cap D'\), so
its action on \(Z'\otimes W\) has the fine linear bound on \(Z'\).
The other factor is a multiplicity space, with \(\widehat B\)
acting trivially. Retain all translates with their tags: they
span the isotype by irreducibility of \(Z\), and their number satisfies the degree bound by the index. The dual tests separate the whole grade.
A pure \GroupClass{} subgroup in \(G'\) centralizes \(B\); on this
isotype it acts only on \(W\), hence commutes with the indicated
projection to the slot. Subsequent restrictions use these
ambient tags, not a new semisimplicity claim.

For the whole slot retain two lists of primitive actions from
the one supporting path, pulling back along its actual
stabilizers to \(D'\). Record the \emph{entire} primitive block
action at each transitive step. Those with large nonregular
alternating socle go to \(L_1\); the rest go to \(H\).
The former have fine width: the transitive normal image of the
current fine group contains that unique nonregular socle, and
outer and factor-permutation actions have only
\(O(\log s)\) factors on a block set of size \(s\). Their
alternating widths and nonalternating order cutoffs follow by
heredity and this small factor-permutation size.
All other primitive actions have log order
\(O(\log^2(s+2))\) by the affine, regular or nonalternating
primitive estimates in the span proof, using the retained
permutation size rather than a width of the whole normalizer.
Thus their disjoint joint image belongs to \GroupClass{},
since \(\sum\log s\le\log t\) on the true supporting path.
Both disjoint block domains are within the degree bound. The large alternating
actions are recorded, not enumerated, and \(L_1\) has no
large-width inherited \(L\)-coordinate in it.

Write \(C_1\) for the attained old \GroupClass{}-projection and keep
\[
 \Gamma=\operatorname{im}\bigl(D'\longrightarrow (C_1\times H)
                                      \times L_1\bigr).
\]
Its kernel and its kernel over \(C_1\) are fine, as restrictions
or images of \(\widehat B\). The whole slot action factors
linearly, not just projectively: a kernel element belongs to
\(\widehat B\); at an intransitive step the relevant ordinary
constituent factors through the chosen supporting orbit, and
at a transitive step the recorded action makes the element
belong to \(B_0\), so its matrix on \(U\otimes W\) is
\(R_U(b)\otimes1\) exactly. At degree one the matrix is identity;
read back up the supporting path. The initial multiplicity
factor is already fixed by \(\widehat B\). Retain the same
witness domain and its flag, restrict it on the actual slot,
and use copies for scalar extension. The extra kernel of
the new cover map is fine. All computations consist of the
prepared path and retained ordinary generator operations.

For the separate heavy transfer, require a heavy cutoff
excluding every heavy factor of the \emph{old} \(L\). Keep the
actual joint image of \(D'\) in \(\Gamma\times G'\), with
common \(C_1\). The quotient of \(\Gamma\) by the image of
the kernel of the old \(L\)-projection is a section of old
\(L\). It therefore kills the pure heavy residual in
\(\Gamma\), which has no nontrivial heavy-free quotient.
Every such residual element has an actual companion lift
whose old action is \((c,1)\). The matrix action is the
same by the proven linear factorization. The residuals
project onto one another at that cutoff, since epimorphisms
carry cutoff residuals onto cutoff residuals; the fine
kernel over \(C_1\) adds no heavy factors. The defining
parts are matched by the opposite-characteristic test in
the residual subgroup for \GroupClass{} proof, not by identification of
abstract group names. Transport the actual natural chart
of the simple quotient and take a minimal lift over the
old supported scalar in this actual preserving preimage by
Lemma~\ref{short:constructive-minimal-cover}. With the paired
\(p\)-kernel bound of the transported old heavy comparison,
use the simultaneous Sylow representatives of
Section~\ref{short:prime-transfer} in the physical preimage
of the complete prescribed cycle group. The test is on their
paired linear and scalar action, not on their orders in an
invisible physical kernel. Coprime semisimplicity passes the weight bound
to every invariant subquotient. The companion translation
kernel, if still present, has old image in \(B\); pure heavy
lifts commute with it in that old action, so its
translation space is heavy-trivial. None of this applies
at the fine cutoff, where the old \(L\) can contain medium
factors.

\begin{lemma}[Classical weight spaces]\label{as:symbol}
Let \(T_0\) be a product of boundedly many large natural
classical groups \(\SL,\mathrm{SU},\mathrm{Sp},\Omega\), of
natural dimensions \(\Theta_{\rm fixed}(k)\) over bounded
fields of characteristics different from \(p\). Let \(M\ne0\)
be any module for this product, of small dimension over
\(\F_p\). Extend scalars to a finite field \(E\) containing
the roots of unity of orders the defining primes. There
is a nonzero subspace \(B\le M_E\) selected by a product
of character projections, at most one per factor, each
specified by a bounded frame. Complementary supported groups
of bounded codimension preserve these projections. Over an
algebraic closure there is a decomposition
\[
                      B=H\otimes D
\]
with the following properties.
\begin{enumerate}
\item The complementary groups act on \(H\) alone. The
algebra \(\End(H)\otimes1\) on \(B\) is given by operators
from the group algebra of \(T_0\) preserving \(B\).
\item \(H^{\otimes4}\) is spanned by tensors each fixed
by further supported complementary groups of bounded
codimension. In particular \(B^{\otimes4}\) is spanned by
such tensors, with unrestricted multiplicity factors.
\end{enumerate}
The codimension bounds depend only on the fixed parameters
and the exponent in the dimension bound, not on the module.
\end{lemma}

\begin{proof}
Write \(Q\) for a natural field of size \(q\), \(l\) for
its characteristic, and \(\chi\) for a nontrivial \(E\)-valued
character of \(\F_l^+\). For all these large groups and their
complements a noncentral element normally generates: the group
is perfect with simple quotient by its center. In particular
this applies to a nonidentity unipotent. All additive
subgroups used for character projections are diagonalizable
since \(p\ne l\). We may first prove the assertions concerning
matrix algebras and spans over an algebraic closure. A
containment in a sum of fixed spaces over \(E\) can be checked
after any extension, by linear algebra.

\paragraph{The linear groups.}
On \(V=X\oplus Y\) consider the shears \(t:X\to Y\), and
write their characters by the trace pairing
\(\chi(\operatorname{Tr}_{Q/\F_l}\operatorname{tr}(At))\),
\(A:Y\to X\). Let \(r\) be the maximum rank of an occurring
character over all such splittings. It is bounded. Indeed if
a fixed \(b\)-minor is invertible, restrict to just these
source and target axes and reallocate the remaining coordinates
to give a balanced rectangle. Some occurring extension has
rank \(r'\ge b\). Its orbit under the two special linear
Levi factors has size at least
\(q^{r'(\dim V-r')-O(1)}\): choose image, kernel, and
the isomorphism in between, losing at most \((q-1)^2\)
in passing to the special groups. For \(b\) sufficiently
large this exceeds \(\dim M\).

If \(r=0\) the factor acts trivially. Otherwise take an
attaining rectangle and reduce the source to the \(r\)
axes of an invertible minor, putting discarded source axes
into the target. Extend the restricted character on the
retained rectangle; its rank is still \(r\).
Write \(Y=Y_0\oplus D_0\) with \(D_0=\ker A\).
The selected weight space is fixed pointwise by
\(\SL(D_0)\). To see this take \(D_0=Qu\oplus D_1\).
Restrict to shears into \(Y_0\oplus D_1\) and add \(u\)
to the source. In every occurring extension the new row
vanishes on \(D_1\), since the original rows vanish there,
are independent on \(Y_0\), and rank cannot increase.
The weight space is therefore fixed by all shears from
\(u\) to \(D_1\), which as the splitting varies generate
\(\SL(D_0)\). This factor needs no \(H\)-space other than
a line. Its projection used only the source and the chosen
complementary data of bounded dimension.

\paragraph{Unipotents for the groups preserving a form.}
Choose a totally isotropic \(X\), totally singular in quadratic
type, and a paired space \(X'\), with
\(V=X\oplus W\oplus X'\). Use transpose or Hermitian transpose
\({}^\dagger\) as appropriate. The form matrix is
\[
 J=\begin{pmatrix}0&0&1\\0&B_0&0\\\epsilon 1&0&0\end{pmatrix},
 \qquad B_0^\dagger=\epsilon B_0 ,
\]
where \(1\) denotes the relevant identity, and
\(\epsilon=-1\) for symplectic, \(1\) otherwise. In even
orthogonal type use the polar matrix and quadratic form
\(x^t x'+Q_W(w)\); odd-dimensional orthogonal type in
characteristic two is taken in its symplectic realization.
For \(t:X'\to W\) use
\begin{equation}\label{as:shape}
 n(t,u)=
 \begin{pmatrix}
  1&-\epsilon t^\dagger B_0&u\\
  0&1&t\\
  0&0&1
 \end{pmatrix},\quad
 u^\dagger+\epsilon u=-t^\dagger B_0t .
\end{equation}
The first formula specifies the unipotent matrix. In the
identity expressing preservation of the displayed form the
off-diagonal blocks cancel by the chosen adjoint block, and
the bottom-right block gives the condition on \(u\).
In even quadratic type require also \(u_{ii}=Q_W(t_i)\),
where \(t_i\) are the columns. The equations are solvable:
in odd characteristic put \(u=z-(\epsilon/2)t^\dagger B_0t\),
\(z^\dagger=-\epsilon z\); in even characteristic solve
off the diagonal first, using surjectivity of the Hermitian
field trace on the diagonal or the alternating polar condition.
Substitution proves the form conditions, and
\[
 n(t,u)n(s,v)=n(t+s,u+v-\epsilon t^\dagger B_0s).
\]
This product follows by block multiplication. The cross
term in the upper-right block is the product of the first
matrix's upper-middle block with the second matrix's
middle-right block.
These elements lie in the stated groups by determinant, and
in odd orthogonal type by odd order modulo the spinor
kernel. In even quadratic type use the Dickson invariant
\(\rk(n-1)\bmod 2\). For \(t=0\) the matrix \(u\) is
alternating and has even rank. For one nonzero column \(t_i\)
choose just the corresponding diagonal entry of \(u\);
the rank is two, with images spanning the \(i\)-th \(X\)-axis
and the column with \(W\)-part \(t_i\). Multiply these
single-column elements; the correction has \(t=0\).
This proves membership also in \(\Omega\).

The subgroup \(Z_X\) with \(t=0\) is central in this
unipotent group. We specify its characters and their ranks.
\begin{enumerate}
\item For \(l\) odd take \(A^\dagger=-\epsilon A\) and
\(\chi(\operatorname{Tr}_{Q/\F_l}\operatorname{tr}(Au))\);
use \(\rk A\). The full trace pairing is nondegenerate
and invariant under \({}^\dagger\), with opposite eigenspaces
orthogonal, so its restriction is nondegenerate.
\item For \(l=2\) in unitary type, \(u,A\) are Hermitian;
apply \(\chi\) to the trace of \(\operatorname{tr}(Au)\)
from the fixed field \(Q_0\) to \(\F_2\). Pair diagonals
directly and each off-diagonal pair by the trace
\(Q\to Q_0\). Again use \(\rk A\).
\item For \(l=2\) in symplectic or quadratic type, \(u\)
is symmetric or alternating, respectively. Use
\(\chi(\operatorname{Tr}_{Q/\F_2}\operatorname{tr}(Au))\);
\(A\) is arbitrary modulo alternating or symmetric matrices,
respectively. In both cases rank means the rank of
\(\Delta=A+A^t\). In the symplectic case retain the
\emph{whole} character, even when it has a part invisible
on the alternating subgroup.
\end{enumerate}

Let \(r\) be the maximum occurring rank over all the
isotropic lists. Extend any list to a maximal one, of
length \(m=\Theta_{\rm fixed}(k)\). Restriction of characters
restricts the indicated form or polar matrix by principal
blocks, so an attaining list can be taken maximal. There the
Levi contains \(\SL_m(Q)\) acting by congruence. A rank-\(r\)
form has at least
\[
                   q^{r(m-r)+r(r-1)/2-O(1)}
\]
images: choose the radical, then bound the isometry group
on the nondegenerate part by \(q^{r(r+1)/2}\), choosing
successive basis images with prescribed independent pairings
with preceding ones. Passing to the special linear group
loses a bounded factor. In even symplectic type counting
only the polar images suffices. Hence \(r\) is bounded.
Rank zero forces trivial action by normal generation: in
even symplectic type all the weights then kill the alternating
subgroup of the center, which contains nonidentity elements
on lists of length at least two. The other cases use the
whole center on such lists. For \(r>0\), choose coordinates
on a nondegenerate part and restrict the attaining character
to the resulting \(r\)-list. We obtain a nonzero weight space
\(M_A\) with invertible \(A\) or invertible \(\Delta\).

\paragraph{The symbol algebra.}
Put \(U=\Hom_Q(X',W)\) as a prime-field space. For each
\(t\) choose a solution \(u_t\) in \eqref{as:shape}, with
\(z=0\) for odd \(l\) and \(u_0=0\). Let \(L_t\) be the
action on \(M_A\). Then
\[
 L_tL_s=\alpha(t,s)L_{t+s},\qquad
 [L_t,L_s]=\chi(b(t,s))\,1
\]
where the commutator denotes \(L_tL_sL_t^{-1}L_s^{-1}\).
For odd \(l\),
\[
 b(t,s)=\epsilon\operatorname{Tr}_{Q/\F_l}
       \operatorname{tr}\big(A(s^\dagger B_0t-t^\dagger B_0s)\big),
       \qquad\alpha(t,s)=\chi(b(t,s)/2).
\]
Taking adjoints in the trace shows that the two terms add
to \(2\epsilon\operatorname{Tr}_{Q/\F_l}
\operatorname{tr}(As^\dagger B_0t)\). For \(l=2\) the
multipliers are signs, and
\[
 b(t,s)=
 \begin{cases}
 \operatorname{Tr}_{Q/\F_2}\operatorname{tr}(At^\dagger B_0s)
      &\text{in unitary type},\\
 \operatorname{Tr}_{Q/\F_2}\operatorname{tr}(\Delta t^t B_0s)
      &\text{otherwise}.
 \end{cases}
\]
Indeed the upper-right commutator block is then
\(t^\dagger B_0s+s^\dagger B_0t\). In unitary type this
introduces the trace to the fixed field before the trace to
\(\F_2\); in the other cases it gives the polar matrix.
In every case \(b\) is alternating and nondegenerate by the
invertibility just proved and that of \(B_0\).

Over an algebraic closure the abstract twisted algebra on the
symbols \(L_t\) is a full matrix algebra \(\End(H_1)\) of
dimension \(|U|\). Indeed it is a central character summand
of the ordinary group algebra of the central extension by
the \(l\)-th roots defined by \(\alpha\), semisimple since
\(p\ne l\). Its center is scalar, since conjugation by
symbols is diagonal on the symbol basis and only the zero
symbol parameter commutes with all of them. Consequently the
nonzero action on \(M_A\) is faithful on this algebra, and
\(M_A=H_1\otimes D_1\) by matrix units. On any prime-field
subspace of \(U\) where the symbols multiply genuinely,
all character multiplicities on \(H_1\) are equal:
conjugating by the symbols realizes every character twist by
nondegeneracy of \(b\). In particular the fixed space is
nonzero, and is a line for a Lagrangian.

\paragraph{The complementary action is trivial on \(D_1\).}
Let \(T'\) be the complementary derived group on \(W\).
It preserves \(M_A\) and sends \(L_t\) by conjugation to
\(L_{gt}\) for odd \(l\), or to a sign times \(L_{gt}\)
for \(l=2\). Since every automorphism of a full matrix
algebra is inner, its action on \(M_A\) has the form
\(h_g\otimes d_g\), initially up to scalars, and induces
a homomorphism into the projective group on \(D_1\).

Choose a totally isotropic \(Y\le W\) of dimension two,
totally singular in quadratic type. For
\(U_0=\Hom_Q(X',Y)\) the matrices \(n(t,0)\) form the cross
entries of \(Z_{X+Y}\). Use \(u_t=0\) for them also when
\(l=2\). Thus the symbols on \(U_0\) multiply genuinely.
On \(H_1^{U_0}\otimes D_1\), the complementary \(Z_Y\)
acts trivially, with the qualification that it is enough
in even symplectic type to test its alternating subgroup.
Otherwise take an occurring nontrivial character there and
extend on the commuting center \(Z_{X+Y}\). Its cross
entries vanish, and the rank matrix is block diagonal with
the original invertible block and a nonzero block from \(Y\).
In even symplectic type nontriviality on the alternating
subgroup is exactly what ensures a nonzero polar block.
This contradicts maximality of \(r\).
As \(H_1^{U_0}\ne0\), the corresponding \(d_g\) must be
scalar. These elements normally generate \(T'\), so this
holds throughout. Absorb the scalar into \(h_g\); the action
on this factor is now a genuine representation on \(H_1\)
alone. All other components commute with the full symbol
algebra and hence act on \(D_1\) alone.

\paragraph{Four places.}
In \(U^4\) use the orthogonal sum of the four commutator
forms and the fourfold tensor symbols. For odd \(l\) choose
a totally isotropic plane \(E_0\) for the usual dot product
on \(\F_l^4\): take
\((1,0,a,b_0),(0,1,-b_0,a)\) with \(a^2+b_0^2=-1\),
possible since squares and negative one minus squares both
have cardinality \((l+1)/2\). On \(E_0\otimes U\) the
multipliers cancel by the formula for \(\alpha\).
For \(l=2\) use instead the symbols
\(L_t\otimes L_t\otimes L_s\otimes L_s\);
the signs cancel in pairs. In both cases the parameters
form a Lagrangian and the symbols multiply genuinely. Their
common fixed space in \(H_1^{\otimes4}\) is a line by the
same character count. It is \(T'\)-invariant, since even
the possible conjugation signs cancel in pairs. It is
pointwise fixed by perfection of \(T'\).

Apply four independent symbols to a nonzero vector on the
line. These images span by the full matrix algebra property.
They are not asserted to arise from four independent motions
in the original group. Each is fixed by the subgroup of
\(T'\) fixing the columns of the four parameters: for
\(gt=t\), the upper-right block \(u_t\) of \eqref{as:shape}
is unchanged, so there is no residual sign. Enlarge the
bounded list of columns to a nondegenerate summand of bounded
dimension by adjoining partners for its radical. The derived
group on the orthogonal complement, with its inherited form,
fixes the vector.

Process the factors successively on the multiplicity left
by preceding ones. Each space is selected by an actual
weight projection on the original module, with identity
allowed at rank zero. Their product selects \(B\). Take
the tensor product of the \(H_1\)'s and of the corresponding
four-place spanning sets, reordering tensor positions.
This gives both assertions, with four places in total, not
four per component of the original module.
\end{proof}

\paragraph{Constructing the weight at the comparison scale.}
\label{short:constructive-opposite-weight}
In Lemma~\ref{as:symbol} the maximal ranks can be found without
enumerating the characters on a full-size shear group. For the
actual factors of \(T_0\) let \(P\) bound their number, the reciprocal
of their natural rank in units of \(k\), their field logarithms, and
their total natural width in bits in units of \(k\), and include
the retained coefficient bound \(\log_2 p/k\) in \(P\).
Use the already paid bound \(\log_2(2+\dim_{\F_p}A')\le bk\).
These can be any supplied upper bounds;
ranks and eigenspaces in the search are the actual ones. The following
search costs
\[
       2^{(2+P+b)^{O(1)}k}
           \operatorname{poly}(\text{explicit input}),
\]
at a polynomial floor in \(2+P+b\). The multiplicative polynomial
has absolute degree. The coefficient \(b\) is used only in this
auxiliary work and its floor, not in the given faithful domain
or in a subsequent width or \GroupClass{}-order bound.

For the linear factor on an \(n\)-space over \(Q\), consider a
character of rank \(r\) as in the proof of Lemma~\ref{as:symbol}.
Keep any nonsingular minor and reallocate axes outside it to
balanced shears. A nonzero simultaneous eigenspace on the
restricted shears has a nonzero extension to the balanced
abelian group: its restriction is semisimple, because the
defining prime \(\ell\) of \(Q\) differs from \(p\).
The extended rank \(r'\) is at least the minor rank, and
\(r'\le n/2\). In balanced sides of dimensions \(u,v\) the
number of rank-\(r'\) matrices is
\[
\genfrac{[}{]}{0pt}{}{u}{r'}_q
   \genfrac{[}{]}{0pt}{}{v}{r'}_q\,|\GL_{r'}(q)|
          \ \ge\ c\,q^{r'(u+v-r')},
       \qquad q=|Q|,
\]
where \(q\) is the field size. The lower bound follows from
the product formulas for the two Gaussian coefficients and
the general linear group. Each Gaussian coefficient is at
least its leading power of the field size, and the normalized
order of the general linear group is bounded below by the
positive infinite product of the factors \(1-2^{-j}\) over
positive integers \(j\). We may use this product as the
absolute constant \(c\). The full general linear pairs are
transitive on these characters; passing to the two special
linear factors loses at most \((q-1)^2\). Distinct weights
have disjoint nonzero weight spaces. Since \(u+v=n\), this
gives
\[
      r\le C\left(1+\frac{\log(2+\dim_{\F_p}A')}
                                  {n\log q}\right).
\]
Indeed the balanced rank is at most half the sum of the two
dimensions, so the exponent in the orbit lower bound is at
least half the product of that rank and \(n\). Taking logarithms
and absorbing the loss from the two determinants gives the
displayed bound for any minor of that rank or smaller.
One may choose a minor of rank \(r\), including when an
attaining rectangle was not balanced.

For a factor preserving a form, extend the isotropic list to a maximal
one of length \(m\). Every occurring character extends to
this abelian center; its indicated rank (polar rank in
the characteristic-two symplectic case) can only increase.
For a rank \(r\) form, choose the radical and then count
nondegenerate forms on the quotient. On the nondegenerate
quotient the isometry group has order at most
\(q^{r(r+1)/2}\): with \(i\) basis images chosen, there are
at most \(q^{r-i}\) next-image choices with prescribed
pairings. The same bound applies to Hermitian equations,
using the stated variance in the known variable. Passing
to the special linear Levi loses at most a factor \(q-1\).
Consequently there are at least
\(c q^{r(m-r)+r(r-1)/2-1}\) occurring distinct weights,
or distinct polars of occurring weights in the
characteristic-two symplectic case. Here
\(r(m-r)+r(r-1)/2\ge r(m-1)/2\). This gives the same
rank bound with \(m\) in place of \(n\). The natural
Witt ranks are bounded below in units of \(k/P\).
Thus a common integer \(r_0=(2+P+b)^{O(1)}\) bounds
all the maxima. Enlarge the polynomial floor if necessary
so the supported ranks have room for all the following
bounded frames and their indicated spare partners.

Use actual copies of the finite coefficient field. They
can be constructed without scanning an extension field:
starting with the current field, take a field factor of
its algebra with \(X^\ell=1\) in which \(X\ne1\), for each
opposite \(\ell\). The algebra is separable; viewed over
\(\F_p\), its fixed algebra under the \(p\)-power map
is a product of copies of \(\F_p\). A basis of this fixed
algebra separates its factors. Compute its idempotents by
splitting successively into the eigenspaces of multiplication
by each basis element with values in \(\F_p\), testing the at
most \(p\) values by linear algebra. The nonzero summands
are the actual field factors. Their degrees multiply by
at most the product of the \(\ell\)'s in this procedure,
so the logarithm of this extra degree is polynomial in
\(P\). The cost is polynomial in \(p\), in those explicit
degrees, and in the input; \(\log p\) has its retained
bound at this port. A defining-prime root of unity is
specified by the residue of \(X\), not by an unconstrained
multiplicative group operation.

In a linear factor enumerate splits \(Q^n=X\oplus Y\)
with \(\dim_Q X\le r_0\), naming a basis of \(X\) and its
dual linear forms whose common kernel is \(Y\). For each,
enumerate all character matrices \(A:Y\to X\) and compute
their simultaneous weight spaces by the actual shear
matrices on an \(\F_\ell\)-basis of its entries. Such matrices
and their lifts in \(H_a\) are read on the original quotient
and its supplied preimage; all choices of lift differ by
the already removed \(N_a\) on this module. Use words in
the actual natural chart, traced to their supplied generators
and lifted through the actual projection \(H_a\to\pi H_a\).
For maximal
rank \(r>0\), an attaining rectangle can be restricted
to \(r\) source axes of its full-rank minor, with the other
axes moved into the target. A nonzero weight on the
restricted shears extends to these larger shears with
the same rank, since the new source has dimension \(r\).
Thus the bounded list includes a full-rank attaining
rectangle. Recover \(Y_0\) and \(\ker A\) by the actual
matrix. This uses at most \(q^{O(n r_0+r_0^2)}\) tests,
and not a traversal of arbitrary large frame maps.

In a factor preserving a form enumerate actual isotropic lists of
length at most \(r_0\) with their paired complements
(in quadratic type use singular lists), and the genuine
characters of the displayed center on such a list.
They are the matrices or prime-trace parameters used
in Lemma~\ref{as:symbol}; in characteristic two retain
the whole character even when the choice of maximal rank
is made from its polar. Solve the weight equations from
a prime basis of the center, using actual lifts in \(H_a\).
An attaining maximal-list character restricts on a
nondegenerate part of its form or polar to a short list
of length \(r\) with the same rank, so this bounded
test attains the true maximum as well. Choose the
maximum nonzero rank and take the entire corresponding
weight space, never a selected eigenspace line. Rank zero
uses the trivial action branch of the symbol proof.
The enumeration has the same \(q^{O(n r_0+r_0^2)}\)
bound. It is also valid in the standard symplectic
model of odd-dimensional characteristic-two
orthogonal type. Apply the search successively to the
current whole weight subspace for the pure factors:
other factors commute with the already chosen weight
operators. Conceptual multiplicity-space factorizations
in the symbol proof need not be constructed.

The supported groups used for the four-place span
may be taken from a second explicit list of bounded
complementary frames. Four symbol arguments have at
most \(4r\) columns, and adjoining paired partners
and the (bounded) orientation reserve costs \(O(1+r)\)
axes. They are actual nondegenerate completions in
the indicated chart. Enumerating a full list of this
bound, and keeping the actual perfect supported
subgroups on their complements, includes one actual
stabilizer for every term of the spanning proof. It does
not enumerate every four-place term or a possible
perfect lift. For a supported group in \(\pi H_a\), one
actual lift for each of its generators together with \(N_a\)
generates its full preimage in \(H_a\). Take the stable
derived subgroups as in the direct-core construction below.
This supplies the
whole fixed-space tags, and they may be joined with
the distinct heavy frame list on its original guard.

A selection in this procedure is a source choice
followed by closure under the group and
Frobenius, not an independently selected matching
target frame. For example, if the induced automorphism
of \(T\) at \(j\in J'_a\) is inner by an element of the
chosen complementary group, correct that automorphism
by its genuine lift in \(H_a\). The remaining
conjugation is identity modulo \(N_a\), so it fixes the
weight projector on \((A')^{N_a}\); the correcting
complementary action preserves it as well. This
justifies the stated bound on the whole-weight orbit.
All orbit subspaces, complement comparisons and
lifts use the actions. This step neither
requires a common field representation nor changes
the roles or kernels of the existing opposite or
heavy comparison.

\begin{lemma}[Fine normalizers of actual supported cores]
\label{short:fine-supported-normalizers}
Let \(C=\prod_i C_i\) be an actual product of large natural
perfect matrix groups, and \(C\to T\) a central quotient.
For each \(i\) let \(L_i\) be the full supported perfect
group on \(W_i\), fixing a small complement \(U_i\) pointwise.
In type \(A\) specify the paired primal and dual complements,
so \(V_i=W_i\oplus U_i\); for a space with a form use the indicated
nondegenerate orthogonal decomposition \(V_i=W_i\perp U_i\).
An even-characteristic symplectic support may instead be the
even orthogonal group of its prescribed quadratic refinement on
\(W_i\). Use the standard nonsingular symplectic model for the
odd-dimensional orthogonal type in characteristic two.
Let \(L\) be the image of \(\prod_i L_i\) in \(T\), and put
\(d_i=\dim_{q_i}U_i\), including all old frames and partners.
Assume the retained \(W_i\) have their original large-rank
margin. Then every nonabelian simple section of \(N_T(L)/L\)
already occurs as a section of a subgroup of
\(\prod_i\operatorname{GL}_{d_i}(q_i)\).
In particular its log order and its alternating degree are
bounded by a polynomial in \(2+\sum_i(d_i^2+1)\log(q_i+2)\).
This remains a bound on sections after a solvable-kernel extension;
a solvable outer base or a factor-permutation group on the actual
\(a\) factors costs at most the additional
\(O(a\log(a+2))\) log order of that permutation group.
\end{lemma}

\begin{proof}
Let \(\widetilde L=\prod_i L_i\). The full preimage of
\(L\) is \(\widetilde L\ker(C\to T)\), whose derived group
is precisely \(\widetilde L\), since this group is perfect and
the kernel is central. Thus the normalizer lifts to the
actual normalizer of \(\widetilde L\) in \(C\), which is the
product of the individual normalizers. No independent lift
through an unrelated field chart is made.

For each factor the common fixed space of \(L_i\) on the natural
space is exactly \(U_i\), and the span of all \(gv-v\),
\(g\in L_i\), is exactly \(W_i\). To see this in type \(A\)
use the elementary transvections on the ordinary and dual
halves of the natural action. For a space with a form use the special
linear group on a large Witt half with its paired or conjugate
dual action. A fixed vector has zero hyperbolic components.
Any nonzero vector in the bounded anisotropic remainder is
moved, by a Witt map and the same spare orientation correction
as in Lemma~\ref{cm:classical}, to \(e+cf\) of the same
quadratic or Hermitian value. The scalar \(c\) is obtained by
solving the quadratic-value or trace equation. For symplectic
type there is no anisotropic remainder. Hence there is no
nonzero fixed vector on \(W_i\) in any of these cases.
There is no fixed covector either, by the corresponding dual
transvections in type \(A\) and the nonsingular form in the cases with a form. Taking annihilators gives the stated moving span.
These intrinsic spaces are preserved by every normalizer,
so there are no additional uncontrolled off-diagonal maps.

On \(W_i\) the normalizer action modulo \(L_i\) is solvable:
it is at most the determinant quotient for \(\operatorname{SL}\),
the norm-one determinant for \(\operatorname{SU}\), trivial
for full \(\operatorname{Sp}\), and the determinant/spinor
or Dickson quotient for the orthogonal action. In the one
potentially larger case, \(L_i=\Omega(W_i,Q_*)\) inside an
even-characteristic \(\operatorname{Sp}(W_i,B_*)\), a normalizer
of \(L_i\) must preserve the \emph{actual} refinement \(Q_*\).
Indeed its pullback of \(Q_*\) is another \(L_i\)-invariant
refinement of the same polar form. Their difference is
\(\lambda^2\) for a field-linear covector \(\lambda\).
Invariance makes \(\lambda\) fixed by \(L_i\), so it is
zero by the preceding argument. Thus on this large summand
the normalizer lies in the true orthogonal group and the
remaining quotient is only the Dickson character. Adding the
identity on \(U_i\) preserves that rank parity; in odd
orthogonal characteristic the corresponding determinant
and spinor tests also agree with extension by identity.
The action on \(U_i\) lies in \(\operatorname{GL}_{d_i}(q_i)\).
The two restrictions determine the whole normalizer map;
the kernel after passing to the indicated quotient on
\(W_i\) and the full action on \(U_i\) is \(L_i\).
This proves the claimed factor bound for the original
normalizer and its central images.

A simple section of an extension is a section of the
normal subgroup or of the quotient: intersect its source
with the normal subgroup and use simplicity for the image.
This argument also applies to subgroups and iterated
sections, so the conclusion needs no different-field
identification of simple groups. The displayed small matrix
products have log order at most
\(\sum_i d_i^2\log(q_i+2)\); a simple alternating section
\(\operatorname{Alt}(m)\) of a group of log order \(E\)
has \(m\le E+2\). If the actual outer factor action is
also retained, its base of outer automorphism groups
is solvable by Schreier, and the permutation of the \(a\)
simple factors is a section of \(\operatorname{Sym}(a)\).
The perfect central cover has no automorphism acting
trivially on its simple product other than the identity.
The same normal-subgroup argument proves the asserted
extension and factor-permutation bounds.
\end{proof}

\paragraph{Application to the two residuals.}
At an opposite core \(K_{a,L}\), take the full supported
complement on each natural factor; when the selected weight
is trivial in a factor, use its whole prepared supported
group, not the identity there. These groups are precisely
the ones available in the four-place spanning proof.
The size of \(U_i\) is the initial omission from the
actual letter stabilizer and \(O(1+r_0)\) further columns
and partners from the chosen weight and four tensors.
At a defining-heavy core take the full supported groups of
the second frame list, with its own separately priced
omission; none of the actual medium defining factors is
included in the assertion about small normalizer quotients.
All retained ranks therefore have the large-rank margin,
and each natural field logarithm, factor count and
omission in the lemma is polynomial in the existing
parameter majorant \(U\).

Let \(E=U^{O(1)}\) bound the resulting log order of the
nonabelian simple sections and their alternating degrees.
Take the same sufficiently large polynomial floor so that
\(E<D_{\rm cut}\gamma^2k^2\) and \(E+2<2^{\eta k}\)
at the actual fine cut. These are simultaneous, for example
at a sufficiently large multiple of
\(\gamma^{-1}\sqrt{2+E}+\eta^{-1}\log(2+E)\).
For the opposite core the kernel of
\[
    N_{R_o}(K_{a,L})/K_{a,L}\longrightarrow N_T(L)/L
\]
is a section of the actual nilpotent \(N\), since representatives
with quotient in \(L\) can be corrected by \(K_{a,L}\).
It has no nonabelian simple section. The intrinsic
small group on the removed frames, not the mere bound
\(\log[T:L]\), therefore gives the fine class on every
actual restricted normalizer quotient. The latter index
still bounds the cost of the existing auxiliary frame/tag enumeration.
For the heavy core make the same calculation after the
already justified linear removal of \(P_p\); the actual
commuting medium product and any central overlaps are
retained, followed by the appropriate actual preimages.
Outside the residual the quotient of the genuine companion
is fine already. This proves the fine assertion at the
two called tensor terminals without using an auxiliary
alphabet as a retained group degree or identifying a section
from its abstract characteristic.

\subsection{Preparing the opposite-characteristic action on fourth tensors}
\label{short:opposite-preparation}
\begin{proposition}[Joint fourth-tensor preparation]\label{as:quartic}
Let \(J\) be the actual effective joint group at the comparison,
with pure residual \(R=R_pR_o\), \(R_p\) the defining part at
coefficient prime \(p\) and \(R_o\) the product of the other parts.
Take a genuine \(\mathbb F_pJ\)-module \(A\) with the original
small-size bounds and a supplied small permutation-witness flag
on an actual cover \(\widehat J\to J\). Set
\(N=\prod_{\ell\ne p}O_\ell(R_\ell)\), \(T=R_o/N\), with map
\(\pi:R_o\to T\); \(N\) is a nilpotent \(p'\)-group.
The output is the ascending \(J\)-flag with graded tensor
spaces \(Y\) and actual witness lists described below.
For the heavy fourth-tensor use require the actual linearly
augmented heavy part \(R_{\mathrm h}\le R_p\) and one
saturation grade of Section~\ref{short:projected-heavy-cores};
small \(R_{\mathrm h}\)-orbit vectors span that grade. For the
opposite-only terminal no such condition is needed.

\end{proposition}
\begin{proof}
Choose \(D\le\widehat J\) mapping onto \(J\) whose preimage \(W\)
of \(N\) is nilpotent. If a Sylow \(P\) of \(W\) is not normal
in \(W\), then \(P\) and \(gPg^{-1}\) for each generator \(g\)
are Sylows in the preimage of the same Sylow of \(N\).
Conjugate them within that preimage by Lemma~\ref{cm:SYD}.
On the destination side a member of \(P\) kills the conjugator's
image in \(N\) since \(P\) surjects onto that Sylow. The corrected
generators still surject onto \(J\) and the new preimage of \(N\)
is contained in the proper \(N_W(P)\). Iterate by strict order
decrease. Write \(W=W_{p'}W_p\), where \(W_{p'}\) surjects onto \(N\).

For a genuine witness letter \(a\) put
\[
 J'_a=\operatorname{im}(D_a\to J),\qquad
 H_a=J'_a\cap R_o,\qquad N_a=H_a\cap N.
\]
These three groups record, in order, the image of the
point stabilizer, its part in the opposite-characteristic
residual group, and the intersection of that part with the
nilpotent kernel.
Then \(N_a\) is the image of \((W_{p'})_a\) since both coprime
parts of a letter stabilizer are powers of it. Also
\([R_o:H_a]\le[J:J'_a]\le[D:D_a]\). For any nonzero current quotient
\(A'\) of the linear module some \((A')^{N_a}\ne0\). Indeed the
witness flag splits on \(W_{p'}\); a witnessing permutation module
has a nonzero map into \(A'\), and a letter with nonzero image
provides a fixed vector. Find the letter by actual fixed-space tests.

The action of \(H_a\) on \((A')^{N_a}\) factors through \(\pi H_a\).
On the natural covers of \(T\) use the actual small-index coset
action to find a product \(T_0\) of supported perfect complements
in \(\pi H_a\) by Lemma~\ref{cm:classical}. Intersect the actual
preimage with every pure natural factor, even several of one
characteristic. Each intersection has index at most the joint
index and their product descends into the target. Keep
even symplectic orientations and paired or nondegenerate complements. Over the field with the needed opposite
roots, construct the nonzero whole weight space \(B'\) from
Lemma~\ref{as:symbol} by the actual maximizing search of
Section~\ref{short:constructive-opposite-weight}, on \((A')^{N_a}\).
Compute this averaging image by fixed-space equations and use
lifts in the real \(H_a\); on the image only their \(\pi\)-images
matter. The group \(J'_a\)
normalizes \(H_a,N_a\). Its elements inducing inner conjugation by
the complementary support preserve the whole weight projection.
The orbit of \(B'\) thus has size at most \([J:J'_a]\) times
\(|\operatorname{Out}(T)|\) times the support index in \(T\).
This is a projection image, not a chosen multiplicity line.
Close \(B'\) under \(J\) and Frobenius to get \(\mathcal B\); its
sum descends to a nonzero \(J\)-grade \(A_1\) in \(A'\). So does
\(Y_E=\sum_{B_1\in\mathcal B} B_1^{\otimes4}\).

\paragraph{Two ways to compare the tensors.}
In the case with only opposite-characteristic factors, run the following direct-core
construction without any assumption on affine points for the large factors.

For every bounded-frame supported perfect complement \(L\le T_0\)
in the four-place symbol span, take the group
\[
 H_{a,L}=H_a\cap\pi^{-1}(L),\qquad K_{a,L}=H_{a,L}^{(\infty)}.
\]
The first group is the inverse image of the chosen complement
inside the stipulated subgroup. The second is its last derived
subgroup, which retains the entire perfect image.
Enumerate bounded complementary frames, not possible perfect
lifts. Compute \(H_{a,L}\) as the stabilizer of the base coset of
the actual \(T/L\)-action and take its last derived subgroup.
As \(L\) is perfect, \(K_{a,L}\) surjects onto \(L\) and acts
through \(L\) on the fixed space. Therefore the symbol spanning
tensors are fixed by these actual cores, including their whole
multiplicity factors. No bound on \([R_o:K_{a,L}]\) is needed.
Elements of \(J'_a\) normalizing \(L\) in \(T\) normalize \(H_{a,L}\)
and \(K_{a,L}\); consequently
\[
 [J:N_J(K_{a,L})]\le[J:J'_a]\,|\operatorname{Out}(T)|[T:L].
\]
Indeed, after restricting to the point-stabilizer image,
we may first take the kernel of its outer action on \(T\).
The remaining orbit of \(L\) is contained in its inner
conjugacy class, whose size is at most its index since
\(L\) normalizes itself.
The map from \(N_{R_o}(K_{a,L})/K_{a,L}\) to \(N_T(L)/L\) has
nilpotent kernel: if the image in \(T\) lies in \(L\), correct by
a member of \(K_{a,L}\) to land in \(N\). Use the actual
small-complement normalizer of Lemma~\ref{short:fine-supported-normalizers}
to obtain the fine bound; the larger index \([T:L]\) is used
only for the auxiliary frame charge. Close up the computed cores
under \(J\), testing the whole subgroup generators and fixed
spaces, not only their simple names. Frobenius copies use the same cores. The symbol span
descends to \(Y=\sum_KY^K\).

\paragraph{The case with heavy factors.}
On this same \(B'\) of the symbol theorem, write over the
splitting closure \(B'=H_0\otimes D_0\) with the supplied
\(\operatorname{End}(H_0)\otimes1\) in the actual opposite
group algebra preserving \(B'\). The tested heavy part
\(R_{\mathrm h}\) commutes with the opposite product and its projections, hence
acts only on \(D_0\). The images of small \(R_{\mathrm h}\)-orbit
generators span \(B'\). Taking their \(H_0\)-coordinates gives
such generators of \(D_0\), since taking these coordinates
commutes with \(R_p\). In the four-place symbol span take an
entry fixed by a supported \(L\le\pi H_a\), and tensor it with
any four of the multiplicity generators. The full
preimage \(H_{a,L}=H_a\cap\pi^{-1}(L)\) fixes that tensor and
has small index in \(R_o\), since \([R_o:H_a]\) and \([T:L]\)
are small. The intersection of the four actual stabilizers
has small index in \(R_{\mathrm h}\). They commute, so the
tensor has small orbit under \(R_{\mathrm h}R_o\). This holds
at conjugate and Frobenius tags and spans \(Y_E\). The
small-index claim is about \(H_{a,L}\), not its stable
derived group. For the actual detector, replace it by
\(K_{a,L}\), and the fourfold heavy stabilizer by a support
from the enlarged frame list of Section~\ref{short:projected-heavy-cores}.
Certify the sum of those \emph{paired} fixed spaces on \(Y\).
The truth of this test follows from the preceding span argument
and the actual heavy frame bound, without enumerating lifts over
an arbitrary \(P_p\)-fiber.

In either case use the single bounded-frame and genuine whole-weight
construction of Section~\ref{short:constructive-opposite-weight}.
It supplies the actual complementary chart and its genuine field for
the character roots, including the stated orientation and the allowed
empty support. Use the actual \(J\)-orbit and Frobenius closure by
reduced-basis traversal on those explicit spaces; no independent
target preference or arbitrary ambient-lift search is introduced.
When \(R_o=1\) take the whole grade for the weight space
and the trivial opposite group. Passing to the next quotient
preserves the witness flag and, in the heavy case, the
small-orbit spanning condition. Test invariance and actual
spanning before proceeding. Existence follows from the
symbol theorem and the preceding conditions.

\end{proof}

\paragraph{A common fourth-root return.}
\label{short:fourth-root-recovery}
After aligning two fourth tensors, keep the full tensor
stabilizer and the lift of the chosen map between the objects. At a symbol tag \(B\) let
\(z=v_E|_B\) be one root form. A form \(w\) with
\(w^{\otimes4}=z^{\otimes4}\) must be zero if \(z=0\), by
testing four copies of any vector. Otherwise evaluate first
on four copies of a vector on which \(z=1\), then on three
copies and an arbitrary variable. This gives
\(w=\lambda z\), \(\lambda^4=1\), without division by four.
List these at most four genuine forms by fixed-degree field
operations. The tensor stabilizer maps their tagged unions
by the true action (including its transported
field tags), so compare which root is chosen at every tag
by \GroupClass{} string comparison on that explicit action.
Take the full preimage in the aligned tensor group and restore
the original lift between the objects. If the crossing fails, retain the
complete homogeneous comparisons separately. The span of all
\(B\)'s gives equality of the original form; no independent
per-tag scalar or per-core witness is used.

For this \GroupClass{} string call the tags are the actual field-labelled
subspaces and their root forms, not the witness-letter names used
to find them. In the actual mixed and opposite-only singleton
routes they are carried by the fixed retained slot port of
Section~\ref{short:compact-slot-cover}: its kernel lies in the true
joint denominator already removed at this grade. The same port
reads the actual core subgroups in the effective joint group and
their fixed spaces, since its kernel is identity in that group.
If a comparison uses repeated literal tags through the artificial
multiplicity lift, first use the true kernel-orbit quotient specified
for that lift. Verify the kernel on the entire traversed union,
including field, core, slot and root tags wherever present, not just
on the untagged value matrices.

Apply Section~\ref{short:auxiliary-boundary} on the restricted retained
port at the original scale for a genuinely auxiliary union, and
take every permitted preimage in the original attained group. An
installed field, tag or orbit-list coefficient is not a new
argument to the \GroupClass{} floor. This use of the explicit
action is not the stand-alone enlarged-degree alternative.

For affine comparisons first use actual homogeneous derivative tests in
the attained residual action, then apply this step to those
homogeneous tests, never to a supposed linear action on the
original affine fiber.

\subsection{Heavy factors after augmentation}
\label{short:projected-heavy-cores}
Use this simplification only at the prepared mixed-ascent grade
where the \emph{actual} defining radical \(P_p\) is linearly invisible.
Let \(R_{\mathrm h}\) denote the heavy defining component there,
the stable derived preimage of its true heavy central subproduct.
Its projection \(T_{\mathrm h}\) is a perfect central product
with the natural \GroupClass{} charts, and its kernel there is in
\(P_p\). Keep the entire effective joint group. Do not
quotient the affine action by this linear kernel unless its
own translation correction has been performed.

On each simple composition factor of a genuine grade, the
inherited supported-cycles hypothesis gives a nonzero vector
fixed by a product of perfect complements of bounded
codimension. Indeed mark a maximum-support simultaneous
weight and impose only its nonzero entries. The prescribed
bounded weight and the presence of spare axes imply that
every remaining cycle fixes this whole weight space. The
supported complement preserves the imposed entries and is
normally generated by an unused cycle; therefore it fixes
the space. Keep the paired partners and even
symplectic refinements. Taking the fixed space over the
original coefficient field is a rank computation.
Irreducibility means that its translates span this simple
factor. The actual bounded-weight construction on the coherent
old lifts is still a hypothesis of this argument, not obtained
from bounded module dimension.

Use two frame bounds. First list the genuine supported products
on \(T_{\mathrm h}\) at a sufficient fixed saturation frame
bound, using their transported charts. Write
\(\widetilde S=\pi_p^{-1}(S)\) in the defining residual \(R_p\);
equivalently adjoin \(P_p\) to the restricted preimage. At a
later aligned set of allowed maps use only the actual normal intersections
of these denominators and remove them linearly, with offsets
retained. No quotient of its entire affine set of allowed maps is asserted.
A point of small \(R_{\mathrm h}\)-orbit in the linearly
invisible grade has stabilizer projecting to a small-index
subgroup of \(T_{\mathrm h}\), which contains one of these
supports by the classical frame theorem. Conversely every
vector fixed by such a pulled-back support has small
\(R_{\mathrm h}\)-orbit because \([T_{\mathrm h}:S]\) is
small. Thus the generated span contains the vectors at the required
small-orbit cutoff when the frame bound is sufficient, and is
spanned by vectors at a possibly larger fixed small-orbit bound.
These two inclusions are the required saturation claim; no
identity of finite thresholds is used. The list is normalized by the
ambient group after closing under actual conjugation. At any
nonzero quotient the preceding simple-factor argument applied
to a simple submodule supplies progress; iterate on actual
quotients, certifying the rank increases and exhaustion.
No perfect lift above a discarded \(P_p\)-fiber has to be
enumerated.

For the fourth-tensor comparison use the same opposite
preparation of Section~\ref{short:opposite-preparation}.
At one of its weights \(H_0\otimes D_0\), the small-orbit
generators of \(D_0\) are obtained by projecting the heavy
fixed-space generators, since \(R_{\mathrm h}\) acts only on
\(D_0\). A tensor in the symbol span is fixed by its actual
opposite core \(K_{a,L}\) and by the intersection of four
heavy stabilizers. This intersection has small index and
contains the full lift of a suitable bounded-frame support
on the heavy linear grade. Choose a second, independently
enlarged tensor-frame list which suffices for the intersection
of four stabilizers at the \emph{first} generator bound. Never
reuse its potentially larger orbit bound as the originating
saturation bound. Then the actual pairs of this second
list and the opposite cores suffice:
\[
 Y=\sum_{S,K}Y^{\,\widetilde S,K}.
\]
Here \(\widetilde S\) includes the already linearly invisible
defining radical as above. Enumerate the pairs of actual tags,
not independently chosen images of their payloads. Both
cores are normal within their common aligned
stabilizer, and can be removed there in the linear comparison.
In \(T_p=T_{\mathrm h}T_{\mathrm m}\) the actual medium
defining part centralizes the tested heavy product. Thus
\(N_{T_p}(S)=N_{T_{\mathrm h}}(S)T_{\mathrm m}\).
Only the remaining normalizer quotient \emph{after allowing for
these retained medium factors} is bounded by
\(N_{T_{\mathrm h}}(S)/S\), of log order at most
\(\log[T_{\mathrm h}:S]\). The medium product is never
asserted to act trivially. The opposite normalizer
bound is the one proved in the shared preparation.
The opposite core is normalized separately at the common
stabilizer. Even when normality is read first in the quotient
by central overlaps, its full preimage is the core times a
central subgroup, whose stable derived subgroup recovers that
perfect core. Thus the projected normalizer calculation
does not silently discard a central displacement. The other
medium defining factors are left in the current set of allowed maps. For the retained cost use the original parameter majorant
\(U\) and factor count \(a\) of the affine entrance. A list for
orbit cutoff \(2^{bk}\) removes
\(O(bk/(n_i\log q_i))\) axes per factor; its frame and
conjugacy logs are \(O(abk)\) plus the original outer allowance.
An opening bound \(b_s=O(U^4)\) therefore gives generators
with log orbits \(O(ab_s k)\). The tensor-support bound uses
four times this log and a second frame list of log size
\(O(a^2 b_s k)\), within the old \(U^{25}k\) reserve.
The witness-letter opposite work and the second list combine
by addition of log sizes, not a new exponent on a domain.
The actual defining-heavy normalizer quotient is fine by
Lemma~\ref{short:fine-supported-normalizers} on its genuine
\(P_p\)-removed linear image, retaining the medium product
and taking its actual preimage. The separately counted log
index bounds only the cost of traversing the tags, not its fine-width
bound. No witness-letter alphabet is a later acting or
low-width domain.
The counted frame and normalizer tags are \GroupClass{}-only
auxiliary lists with absolute polynomial work in their
actual size. This replaces a general enumeration of small
perfect cores \emph{only} in the post-augmentation mixed branch;
it does not assert that arbitrary actual linear or affine
comparisons factor through this projected heavy action.

\subsection{The \GroupClass{}-action for one affine comparison}
\label{short:compact-slot-cover}

Use the \emph{first} prepared relative slot of
Section~\ref{rate:relativeslots} and the complete
recorded path in Section~\ref{rate:slotcompanion}.
Keep its joint permutation image \(\Gamma\) for all
residual, visibility, weight and witness calculations.
In its \GroupClass{}-coordinate \(C_*\) all path coordinates
except the large nonregular alternating rows have already
been recorded on retained domains. We compress the remaining
rows only to supply a \GroupClass{} domain for the linear
slot action and its later effective comparisons.

\paragraph{The retained coordinates.}
On a large alternating row the primitive group \(P\)
embeds into \(\Sym(b)\wr\Sym(r)\) by conjugation on
its socle \(\Alt(b)^r\), with \(b\ge24\) and
\(r\log b\le2\log s\) for primitive degree \(s\).
The product of the row degrees is within the degree bound, so
\(\sum r\log b=O_A(k)\). Record the full row when
\(b\le k\); the sum of their log orders is
\(O_A(k^2)\), including the factor permutations.
The recorded actions are genuine transported natural
actions, not choices of unrelated factor charts.

For \(b>k\) let \(L\) be the final image on this
row. The remaining index in the original \(P\) is
at most \(2^{O_A(k)}\): the supporting-orbit and
block ratios and the isotype and multiplicity choices
in the slot construction have that joint bound.
Let \(E_i\) be the supported sets at the alternating
line choice of Lemma~\ref{as:span}. The same
minimum-index deficit argument there, applied also
to \(L\cap\Alt(b)^r\), gives largest supported
sets \(G_i\) of size \(>b/2\) in each factor
(empty if absent), with
\[
           \sum_i(b-|E_i|)+\sum_i(b-|G_i|)=O_A(k).
\]
These are transported by \(L\). To compute the
second sets, fix the factor names and all the
other factors pointwise and take the parity
kernel inside the action; use the
supported-orbit and generator membership tests
of Lemma~\ref{as:span}. No arbitrary group
intersection or enumeration of all \(P\) is needed.

Put \(F_i=E_i\cap G_i\), replacing sets of size
less than five by the empty set. The supported
product \(S_F=\prod_i\Alt(F_i)\) lies in \(L\)
and in the product made projectively invisible
at the old line choice. It is normal in \(L\).
Keep only the joint action on the factor names,
on the exceptional letters outside \(F_i\), and
on the two formal orientations of each \(F_i\).
Between paired \(F_i\)'s the sign is read in
fixed coordinate orders, so this action has
literal kernel \(S_F\). Its degree is \(O_A(k)\)
and log order \(O_A(k\log(2+k))\).
There are \(O_A(k/\log(2+k))\) rows with \(b>k\),
by the product of degrees and the minimum-index
inequality \(s\ge b^{1/2}\). Therefore the joint
image \(D_c\) of \(C_*\) and these retained actions
has a faithful permutation representation of degree
\(2^{O_A(k)}\). Its order satisfies
\(\log |D_c|\le (C_0+O_A(1))k^2\), where \(C_0\) is the
coefficient in the original bound on the log order.
Neither estimate depends on the size of an auxiliary module.

\paragraph{Why the full linear action factors.}
The kernel \(U\) of this map from \(\Gamma\) is
a subdirect product of selected discarded alternating
groups. Indeed it embeds in the product of all the
discarded row kernels. In each row its projection
is normal in \(L\), hence in the supported product
there; it either fills or kills each simple factor.
The diagonal-strip rule for simple direct products
then makes \(U\) perfect, regardless of coupling
between rows.

For a lift of \(U\), at any row its projective
action on the prepared line span belongs to the
abelian centralizer used in the slot construction.
If its projection there is nontrivial, make the
row-local correction by an ordinary lift of the
same supported alternating motion. Such a lift
acts projectively trivially on that row span by
the line choice; the remaining projection is
trivial. This correction is made for the
calculation on one row only; it need not
preserve another row or lift jointly across rows.
Intransitive steps carry only the existing scalar
ambiguity. The outer multiplicity is already
projectively trivial on this kernel because it
kills the old \GroupClass{}-coordinate and lies over the
ordinary kernel. Thus the projective image of \(U\)
on the whole prepared slot is abelian, hence trivial
by perfection. Its now scalar linear image is also
trivial. The actual slot action factors through
this genuine \(D_c\), not just projectively.

\paragraph{What descends in the two stages.}
Keep the original \GroupClass{}-coordinate for the
companion structural tests. At the given
subgroup remove the translations of
its joint linear/\GroupClass{} kernel \(B_2\).
This is done before discarding anything
affinely; obtain the full original lifts by
translation correction. The kernel of \(D_c\)
is inside \(B_2\), so the effective affine
action and its indicated \GroupClass{} tags are
read on \(D_c\).

In the medium terminal of
Section~\ref{short:projective-mixed-compact},
the specified group and \(Z_0\) use
their original permutation preimages. Retain
two disjoint \(D_c\) images for their
multiplicity pullback. The genuine inner
coordinates and commutant action \(\chi\)
are read there; its artificial kernel moves
only the identified repeated tags before
their orbit quotient. The projective
multiplicity coordinate on a pinned tag
and the actual post-correction affine
values thus have this \GroupClass{} port.
All recursive product sets of allowed maps are restricted
projections of the same supplied coordinates.
In each static comparison explicitly check
kernel invisibility on the actual traversed
letters before passing to
Section~\ref{short:auxiliary-boundary}.
Keep every old condition in the actual
set of allowed maps and restore all permitted preimages.
No faithfulness of the new strings is
asserted; only the \GroupClass{} domain is faithful.

\subsection{Projective coordinates for a single constituent}
\label{short:projective-mixed-compact}

\begin{proposition}[Heavy and medium singleton ascent]
\label{rate:mixedmedium}
Use the original-degree group in \(C\times L\) with a coordinate in \GroupClass{} and a stationary coordinate, the genuine singleton
affine comparison and its transported witness flag.
The kernel over \(C\) and the witness kernel are fine-low of
width \(O_A(k/x)\), with nonalternating fine cutoff a sufficiently
large fixed multiple of \(k^2/x^2\). Put
\(\alpha=c/\sqrt x\) and \(M_*=C_{\rm test}\alpha^2 k^2\),
with the retained scalar-margin constants of the original
readout. The stationary coordinate has no heavy nonalternating
section at \(M_*\). Only the heavy defining-\(p\) factors
require the support bound for the affine point conditions on the old pure
supported scalar lifts. Obtain it, if using a change of lift,
before deleting any \GroupClass{}-coordinate and over the same
exact scalar with the genuine low vertical kernel. On a heavy
prime block its natural rank is \(\Omega_A(\alpha^2 k)\),
so the log order of the supported prime simple factor is
\(\Omega_A(\alpha^4 k^2)\), above the \(O_A(k^2/x^6)\)
vertical order cutoff when that later is used. All these
conditions concern the given alignment and actual subgroup,
not a presentation of the whole shared movement.

The other defining factors above the fine cutoff are medium;
there is no affine point condition on them or on opposite factors.
The genuine affine comparisons with arbitrary actual
subcosets have charged log cost \(O_A(k^2/x)\) and return all
original kernels. For fine \(L\), the final simultaneous
comparison uses the retained mixed occupied solver rather than
the stationary-medium positioned comparison.
\end{proposition}
\begin{proof}
\emph{One \GroupClass{} slot.}\quad
Filter by the radical of the fine vertical action, prepare
the relative slots (Section~\ref{rate:relativeslots}), and align
one slot and its destination in the current set of allowed maps. Use
Section~\ref{rate:slotcompanion} to obtain the faithful \GroupClass{}-coordinate \(C_*\) and fine second coordinate on the companion.
In the aligned retained cover take \(B_2\) to be the joint kernel on
\(C_*\) and the slot's linear action. Remove its actual translation
image once, which also removes translations of the companion
kernel. The effective action, keeping \(C_*\), has log order at most
\(\log|C_*|+\log|\rho(\ker\pi_{C_*})|=O_{\rm fixed}(k^2)\);
the second term is bounded by the original prepared
slot's fine image. Use the original cover for permutations and the
companion projection for residuals. The inherited hypothesis on affine points for the large factors passes to the indicated invariant subquotients by coprime
exactness, rather than by assuming that small-orbit generation passes
to arbitrary submodules.

\paragraph{Homogeneous preparation.}
Take the pure fine residual \(R_pR_o\) freshly in the companion.
Use the augmentation flag of \(P_p=O_p(R_p)\), keeping the affine
offsets in the current sets of allowed maps. On a linear grade \(P_p\) is invisible.
The stable term of the derived series of the preimage of the projected heavy
defining central subproduct has kernel in \(P_p\) and is exactly
the heavy defining part: it has no heavy-free quotient, and its
complement modulo \(P_p\) has only medium factors. Thus
in the actual augmentation grade use the projected heavy
support construction of Section~\ref{short:projected-heavy-cores},
with the inherited paired bounded-weight test. Its saturation
gives the heavy-generated grades and its separate larger
frame list supplies the true core tags. Apply
Proposition~\ref{as:quartic} to each such grade and the actual
opposite product \(R_o\).
Its fixed-space span \(Y=\sum_K Y^K\) uses just those two parts,
with projected heavy cores and actual opposite cores.
This neither uses the medium factors to generate small orbits
nor assumes commuting physical lifts. We compare
\(v^{\otimes4}|_Y\), then perform the exact fourth-root return on
its whole tensor coset (Section~\ref{short:fourth-root-recovery}).
These preparations are homogeneous; the attained sub-fibers
of their flags are still genuine affine comparisons.

\paragraph{Identifying a type at the core.}
On \(Y^K\) prepare the radical grades and absolute isotypes of
the normal medium defining product in the \emph{ambient} tag
stabilizer. Close the individual image algebras under generator
products. Their radicals are the simultaneous annihilators of
their simple module grades: these annihilators lower the flag
and constitute a nilpotent ideal. The sum of the extended
factor radicals on a tensor product is again nilpotent;
the quotient is the tensor product of the separable semisimple
algebras. Thus on an absolute isotype the space is
\(V_0\otimes_E W\), with \(V_0\) the simple active type and \(W\)
its multiplicity. Use the splitting field of each rational
type separately; the factor centers commute with the entire
type and embed in its endomorphism field.

Align the type, factor permutations and outer classes by true
maps; their number uses at most
\(t!\prod_i|\operatorname{Out}(S_i)|\) outer trials for the
active simple factors. On the fixed absolute type the action
is \(E\)-linear by scalar extension. If a semilinear
presentation is retained instead, align the action on
the coefficient-field center and take its exact kernel
on the homogeneous sides. The field trials have at most the
absolute field degree many choices. In the resulting inner
stabilizer let \(Q\) be
the ambient linear section after removing \(P_p\), the two
tested cores and the inactive medium factors. Here these
normal denominators are linearly invisible, not presumed
affinely invisible. Let \(M\triangleleft Q\) be the active
perfect central product and \(Z=C_Q(M)\). Inside the residual the defining-heavy support is read after
the linear removal of \(P_p\); passing from its stable term of the derived series to its central preimage costs only a central quotient.
For the actual opposite core the residual normalizer quotient
has the nilpotent kernel proved in
Section~\ref{short:opposite-preparation}, not necessarily a
central kernel. These two fine bounds leave the actual medium
factors intact. Outside the residual both coordinates are
fine. Thus \(Q/M\) is fine.

Conjugation supplies true maps \(\iota_i:Q\to S_i\) to the
inner coordinates, with joint kernel \(Z\). In fact an
automorphism of a perfect group trivial modulo its center
has a central difference homomorphism and is identity.
The tuple of inners is realized by \(M\), so \(Q=MZ\).
On \(V_0\otimes W\) the centralizer \(Z\) acts only on \(W\),
by the full matrix algebra on \(V_0\). Its quotient by
the central \(M\cap Z\) is \(Q/M\), hence \(Z\) is fine.
In its retained preimage take the fine supplement \(Z_0\)
of Section~\ref{cm:Frattini}. The witness on \(W\) is
inherited by fixing one nonzero vector on the \(V_0\) side.
Use the extended witness over \(E\) to prepare the fine
radical flag and slots on \(W\) by the relative-slot construction of Section~\ref{rate:relativeslots}.
Their prescribed slot stabilizers have linear image
of log order \(O_A(k^2/x)\), with the old floor.

\paragraph{Only the multiplicity cover.}
Let \(\chi\) be the genuine conjugation action of \(Q\)
on \(C_{\End_E(V_0\otimes W)}(M)=1\otimes\End_E(W)\)
of the \emph{whole fixed absolute type}, not just one slot.
Normality preserves this algebra; \(Q=MZ\) shows that
\(\chi\) records exactly the projective multiplicity
action. For the current set of allowed maps \(J\) use only
\(\widehat J=J\times_{\operatorname{im}\chi}Z_0\),
retaining all old restrictions in \(J\).
Compute \(K_\chi=\ker\chi\) in the ambient retained
preimage by Section~\ref{cm:EK}. A lift of a
\(J\)-generator is a constructive word in the
actual product \(Z_0K_\chi\) on the old cover, discarding
the kernel letters. This product contains the set of allowed maps since
\(\chi(Z_0)=\chi(Q)\). Adjoin \(Z_0\cap K_\chi\);
likewise lift a coset representative. No active-factor
cover or central-relator lift is needed.

The artificial kernel over \(J\) is identity in its
first coordinate and scalar on \(W\). It fixes affine
values, and only permutes repetitions of the same
literal slot subspaces. Use its orbits of tags. To
compare two such orbits, align fixed representatives:
any allowed map of orbits lifts to these representatives
by one actual kernel change, which does not alter values.
All intervening restrictions on \(J\) are pulled back,
so the artificial kernel is available before aligning
that pair. Compute the maps on each side and between the two objects,
project each to the original set of allowed maps and discard its
temporary representative choices before the next pair.

On a pinned slot \(W'\) use the genuine coordinate map
\(\nu\) of its actual aligned group \(J'\) given by the
\(t\) inner coordinates and \emph{one}
additional bounded coordinate, the projective \(Z_0\)
image on \(W'\). If this slot is over a further field
\(E'\), measure that image by conjugation on
\(\End_{E'}(W')\), with its scalar center fixed as above;
\(\chi\) itself remains over \(E\).
The projective order is bounded by the linear order
at the prescribed stabilized, \emph{tagged} slot,
not at an untagged setwise stabilizer. An element
of \(K=\ker\nu\) has
first coordinate in \(Z\), and both coordinates have
the same projective \(W\) action by \(\chi\).
It therefore acts by a scalar linearly on the prescribed
\(V_0\otimes W'\) comparison. Its offsets are still those
of the first coordinate of the genuine set of allowed maps.

\paragraph{Scalar kernel and full restoration.}
Compute \(K_0=\ker(\rho|_K)\) and quotient by its real
translation image \(U=d(K_0)\). If \(\rho(K)=1\),
the quotient is a genuine affine action through the
coupled product \(\nu(J')\): use its affine
transporter. Otherwise let \(F\) be the subfield
generated by the actual kernel scalars. Their
\(\mathbb F_p\)-span is a field, being a finite
domain containing \(1\); construct it by linear span
closure under the scalar generators. Since \(K_0\)
is normal, \(U\) is invariant under these scalars.
Thus \(V/U\) is \(F\)-linear; it need not be
\(E'\)-linear (where \(E'=E\) if there was no
slot field extension). If this quotient is nonzero, a
kernel element of scalar \(a\ne1\) has the
unique affine fixed origin \(o=(1-a)^{-1}\overline d\).
The image of \(K\) on the quotient is abelian
by injectivity into its scalar image. Hence \(o\)
is fixed by all of \(K\) and by normality by
the full source group of the coset. Shift to \(o\).

The quotient acts linearly over \(F\) and
projectively through the true product. Compare
zeros first and otherwise compare the two
\(F\)-lines by Lemma~\ref{rate:mediumproductfast}.
Use actual lifts and matrices for its projective
generators. Pull back the full line coset; after
one alignment the residual scalar map is a
genuine \(F^\times\) action on that line.
Impose exact vector equality by Section~\ref{cm:SVG},
without granting any scalar outside the set of allowed maps.
If \(V/U=0\) there is no quotient test.
No multiplicity image enumeration is needed.

For every returned generator and destination
representative correct its discrepancy in \(U\)
by an actual \(K_0\)-word. Adjoin the full kernel
of \(d|_{K_0}\): the corrected generator
discrepancies, commutators and \(p\)-th powers
of basis lifts normally generate it, because
the resulting quotient has order at most \(p^{\dim U}\)
and surjects onto \(U\). This is also the correction
for \(B_2\) and for the final \(A_0\) on their own
translation spaces. Take each correction on the
appropriate actual side. On a prescribed subcoset
twist by its actual representative, and restrict
throughout to the actual homogeneous subgroup.

\paragraph{Return and cost.}
Combine completed multiplicity, isotype and core
maps by Lemma~\ref{dr:occupied} in the bounded
effective image. The initial affine step uses
\((s,s\cdot v-v)\) for the small conjugacy generator
list of the fresh pure fine residual from
Section~\ref{short:actual-derivative-generator-list}. These are
homogeneous because the offset cancels at
\(gsg^{-1}\) under the action of \(g\). After comparing
them by the preceding homogeneous routine the
remaining fiber is a translate of the residual fixed space.
Use the fine re-entry of Section~\ref{short:derivative-fine-reentry}:
remove translations of the attained residual intersection,
prepare whole-fine slots on the original witness subquotient, and restore
the actual correction lifts. No variable-position low theorem is called.
Restore \(B_2\), then merge the completed singleton
slot maps under the original coordinates by
Proposition~\ref{rate:mediumpositions}, or
Lemma~\ref{cm:CLI2} for a fine second coordinate.
The medium-only input has no affine point test on the large factors,
but retains its opposite comparisons. Its actual
\(B=A_0\) full affine quotient is compared without
a physical producer or old affine point clauses. In
the general fixed-evaluation caller, combine the
genuine decorated evaluations over one shared
motion before performing the actual \(A_0\) return.

For \GroupClass{} log-order coefficient \(B_*\) there
are \(t=O(B_*x^2)\) active factors. Each factor
and the one projective multiplicity coordinate
has order \(\exp(O_A(k^2/x))\). In the product
call choose \(s=\lceil x(t+2)\rceil\); its log
charge is \(O_A(k^2/x)\) with the original
elementary floors. It uses the retained disjoint
union of just two original covers. All additional
matrix, field and preimage work is polynomial
in the old explicit data. The old bounded
nesting of occupied sweeps needs only the same
successive \GroupClass{} cutoffs; no new sweep encloses
the product call. Source generators survive even
on an empty cross. No half-product splitting,
opposite fourth-moment theorem, or physical
coverage hypothesis is replaced by this proof.
\end{proof}

\begin{lemma}[Fine second coordinate and medium image in \GroupClass{}]
\label{rate:mediumascent}
In the singleton comparison, if the \GroupClass{}-projection is
medium and the second coordinate and witness kernels are
fine-low, the charged log cost is \(O_A(k^2/x)\).
The actual offsets and arbitrary initial sets of allowed maps are allowed
without a physical affine point hypothesis.
\end{lemma}
\begin{proof}
The heavy residual is trivial. The companion's kernel over the
old \GroupClass{}-projection is fine, so no new heavy factor appears.
Use the direct opposite subroutine, the bounded medium product and
the genuine fine-singleton comparison on the local fibers.
To combine the slots we use the comparison with first group in \GroupClass{} and fine second group. It never calls
the stationary-medium positioned comparison.
\end{proof}

\subsection{Witnesses and opposite-characteristic factors for one constituent}
\label{short:singleton-witness-opposite-core}

Work at the fine cut of Proposition~\ref{rate:mixedmedium}, in the
given group or subcoset. On the medium-only route the
second coordinate and witness kernels are fine-low and the \GroupClass{}-coordinate is medium. Use the companion of
Section~\ref{rate:slotcompanion}; its fine kernel over the old
\GroupClass{}-coordinate preserves medium status. There is no hypothesis on affine points for the large factors, and no small-orbit assertion for the medium
defining factors on a coefficient module.

\paragraph{Witnesses at the occupied positions.}
A singleton witness is a permutation cover with fine kernel and
retained alphabets, on which the coefficient module has a flag with
grades subquotients of the indicated permutation modules. Keep
the supplied auxiliary permutations of witness copies and their
verified fine kernels; do not adjoin a free symmetric group. Restrictions and
subquotients carry the induced flag; duality uses self-duality of
the permutation modules; scalar extension uses copies. Use the
tensor flag and corresponding power of the alphabet for a fixed
tensor power, never one growing with accuracy.

For an elementary chief section \(E/F\) of an actual low
group \(A\), use the corrected Sylow lifts and actual alphabet
subquotient of Lemma~\ref{as:witness}. That construction is made
on the supplied group, before further affine restrictions.

Use the actual cover \(\{(a,x)\in A\times X: a,x\text{ induce the
same map on }E/F\}\), with fine kernel over \(A\). For normal
sections of an image refine the series on the full preimage.
Transport the witnesses by the real occurrence charts, keeping
the original action as first coordinate and the auxiliary
kernels. These are linear-module witnesses, not new legal maps.

\paragraph{Slots before affine restrictions.}
Let \(B\) be the fine kernel over the \GroupClass{}-coordinate, or the
whole fine group in a low terminal. The powers of the radical of
its image algebra give invariant grades semisimple for \(B\).
Use the transported flag on the actual cover. Split each rational
type separately over its finite endomorphism field, retaining
field conjugates, not a compositum. An absolute \(B\)-isotype is
\(S\otimes W\). Its simple \(S\), inflated to the preimage of \(B\),
occurs on a witness alphabet. The actual isotype stabilizer contains
\(B\). Intertwining on \(S\) and removing that intertwiner leaves
a map commuting with the full matrix algebra on \(S\), giving
projective maps on both factors. On \(S\) the conjugation identity
\eqref{as:conjugation} is exact. The group \(B\) acts trivially on \(W\).

On the retained incidence cover \(D\), use the full preimage
\(\widehat B\) and Lemma~\ref{rate:relativespan} with the supporting
blocks of Lemma~\ref{as:span}. Obtain \(D'\le D\) of index within the original degree bound
and a nonzero line span \(S'\le S\). The linear image of
\(\widehat B\cap D'\) on \(S'\) has log order \(O_A(k^2/x)\) at
the fine cut. Use the scalar bound from the witnessing permutation
eigenvalues, also over extension fields. On the original coordinate
use the actual image of \(D'\), not the inverse image of an enlarged
low projection. Its intersection with \(B\) is the image of
\(\widehat B\cap D'\). By irreducibility the translates of
\(S'\otimes W\) span the isotype; retain repeated tags, all types
and their field coordinates. The list satisfies the degree bound by the index
bound. A pure \GroupClass{} group at an aligned tag centralizes \(B\)
and acts only on \(W\); projection to the slot commutes with it.
The supporting path, witness-field bounds and compressed
faithful slot cover are those of Section~\ref{rate:slotcompanion}
and the \GroupClass{}-domain construction. They are needed even
with a fine second coordinate. Use the ambient tags in subsequent
affine subcosets, without asserting semisimplicity on restrictions.
Impose completed grades in succession in the actual affine fiber
after a real pullback. The dual fiber is the quotient by the
completed tests. All tag transports are in the candidate preimage.

\paragraph{Fine singleton comparison.}\label{short:fine-singleton-terminal}
This applies on already prepared whole-fine slots, including those
newly prepared on an attained derivative fiber by
Section~\ref{short:derivative-fine-reentry}.
When the entire fine group is \(B\), let \(J\) be the actual
remaining group at a tagged aligned slot, with affine translation
part \(d\) and linear part \(\rho\). Remove \(U=d(\ker\rho)\),
the invariant translation image. The quotient action factors
through the bounded linear image. Traverse that image once with
real lifts and test quotient values. Merge successful fibers and
take their full preimage in \(J\). Correct a coset representative
and each homogeneous generator by an actual word in \(\ker\rho\)
with the required translation in \(U\). Adjoin the full translation
kernel, computed by the homogenized matrix kernel or by genuine
generator relations for the elementary image. This recovers all
solutions: quotient solutions admit corrections and all corrections
differ by that kernel. Normalize each set of allowed maps by its own witness and
compute both homogeneous groups even if the cross is empty.
Combine completed single-slot maps on the original list using
Lemma~\ref{cm:implicit}. Traversal costs \(\exp(O_A(k^2/x))\) per
completed test and the slot list is within the degree bound. Merge complete results
before changing affine fibers. This replaces the singleton use of
the low terminal; it does not traverse the original fine group.

\paragraph{Fine re-entry at an attained derivative fiber.}
\label{short:derivative-fine-reentry}
Let \(G\) be the effective acting group used in the derivative comparison,
\(R'\triangleleft G\) its freshly supplied pure residual, and \(V\) the
underlying linear direction space of the current affine grade. These are
the grade and retained witness cover \emph{before} the auxiliary
fourth-tensor, weight, and conjugacy-tag tables. In particular the
derivative comparison compares the whole generator-labelled list on this
grade, not just its projected labels. For each homogeneous side let
\(G_1\le G\) be the attained stabilizer of its whole derivative list. If
the derivative cross exists, normalize by an actual map between the objects and
work on the common fiber containing the two points. Otherwise there is no
cross and do the following separately on the two homogeneous sides.

For one such fiber take an actual point \(v_0\) of it. The fiber is
\(v_0+W\), where \(W=V^{R'}\): two points have the same differences at
the generating list precisely when their difference is fixed by that
list. Compute \(W\) by linear equations. The attained group \(G_1\)
preserves this fiber and normalizes \(R'\). Thus
\(N=G_1\cap R'\) acts on it by translations and
\(G_1/N\hookrightarrow G/R'\) is fine at the inherited cut. Compute this
intersection as the kernel of the map to the permutation
\emph{section} \(G/R'\), using its original cover and the full normal
preimage of \(R'\) as denominator. This is the generator-pair kernel
operation of Section~\ref{cm:foundation}, not an arbitrary intersection
or a coset action of degree \([G:R']\). In the chosen fiber write
\(d_N(n)=n v_0-v_0\). Compute the actual translation image
\(U_N=d_N(N)\le W\) by prime-field span of generator displacements.
It is invariant under the linear parts from \(G_1\); the affine action on
\((v_0+W)/U_N\) factors through \(G_1/N\). Form this quotient additively,
without presuming linearity over any extra scalar extension.

In the already supplied retained slot witness cover take the whole
preimage of \(G_1\). Its map to \(G_1/N\) has a known normal kernel.
Use Section~\ref{cm:Frattini} on this original permutation cover to take an
actual supplement \(J\) of that kernel. Its kernel over \(G_1/N\) is
nilpotent, so \(J\) is fine of width \(O_A(1+k/x)\) by
Lemma~\ref{cm:MR}. This does not replace the original attained
preimage for the final return. The direction \(W/U_N\), and its dual
when using restrictions of forms, have the induced permutation witness
flag: restrict the old flag to the full preimage of \(G_1\), intersect
with \(W\), take images modulo \(U_N\), and then restrict to \(J\).
The same statements hold after duality. Each simple constituent still
has a supporting alphabet in the old retained witness. Neither the set
of conjugate residual generators nor an iteration over an auxiliary tensor
array is that alphabet.

Prepare the linear slots anew on these fine grades, with \(B=X=J\)
in the whole-fine case (and with trivial \GroupClass{}-coordinate). Use the
\emph{ordinary} width clause of Lemma~\ref{as:span}, on the actual
supporting alphabets, and its genuine scalar bound. On an absolute
simple slot the multiplicity action of \(J\) is trivial; keep the
whole multiplicity space and the prescribed individual field conjugates.
The tags are the translates of the chosen span on the original modules,
with repeated tags retained by the coset indexing. Translated spans
separate whole grade values, by irreducibility as in the original slot
preparation. For a supporting degree \(t\le 2^{O_A(k)}\) their number
is \(t^{O(1)}\) and a tagged linear image has log order
\(O((1+k/x)\log(t+2))=O_A(k^2/x)\) at the inherited floor. Restrict
those prepared tags under the later affine sets of allowed maps, keep their
later offsets, and use the preceding fine-slot traversal and
Lemma~\ref{cm:implicit} on the retained tag list. Return a
completed coset before proceeding to another affine grade. The old
relative bound on \(\rho(\ker\pi_{C_*})\) is \emph{not} a bound
on the linear image of this new whole acting group. No further \GroupClass{}
companion, opposite-core or tensor preparation is used here.

Finally project the quotient answer to \(G_1/N\) and keep its actual
lifts in \(G_1\). Correct each source automorphism generator and, when present,
each coset representative by a word in \(N\) translating its image
to the required value. Such a word is found from the stored basis
lifts for \(U_N\); impose the corresponding correction on the proper
side of a map between the objects. Adjoin the whole \(\ker d_N\), computed on
the original preimage by the affine-kernel procedure of
Section~\ref{cm:EK} (or the elementary image relations). This is the
full preimage stabilizer or transporter: all quotient solutions have
corrections and any two corrections differ by this kernel. Restore the
previous slot denominators, including \(B_2\), only afterwards by their
own corrections. Keep both full homogeneous returns even with no cross.
The sum of the numbers of affine grades is bounded by the existing
module lengths; the retained lists are polynomial in the original witness
sizes. Successive grades and both sides add completed costs, without a
new occupied sweep enclosing any mixed product call. All other work is
polynomial in the previously charged explicit data. This re-entry
therefore adds only the same \(O_A(k^2/x)\) log charge.

\paragraph{Opposite cores from a witness letter.}
\label{short:direct-opposite-core}
At an aligned \GroupClass{} slot take \(B_2\) to be the kernel of
the joint map to the \GroupClass{} companion and linear slot on the
set of allowed maps. Remove exactly its genuine translation image,
then later correct by actual \(B_2\)-words and adjoin
\(\ker(d|_{B_2})\). The joint order after removal is at most
\(|C_*|\,|\rho(\ker\pi_{C_*})|\) on the \GroupClass{} companion \(C_*\)
and the genuine linear slot \(\rho\).
Let \(J\) be the effective joint group, retaining the \GroupClass{}
companion as well as the genuine linear grade and its induced
affine data. It is not merely the matrix image. The common
quotient with the fine coordinate is fine; its kernel on the
\GroupClass{} side contains the high simple residual by the defining
cutoff and perfection. By Goursat this puts its actual pure
\GroupClass{} preimage in the joint group. Use its opposite product
\(R_o\le J\) and the real witness cover \(\widehat J\to J\);
write \(N=\prod_{\ell\ne p}O_\ell(R_\ell)\), \(T=R_o/N\),
and \(\pi:R_o\to T\). Thus \(N\) is nilpotent of order
prime to coefficient characteristic \(p\). On an augmentation
grade for the actual \(P_p=O_p(R_p)\), this core is linearly
invisible, not assumed affinely invisible in a later restriction.
Prepare these grades on the ambient aligned action. The surviving
medium defining product commutes with the opposite construction.

Apply Section~\ref{short:opposite-preparation} to this actual
joint group and witness, taking its opposite-only subroutine.
It supplies each rational \(A_1\), the weighted subspace tags
and the actual \(Y^K\) with the required fine normalizers.
In particular this invocation needs no small-\(R_p\)-orbit
input or hypothesis on affine points for the large factors.

\paragraph{Root reconciliation and literal return.}
For homogeneous comparison of \(v\in A_1^*\), compare
\(m(v)=v^{\otimes4}|_Y\) on the actual \(Y^K\). At a prescribed
core use its actual aligned stabilizer and already prepared medium
defining isotypes. In Section~\ref{short:projective-mixed-compact}
use only the actual-type, multiplicity-cover and scalar-kernel
paragraphs, with real offsets on later affine fibers. The
bounded opposite normalizer quotient, the commuting medium
factors and the fine quotient outside the residual give that
terminal's hypotheses. No new tensor or heavy-core preparation
is used. Merge
core maps by Lemma~\ref{dr:occupied} on the effective image in \GroupClass{}, keeping the original preimage. In the
small-orbit branch form the effective action on the entire
traversed union; use this union as auxiliary string in the
\GroupClass{}-only comparison and take full pullbacks. Test the
kernel on that union before passing to a faithfully represented
acting group. A small faithful retained domain for an arbitrary
effective quotient is not presumed.

Perform the common fourth-root return of
Section~\ref{short:fourth-root-recovery} on this full tensor
coset, not on independently chosen per-core representatives.

For an affine comparison first form the actual small conjugacy list
from Section~\ref{short:actual-derivative-generator-list} for the fresh
pure residual \(R'\) of the current companion projection.
Compare \((s,s\cdot v-v)\) by the homogeneous
test. Under a map \(g\), the difference at \(gsg^{-1}\) is the
image of the old difference by the linear part of \(g\). Align each pure residual tag in
the current effective group and jointly enforce the derivative
list by occupied comparison. The
remaining fiber is a translate of the simultaneous \(R'\)-fixed space.
Use the fine re-entry of Section~\ref{short:derivative-fine-reentry}
on its original witness subquotient, including the correction and
full kernel on the attained residual intersection. Restore \(B_2\).
Merge completed slot maps over original \GroupClass{} and fine
coordinates by Lemma~\ref{cm:CLI2}.

In the literal caller compare actual decorated readings, or the
real top in trivial type after genuine vertical translation
removal. Use the whole quotient by \(d(A_0)\) only when
\(B=A_0,\ \Gamma^\circ=\Gamma\) and \(m(A_0)=1\) at this stage.
In a nontrivial orbit first remove the joint translations of
Lemma~\ref{ex:indep} on the actual conjugate isotypes. At a fixed
incidence use the same shared reading and true decorated path
on its original local preimage before imposing siblings. The transported fixed
evaluations of Lemmas~\ref{ex:fixed} and \ref{ex:detect} span the
joint test; their kernels have zero offsets after the true
translation correction. Impose completed map cosets over
the same genuine \(h\) movement with exact preimage by
Lemma~\ref{ex:P} for condition~\eqref{ex:project}; restore the actual \(A_0\)-correction and
its full kernel. No product of marginals or comparison on the
entire abstract shared group is used. This does not replace
stationary or nonabelian chief stages or the two separate
tasks of Lemma~\ref{ex:P}.

Use the original companion parameters and separation of the retained and auxiliary domains. Opposite-core enumeration and root assignment only add
charged small-list work. Set occupied thresholds outside in for
the same bounded nesting of sweeps; fine and medium calls keep
their charges. Keep full preimages in the current sets of allowed maps, both
homogeneous sides and the cross. The worst-case exponent is unchanged.

\section{Comparison at the intermediate order bound}
\label{app:M}\label{rate:prescribed-section}\label{short:medium-dispatch}

The supplied faithful permutation actions in this appendix
are on retained domains of size at most \(2^{Ak}\). We allow
a fixed increase in \(A\) for the indicated products of bounded
arity and disjoint unions. The bounds on auxiliary domains
will be stated separately.

The order of the arguments here is important for the recursion.
Proposition~\ref{rate:mediumextension} treats a kernel given by
generators. It uses the single-constituent comparison with a fine
second coordinate from Appendix~\ref{app:L}. That case is already
available before we compare a family of prescribed positions.
Starting with the generated-kernel result, we obtain string
comparison and then comparison of objects indexed by positions.
Proposition~\ref{rate:mediumpositions} assembles the latter answers
when the group acts on the positions through both coordinates.

A group is \emph{medium} if it satisfies both the inherited
bound \(M_*=C_{\rm test}\alpha^2k^2\) on the logarithmic orders
of the relevant nonalternating factors and the inherited
alternating bound. Here \(\alpha^2\asymp 1/x\). A fine-low
call uses the smaller threshold \(\Theta(k^2/x^2)\), which
gives width \(O_A(1+k/x)\) on the original letters. The order
of an auxiliary table plays no role in choosing either threshold.
Each comparison returns the full stabilizers within the allowed
groups on both sides, even if the two objects admit no map.
We use right actions. Every nonempty set of maps is the product
of the source automorphism group and any one of the maps. To
include an additional action, take the disjoint union with its
supplied domain. For a subcoset, first undo the action of its
representative and retain the subgroup.

\begin{proposition}[Generated kernel]\label{rate:mediumextension}
Suppose a retained permutation cover has a medium quotient in \GroupClass{}
and a given normal fine-low kernel. Then we can compare strings
on any supplied retained set, including under a prescribed subcoset.
In the latter case remove the coset representative and intersect
the normal kernel with the resulting subgroup. The quotient of
this subgroup by the intersection is its image in the medium
quotient. The given generators suffice even if the kernel is
not the full group preserving a coloring.
\end{proposition}
\begin{proof}
Take the synchronized paths at local cut \(1/x\) on each original
transitive family. Use the same three tasks of Section~\ref{ex:state}
through the covector conversion. Keep actual allowed map tables and
put \(\Gamma^\circ=\Gamma, B=A_0, T=V\). Do not run literal recognition,
physical production, old affine point tests or narrowing. We explain the
only changes to the local engine; all its chief comparisons are still
needed.

After normalization use the attained candidate group in its
original action as the reference group. Compute its normal
kernel on the supplied section. Passing back to the full
preimage in an earlier unconstrained group could reintroduce
maps that have already been excluded. Use this same convention
at each generated child, setting \(\Gamma^\circ=\Gamma\). The
kernel of the \emph{whole} shared map \(h\) is then both
\(B\) and \(A_0\). In particular their images on the same
fixed role agree.
This equality does not make the action linearly trivial: apply the
translation step only on its stated grade with \(m(A_0)=1\).
An auxiliary sibling product joins witnesses for the whole
\(B\)-blind predicate on \(h\), not independent original vertical
maps. Its answer is imposed on the original generated reference.

If this routine is invoked by an enclosing literal comparison,
any earlier condition already present in the given coset
or prescribed raw data remains there and in every inverse image.
The literal prefix copies of that enclosing comparison and its one
true final reference with its earlier ordered clauses remain
distinct; this generated solver only returns their called local
comparison. It is not licensed to use \(B=A_0\) on a different
narrowed literal state merely because its defining residual is now
trivial. Medium on the top coordinate is compatible with the genuine
fine vertical kernel at the called singleton. No enlarged hidden
domain, and no enclosing stationary-medium or literal-history
solver, is used as that singleton's second coordinate.

A blind table is imposed on the true projection with the current
reference, then pulled back. At a fixed incidence impose its top and
endpoint pins on the projected map coset. At a stationary pin
adjoin the whole local map on its alphabet; at an affine pin try one
retained child image. The conjunction of sibling answers is constructed
over their common \(h\): take one lift per sibling of every
generator of the common attained image, and the separate kernels.
Synchronize earlier whole maps in order by the two strictly shorter tasks
of Section~\ref{short:prefix-glue}; keep an extra common map at its one
specified node if requested. Equality of the whole \(h\) makes each
blind condition true on the reference; conversely a valid reference
supplies all witnesses. The proof is unchanged with two prescribed
positions, since every shared mark here already factors through \(h\).
In particular no discrepancy-kernel or Sylow step is needed in this
blind rule. Incidence intersections and occupied tests use the fine
low operation of Lemma~\ref{cm:implicit} and the \GroupClass{}-by-fine
operation of Lemma~\ref{cm:CLI2}. Project away temporary copies only after the test.

When \(m(A_0)=1\), quotient by the transported translation
image \(d(A_0)\) and use the fixed evaluations of
Section~\ref{short:coefficient-remainder} on the \emph{whole} quotient.
The local normal-section covers and path subnormality use the actual
alphabets and survive subgroups, duals and subquotients; covectors
are on the actual scalar permutation domain. On a trivial vertical
type remove vertical translations and use the top. On the other
types remove the independent isotype translations, use the spanning
fixed evaluations, and retain the actual top, path and local linear
map. Those readings are blind to \(A_0\), which fixes the indicated
paths and acts trivially on the raw linear domain. In the shared
version identify the common linear reading before comparing. At each
reading use the singleton comparison of Proposition~\ref{rate:mixedmedium}
(Section~\ref{short:projective-mixed-compact}): its actual \GroupClass{}-coordinate is medium; its second coordinate is fine-low. In particular
it does not call the prescribed-position reduction below. Pull back
all answers, then correct the cross and each source generator using the
actual \(A_0\)-translation map and adjoin its kernel. Continue on the
remaining affine fiber under the attained group. No \(D_+\) or old
physical or ordered transfer test is made.

For a whole stationary map run the local chief comparison.
In its blind rule take \(C_i=B_i=A_i\); its \(m(A_0)=1\) case is the
translation test just proved. For a nontrivial elementary active
section keep the real frame, pin one actual endpoint, and correct
through actual kernel images as in Section~\ref{short:affine-packets}.
For a nonabelian section keep the true inners, projected table types,
weak arrival pins and link corrections of
Section~\ref{short:nonabelian-chief}; all fixed-role frame tests
retain their actual top group in \GroupClass{} and fine-low local maps. A strict loss
restarts in the smaller permanent table on its original domains;
it does not keep an earlier comparison's product. These steps use
subnormal local labels and supplied actions, not recognition of a new
coloring group. All recursive blind/shared-height calls decrease the
height, and local strict restrictions use the same tables. Restrict
orbits successively and take original preimages. The common charge
for this engine and its uses is proved in Lemma~\ref{rate:mediumtime}.
\end{proof}

\begin{lemma}[Medium strings]\label{rate:mediumordinary}
A medium permutation group on a given faithful domain admits full
string comparison on any supplied retained set and full coset intersection.
\end{lemma}
\begin{proof}
Invoke Proposition~\ref{dr:nostar} in its medium mode, with \(E=K\)
equal to the supplied group, cutoff \(u=1/x\), and the given action
on \(Y\). At every promotion the \GroupClass{} parent is an image of the
actual subgroup by its old top and its new axis map, hence
medium. All literal certifications and decoders of \(Y\) alone are
dispensed with; the actual star groups, invisible-factor cuts,
controller comparisons and corrections of Section~\ref{dr:stars}
are unchanged. Its terminal is Proposition~\ref{rate:mediumextension}
on the attained retained set, not a general medium implicit comparison.
Lemma~\ref{rate:driver} gives \(O_A(x)\) layers, \(O_A(x^5)\) advances,
and log traversal count \(O_A(x^5k)\). To intersect supplied cosets use
the diagonal string on the square of the common faithful domain
under their product (medium by extension), and restore its full image
on either original copy.
\end{proof}

\begin{lemma}[Medium addresses, \GroupClass{} palette]\label{rate:mediumgraph}
Given an actual subgroup or subcoset of \(C\times L\) with \(C\) \GroupClass{}
on a palette and \(L\) medium on addresses, compare maps from the addresses
to the palette, or explicit relations in their product. Both coordinates
have supplied faithful domains.
\end{lemma}
\begin{proof}
For a map, align the used palette and multiplicities by the algorithm for \GroupClass{}; align the equality partition of the addresses by comparing
its binary relation under the medium projection. Keep actual preimages.
On the common used palette let \(P\tau\) be the actual coset on the parts
from the medium projection, using the two palette charts. Color
ordered 36-tuples by the orbits of \(P\), with target names moved by
\(\tau\). This is a necessary \GroupClass{} test. The resulting homogeneous
\GroupClass{} \emph{image on the used palette} lies in \(\bar P\), the color
stabilizer. The two groups \(P\le\bar P\) have equal 36-orbits. Any
chief type violating the medium bounds would have order greater than
the cube of the palette degree and minimum index above the absolute
threshold at the common scale. Lemma~\ref{cm:transfer} would make it a
section of \(P\), a contradiction. Thus this image and the image on
parts from \(L\) are medium. Compare their diagonal in the joint
image and restore the entire preimage. In particular, an invisible
\GroupClass{} kernel need not be medium. The orbit colors here are from the
\emph{actual group on aligned parts}, not ambient orbits on the palette.
For a relation, its fiber subsets are palette objects. Align the
occupied multiset of subsets by \GroupClass{} occupied comparison, using
\GroupClass{} string comparison for a single subset. The action on the
attained distinct subsets is explicit; use the map case.
\end{proof}

\begin{lemma}[Medium groupoid diagonal]\label{rate:mediumarrow}
On an explicit retained position set for a medium group, put one object
per position on each side. Suppose its complete pair maps
are supplied as cosets or empty, form a groupoid, and send the indicated
position. Enforce them simultaneously. An invisible normal denominator
is allowed if also invisible on positions and the quotient is medium.
\end{lemma}
\begin{proof}
Use the simultaneous position test of
Section~\ref{short:one-position-gate}, with medium strings
and their faithful diagonal from Lemma~\ref{rate:mediumordinary}.
After a supplement of an invisible denominator the genuine
acting group is medium, including its nilpotent correction kernel.
No implicit-list comparison is used in this test.
\end{proof}

\paragraph{Encoding a child coset.}
For implicit right cosets \(B_i\ell\) in a medium group \(L\),
use the fixed chief series and the exact transition between
right cosets in Lemma~\ref{cm:implicit}. Identify each occupied
parent prefix by its named coset. At a nonabelian grade the
transported symbols for coordinates and strips, together with
the prefix markers, determine the child.

For alternating factors use the tuple graphs and the test of
orbit closure for the proper subgroup from that lemma. Compare
the colors of ordered eight-tuples under the given alternating
group. Its degree satisfies the inherited alternating bound.
This step does not use the rectangle with free rows.
At a specified nonalternating factor, testing the local symbol
maps takes at most \(|\operatorname{Aut}(T)|\,|T|^2\) trials.
Since \(\log |T|\le M_*\), we can afford these trials one
factor at a time. Both constructions, including the encoding
of strips, come from the proof for implicit comparisons. Neither
requires an unrestricted algorithm for implicit comparisons
under a medium group.

\begin{lemma}[Medium linear slots]\label{rate:mediumspan}
For an elementary chief factor \(V\) of a medium chain group on \(t\)
letters, the linear cover \(X\) of Lemma~\ref{as:witness} has
polynomially many transported slots in a scalar extension of \(V^*\)
separating rational points. A slot stabilizer acts by a \GroupClass{} linear
image through a supplied joint medium-\GroupClass{} and fine-low permutation
image, with a singleton witness flag.
\end{lemma}
\begin{proof}
Use the line and span construction of Lemma~\ref{as:span}.
At its actual transitive
Clifford steps keep the whole primitive action on \(s\) blocks. Take
\(h=O(\log(t+2))\) in that lemma's permutation option. If the order is
at most \(s^{C_0h}\), record the action in a \GroupClass{}-coordinate and
choose a line on the multiplicity space. Its projective centralizer
estimate costs at most \(2\log w\) more for multiplicity dimension \(w\).
Otherwise use the supplied large alternating chart and its supported
line from that lemma; record the whole primitive chart in the fine
coordinate. Its alternating degrees are below the inherited bound,
its outer base is solvable, and its factor-permutation image, of degree
\(O(\log s)\), has log order \(O_A(k\log(2+k))\) below the fine cut
at the polynomial floor. Products
of the degree ratios, and of the isotype and multiplicity choices,
are at most a fixed power of \(t\). Consequently the \GroupClass{}-coordinate
and the final slot's linear image have log order \(O(\log^2(t+2))\),
the stabilizer \(X'\) has index within the original degree bound, and the joint permutation
domains are within the degree bound. The span is computed by closing under generators,
not enumerating the line orbit. Take all translates indexed by \(X/X'\)
with repetitions. The annihilator of all slots is a proper \(X\)-invariant
rational subspace and is zero by irreducibility.

For linear, not just projective, factorization, chase an element of
the joint recorded kernel on this path, starting in the ordinary group
\(X\). The intransitive restriction reads exactly on the supporting
orbit. In a Clifford step its element \(b\) is in the ordinary block
kernel and acts on the selected type by the evaluation map
\(R_U(b)\otimes1\). It stays in the next ordinary group and contributes
identity on multiplicity. At the leaf the ordinary action on one
letter is trivial. The selected span therefore has genuine linear
action through the recorded \GroupClass{} and fine images. A supplement
of the joint kernel in \(X'\) by Section~\ref{cm:Frattini} has nilpotent
kernel. Restrict the original permutation subquotient flag to it and
to the chosen span (use scalar-extension copies). This supplies the
actual singleton witness flag, not a flag for arbitrary maps.
\end{proof}

\begin{lemma}[Affine occupied marginal]\label{rate:mediummarginal}
At a prescribed slot pair, under genuine affine offsets and actual
\(X\)-maps (possibly coupled to other supplied retained medium
coordinates), compare a retained list of evaluated values with
multiplicities.
\end{lemma}
\begin{proof}
In a nonempty list try one occupied source
value at its possible occupied target values including multiplicity
and type. After untwisting, the kernel of the joint images in the
previous paragraph acts by translations. Remove exactly that image,
use the singleton fine-second-coordinate case of
Proposition~\ref{rate:mixedmedium} for the projected point, and restore
all preimages by the actual translation map. Use prime-field coordinates
also for the extension-field entries. After pinning the first value,
the differences have \GroupClass{} \emph{linear image}. Apply the \GroupClass{}
occupied algorithm to this image, with single-difference calls as above
without affine offsets. The small orbit union is passed only to comparison in \GroupClass{} on its quotient; lift its whole answer. For retained
list size and log order \(\le c_1k^2\), cutoff \(2^{D_1k}\) has log
branch count \(O_A(k+c_1 k^2/D_1)\), where \(c_1=O_A(1)\) here.
This marginal need not have a separate faithful \GroupClass{} port.
Here the list has at most one evaluated value per occupied
\emph{retained} row of the fixed prefix and slot, with the stated
multiplicities. If \(A_r\) is its original row coefficient,
the small union has degree at most \(2^{(A_r+D_1)k}\). For a local
reciprocal \(v\) (the configured multiple of \(x\)) choose the same
type of cutoff \(D_1\gg_A v(A_r+1)(c_1+1)\), on the genuine
\GroupClass{} linear image. Set
\[
 k'=\max\{k,\lceil\log_2(2+|\text{small union}|)\rceil\}.
\]
This choice retains the original scale when the auxiliary set
is small and otherwise covers its rounded logarithmic size.
Thus \(k\le k'\le (2+A_r+D_1)k\), where the lower bound
comes from the first term in the maximum and the upper bound
uses the preceding degree estimate with room for rounding.
Use the \GroupClass{} theorem on the
actual induced action with reciprocal at least
\(C v(2+A_r+D_1)^2\) for the prescribed fixed slack. Its order
has log at most \(c_1k^2\le c_1(k')^2\), and all these original parameters are polynomial in \(x\). The canonical floor already
covers their \GroupClass{} floor, even when the union is tiny.
Installed older coefficients can affect the explicit value lengths
and original input on this call, not the number of occupied retained
rows or the genuine linear slot order bound. This is a live
own-scale \GroupClass{} call of bounded retained profile, not an escape on
a genuinely large installed orbit coefficient.
Do not feed that orbit union into the medium comparison.
Empty lists give the literal check;
merge all successful first-value pins with the original generators.
\end{proof}

\begin{lemma}[\GroupClass{} rows of implicit medium labels]\label{rate:compactrows}
Under an actual subcoset of \GroupClass{} rows times medium labels, compare
the assignment of a single colored right coset to each row. The
label action is right multiplication; row and label domains are within the degree bound.
\end{lemma}
\begin{proof}
Align colors and refine through the static chief chain, one color and
one level at a time. The already assigned occupied parent prefixes
now form a common explicit medium set. For a nonabelian grade use the
transported strip and coordinate marginals above, with each child's
row multiplicity. Compute their complete pair maps at the tag
(prefix and coordinate or ordered pair). The marginals use only
the label projection of the current coupled set of allowed maps: a
true row map preserves them, but the predicate does not see
that map. Impose them at all tags by Lemma~\ref{rate:mediumarrow}
on that medium image, then take the full inverse image in the
coupled set of allowed maps, retaining its entire kernel. The occupied tagged symbols
and graphs now have true explicit medium motion. Take these as columns
with a prefix marker and put the indicators of the \emph{given} rows
on the rectangle, absent at other prefixes. Use Lemma~\ref{rate:mediumgraph}
on this relation. The separated symbols and markers determine the child.

For an elementary grade the prefix transition of
Lemma~\ref{cm:implicit} has linear part given by its element of
the chain group. Lift that linear map to \(X\) by the Sylow corrections
of Lemma~\ref{as:witness}, not a lift of an arbitrary matrix. Give each
occupied prefix its own \(X\)-copy. Choose one compatible lift per
prefix per generator (and for a cross representative), and include
the independent kernels over the linear maps. Construct this medium lift over the actual
label image \(L_0\) of the current coupled set of allowed maps. These generators
and kernels generate it, since two compatible lifts of the same
label map differ by a tuple of the indicated kernels. Its degree is within the degree bound on the disjoint copies, and its kernel over \(L_0\) is a
subgroup of the product of the indicated medium kernels. The
\emph{joint} cover is the fiber product of the original coupled
set of allowed maps with this lift over \(L_0\). It need not be medium because
it still contains the \GroupClass{} row action.
At the tag (prefix, slot), the occupied multiset has one evaluated value
per occupied row, counted with multiplicity. The affine move uses the
lifted linear map to move the slot and evaluates the true offset on
the destination slot. The affine marginal predicate depends only on the label
map and transported \(X\)-slot action, with the true offset just
specified, not the \GroupClass{} row coordinate. Impose the full same-side
and cross marginal maps by the preceding affine comparison and
the medium groupoid diagonal on this label--slot lift. Take its full
preimage in the joint cover with the whole kernel (including the
actual surviving \GroupClass{} coupling). Each (tag, occupied value) is
now an explicit medium column. In the attained \emph{joint} set of allowed maps
compare the row indicators with these columns and prefix markers
as above. The slots separate rational points, so accepted row maps
are exactly the correct child maps. Every correct child map works
for every compatible choice of its linear lifts, hence we can restore
all preimages under the cover projection.

Each grade returns the full group on incoming domains before the next
one. Slot covers never nest along the chief chain. Large symbol
alphabets are tested one local factor at a time and are not medium input
degrees. The indicators, not just their column multiplicities, impose
the address assignment.
\end{proof}

\begin{proposition}[Prescribed positions]\label{rate:mediumpositions}
Let \(G\le C\times L\) have a supplied retained position action, with
\GroupClass{} \(C\) and medium \(L\) on supplied faithful retained domains. At each
position prescribe one object on each side, with complete actual
pair maps specifying the position move, as in
Lemma~\ref{rate:mediumarrow}. Enforce them simultaneously under any
supplied subcoset. There is no condition on the kernel over \(C\).
\end{proposition}
\begin{proof}
Use the mixed diagonal of Section~\ref{short:mixed-address-fibers}.
For positions through \(L\) its common address step applies
with Lemma~\ref{rate:mediumgraph} for the actual assigned
palette and Lemma~\ref{rate:mediumarrow} for the test.

When positions move through \(C\), include their actual
action there. Align connected-class colors and process one
class at a time using its actual marks \(K(z,\ell)\).
Enforce the \emph{assigned} implicit \(L\)-prefix at every
row by Lemma~\ref{rate:compactrows}, not just the prefix
multiset. Its occupied prefixes are now explicit
\(L\)-addresses. Apply the common \GroupClass{}-fiber step and
address comparison, retaining the indicated original row
in its mark. No unaddressed medium implicit-list solver
is used.

For general positions use the orbits of \(H=\ker\pi_L\)
as \(L\)-addresses. For each attained orbit-pair move
twist to the actual fixed-orbit stabilizer. On one orbit
\(\Delta\), the kernel of its \GroupClass{}-projection commutes
with the transitive \(H\)-action; its image on \(\Delta\)
has order at most \(|\Delta|\), since it is determined
by one point. Thus the joint \GroupClass{}-coordinate
and \(\Delta\)-action add only \(\log|\Delta|\) to the
\GroupClass{} log order, on a disjoint retained domain. Apply the
\GroupClass{}-position case there. The complete orbit maps,
on both sides and crosses, are a groupoid at actual
\(L\)-addresses. Enforce by the first case. Pair
numbers are polynomial in the retained degree and the extra nesting is
constant. Keep the original domains and every real
preimage throughout.
\end{proof}

\begin{lemma}[Common original and auxiliary cost]\label{rate:mediumtime}
Fix the coefficient in the degree bound on the retained domain, \(A\). For the three medium
comparisons above and their coalesced stationary uses, the charged
bit cost is \(2^{O_A(k^2/x)}I^{O(1)}\), with settings and sufficient
scale given by the \GroupClass{} floor on \GroupClass{}
parameters, and a polynomial floor in the installed auxiliary log-size
coefficients, \(x\), and the fixed local numerical parameters. The
static algebraic leaves use Lemma~\ref{rate:mediumproductfast}.
The given faithful active decks and the actual \GroupClass{} domain of
Section~\ref{short:compact-slot-cover} are required for the corresponding
distinction between the retained and auxiliary domains; this is not a claim for free, unaddressed
lists of medium cosets or arbitrary enlarged width inputs.
\end{lemma}
\begin{proof}
\emph{Retained sizes.} The medium extension uses a singleton at every
fixed-coefficient comparison and fresh active indices are bounded
lists of retained occurrences, pins, indices of their existing path,
or the immediate sibling and reference. A whole stationary map carries
its alphabet, not the set of all maps. The active raw coefficient covers
at a role are on the local alphabets. The fine-slot setup uses
its original regular directions, not hidden coefficients. Let
\(u=1/x\). On an actual irreducible moving direction \(V\) its high
quasisimple product \(R\) centralizes the linear stabilizer \(M\) of
the low kernel. By the constituent estimate of Section~\ref{ex:paths},
each prime-field constituent of \(V|_R\) is nontrivial with dimension
at least \(c_Au^2 k\). Thus every nonidentity \(m\in M\) has rank at
least \(c_Au^2 k\) on \(m-1\): its nonzero image is an \(R\)-submodule.
The fraction of nonfree vectors is at most
\((|M|-1)p^{-c_Au^2 k}\). The commutant bound for this genuine path
has \(\log|M|=\operatorname{poly}_A(x)\), so a polynomial threshold
in \(x\) suffices for the original free-orbit tests and the full list
of free tags. Products of tag sizes over \(O_A(x)\) levels cost
polynomially many \emph{bits} and hence preserve retained degrees at
the floor. Stars, graph/tuple tests and prefix-pair comparisons use
absolute fixed powers of the original degree; promotions and pins only add disjoint
domains. On an external coalesced medium alphabet, the whole-map pin
is a medium coordinate. Its fixed-role first-drop simple frames have
at most \(b|\operatorname{Out}(S)|\) letters per factor on a \(b\)-letter
map group and at most \(\log(b!)\) such factors. Thus the frame,
marker and link calls use retained medium strings or prescribed positions,
restoring original preimages; they are not fine-low calls on those
medium alphabets. Partly occupied positions first align occupancy or
have a blank object. An explicit string is exactly such an addressed
table, requiring its position move and color equality.

\emph{Hidden sizes.} Let \(N\) bound the number of retained indices at
one fresh prefix operation, and \(m\) the maximum actual degree of a
hidden permutation domain stored in an entry at that height. The
prefix tree with \(a\) leaves of address length \(v\) has at most
\(1+av\) nodes before taking the required pairs. Its leaves/references
use the bounded lists just described, so this bound, including pairs,
is polynomial in \(N\), independently of \(m\). Each new domain is a
union of these actual copies, including both orientations and sides,
not their Cartesian product. An old hidden point gains only its new
copy index. Consequently \(m_{\rm new}\le N^{O(1)}(1+m)\). At a
strict restart or grade retain the same designated old domain and
recompress groups/words on it; square domains for diagonal tests and
temporary expanded module arrays are discarded on projection. Store
one answer per pair, not its search transcript. Group orders bound the
length of strict subgroup chains by \(\log(m!)\); strict grade or
table chains use their original degrees and at most the sum of the
entry log orders and dimensions. Thus local arithmetic and the number
of serial completions have absolute polynomial overhead in retained
sizes and \(m\), not a new moving domain of that size. At most
\(L=\operatorname{poly}_A(x)\) strict nested transitions are needed:
shared heights decrease, ordinary/temporary stars use \(O_A(x^5)\)
advances or promotions, and prescribed-position cases have constant
nesting. Completed pairs and grades are additive after recompression.
With \(b_0=\log(2+m_0)/k\), the final hidden coefficient is at most
\(b_0+O(L\log N/k)\), and along a traversal the log overhead is bounded
by a polynomial in \(2+b_0+x\) times \(k\log(2+k)\). This is the
additive permutation-domain bound, not an assertion about static
algebraic tensor dimensions.

\emph{Charged leaves.} Fine-low leaves use width \(O_A(1+k/x)\)
only on degree on the retained domain \(2^{O_A(k)}\). Nonalternating local symbols
cost \(2^{O(M_*)}\) each, not one enumeration per simultaneous factor.
At a prepared affine isotype the active simple factor count \(t\)
is bounded by the actual \GroupClass{} log order divided by the fine
log-order cut above, with
central allowances as in Proposition~\ref{rate:mixedmedium}.
The bounded factors individually have log order
\(O_A(k^2/x)\). The original companion/core/fourth-tensor preparation
uses only the opposite cores in this medium-only case and the genuine
fine residual; no defining-physical generator step is invoked. The
rank, field-degree, tag and module allowances are fixed powers of the
actual entering data (with the \(U^{32}\) slack of the ascent bound).
The new terminal uses its actual \GroupClass{} port and no regular action
of an effective factor. Apply Lemma~\ref{rate:mediumproductfast}
with \(s=\lceil x(t+2)\rceil\) allowing the one additional projective
multiplicity coordinate. Its log cost is
\[
 O_A\big(k^2/x+(1+\log(2+t))k^2/s\big)=O_A(k^2/x).
\]
The logarithmic numerator of the second term grows at most
linearly in the number of coordinates plus two. Dividing by
the chosen \(s\) thus bounds that term by a constant times
the first.
The revised prime-width bound there gives polynomial auxiliary size
and floor, not a tower in \(t\). Its solved cosets are projected to
the old cover before every next affine grade.

In a \GroupClass{} occupied call with list size at most \(2^{bk}\) and
log order at most \(ck^2\), choose traversal cutoff exponent
\(D\ge C s(b+1)(c+1)\) for requested contribution \(k^2/s\). Branching
costs \(O(bc k^2/D+bk)\), and a \GroupClass{} small-orbit union is terminal
for that call. In genuinely auxiliary leaves use
Section~\ref{short:auxiliary-boundary} on the verified given faithful
port at its original order, fanout and reciprocal, with the auxiliary coefficient
\(O(b+D+1)\) paid separately. The required original-scale reciprocal
is \(s\); the rescaling to \(sO((b+D+1)^2)\) is only for a generic
algorithm for \GroupClass{} measuring its own extended log degree, not an argument
of the threshold at the original scale in this boundary. The occupied nesting outside the
static product theorem is absolute. All other reserves in this proof
are fixed powers of the entering coefficients and \(x\). The residual
polynomial coefficient times \(k\log(2+k)\) is absorbed at a further
polynomial floor. On the procedure being analyzed the \GroupClass{}
coefficients are polynomial in \(x\); its separate \GroupClass{}
floor is applied only to those. Sequential grades, orbits and table
restrictions add their log node count, not one quadratic charge per
height. This supplies settings at a common scale and the claimed full
bit cost on the original domains.
\end{proof}

\subsection{Cost of the \GroupClass{}-action for one constituent}
\label{rate:mediumthreshold-section}

\begin{lemma}\label{rate:mediumthreshold}
Use the singleton companion and witness flags of
Section~\ref{rate:slotcompanion} and
Lemma~\ref{rate:mediumascent} and Proposition~\ref{rate:mixedmedium}.
Keep the actual heavy defining support and its vertical exclusion,
when present. When the retained domain has size at most \(2^{Ak}\), keep the fine
width \(O_A(1+k/x)\) and fine log-order cut \(\Theta_A(k^2/x^2)\)
separate from the heavy cutoff \(\Theta_A(\alpha^2 k^2)\),
\(\alpha^2\asymp 1/x\). Let \(U\) majorize \(2+x\) and the entering
normalized numerical data: original and auxiliary
log-size coefficients, retained log-order coefficient, the
prescribed support omission or orbit coefficient, and the
reciprocals of the actual cuts and cycle fractions.
Include the corresponding old supplied valuation guards. Actual full
ranks or cardinalities are not additional parameters of \(U\).
The full comparison
has log cost \(O_A(k^2/x)\) apart from an absolute input polynomial.
A sufficient floor and successful setting length are the maximum of
\(U^{O(1)}\) and the \GroupClass{} floors at the \GroupClass{} profiles, not at the expanded tag and module sizes.
\end{lemma}
\begin{proof}
Follow the single supporting path of Lemma~\ref{rate:relativespan}.
Its degree ratios, isotype indices and multiplicity dimensions have
products at most a retained power. Stabilizers are found at actual
polynomial indices. The small primitive actions in the recorded
companion jointly have log order \(O_A(k^2)\); the others are fine-low.
Spans use generator multiplication, not a traversal of line orbits.
Use Section~\ref{short:compact-slot-cover} to retain a faithful
\GroupClass{} domain after removing the true translations of the
joint \GroupClass{}/linear kernel. The old projections and flags for the
structural tests are unchanged.

On a retained classical chart at the fine cut, the inequalities
\(n^2\log q\gg_A k^2/x^2\) and \(n\log q=O_A(k)\) imply
\(\log q=O_A(x^2)\) by dividing the squared second bound by the
first. This profile uses the retained chart, not a field
introduced later in an auxiliary comparison.
On a present heavy classical factor of dimension \(d\) and field \(q\),
\(d\log q=O_A(k)\) and \(\log|T|=O(d^2\log q)\) give
\(d=\Omega_A(\alpha^2k)\). A supplied supported prime scalar with its
stated fraction and omissions gives at least \(k/U^{O(1)}\)
usable cycles and simple log order \(\Omega_A(\alpha^4 k^2)\) at the
original constant-fraction guard. Use the vertical exclusion
on that preimage; the size estimates do not establish the exclusion
for an unguarded scalar. The field logarithms, inverse cycle fractions
and remaining rank requirements are polynomial in the entering
parameters. Use the fine cutoff \(\eta=\Theta(1/x^2)\)
and reciprocal scale \(1/x\) for the fine quotient term,
not \(\alpha^2\). The bounded-frame and true conjugacy
logs, the two successive heavy frame bounds, and the real
symbol and four-place spans are priced in
Sections~\ref{short:opposite-preparation} and
\ref{short:projected-heavy-cores}. At this actual port they
replace the generic perfect-lift enumeration and the
general variable-witness ascent estimate. The number of
proper grade steps is at most the actual module dimension.
All past grade comparisons finish before new restrictions.
The recorded original block actions give the local fine
slot order, and the fine residual quotient contributes
\(O_A(k^2/x)\) in log at degree on the retained domain; small actual
Sylow and kernel operations are charged with the same
fine slot and section bounds.
The extra defining \(p\)-core filtration is successive invariant
subquotients and actual translation correction, with no repeated
increase of the module dimension. A removed translation image is
read by actual generator displacements or the retained coprime
weight test on its grade. All cost statements here bound the cost of the existing
guards, including their actual affine preimages, not an oracle for
acquiring a heavy support. If there is no heavy component, retain
the opposite preparation and omit the defining generator work.

At a prepared isotype let \(t\) count the active medium factors.
The bound \(t=O_A((1+C_0)x^2)\) follows by dividing the
available logarithmic order, with entering \GroupClass{} coefficient
\(C_0\), by the fine threshold. The size of the expanded module does not enter this bound on \(t\).
The log order of one factor, with its central
allowance, is \(O_A(k^2/x)\). Use the terminal of
Section~\ref{short:projective-mixed-compact} with the port of
Section~\ref{short:compact-slot-cover}. This passes no auxiliary module
size to a width computation. Its static product needs
\(s=\lceil x(t+2)\rceil\) (one extra bounded projective multiplicity
coordinate), so all its
\(O_A(k^2/x+(1+\log(2+t))k^2/s)\) log terms fit. Its extra field/module
coefficients and the number of static cells in units of \(k\) are
polynomial by Lemma~\ref{rate:mediumproductfast}'s prime-width
analysis. There is no \(C^{O(t)}\) factor from subspace-only paths.
The remaining fine and Sylow work retains the original guarded
orders. The projective terminal has no separate multiplicity
enumeration. One \GroupClass{}/fine operation
uses the retained inputs at its smaller cut, so the other retained fine terms are \(O_A(k^2/x)\)
in log. Expanded traversed labels are only used in comparisons in \GroupClass{}.
No strong cut on the medium second coordinate is inferred.

Join the resulting slots by the fine-second-coordinate \GroupClass{}-by-low
operation when allowed, otherwise by Lemma~\ref{rate:mediumtime}'s
prescribed positions with original domains. The latter calls medium
ordinary comparison through its own fine-second-coordinate singleton
leaf; it does not call this larger-coordinate assembly recursively.
The occupied differences/tag comparison has only its original one
extra occupied level. At these and all other terminal traversals,
a list of size at most \(2^{bk}\) and \GroupClass{} log order at most \(ck^2\)
use cutoff \(D\gg s(b+1)(c+1)\) for charge \(k^2/s\), with
\(s=O(x^2)\) of sufficient constant outside the static product.
At a genuinely auxiliary small orbit combination use the actual
restricted \GroupClass{} port \(D_c\) or its indicated fixed joint
copies, with kernel invisibility checked on the actual traversed
labels. The generic \(c'U\) bound of the ascent estimate is not
the \GroupClass{} original order parameter. Pay only the auxiliary coefficient
\(O(D+b+1)\) as in
Section~\ref{short:auxiliary-boundary}. This coefficient enters only
its polynomial auxiliary floor. Width calls, actual factor counts,
log orders of genuine \GroupClass{} covers and \GroupClass{} settings
do not use it. All charged leaves use the same scale; all residual
overhead is \(\operatorname{poly}(U)k\log(2+k)\) even after the
hidden-domain recurrence of Lemma~\ref{rate:mediumtime}. A fixed
polynomial increase of the auxiliary floor absorbs this and supplies
the indicated rank/field inequalities. Use the retained
setting lengths separately, retaining all original finite guards.
\end{proof}

\section{Boundary conditions and the field action}
\label{app:N}\label{short:boundary}

This appendix constructs the actions needed to apply
Section~\ref{sec:locality}. It is useful to follow one completed
comparison through a later use. The \emph{exterior} of a copy
consists of every map that remains shared or is used outside
that copy. A \emph{reading} is a specified projection or
evaluation of a map, including its destination. The public data
are the readings retained by the comparison in progress. The
private data are the witnesses it quantifies over. A witness can
be private in one comparison and part of the exterior in a
smaller one.

A condition on a completed comparison refers to the step
at which we first imposed that condition. We retain the group
at that step, including all preceding conditions. In particular,
to recover the translations available for a zero test we must
use the group \emph{before} requiring the displacement to vanish.
The subgroup after the test can have a smaller translation image.
Marks keep their original positions. Whenever several copies
use the same map, all copies must use its one prescribed value.
Appendix~\ref{app:X} uses the same convention to count the
ranks needed for the earlier tests.

The first calculation identifies what can be forgotten after a
comparison. A private lift may change the displacement vector but
cannot change its coset modulo the joint translation image. This
coset is therefore a condition on the exterior alone. We next
track the kernel of the resulting representation and show how to
recover the original answers after taking a common exterior across
several copies.

\subsection{Eliminating the private witnesses}
Compose maps from right to left. Before imposing zero
displacements, consider the automorphism groups of the two
objects and all allowed maps between them, with inverses and
composition. Let \(\mathcal L\to\mathcal H\), \(g\mapsto h(g)\),
be restriction of this system to its image on the boundary.
The boundary includes the common action on every endpoint,
anchor and map used outside the comparison, as well as any
other observation shared with another comparison. It determines
which lists \(F\) are eligible and how each list is transported.
At object \(b\), write \(K_b\) for the kernel. If
\(g:a\to b\) takes \(F\) to \(gF\), let \(V_{a,F}\) be the
direct sum of the coordinate spaces selected by \(F\).
The affine map on these spaces is
\[
     u\longmapsto m_{g,F}u+d_{g,F}\quad (u\in V_{a,F}).
\]
Here \(F\) selects the slots, without adding a position to their
permutation domain. We keep all the selected coordinates of the
map and the displacement together. For \(k\in K_a\) we have
\(m_{k,F}=1\), since fixing the boundary leaves only translations.
Put \(A_{a,F}=d_F(K_a)\le V_{a,F}\). This is an additive subgroup
by composition of translations. A \emph{single} element of
\(K_a\) supplies the whole vector, so this subgroup can be
strictly smaller than the product of the individual images.

Conjugation by \(g\) takes the source kernel onto the target
kernel. It acts on translations by \(m_{g,F}\), taking
\(A_{a,F}\) onto \(A_{b,gF}\). Every other lift of \(h(g)\) is
\(kg\) for some \(k\in K_b\), and
\(d_{kg,F}=d_{k,gF}+d_{g,F}\) by the affine composition law.
Thus the boundary acts on the family
\(\{V_{a,F}/A_{a,F}\}_F\) by affine maps with displacement
\[
             \Delta_F(h(g))=[d_{g,F}]\in V_{b,gF}/A_{b,gF}.
             \tag{B}\label{short:boundary-defect}
\]
Changing the lift adds a translation in the denominator, so the
displayed class depends only on the boundary map. Its composition
law is \(\Delta(h'h)=\Delta(h')+m(h')\Delta(h)\) by composition
of the induced affine maps, with the indicated permutation of
labels. In particular a boundary map has a zero lift for each \(F\),
over one common boundary, if and only if every \(\Delta_F\) is zero.
There can be a different correcting \(k\) for different \(F\). For any
one \(F\) the correction is on the \emph{entire} \(V_{b,gF}\).
The successful boundary maps form the stabilizer of the zero section.
Between two objects we require that zero be sent to zero.

For the current comparison let \(B\) be the kernel of the
shared action. In the dual of the direct sum of the slot spaces
put \(D'=d(B)^\perp\), the equations annihilating the translation
image. If \(F\) selects the sublist \(J_F\), then \(A_F\) is the
projection of that image to \(J_F\). The annihilator of the
projection, extended by zero, is exactly \(D'[J_F]\), by the
support identity of Lemma~\ref{lem:elimination}. Thus (B) for
all choices of \(F\) amounts to vanishing against
\(D_+=\sum_F D'[J_F]\). We take a sum because a vector annihilates
every summand precisely when it annihilates their span. This
applies to both marked lists and stars. If the family is empty,
the sum is zero and the entering problem supplies all witness
requirements.

\subsection{The kernels of the representation}
Fix the boundary of a completed marked subtree. At each
attachment take one private copy for each distinct system of
conditions in force immediately before the zero test. Impose
(B) on that copy. We need no further reference variable for
each \(F\). For a previously completed augmented subtree, keep
the product of the original child comparisons, including their
selected zero equations and their entire exterior, as in
Section~\ref{short:actual-field-receipt}.

To prove necessity, forget the zero equation of a successful
witness. This gives one choice of origin, and (B) is independent
of that choice. For sufficiency, correct a lift in the
destination kernel for each \(F\). All slots coupled by one
witness use one correction. If a condition relates two private
subtrees, we either include the shared map in the exterior or
treat the two as one family with a joint kernel. In particular,
a later test that reads a specific witness makes that witness
part of the exterior.

Two operations preserve the joint image under nesting.
First, a further test of exterior data takes an inverse image,
so equality of the images survives the test. We can combine
the defects of a completed marked family only when they have
the same domain and action. Earlier augmented comparisons
retain their child products. Successive tests of affine point conditions still use their respective restricted groups. Tests of
endpoints, local maps and the group at the active kernel retain their
original conditions even when their evaluation uses an
intermediate translation comparison.

Second, in a product over exterior data, fix the common map.
The fiber over it is the product of the compatible child
fibers, by independence of the remaining private choices.
If attachments move, this very map specifies the destination
of every source copy. At the identity of the exterior the
kernel is a direct product within the fixed copies. At an open
prefix, the higher maps of distinct immediate children that are
still unshared occupy separate exterior coordinates. Elimination
is available only for the completed descendants below them.
A local computation may discard its internal choices once it
has returned the equations on the entering group. Every
returned equation stays in force.

In the resulting auxiliary homogeneous group \(\widehat T\) the kernel
for a whole transported collection of private copies is
\[
       K_i=\widehat T\cap\ker(\text{all coordinates outside the collection}).
       \tag{K}\label{short:boundary-kernel}
\]
Indeed, the product rule makes the individual kernels
independent at exterior identity. Each preserves its projected
test, since changing the origin leaves (B) unchanged. A private
coordinate used by a further test would already be exterior.
Conversely, restricting an element supported on the collection
gives allowed maps fixing the boundary on every copy. Thus
(K) is normal for a collection closed under transport. An
individual attachment may move. To recognize elements of (K)
it suffices to check the original conditions before the zero test
and identity on the exterior.

The two systems consequently induce the same joint action
on the top coordinates, shared maps, maps currently read in
full, and previous reference paths. Restricting first to the
kernel of the top action and then to the kernel of the shared
action preserves \(d(B)\). Restricting to the inverse image
of the \(p\)-core at the top and then fixing all the data of
a pin preserves every original star.

\subsection{The action on a completed family of witnesses}
This step is for the remaining top-marked private types, not an old
augmented literal child. Suppose the operating group \(J\) transports
the full presentations,
the chosen \(F\)'s are fixed in its scalar complement, and the permitted
ratio group on the \(i\)-th private collection is a normal subgroup
\(C_i\le K_i\) of the acting group. In a Hall-rebased construction
the private zero-copy lift uses only the same-characteristic families;
opposite-characteristic probes remain literal recognition conditions.
Suppose every permitted parent \(g\) has \(d_{g,F}\in d_F(C_i)\)
on the whole selected family
at that edge, in the chosen origins. All proofs below use the actual
images, not separate necessary tests. The graph of the condition
\(g'=kg,\ k\in C_i,\ d_{g',F}=0\) is the pullback of the zero
stabilizer into the map system over the parent boundary modulo \(C_i\).
It projects onto all permitted parents by (B), now with \(C_i\).
For two successive maps the new ratio is
\(k_2(g_2k_1g_2^{-1})\), in the destination ratio group, and
the composite of two child maps with zero displacement also has zero displacement. Likewise
inversion uses the inverse transported ratio. Iterating gives
a group \(\widetilde J\) over \(J\). Its kernel is a \(p\)-group
if all \(C_i\) are \(p\)-groups: successively projecting off the last layer gives
subgroups of products of the individual ratio kernels. It does not assume
a simultaneous splitting. With moving \(F\)'s the product is transported
and uses the destination ratio, as above.

The same pullback acts on the virtual zero-copy presentation, where an edge
ratio is required to be in the bounded-list images of \(C_i\) and the
child is checked at zero. To verify conjugation, let a virtual parent be
\(e\), a child \(ae\) with \(a\) in those ratio images, and use genuine
\(g,kg\) on the two maps. With \(x=geg^{-1}\) the new ratio is
\[
             k( gag^{-1})\,x k^{-1}x^{-1}.
\]
Its first factors are in the required ratio images by actual normality.
For the last factor tested on \(\tau\), use the transported raw
normalizer predicate of Section~\ref{short:raw-local-normalizer}
for the genuine \(k^{-1}\) on \(x^{-1}\tau\) and
\(k^{-1}x^{-1}\tau\). These are lists in the old shadow:
\(x\) is its indicated bijection and the two genuine lifts \(g,kg\)
transport the same full ordinary shadow, closed under the
old movement orbits. Keep earlier exposure masks and identities
as tests on this shadow; do not replace it by a later effective
subset. In the ratio \(k=(kg)g^{-1}\) the transported target shadow
is the same for both maps. For a transported copy use its genuine shadow
and the corresponding transported ratio group. Thus the last
conjugate gives one whole \(C_i\)-image on the tested list.
All factors keep the common raw predicate; the previously accepted
requirements are the same older subgroup in this
transported template. We did not choose a length-\(2l\)
representative of the virtual \(x\). The child zero test is
preserved because \emph{its own} conjugating map has zero
displacement. This proves the virtual action with the same
two-list guard, not a diagonal action of \(J\) on copies whose origins
it does not fix. The root-output action factors through \(J\).
Each component of a map upstairs is genuine; in any one copy its
action on any pair has a single genuine representative in the old
action. Thus passing upstairs to obtain a termwise-fixing subgroup and
then back down preserves the actual root positions and values, and
does not insert the number of copies into the per-record rank.

\subsection{Preservation of the boundary under recursion}
The starting literal map system already supplies the joint data.
The procedure uses the following operations before making a new translation
test; these identify the boundary, rather than adding new assertions
about permuted assignments.
\begin{itemize}
\item At an ordinary prefix or a fixed pair, use the occupied ancestors
and the immediate sibling, including any live qualifiers, anchor
and reference map. For a stationary comparison use the two whole
endpoint maps; in an affine comparison the two maps have the prescribed
common linear part, hence their translation difference composes
affinely. Pins determined by this movement are included in the boundary.
A projection blind to this movement is solved on its original joint
table, not on separate endpoint marginals. The full product step above
gives the comparison when the next whole map has been shared. Completed
literal comparisons therefore return just their exact restrictions.
\item At a merge of additional shared marks invisible to the true
\(A_i\), the two genuine maps at a destination differ by
\(R_i=m_i(B_i)\), the indicated nilpotent local image. Once
earlier central congruences are attained, the next discrepancy under
composition is the new difference plus the old one conjugated by the
reference map; at shared identity that conjugation is through \(R_i\)
and is trivial on the elementary central grade. This is (B) for this
grade. An attained congruence remains a literal condition on the same
two maps; its subset computation is not left as a live private tree.
\item At an affine packet with extra anchor \(v_i\), put the \emph{one}
real \(v_i\) on the boundary for all its incidences. Before taking the
zeros, impose the endpoint equation
\(m_{ij}(u_i)=m_{ij}(v_i)\). At identity on \((h,v_i)\) the linear action
on the whole designated isotype is identity. Apply (B) inside this
packet. Until the subsequent matching of the anchor's entire list,
keep its individual maps on their genuine occurrences; do not assert
they are the joint image of the old \(B\). After the matching, a
reference and any accepted packet witness differ by an element of \(B\)
with linear identity at the indicated coefficient, so the comparison
is modulo the original translation image there. The original
shared-identity correction group is still available.

The active-kernel packet uses one already genuine reference \(u\)
with its earlier tests, and the local map \(v_i\), with the
literal incidence test \(u_i v_i^{-1}\in\operatorname{pr}_{i'}A_{\lambda'}\).
Both live references stay exterior. Merely fixing \(v_i\) does not
make the larger literal envelope act linearly trivially. Keep the true
pair projections: any envelope element at identity over \((h,v_i)\)
has at \(i\) the map of \(A_\lambda\). On each pair consisting
of this map and an incident map at \(a\), choose a vertical
element realizing the pair. At \(i\) it is linearly trivial on
the chosen isotype; faithfulness of the displayed \(A_0/A_\lambda\)
action there forces it to centralize that quotient. Its map at
\(a\) therefore fixes the summand and centralizes the actual
image \(U_a\) of \(A_0\) on it. In the full inertia image
\emph{before pinning}, let \(D_a\) be the type-preserving image
of \(B_a\); then \(D_a/U_a\) is the actual nilpotent local
quotient. The normal centralizer \(C_{D_a}(U_a)\) has kernel
\(Z(U_a)\) in this quotient, so is nilpotent. Inertia on the
isotype is irreducible: translate and sum any proper invariant
subspace across its disjoint isotypes to obtain a forbidden
proper submodule of the original irreducible coefficient.
Thus the centralizer has trivial \(p\)-core and is a
\(p'\)-group. The anchored envelope ambiguity is contained
in the product of these groups. This is the entry for the
prime-to-coefficient packet reduction just proved above;
apply (B) only to that reduction's linearly trivial zero
tests, not directly to the active-kernel envelope.
\item On the final affine fiber keep the actual reference, affine point
predicates exactly where the algorithm requires them, and true joint
corrections on the original kernel. A new literal envelope omits
affine point conditions just when the algorithm calls for that
envelope; it still retains the attained higher actions and actual
narrowings. Running a subset solver in it never solves other active
positions first. Its same-height continuations do not install new
long-list products. Upon return only the attained equations
survive, with all lifts. Internal proof stars, auxiliary bases and
released temporary pins are not literal conditions.
\end{itemize}
These are the prefix, shared-linear, packet, local and affine-return
operations; in particular the same boundary invariant applies to the
stationary case without assuming a moving output or \(D_+=D'\). Each
new test on a private zero predicate belongs to the system in force before
the comparison first imposed that zero. Copying it to a later comparison,
restricting its action or testing additional public maps does
not change that template. A later predicate cannot be a
private prerequisite of an earlier one. This is a statement about the
actual dependency edges, not a monotonicity claim on orders of groups
after taking stabilizers. Choose a new temporary proof presentation
at every set of allowed maps. Do not attempt to extend an arbitrary
prime-only restriction inside a previous proof presentation.

\paragraph{Full return.}
In a fiber product, lift each generator of the common image
to the reference and to every required child. Adjoin the
generators of each private kernel, extended by the identity on
the other copies. These permutations generate the entire product,
since any two lifts of a common motion differ by a tuple in the
kernels. For a nonempty comparison between different objects,
compose one successful map on the right with the source group
to obtain the full coset.

The same principle applies when we lift an answer from a quotient.
Restore the entire preimage, including its kernel. For a finite
cover by solution cosets \(b_iH_i\), choose one successful map
\(b_0\). The source group is generated by all \(b_0^{-1}b_i\)
and the generators of the \(H_i\), by the cover rule of
Section~\ref{short:completed-covers}. The replacement therefore
preserves every map and the entire automorphism group on the
original vertices.

\subsection{The field action on the systems reached by the algorithm}
\label{short:actual-field-receipt}

\begin{proposition}[Joint representation for the field action]
Start with either the padded or the dense comparison of
Section~\ref{short:outer-handoff}. At a translation step, suppose
the preceding comparisons have returned their full answers.
On each homogeneous side the residual subgroup for \GroupClass{} supplies the field
and its supported matrix action. There is a joint representation
on the current public data and the earlier exterior systems,
including their values before taking zeros, with the same
public image as the literal envelope. It satisfies the bounds
on packet sizes, rank and shared height used in both field
comparisons. Each earlier affine comparison is read on its own
reference through the indicated projections.
\end{proposition}

\begin{proof}
We keep the comparison domains, including those carried
by previously completed children, throughout the construction.

\paragraph{The public image and the two old-selector sorts.}
For this invocation fix its entering \GroupClass{}-coordinate \(C_{\rm in}\).
Use \(\Gamma\) for the current reference, \(\Gamma^\circ\) for
its narrowed literal envelope, and \(\nu\) for their same attained
top. The whole \(h\)-images need not agree. In the public observation
retain jointly \(\nu,h\), all actual designated positions and path
decorations, their whole endpoint and coefficient maps, the current
offset and linear readings, and all earlier references and witness
maps still read by a live test. Equality below means equality of this
joint image between the envelope and its proof representation
(and separately between the true reference and its proof
representation), not an equality between \(\Gamma\) and
\(\Gamma^\circ\) on newly unwound raw observations. In
particular it preserves the images cut by top identity, shared
identity, or the stipulated \(p\)-core preimage, and the further
simultaneous stabilizer of a real decorated pin.

There are two distinct kinds of completed selector products. A
\emph{marked} selector \(F\) is the ordered top tuple on the genuine
unpinned \GroupClass{} natural or paired alphabet when it was formed. Its index
transport comes through the \GroupClass{}-coordinate alone. A retained
\emph{augmented} selector \(x\) has the actual bare anchor and
the decorated path maps assigned to it. The latter need not be
fixed by top identity. Keep a completed old augmented projection
as its literal child product: on each child keep its solved
zero equations on the original \(J_x^+\), with the earlier literal
conditions and true sharing. This is a product of complete
witnessed maps with the one indicated boundary, not independent
images of decorated endpoints. Keep the original incidence relation
assigning each slot to its selector; do not recompute it in a later
smaller group. Its anchor is indexed by the bare address. Whole
stationary maps and the stipulated opposite-characteristic linear
map are the old carried readings, not independent bare choices.
At the fixed whole \(h\) the additional star decorations are
determined by top and shared paths and do not change \(B\).
An actually separate map remains a separate exterior reading.
Thus a Hall subgroup may move old augmented copies without needing
any new private Hall correction on such a selector.

\paragraph{The earlier conditions on the whole boundary.}
First complete the marked suffix. Only then may we replace
its private witnesses by an arbitrary origin. Group its
attachments by the system \(P_i\) of conditions preceding
the zero test, including the entire exterior and all templates
for strict predecessors. For a public map \(a\) let \(e=\partial_i(a)\) be
this complete exterior at the transported attachment.
Each earlier exact zero result \(Z_{i,F}\) is a whole coset on the
literal entering set of allowed maps, with the indicated pins and all its original
conditions, cut by all equations of the selected \(F\). In this
notation \(Z_{i,F}(e)\) refers to that full fiber, before
forgetting physical maps. For a completed suffix the exact
prefix comparison provides the product of those fibers over
\(e\). This follows from Lemma~\ref{ex:P}: every immediate sibling's
completed witnesses retain their earlier memberships, all shared
maps and equalities have actually been attained, and independence
is used only after the complete exterior has been fixed. A map
read across the branches is part of that exterior; a genuinely
tied group of slots is one joint fiber. One \(F\) spread over
several actual attachments has its whole tuple of witnesses in
this product. Existence of separate earlier \(h\)-images
or marginal zero values would not certify such a tuple.

For any accepted public map choose a single origin
\(b_i\) over \(e\), forgetting only the zero of a completed witness.
When a selector family is empty there is no new witness requirement
unless it was part of the original problem. At each tested \(F\),
divide its whole successful witness by \(b_i\) in the same system
before imposing the zero test, over the same \(e\). Their ratio belongs to the kernel on
the entire exterior, so (B) holds on the whole family. Conversely
(B) and membership of \(b_i\) in the fiber before the zero test give
a valid whole witness for each \(F\), with a possibly different
ratio for different \(F\)'s. No equality of unused private
coordinates is imposed. Composition transports the attachments;
a child map of a product is composed with the next map at
its actual destination. For the sealed type the groupoid law
also follows from the transported affine quotient law of (B).
For an old augmented product it holds directly, since the
composite of the child maps has zero displacement on the corresponding transported families. Hence forgetting these origins or private
maps gives \emph{every} accepted public map and no other.

\paragraph{Closure of the two traces.}
The root of the literal trace has the actual padded set of allowed maps or
dense fixed-site literal kernel, with the synchronized path
interpretation and empty earlier history. A literal or previously
computed table restriction is an inverse-image test on its
indicated original roles. At a prefix product keep the separate
immediate complete references until the next actual whole maps
have been equated. This includes their own earlier maps and any
anchor needed by the comparison. On completing a primitive
marked suffix use the certified representation above; for an
augmented suffix leave its already solved literal product in
place. When a completed literal call returns, the original
equations and their actual lifts survive, not the temporary
projection tree. An affine packet uses its actual reference
and anchor, and only its genuinely translational zero
subroutine has form (B); an active or chief control is a
literal condition on its original roles. Sharing a new map
changes the recorded exterior; it does not retroactively add
a newer private predicate to a child. A same-height subset
solve uses its literal entering set of allowed maps, with the newly selected
marker or star as an actual pin, not an accepted projection of
that unsolved parent. Only when every required observation is
common through the whole stipulated motion is that node
available as a completed projected type for later calls.
Thus all earlier certificates used here are conclusive child
results \emph{before} the present producer's own new slot family.
Their dependence is the original height/task/potential induction,
not an invocation of the current row assertion on itself.

The literal product is formed before applying the designated
reference's ordered affine point conditions. Removing these
predicates leaves all child restrictions and their
sharing equations in the literal system; it does not retain
a second set of those predicates on the copies. Re-narrow by
the designated true projections and adjoin actual attained
top lifts. In particular every private marked suffix included
in this representation is already a child condition of the
literal product. Its earlier full boundary is attained for
every map of \(\Gamma^\circ\) because the matching child
and its equations are present. This is not inferred from
the same top, or from narrowings on single and paired
coordinates of \(\Gamma\). A whole-boundary predicate may
not follow from its individual and paired images.
For example the earlier affine socle-grade tests are clauses
only on the one true reference in their successive domains.
They are omitted there when the original narrowing calls
for their omission, and are not reintroduced as private
suffix tests. Restricting the joint public image by the
original ordered clauses recovers the true reference on
its own observation system.

In particular, the prefix product in Lemma~\ref{ex:P}
retains the relations satisfied by each child. The affine
conditions of Section~\ref{short:literal-shared-return} are recorded
on one reference, as in Section~\ref{ex:state}. The two uses of
this construction in Section~\ref{short:extension-assembly} therefore
admit the same representation. Existing occurrence records and
lifts suffice to describe its witnesses.

\paragraph{The scalar and the earlier projections.}
Choose the genuine heavy defining-\(p\) residual in the
\emph{actual attained} \GroupClass{}-projection, using
Proposition~\ref{cm:CRP}. Its indicated natural matrix product,
the \GroupClass{} \(p\)-core and the supported field group
are those of Section~\ref{short:field-coverage}. At this step
one must use the \GroupClass{}-projection of the whole attained
group. Separate maps to chart factors can each be onto while
their simultaneous valid group has only a smaller field.
Purity follows by the common quotient with the actual other
top coordinate and the heavy-section/valuation exclusion
there. In the proof presentation just constructed the full
preimage of the same scalar covers it, because the public
image, including the top, is unchanged. This supplies the
field cover before any analytic \(q\)-star; stationarity of a
bare orbit is not what supplies it.

All attachments of this one literal invocation retain the
original \GroupClass{}-coordinate \(c\in C_{\rm in}\), including
when an older full top \(g_i\) is carried only by a higher
shared reading. At the initial reference this is the actual
top map. On each product edge the common attained top is
already shared before the full longer motions are agreed;
it contains this same \GroupClass{}-coordinate. A copied path,
taken actual projection retaining the \GroupClass{}-coordinate,
or restricted literal system does not change it. Thus
\(\operatorname{pr}_{C_{\rm in}}(g_i)=c\) on every needed
older reference, though its extra old pins and path maps
may move when \(c=1\). We read the tuple of a marked selector
through this common action on the alphabet on which it was defined.
At \(c=1\) its value in the matching chart
is fixed; its physical attachment is not necessarily
fixed. A temporary chart change in a completed procedure or
outside promotion is not a new \GroupClass{}-coordinate of a
surviving private type: the completed call returned its
original literal answer. At an earlier requested affine point
test, project the later \GroupClass{} field/prime pair
along its old reference and take the appropriate
full earlier preimage. Keep its own ordered domain and
\(p\)-core; do not substitute an image in incompatible
quotients or refreeze an earlier arbitrary prime mask.

\paragraph{The kernel and its rank bound.}
At \GroupClass{} identity the auxiliary representation first
projects to the public \GroupClass{}-identity image, low by
Lemma~\ref{rate:qkernel}. At identity of the full public
data, all older \GroupClass{} coordinates and attachment indexes
are fixed by the attached exterior. The remaining kernel
embeds, by restriction to the still actual literal copies
or to the root groups before the zero test, in the product of their earlier
\GroupClass{}-identity groups. Descend by the strict earlier
template order. This is the original vertical-small
argument for the exact product: no arbitrary permutation
of copies or maps has been adjoined. Inherited section and
extension closure give the requisite kernel exclusion.

At a fixed real reading use bare small-index support first,
then successive whole-map kernels in the parent
order and the field/prime section and valuation margins
of Section~\ref{short:field-observation-tower}. No argument
sizes the orbit of an arbitrary tuple of whole alphabet maps.

\paragraph{The orbit of a packet with a fixed address.}
\label{short:literal-packet-entropy}
Write \(G_{\rm raw}\) for the auxiliary homogeneous group just
constructed, before passing to a Hall quotient, taking a Sylow group,
or fixing the new analytic heading. The assertion is separate for the
true acting group and for its literal envelope. Let \(k\) be the original scale
of this literal invocation and \(H\) the bound on its distinct shared
heights. For one \emph{untagged bare} packet \(z\) in
Section~\ref{ph:source} we claim
\begin{equation}\label{short:whole-cover-packet-entropy}
               \log_2 |G_{\rm raw} z|\le C_A(1+H)k .
\end{equation}
Here the bare packet still has all its actual addressed operands,
incidence and qualifier modes. Its designated whole maps are genuine
readings on their tagged alphabets, not new positions indexed by the
possible values of those maps. Sealed top-marker lists are genuine
selectors on their transported families, not additional bare packet
operands. We prove the assertion for the whole acting group, not only
for its \GroupClass{}-identity or scalar kernel.

\emph{Address comparison.}
For each fixed packet use a list of actual address descriptors in the
order in which their exterior attachments are met. A descriptor is the
last indicated bare position on one retained path (including its
duplicated root and its retained tags), or one separately required
retained endpoint, sibling, or covector. The endpoint of a path
determines its ancestors and their bare qualifiers. If a direction
reading genuinely needs a child and none on its indicated path is
already specified, include that retained child. This is not an encoding
of an arbitrary whole map by one point: at a stationary step the whole
map still has its old alphabet; at an affine step the prescribed
linear part and one occupied child give the translation. A marked
opposite-characteristic step asks for the linear map at that
parent in addition to the same occupied path, not for another
independent evaluation child. These are the local readings of
Sections~\ref{ex:state} and~\ref{short:whole-birth-field-pairs}. If retained affine
ancestors on one path are exposed separately, charge the logarithms of
their direction sizes once along that path, whose sum is
\(O_A(k)\) on the original transitive family by Section~\ref{ex:paths}.
At a fixed transported preceding address each descriptor therefore
has at most \(2^{C_A k}\) possible destinations, in its retained
alphabet, not in the total auxiliary copy product. Distinct necessary
roles are counted separately, including the two real roles of a pair.

At the entry there are at most a constant number of these descriptors
per ordinary packet. In the padded case use the bounded
supplement bases of Section~\ref{short:physical-entry-bases}, the
fixed-coordinate oriented and palette decoders and the two indicated
charts of the terminal controller; successive predicates are not a
concatenation of their operands. In the dense case the original tuple
vertex is a position of already paid degree at
\(\widehat k=O((t+1)\log(q+2))\), with its coordinate
incidences. Count that vertex and the bounded additional operands of
its incidence test, not an uncharged large tuple of arbitrary old
letters. The predicate's transport uses the genuine tuple action;
the entering overgroup is not required to preserve a particular
decoder equation before that equation is tested. These are exactly
the two literal entrances of Section~\ref{sec:short-driver}, not a
consequence of polynomial symbolic arity alone.

\emph{Continuation of a descriptor list.}
The following are the address rules along any allowed execution.
They describe a fixed packet and its possible destination, not a
traversal of every saved computation.
\begin{enumerate}
\item A literal or table restriction, a new fixed role, an attained
  grade, and a re-narrowing keep the original addressed condition.
  A copied clause keeps the same old ordered operands and their own
  readings, adding the copy's \emph{common} exterior prefix. A new
  sharing, narrowing, or anchored test is a separate clause on one
  or two original observation systems, not a substitution of all of
  their preceding conditions as operands. This is the literal copy
construction of Lemma~\ref{ex:P}. A live independent map is kept on its designated
  alphabet and any extra addressed role is counted here. The old
  ordered affine point conditions remain on the one true reference;
  they neither create a raw copy nor provide fictitious fixed pins
in the enlarged envelope.
\item At an open proper prefix, preserve the original reference
  and the immediate sibling used by this operand. Its own
  complete earlier movement remains a separate reference until
  the next shared map is attained. In Lemma~\ref{ex:P} the image
  of a child copy is determined by its indicated reference; after
  its exterior address is fixed the induced automorphism is in the
child at that address. A prefix of an ordered marker list here is
  already prescribed at its actual open comparison; only its next
  exposed retained sibling can be a new bare label. One does not obtain
  a tuple of mutually independent old prefix addresses by following
a single child. See the prefix construction in Section~\ref{short:prefix-glue}.
\item A completed marked subset table is on the same entering
  literal set of allowed maps with its top index and selected zeros. With the
  whole exterior fixed the reference uses the same pointed
  set of allowed maps, before imposing those zeros; there is no extra private
  pin indexed by \(F\). Thus the representation before the zero test
  above has one origin on the retained attachment and actual type,
  with \(F\) used to select its whole slot family. If some extra
  designation really must be shared, it remains on that
exterior. Equation~\eqref{short:boundary-defect} eliminates
a completed suffix once all these maps have been specified. For
an open prefix we retain the separate witnesses. The
  index, whole family and all dependencies still appear in the
  affine tests over their stated exterior.
\item At a completed augmented attachment keep its actual zero
  comparison, not membership in the marked group before the zero test. It uses the one
  released retained bare anchor on that attachment. The vertex on
  the defining-characteristic branch is already the child of this
  anchor path; the added linear reading on an opposite branch
  does not name another freely chosen point. Actual whole maps
  remain in the sharing. While any earlier proper pin is still
  imposed inside an individual comparison, first fix the entire
  transported exterior attachment. The induced automorphism of that
child then respects its prescribed bare addresses, so
  every such pin contributes \emph{one} conditional possibility,
  even if a global map can transport that child to a different
  attachment. If that individual comparison has returned, its
  temporary internal star products and pins are no longer in its
  address; keep the exact literal equations and the one indicated
anchor if used at the merge. This explains why the permitted
  \(O_A(\alpha^{-2})\) same-height proper pins do not give
  \(O_A(\alpha^{-2})\) new \emph{moving} descriptors at that
  height, even before Hall reduction. Fixing a marginal of a
  genuinely live exterior would not justify this step.
\end{enumerate}

To count applications along the descriptor list, distinguish copied
old clauses from clauses born at a comparison. For an old clause its
fixed number of operand continuations are followed through the one
shared prefix, not replaced by the parsings of new clauses on that
prefix. A clause born at a comparison starts with its indicated one or
two roles and the bounded original operands of that local test.
Each role then follows one actual ancestor chain of copy attachments.
On this chain, the shared-linear, local-map/chief or frame/link, and
incident/anchor/translation alternatives have only a bounded nesting
at one height. The chief task does not call the unrestricted
shared-linear task again, and its successive grade restrictions
return to the same test. Within a translation task the individual
marked and augmented restrictions do not install another moving
prefix, by the last two rules. The product is installed only at its
merge. The new prefix comparisons and the remaining blind
projection use shorter shared heights (Lemma~\ref{ex:P}). Until such a product is used, its
individual completed internal comparisons do not add their address
trees to that of the caller. Thus a descriptor list has at most
\(C_A(1+H)\) potentially moving retained entries. The same bound holds
for an ordered packet made from a bounded number of such operands.
This counts a path per installed actual attachment, not a path per
earlier prefix node, transmitted map, or old marker letter.

Fix one such list at a source occurrence. In \(G_{\rm raw}\) take
successive stabilizers of the described entries with their already
fixed exterior addresses. At each step the index is at most the
number of true possible destinations at that step. A proper pin has
index one by the fourth rule; an index obtained by copying is read
at its parent and introduces no free permutation of copies.
At the end the remaining group fixes the bare packet. Multiplying
these indices proves \eqref{short:whole-cover-packet-entropy}.
Independence of the choices was neither needed nor used. Precisely
the same proof applies in a full earlier preserving preimage and
on either true homogeneous side, whether or not a map between the objects
exists. For the genuine Hall-orbit presentation the projection of
an actual packet orbit is an orbit of its image, so it cannot be
larger. It is the simultaneous image of the old packet, not a
product of its marginal orbit sets.

The path schedule is unchanged. Earlier agreed prefix maps
are still read at their parents, and later retained directions at a
given physical height are treated in parallel; separate descriptor
paths in one packet do not become serial affine grades. Only a newly completed product used
in a shorter sharing comparison can be an additional archived
template. No half of a still-open sibling is declared sealed and no
quantity in this argument depends on the length of an already
installed marker list. Choosing a packet or proving its orbit
bound does not require enumeration. The original population of
the actual solver and its separate max-plus charge remain those
of Section~\ref{short:ledger}.

The actual heavy order and degree margin gives
\(z=\log_2(2q)=O_A(x)\) and \(h\gg_A k/\sqrt{xz}\) in
the original supported field block. Its bare index bound
costs \(O_A((1+H)k/(h\log q))=O_A(x/\sqrt z)\) ordinary
axes. At this original rank the elementary kernel-orbit
grades have total prime dimension at most the retained
log orbit divided by \(\log p\), below the quadratic
small-representation threshold. The thin splitting in
Section~\ref{short:old-kernel} gives the same bound on
moving \(q\)-copies: each moving summand uses the field
dimension of a supported natural or dual. This is a
one-record grade bound on actual raw actions, not an
inference of thinness from equality of public projection.
At smaller supports restrict those same grades, not the
old orbit estimate divided by a new small rank. For each additional retained heading, count its
cost when it is first introduced and when it is prescribed
in full. The resulting numerical
parameters are the original inputs to the existing rank,
copy counts and the recurrence on earlier comparisons. In particular retaining
literal augmented arms does not add a new private
coefficient, a Hall rebasing stage for those arms, or a
charged algorithm that enumerates the auxiliary raw arrays.

\paragraph{The whole original dense row domain, including unused outputs.}
\label{short:dense-whole-row-domain}
Write \(q_{\rm sec}\) for the selected ordinary alphabet size and \(q\)
for the \emph{field} of the actual producing cover. The dense reader
of Subsection~\ref{short:outer-handoff} uses its old named physical
letters, private site and shared \(U\)-roles, and one raw slot per real
pair/triple completion, with only its bounded null padding.
The addressed tuple roles have size \(q_{\rm sec}^{O(t+1)}\), at the
unchanged scale \(k=\widehat k=c_0(t+1)k_q\). Use the actual
tuple vertex and its indicated individual ordered links of
Section~\ref{short:dense-addressed-incidence}. In particular its
formal tuple-incidence position is not an unrestricted product of
unknown images of old whole maps. This applies before imposing the
remaining selected color, null tests or occurrence equality. For
example the input address of a slot is already fixed by its ordered
input links; its eventual physical output is \emph{not} assumed to
be fixed by those links. A separately compared known output vertex
is a separate already addressed operand, even if equality with it
has not yet been tested.

This description is on the full original raw role alphabet, not on
one active later coefficient mask. A proof record may use one or two
retained readouts, their endpoints, ancestor links and actual
whole local maps. A map value is still carried on its specified
alphabet; it is not a new independently moving record name. Follow
the genuine address chains in \eqref{short:whole-cover-packet-entropy},
including the roles of all operands and not just currently nonzero
output entries. Their incidence projections commute with the actual
presentations on both sides. Thus the same packet entropy holds for
every record that can occur in \(Y_X\), before deciding whether it
contributes an active value in Section~\ref{short:rows}. Taking an invariant
sublist, or a support restriction rather than a new action, cannot
increase that entropy.

\paragraph{Why the remaining fiber adds no moving constituent.}
For this check forget just the raw enumeration slots of one actual
addressed record \(y\), keeping their \emph{ordered} input addresses
and every other actual operand. Call the result \(b\). This forgetful
map is equivariant on the old raw domain: the old set of allowed maps contains the
input incidences, not equality of the unfinished output. Enforce
neither equality of two output slots nor identity of their tentative
output vertex in this forgetful map. At one genuine raw-role scope,
with the other actual and ancestral descriptors kept, the conditional
fiber has size at most \((J+1)^{O(t+1)}\): there are only its actual
pair/triple lists, also in a selected-color attachment. If raw choices
at several genuinely different old scopes of one packet are forgotten
jointly, keep all their ordered input addresses and other
operands. There are at most \(O_A(1+H)\) such descriptors by the
packet bound. Multiply the conditional bounds
\((J_s+1)^{O(t+1)}\) over those actual roles only, with each \(J_s\)
from its old raw list, not from the later field arity. This is at most
\((J+1)^{O_A((1+H)(t+1))}\) using their largest original list bound.
The exact-weight and anchored estimates give
\(\log_2(J+2)\le 2^{O_A(x^4)}\); at the common (D4) floor
\(H=O_A(\sqrt{x})\), so the whole conditional fiber still has
logarithmic size \(o_A(k/\sqrt{x})\).
After the actual Hall quotient an orbit above a parent orbit has a
representative above one real parent \(b\). Two such representatives
are identified by the actual Hall stabilizer of \(b\).
This bounds the joint projected fiber by one old conditional fiber,
not by separate Hall projections of the input slots.

At the actual broad mark for \(b\), take its full original stabilizer
preimage over the complementary supported scalar \(S\), at the
original field rank, before any shorter analytic restriction. It
covers \(S\) by the retained packet bound and the small-index frame
argument of Section~\ref{ph:source}. Its scalar kernel is the
point stabilizer \(P_b\) in the full original \(p\)-kernel (with the
appropriate true projected kernel on the measured cover). A minimal
lift of the supported scalar in that stabilizer has no nontrivial
quotient lacking its high simple section, by the covering-stabilizer
rule of Section~\ref{short:field-observation-tower}. But the faithful
degree of any simple section on the displayed fiber is bounded by
that fiber's size, by the ordinary section rule. This is strictly
below the supported scalar's minimum proper index: at the original
large rank its logarithm is \(\Omega_A(h\log q)\), with
\(h\log q\gg_A k/\sqrt{x}\). Hence the minimal lift fixes the
\emph{whole actual fiber}, not merely its displayed output type.
Every remaining action on this fiber in the full marked parent
preimage is already an action of \(P_b\): factor an element as the
minimal covering lift of its scalar followed by an actual element
of \(P_b\). In particular its full fiber image is a \(p\)-group.
Any perfect inherited subgroup fixing that original parent in the
same scalar chart has trivial image there, without re-testing a retained minimum index at a later small support. The mark for \(b\)
therefore already supplies the same complementary scalar for the
original \(y\); no second independent marker is charged for the
enumerated slot variable.

We can also compare the moving constituents directly. For the original lower
exponent-\(p\) series \(P_i\) there are surjective maps of its
elementary orbit grades
\[
   P_iP_y/(P_{i+1}P_y)\longrightarrow P_iP_b/(P_{i+1}P_b),
\]
equivariant for the stabilizer of \(y\), since their
numerators are generated by the same \(P_i\) and \(P_y\le P_b\).
The sum of prime-field dimensions of the grade kernels is
\(\log_p[P_b:P_y]\), bounded by the logarithmic size of the actual
conditional fiber. Thus each grade kernel at the original broad
support is too small for a nontrivial elementary natural or dual
type. More directly, a grade kernel element has a representative
in \(P_i\cap P_b\): remove a \(P_{i+1}\)-element from its representative
in \(P_i\cap(P_{i+1}P_b)\). The minimal covering lift fixes the whole
fiber, hence conjugation on such a representative changes its action
at \(y\) by a member of \(P_y\), which is already killed in the grade.
The supported scalar acts trivially on these relative grades. This
compares actual orbit quotients; it does not suggest that the
independent slot \(p\)-group itself was trivial or could be deleted.
The honest inherited grading of
Section~\ref{short:relative-grade-actual-mark} transfers the
bound under the proper supported restrictions, not by dividing
an old orbit entropy by a smaller scalar rank.

This same input is available in the flat virtual verification.
Keep the whole old shadow and the pair hypothesis of
Lemma~\ref{short:exact-flat-virtual-grades}. Two retained slot records
at the same old parent already specify that input address;
thus one old pair representative of a virtual map fixing
that parent fixes it on the original domain. Its two destination
slots can be matched by an element of \(P_b\), by the preceding
whole-fiber factorization at the same scalar. The restricted
old \(P_b\)-orbit partitions therefore persist. More generally
the honest old pair representatives and their inverses preserve
equality of the input addresses of slots, so the forgetful
parent action is itself well-defined on the virtual shadow.
More explicitly,
apply the lower exponent-\(p\) series of the old fiber image.
In the old block of a base slot \(a\), one old pair representative
for \((a,z)\) is in that \(p\)-image and agrees on \(a,z\); after
one translation by the subgroup defining the current block, its
remaining point stabilizer acts trivially on the elementary next block
labels. The virtual action on those labels is the translation
given by the image of \(a\), simultaneously for all such \(z\).
Hence a virtual point stabilizer has \(p\)-power index, by that old
chain. Iterating on a base shows that its full virtual fiber
image is a \(p\)-group. This is the same pair/filtration argument
as the printed virtual-grade lemma, now applied to the genuine
raw operand fiber. It uses neither a virtual representative of
the whole raw map nor any deleted row positions.

\paragraph{Inactive domains and fixed copy indices.}
The common normalizer relation of Section~\ref{short:raw-local-normalizer}
is a test on \(T_0\cup dT_0\) of the same original shadow, not a new
bare position whose possible list values must be charged to the
single-record orbit. Section~\ref{short:cone-list-domain} charges
at most \(2l=O_A(1)\) original records jointly, already
including their forced input-parent names. The group \(D\) and the selected list
are transported test data. They are not reinterpreted as fixed
indices of the constrained row operation (1). In the
first-list use those indices are the signed name subspaces and their
flags in one pointed \(E_X\). For a cocycle \(z\) on that
group and \(h,g\in E_X\),
\[
   h z(h^{-1}gh)=z(g)+(g-1)z(h).
\]
Expand the cocycle on the product of the three elements.
After multiplying by \(h\), the term from its inverse gives
the negative of the value at \(h\). The last factor contributes
that value transported by \(g\).
The difference is a coboundary, so the inner action fixes the name
class and its first-list flags. The acting \(A_x\le E_X\) therefore
fixes these indices, even if its transports move actual positions
or particular choices of origins. Ordinary restriction and order
reflection on the whole predecessor interval give exactly those
indices on the inherited literal/germ positions; a moving flag is
not silently supplied as a fixed copy.

In particular the original denominator is
\(\operatorname{pr}_{\widehat J_{E(T)}}D_X\) from the \emph{whole}
row group on \(Y_X\), including the records which are inactive
or only germ domains. At a fixed named list, the zero condition
on the inactive coordinates is a per-position equation on the
same lifted row, not deletion of those old records or replacing
it by a family of separate lifts. The fixed-index row rule (1)
can then be invoked on these local equations; it never
asserts that a raw slot transport is itself a fixed copy. Two
different raw slot occurrences that are equated in the original
query were genuine operands of its original literal readout.
Their unfinished equality was not imposed in recognizing the
entering homogeneous group, nor added as a new cross-position
linear equation after applying (1).

Only already installed true earlier clauses survive ordinary
re-narrowing. At the very first raw translating comparison on
a fresh dense start, there is no earlier ordered affine point clause
or completed private type; in a first \emph{producing} comparison
after nonproducing calls there can still be earlier actual
ordered clauses on its designated reference. They remain on
their actual domains by the original rule. Neither case gives
an older sealed marked private family solely because a raw
slot can move. This establishes the position and index bounds
used in Sections~\ref{short:q-first-line-width} and~\ref{short:physical-q-heredity}.

\paragraph{Actual reader supply.}
A translation slot is supplied with its old endpoint and
affine reading path (and the direction-covector
label when used). A prefix equality reads the two actual
maps at its specified parent and sibling. The successive
shared-linear discrepancy reads the two complete maps
with their preceding congruences. A packet reads
its true reference, its one actual anchor, and the
indicated incidental role and coefficient; it is not a
choice of independently specified linear maps. The old
augmented zero on a selected slot uses just that very
reader with its decorated anchor path. Copied
base predicates keep their original operands under the
actual address, and the base roots give actual bounded
tuple tests or retained tuple vertices. These are
the raw addressed tests of the stated procedures. An
arbitrary linear functional on unbounded independent
old positions is not introduced as a new slot. In
particular a global earlier angle clause is still handled
in its exact ordered domain, not reclassified as an
atomic raw output.

When a reader is not intrinsically single, start with one
bounded list of operands, including its needed ancestors.
At an older whole-output replay project both signs of that
list's actual \emph{parent effective marks at complete prescription}
off the restored omitted heading, and retain its ordered spanning
columns, not just its intrinsic bare ordinary mark. Every duplicate
also keeps the old ordinary slot data, whether or not that duplicate's
value is prescribed. Use the full transported compatible
\((\text{slot},\text{columns})\) options in the paired action of
Section~\ref{short:archive-replay-fixed-readers}. The ratio subgroup
fixes the old output slot and scalar columns, not arbitrary
reader names. Actual readings agree on their bounded simultaneous union.
A compatible copy on a smaller locality frame has some such reader
in the complete parent core once the genuine omitted heading and
termwise fixing frame are restored. A frame with no such
reading imposes no value there. Restrict the output support of the
family of copies, retaining all original tests and equalities between
slots as in Sections~\ref{short:prefix-glue} and~\ref{short:archive-replay-fixed-readers}.

These facts supply the field and locality inputs before
their current use, with the original measured and private
ports kept distinct. They also apply to each
homogeneous side independently of whether a map between the two objects lifts.
\end{proof}

\subsection{Recovering the original operands of an earlier marked comparison}
\label{sec:earlier-coefficients}

\begin{lemma}[Actions on the original coefficient spaces]
Consider the use of the row or locality assertion for a shorter
template on \(d_{i,F}(C_i)\). Here \(P_i\) is the type of a
completed marked comparison in the original computation and
\(F\) is the whole selected list. Keep the exterior and the
set of allowed maps at the attachment before imposing the zero
equations. Each operand is an original evaluation with its
specified slots and reference maps. Restrict within the same
field coordinates, or take the inverse image preserving the
data in the later field. In a different field, apply the initial
bounds for a fixed parent and for entropy on the full new
supported block before passing to a smaller complement.

At a fixed slot with all prescribed observations, the action
on the scalar evaluation coefficient is either trivial or a
section of the original endpoint action with parent fixed.
Consequently the stable term of the derived series on this
support has the stationary coefficient property. The assertion
concerns the original operands. It implies no such assertion for
the joint image, its annihilator or a quotient in the ordered tests
of affine point conditions.

\end{lemma}
\begin{proof}
The marked comparison first solves the translation equation
on a sublist of the original support. If \(d_i\) denotes the
displacement before the zero test and the selector gives the sublist
\(J_F\), the defect in \eqref{short:boundary-defect} is computed
by \(\operatorname{pr}_{J_F}d_i\) and by the image of the
kernel at the entire exterior. In the unwound copy take
\(K_i\) at identity of that exterior as in
\eqref{short:boundary-kernel}, and \(C_i=C\cap K_i\) after the
genuine Hall construction. Before rebasing the readout is
\(\operatorname{pr}_{J_F}d_i|_{C_i}\) on one attachment,
or its simultaneous list on the entire collection.
Rebasing at the fixed affine origin leaves this translation
homomorphism on \(C_i\) unchanged. The invariant coefficient on an
orbit of attachments is its invariant subspace at a
representative, by evaluation and transport, not a collection of
independent images. See Lemma~\ref{ph:quot} and
\eqref{short:coprime-image}. This identifies the \emph{entire}
image used at the two shorter calls. A direction obtained by first
projecting away the old literal equation would not justify it.

Here is the role check for every way the original displacement and
its operands can be installed.
\begin{enumerate}
\item At padded or dense literal entry the basic predicates and
readers are the genuine physical alphabets, actual addressed paths
and whole maps of Section~\ref{short:actual-field-receipt}. A
literal test has no new coefficient module. Cutting to an exact
table, copying an already addressed predicate, or relabelling
through a genuine chart changes the relevant section of those
actions, not the original maps it reads.
\item In a prefix-product equality of two affine child maps the
common linear part has already been imposed. Test the displacement
difference at each actual covector \(\chi\), as in
Sections~\ref{ex:state} and~\ref{short:prefix-glue}. Under an automorphism
at the decorated occurrence including \(\chi\), evaluation has
the trivial scalar coefficient: contragredient transport of
\(\chi\) and transport of the direction cancel under the pairing.
One retains all actual covectors, including equality of compatible
readings. Equality of two whole stationary maps is instead
a literal local-map test, not this linear module at a bare parent.
\item In a stationary elementary local-map step the transported
coefficient is a section of a local normal group, or its
indicated invariant restriction, quotient or isotype. Its linear
action at a fixed role factors through the whole indicated local
map by Section~\ref{short:coefficient-remainder}. Indeed identity of the
local maps centralizes the projected normal group and
acts trivially on its section. For a shared-linear task the common
linear reading is on the one specified \((g,i\to i',x_i)\)
over all its siblings. Another endpoint used for the offset stays
a real operand; it does not supply an independent coefficient
permutation. The elementary packet uses a real extra local
anchor and this same linear reading on the displayed actual
isotype (Section~\ref{short:affine-packets}). After the stipulated
anchor and linear equality, its genuinely translational child
uses the exact raw positions of that isotype. The nilpotent
\(p'\)-ambiguity argument is what permits that child; it is not
a license to treat the unanchored active envelope as
translational. The coefficient-letter compatible cover of
Section~\ref{short:coefficient-remainder} leaves the physical
coordinate unchanged, so additional witness kernels do not act
on the coefficient. Nonabelian arrival, frame and link tests are
literal on their own maps, except for any separate lower
translation call, which has the above grammar.
\item The marked or augmented subset continuation merely
restricts the support of one such equation and adds its actual
pin and destination. When another map is to be shared, the prefix
comparison first keeps both whole maps in the exterior.
Only after attaining their equality is this exact completed
product projected. Old augmented selectors remain literal copied
equations; no augmented index is reinterpreted as an independent
old marked output. The private \(C_i,F\) edges are only sealed
marked selectors. An old ordered point clause remains on its
own actual reference. In particular the quotients and fixed
evaluations used in a final affine point comparison are not installed
as new raw elementary operands in a completed copy with its zero test omitted.
\end{enumerate}
These are the coefficient-producing entries of the three tasks
in Section~\ref{ex:state} and their return constructions. They
close under the actual state induction: the entering history is
empty; copied products, their old retained readers and
the two types of exact zero children are as in
Lemma~\ref{ex:P} and Section~\ref{short:actual-field-receipt};
an uncompleted readout stays at its own reference.
Terminal medium/\GroupClass{} and fixed-arity comparisons return their
literal condition or coset, not a new private row source.
The internal abelian t-output in the cone proof may be thin;
its movement or automorphism grade remains an output of the present
proof (Section~\ref{short:physical-q-heredity}), never a raw
argument when the earlier comparison was formed. An initial output used as
a raw record again has its \emph{initial} coefficient action in
one of the preceding two cases.

For a field change do this check on the original records,
with all their indicated roles, in the joint preserving preimage
of Section~\ref{short:later-field-remeasure}. The \GroupClass{}-coordinate persists on the retained reference, so the
current genuine supported field and its pure inverse image may
be used before individual old slots are fixed. Take formal
observations of the whole equivariantly transported copies at
that entrance; a chosen \(F\) need not be fixed by the entire
fresh field. The eventual stabilizer of \(F\) is obtained by its
actual per-label heading and one prescribed exterior, not
by changing the original equation before imposing the zero. The kernel condition of
\(K_i\) is identity on the entire old exterior; this does not
assert pointwise fixation of every exterior object by the
operating group. It normalizes the whole indicated transported
type, and never reads a new coordinate there. Take the indicated
actual ancestor and map stabilizers in path order as in
Lemma~\ref{rate:qphysical}. The bare address and any necessary
genuine reader operands carry the original packet bound
\eqref{short:whole-cover-packet-entropy}. At a fixed parent,
each stationary map image is a section of its original
\(\alpha\)-cut endpoint automorphisms
(Lemma~\ref{rate:qkernel}); restriction, a projection
and the successive whole-map kernels preserve exclusion of the
tested large simple field section. For multiple genuine
readings, take the indicated kernels on one preserving
preimage, not independent scalar covers on marginal slots.
Opposite-characteristic readings use the original matrix
image and valuation guard; Hall quotient readings are true
sections from their simultaneous representatives as in
Lemma~\ref{ph:quot}. Apply (L1) and the finer prime margin at
that high entrance, before relative restrictions, exactly as
in Lemma~\ref{rate:qphysical}. This gives stationary actions on
the physical automorphisms and hence on the indicated local
coefficient sections; for a scalar evaluation it is immediate.
Subsequent relative supports use this same freshly measured
chart and its inherited stabilizers. An older coefficient
known only off its \emph{previous} mark may be quoted as such
only through an actual preserving projection of that mark:
it is not needed to establish the raw stationarity just proved.

For a compatible reader the marked data are the genuine slot
and its projected ordinary columns, not the name of a free
choice. Keep the transported duplicate for every actual
compatible option and the original agreement on the bounded
union of two readings. A transported option for the same
retained columns gives the same reading; if none is present on
a smaller frame, use the original missing-reader convention.
Thus the exterior equalities, reader fixation, and value
transport are the ones used by the existing complete shorter
prescription. This check changes neither the retained packet
bound nor the cost of restoring the full \(F\)-heading. It uses
the earlier true template, before its own new zero, and
supplies only the input hypotheses to its two earlier row and
locality requests. Nothing here infers whole output membership
from the collection of single-slot images.
\end{proof}

\subsection{Keeping the boundary fixed at a Hall subgroup}
\label{short:coprime}
Use the actual Hall reduction (L2) of
Section~\ref{short:field-observation-tower}; write
\(\Gamma_q=C^+L/A\) at the augmented port, and
\(CL_i/A_i\) at the indicated marked semicut. In either
case \(C_i=C\cap K_i\) is the normal group of (K).
The scalar is retained; no prime-only star is upgraded
by extension of coefficients.

\paragraph{Coprime correction for an old marked selector.}
The private types in this calculation are only completed
old \emph{top-marked} suffixes of
Section~\ref{short:actual-field-receipt}. Old augmented
branches have been kept as actual literal child products.
Their decorated anchors can be moved by \(A\le T\). Their
earlier zero restrictions are literal bounded readouts
of those child maps, and they need no projection-to-ratio
correction for their selectors. Use their joint
images on quotient records.

Fix one old marked \(F\). Its value in the original \GroupClass{}
chart is fixed by \(A\) (the indicated \(A_i\) in the
semicut); attachments \((a,F)\) can be permuted. Take
the whole transported collection, with its complete
exterior already fixed for its kernel. A read-outside
map is part of that exterior. For actual independent
attachments its kernel \(K_i\) is the product of their
fixed-copy kernels \(K_a\), as certified by the
completed full boundary product. A genuinely coupled
set of roles is instead a single actual block with its
whole joint direction, unless the common data have
already been promoted to the exterior. In particular
one does not impose a new identity on an individual
member of a moved private orbit after taking invariants.
The whole transported kernel is normal in the actual
acting \(T\), without a normality claim for one moved
\(K_a\).

Take a same-characteristic family. Since
\(\Pi\cap K_i\) is Sylow in \(K_i\), in a genuinely
independent product it is the product of the respective
Sylow groups \(\Pi\cap K_a\). For a current \(A\)-orbit
\(\mathcal O\) of independently attached copies for \(F\), the map
\[
 P_{\mathcal O}=\prod_{a\in\mathcal O}(\Pi\cap K_a)
  \ \xrightarrow{\ d_{\mathcal O,F}\ }\
 U_{\mathcal O,F}=\prod_{a\in\mathcal O}d_{a,F}(K_a)
\]
is onto: each factor image is a genuine \(p\)-group,
and the factors are the independent kernel
factors. Each \(d_{a,F}\) reads the \emph{entire} older
output at that attachment. The displayed map is equivariant
for the actual \(A\)-action transporting the attachments.
Evaluation of an invariant vector at one \(a\in\mathcal O\)
identifies its possibilities with
\(d_{a,F}(K_a)^{\operatorname{Stab}_A(a)}\): the other
entries are determined by this one and its true transports.
A fixed value at \(a\) has a fixed preimage by the
coprime fixed-coset argument. Indeed its preimage coset
is invariant under \(\operatorname{Stab}_A(a)\);
a lift conjugates the complement to one in the product
of this complement with the \(p\)-kernel, and conjugacy
of those complements adjusts the lift by that kernel.
Transport this representative to the whole orbit and
multiply in the independent factors. This gives
\[
 d_{\mathcal O,F}
       \bigl(C_{P_{\mathcal O}}(A)\bigr)=U_{\mathcal O,F}^{A}.
 \tag{C}\label{short:coprime-image}
\]
For one inclusion use equivariance of the displacement map.
For the reverse inclusion, the transported lifts have the
prescribed image and form an invariant tuple, by the
stabilizer property of the original lift.
If there is a coupled block, apply the same fixed-coset
argument to its joint image and its actual
\(A\)-stabilizer, and transport it only among genuine
independent blocks. In particular this argument never
averages separated images of internally tied slots.
The groups in (C) use the actual \(C_i=C\cap K_i\)
on the complete exterior; no substitute
denominator is constructed. Combining actual independent orbit
blocks for the one \(F\) (or taking the joint image of a
coupled block) gives \(d_{i,F}(C_i)=d_{i,F}(K_i)^A\) on its whole
transported family.

An affine origin also has to be fixed. On a representative
attachment its true accepted direction carries the
affine action of its \(A\)-stabilizer. Average the orbit
of zero in this direction, then transport this fixed
origin to all attachments in its orbit. Equivalently
average in the whole affine \(U_{\mathcal O,F}\).
The shifted \(A\)-actions now have zero displacement.
A genuine \(A\)-normalizing parent transport \(g\) takes
this orbit to the target orbit. Comparison of
the affine formulas for \(ag\) and
\(g(g^{-1}ag)\), \(a\in A\), shows that its rebased
displacement is \(A\)-fixed on the target orbit. The
original accepted projected test gives membership in
the original transported direction, and the change of
origin remains there. By (C) one actual left ratio
clears it on the entire orbit. Combine the ratios of
disjoint orbits for this \emph{one} \(F\), extending by
identity on the other genuine private branches. Different
\(F\)'s are not asserted to have the same correction.
The same preserved joint readout is used at the
smaller row and locality calls. First form the true
Hall quotient; a later \(H_1\)-invariant restriction is
a restriction of output support, not an instruction
to delete half of an internal \(A\)-orbit or to add a
new exterior condition to its witness.

For an old top-marked coefficient of characteristic different from \(p\), use the
true \emph{top-identity} \(\Pi\)-orbit of zero to obtain a \(\Pi\)-fixed
origin in \(A_F\). Every element of \(\Pi\) then has zero displacement in the new coordinates
on each entire readout. On a candidate already known to be in the group
preceding the zero test, these bounded tests imply (B), since the
origins lie in the old directions and the candidate transports those
directions linearly. They need not characterize the entire group before the
zero test. Keep the local \(C\)-agreements as the transported
conditions; they imply the rebased tests at the step where the earlier
group before the zero test has been recognized. The choice of \(\Pi\)-fixed origin
need not itself be transported. These probes are bounded recognition for
\(\Pi\) or \(C\), not a new family to clear for arbitrary field transports:
\(d_F(C_i)=0\) in this characteristic. There is no assertion about
\(\Pi^+\) on the old affine reading and no invocation of an
opposite-characteristic row algorithm.

Here are the representation and recognition details for the coprime
pass. On an \(A\)-orbit of bare letters, a \(C\)-movement is determined
by its destination orbit: the centralizer of a transitive group is
semiregular, so a \(p\)-permutation centralizing the transitive
\(p'\)-action on that orbit is trivial. Include each parent in
the letter of any child; a whole stationary alphabet map is then
identified by these same lifts at all its children. For a joint bounded
test use the simultaneous projection, not a product of quotient
orbits. The invariant module on one \(A\)-orbit of slots is determined
by the value at a representative fixed by its \(A\)-stabilizer, then
by transport at all other slots. A candidate satisfying genuine
bounded local quotient tests lifts uniquely on the bare domain and
retains the true raw bounded predicates, including old unsealed
augmented-child zero tests with their simultaneous readings.
At complete recognition validate the sealed marked projected tests in
dependency order using (B) and
\eqref{short:coprime-image}; this is done before inferring true top
identity or Sylow membership. The permutations fixing the ordered-pair
orbits of a \(p\)-group form a \(p\)-group: on a faithful nontrivial
action they commute with a central element of order \(p\), whose graph
is a union of pair orbits. Pass to its orbits by induction; the
remaining kernel embeds in a product of groups of order \(p\).
Intersecting the pair-orbit preserver with the \emph{recognized} \(T\)
thus gives precisely \(\Pi\), and \(A\)-centrality gives \(C\).
For the private recognition the extra identity is exactly (K).
At shared identity this argument and coprime lifting give the genuine
output \(d(B\cap C)=d(B)^A\). In the stationary construction \(A\)
is invisible on the measured system, so this is \(d(B)\), not a new
displacement space.

\subsection{The kernel fixes old matrix labels}
\label{short:old-kernel}

\paragraph{Small representations of a minimal cover.}
There is an absolute \(c>0\) such that, for \(w\ge 15\), a finite
minimal cover \(H\to S=\operatorname{SL}_w(q)\), \(q=p^f\),
with \(p\)-group kernel \(U\) has the following property:
every \(\mathbb F_p H\)-module of dimension \(\le c w^2\)
kills \(U\). We give a proof that does not use an intermediate
cycle-weight or prime-field kernel lemma.

Let \(E=\overline{\mathbb F}_p\), and write \(V_s\) for the natural
\(E S\)-module twisted by the \(p^s\) field automorphism,
\(0\le s<f\). The only absolute simple modules of dimension
\(<\binom w2\) are the trivial module and the \(V_s,V_s^*\).
Indeed, use Steinberg's finite-field classification and tensor
product theorem~\cite[Theorems~6.1 and~7.4]{Steinberg63}.
For a restricted highest weight,
view its coordinates as a weakly decreasing \(w\)-tuple modulo the
common constant. Its Weyl orbit has size at least \(\binom w2\)
unless all but at most one coordinate agree. This follows by multiplying
the factorials of the multiplicities: if the largest is at most \(w-2\),
their product is at most \(2!(w-2)!\). The remaining nonzero weights
are \(a\omega_1\) and \(a\omega_{w-1}\), \(1\le a<p\);
if \(a>1\), lowering once by the end simple root gives a weight
with a Weyl orbit of size at least \(\binom w2\).
The lowering is nonzero since applying the raising operator to it
on the highest vector multiplies by \(a\ne0\).
Two nontrivial Frobenius digits already give dimension at least
\(w^2\). Over \(\mathbb F_p\) the corresponding simple modules
are the trivial line, the restriction of scalars of \(\mathbb F_q^w\),
and its dual. This follows from the absolute simple list and Galois
orbits; there is no Schur index over a finite field, by Wedderburn's
finite division ring theorem.

We prove, for any such prime simples \(D,D'\) and \(S\)-submodule
\(Y\subseteq M=\operatorname{Hom}_{\mathbb F_p}(D,D')\), that
\[
                            H^1(S,M/Y)=0 .
                            \tag{H}\label{short:hom-quotient}
\]
One may extend scalars to \(E\) in the finite group cochain complex.
For \(M_E\) use its direct sum of absolute Hom summands. Filtration by
the images of the partial sums after quotienting by \(Y_E\) reduces
\eqref{short:hom-quotient} to the quotients of individual summands,
by the exact cohomology sequence. The summands are trivial,
natural or dual twists, or the signed two-twist tensors.

Partition the \(w\) axes into at least three blocks \(W_i\) of
dimensions \(d_i\ge5\). In each block use the determinant-one
multiplication torus from \(\mathbb F_{q^{d_i}}^\times\), of order
\(N_i=(p^{fd_i}-1)/(p^f-1)\), and write \(T_0\) for their product.
The order of \(p\) modulo \(N_i\) is \(fd_i\) and no power of \(p\)
is \(-1\) modulo \(N_i\): a proper divisor of \(fd_i\) is at most
\(fd_i/2\), and \(p^{fd_i/2}+1<N_i\). The weights on the \(i\)-th
block of \(V_s\) are \(+p^{s+jf}\) for \(0\le j<d_i\). The weights of the dual are their negatives.
The additive group of shears \(X_{ij}=\operatorname{Hom}_{\mathbb F_q}
(W_j,W_i)\), acting by \(1+X\), has prime-linear weights over \(E\)
with one positive \(i\)-weight and one negative \(j\)-weight
with the \emph{same} digit \(s\bmod f\). Indeed tensoring
\(\mathbb F_q\) with \(E\) splits this prime-linear Hom module
into the Frobenius twists of its single \(\mathbb F_q\)-matrix space.

Normalize any cocycle to vanish on \(T_0\) by averaging. Its
restriction to \(X_{ij}\) is \(T_0\)-equivariant. If a module
has none of these shear weights, the normalized cocycle vanishes
there: modulo the augmentation ideal of \(E[X_{ij}]\) the
restriction is additive and is therefore zero; repeat on its
successive powers. This filtration ends because \(X_{ij}\) is
elementary abelian, with group ring a truncated polynomial ring
in \(x-1\) for a prime basis. Interblock shears generate \(S\),
using \([1+aE_{ij},1+bE_{jk}]=1+abE_{ik}\) also to obtain the
within-block roots through an outside axis. This proves (H)
for all quotients of the trivial, one-sign single and same-sign
tensor summands, and for opposite signs of different digits.
The weight exclusion survives quotients because \(T_0\) is coprime.

Only the common-digit adjoint summand \(E_0=\operatorname{End}_E(E^w)\)
remains. Untwist it by a field automorphism (and use transpose for
the dual) and at first take no quotient. For a fixed \(X_{ij}\),
let \(I\) denote its augmentation ideal. Then \(IE_0\) contains
the entire \((i,j)\) block, by conjugating the projection to \(W_j\)
by \(1+X\) and subtracting. Also \(I^2E_0\) is exactly that block:
two differences act on \(M\) as \(-XMY-YMX\).
These matrices span the block: for an entry in row \(a\) and column
\(b\), use \(X=E_{a,b'}\), \(Y=E_{a',b}\), \(M=E_{b',a'}\)
with \(a'\ne a,\ b'\ne b\). Thus neither \(E_0/IE_0\) nor
\(IE_0/I^2E_0\) has a shear weight. The normalized cocycle on
\(X_{ij}\) takes values in the \((i,j)\) block, where it is additive.
The torus weights force its \(E\)-linear extension on the prime
domain to use only digit zero and to act diagonally on the
one-dimensional matrix entries in torus eigenbases. Write
this map on the untwisted block as \(F_{ij}\).

Embed a cocycle \(c\) into matrices over the dual numbers by
\(g\mapsto(1+\varepsilon c(g))g\), \(\varepsilon^2=0\).
The shear commutator on distinct blocks gives
\[
          F_{i\ell}(XY)=F_{ij}(X)Y+XF_{j\ell}(Y).
\]
This equality extends to all \(E\)-matrices by bilinearity, since
the actual \(\mathbb F_q\)-matrices span the two \(E\)-blocks.
On eigenbasis entries let \(c_{ab}\) be the multiplier for row
\(a\), column \(b\). Then \(c_{ac}=c_{ab}+c_{bc}\) for three
distinct blocks. Choosing any third-block index shows
\(c_{ab}=-c_{ba}\). Choose an index \(a_0\) in the first block
and put \(r_a=c_{a a_0}\) outside that block. For \(a\) in
the first block put \(r_a=c_{at}+r_t\) for a fixed index \(t\)
outside it. The three-block identity shows that the latter does
not depend on \(t\): compare through an index in a third block;
two \(t\)'s in the same block can use the same third index.
It follows that \(c_{ab}=r_a-r_b\) for every cross-block pair.
So the cocycle comes from the single block-diagonal matrix
\(\operatorname{diag}(r_a)\), since its coboundary in the convention
\(D-gDg^{-1}\) sends \(1+X\) to \(DX-XD\).
This proves \(H^1(S,E_0)=0\).

For \(q>2\) any invariant subspace of \(E_0\) containing a
nonscalar matrix contains the trace-zero space. For a nonzero
off-diagonal \(M_{ji}\), isolate the quadratic coefficient in
\((1+tE_{ij})M(1-tE_{ij})\) using three field values of \(t\);
this coefficient is \(-M_{ji}E_{ij}\). A nonscalar diagonal
matrix gives a nonzero matrix unit by one difference. Conjugates
give all off-diagonal units and the diagonal differences, for
example by a further transvection conjugation. For \(q=2\) the
only adjoint summands before scalar extension are natural
endomorphisms and dual endomorphisms over \(\mathbb F_2\), so
it suffices to prove the subspace statement for the original
\(\mathbb F_2\)-subspace. Choose \(v\) with \(Mv\notin \langle v\rangle\)
and \(w_0\) independent of \(v,Mv\). Take \(\mu\) killing
\(v,w_0\) with \(\mu(Mv)=1\), and nonzero \(\lambda\) killing
\(v,w_0,Mw_0\). The two conjugation differences for
\(1+v\lambda\) and \(1+w_0\mu\) yield \(-w_0\lambda\) by
the two-difference formula above, giving the same conclusion.
Thus a subspace is zero, the scalars, the trace-zero space,
or everything. This argument does not divide by \(w\).
The quotient by trace-zero is trivial. The quotient by scalars
has zero \(H^1\) by \(H^1(S,E_0)=0\) and \(H^2(S,E)=0\).
Here the latter follows from the published integral central
closedness of \(\operatorname{SL}_w(q)\) for \(w\ge5\)
\cite[Section~7, Corollary~2 after the elementary matrix
presentation]{Steinberg}. This finishes \eqref{short:hom-quotient}.

Return to the minimal cover. A normal \(p\)-group acts trivially on
every simple defining-characteristic module, by its nonzero
invariants and normality. If it acts nontrivially on a small
module, take the first composition step with nontrivial action.
The preceding submodule descends to \(S\) and is semisimple by
\eqref{short:hom-quotient} for \(Y=0\), inducting on a composition
series and using the Hom description of extensions. Project to a
single simple summand of that submodule on which the \(U\)-action
on the extension is still nontrivial. With a linear splitting,
the off-diagonal block gives a cocycle \(c:H\to M\) for the
\(S\)-action. Its restriction to \(U\) has nonzero image \(Y\),
an \(S\)-stable prime subspace. Modulo \(Y\) the cocycle
descends to \(S\); by \eqref{short:hom-quotient} subtract
a lifted coboundary to make its values lie in \(Y\). The paired
map \(h\mapsto(c(h),\bar h)\) now surjects onto \(Y\rtimes S\).
The preimage of \(S\) is a proper subgroup still surjecting
onto \(S\), a contradiction. This proves the claim.

\paragraph{Old projective entries.}
Apply this to the \emph{minimal image in \GroupClass{}} of the selected
\(H_1\) over the supported \(S=\operatorname{SL}_w(q)\).
Minimality follows since the scalar map factors through this
image in \GroupClass{}. Every nontrivial quotient of this perfect minimal
cover has the displayed simple scalar as a section: the image
of the quotient's kernel in the scalar is either central or
the whole scalar, and the latter forces the entire cover by
minimality. First eliminate the permutation and outer
quotient of an old nonaffine primitive action: its logarithmic
order is \(O_A(k\log(2+k))\), below that of the tested simple
section when \(w^2\gg_A k\log(2+k)\). The remaining action is
through the natural projective factors. In defining
characteristic, an old affine action is homogenized by one
coordinate; after restriction of scalars the real degree is
\(O_A(k)\ll w^2\). For each defining-characteristic projective
factor pull back its genuine central \(p'\)-matrix cover. Over the \(p\)-kernel \(U\)
the pullback is the product of the central kernel and its unique
Sylow \(p\)-subgroup \(U'\). The latter is normal in the pullback;
modulo \(U'\) the extension of \(S\) is central and splits by the
same integral central closedness. The preimage of a complement
maps isomorphically onto \(H_1\)'s image in \GroupClass{}, giving its
linear lift. Its actual prime degree is again \(O_A(k)\).
Thus \(U\) acts trivially, including on the refinement determined
in that action.

For a matrix group in another characteristic its weighted
\(p\)-valuation is \(O(d\log s)\) in degree \(d\) over
\(\mathbb F_s\) with \(p\nmid s\). For odd \(p\) let \(e\)
be the order of \(s\) modulo \(p\). Only factors
\(s^{ej}-1\) contribute in the group order; their valuations
are \(v_p(s^e-1)+v_p(j)\), giving the bound after summation.
For \(p=2\), separate odd and even exponents and use the same
calculation with \(s^2-1\). The scalar's simple quotient
has \(p\)-valuation \(\binom w2\log p\) or larger, so the
comparison rules out such a simple section, hence the action
there is trivial. This conclusion is for the old affine and
projective marker actions. Stationary whole-map readings use
their separate one-label high-cut and valuation tests; this is
not a small-representation claim about arbitrary physical
whole maps. Hence the old labels are fixed whenever the acting kernel is
the vertical \(C\) together with this minimal top kernel.
No assertion has been made about the entire unminimized
augmented core. At smaller descendants restrict the inherited
stabilizers; do not reapply the degree comparison at an arbitrary
small rank.

\subsection{Changing the lift over the prime field}
\label{short:prime-transfer}

Let an actual comparison group \(G\) map onto a minimal \(p\)-cover
\(S_0\) of \(S=\operatorname{SL}_h(p)\) in stable rank.
Suppose the kernel \(T\) has no section \(\operatorname{PSL}_h(p)\).
The module \(M\) is in characteristic \(p\), with
\(\log(2+\dim M)=O_{\rm fixed}(k)\) and
\(h^2\log p\gg_{\rm fixed} k\log(2+k)\), the actual finer
scalar order and valuation margins. This excludes the scalar
from both the opposite-characteristic actions and the
permutation actions on \(O_{\rm fixed}(k)\) factors below. Let \(H\le G\) be a preferred minimal lift over \(S_0\)
whose action paired with \(S_0\) has \(p\)-kernel over \(S\).
Suppose that on a lifted family of \(m=\Omega(h)\) disjoint
\(r\)-cycles, \(r\in\{3,5\}\setminus\{p\}\), the characters
have support at most \(d\), with \(h\) large relative to \(d\).
Then the paired-kernel and support bounds transfer to any
later subgroup over \(S_0\) without a nontrivial quotient
isomorphic to a section of \(T\), and to its invariant
subquotients. In particular they transfer to a later minimal
lift. Here minimality over \(S_0\) implies minimality over \(S\)
because \(S_0\) itself is minimal. As seen in the Hall argument,
\(H\) is perfect with nilpotent scalar kernel, so any of its
nontrivial quotients has the selected scalar simple section.

Let \(V\) be one absolute simple \(G\)-constituent of \(M\).
For any \(G\)-normal \(N\le T\), the restriction \(V|_N\) is
semisimple: its nonzero socle is \(G\)-invariant. Its distinct isotype projectors are independent in
\(\operatorname{End}(V)\) and \(G\) permutes them.
We first show that \(H\) fixes every one. The character
support bound on \(\operatorname{End}(V)\) is \(2d\).
On the orbit of an isotype projection \(e\) under the
lifted elementary cycle group, the permutation module on
its projection basis contains every character trivial on
its stabilizer. For a uniform such character the expected
support is \(1-1/r\) times the number of displayed generators
moving \(e\); hence only \(O(d)\) can move it. This holds on
every conjugate family. Therefore the scalar image \(U\)
of \(H_e\) contains a \(1-O(d/h)\) fraction of all conjugates
of a displayed cycle, by averaging. The conjugate scalar
cycles used here are in one class, using a spare determinant
axis.

For a cycle \(g\) choose a covector \(\lambda\) supported
outside it and \(v\in\ker\lambda\) with \(gv\ne v\).
The equality
\[
             [g,1+v\lambda]=1+(gv-v)\lambda
\]
expresses a transvection as the product of a cycle and a
conjugate of its inverse. Randomly conjugating gives by the
union bound that \(U\) contains a \(1-O(d/h)\) fraction of
the transvections. They are a single scalar conjugacy class.
For most nonzero \(u\) it then contains more than a \(1/p\)
fraction of \(\{1+u\psi:\psi(u)=0\}\), counting identity,
since each nonidentity transvection occurs equally many times
in those root groups. It contains each such whole group,
and the \(u\)'s include a basis for \(h\) sufficiently large.
These root groups generate \(S\); minimality gives \(H_e=H\).

We next show \(H\) centralizes \(T\) on \(V\), retaining the
pairing with the actual \(S_0\). Work in that image. Choose
maximal \(G\)-normal \(Z\le T\) centralized by \(H\).
If \(Z<T\), choose a minimal nonzero \(G\)-normal \(N/Z\le T/Z\).
Let \(D=\langle [H,N]^T\rangle\), which is \(G\)-normal
because \(G=TH\). Its commutators centralize \(Z\). If
\([H,N]\le Z\), for fixed \(u\in N\) the commutator as a
function of \(H\) is a homomorphism to the center of \(Z\)
(\(H\) acts trivially on \(Z\)). It is zero by perfection,
contradicting maximality. Thus \(D/(D\cap Z)=N/Z\) has
central kernel in \(D\).

On a simple \(D\)-constituent let \(D_1\) be its image.
The isotype assertion shows that \(H\) normalizes this
action up to equivalence, so it acts on \(D_1\) and fixes its
center (which acts by scalars). The group \(D_1/Z(D_1)\)
is a quotient of the characteristically simple group \(N/Z\).
If elementary abelian of prime \(\ell\), the commutator
pairing into scalar \(\ell\)-th roots is nondegenerate.
For \(\ell=p\) it forces the quotient to vanish. Otherwise
representatives give linearly independent eigenmatrices of
the conjugation action, so the prime dimension is at most
\(2\log_\ell\dim V\). Its linear automorphism group lacks the
scalar section by the opposite-characteristic valuation
bound. If a power of a nonabelian simple \(Q\), take the
stable terms of the derived series of the preimages of its factors.
They commute, since their pairwise commutators are central
and the terminals are perfect. Together with the center
they generate. The dimensions of their nontrivial tensor
factors multiply, so there are at most \(\log_2\dim V\)
such factors. Their automorphism group has the low inner
factors, solvable outer parts (the Schreier theorem), and
only a permutation of that many factors, again excluding
the selected scalar section. Thus \(H\) acts trivially on
\(D_1/Z(D_1)\). The remaining automorphisms inject into the
abelian group of central differences; perfection makes these
trivial. This holds on every isotype, so \(H\) centralizes
\(D\) on \(V\), contradicting maximality of \(Z\).

Pair the actions on a composition series of \(M\) with
the projection to \(S_0\). In this graded paired image,
the preferred \(H\) centralizes \(T\) and is normal; the
quotient is an image of \(T\). Every later subgroup under
consideration maps into the preferred image, since it
has no nontrivial quotient that is a section of \(T\).
The kernel on the flag is unipotent, so the later paired
kernel over \(S\) is a \(p\)-group. Let
\(E_{\rm cyc}\cong C_r^m\le S\), \(r\ne p\), be the
whole prescribed cycle group. In its full preimage in the
original comparison lift choose one Sylow
\(r\)-subgroup. It surjects onto \(E_{\rm cyc}\);
its image in the paired action has trivial intersection
with the paired \(p\)-kernel and thus maps isomorphically
onto \(E_{\rm cyc}\). Lift the designated elementary generators
from this same real Sylow, using their scalar coordinates.
Their paired images commute and have order \(r\);
the physical representatives need not commute or have order
\(r\) in a further invisible kernel. In the preferred graded
paired cover these complements are conjugate by Schur--Zassenhaus.
Restriction to this coprime group is exact, making the
support bound hold on \(M\) and on invariant subquotients.
This proves the transfer on the earlier comparison.
The dimension and order margins used here are only the
finer vertical exclusion and the polynomial absolute room
for the recorded width (in particular the elementary
isotype count only needs \(h\gg d\)).

\subsection{Existence of the field cover at each translation step}
\label{short:field-coverage}

Use the joint public image and the earlier literal/marked representations
of Section~\ref{short:actual-field-receipt}. Here the current measured
actions are the original joint public ones; the extra raw operands are
for the later hereditary and locality calculations. Use the \GroupClass{}
structural conclusion at the procedure's high-order cut:
the defining part \(R\) at the coefficient prime \(p\) is perfect,
\(Z=O_p(R)\), and \(Q=R/Z\) is a central image of the product of its
natural perfect classical factors. A nontrivial image of \(R\) has
a selected high defining-\(p\) simple section. At a later restriction
the new defining part maps into this one on the retained \GroupClass{}
reference. Here is the containment check. Its image in the old quotient
by the high residual is trivial by the chosen section bound; use
the order bound on actual sections, not the claim that an order
cut on composition factors is closed under subgroups. Its projection
to other defining parts is trivial by the weighted \(p\)-valuation
comparison: their \(p\)-part has logarithm \(O_{\rm fixed}(k\log(2+k))\)
from their matrix-order factors, whereas a selected simple
defining-\(p\) image has logarithmic \(p\)-part
\(\Omega_A(k^2/x)\). This still dominates the other-characteristic
\(O_{\rm fixed}(k\log(2+k))\) bound at the stated floor. It applies at the actual component
entrance, not at arbitrary small-rank descendants. The same
common-quotient argument shows that the top group contains \(R\times1\).
Indeed for a subgroup of a product surjecting to its first projection,
the quotient by the elements paired with identity in the second
projection is a section of that second projection: map the second
coordinate to the first coordinate modulo these elements.
Other top coordinates here are stationary or excluded by the same
valuation. This proves purity in the top, not a splitting in the
physical group.

For the genuine envelope map \(\nu\) to the top put
\[
     \mathcal R=\nu^{-1}(R\times1),\qquad
     T^+=\nu^{-1}(Z\times1),\qquad T=\ker\nu .
\]
The first two groups lift the defining residual and its
\(p\)-core, respectively, with trivial second coordinate.
The third is the kernel on both coordinates. Thus \(T^+/T\)
is a \(p\)-group and \(\mathcal R/T^+=Q\) by the isomorphism
theorem and surjectivity onto the indicated residual.
Section~\ref{short:actual-cross-chart-start} makes this detector on
each attained set of allowed maps, before either producing step; the
separate earlier-field and same-cross return tests remain below.
Use all equation positions \(I\), with their genuine
role and history qualifiers; decorations are actual maps at those
positions, not extra bare alphabets or a new bare position per
whole family \(F\). If \(R=1\) no row or width
producer is required. Otherwise there are just two possibilities
for the action on \(\Lambda=I/T^+\): the moving case uses the
simultaneous marker construction below; the stationary case uses the
actual augmented stars below. The medium-only comparison does not
call either physical producer. This is the defining-only branch
rule: if the coefficient prime changes, take the defining component
for that new prime. There is no old opposite-characteristic row
generator in this rule.

\paragraph{The retained reference.}
Take the exact state of Section~\ref{ex:state} and the boundary of
Section~\ref{short:boundary}. Remove only the original ordered
point predicates from the designated reference; the same top
map, original single/pair path and isotypic narrowings, whole
maps and endpoints stay. The \(j\)-th earlier test is on the
domain after its predecessors and uses its own \(h_j\).
Thus \(A_0\le B\le T\) are the nested kernels for these systems and the top action.
Other completed literal witnesses do not duplicate this chain.
The original ordered \(D/D'\) proof remains on those domains.

\paragraph{The marked outer split.}
Before installing marked tuples only, split the action on
\(Q/Z(Q)\) into cosets of the subgroup inducing inner automorphisms
and fixing its simple factors individually. Compute the inner kernel
on the normal section: compare the conjugation images of the
generators with those from an inner copy and take the exact
preimage. The inner element is unique since the product is
centerless; an automorphism of \(Q\) trivial on \(Q/Z(Q)\) is
identity since its central difference is a homomorphism out of
the perfect group \(Q\). The index is bounded by the permutations
and classical outer automorphisms of the \(t\) actual high factors.
For each factor the classical outer order contributes at most
\(O(\log q_i+\log(2+\log q_i))\) in log, including the diagonal
part (at most a fixed power of \(q_i\)), field automorphisms,
and bounded graph terms. Thus
\(\log [\text{top}:\text{inner kernel}]=O_A(t(\log(2+t)+x))\).
This is an enumeration count, not a rank or dimension floor.
The \GroupClass{} log-order coefficient before the physical
extension is polynomial in \(x\) on the padded and active
original scales: it is fixed or polynomial at the retained top,
and the genuine high and medium promotions are polynomially
many, adding bounded increments on their \GroupClass{}
domains. This coefficient is not an installed physical
radius. Dividing the order bound by the defining-factor
cut \(C_{\rm test}\alpha^2 k^2\) gives \(t=x^{O_A(1)}\),
without assuming the incoming coefficient is absolute.
Along a charged path of one fixed translation run at this
height there are \(O_A(\alpha^{-2})\) possible successive such
choices. Their logarithms are polynomial in \(x\), within the
charged budget at \(k\ge 2^{C_Ax^6}\); separate completed
grades have their usual additive fixed-domain charge. Each
recursive child is cut in its incoming literal envelope by its
endpoint and pin, keeping the whole \(h\) and ancestor
conditions. Further restrictions are true inverse images, not
an enlarged envelope reconstructed from the surviving slots.
Keep the same top projection; use the twist given by the chosen map between the objects and
compute each side's homogeneous comparison independently.
The outer split keeps \(R\times1\),
hence both \(T\) and \(T^+\) are unchanged; the old perfect
defining residual is still present by the cut and quotient
exclusion. Pull back each comparison between the two objects by its tried
coset representative before giving its marked alphabet. After
the exact local return restore the representative and merge all
true answers with their homogeneous kernels.

\section{The two reductions for translation equations}
\label{app:O}

The two reductions of Section~\ref{sec:locality} use different
stabilizers. If the classical quotient moves the classes, we mark
a tuple in the classical coordinates. If the classes are fixed,
we prescribe a position together with the maps on its path.
In the second case fixing the position alone could leave those
maps free to vary. The first step below checks which observations
can be fixed while still mapping onto the required special linear
group. We then bound the number of recursive calls by following
the orbit of each surviving position.

Two estimates on the rows enter this argument. The first, denoted
by \textup{(R)}, gives generators with a common fixing subgroup
for all positions and values of each generator. Its constrained
version, denoted by \textup{CR}, allows copies with indices fixed pointwise,
subgroup constraints at each position, and homomorphisms at the
individual positions as in \eqref{eq:s1}. Appendix~\ref{app:W}
verifies the hypotheses for the groups used here. The proof of
these estimates is separate from the recursive calls on subsets.

\subsection{Lifting the field action while preserving successive observations}
\label{short:field-observation-tower}

We use the indicated top projection on a literal set of allowed maps throughout.
A marking means the original whole reading at a fixed path and
reference. It never means an independently chosen image in the
individual slots of that reading.

\paragraph{The covering-stabilizer rule.}
Let \(D\) be a perfect scalar image such that every nontrivial
quotient has one of the selected simple sections. If
\(G_0\) covers \(D\), and \(G_{i+1}\) is the kernel of a whole
observation on \(G_i\), then
\[
         D/\pi(G_{i+1})\ \text{is a quotient of}\
                         G_i/G_{i+1}.
\tag{L1}
\]
Thus \(G_{i+1}\) still covers \(D\) whenever that observation
quotient lacks the selected sections. Apply this to the
restriction of the old reading to the current \(G_i\); it is
not an assertion about the intersection of two independently
chosen lifts. The same rule applies modulo the image of a normal
vertical group, and then says that the observation image on the
covering group is already its image on the vertical group.
For a minimal lift over a perfect supported special linear group,
the commutator subgroup still covers and hence is the whole lift.
Also a proper normal subgroup has central scalar image or else
covers and equals the lift. This proves the quotient property for
the minimal lift. A central product of the selected perfect simple
covers has the property with all its selected sections. In
particular (L1) can preserve the whole residual subgroup for \GroupClass{}, not
merely its projections to the individual factors.

\begin{lemma}[The two margins on one retained tower]
\label{rate:qphysical}
On the actual heavy defining-\(p\) component the supported field
block and its nested prime block preserve the indicated whole
observations in the following sense. The field block excludes
stationary quotients at the original \(\alpha\)-path cut;
a perfect finer lift acts trivially on the resulting actual
vertical-small observation images. This holds in the genuine
preserving preimage on an earlier retained reference as well.
The statement does not exclude arbitrary medium quotients of a
supported field block.
\end{lemma}
\begin{proof}
Use the original supported block of rank \(h\ge d/4\) of the
natural factor of dimension \(d\) over its matrix field
\(q\); the marker producer uses its specified near-full block
with the paired partner and true spare axes, not just an abstract
quarter-size copy. At the heavy entrance
\(d\log q=O_A(k)\) and \(d^2\log q>C_{\rm test}\alpha^2 k^2\).
For \(j\ge h/2\), the two inequalities give
\[
    \log|\operatorname{PSL}_{j}(q)|
    \ \,\ge\,\tfrac12 j^2\log q
    \ \;>\; (C_{\rm test}/128)\alpha^2 k^2
    \ \;>\; D_{\rm cut}\alpha^2 k^2 .
\]
The first inequality uses the order formula in large rank.
For the second, \(j\ge d/8\) follows by combining the two rank
bounds, so the heavy-factor hypothesis gives the stated constant.
The last inequality uses the choice of \(C_{\rm test}\) relative
to \(D_{\rm cut}\). The degree bound also gives
\(d\gg_A\alpha^2 k\), hence
\(\log|\operatorname{PSL}_{j}(p)|\gg_A\alpha^4k^2\).
Since \(\rho=o(\alpha^2)\), this is greater than
\(D_{\rm cut}\rho^2k^2\) even if the prime block does not
exceed the stationary cut. These are two distinct thresholds;
nothing compares the remaining field block to \(M_*\).
An opposite-characteristic linear image is excluded by the
weighted \(p\)-valuation of its matrix action, not its
bare orbit size: \(\binom j2\log p\gg_A\alpha^4k^2\)
dominates \(O_A(k\log(2+k))\) at the trial floor.
Later smaller supports inherit the exclusions obtained at the
earlier label, rather than redoing these inequalities at
an arbitrary small rank.

For an actual bare record \(z\) the index of the scalar image of
its stabilizer is at most its original bare orbit size. The
supported frame of Lemma~\ref{cm:SLsupport} lies in that image.
Refine once for the indicated original ordinary readings.
On its full preimage in the stabilizer, apply (L1) to each
successive stationary whole map or opposite linear reading,
keeping the previously fixed maps. At a stationary step use
the fixed-parent action on the original \(\alpha\) path
and its transported sections, as in Lemma~\ref{rate:qkernel};
the quotient by the vertical image has the stationary cut
and lacks the field section. At an opposite-characteristic
linear step use its fixed-parent matrix image and the
valuation comparison. In either case the covering image on this
reading already equals its vertical image, so the kernel still
covers the field block and the image before imposing that
kernel is vertical-small. Medium procedures may compare actual
whole maps, but a whole-map action is not eligible for this
argument just because that procedure can compare it. The conclusion includes the \GroupClass{}
\(p\)-core when present. For a perfect lift of the prescribed
prime block, refine by the prime components of the omitted
field axes and mates. Its stable term of the derived series on the further
supported block lies in the full preimage just tested.
The finer margin kills its action in the vertical-small image.
This terminal normally generates the original perfect prime
lift: it normally generates the prime scalar, and the remaining
quotient is solvable and perfect. Repeat for the already fixed
prefix. Thus the temporary refinement does not impose another
mark at each whole map. On a Hall quotient, use the original
representative in Lemma~\ref{ph:quot} before passing to its
invariant reading. This argument is on the true preserving
preimage of the same nested scalar, not an assertion about
the action of an arbitrary prime lift on its field labels.
\end{proof}

\paragraph{Keep the same \GroupClass{} map.}
Use nested minimal \(L_p^0\le L_q^0\) over the two supported
scalars downstairs, and their full \GroupClass{} preimages \(A_p,A_q\)
over \(Z\). These preimages are not minimal. The full physical
preimage over \(L_q^0\) has kernel \(T^+\); a minimal physical
lift covers \(L_q^0\), not necessarily \(A_q\).
For a later scalar tested at an earlier reference, choose
\(A_p,A_q\) later, project these groups in \GroupClass{} along the
retained reference, then use their full earlier physical preimage.
This is not a map between unrelated quotients by \(p\)-cores:
the defining-residual containment retains the scalar, and any
intersection with an old \(p\)-core has trivial scalar image.
Use (L1) on the additional actual fixed readings, keeping the
earlier whole private conditions and omitting no live exterior.
A released proof pin is not a literal condition.

\paragraph{The compatible physical field and prime lifts.}
\label{short:compatible-field-prime-pair}
For one selected later field scalar \(S_q\), use the entire actual
attained preserving product \(\mathcal P\) before forgetting any of
the retained references. Its \GroupClass{}-coordinate is the one
supplied by the full-factor purity and observation test, after the
actual role and whole-reading alignments. Take the \GroupClass{} \(L_q^0\)
itself minimal over this supported full field scalar, and the stipulated
minimal \(S_0\le L_q^0\) over its nested prime scalar. In \(\mathcal P\)
take the full preimage of the actual pure \(L_q^0\) on the whole
retained top group in \GroupClass{}, with the other top coordinates held at identity
apart from the specified \(p\)-core already in the kernel.
This is not a quotient throwing away medium factors.
When this very set of allowed maps requires a Sylow normalizer and retains the
normal vertical group, take the normalizer of its indicated
\(\Pi\) in this preimage first. The vertical group for which this
\(\Pi\) is Sylow is normal there and contained in the kernel of
the top map, so Frattini still gives the whole \(L_q^0\).
An older preferred normalizer is instead taken in its own true
original pre-merge field preimage. Do not require the later
physical lift to normalize an older Sylow group.

Choose \(F\) minimal over \(L_q^0\) in the indicated group.
By \GroupClass{} minimality it is minimal over \(S_q\), so every nontrivial
quotient of \(F\) has the full field simple section, by the
covering-stabilizer rule. At any genuinely fixed compatible earlier
reference, check the additional stationary whole readings in their
parent and prefix order. Once the preceding readings are
fixed, the next reading is a homomorphism on this same \(F\).
On its quotient by the vertical image use (L1) and the actual
stationary field margin, or the indicated opposite-characteristic
valuation. The image is then in the vertical-small image,
which also excludes the field simple section. Thus this whole
reading is trivial on \(F\). Inductively retain all previously
fixed readings. This is not an assertion about unfixed moving
incidences, unrelated medium linear images, or released proof pins.

Now take \(U\) minimal over \(S_0\) inside
\(F\cap\operatorname{pr}^{-1}(S_0)\), with the inverse image on the
same whole retained top group in \GroupClass{}. That intersection covers \(S_0\)
since \(F\) covers \(L_q^0\). Thus \(U\) is minimal over the prime
scalar and inherits every indicated old identity by inclusion.
Its projections are the actual ones of the common preserving product,
with the distinguished \GroupClass{}-coordinate unchanged. Use this \(U\)
for both ordered and augmented terms of the same affine return.
The proof-only earlier preferred lifts are chosen by the same
field-first construction in their own original true pre-merge groups.
The actual pair uses at most the two existing constructive
minimal-cover operations, not an enumeration of lifts.

\paragraph{Sylow and Hall on the same measured system.}
Use the actual top kernel \(T\), its genuine augmented preimage
\(T^+\), and the whole shared-identity kernel \(B\le T\).
Choose \(\Pi^+\in\operatorname{Syl}_p(T^+)\),
\(\Pi=\Pi^+\cap T\), and a minimal field lift \(L\) in its
normalizer by Frattini. The scalar kernel of \(L\) is in its
Frattini group, hence nilpotent; its Hall \(p'\)-part \(A\)
lies in \(T\) since \(T^+/T\) and the \GroupClass{} scalar kernel below
are \(p\)-groups. Set
\[
 C^+=C_{\Pi^+}(A),\qquad C=C^+\cap T,\qquad K=C\cap B .
\tag{L2}
\]
The first group consists of the elements of the chosen Sylow
subgroup fixed by conjugation by the Hall subgroup. Intersecting
with the top kernel and then the kernel of the shared action
gives the second and third groups, respectively.
At a marked point lift \(L_i\) use its own Hall part \(A_i\)
and \(C=C_\Pi(A_i)\). At the augmented port keep \(C^+L/A\).
Both resulting covers have \(p\)-kernels. In both, the raw
corrections are \(C\) and its \(C_i=C\cap K_i\) for the
whole exteriors. Applying coprime fixed-preimage lifting of
Section~\ref{short:coprime} to the Sylow image of \(B\) gives
\[
                          d(K)=d(B)^A .
\tag{L3}
\]
Equivariance gives the inclusion in the fixed space. Conversely,
a fixed displacement has an invariant preimage coset in the
Sylow subgroup, so the coprime lifting argument gives a fixed
representative in the required intersection.
Here and below use the indicated \(A_i\) on a marked semicut.
Take invariants before any support projection.

\paragraph{Lifting the original action and correcting the prefix.}
\label{short:whole-birth-field-pairs}
For a stationary comparison, start with the full original
\(\mathcal R\) over \(Q=\mathcal R/T^+\), not a subgroup just
chosen for field width. Fixing the bare active path still covers
\(Q\), by stationarity of its \(T^+\)-orbit. Its remaining
actual decorations are whole stationary maps and the
opposite-characteristic linear maps before the indicated child;
they are kernels in the old path stabilizer. The
fixed-parent order and opposite-characteristic valuation bounds
exclude \emph{every} selected old defining factor, so (L1)
retains all of \(Q\) after each whole reading. A top-only
qualifier sees a section of the \GroupClass{} \(p\)-core in the
vertical group. At a defining affine child the vertical image
over its fixed parent is by translations at \(T\), then the
\(p\)-core quotient. At an opposite-characteristic child fix the linear
map first. Within that real fixed-linear group, the child
point stabilizer is the kernel of the displacement homomorphism
to the opposite translation group. Thus the indicated
decorated prefix stabilizers are subnormal in \(T^+\), by
successive actual kernels or preimages of subnormal
subgroups in \(p\)-group images; solubility of a general
affine action would not imply this. Each step uses its
whole map on the original scope.

This simultaneous singleton and prefix coverage restricts through
the full inverse image of any chosen \(L_q^0\le Q\),
including its later projected image on this same reference.
In this field set of allowed maps normalize \(\Pi^+\) and choose the
minimal \(L\) as in (L2). Induct that \(\Pi^+L\) preserves the
\(\Pi^+\)-orbit of each decorated prefix. Given the preceding
prefix, let \(J\) be its stabilizer in \(\Pi^+L\). It surjects
onto \(\Pi^+L/\Pi^+\) by the preceding correction. Put
\(P_\partial=J\cap\Pi^+\), the genuine correcting prefix group.
The quotient \(J/P_\partial\cong\Pi^+L/\Pi^+\) is an image of the
minimal field lift and has no nontrivial \(p'\)-quotient.

On a \emph{whole stationary map or opposite-linear reading},
let \(V\) be the actual image of the \(T^+\) prefix stabilizer
on that reading and \(U\) its image from \(P_\partial\).
Then \(U\) is Sylow in \(V\) by subnormality. The image
\(J'\) of \(J\) lies in \(V\): the kernel of this whole reading
in the full stabilizer of the original prefix covers \(Q\), so its full
reading image is the vertical one. The group \(J'\) normalizes
\(U\), since \(P_\partial\triangleleft J\). Thus \(J'/U\) is a
\(p'\)-group and an image of \(J/P_\partial\), so it is trivial.
This is the required correction for that whole map.

For a top \(p\)-qualifier or defining-characteristic bare child,
use the covered \emph{point stabilizer}, not equality of the full
linear actions on that fiber. It covers the top with all
preceding decorations by the original single-position argument applied
to the extended bare path. Its orbit under the full retained
prefix stabilizer is thus the vertical orbit, and
\(P_\partial\) fills that orbit since the next vertical image is
a \(p\)-group. For the opposite-characteristic child, after its
linear mark the next displacement is a translation in that
opposite characteristic. Its image of \(P_\partial\) is trivial
and the resulting \(p'\)-image of \(J/P_\partial\) is trivial.
These are the original three cases, with the same \(\Pi^+\)
throughout. None uses a new order gap for the selected later
field in an old local observation quotient.

\paragraph{Pairs in the original group.}
For the actual pin \(x^*\) write \(U_x=(T^+)_{x^*}\) and retain
exactly the prescribed original star
\(J_x^+=\{i\text{ over }y:|T^+y|/|U_xy|\ge2^{\epsilon k}\}\).
For \(y\) outside it, the \(T^+\)-orbit of \((x^*,y)\) has
relative density \(>2^{-\epsilon k}\) in the product of its
two \(T^+\)-orbits. These marginal orbits are stationary under
\(\mathcal R\) by full singleton coverage. Translates of the
pair orbit are disjoint or equal, so there are fewer than
\(2^{\epsilon k}\). In each old heavy factor, its genuinely
supported, normally generating field \(\operatorname{SL}_h(q)\)
has minimum proper index exceeding this number. Indeed the
nontrivial action of a natural first-row shear group on a proper
coset space has a nontrivial character, with at least
\(q^{h-1}-1\) conjugates under its complementary
\(\operatorname{SL}_{h-1}(q)\). The original heavy-rank choice of
\(\epsilon\) suffices for every such factor. Each supported group
therefore fixes every translate, and its normal closure together
with those of the other factors is \(Q\). Consequently the
stabilizer of the pair \((x^*,y)\) covers the full old
\(Q\). Impose the remaining decorations of \(y\) in this
stabilizer, successively by (L1) and the same exclusion for
\emph{every} old defining factor. The whole pair
\((x^*,y^*)\) still covers \(Q\). Its stabilizer in the full
preimage of a prescribed later \(L_q^0\) therefore covers that
image, by taking the inverse image. Neither the
\(2^{\epsilon k}\) density test nor the larger stationary margin
is re-applied to a later small block. This coverage concerns
exactly the original incidences, not arbitrary new pins
or equal separate marginals.

For subnormal \(U,V\le T^+\) one has
\(\Pi^+\cap UV=(\Pi^+\cap U)(\Pi^+\cap V)\).
Indeed choose a proper normal overgroup of \(U\) from its
subnormal chain (if \(U=T^+\) there is nothing to show).
Modulo it the image of \(\Pi^+\cap V\) is Sylow in the image
of \(V\), hence is its intersection with the projected Sylow.
Multiply this component off on the right and induct in the
proper normal overgroup. Apply the identity to the two
actual decorated stabilizers: the \(T^+\)-pair orbit
intersected with the product of the two individual
\(\Pi^+\)-orbits is the \(\Pi^+\)-orbit of the pair. Indeed
if \(t x^*=u x^*\), \(t y^*=v y^*\) with \(u,v\in\Pi^+\),
write \(u^{-1}v=ab\) in the two stabilizers. Factor it
by the identity above; now \(ua=vb^{-1}\) is the single
allowed map with those two images. Thus every required pair
has one correcting map, on the entire decoration.

Since \(A\le T\), it fixes the opposite linear maps determined
by top and fixed parent. The singleton corrections show by
coprimality that its remaining measured actions are trivial:
at each fixed prefix their image is contained in the \(p\)-image
of the correcting \(\Pi^+\)-stabilizer. For coefficients this is
only the original measured stationary or scalar reading at its
fixed parent and covector, by its local exclusion, not
an arbitrary later thin value. At the opposite
translation step the correcting \(p\)-image after fixing the
linear map is trivial. Now coprime fixed-preimage lifting gives
\(C^+\) the same \emph{joint} image as \(\Pi^+\) on these
measured positions and coefficients, and (L3) is
\(d(K)=d(B)\) at this augmented entrance. The action of
\(C^+L/A\) has the joint pair property outside \(J_x^+\);
the raw homogeneous readout group is still \(K\le T\).

\paragraph{What returns.}
The final stabilizer in (L1) covers the top over \emph{all}
successive whole readings together. It is not their separate
projected image. These covers prove support or width;
the solved subset returns in the original literal group.
Keep its witnessed joint projection, take the complete coset
preimage over the original shared movement by
Section~\ref{short:boundary}, and retain the original \(A_0\)
fiber correction, source-generator lifts and actual kernel.
The subsequent paired prime transfer uses the original literal
envelope and the later lift as in
Section~\ref{short:prime-return-actual}, not a freely chosen
extension of the original prime action.

\paragraph{The sum of the row spaces for marked lists.}
\label{short:marked-hall-support-bridge}
Work on one homogeneous side of the outer-split literal
set of allowed maps. Set \(U=d(B)\), \(D'=U^\perp\) in the dual coefficient
module, and \(\Lambda=I/T^+\). All restrictions below are output
supports; \(B\), the original exterior, and the full recognition
tests stay fixed. Use the actual central epimorphism
\(\prod_{\nu=1}^t G_\nu\to Q\) from the natural matrix factors.
In factor \(\nu\) use the full-field special linear scalar on the
natural space, or on the first hyperbolic half with its linked dual
(conjugate dual in the unitary case). Leave a genuine spare axis,
or a spare hyperbolic pair, besides the bounded anisotropic
remainder. The supported copy then embeds through the central
epimorphism. In even symplectic type use the split quadratic
refinement for these paired axes. This refinement is the
split one from the same chosen hyperbolic halves; its restriction
to every residual paired frame below is the corresponding split
refinement there. These choices give the near-full working rank on the ordinary space or hyperbolic half;
we do not use an arbitrary lift of a proper-rank prime test.

For the selected factor choose the field lift \(L\) over
the vertical Sylow. Write \(R'\) for the Hall \(p'\)-part of its
scalar kernel, so \(R'\le T\). Let \(Y\subseteq I\) be a union of
the true \(T^+\)-classes invariant under this factor. For each
actual output \(i\in Y\) take the supported field complement in
its marked stabilizer and the corresponding minimal
\(L_i\le L\). The one-label bound and the fixed-parent
observations give its bounded mark and coefficient fixation. Put
\(A_i=R'\cap L_i\). It fixes the entire \(i\)-summand, and is
the Hall part used for this semicut; it is not a fixed arbitrary
Hall subgroup chosen for all \(i\).

On the Hall presentation retain the measured displacement.
Writing \(U_Y=\operatorname{pr}_Y U\), the same coprime average
gives \(\operatorname{pr}_Y(U^{A_i})=U_Y^{A_i}\) since \(Y\)
is \(A_i\)-invariant. A functional on the invariant coefficient
direct summand extends by averaging; the annihilator of the
measured invariant image is therefore exactly \(D'[Y]^{A_i}\).
Apply the hereditary row conclusion on this supported
semicut and its invariant output support. Each generator has a
common fixing subgroup mapping onto the complementary field off its bounded
relative paired frame. Under extension by the average the only
possible moved terms are inside the same \(A_i\)-orbits, hence
inside the same \(T^+\)-classes. The Hall quotient and the \GroupClass{}
kernel introduce no additional movement on \(\Lambda\). The
resulting whole row is supported on classes fixed by that
complementary scalar in \(Q\). The omitted frame for this
statement is the initial scalar's omissions, the chosen semicut
mark, and the row's relative frame, completed together in their
actual nested chart.

Here is why the result is the whole \(D'[Y]\), not just one
average. The two-sided ideal in \(\mathbb F_p[R']\) generated by
the averaging idempotents \(e_{A_i}\) has a central idempotent
identity \(e\). As \(A_i\) fixes the \(i\)-summand and preserves
its complementary summands, \(e_{A_i}\) acts as identity on the
\(i\)-dual summand. From \(e e_{A_i}=e_{A_i}\) it follows that
\(e\) acts as identity on the entire dual supported on \(Y\),
and on \(D'[Y]\). Expanding \(e\) in the two-sided ideal shows
that \(D'[Y]\) is the span of the true \(R'\)-translates of these
invariant rows. Each translate has the same class support, since
\(R'\le T\). Start with \(Y=I\). At the next factor use the
\emph{entire} union of classes allowed by the previous frame
conditions and its support subspace of \(D'\). This is invariant
under the next factor because the matrix factors commute on
\(\Lambda\). Their physical lifts need not commute. Thus one
obtains a span by rows with the stated support condition in
every factor. This is a logical span proof, not a separate row
search or a new series of local solves for each factor.

\paragraph{Reduction for spaces with a form.}
Consider one occupied class \(\lambda=T^+y\) and one factor,
and pull its class stabilizer back to \(K_\lambda\le G_\nu\).
Its index is bounded by the orbit of this \emph{one} class,
which is at most the orbit of the original bare addressed \(y\)
in the genuine covering action. The original packet
bound of Section~\ref{short:actual-field-receipt} suffices; there
is no need to bound the cardinality of a set of irrelevant copy
labels. By construction \(K_\lambda\)
contains the full field Levi on the row's residual paired
space. For a space with a form split its hyperbolic half into two nearly
equal parts of sizes \(a,b\). In each of the two opposite linked
packets the free additive rectangle is the full field matrix
space of that size, with its forced transpose or conjugate
transpose partner. Its intersection with \(K_\lambda\) is
invariant under the two independent supported prime special
linear groups already in the Levi. Over \(\mathbb F_p\) the
rectangle is a direct sum of external natural/dual tensors of
dimension \(ab\): the two prime matrix-unit algebras generate
their full endomorphisms (use elementary transvections minus
identity and their products). The partner block is transported
with the same parameter; it adds no independent entry or
restriction on the rectangle. Therefore a proper intersection
has index at least \(p^{ab}\). But the log index bound from
this one original orbit is strictly smaller than \(ab\) in base
\(p\). Indeed the residual half has a fixed positive fraction
of its original supported rank at the trial floor, and that
original rank is \(\gg_A k/\sqrt{x\log_2(2q_\nu)}\), whereas
the log orbit is \(O_A((1+H)k)\). Both whole linked packets
belong to \(K_\lambda\). Together with the Levi the generation
calculation of Lemma~\ref{cm:classical} gives the supported
perfect group preserving the form on the residual space. In even symplectic
type this is the indicated perfect orthogonal group of the
split refinement. In linear type the required supported group
is already the field Levi.

For this factor record projective lines of the omitted basis
vectors and of their matching dual coordinate covectors,
taking the duals to vanish on the residual space. For a factor preserving a form these include both halves of every omitted pair and
the bounded remainder; include the one chosen refinement
in even symplectic type. Using the retained dual alphabet in all
types costs only a constant factor. Let \(F\) be the concatenation
over the factors. Take the full inverse image of its stabilizer in \(Q\)
under the projection from \(\prod_\nu G_\nu\).
The stable term of the derived series maps onto that of the
stabilizer because surjections commute with taking commutator
subgroups. On every specified point or dual line the action
is by a character, trivial on this perfect group. Hence it fixes
the omitted vectors and covectors pointwise and acts on each
residual space, with no off-diagonal map to its complement.
Its residual action is perfect; in quadratic or refinement
type it is inside the indicated derived orthogonal group, and
in unitary type has determinant one. These are exactly groups
proved above to fix the occupied classes. Thus the row is
supported in the literal \(J_F=\{y:L_F\text{ fixes }T^+y\}\),
not a choice of one representative within each orbit.

The one-record omissions and the supported-row allowance give
\(O(1+r_\nu+b_\nu)\) entries per factor, with \(r_\nu\) the
retained semicut-frame bound and \(b_\nu\) the relative
row bound, including the absolute reserve if needed. At the
canonical floor these bounds are smaller than a fixed small
fraction of each original rank. Use one common upper bound
over the real factors and choices in this comparison. Each
entry has log alphabet size \(O(d_\nu\log q_\nu)=O_A(k)\),
including refinements. Thus the log number of enumerated tuples
and their ordered prefixes is
\(O_A(k\sum_\nu(1+r_\nu+b_\nu))\). The polynomial bound on \(t\)
from Section~\ref{short:field-coverage} and the already installed
uniform row radius absorb this in the existing coefficient
population allowance at the same trial floor. These are actual
top-label choices; the proof has not materialized row generators
or added a frame label to every retained record.

We have proved \(D'\subseteq\sum_F D'[J_F]\), and the reverse
inclusion is the literal support definition. Apply this proof
independently on both original homogeneous sides. For each map tried between the two objects at the top level,
transport the prescribed tuple, its \GroupClass{} terminal and the
class criterion to the target. A solution must still satisfy
the remaining conditions. The subsequent
literal subset comparisons retain the same full \(h\) and the
earlier exterior, use the exact projected product of
Lemma~\ref{ex:P}, and return the full kernels and lifts.

\paragraph{The original positions in a translation comparison.}
\label{short:run-local-native-orbit}
Fix a side, a frozen original transitive family, a shared height, and
the literal entering translation comparison on its actual grade. Its
equation index \(y\in I\) is the address of one summand of the original
readout \(d:B\to\bigoplus_{y\in I}M_y\). Count the action on that entire
address, including its genuine moving qualifiers, but not the values of
its whole local maps. This differs from a bare proof packet in
\eqref{short:whole-cover-packet-entropy}: a packet may follow both sides of
several older copied attachments. It is not a summand index of this
readout. The public-image equality of
Section~\ref{short:actual-field-receipt} is on the joint original
\((\nu,h,I,\ldots)\); taking the inverse image of \(R\times1\) and
then reading \(I\) therefore gives exactly the same orbit on each original
\(y\), even when the proof representation has a larger orbit on a lift
of \(y\).

At padded entry each actual addressed position is a vertex of the
retained padded set of allowed maps, with its forced old address and coordinate incidence.
An old bounded decoder or the common parent-axis predicate does not
install another free alphabet of its witnesses. At dense entry an actual
tuple entry is one retained vertex of
Section~\ref{short:dense-addressed-incidence} at
\(k=\widehat k=c_0(t+1)k_q\). Its \(t\) ordered links and original
duplicate qualifiers are part of that same address and the separate
bounded literal incidences. For the selected alphabet size
\(q_{\rm sec}\), the \(q_{\rm sec}^{O(t+1)}\) possible primary
tuple addresses cost \(O_A(k)\) in the logarithm, not
\(O(tk)\) on this scale. Include the original inputs and any
raw occurrence operand used by one incidence; the old unfinished
output equality is not used to identify its address. A retained frozen
path (including its duplicated root and tags) has
\(2^{O_A(k)}\) possibilities: one path endpoint determines its
ancestors, the logarithms of the direction alphabets sum to \(O_A(k)\),
and the tag logarithms add \(O_A(\alpha^{-2})=O_A(k)\) at the trial
floor. A direction or its dual at an indicated actual affine
parent is another one retained operand, not the dual of the entire
coefficient module.

We check which parts of an address may vary in each construction.
\begin{itemize}
\item Literal or attained role restrictions and narrowings keep the
original reference addresses. The old equations and fixed maps may be
read in an auxiliary product, but replacing a predicate by its verified
literal condition is not substitution of its witness tree as arguments.
The single and paired observations keep the original displayed
endpoints. At a prefix merge the active parents are the unreplicated
ancestors of the reference family
(Lemma~\ref{ex:P} and the original degree rule). The next actual
immediate sibling is one additional retained operand. Earlier prefix
values are already prescribed in that individual comparison or follow
from the indicated path; an older role qualifier stays on its own
role. Neither the older qualifier nor the new sibling indexes a new
copy of every old parent. Both fixed-pair and shared-linear calls keep
the common linear reading at \(i\); the offset at \((i,j)\), when read,
is a separate map, not a further free parent.
\item In a marked subset comparison the entire ordered top tuple
and its destination are fixed. The tuple selects a subset of the
original equations indexed by \(I\). It contributes no coordinate
to the address of an individual equation. The next prefix
comparison uses the projected product at a strictly smaller
height. It exposes only the next retained marker. An affine or
stationary sibling comparison uses the prescribed endpoints
and the same fixed prefix.

In a stationary augmented subset comparison the child receives
both the bare anchor and its decorated readings. An earlier
completed augmented product may still move if it remains
unsealed. Even an element acting trivially on a partial exterior
reading may move the anchor. We therefore count the retained
anchor when it is the newly exposed sibling. Once its entire
attachment is specified, the remaining pins of proper children
are fixed relative to that attachment or disappear on return.
This argument requires no global fixation of the earlier
augmented anchors by \(T\), by the Hall subgroup, or by
\(\mathcal R\). A condition that still reads an earlier child
map reads the complete map on its own exterior. Thus the
addresses of new equations need no tuple of all earlier anchors.
\item The central comparison of two shared readings uses the same
\((i,j)\) on each attained elementary grade. The prime-to-\(p\) and
active-kernel packets retain one indicated \(v_i\) as a whole
local-map observation and, where required, the genuine reference
\(u_i\). The indicated isotype is a name in the retained coefficient
action at those roles; the linearly trivial zero is on its original
coefficient slots after imposing the stipulated common linear reading.
No possible value of \(v_i\) is a new bare label. For two already
aligned affine child maps, the tests at all covectors range over that
one original direction alphabet. Fixed evaluations of a general
coefficient module, later prime replay, and the free/virtual
recognition proofs are fixed-role comparisons or proof observations,
not translation calls with independently varying dual-vector or
proof-copy labels. After a completed grade retain its literal equation
on the original roles. A new grade can start its own run
with the same retained role bounds, but does not reset the pending run.
\end{itemize}

Consequently a fixed active \(y\) has a bounded ordered descriptor list
on the original reference family: the actual reference path, its
bounded retained incidence, endpoint or coefficient qualifiers, and the
displayed independent immediate sibling if needed. At a genuinely
separate original second role retain that role as well. Successive
stabilization of these descriptors, conditional on their
earlier destinations, ends inside the bare stabilizer of \(y\).
Each index in that calculation is at most \(2^{C_A k}\) by the retained
alphabets above. The number of factors is absolute: the constructor
adds a displayed immediate role, not the ancestor chains of every still
readable raw witness; a previously completed condition remains a list
of literal tests on its own addresses. Thus
\[
                  \max_{y\in I}\log_2|\mathcal R y|
                          \le C'_A k
\]
at the entrance of every such run, on either homogeneous side.
Indeed, multiply the successive indices along the stabilizer
chain and take logarithms. The number of indices is bounded by
an absolute constant. No independence of those destinations and no bound on the possible
whole maps are required. The auxiliary \(O_A((1+H)k)\) packet
estimate continues to be used for the separate locality and rank
calculations. The same-height children retain just the surviving
original equations, with their stipulated pins and the same original scale and \GroupClass{} reference. Hence the \(\epsilon k\) decrease already
proved for that action is compared to \(C'_A k\), not to the raw
packet bound. A shorter-height prefix, or a new grade after its
complete return, is a new charged comparison rather than a new moving
position in this potential.

\subsection{Progress of the translation recursion}
For a retained position \(y\), let \(v(y)=\log|\mathcal R y|\)
measure its orbit under the full preimage of the defining part,
and let \(w(y)=\log|T^+y|\) measure its orbit under the preimage
of the corresponding \(p\)-core. The first quantity never
increases, by containment of the successive defining parts.
For the second we need a bound only at specified steps. After at
most one initial marked step, a stationary step forces a decrease
in the second quantity. One more marked step, if needed, transfers
the decrease to the first.

After fixing a marked tuple, the vertical group and the old
\(Z\) are still present, since the tuple is a top label.
The new \(R_1\le R\) is normal in the new \GroupClass{}-projection,
and its image in \(Q\) is in the stable term of the derived series fixing
the tuple. It preserves every retained \(T^+y\).
Put \(U=\nu^{-1}((R_1\cap Z)\times1)\) at those fixed
endpoints. On its orbits inside that old \(T^+\)-orbit,
the induced \(R_1\)-action commutes with the \(T^+\)-action,
since \([R_1,Z]\le R_1\cap Z\); the latter action is a
transitive \(p\)-group (the vertical group is in \(U\)).
Its centralizer is a \(p\)-group by semiregularity.
The action of \(R_1\) on the \(U\)-orbits is perfect,
so it is trivial. Thus the \(\mathcal R_1\)-orbit is the
\(U\)-orbit, and as \(R_1\cap Z\le O_p(R_1)\) we get
\(v_1(y)=w_1(y)\le w(y)\). This is simultaneously on
all retained sites.

At stationary entrance \(v=w\). Pin the decorated
\(x^*\). The bare stabilizer in \(\mathcal R\) covers \(Q\).
Apply (L1) on its actual decoration kernels, excluding
\emph{every} selected defining factor as above; the same
stabilizer therefore covers the whole \(Q\). The incoming literal
child's top group in \GroupClass{} is read from the actual decorated-pin preimage,
so it contains the \GroupClass{}-projection of that old decorated
stabilizer before any of the child's new zero equations.
The stable term of the derived series of its image in \GroupClass{}, with
\(p\)-kernel over \(Q\), lies in the new defining residual
by the same high/valuation comparison, so \(R_1\) covers \(Q\).
Then \(O_p(R_1)=R_1\cap Z\), since \(Q\) has no normal
\(p\)-subgroup. Its full indicated preimage in the child
fixes the old decoration, including the extra linear map
before an opposite-characteristic child. Thus on \(J_x^+\)
the definition gives \(w_1(y)\le w(y)-\epsilon k\).
If a marked step is now needed, it restores \(v_2=w_2\le w_1\).
As \(v\) initially is \(O_A(k)\) on retained bare positions,
there are only \(O_A(\alpha^{-2})\) same-height subset
continuations along a path. No orbit-by-orbit solve, fresh domain
or independent scalar test is inserted between these decreases.
These continuations are distinct from the creation of a private
long-list template.

\subsection{When the classical quotient fixes the classes}
\label{short:stationary-pair-physical-interface}
Consider a literal translation grade reached with \(m(B)=1\)
and stationary bare \(T^+\)-orbits. We work before solving
the new subsets. Assume the full hereditary \textup{(R)}/CR
property for the row group measured at this grade, with its
uniform relative reserve. In particular the hypothesis must
cover the supported subgroups, invariant support restrictions,
and permitted local images used below. A result for the
unprojected flat tuple group alone would leave these cases
open. All applications use the scalar and positions of this
comparison.

\emph{The joint image before passing to a Hall subgroup.}
Use the original group defined by the retained relations, or the one actual unwound
presentation of Section~\ref{short:actual-field-receipt} with the
same joint public image. The joint comparison includes the \GroupClass{}-coordinate and other top, the whole designated \(h\), all active
position and actual decorated prefix actions, and the original
coefficient linear action and displacement together. The latter is
the single affine action, not two independent lifts. In that
representation take the inverse images over the genuine pure \(R\) and its
\(p\)-core \(Z\), and at identity on the \emph{whole} \(h\).
Thus the \(T^+\)-orbits and the indicated decorated stabilizer
images, including their effect on second positions, are the true
ones, and the image of \(B\) on the whole displacement is unchanged.
Consequently \(D'\) and the literal \(D_+\) are unchanged.
Neither equality of separate endpoint images nor equality of
separately attainable row values proves equality of the joint images.

Choose \(\Pi^+,L,A\) on this single presentation. The group
for pair width is \(G=C^+L/A\). Whenever a subgroup of \(G\)
requires its original exterior, work with its preimage in
\(C^+L\). The Hall subgroup may move the shared data \(h\)
or the earlier hidden attachments. Thus we cannot impose
\(\ker h\) directly on \(G\). The group fixing all shared
data is \(B\) before passing to the Hall subgroup. For the
homogeneous readout we use \(K=C\cap B\), where
\(C=C^+\cap T\). This choice avoids identifying Hall covers
chosen independently on different presentations.

\emph{Original decorated observations and the coefficient probe.}
In a fixed actual path observe its parent before the next
whole alphabet map. At a stationary parent the marking is
pointwise fixation of its actual carried alphabet, i.e. a
kernel of the local permutation action at the fixed
parent. It is not a diagonal or an equality of two separately
projected maps. If a previous copied equality is a literal
condition, it has already been imposed on its original
product; the marking reads the maps at the resulting
addresses. For a copied parent keep the attachment
and its preceding maps fixed first. A top-only qualifier
uses the actual top action, and a defining-characteristic
child over that prefix has vertical translations. Before
an opposite-characteristic child keep the linear
map determined on the addressed prefix, then its actual
translation. An opposite affine point stabilizer without
this linear reading is not used as a subnormal stabilizer.
These are the observations of Sections~\ref{ex:paths}
and~\ref{ex:state}. Their pin is determined at the stated
top and shared \(h\); a temporary proof marking used below
does not change it.

For current coefficient actions at a fixed decorated slot
there are just the scalar evaluation of a difference
of affine shifts and the actual stationary local sections.
At a covector the contragredient transport cancels the
transport of the direction, so the scalar value is fixed.
The elementary chief, central-discrepancy, and anchored
isotype coefficients are sections (or indicated subquotients)
of the local endpoint actions: fixing those whole
maps centralizes the projected local normal group. This
follows by reading the coefficient on the common reference
in Sections~\ref{short:coefficient-remainder} and~\ref{short:affine-packets}.
A compatible coefficient
witness keeps that first physical coordinate and adds no
new action on this coefficient. Already attained restrictions
and full copied literal sites preserve these factorizations.
The medium-only port has no augmented field call. Neither
new virtual thin outputs nor the older ordered affine point
quotients are reinstated as raw coefficients in this list.
In particular no small \emph{dimension} hypothesis on a
stationary elementary chief section follows from its
retained permutation witness.

If necessary take one more \emph{proof-only} singleton
observation at the fixed decorated slot: the actual stationary
local alphabet map through which its coefficient is read.
The full old field image survives this kernel by
\textup{(L1)} and the original fixed-parent exclusion.
Modulo the vertical image this observation is therefore
trivial. In the stabilizer in \(\Pi^+L\), the image of
the fixing-prefix part of \(\Pi^+\) is Sylow in that
vertical local image, by subnormality. The image of the
entire correcting stabilizer normalizes this local Sylow,
and modulo it is both \(p'\) and an image of the correcting
scalar quotient, which has no nontrivial \(p'\)-quotient.
Consequently this image is a \(p\)-group. The Hall \(A\)
lies in that same fixing-prefix correcting stabilizer: it
fixes the preceding observation. Its image under the
local action map is therefore trivial by coprimality. This is
not a claim about arbitrary \(p'\)-automorphisms of a \(p\)-group. For defining children
use specifically that \(A\le T\) acts at the fixed prefix
by actual translations, not merely that it preserves a
Sylow orbit. For opposite children use the prescribed
linear reading, then the trivial \(p\)-image of the
opposite translation. Thus \(A\) is invisible on the
whole measured coefficient action. The additional local
coefficient probe, if not already one of the original observations, is
not added to \(J_\xi^+\), to the literal pin, or to the
definition of \(B\).

These arguments also show stationarity of the present
coefficient on the stable term of the point stabilizer. Indeed the
actual decorated stabilizer covers the whole scalar and its
stable term of the derived series fixes the coefficient. The latter subgroup
lies in the bare point stabilizer; multiplying it by the
kernel of the scalar inside that stabilizer already covers
the bare stabilizer. Its bare coefficient image is therefore
a \(p\)-group and is killed by the stable term of the derived series. This
stationarity persists under every inherited restriction.
The ordinary small-module calculation is used for the
elementary \emph{orbit directions}, whose total
prime dimension is the log of a bare orbit in base \(p\),
not for the size of a big stationary coefficient alphabet.

\emph{Keeping the whole pair kernel and the earlier scopes.}
The initial dense diagonal orbit, outside the
original star, gives a joint decorated-pair stabilizer
over the full old \(Q\), by
Section~\ref{short:whole-birth-field-pairs}. The Sylow
intersection of the two true subnormal stabilizers gives
one simultaneous correcting map. The \(A\)-fixed coset
correction uses exactly this joint image. Thus the singleton
and pair surjections \textup{(Q5)} hold for \(G\), not just
for a raw envelope \(CH_1\) used later to prove rows.
The full scalar kernel \(P=\ker(G\to S)\) includes the
scalar \(p\)-kernel coming from the actual downstairs
\GroupClass{} lift as well as the image of \(C^+\); the latter
alone is not a substitute in canonical orbits or
coinvariants. Since \(A\) is invisible on the measured
action, the coprime correction on \(\Pi^+\cap B\) gives
\(d(K)=d(B)\) on the whole output.

For a relative increment let \(Z_0\) be its
allowed support, \(Y\subseteq Z_0\) its selected orbit,
and \(H\) its original preserving subgroup over the
indicated supported scalar. Choose the decorated
pin \(\xi\) above a position of first coordinate zero,
so \(H_\xi\le H^0\), the actual origin stabilizer.
Put \(P^0=\ker(H^0\to S_H)\). The old pair assertion
makes \(X=Z_0\setminus J_\xi^+\) stationary in \(H_\xi\),
with the same whole scalar, not a smaller field.
The projection of \(D'[Z_0]\) to \(X\) has kernel
\(D'[Z_0\cap J_\xi^+]\), already killed in the prescribed
increment \(M_{Z_0}\). In particular its
\(H_\xi\cap P^0\)-coinvariants surject as scalar modules
onto \((M_{Z_0})_{P^0}\); these two kernels need not be
equal. For any further invariant support \(X'\subseteq X\)
the source before this projection is exactly
\(D'[(Z_0\setminus X)\cup X']\) by \textup{(Q1)}.
Take the genuine requested subgroup and preserve all
those operands. This is an application of the assumed
hereditary law on ordinary original output supports,
not a request for row generation of an arbitrary
quotient or for a new joint earlier \(C_i\)-witness.
If the actual raw proof uses a minimal \(H_1\) and
\(CH_1\), its resulting fixing subgroups for the individual terms must remain
inside the requested \(H\); do not use that auxiliary
group as the pair cover.

After alignment to a coordinate frame \(C_0\), keep
every position in \(Z_0-Y\). For \(x\in Y\) with its
first reading \(w(x)\) in \(C_0\), use the same
actual single or joint lift above a scalar \(s\) in
the pointwise supported complement of \(C_0\).
Fixing \(x\) forces the full first-coordinate
translation \(w(x)-s w(x)=0\). Thus these true lifts
lie in \(H^0\cap\pi^{-1}(S_{C_0})\) and preserve the
correct original pin or pair, without reapplying a
large-order estimate at reduced rank. Its actual
kernel \(P^0\) is transitive on every exact first
fiber; the relative grade refinement of
Section~\ref{short:relative-grade-actual-mark} deletes
the first moving copy there without adding one.
This drops only the selected count for the pair
induction. The bound \(m_0\) for every other orbit
is inherited for each private call. To compare
cycles use one common coprime family in the true
\(p\)-cover, and joint kernel conjugacy; separate
projective motions are not substituted.

\emph{Cost and actual return.}
With the given uniform row rank \(a\) and original
floor \(D_0\), the private reserve \textup{(Q4)} is
\(F(1+a+D_0)\) with
\(\log F=O_A((m_0+1)\log(2q(m_0+2)))\). The pair
induction adds at most \(O_A((m_0+1)(1+a+d_{m_0}))\)
relative axes. No rank is lost when the actual
decorated pin is chosen; only the inherited
one-line private blocks and coordinate omissions
are counted, and the old heading is charged once.
The original bare-entropy bound and heavy rank give
\(m_0=O_A(x/\sqrt{\log_2(2q)})\), so the extra
logarithmic multiplier is
\(O_A(x\sqrt z+(x/\sqrt z)\log(2+x))\), for
\(z=\log_2(2q)=O_A(x)\). This is already the
original private multiplier. In particular
at \(\log k\ge C_Ax^6\) it is harmless
even multiplying the separate \(k^{2/3}\) admission
floor, since \(F\le k^{1/10}\) and the original
supported rank is \(\gg_A k/\sqrt{xz}\).
The assumed hereditary parameters keep their
original relative reserve. Nothing depends on the number
of values of a whole decoration or the number of
row terms. The first width is obtained at the
same rank floor and the same proof-only visit as
the original \textup{(Q4)--(Q5)} argument.

We now return the preferred lift to the original literal
preimage. We use the nested prime and field covers with their
full paired image, as in Section~\ref{short:prime-return-actual}.
For an earlier comparison whose width was already measured,
the width bound transports only on its entire retained exterior
and original heavy factors. Testing the raw rows over a different
field would require a separate argument.

The subset solver retains the entire shared motion, the literal
\(D_+\), and the terms of \(D/D'\) from earlier comparisons.
It applies the final correction in the common kernel. Even when
the comparison between the two objects fails, the solver returns both homogeneous
answers with their original kernels. This proves the width bound
for the stationary augmented case under the stated hereditary
hypothesis. The proof of that hypothesis and the overall running
time analysis are separate.

\subsection{Returning to the prime field}
Section~\ref{short:physical-q-heredity} supplies the termwise rows on the
marked entry or inside each requested subgroup of the augmented
cover. For the latter use the measured pair call of
Section~\ref{short:stationary-pair-physical-interface} and the
whole-cover width of Section~\ref{short:q-private-width},
not the smaller hereditary raw operating group.

The old-list exclusion is used only above its actual
fresh rank floor. For a fresh field root, \(z=\log_2(2q)\)
and the scalar rank satisfies \(h\gg_A k/\sqrt{xz}\) by
its heavy order test and the classical order bound.
At each strict private count drop the block in
Section~\ref{short:q-private-width} has relative rank at least
\(1/(3q)\). There are at most \(m\) such drops, so the inverse
rank fraction is at most \((3q)^m\), charged separately by its
logarithm. That inverse fraction and the separate multiplicative
coefficient of the private rank reserve (Q4) both fit in the common
bound

\[
 F=\exp O_A((m+1)\log(2q(m+2))),\qquad
 \log F=O_A\bigl(x\sqrt z+(x/\sqrt z)\log(2+x)\bigr).
\]
Here \(m\ll_A x/\sqrt z\) is the measured moving count
at that start. Thus at \(\log k\ge C_Ax^6\), enlarge
the single floor constant so that \(F\) and the separately
charged finite omission bounds are at most \(k^{1/10}\).
After these relative restrictions and separately charged omissions, we
retain rank \(\gg k^{2/3}\). This deduction uses the old
tested sizes and the proved restriction recurrence; it
does not validate the recurrence on an unguarded set of allowed maps.
Later comparisons on smaller already inherited supports
use inherited old-label fixation, not a new application of
this rank or valuation test.

\paragraph{Changing the lift in the original group.}
\label{short:prime-return-actual}
Write \(\Gamma_\circ=\Gamma^\circ\) for the literal
envelope at the step that first imposed these equations, and \(\Gamma\) for
its actual reference with the ordered older tests. The marked case
has \(D_+=D'\); if the defining residual is trivial, no later
test of this type survives containment at this cut. The following
transfer is for the augmented case, on the spaces
\emph{before} merging the star comparisons in Section~\ref{short:extension-assembly}.

First \(M=D'/D_+\) really is a module for \(\Gamma_\circ\).
With \(m\) the linear transport on the raw coefficient
space, \(B=\ker(h|_{\Gamma_\circ})\) is normal,
\(m(B)=1\) on this translation grade, and the affine law gives
\(d(gbg^{-1})=m(g)d(b)\) for \(g\in\Gamma_\circ, b\in B\).
Thus \(d(B)\) and its dual annihilator \(D'\) are invariant.
The original \(T^+=\nu^{-1}(Z\times1)\) is normal: the
defining residual is normal in the \GroupClass{}-projection and
its \(p\)-core is characteristic. Each index in the star sum is
the old bare anchor with its transported decoration, not
an independently selected new value for a whole map. The
original narrowing retains the complete observation at that path,
with its top, actual indicated endpoint and parent. The extra
opposite linear map is determined there by the top and actual
path maps. An envelope map thus gives a true image of this
decorated anchor in the original transported incidence, not
a tuple made from separate images of its maps. Here one uses the
original incidence and the specified decorations carried in the
sharing of Section~\ref{ex:state}. In particular
\(g(T^+)_{x^*}g^{-1}=(T^+)_{g x^*}\)
and the two orbit sizes in
\[
       |T^+y|/|(T^+)_{x^*}y|
\]
are unchanged under the simultaneous transport of \(x^*,y\).
Consequently the actual star at \(x^*\) goes to the actual star
at the transported anchor. The action on slots and coefficients
is by transported summands, so it carries \(D'[J_x^+]\) to the
corresponding supported space. The original full sum
\(D_+=\sum_x D'[J_x^+]\) is invariant. Neither changing the
anchor representatives by arbitrary independent maps nor
recomputing the stars in a later group would prove this assertion.

For a prescribed later supported scalar take the nested
minimal \GroupClass{} lifts over its field and prime blocks, as in
Section~\ref{short:field-observation-tower}. These are taken on
the \emph{later} actual paired axes before projection, not on a
different block chosen in the older chart. Project through the
retained reference with the same \GroupClass{}-coordinate.
By defining-residual containment this later pure component is
in the earlier \(R\) there.
The intersection of the later defining residual with the old
\(Z\) is a normal \(p\)-group in the later residual, so lies in
its own \(p\)-core and maps trivially to both tested scalars.
The images of the nested minimal \GroupClass{} lifts in the old
\(Q=R/Z\) are therefore minimal over the \emph{same} field and
prime scalars: a proper covering image would have a proper
covering inverse image in its original minimal lift.
In this paragraph let \(L_q^0\) and \(S_0\le L_q^0\) be
these precise downstairs images. They retain the scalar maps
to \(S_q\) and \(S_p=\operatorname{SL}_h(p)\).
One can obtain them from the later \GroupClass{} pair using
the full preimages \(A_q,A_p\) and the indicated minimal
subgroups there. This argument neither identifies the two
quotients by their \(p\)-cores nor imposes a standard position
for the later block inside an earlier natural chart.

Let \(\pi_b:\mathcal R\to Q=\mathcal R/T^+\) be the
original quotient, and take \(\pi_b^{-1}(L_q^0)\)
inside \(\Gamma_\circ\).

\subsection{Measuring a later field action}
\label{short:later-field-remeasure}
The old affine point hypothesis in Proposition~\ref{rate:mixedmedium}
is requested only for an actual later defining factor exceeding
\(M_*=C_{\rm test}\alpha^2k^2\) in the original aligned \GroupClass{}-projection, before discarding its genuine coordinates. The slot
companion keeps this same pure heavy part at that cutoff. The
medium-only and medium-marginal singleton calls ask for no such
affine point input. In the literal singleton take the actual
nested pair of Lemma~\ref{rate:qphysical} on the selected
factor's own later natural chart, with \(h'\ge d'/4\) before
relative restrictions (and the paired axes). If
\(q'\) is its field and \(z'=\log_2(2q')\), then
\[
 d'\log q'=O_A(k),\qquad d'^2\log q'>M_*,\qquad
 h'\gg_A k/\sqrt{xz'},\qquad z'=O_A(x).
\]
The first estimate uses the bound on the degree of the
original action. The second is the heavy-factor test. For
the third, take a square root in the second estimate and use
that the chosen block retains at least a quarter of the rank.
For the fourth, divide the square of the first bound by the
lower bound from the second, using the intermediate threshold
of order \(k^2/x\).
In particular this is a fresh heavy entrance, with rank far
above \(k^{2/3}\) at the canonical floor. A small relative
support in its subsequent proof is not another first entrance.
A supported prime block first specified at an arbitrary smaller
rank would not be covered by this argument.

For this return use the \emph{full inverse image} of the actual
projected later \(L_q^0\) in the old literal envelope
\(\Gamma_\circ\), together with its scalar map to the later
field block. If using the unwound representation take the same
inverse image in its certified joint public action; keep all
required old full exteriors and the respective actual old
reference projections. Do not inherit a natural module over the
original field onto different field coordinates, even if the
orders of the fields happen to agree. Instead, on the same
original old records use the whole-cover bound
\eqref{short:whole-cover-packet-entropy} on this actual
preserving preimage, at the original scale for the logarithm of the bare orbit: the
earlier observations, carried paths and role alphabets
are those of Sections~\ref{short:actual-field-receipt} and
\ref{ph:main}. They have not become an independent family
of arbitrary output vectors or choices of whole maps. Apply
the initial small-index and thin-grade calculation at \(h'\),
now over \(q'\), to the elementary orbit grades of the
true later field kernel. Their total prime dimension is bounded
by the original bare log orbit divided by \(\log p\); this lies
below the quadratic small-representation threshold at \(h'\).
Every \(q'\)-moving constituent uses one additive natural or dual field
module, so the one-record heading and moving allowance is
\(O_A((1+H)k/(h'\log q'))=O_A(x/\sqrt{z'})\).
This is the initial calculation on raw records, not a
small-dimension assertion for a global annihilator. Use the
originally stationary whole coefficient maps at their
parents. An earlier off-mark coefficient assertion is used only
through a projection preserving its indicated whole
old off-mark support and full preimage. It does not imply
fresh stationarity on unrelated axes. An older output with only
a thinness result is not installed as a stationary raw coefficient.
When the retained raw system carries an earlier sealed marked
boundary, Section~\ref{sec:earlier-coefficients}
gives the original coefficient operators, and
Section~\ref{short:earlier-whole-output-replay} identifies
its joint parent/child preimage. These do not remeasure
that marked comparison as an augmented one. The measured current
augmented raw output itself uses its original
Lemma~\ref{rate:qphysical} observations.

Likewise apply the fixed-parent observations of
Lemma~\ref{rate:qphysical} at this fresh later rank in their
original order, retaining the preceding kernels and the
opposite-characteristic readings on their real retained maps.
The stationary order and opposite-characteristic valuation
margins are evaluated at the new full field/prime entrance.
Only inside this same supported chart do subsequent restrictions
inherit the calculated grades and fixed observations. The actual
pair coverage is a separate input from
Section~\ref{short:whole-birth-field-pairs}: the pair stabilizer
covers full old \(Q\) at the original threshold, and its full
inverse image over the indicated later image gives the needed
later coverage on the very same retained original incidences.
Choose the actual Sylow and the fresh minimal \(L\) by (L2) in
this exact inverse image, before restricting to \(S_0\). Use
the proved prefix and simultaneous Sylow/Hall corrections on
that measured cover with its full scalar kernel. The fresh
thinness calculation does not replace the old pair test, and
we do not recompute any star or reapply its original threshold in
a smaller subgroup. The completed history here is the archive
strictly before the comparison under consideration, with its
group taken before the merge. A later singleton preserving this
action can occur while the remainder of that comparison is open.
Its own new zero condition is then still pending.
On the system of previously completed comparisons apply
Section~\ref{short:physical-q-heredity} to this remeasured
Hall/raw system and Section~\ref{short:q-private-width} to its
whole augmented cover. This supplies the relative (R)/CR law
and the width on the same literal \(M=D'/D_+\), now with the
measured \(q'\) parameters. The relative allowances
saved at an earlier comparison are uniform over these legitimate
later field entrances. This recheck of the analytic supply
neither materializes preferred field proof covers in the solver
nor installs a new level of private witnesses. The later actual prime
comparison and the ordered old domains still keep all their
real projections.

Restrict
the preferred field lift \(L\) to the preimage of \(S_0\) and
minimize over \(S_p\), obtaining \(L_p\) over \(S_0\).
The image of \(L_p\) paired on \((M,S_0)\) has \(p\)-kernel
over \(S_p\): the Hall subgroup of the field scalar kernel
is invisible on the measured action and on the top. The tested
odd \(3\)- or \(5\)-cycles coprime to \(p\) are the very
same \(0,1\) matrices in the two scalars, also on the paired
half. Their lifts in the paired \(p\)-cover are conjugate over
the cycle group by Schur--Zassenhaus. The whole measured field
width therefore bounds these same prime characters. If the
preferred lift was made in the proof presentation, retain its
\emph{paired image} there. It is this joint image on
\((M,S_0)\) that has a preimage in the original
literal envelope by Section~\ref{short:actual-field-receipt}.

Now put \(G_\circ=\pi_b^{-1}(S_0)\le\Gamma_\circ\).
The kernel of \(G_\circ\to S_0\) is \(T^+\), vertical-small
by Lemma~\ref{rate:qkernel} and its \(p\)-group extension
over \(T\); it excludes the tested prime simple section by
Lemma~\ref{rate:qphysical}. The paired map on \((M,S_0)\)
is a map of \(G_\circ\). Take the full inverse image of the
preferred paired subgroup \emph{in \(G_\circ\)} and take a
minimal lift over \(S_0\) there. Its paired image is a
subgroup of the preferred paired image, so has the
\(p\)-kernel property, and the bound follows on its coprime
cycle lifts by the same conjugacy. This lift need not be in
\(\Gamma\), and need not fix the subsequently attained affine
point. This step uses only the original linear module \(M\)
on the unreplicated output slots; its log dimension is within the degree bound
and the prime order and valuation margins are those of
Section~\ref{short:prime-transfer}.

In the later attained product, before forgetting the designated
old reference, take the compatible field-first lift and its nested
prime lift \(U\) of Section~\ref{short:compatible-field-prime-pair}.
The same retained \GroupClass{}-projection is used throughout.
The projected \(U\) is in \(G_\circ\) and covers
\(S_0\): on a genuinely fixed extra old stationary reading this
is by inclusion in the field lift, not by a prime-size comparison.
Each nontrivial quotient of that image has the selected
prime simple section, since \(U\) is minimal over the scalar;
hence no such quotient is a section of \(T^+\).
Apply Section~\ref{short:prime-transfer} in \(G_\circ\),
between the preferred lift there and this projected
\(U\).
The kernel statement holds also when paired with the original
later \GroupClass{} prime cover: the latter's kernel over \(S_p\)
is a \(p\)-group, so the kernel of the simultaneous pairing is
a subgroup of a product of the two \(p\)-kernels. No
preferred paired image was pulled back through the old affine point
predicates, and no \GroupClass{} medium factor is removed to make a
small kernel.

For \(D/D'\) use this same later \(U\) on the
archived true reference and its original ordered domains of
Section~\ref{short:ordered-clause-inheritance}, applying the earlier
change-of-lift comparisons there. In particular those
predicates are not tested on \(G_\circ\) or on its extra raw
origins. Combine the two terms under \(U\) in
\[
        0\longrightarrow D'/D_+\longrightarrow D/D_+
          \longrightarrow D/D'\longrightarrow 0.
\]
The kernel on the linear flag is unipotent, and the
two paired kernels over the same scalar are \(p\)-groups.
On the coprime cycles the sequence is exact on character spaces,
so the support bound is the maximum of the two bounds.
The quotient comparison does not change the prescribed \(h\):
perform the genuine \(A_0\) correction on that original fiber
and return the full preimages and homogeneous kernels.
The transferred test is precisely the previous-weight requirement
of the defining-only dispatch. It does not require \emph{each}
prime lift itself to extend to the field, or any full-field
action on a prime-only analytic star.

\subsection{Cost along a chain of completed comparisons}
The dispatch has only the trivial, moving and augmented cases
above. Each earlier comparison supplying a previously installed
sealed private predicate was a literal marked comparison on the
same retained alphabet. Old augmented products remain literal;
they do not enter the sequence of sealed predicates. The boundary
induction and the top containment
argument apply to every such producer. A later regular comparison
may ask old private kernels again, but only in their original
system before the zero test over their full exterior; it does not ask
them to recognize a younger predicate. At a partial prefix the
tree keeps the retained immediate sibling and separate whole maps.
Only completion of a genuinely new marked projection installs
a long-list product for another test; that use has strictly
shorter shared height. Bounded ordinary/affine substeps at a
height have bounded multiplicity. Nested same-height star/subset
continuations of one run and the sequential completed grades of
long central series have only their actual charged continuation
costs. A completed child product is formed at the merge, whose
prefix equalities have strictly shorter shared height. Neither a
same-height cut nor a new coefficient grade opens a new shared level. The
shared retained path bound is \(H=O_A(1/\alpha)=O_A(\sqrt x)\).
In the physical depth refinement a moving defining-field
direction uses at least \(h'\log q\) bits at retained rank
\(h'\ge h/2\), and these elementary levels charge the original
direction logarithms on one path, of sum \(O_A(k)\). The
different frozen children at a height use the same direction
size; run those path cuts in parallel on the tuple.
An unfrozen map is read in parent order, not as an extra
transitive path. This is why a long list \(F\) changes the
complete prescription but not the number of serial field
directions.

At its retained entrance write \(z=\log_2(2q)\).
The high order margin \(\alpha\asymp x^{-1/2}\) gives
\(h\ge c_A k/\sqrt{xz}\) and \(z\le C_Ax\). The original bounded packet bound and the field grades
give \(K_q=O_A(x/\sqrt z)\), used before smaller restrictions.
Use the cone cutoff and update cost at the measured
visit as in Section~\ref{short:ledger}. The independent
opening reserve is given in Section~\ref{short:native-start-ledger}.
The field and rank here are those at this visit, not a
simultaneous label across different producers.

A completed marked comparison is used at a strictly earlier
shared level. The two applications to its private kernel,
generation and extension, use the same earlier rank bound.
Restore the omitted axes and the original ordered list \(F\)
when making these applications. The earlier rank is needed as
soon as its complete affine action has been specified. By
Lemmas~\ref{lem:early-grade} and~\ref{lem:early-test}, if this
occurs by grade \(g_{v,c}\) in the comparison at \(v\), the
logarithm of the factor by which its rank is multiplied is
at most \(C_A x^5(1+g_{v,c})/\sqrt{z_v}\).
Section~\ref{sec:cost-earlier} sums these bounds over a chain
of earlier comparisons. Independent contributions, including
the calculation on the explicit lists in
Appendix~\ref{app:W}, enter as separate initial bounds.

The prefix tables also require space for their copies.
An ordered list of length at most \(u\) in a retained alphabet
of degree at most \(2^{Pk}\)
gives at most \((2^{Pk}+1)^{u+1}(u+1)\) partial choices. At one
node the ordinary product uses disjoint copies of the entering
domain (of degree \(2^{b'k}\)) with a common projection,
not a Cartesian power of that domain for every marker entry.
Thus the normalized log-population bound is
\(O_A(b'+P(1+u)+\log(2+u))\), including a fixed number of actual
paired observations and joins. Each copy is counted even
when several such comparisons use the same rank allowance.
Section~\ref{short:ledger} combines this estimate with the
initial and outer bounds.

\subsection{Initial rank bound for the field comparisons}
\label{short:native-start-ledger}
We first bound the rank required before the repeated visits of
Section~\ref{short:ledger}. In the construction of a supplement
we treat one fixed transitive family at a time. The three bounds
from Appendix~\ref{app:D} concern the log order of the \GroupClass{}
group divided by the square of the scale, the arity of the given
relations, and the log length of the explicit presentation divided
by the scale. For sufficiently large \(x\) each is at most \(z_0=2^{x^5}\).
Fixed powers and sums of at most \(\operatorname{poly}(x,z_0)\)
such terms contribute \(O_A(x^5)\) to the logarithm of the initial
rank bound, since \(\log z_0=x^5\). Bounds used separately at
different positions enter through their maximum. We count the
work at those positions separately. The outer low cut
\(\rho=\Theta(x^{-3})\) and the retained synchronization cut
\(\alpha=\Theta(x^{-1/2})\) have different roles. The latter is
the cutoff for the retained field, tag and duplication path; the
high-order test and the physical cuts are not relaxed.

At a prime-affine tag of tolerance \(u\), a retained
commuting-field type of rank \(m\), field exponent \(f\), and
multiplicity \(b\) satisfies
\(fm^2\log p\gg u^2 k^2\), and occupies
\(v=bfm\log p\) units of genuine direction log size. Its
commutant order has logarithm at most
\[
 b^2 f\log p=v^2/(fm^2\log p)\ll v^2/(u^2k^2).
\]
The equality substitutes the dimension occupied by the type.
The inequality uses the lower bound on its simple image in
the denominator.
The sum of occupied \(v\)'s at one stage is \(O_A(k)\), so the
product of these \emph{actual} commutants has log order
\(O_A(u^{-2})\). Affine translations at these tags and the
extra induced algebra automorphisms obey the same bound:
the latter are inner block maps, permutations among isomorphic
blocks and field automorphisms. In fact the cutoff and
\(fm\log p\le O_A(k)\) give \(m\gg_A u^2k\), \(f\ll_A u^{-2}\)
and \(v\gg_A uk\) (use \(fm^2\log p>cu^2k^2\) and
\(f\log p\ge1\)). Thus there are \(O_A(u^{-1})\) blocks, and
the permutations and field automorphisms cost
\(O_A(u^{-1}\log(2/u))\le O_A(u^{-2})\). In the coordinates of a free \(M\)-orbit, an automorphism
acts on its \(M\)-tag by \(a\mapsto \ell a L^{-1}\),
where both \(\ell\) and the true reference map \(L\) belong to
the same coset modulo \(M\). Thus it is conjugation followed by
right translation by \(\ell L^{-1}\in M\). The number of actual
translations is at most \(|M|\), not the size of an affine
domain. Here \(M\) is the linear kernel commuting
with the high residual, so it embeds in the commutant units
just priced. This does not bound arbitrary auxiliary shifts.

Even adding stage maxima at \(O_A(1/u)\) separate heavy
heights costs \(O_A(u^{-3})\). Hence the genuine \(\alpha\)
schedule pays \(O_A(x^{3/2})\) and the separate singleton medium
retained path of tolerance \(\asymp x^{-1}\) pays \(O_A(x^3)\).
A more accurate static algebraic call is not another height of
this path. The independent free-vector rank threshold is
polynomial in \(1/u\) for the measured retained directions,
rather than exponential in a tag group order; it is the
moving-rank support test of the retained address reduction.
Expanded strings use the auxiliary boundary of
Section~\ref{short:auxiliary-boundary}. This is where the
distinction between an installed coefficient and a retained
tolerance is used.

For the initial prime position bound, set
\(y=\log_2(2p)\) and \(K_0+1\ll_A x^{3/2}/y\); also
\(y\ll_A x\). The true all-ancestor chart bound is
\(\log(2+h)\ll_A(K_0+1)^2y\). The starter parameters have log
\(O_A(\log(2+h)+\log(2+K_0+r_{\rm raw}+\lambda))\);
the factorial comparison at the starter asks for rank
polynomial in \(h+1\), not rank \(h!\).
The masks and joins have log \(O_A((K_0+1)^2y+\log(2+K_0))\).
The independent enumerated separator uses at most \(K_0-1\)
signed columns in a quadratic supported seed, at its
cyclic and basis cuts. Listing the whole separator at startup
costs log at most \(O_A((K_0+1)^3y)\le O_A(x^{9/2})\).
This is deliberately an upper bound even when startup does
not visit every entry; the isolation depth is polynomial in
\(K_0\) and the logarithms of the primitive list bounds.
For a field startup with \(z=\log_2(2q)\) and
\(K_q\ll_A x/\sqrt z\), even the cubic-supported separator
bound gives \(O_A((K_q+1)^4z)\le O_A(x^4)\).
The actual chart, original comparison and flags give
\(O_A(x^{5/2}+\operatorname{polylog} x)\) separately.
The startup compares in the already paid physical supports;
its list population is not an assertion of a field action
on an arbitrary prime-only star.

It follows that \(\log(2+E_{\rm ext})=O_A(x^5)\) for
the initial choices at the two entrances. A rank already used
by a completed comparison is carried from that comparison.
The initial bound enters once in the path calculation of
Section~\ref{sec:cost-earlier}.

\subsection{The quotient contributed by earlier affine equations}
\label{short:ordered-weight}

\paragraph{The earlier domain of the ordered transfer.}
Here keep the original \(\Gamma\), its literal
envelope and the observations used to choose the Sylow
subgroup in Section~\ref{short:field-observation-tower}. If an auxiliary product is used for the field
proof, pull back only this same joint public observation
when identifying those original actions. Its unwound
raw origins and old literal augmented copies are the
structural input to \(CH_1\), (R)/CR and locality:
they are not extra observations of the old ordered
\(D/D'\) calculation. Impose every ordered old clause
on its stated original domain before going to the next;
do not lift it to a new hidden-origin predicate. For
the return project the same later \GroupClass{} prime
lift to the earlier reference and take the
specified earlier full preimage. Use the
common preimage and the old change-of-lift lemma to
combine the measured \(D'/D_+\) width with this
ordered \(D/D'\) contribution. The final correction
is still by the original \(A_0\) in its prescribed
\(h\)-fiber.

Use the one true reference \(\Gamma\) inside its narrowed literal
envelope \(\Gamma^\circ\). Write \(V\le T\) for their genuine top
kernels and \(A_0\le B\) for their shared-identity kernels. At the
current coefficient prime \(p\), take nested Sylow groups
\(\Pi\le\Pi^\circ\) of \(V\le T\), and denote joint observation
action by \(\theta\). Here the observations include the old
decorated slots and their coefficient maps, all required
prefixes/qualifiers, and the active designated shared paths.
Their true single and paired images agree by narrowing.

A decorated stabilizer is subnormal at top identity, by taking
the whole-map kernels and then the translation kernels in path
order. Its Sylow orbit size is therefore the \(p\)-part of its
full orbit size, so the \(\Pi\)- and \(\Pi^\circ\)-orbits agree
on the stated observations. In \(\theta(T)\) the subgroup
preserving all those \(\Pi\)-orbits is a \(p\)-group: at a fixed
preceding marking a whole stationary map is determined by
its full marked image, and an affine translation is determined
by one child image. An automorphism preserving the orbit agrees
there with a projected \(\Pi\)-automorphism. Successive kernels
embed in the products of these \(p\)-images, until the kernel
on all observations is trivial. The orbit preserver contains
the Sylow image \(Q=\theta(\Pi^\circ)\), so equals it.
Consequently \(\mathcal N=N_\Gamma(\Pi)\) normalizes \(Q\).

Impose the old affine point clauses on \(Q\) in their
order: at step \(j\) they act only on the subgroup that has
passed the previous clauses, by the old shared map \(h_j\)
and the old raw linear data. The kernel of all the observations
passes the clauses. Their common restriction in \(Q\) is
\(\theta(\Pi)\): it contains that Sylow image and lies in
\(\theta(V)\). Every intermediate group is normalized by
\(\mathcal N\), which preserves the ordered predicates.

An old clause in characteristic different from \(p\) makes
no drop. The intermediate \(p\)-group has a fixed affine origin
by averaging. The vector to be fixed has a \(\theta(\Pi)\)-fixed
representative in its old raw linear module by coprime
semisimplicity. For each actual raw slot, every \(Q\)-move of
this decorated slot and its coefficient map agrees with a
\(\Pi\)-move, so the representative itself is fixed. This uses
full slot readings, not only the bare orbit of a position.

For an old clause in characteristic \(p\), filter its direction
module by the powers of the augmentation ideal of the
intermediate \(p\)-group. This ideal is nilpotent (induct
using a central subgroup of order \(p\) and \((g-1)^p=0\)),
and the filtration is \(\mathcal N\)-invariant.
Test the point successively modulo these powers. On the
stabilizer of the preceding image, the displacement into the
next elementary grade is a homomorphism, because the
intermediate \(p\)-group acts trivially on that grade.
Its kernel is the next stabilizer. It is equivariant by
conjugation under \(\mathcal N\), since the latter fixes the
old tested point.

Restrict these chains to current shared identity. On this part
of \(Q\) the current displacement is a homomorphism: its
images at the extremes are the affine translation image \(P_B\)
and \(d(A_0)\), from \(\Pi^\circ\cap B\) and \(\Pi\cap A_0\).
For \(B\) one may allow a prime-to-\(p\) linear quotient,
since the affine translation kernel is then the Sylow image;
in the actual translation case \(P_B=d(B)\).
The successive drops of this current image are quotients of
the respective elementary old displacement images, hence
subquotients of the old grades. This gives an
\(\mathcal N\)-invariant filtration of \(P_B/d(A_0)\),
and dually of \(D/D'\), where \(D=d(A_0)^\perp\) and
\(D'=P_B^\perp\).

\paragraph{Induction on the comparison that introduced a clause.}
\label{short:ordered-clause-inheritance}
Fix a later heavy defining factor in its aligned \GroupClass{}-coordinate. Choose its nested field and prime covers before
taking any projection. Throughout the induction we keep the
prime scalar \(S\), its coprime cycle family, and the original
tested slots fixed. We will prove the paired-kernel and support
property for the direction module of each earlier ordered clause
in this invocation.

Two inputs have to be checked where they are used. First, the
transfer in Section~\ref{short:prime-transfer} requires its stated
margins for the prime rank, valuation, module degree, and width.
Second, for an earlier augmented comparison we need the width
bound on its own full measured cover. This is either the bound
in the original field or a fresh bound at the later field
entrance, as in Sections~\ref{short:prime-return-actual}
and~\ref{short:later-field-remeasure}. We take this width bound
and the underlying row theorem as inputs to the induction.

\emph{The two sources of clauses.}
For a translation comparison introduced at \(a\), retain the
reference \(\Gamma_a\), its literal envelope, and the spaces
\(D_a,D'_a,D_{+,a}\) as they were before merging the subsets.
The remaining direction module is \(D_a/D_{+,a}\) restricted
to the attained reference, by
Section~\ref{short:extension-assembly}. For an anchored
\(p\)-coefficient packet with prime-to-\(p\) linear ambiguity,
the remaining direction module is \(D_a/D'_a\). Here
\(D'_a=P_{B,a}^{\perp}\) is the annihilator of the original
packet translation image. In particular \(P_{B,a}\) is measured
before any packet pin or product
(Section~\ref{short:affine-packets}). The active and chief
procedures call these packet or translation comparisons and
return literal conditions. They introduce no further type of
ordered point test.

An ordered clause records one completed affine grade of the
remaining fiber. Once the preceding grades of that fiber have
been imposed, its direction on the clause stabilizer is an
invariant subquotient of the original module, with duality
applied if needed (Section~\ref{short:coefficient-remainder}).
The grade may be complete while the enclosing remainder is
still open. In that case only the grade is available, and
we have no completed projected suffix.

Induct on the step at which each comparison was first formed.
For successive grades of that comparison, restrict the action
on its original module and take the indicated subquotient.
Every condition in the ordered filtration was in force before
the first new point test. It therefore comes from a strictly
earlier comparison. No induction step uses the answer to an
unfinished test of the current remainder.

\emph{Which group acts after projection?}
On a live reference we project within the preserving domain
left by its preceding clauses. For a completed product we take
the joint preimage of the entire recorded shared motion,
including the \GroupClass{}-coordinate, as in Lemma~\ref{ex:P}
and Section~\ref{short:actual-field-receipt}. We take this
projection while the product still retains that reading.
Marginal images and pair images alone do not determine either
projection. Each clause is used only while its original pin
is in force. Of the two projections in Lemma~\ref{ex:P} and
Section~\ref{short:field-observation-tower}, the first thus
applies to a completed grade on a live reference even if its
enclosing remainder is open.

In the later preserving system take the compatible lift \(U\)
of Section~\ref{short:compatible-field-prime-pair} before
forgetting the reference. Project its \GroupClass{} pair to the
compatible earlier reference of
Sections~\ref{short:field-observation-tower}
and~\ref{short:prime-return-actual}. The \GroupClass{}-coordinate
here is the retained \(C_{\rm in}\) action on that reference.
An auxiliary witness may yield a different quotient, which
would not suffice.

Apply the heavy containment and purity test to the full later
defining factor before restricting to its prime block.
If this projection retains earlier stationary readings, handle
them in the observation tower first with the field lift and
then with its nested prime cover. This order avoids comparing
the prime order with the stationary cutoff for the field.
The intersection with the earlier \(p\)-core is a normal
\(p\)-group in the later defining residual and has trivial
scalar image. Hence on a retained coordinate the prime cover
\(S_0\to S\) projects to the cover \(S_{0,a}\) of the same
scalar.

Suppose instead that the projection kills the selected large
component. The image of the residual then satisfies the
vertical smallness bound. By minimality every nontrivial
quotient of \(U\) contains the selected simple section,
so the projected action is trivial. In particular a comparison
with trivial defining residual cannot retain this later heavy
factor at the same inherited cutoff. This argument applies
within one invocation at its original scale. A restart
that discards the old clauses ends the induction for that
invocation.

\emph{The ordered conditions of an earlier comparison.}
For a surviving component let \(E_a\) be the full inverse
image in the original pre-merge \(\Gamma_a\) of the compatible
earlier pure \GroupClass{} cover \(S_{0,a}\). The only noncompact
conditions on this group are those defining \(\Gamma_a\).
Later alignments and point pins restrict the projected lift
\(U_a\). We keep \(E_a\) unchanged, taking no intersection of
\(E_a\) with a newer point stabilizer or with a remainder grade
of the same comparison. Indeed, the projection \(U_a\) lies in
\(E_a\) and covers \(S_{0,a}\), but the preferred lift in \(E_a\)
need not preserve the newer data. The low-kernel comparison
therefore takes place in this pre-merge group. Neither the
auxiliary observation group nor the enlarged literal envelope
can substitute for it. The kernel above the
projected pure \GroupClass{} cover has the original vertical
exclusion, with only the old \(p\)-core in addition,
by Lemmas~\ref{rate:qkernel} and~\ref{rate:qphysical}.
Choose the original \(\Pi_a\) in the vertical kernel of
the original top action. In the whole true pre-merge \(\Gamma_a\)
take the field preimage over the projected \(L_{q,a}^0\)
on the full retained top, retaining that normal vertical kernel.
Let \(\pi_a\) denote that \GroupClass{}/top projection. Its
\(\Pi_a\)-normalizer still covers the whole \(L_{q,a}^0\) by
Frattini. In it choose a minimal field lift \(F_a\); take
\(H_a\) minimal over \(S_{0,a}\) in
\(F_a\cap\pi_a^{-1}(S_{0,a})\), as in
Section~\ref{short:compatible-field-prime-pair}. Then
\(H_a\le E_a\), has the original retained Sylow normalization,
and has the same older fixed-reading compatibility by inclusion
in \(F_a\). This is a proof choice in the true pre-merge group,
not a later point pin or a new Sylow measurement after a
socle grade of the same comparison.

Apply the ordered Sylow/augmentation filtration above at
the original comparison \(a\), restricting to this normalizer. A clause whose
coefficient characteristic differs from \(p\) makes no
drop by the coprime argument on its complete decorated
observation; no \(p\)-module transfer is invoked on it.
The remaining drops of \(D_a/D'_a\) are invariant
subquotients of the older clause modules. Apply the
induction to the projections of \(H_a\) on those earlier
true references and their ordered domains. The same
compatibility checks apply to this preferred lift since it
lies in the true preserving group. Every
nontrivial quotient of this lift contains the selected scalar
section. Consequently \(H_a\) has the required property on the
filtration of \(D_a/D'_a\). For precision, pair all layer
actions with \(S_{0,a}\); the kernel over \(S\) in this
simultaneous image is a subgroup of a product of \(p\)-groups.
The remaining flag kernel is unipotent. On a coprime lift
of the same cycle family, character-space exactness takes
the maximum of the layer support bounds. In the paired image
the lifts are conjugate over the cycles by Schur--Zassenhaus. There is
no requirement to use independent old cycle actions.
With no earlier clauses there are no drops and
\(D_a/D'_a=0\). Use Section~\ref{short:prime-transfer}
in \(E_a\) to transfer from \(H_a\) to the actual
\(U_a\); no nontrivial quotient of \(U_a\) can occur as a
section of the same vertical kernel.

\emph{From the original comparison to the grade under test.}
In a marked translation comparison the other term
\(D'_a/D_{+,a}\) is zero by the measured marked support
sum, which is an equality of the frozen subspaces. Do
not use any augmented pair condition there, even after a
change to a genuinely later field. In an augmented comparison
use the original incidence relation and its full pair
property through the later preserving preimage:
use the already measured width only on the actual
inherited chart and the same stipulated cycle action.
Otherwise apply Section~\ref{short:later-field-remeasure}
at the later heavy entrance, not at a smaller
arbitrary prime mask. Transfer this term in the
original envelope by Section~\ref{short:prime-return-actual}.
It is the \emph{same} \(U_a\) as for the ordered term.
The sequence
\[
  0\longrightarrow D'_a/D_{+,a}\longrightarrow D_a/D_{+,a}
      \longrightarrow D_a/D'_a\longrightarrow0
\]
therefore gives the paired \(p\)-kernel and the maximum
support bound on the original module. For the prime-to-\(p\)
linear packet only \(D_a/D'_a\) is needed. Restrict to
the projected lift and take the invariant clause
subquotient. Pairing back with the original later \GroupClass{}
cover does not add a non-\(p\) kernel: over \(S\) this
kernel embeds in the product of the earlier paired
\(p\)-kernel and the later \GroupClass{} \(p\)-kernel. The
coprime cycle families still map to the same prescribed
cycles of \(S\). This establishes the claimed property at
each clause, not an assertion about the full permutation
action of its hidden witnesses.

At the current ordered return, let \(E_*\) be the full preimage
in the original true pre-merge reference \(\Gamma\) of the same
projected pure prime cover \(S_0\). Keep its original defining
conditions only, and its full \GroupClass{}/top projection.
In the corresponding true full-field preimage of \(L_q^0\), the
original true vertical group \(V\) is normal and contained in
the top kernel. Its \(\Pi\)-normalizer covers that whole field
projection by Frattini. Choose a preferred minimal field lift
there and then \(H_*\) over \(S_0\) inside it, as in
Section~\ref{short:compatible-field-prime-pair}. These are
proof choices over the original data, not a normalizer
inside a newer pinned comparison. In particular \(H_*\le E_*\)
still normalizes \(\Pi\), and its earlier projections
satisfy the induction just proved.

The displayed ordered filtration now gives the paired-kernel and
support property on \(D/D'\) under \(H_*\).
Apply Section~\ref{short:prime-transfer} in \(E_*\) to the
actual projected \(U\) already chosen in the later preserving
product. It covers the same \(S_0\) and is not required to
normalize the old \(\Pi\). The kernel over this pure cover has the
same retained vertical exclusion, including its old
\(p\)-core. No nontrivial quotient of the projected \(U\) is a
section of that kernel by minimality over the scalar. This
transfers the property to the actual \(U\), under which both
terms are combined. All modules are on the original
unreplicated coefficient slots with the stated retained
valuation and width margins, not on the auxiliary
copy alphabet. The bounds from the earlier comparison are taken
uniformly over the supported legitimate field entrances
specified above. The argument takes their maximum,
makes no extra zero or recognition call, and does not
install a new shared level.

For the final affine fiber combine it with the field's
\(D'/D_+\) term under the same later lift, using
Section~\ref{short:prime-return-actual} for that term. No
old affine point clause has been evaluated on a larger domain,
converted into independent local predicates, or extended to
a new action on a prime-only star.

\section{Compatible lifts for the field action}
\label{app:P}\label{short:cone-cohomology}

In Appendices~\ref{app:P} and~\ref{app:Q} we choose lifts
that agree when one system of fixed vectors and covectors
extends another. A node records the prescribed map on a frame.
Its predecessors record the maps on the smaller frames to
which it restricts. We call the resulting family of nodes a \emph{cone}. The
difficulty is already present with two predecessors. A lift
that agrees with one predecessor can differ from the lift required
by the other by a kernel element. The question is whether these
differences can be removed simultaneously, subject to the choices
on all smaller frames. We first make the choices in finite
quotients and then prove the compatibility required in the free
groups. Appendix~\ref{app:Q} bounds the number of successive
choices.

Let \(F=\mathbb F_q\), \(q=p^f\), \(W=F^n\), and \(S=\SL_n(q)\)
on the field axes. The retained cone reserve leaves
\(n\ge30\) on each genuine middle, including after the local
block and nested marks of Section~\ref{short:cone-common-chart}.
Thus \(H^1(S,D)=H^2(S,D)=0\) for \(D=\mathbb F_p,W,W^*\)
viewed as prime-additive modules. For \(H^1\) apply
\eqref{short:hom-quotient} with source \(\mathbb F_p\) and
\(Y=0\). For \(H^2\) with trivial coefficients use stable
integral central closedness of \(\SL_n(q)\)
\cite[Section~7, Corollary~2 after the elementary matrix presentation]{Steinberg}.
With natural coefficients
the degree-two row of Bell's Table~I for \(\Lambda^1 W\)
has no exception at this rank:
\cite[Table~I and Theorem~4.1]{short:BellI} treats \(q>2\);
\cite[Theorem~3.1]{short:BellII} proves the \(q=2\) part
of the same table. For the natural row the exceptional pairs
are \((2,2^a)\) with \(a\ge3\), \((3,3^a)\) with \(a\ge1\),
and \((3,5),(3,2),(4,2),(5,2)\); none occurs on these supports.
The underlying additive module has the same group cochains
and differential. Twisting by inverse
transpose gives the dual vanishing. These vanishing statements
split the indicated scalar extensions; they do not replace the
opposite-root commutator or the retained output below.

\subsection{Splitting the two extensions of ordinary stabilizers}
\label{short:cone-fixer-extensions}
Remove the fixed nondegenerately paired summand. On the
remaining space, let \(X\) be the fixed subspace of vectors,
\(Z^*\) the fixed subspace of covectors, and \(W\) the
complementary middle block. In coordinates ordered as \(X,W,Z\),
the pointwise stabilizer acts through \(S\) on the middle
block. The two adjacent blocks of its unipotent radical and
the central block are
\[
     U_-=\operatorname{Hom}_F(W,X),\qquad
     U_+=\operatorname{Hom}_F(Z,W),\qquad
     Z_c=\operatorname{Hom}_F(Z,X).
\]
These spaces specify the domains and ranges of the free
off-diagonal entries. Taking the commutator of elementary
matrices in the two adjacent blocks, in the indicated order,
gives matrix multiplication \(U_-\times U_+\to Z_c\).

We prove that the following two extensions of this stabilizer
split. The first has a central elementary abelian \(p\)-group
as kernel. In the second the kernel is one copy of the
natural module or its dual, with scalars restricted to the
prime field and trivial action of the unipotent radical.
The second extension arises in the comparison of distinct
parents. Splitting these extensions suffices for that step,
without any splitting assertion for the original covering group.

Two preliminary facts give a uniform proof. There is no
equivariant map, bilinear over the prime field, from two moving simple modules into
a moving constituent. For inputs of the same sign, the joint stabilizer of two
independent vectors fixes just their field span in that sign and
nothing of the other sign. An equivariant value in the span is
\(a v+b w\) with fixed field coefficients (the scalar is transitive
on the independent pairs); additivity using a third independent
vector kills both. Dependent pairs follow by adding a spare.
For opposite inputs, the natural-sign output at nonzero
\(w,\lambda\) has form \(c_t w\), \(t=\lambda(w)\), by the same
paired pointwise stabilizer argument. Test two independent vectors
with arbitrary prescribed \(\lambda\)-values \(t,t'\): additivity
gives \(c_t=c_{t'}=c_{t+t'}\). Then additivity in the covector
kills that constant. Duality proves the other sign. The
pointwise fixed spaces and transitivity used here follow by
completing the displayed vector and covector columns with a
spare determinant axis. In a static target the only possible
pairing of two moving constituents is between opposite signs, and has
form \(\psi(\lambda(w))\) for \emph{additive}
\(\psi:F^+\to D\). Indeed trace identifies the prime dual
of the natural with its \(F\)-dual, its endomorphism ring
is \(F\), and this dual description shows that the
coinvariant tensor maps isomorphically to \(F^+\) by
evaluation. All these facts are prime-additive; the static
target need not be an \(F\)-space.

The second fact is that the additive natural and dual of \(S\)
have no lift to a free \(\mathbb Z/p^2\)-module at these ranks.
For the prime natural, Sah's nonsplitting theorem
\cite[\S II, Theorem~7]{short:SahSplit} concerns the actual
reduction \(\SL_n(\mathbb Z/p^2)\to\SL_n(\mathbb F_p)\),
with no exception at \(n\ge4\). A lift to \(\GL_n\) would
also have determinant one because the prime scalar is perfect,
so would split that reduction. For the field natural restrict
to the copy \(\SL_n(\mathbb F_p)\) on the chosen actual field
axes. The additive representation is a direct sum of \(f\)
prime naturals, using a prime basis of \(F\). Lift a basis
respecting these summands. Every off-diagonal block of a lifted
matrix is divisible by \(p\), so in products the diagonal
blocks multiply without cross terms modulo \(p^2\). Each
diagonal block would then give the forbidden prime lift.
Taking inverse transpose also excludes a lift of the dual.

Now let \(E\) be either extension with elementary kernel
\(D\), trivial or one moving constituent. Split over \(S\) by the
cohomology just proved. In the preimage of either
same-sign root family the commutator is bilinear into
\(D\) (the radical acts trivially), so is zero by the
first fact in both coefficient cases. Its \(p\)-power is
a well-defined equivariant additive map to \(D\).
For trivial \(D\) it vanishes by irreducibility.
For moving \(D\), if nonzero, restrict to a simple
summand of that root family on which it is an
isomorphism to \(D\). Its abelian preimage would be
free of rank \(\dim_{\mathbb F_p}D\) over \(\mathbb Z/p^2\):
it is killed by \(p^2\), its \(p\)-image has size
\(|D|\), and the entire group has size \(|D|^2\).
The split \(S\)-action would lift the additive natural
or dual, ruled out above. Thus these preimages are
elementary, and they split \(S\)-linearly using the
vanishing of \(H^1(S,\operatorname{Hom}(U_\pm,D))\)
from the signed Hom calculation
\eqref{short:hom-quotient} on the prime-additive summands.

To see centrality of the lifted central coordinates in the
radical, represent an individual prescribed field value
in \(Z_c\) by one genuine pair of opposite roots with
that pairing and whose two elements both commute with
a specified additional elementary root downstairs.
For an additional covector root choose the vector in its
kernel and choose the first covector to give the requested
pairing; for an additional vector root use the dual
choice. There is a spare dimension and this works for
\emph{each} additional root without varying the specified
field value. The two lifts commute with that additional
lift modulo \(D\), which is central in the radical
preimage. Their commutator therefore commutes with the
additional lift. Every lift of the same central
coordinate differs from it by \(D\), and the radical
is generated by the two root families. Thus the full
\(Z_c\)-preimage is central in the radical preimage.

Opposite commutators are now prime-bilinear and have
order dividing \(p\). They and \(D\) span the elementary
\(Z_c\)-preimage, since the actual pairings span \(Z_c\).
This preimage splits as an \(S\)-module by
\(H^1(S,D)=0\). In the moving case the moving component
of the commutators is zero by the first fact.
In the trivial case their additive pairings produce
sections on the individual central \(F\)-coordinates:
their projection onto that coordinate is exactly its
full field value, and is zero on the other coordinates.
Thus the chosen root sections and the lifted
central coordinates satisfy exactly the original root
multiplication; the ordered normal form gives the
section of the radical. Together with the split scalar
this gives the section of the stabilizer. For a general
perfect central \(p\)-cover, reduce its central kernel
modulo \(p\); splitting an extension with this
nonzero elementary kernel would contradict perfection,
so the central kernel is trivial.

This supplies the two splitting inputs on the
ordinary stabilizer. For two parents one still
needs their relative atoms, Frattini comparison and
common normalizer; no conclusion about those collections
is inferred from a splitting of one quotient.

\subsection{A uniform bound on commutator height at the boundary}
\label{short:cone-gauge}

We prove that a correction exists in a single ordinary free
lift. The algorithm need not store its words. We use one
threshold on the number of leaves and one bound on binary
tree height throughout the boundary construction. First we
make the finite corrections simultaneously for all bases.
We then solve the compatibility conditions in the free group.

\paragraph{Input and output.}
At a formal node \(D\) use the immediate ancestors \(E_i\),
\(i\in I\), \(|I|=M\). Use the homogeneous tuple group
on the original shared root, with every required child ratio
and entire selected zero family. Denote by \(K_E\) its subgroup
with every coordinate in \(E\). The normal chart at
\(D\) gives one common finite normalizer subgroup \(S_D\)
and normals \(B_i\le K_{E_i}\) inside it. For each actual
spanning basis \(P\) of its join, with \(|P|\le K+1\), the
finite tuple supply has the form
\[
     W_\eta(K_{\bigvee_{i\in P}E_i})\le\prod_{i\in P} B_i ,
     \qquad W_\eta(X)=\gamma_\eta(X''),
     \qquad \eta\le \operatorname{poly}(K+j+1).
     \tag{F}\label{short:cone-finite-gauge}
\]
Here \(j\) is the old-tree height; it is not the
number of its labels. Both singleton and pair bases are
allowed, and the \(\eta\) is enlarged uniformly. The
closures on the labels are the actual formal join closures,
and have strict height at most \(K+1\); every spanning set
contains a basis of at most \(K+1\) elements.
The statement below uses (F) as the finite theorem on the
true chart, not as a claim about arbitrary finite groups.

Fix one ordinary free epimorphism onto the original tuple
group for the entire correction and use tildes for full
preimages. The usual inverse-image rule puts
\(W_\eta(\widetilde K_{\vee P})\) inside
\(\prod_{i\in P}\widetilde B_i\), since its \emph{image} is in
the displayed product and the preimage kernel belongs
to each factor. In general \(W_\eta(\widetilde K)\) is not
the full inverse image of \(W_\eta(K)\).
The common ambient \(\widetilde S_D\) is free by
Nielsen--Schreier.

\paragraph{Two counting properties of bracket trees.}
For a subgroup \(X\), use full binary bracket trees with
every leaf an entry from \(X\); at an internal vertex put
the subgroup commutator of its two child groups. For a
positive integer \(N\) and fixed integer height \(b\ge1\),
let \(D^b_N(X)\) be the subgroup generated by these bracket
groups for trees of at least \(N\) leaves and height at
most \(b\). These are characteristic monotone operations,
decreasing in \(N\), and commute with epimorphisms. A
tree pruned by retaining a nonempty list of leaves, discarding
empty branches and suppressing unary vertices, gives a
containing bracket group on \(X\): use \([H,X]\le H\) for
each characteristic child group \(H\) when the other branch
is discarded, and monotonicity when both remain. One can
therefore prune \emph{before} substituting the resulting
packet groups into a common host. No normalization of that
host by the original \(X\) is being asserted.

For a leaf threshold \(u\), the inclusion-minimal rooted
subtrees of weight at least \(u\) are disjoint and each
has fewer than \(2u\) leaves. If there are \(t>0\) of them,
every other leaf belongs to a sibling subtree attached
to one of their root paths. There are at most \(tb\)
such sibling subtrees, each of fewer than \(u\) leaves;
otherwise it would contain another minimal one. Thus
weight at least \((b+2)u s\) guarantees at least \(s\)
such subtrees, including \(s=1\). In particular a tree with \(b+2\) leaves has a
vertex with both children nonleaves (otherwise it is a
caterpillar of at most \(b+1\) leaves). Its bracket group
is in \(X''\). Put
\[
                         u_0=\eta(b+2)^2 .
\]
A tree of at least \(u_0\) leaves contains \(\eta\) disjoint
subtrees of weight at least \(b+2\). Their compressed upper
tree has \(\eta\) leaves. After pruning and substituting
the packet groups, it gives a subgroup of
\(\gamma_\eta(X'')\), by
\([\gamma_a,\gamma_c]\le\gamma_{a+c}\).
In particular \(D^b_{u_0}(X)\le W_\eta(X)\).

The second fact comes from coloring leaves by \(m\) normal
factors \(C_i\) of a common host. Expand a bracket group on
\(\prod C_i\) as a product of its mixed brackets: at each
fork the ordinary commutator identity for two products of
normal subgroups applies in the common host. A mixed group
is contained in the bracket formed by retaining just one
of its nonempty colors, using normality of all that color's
bracket groups in the host to discard the other branches.
In particular a tree with \(mN\) leaves and height at most \(b\)
on the product gives a group inside
\(\prod_iD^b_N(C_i)\). This is a subgroup calculation, not
an assignment of colors to the entries of one specially
chosen commutator word.

\paragraph{A single scalar threshold per stage.}
Put \(m=\max(2,K+1)\). Choose a uniform power-of-two integer
\(\ell\) with
\(\log_2\ell\ge K+12+\lceil\log_2(2+M)\rceil\)
for every boundary. It is the length of one
lower-central operation, not a size of a data structure.
Set \(N_0=1\), \(N'_s=(b+2)m u_0 N_s\) and
\(N_{s+1}=(b+2)\ell N'_s\). Write
\(\Psi_s=D^b_{N_s}\) and \(Y_s=D^b_{N'_s}\).
The two counting facts prove the whole stage rule:
\[
 \begin{split}
 W_\eta(X)\le\prod_{i=1}^a C_i,\quad
  a\le m,\quad C_i\triangleleft S
     &\ \Longrightarrow\
 Y_s(X)\le\prod_i\Psi_s(C_i),\\
 \Psi_{s+1}(X)&\le\gamma_\ell(Y_s(X)).
 \end{split}
 \tag{G}\label{short:cone-gauge-step}
\]
For the first line, pack at least \(mN_s\) disjoint
\(u_0\)-subtrees, prune to their upper tree and then expand
using the normal product. At least one color has
\(N_s\) leaves. For the second line pack \(\ell\)
subtrees at threshold \(N'_s\). This proves (G) with one
fixed \(Y_s(X)\) for \emph{every} valid factorization
in the first line. The \(N_s\) increase, so all gauges
descend. A complete binary tree of height \(b\) contains
\(2^b\) leaves and realizes \(X^{[b]}\). Here
\[
      N_\tau=\bigl(\ell\,m\,\eta(b+2)^4\bigr)^\tau.
\]
Consequently \(X^{[b]}\le\Psi_\tau(X)\) whenever
\(2^b\ge N_\tau\). An absolute multiple of
\(\tau(1+\log_2\ell+\log_2 m+\log_2(2+\eta)
+\log_2(2+\tau))\), rounded up, suffices: the extra
\(\log_2(b+2)\) on the right of the condition grows
only logarithmically with this multiple. This is the
only counting of retained commutator trees needed.

\paragraph{Exactification and one simultaneous boundary.}
At receiving level \(s\) put \(M_i=\Psi_s(\widetilde B_i)\).
For a true flat \(F\) define \(R_F=\bigcap_{i\notin F}M_i\)
and \(V_j=\prod_{F:\,j\notin F}R_F\). Then
\[
       \prod_{j\in J}V_j
           =\prod_{F:\,\operatorname{cl}(J)\not\subseteq F} R_F
\]
is exactly determined by the closure, and \(V_j\le M_j\).
We verify the sole exactification needed. If one
\(Y\) lies in \(\prod_{i\in P}M_i\) for every
basis \(P\) spanning \(j\), then
\(\gamma_{M+1}(Y)\le V_j\).
Replace \(Y\) by its normal closure in the common host,
which still satisfies all the inclusions. At any stage of
the left-nested commutator, each bounding normal factor
lies in \(\bigcap_{i\in U}M_i\) for a set \(U\) of used
labels. If \(j\notin\operatorname{cl}(I\setminus U)\),
this factor is already in the required sector and subsequent
brackets keep it there. Otherwise use a basis
\(P\subseteq I\setminus U\) spanning \(j\) to bound its
next commutator by a product of factors, one with each
fresh \(i\in P\) added to \(U\). All factors remain normal,
so this choice can be made separately for every active
term inside the simultaneous subgroup expansion.
After \(M\) such steps every term is a sector term.

Apply this with \(Y=Y_s(\widetilde K_{E_j})\):
(F) on every basis and (G) give all the exact
premises on the same \(Y\). Hence
\(\Psi_{s+1}(\widetilde K_{E_j})\le V_j\).
One further (G) on the true pair and its final suffix give
\[
    \Psi_{s+2}(\widetilde K_{E_i\vee E_j})
                               \le\gamma_\ell(V_iV_j).
\]
Apply Section~\ref{short:cone-free-crt} to these very sectors:
\(R_F\le\bigcap_{i\notin F}M_i\) and \(V_i=\prod_{F:i\notin F}R_F\),
with flat height \(h\le K+1\). Our original threshold already
gives both \(\ell\ge M+1\) for the preceding exactification
and \(\log_2\ell\ge h+5\) for the free filling.
The differences in \(\gamma_\ell(V_iV_j)\) now give a common
representative of all the prescribed \(M_i\)-cosets. To apply
the theorem in the single free group \(\widetilde S_D\), first
multiply all representatives on the left by the inverse of one
of them. Undo this translation after finding a common
representative. The result agrees with every parent at gauge
\(s\). The two stages treat the entire boundary at once, so
there is no factor of \(\log M\) in the stage count. A node
with a single parent may copy its representative.

\paragraph{Depth of the cone and the need for a free lift.}
Use \(\tau=2(K+1)\) stages, two per formal rank. Along the
descent the previously attained join agreement gives the
pair hypothesis at the current gauge, and agreement with
remote ancestors then follows through actual covers by
monotonicity. The direct strict-ancestor apex starts by
lifting in the intersection of all strict ancestors in
the same true tuple; below is where the simultaneous
correction uses the old normalizers, not just the current
scalar dimensions. At the original q-cone rate the number
of actual immediate parents has logarithm \(O((K+1)z)\)
with \(z=\log_2(2q)\). This yields group-gauge depth
\[
 O\bigl((K+1)((K+1)z+\log(2+K+j))\bigr).
\]
The true apex charge \(O((j+1)(K+1))\) adds only once.
With \(K=O_A(x/\sqrt z)\), \(z\le C_Ax\), and
\(j=O_A(\sqrt x)\), the complete cutoff is \(O_A(x^2)\).

The free filling step cannot simply be replaced by pairwise
compatibility in the finite tuple, even with arbitrary
lower-central depth and the exact closure on three labels.
For any \(r\ge2\), take three finite unitriangular groups
\(A_1,A_2,A_3\) of dimension \(r+1\) over a prime field.
Their corner elements \(z_\nu\) have order \(p\), are
central, and lie in \(\gamma_r(A_\nu)\). In the central
quotient of their product by
\(\langle(z_1,z_2,z_3)\rangle\), let \(V_i=M_i\) be the
three factor images. They have pairwise trivial intersection;
use the Boolean closure (height three), so exact products
are automatic. For representatives \(1,1,\bar z_1\)
every pair difference is as deep as required at depth \(r\):
\(\bar z_1\in\gamma_r(V_1V_3)\) and
\(\bar z_1=(\bar z_2\bar z_3)^{-1}\in\gamma_r(V_2V_3)\).
But a common representative would be in \(V_1\cap V_2=1\)
and \(\bar z_1\notin V_3\). Even a sector factorization is available in this example.
Use the Boolean flats, put \(R_{I\setminus\{i\}}=M_i\), and
take every other sector to be trivial. Thus in the abstract
lemma, pairwise compatibility in the finite group cannot
replace the simultaneous construction in the free lift.
To apply the lemma to the graph algorithm we still have to
verify its hypotheses on the source and the normalizers.

\subsection{Common field coordinates at the boundary}
\label{short:cone-common-chart}

Work in the finite actual \(p\)-cover supplied at the original field
root. Put \(F=\mathbb F_q\), \(k=\mathbb F_p\), and write \(\pi\)
for its scalar projection. A node is an eligible perfect subgroup
over the full pointwise stabilizer \(T(U,L)\) of a primal and dual marking
in \(\operatorname{SL}(V)\). Write \(P_J=J\cap P\) for its true
\(p\)-kernel. The original central elementary \(P\)-series is used
with the full images of \(P_J\) at every grade. The scalar rank is
\(s=\dim_F U+\dim_F L\); the moving rank \(u\) is the total
multiplicity of additive naturals and duals in the remaining grades
on a common broad supported scalar. The cap is \(s+u\le K\).
The normal field entrance supplies these thin grades and a complete
family, not selected unrelated affine charts. We use the original
stable reserve: all the marked completions and the local block of
dimension \(K+O(1)\) below leave a broad supported complement of
dimension at least 30 and at least half the full middle dimension.
All groups and quotients before the free construction are finite.
The extra column used below is within a proof of one finite quotient
statement, not a new original position.

\paragraph{The group generated by two pointwise stabilizers.}
For any two marked pairs in this reserve,
\[
 \langle T(U_1,L_1),T(U_2,L_2)\rangle
       =T(U_1\cap U_2,L_1\cap L_2).
 \tag{J}\label{short:fixer-join}
\]
A pointwise stabilizer is generated by its allowed roots \(1+w\lambda\), where
\(w\in\ker L\), \(\lambda(U)=0\), and \(\lambda(w)=0\): in the
flag \(X,W,Z\) after the fixed paired part, these give the middle
elementary matrices and all three upper blocks. For a root on the
right of \eqref{short:fixer-join} choose a spare pair \((e,\epsilon)\)
with \(e\in\ker L_1\cap\ker L_2\cap\ker\lambda\),
\(\epsilon(e)=1\), and \(\epsilon(U_1+U_2+Fw)=0\).
Write \(w=w_1+w_2\) with \(w_i\in\ker L_i\) and, by projecting
off \(e\), arrange \(\epsilon(w_i)=0\). Write
\(\lambda=\lambda_1+\lambda_2\) with \(\lambda_i(U_i)=0\) and,
by projecting off \(\epsilon\), arrange \(\lambda_i(e)=0\).
Then \(1+w\epsilon\) and \(1+e\lambda\) are each products of
two roots from the indicated stabilizers, and their commutator is
\(1+w\lambda\) (with the sign set by the commutator convention).
The fixed primal and dual spaces are exactly \(U,L\): to move
\(v\notin U\) choose a fresh \(w\in\ker L\) and a form
killing \(U+Fw\) but not \(v\). The dual test is identical.
The full middle \(S\), and any broad supported scalar in it,
normally generates the stabilizer. Indeed a noncentral supported
element normally generates the middle special linear group;
its commutators with the upper root families give both root
families, and their cross commutators give the central block.
In particular the stabilizer is perfect.

\paragraph{Thin extension from the supported complement.}
Here is the precise stable passage between supported scalars,
also when the field is not prime. For a broad supported
\(\operatorname{SL}_{a}(q)\) inside \(\operatorname{SL}_{n}(q)\),
an elementary module thin on the supported scalar is thin on
the middle scalar. It is enough to classify absolute simple
constituents and use the signed Hom vanishing
\eqref{short:hom-quotient} for extensions over \(k\).
For the classification use the same finite-field highest-weight
description as in Section~\ref{short:old-kernel}. Take two disjoint
norm-one tori on \(b\)-blocks in the supported scalar, with
\[
 N=1+q+\cdots+q^{b-1}>n(q-1)^2, \qquad b\ge5 .
\]
Take \(b=\lfloor n/4\rfloor\), so \(2b\le a\) and \(b\ge7\).
Indeed \(q^{b-1}>n(q-1)^2\): for \(q=2\) use
\(2^{b-1}>4b+3\); for \(q\ge3\) use
\(q^{b-3}\ge3^{b-3}>4b+3\). Each character of a
thin module is nontrivial on at most one of these tori. View the
\(q\)-restricted highest weight as a weakly decreasing integer
tuple modulo a common constant, of range at most \(n(q-1)\).
If it has two disjoint unequal pairs of entries, use a Weyl
permutation to place one pair in positions 0 and 1 of each
block. Swapping either pair changes its exponent modulo \(N\)
by a nonzero \((q-1)\) times an entry difference. Independently
choose the two swaps to make both exponents nonzero. These
are actual weights, evaluated after diagonalizing the two tori
over the algebraic closure, a contradiction. The only nonconstant
tuples without such pairs are \(c\omega_1\) or
\(c\omega_{n-1}\). A restricted digit coefficient \(c_i>1\)
can be lowered once at its endpoint (raising multiplies by
\(c_i\ne0\) in that digit). Keeping the highest weights in the
other digits gives two disjoint unequal pairs. If the nonzero
coefficients are all one but there are at least two digits,
place the endpoint of one digit at one coordinate and all other
endpoints at another. The tensor product theorem gives this
weight, again with two disjoint unequal pairs. Thus only the absolute natural
or dual twists and the trivial line occur. Descent groups the
twists into the two additive \(F\)-simples as before.
Their endomorphism field is \(F\), their full scalar matrix
algebras are \(\operatorname{Mat}_n(F)\), and
\eqref{short:hom-quotient} splits their elementary extensions.
The same proof works for a thin section rather than the whole
ambient elementary module.

We will use the following exact relative-rank consequences.
Intersect the actual central \(p\)-series with two nested true
\(p\)-parts and compare the elementary relative sections
(\(H_j C/H_{j+1}C\), for \(C\le H\)). Their sum of multiplicities
is independent of the chosen central elementary series:
intersect two filtrations and refine each elementary grade by
the images of the other filtration; the intersection quotients
coincide by the second isomorphism theorem. This compares the
original series with the intrinsic series used below, without
asserting that \(C\triangleleft H\). Supported restriction retains
exactly one moving constituent from each full moving constituent. An eligible enlargement
with a full, smaller marking remains thin by taking quotients
on a common support and applying the preceding test to the
bigger middle. Rank cannot increase. If the enlargement keeps
the scalar and has no moving loss, each of its relative
\(H_j C/H_{j+1}C\) is static for \(D\): the supported scalar
normally generates \(T_D\), and its perfect preimage normally
generates \(D\) (the remaining quotient would be a perfect
\(p\)-group). Now \([H_j,D]\le H_{j+1}C\). Starting at the
bottom of the series, \(H_{j+1}\) normalizing \(D\) implies
\(D^{H_j}\le D H_{j+1}\); perfection places these conjugates
in its characteristic terminal \(D\). Thus \(H\) normalizes
\(D\), and an enlargement at the same scalar would have
a perfect \(p\)-quotient, so equals \(D\).
For a full stabilizer \(T_0\le\pi J\), write
\(J[T_0]=(J\cap\pi^{-1}(T_0))^\infty\).
It is normalized by \(P_J\), covers \(T_0\), and its
restriction to a still smaller full stabilizer composes. The
relative grades down to its \(p\)-part are static on the
supported scalar, because \([P_J,J[T_0]]\le P_{J[T_0]}\).
Consequently canonical restrictions preserve moving rank;
a proper inclusion has strict total rank loss. These
arguments also apply inside a supported relative cover.

\paragraph{Elementary roots act on a thin module without feedback.}
Write an elementary module for a stabilizer as
\[
       (W\otimes_F A_+)\oplus(W^*\otimes_F A_-)\oplus Z_0
\]
on its full middle \(S\), with prime-static \(Z_0\).
For one positive radical column \(r(v)\), \(v\in W\),
commuting with \(S_v\) restricts the off-diagonal blocks to
\(Z_0\to W\) through \(v\), \(W^*\to Z_0\) through
\(\lambda(v)\), and a possible \(W^*\to W\) through
\(v\) times an additive function of \(\lambda(v)\).
To see this, first use the Levi on a complement to \(v\)
and separate its natural, dual and trivial pieces. The shears
from that complement to \(Fv\) then force each same-sign
diagonal axis scalar to agree with its complementary scalar,
kill \(W\to W^*\), and leave only the axis-to-axis reverse
map just listed. The statements with multiplicities follow by
taking matrix entries. The coefficient maps are independent of
\(v\ne0\) by transitivity and are merely additive wherever the
static prime space occurs.

For independent \(v,w\), comparing \(r(v+w)=r(v)r(w)\)
first makes the invertible diagonal operators idempotent, hence
the identity. In the potential \(W^*\to W\) block put
\(\lambda(w)=0\) and vary \(\lambda(v)\): the coefficient
along \(w\) on the left has no term on the right. Thus
the reverse block is zero. Only \(W^*\to Z_0\) and
\(Z_0\to W\) remain. The same-sign roots commute; choosing
independent parameters shows that their two possible composites
vanish individually (the output directions are independent).
For opposite signs choose orthogonal parameters so their actual
roots commute. On either moving constituent one order of composition is already
zero; the other must be zero and its intermediate field evaluation
is arbitrary. This proves that every radical-to-moving map
kills all moving-to-static images, including across different
columns. The central radical is generated by opposite
commutators. Hence the span of one moving constituent of the middle block under the stabilizer is
that moving constituent and its pointwise-fixed static evaluations; it is not
assumed to fix arbitrary static vectors.

\subsection{An interval with fixed scalar image}
\label{short:cone-equal}
A cover \(D<E\) either changes the scalar by one primal or dual
hyperplane release, or leaves it unchanged. Indeed a gap of
two marking ranks would insert an eligible canonical restriction
inside \(E\). On a changed edge \(D=E[T_D]\), so the moving
rank is unchanged. At an equal-scalar edge put
\(C=P_D\), \(A=P_E\). The map
\[
          E\longrightarrow A/(C\Phi(A))\rtimes T_D,
          \qquad ad\longmapsto(a\bmod C\Phi(A),\pi d)
\]
is an epimorphism. The kernel in the first component
is the preimage of a subspace of an abelian Frattini quotient,
normal in \(A\) and invariant under \(D\). The group \(A\)
acts trivially on that quotient, so the indicated scalar action
is the actual one. Write \(Q_E=A/(C\Phi(A))\).
The Frattini criterion gives \(Q_E\ne0\), and perfection
gives \([Q_E,T_D]=Q_E\). If a proper invariant subspace
\(Y\) has \([Y,T_D]\ne0\), the terminal of its full
preimage above \(Y\rtimes T_D\) strictly enlarges \(D\)
inside \(E\). Here the terminal projects onto
\([Y,T_D]\rtimes T_D\), since the augmentation ideal of a
perfect group has \(I^2=I\) (\(I/I^2\) is its abelianization
tensored with \(k\)). Thus all proper submodules are fixed.
The quotient by the fixed space is one simple additive natural
or dual: the normal \(p\)-radical acts trivially on a simple,
and the full middle thin test applies. This is the actual
pointed affine quotient. Its origin preimage has terminal \(D\)
by immediacy; conversely a normalizer of \(D\) fixes the
unique fixed affine point. Thus its translation orbit is the
orbit of \(D\), not an invented mark.

The full relative moving count of this edge is exactly one,
not merely the count in the pointed quotient. To see this, let
\(A_r=A\cap P_r\) in the old central elementary series and take
the last \(r\) with \(E=DA_r\). The terminal of the proper
\(DA_{r+1}\) is \(D\); in particular \(A_{r+1}\) normalizes
\(D\), and its relative grades down to \(C\cap A_{r+1}\)
are static. Since \(A=CA_r\), all grades before \(r\) have
no relative part. The only remaining grade is the
elementary \(A/(CA_{r+1})\) (normality here is of
\(CA_{r+1}\) in \(A\), by \([A_r,C]\le A_{r+1}\)).
In the split image above this grade, any proper submodule
generating a moving constituent gives an intermediate terminal as above.
The span of one moving constituent of the middle block under the stabilizer adds only static
evaluations. Thus there is at most one moving constituent in the
transition grade, and at least one by perfection. This
compares relative groups without assuming \(C\lhd A\).

Take any family of immediate covers \(E_i\) of \(D\)
with the same scalar \(T\), let \(J=\langle E_i\rangle\),
\(H=P_J\), \(C=P_D\), and \(A_i=P_{E_i}\).
Then \(J=HD\), \(H=\langle A_i\rangle\), and
\(Q=H/(C\Phi(H))\) is the elementary quotient.
Use the Jennings restricted Lie algebra
\(\mathcal L=\operatorname{gr} H\) over \(k\), with
dimension series \(H_r=\{h:h-1\in I^r\}\).
Its first layer is \(H/\Phi(H)\) and generates it under
brackets and restricted powers. Use the subalgebras
\(\mathcal C,\mathcal A_i\) cut out by intersection with
this same series, not by their own intrinsic series.
All their relative grades are thin by the relative refinement
above. Here is a short verification of the particular
dimension-series facts in use. The augmentation ideal of a finite
\(p\)-group is nilpotent, by induction on a central order-\(p\)
subgroup: modulo its generator minus one use induction, then
take a \(p\)-th power of the resulting ideal inclusion. The
leading terms of \(ab-ba\) and \((a-1)^p\) give bracket and
power; leading group elements in the graded group algebra are
primitive for its induced coproduct. Degree one is the Frattini
quotient by the elementary identification
\(I/I^2=k\otimes H_{\mathrm{ab}}\).
For generation, let \(L\) be the restricted Lie subalgebra
generated by degree one in the graded group algebra. Its
restricted enveloping algebra maps onto the graded group algebra,
which is generated by degree one. The map is graded and Hopf.
If its kernel were nonzero, a least internal-degree kernel
element would be primitive, by injectivity in both lower
tensor degrees. The restricted PBW basis filters the source
by number of Lie letters, with associated graded the truncated
polynomial algebra on those letters. Its only primitives have
degree one (the component of right tensor degree one gives the
partial derivatives of a reduced polynomial, all of whose
exponents are \(<p\)). Thus the primitive kernel element would
lie in \(L\), where the map is injective. The leading group
elements therefore form precisely \(L\): they include degree
one and are closed under brackets and restricted powers.

Give \(\mathcal C\) weight zero, the physical degree-one
generators weight one, and form the associated graded
\(G\) of the resulting increasing word filtration (bracket
adds weights and restricted power multiplies by \(p\)).
This filtration exhausts \(\mathcal L\), respects the
physical grading, and has \(G_0=\mathcal C\).
The positive restricted algebra is generated by \(G_1\):
\(\mathcal C\) acts by derivations preserving \(G_1\)
and hence preserves its generated restricted algebra.
The physical degree-one portion of \(G_1\) is \(Q\);
higher physical degrees are its successive
\(\mathcal C\)-adjoints.

The image of each \(Q_{E_i}\) in
\(Q\) is zero or has one physical degree-one moving constituent \(M_i\),
with its static vectors \(T\)-fixed; a proper kernel was
fixed. A \(\mathcal C\)-adjoint raises physical degree
and stays in the actual cut subalgebra of that atom. Its
later images are static by the bound of one moving constituent. Thus
\(G_1=M\oplus Z\), \(M=\sum M_i\), and \(Z\) is
\(T\)-static, also at the later degrees by normal
generation. The radical of \(T\) acts on \(G_1\) by
\(1+f\), with \(f:M\to Z\) and \(f(Z)=0\).
These evaluations span the physical degree-one static
part by perfection. The \(\mathcal C\)-adjoint action
has only \(M\to Z\) and \(Z\to Z\) blocks. Its image
splits into pure evaluation and pure static operators:
\(\operatorname{Hom}_k(M,Z)\) has only nontrivial signed
thin constituents and \(\operatorname{End}_k(Z)\) is
static. A product of a static operator \(d\) after an
evaluation \(f\) is again a pure \(\mathcal C\)
evaluation, by the commutator with \(d\), or by conjugating
\(d\) by the actual \(1+f\). Therefore every element of
\(Z\) is a sum of actual pure evaluations on moving constituents.

We check that none of these evaluations can restart a
moving part. In an invariant space of such maps, the full
matrix algebra on each moving constituent permits any chosen geometric
form with the same multiplicity coefficient; trace identifies
a static output with an additive function of its field
evaluation. For a spanning evaluation \(s=f(m')\)
and a pure vector \(m\) in a moving summand, choose the form and \(m'\) with
the same output and with \(f(m)=0\), \([m',m]=0\).
For the same sign choose an independent \(m'\) and
kill \(m\) with the form; for the opposite sign choose
orthogonal \(m'\), using a spare axis. The bracket rules of
Section~\ref{short:cone-fixer-extensions} justify both zero
brackets. Apply the true derivation or true \(1+f\)
to \([m',m]=0\), then to \([m',t]=0\) for \(t\in Z\).
This gives \([Z,G_1]=0\). A bracket of two vectors from moving summands is a
static additive evaluation on opposite signs, and is
itself central in the positive algebra: realize the same
pairing by a pair orthogonal to the geometric direction of
a third vector in a moving summand, then apply Jacobi. Finally restricted
power on each \(M_i\) is additive and equivariant (same-sign
bracket zero) and vanishes in weight \(p\), since its image
in its atom has no second moving constituent. Powers of static
central letters stay static and central. The restricted
binomial formula adds only these static brackets, including the
cross term at \(p=2\). This proves that \(G_1\) in physical
degree one carries all relative moving constituents, not just a quotient
of the moving directions in the original subgroup.

In particular the epimorphism \(J\to Q\rtimes T\) defined
as before has all the relative moving constituents. In its preimages,
perfect intermediates correspond exactly to the submodules
\(Y\le Q\) generated by \([Y,T]\), by taking the terminal.
The scalar and rank of an intermediate are already determined
by its actual image; a proper enlargement of the same image
would have equal rank. The kernel normalizes each inverse
terminal. Applying the rank-one idempotents \(e\) on the
moving pieces identifies these generated submodules with
the \(eRe\)-submodules of \(eQ\), for
\(R=\operatorname{im}(k[T]\to\operatorname{End}_k Q)\):
\(ReY=[Y,T]\) by normal generation by the full middle.
The inverse is \(B\mapsto RB\). In particular distinct
atoms give distinct single moving lines, and a pair of
same-scalar atoms has moving loss two.

\subsection{Exchanging an ordinary restriction and a moving constituent}
\label{short:cone-mixed}

First observe a finite product identity for a single ordinary
edge \(D<F_0\). Put \(B=P_{F_0}\), \(C=P_D\).
Choose \(g\in F_0\) lifting a shear on the additional marking
\(v\mapsto v+w\), with \(w\) fresh in the common unmarked space;
in the dual case use the contragredient shear. The intersection
of the old and translated marks is the mark of the larger stabilizer.
Hence \(D,D^g\) generate \(F_0\): their scalar images
generate by \eqref{short:fixer-join}; \(B\) normalizes both
canonical terminals, leaving a \(p\)-quotient of a perfect
group. In particular \(CC^g\triangleleft F_0\) and
\([B,F_0]\le CC^g\), since
\([B,D]\le C\), \([B,D^g]\le C^g\), and both factors are
normal in \(B\). The quotient is a perfect central \(p\)-cover
of the stabilizer and therefore has zero kernel by
Section~\ref{short:cone-fixer-extensions} (reduce a finite
central kernel modulo its \(p\)-multiples first). Thus
\[
                               B=CC^g .                     \tag{O}
\label{short:cone-ordinary-product}
\]
For a separate prescribed normal \(p\)-subgroup only the
corresponding commutator containment follows by this argument;
we do not replace its intersected groups by equality.

Now \(D<E,F_0\) are immediate, \(E\) equal-scalar and \(F_0\)
ordinary. Put \(J=\langle E,F_0\rangle\), \(H=P_J\), \(A=P_E\).
The full middles \(W\) for \(D\) and \(W'\) for \(F_0\) can
be chosen with \(W\subseteq W'\) at codimension zero or one:
remove the fixed paired part, putting the released vector in
the residual paired quotient if it pairs with a retained mark,
and otherwise at a fresh middle axis. Equivalently complete
one basis through the nested marks and the kernel of the
retained duals. Use the dual convention for a dual release.
Choose \(W'=W_g\oplus U_0\), with \(W_g\subseteq W\)
broad and \(\dim U_0=a>K+O(1)\), \(a=O(K+1)\).
The local stabilizer \(T_{\mathrm{loc}}\) on the
paired block outside \(W_g\) commutes with \(S_g=\operatorname{SL}(W_g)\).
Its only nonabelian composition factor is \(\operatorname{PSL}_a(q)\).
Take the terminal \(F_{\mathrm{loc}}\) over it inside
\(F_0\). The shear in \eqref{short:cone-ordinary-product}
can be lifted in this terminal, using a fresh \(U_0\)-axis
and a functional supported off \(W_g\).

Set \(D_g=F_0[S_g]=D[S_g]\) by nested restriction, and
\(E_g=E[S_g]\). They differ by a single moving rank,
so \(E_g\) is a true equal-scalar atom of \(D_g\).
Conjugation by \(F_{\mathrm{loc}}\) fixes \(D_g\) and
acts on the whole true equal-\(S_g\) atom interval of
the relative preimage of \(S_g\) inside \(J\).
On its Frattini chart it commutes with \(S_g\): the
displacement of a lift in \(D_g\) is in \(P_{D_g}\),
which acts trivially on that elementary chart. Thus its
action on the moving multiplicities is \(F\)-linear,
in a product embedded in \(\operatorname{GL}_K(q)\).
The static piece is disjoint from the moving constituents; each atom is
determined by its moving line as above. The order of this
linear group is less than \(|\operatorname{PSL}_a(q)|\)
by the usual product formula (increase the absolute constant
in \(a-K\)); the only possible nonabelian simple composition
factor of the perfect \(F_{\mathrm{loc}}\) cannot survive.
Hence \(F_{\mathrm{loc}}\) fixes \(E_g\).

It suffices to see that \(H\) is generated by \(B\) and
\(A^g\) for these actual \(g\in F_{\mathrm{loc}}\).
With all \(F_0\)-conjugates this is automatic from
\(J=\langle F_0,A\rangle\); compare inside the elementary
\(T_{F_0}\)-module \(H/(B\Phi(H))\). The image of \(A\)
is a quotient of the pointed \(Q_E\), generated by one old
middle moving constituent or zero. In the nonzero case its restriction to
the old middle \(W\) is one subcopy of one full \(W'\)-moving constituent
with fixed multiplicity coefficient: \(W'\) restricts to
one \(W\) plus static, and the two signs are distinct.
The full \(T_{F_0}\)-span is that moving constituent and its static root
evaluations by the no-feedback calculation. The local
group already gives the same span: all but at most one
\(U_0\)-axis of the moving constituent are present initially, \(\operatorname{SL}(U_0)\)
supplies the rest, and every field evaluation of either
genuine root family is obtained using its \(U_0\) parameters.
This applies also to the dual sign and yields the entire
quotient. The finite-\(p\) Frattini criterion proves the
claimed generation on \(H\). Now \(A\) normalizes \(E_g\)
by the characteristic-terminal property, so all those
conjugates do too. The product \eqref{short:cone-ordinary-product}
shows the same for \(B\), since \(C\le A\) and its shear
lift is in \(F_{\mathrm{loc}}\). Thus \(J[S_g]=E_g\).
The join has one ordinary and one moving loss from \(D\),
and covers both parents.

This also proves an exchange rule: propagate a moving atom
through a saturated chain; at each step it is absorbed or is
still a moving atom, by the equal and mixed results. Along a
pure ordinary chain it cannot be absorbed. All restrictions
here are terminals in the indicated true group.

\subsection{One residual affine obstruction for two ordinary parents}
\label{short:cone-ordinary-amalgam}

Let \(E,F_0\) be ordinary parents of \(D\) and \(J\) their
join. Write \(T_E,T_F,T_D\) for the stabilizers and
\(T'=\pi J\), the stabilizer of the intersected marks. If a
moving loss occurs, take a saturated equal-scalar chain from
\(D\) to \(J[T_D]\). Propagate both ordinary parents by
the mixed diamond; their join is always \(J\) because
they still contain the original two. At the last step they
reach \(J[T_E],J[T_F]\) by rank. At the penultimate step
write the three lower nodes as \(D^-,E^-,F^-\).
The three edges to the canonical restrictions are genuine
moving atoms, and \(E^-,F^-\) still generate \(J\).
This reduction works for both distinct and coincident
scalar headings.

Put \(H=P_J\), \(B=P_{J[T_E]}\), \(C=P_{J[T_F]}\).
Both are normal in \(H\). The two canonical restrictions
generate \(J\); as for \eqref{short:cone-ordinary-product},
\(BC\) is normal in \(J\), contains \([H,J]\), and
the perfect central cover of \(T'\) remaining above it is
trivial. Thus \(H=BC\). On a common large supported
\(S_*=\operatorname{SL}(W_*)\), put \(P_*=P_{J[S_*]}\).
The two pointed affine quotients with one moving constituent at \(E^-,F^-\)
have the same moving projection on \(P_*\), up to a nonzero
scalar. Indeed their restrictions to the terminal over
\(S_*\) are the quotient of the one common moving atom
\(D^-[S_*]<J[S_*]\); each pointed affine map projects this
terminal onto the \(S_*\)-generated moving constituent plus \(S_*\).
Project to that supported summand and rescale once, obtaining
homomorphisms \(b:B\to W_*^\epsilon,\ c:C\to W_*^\epsilon\)
with equal nonzero restrictions to \(P_*\). They kill the
respective lower kernels. On \(B\cap C\) their difference
factors through \(H/P_*\), which is \(S_*\)-static (this is
a normal quotient, by canonical restriction), so is
zero. Their common map kills \([B,C]\): the value on
\([x,y]\), \(x\in B,y\in C\), is biadditive by invariance of
the common map under the two conjugations, and it is zero
when either input is in \(P_*\) by applying the other
homomorphism there. It therefore factors through two
\(S_*\)-static inputs with an \(S_*\)-moving target. Thus
these are maps on one genuine fiber and glue to
\(h:H\to W_*^\epsilon\), killing both lower kernels.

In the single actual \(T'\)-module \(M=(H/\Phi(H))^*\)
(\(k\)-dual), the dual of \(h\) is one \(S_*\)-moving constituent of
the opposite sign in both annihilators of \(P_{E^-},P_{F^-}\).
Each annihilator has at most one moving constituent on its own full
middle Levi, by the last-step rank one above. It therefore
extends there to the unique corresponding supported moving constituent,
agreeing with the same map off the marks. Describe the
primal sign for this dual (\(V^*\) is identical with signs
reversed). For a stabilizer \(T_i\) the map extends to its
actual \(\ker L_i=X_i\oplus W_i\): send an outside
axis \(x_j\) to the fixed output of its radical
evaluation, specifically send \(\sum b_jx_j\) to
\(\sum\psi_j(b_j)\), where the root with parameter
\(\lambda\) sends a vector \(w\) of the moving summand to the extra
\(\psi_j(\lambda(w))\) in the annihilator. The root
calculation gives exactly this additive equivariant
extension, including the opposite roots and their
commutators. Its image is still in the true annihilator.
In particular the dual vector at any fresh \(v\in W_*\)
is fixed by both \((T_i)_v\). By the spare-axis identity
\eqref{short:fixer-join}, these two groups generate
\((T')_v\): the intersections of the enlarged primal marks
are their original intersection plus \(Fv\), since
\(v\) is outside their sum.

Map the \(T'\)-orbit of \(v\) by this equivariant orbit
prescription. In the top flag this is all vectors of
\(\ker L'\) with nonzero projection modulo \(X'=U'\cap\ker L'\).
Two with independent projections are a common translate of
two independent original fresh vectors, using basis extension
and the \(X'\leftarrow W'\) shears. The prescription is
therefore additive on such pairs. For a dependent pair
whose projections sum to a nonzero vector, add a spare
independent projection and cancel. For \(x\in X'\) define
its value as the difference at \(t+x,t\) with \(t\) in the
orbit; comparing using two independent projections, and then
a spare for dependent ones, makes this independent of \(t\).
It is additive for \(x\) in \(X'\) by successive differences;
the cancellation case follows by adding a spare to a pair
whose projected sum is zero. Hence we have a
prime-linear \(T'\)-map on \(\ker L'\), agreeing with
each indicated lower annihilator on \(\ker L_i\).
There is no \(T'\)-fixed character of \(H\) in \(M\):
it would give a nontrivial perfect central \(p\)-cover
from \(J\). Thus the map kills \(X'\). Dually we have a
true \(T'\)-equivariant epimorphism
\[
                                  H\longrightarrow W'^\epsilon .
\]
The image of each lower kernel is \(T_i\)-fixed. Indeed it
lies in the annihilator of the field subspace
\(\ker L_i\) after passage through \(X'\); on its dual,
this is represented by forms in \(L_i\), fixed pointwise.
The prime trace pairing gives the field annihilator because
all field multiples in that subspace are tested. Thus each
from \(E^-,F^-\) gives a perfect central cover over \(T_i\),
with zero kernel. They are honest sections in
\(J/\ker h'\) over \(T_E,T_F\), agreeing over \(T_D\)
through their common \(D^-\); here \(h'\) denotes the global
epimorphism on \(H\) just constructed.

The extension \(J/\ker h'\) is by one moving constituent with
trivial top radical action and splits by
Section~\ref{short:cone-fixer-extensions}. If the target of
\(h'\) is dual, first replace \((V,U,L)\) by \((V^*,L,U)\)
throughout the following calculation. Thus the target is
primal in the displayed convention and its split form is
\((\ker L'/X')\rtimes T'\). All sections on \(T_i\) have
cocycles
\[
       \delta_a(g)=(ga-a)\bmod X'\quad(a\in V);
       \qquad \ker(a\mapsto \delta_a|_{T_i})=U_i .
       \tag{A}\label{short:cone-affine-displacement}
\]
For the kernel, take the actual root moving \(a\notin U_i\)
in a fresh direction of \(\ker L_i\) outside \(X'\).
For surjectivity, use \(H^1\) to subtract a coboundary on the
full supported \(S_i\), supplied by a lift in \(\ker L'\).
The residual cocycle gives a true thin \(T_i\)-module on
\((\ker L'/X')\oplus k\), by adding a constant coordinate.
The root calculation says its residual value on the constant
is zero on the negative roots, and on a positive column
with parameter \(w\) is \(w\) times one field coefficient.
Choose the genuine outside coordinate of \(a\) with that
coefficient for each column. It gives precisely those values
and is zero on \(S_i\). The roots and their actual
commutators generate \(T_i\), proving \eqref{short:cone-affine-displacement}.
The dual convention replaces \(V,U_i\) by \(V^*,L_i\).

If the scalar releases are distinct, their graphs
\(\delta_{a_E},\delta_{a_F}\) agreeing on \(T_D\) imply
\(a_E-a_F\in U_D=U_E+U_F\), or the identical dual test.
Here the last equality uses the two distinct hyperplanes,
or the retained full mark on the other sign. Choose a
common \(a\) modulo the two mark kernels. Both graphs now
lie in the single graph over \(T'\), contradicting that they
generate the nonzero translation quotient. Thus distinct
ordinary releases have no moving loss and their two ordinary
losses exhaust the join.

If the releases coincide, the last-step quotient has the two
original \(E,F_0\) graphs as well: their original projections
are the same as those of the propagated groups. The two
graphs cannot coincide, since they generate the nonzero
affine quotient. By \eqref{short:cone-affine-displacement}
their discrepancy \(v=a_E-a_F\) lies in \(U_D\setminus U'\).
Consequently the released mark has the target's sign:
a release in the other sign would leave \(U_D=U'\),
making the discrepancy zero. Thus \(U_D=U'+Fv\)
in the displayed convention, including the exchanged one
when the original target was dual.
One extra true column absorbs exactly this quotient, without
discarding any preceding hidden \(p\)-layers. Namely take
\(V''=V\oplus Fe\); the stabilizer \(T''\) of \(U'\) and
\(L'+Fe^*\) consists of \(g\in T'\) on \(V\) and \(e\mapsto
e+t\), \(t\in\ker L'\). Its central quotient by \(X'\)
is the just constructed \((\ker L'/X')\rtimes T'\).
The stabilizers \(T_a,T_b\) of \(e-a_E,e-a_F\) lift the
two graphs isomorphically. Their common full stabilizer \(T_0\)
lies over \(T_D\), requiring \(g v=v\) in \(V\), not merely
modulo \(X'\). They are distinct ordinary releases from
\(T_0\); their headings intersect in \(U'\), so they
generate \(T''\). In the pullback of \(J\) and \(T''\)
over this affine quotient take the subgroup generated by
the actual copies of \(E,F_0\), lifting by these unique
graph sections. The copies of \(D\) agree because its
scalar fixes \(v\) exactly. Its kernel \(\widetilde H\)
over \(T''\) embeds in \(\ker h'\) inside \(H\); the
remainder \(\ker h'/\widetilde H\) is central in
\(J/\widetilde H\) (all its pullback lifts have scalar
in central \(X'\)). The old three \(p\)-parts are
unchanged. On a common broad support, \(\widetilde H/P_D\)
has precisely the induced relative thin grades from \(H\);
compare series by refinement, as above. The old canonical
restrictions over \(T_D\) give the new ones over
\(T_0\), with no moving loss in either parent; the
relative rank cap grows by at most an absolute constant.
Thus the distinct-heading result just proved applies
inside this true pullback, and \(\widetilde H/P_D\) has
no moving constituents. Only the quotient with one moving constituent \(h'\)
remains. The coincident join therefore loses one ordinary
and one moving rank. This argument did not assume that
the original \(J\) splits or that two affine origins could
be assigned independently in an old record.

\subsection{A common normalizer and finite coordinates}
\label{short:cone-common-normalizer}

All true two-atom joins over a node now cover both parents:
equal, mixed, ordinary distinct, and ordinary coincident
have each been proved. Consequently adding any atom to
an existing join either does nothing or is a cover, by
propagating it along a saturated chain. For any family of
actual parents \(E_i\) of \(D\), with join \(J\), choose
a subset of the ordinary parents whose primal and dual
hyperplane equations separately span the corresponding
equations of the whole family. Its join \(J_0\) (or \(D\)
if empty) already has the scalar \(T'=\pi J\) by
\eqref{short:fixer-join}. The number of chosen parents
equals the scalar drop, so by exchange the drop is
purely ordinary. In particular \(J_0[T_D]=D\).
This choice proves a bound on rank; it is not a new
family of independently movable readings.

For any other ordinary parent \(E_i\), compare the actual
\(J_0[T_i]\) over the same scalar. If unequal, their
coincident join has exactly the one extra moving atom
\(X_i\) at \(T_D\), obtained by canonical restriction
there. The mixed result implies that their join is
\(J_0[T_i]\vee X_i\). Keep also the original moving atoms.
By moving exchange, adjoining each to \(J_0\) gives a
true moving atom over \(J_0\), and these generate \(J\).
Apply Section~\ref{short:cone-equal} with bottom \(J_0\).
For \(H=P_J\), \(B=P_{J_0}\), set
\[
             K_0=B\Phi(H),\qquad
             J\longrightarrow (H/K_0)\rtimes T' .
             \tag{PC}\label{short:cone-common-chart-map}
\]
This is one epimorphism, with normal kernel \(K_0\).
Its elementary first layer contains all moving loss
relative to \(B\). Below it all relative grades down to
\(B\), then from \(B\) to \(P_D\), are static. This statement
uses the relative series, not a quotient by
\(B\) before its normality is known.

For every intermediate \(D\le X\le J\), the terminal
of the full preimage \(K_0X\) of its image under
\eqref{short:cone-common-chart-map} is exactly \(X\):
the scalar is unchanged and the added relative
\(p\)-grades, a subquotient from \(K_0\) down to \(P_D\),
are static on the common support. The strict-rank criterion
forces equality. In particular \(K_0\) normalizes every
\(X\) simultaneously. Their \(p\)-parts have defect
at most two \emph{inside \(H\)}: \(K_0P_X\) is normal
in \(H\), because \(H/K_0\) is abelian, and \(P_X\) is
normal in \(K_0P_X\). No such defect change is made in
the original, larger \(P\).

Take \(J\) over all immediate parents at the given
boundary. For any genuine normal \(A\le P\) and any
selected subfamily with join \(J_I\),
\[
 (A\cap J_I)^{[2]}
      \ \le\ [A\cap K_0,J_I]\
      \le\ \prod_{i\in I}(A\cap K_0\cap E_i).
 \tag{FJ}\label{short:cone-common-finite-join}
\]
The first derived subgroup lies in \(A\cap K_0\) by the
abelian image. All product factors are normal in the
one \(A\cap K_0\); \(E_i\) acts trivially modulo its
own such factor, hence normalizes the product. This
proves the second containment on the actual \(J_I\).
It is the uniform finite input at this boundary, not a
pairwise finite substitute for the subsequent free CRT.
Remote ancestors use their actual predecessor inclusion;
we have not asserted that \(K_0\) normalizes an unrelated
remote acting group or the whole decorated tree.

\subsection{Maps and their orbits under elementary abelian movements}
\label{short:cone-movement}
In the finite field cover \(\Gamma_0\), write \(P_0\) for the
true \(p\)-kernel and let \(C\le P_0\) be the common
homogeneous acting group. For a node \(D\) of the actual formal family
of Section~\ref{short:cone-list-domain}, set
\[
  J_D=\bigcap_{E>D}E,\qquad Q_D=P_0\cap J_D,\qquad
  U_D=Q_D\cap N_{\Gamma_0}(D),\qquad
  O_D=\{qDq^{-1}:q\in Q_D\}.
\]
Here the intersection requires agreement on all strict
ancestors. Intersecting with the kernel then gives the
permitted kernel changes. The normalizer cuts out the
stabilizer of the node among these changes, and the last
expression is the corresponding orbit under conjugation.
Use \(\Gamma_0\) if the strict ancestor list is empty. At \(D\) the map induced by \(c\in C\) is recorded by the coset \(c(C\cap D)\) together with all its prescribed readings. At a marked initial terminal the terminal fixes
the original record and its stationary alphabet. The map
restricts to \(c(C\cap E)\) at \(E\ge D\); this is a restriction
of the whole map, not simply transport of its destination name.

For each immediate ancestor \(E>D\), let \(P_E=P_0\cap E\).
If the scalar mark changes, \(D=E[\pi D]\) by the immediate-edge
property of Section~\ref{short:cone-equal}. Thus \(P_E\) normalizes
the characteristic terminal of that full preimage. If the marks
coincide, \(D\Phi(P_E)<E\) by the Frattini argument: \(E=P_E D\)
and \(P_E=(P_E\cap D)\Phi(P_E)\) would imply \(P_E\le D\).
The characteristic terminal of \(D\Phi(P_E)\) contains \(D\)
and equals it by immediacy, so \(\Phi(P_E)\) normalizes \(D\).
For each immediate ancestor \(Q_D\le P_E\), hence
\(\Phi(Q_D)\le\Phi(P_E)\) by the power and commutator formula.
At the top \(\Gamma_0^\infty\) use its normality. In every case
\(\Phi(Q_D)\le U_D\), so \(U_D\triangleleft Q_D\) and \(O_D\)
is the elementary abelian translation torsor \(Q_D/U_D\).

Each \(q\in Q_D\) lies in every full strict ancestor of \(D\);
conjugation therefore gives exactly the same full ancestor
list at \(qDq^{-1}\). Also \(C\cap D\le U_D\) and fixes every
member of this orbit. A whole map thus determines one movement
on the whole orbit. On a required pair of members the actual pair
witness gives a single old representative, so the two readbacks
agree. This makes no claim about arbitrary pairs of enlarged
formal nodes. Two whole maps with the same earlier strict
ancestor restrictions differ on the right by a member of
\(C\cap J_D\le Q_D\); hence the destination orbit is the same
and the difference of movements is its image in \(Q_D/U_D\).
If movement agrees too, the difference is a source automorphism in
\(C\cap J_D\cap N_{\Gamma_0}(D)\) modulo \(C\cap D\).
The narrower root and child groups for the next exposure are the
separate calculation in \eqref{short:cone-intrinsic-loop}.

The same argument supplies the subnormal defects used by the
finite tuple proof. At a changed-mark immediate edge,
\(P_D\triangleleft P_E\); at an equal-mark edge,
\(P_D\triangleleft P_D\Phi(P_E)\triangleleft P_E\).
The top kernel is normal in \(P_0\). A strict-rank path has at
most \(K\) drops, so the defect in \(P_0\) is at most \(2K+1\).
Intersect the subnormal chains for a family of ancestors
level by level, padding them to common length, and intersect
also with the actual \(C\) when used there. The defect bound
does not increase. This justifies the starting bound in the
finite proof; its extra two normal steps involve the
common chart and its indicated factor, not the number of nodes.
For the genuine passing tuple group lift these chains
coordinatewise and intersect with that one group. This does not
copy the subnormal defect per child or per required test.

\subsection{A finite set of corrections along the tree}
\label{short:cone-finite-apex}

The subgroup on a correction tree is not a product of independent
motions at nonidentity boundaries. Work in the common
\(p\)-group \(C\). At the root require membership in the
normal homogeneous \(A\le C\). At each edge \(e:v\to w\) require
\(g_w g_v^{-1}\in L_e\) and \(d_e(g_w)=0\), where \(L_e\triangleleft C\)
is the original whole-exterior kernel and \(d_e\) is the
same-characteristic displacement on the entire chosen family.
Its linear part is trivial on \(L_e\), and
\(d_e(C)\subseteq d_e(L_e)\) by the joint Hall rebase.
The boundary-pullback argument makes these passing tuples
a subgroup. Opposite-characteristic bounded recognition probes
are not additional edges here. A kernel restriction
\(K_E\) means every coordinate of the same passing tuple in \(E\).

We prove the finite supply \eqref{short:cone-finite-gauge} from
the authentic common chart. For one basis \(E_1,\ldots,E_a\)
of actual parents with join \(J\) at this \(D\), let \(J_0\)
be the full boundary join. Its genuine common normalizer gives
\(K_0=B\Phi(P_0\cap J_0)\triangleleft J_0\), where \(P_0\)
is the original \(p\)-kernel, and \(K_0\) normalizes
every \(E_i\). Put
\[
 Q_i=C\cap K_0\cap E_i,\quad
 X=C\cap K_0\cap J,\quad Q=\prod_iQ_i .
\]
Each \(Q_i\triangleleft X\). Since \(C\cap K_0\) is normal under
\(J_0\) and normalizes \(E_i\), its commutators with \(E_i\)
lie in \(Q_i\); moreover their product is invariant under the
generators of \(J\). Thus \(X'\le Q\).
The authentic subnormal chains for \(P_0\cap J_0\), its normal
\(K_0\), and \(Q_i\triangleleft C\cap K_0\) give a common
defect \(d\le 2K+3\) for \(Q_i\) in \(C\), just two extra
steps on the original chain. The tuple group \(K_J\) has
its derived subgroup in \(X\) coordinatewise, since
\(P_0\cap J_0\) modulo \(K_0\) is abelian. Its second
derived group therefore lies in the true passing tuple
group \(T\) with every coordinate in \(Q\).
The common ambient \(S_D\) is the true tuple subgroup with
all coordinates in \(C\cap K_0\). Each \(B_i\) is its true
\(Q_i\)-tuple group, normal there because \(Q_i\triangleleft C\cap K_0\).
It suffices to force a lower-central term of \(T\)
into their product.

\paragraph{One color bound for roots, ratios and leaf discrepancies.}
If \(N\triangleleft Q=\prod_{i=1}^aQ_i\), put
\(N_v=\prod_i(N\cap\gamma_v(Q_i))\) and \(b(v)=a(v-1)+1\).
Then
\[
                  [N,{}_{b(v)}Q]\le N_v .
                  \tag{N}\label{short:cone-colour-centre}
\]
Expand the left-nested bracket into normal mixed brackets.
Some color occurs \(v\) times; on its first occurrence the
term enters that \(Q_i\), and on each further occurrence it
advances one intrinsic lower-central degree. Brackets of other
colors preserve the current degree by normality. All terms
stay in \(N\). Equivalently \(N/N_v\) is in the \(b(v)\)-th
upper center of \(Q/N_v\).
As a consequence two homomorphisms into \(Q\) agreeing
modulo \(N\) on a group \(G\) agree modulo \(N_v\) on
\(\gamma_{b(v)+1}(G)\). In the quotient, changing either
entry of a commutator by an element of the upper center
loses at least one central degree at each step.
More explicitly \([Z_c,\gamma_i]\le Z_{c-i}\) for \(c\ge i\)
by the three-subgroup identity and induction, so their
agreements on \(\gamma_i(G)\) are modulo \(Z_{b(v)+1-i}\).

For a height-\(j\) tree put \(v_s=1+(j-s)d\) and start with
\(h_0=b(v_0)+1\). Apply \eqref{short:cone-colour-centre}
to \(A\cap Q\) for the root. Apply its homomorphism
consequence to the two whole coordinate evaluations on
each genuine edge, which agree modulo \(L_e\cap Q\).
Thus every member of \(\gamma_{h_0}(T)\) simultaneously has
root in \(\prod_i(A\cap\gamma_{v_0}(Q_i))\) and actual edge
ratios in \(\prod_i(L_e\cap\gamma_{v_0}(Q_i))\).
These are factor bounds for the actual ratios of a full
passing tuple; no zero test on the individual factors has
yet been supplied.

For correcting one child's entire displacement, use the
affine action of \(C\) on \(V_e\oplus\mathbb Z e_0\),
\(V_e=d_e(L_e)\), with \(g e_0=e_0+d_e(g)\).
For a subgroup \(H\) of \(C\) with augmentation ideal \(I(H)\),
\(d_e(\gamma_b H)\subseteq I(H)^{b-1}V_e\), as
\(\gamma_b H-1\) is in \(I(H)^b\). Conversely the translation
image of \([L_e,{}_{b-1}H]\) is exactly \(I(H)^{b-1}V_e\):
the commutators supply the actual \((m(h)-1)u\) and their
products add. For \(H=Q_i\), after \(d\) steps this subgroup
lies in \(Q_i\) by its subnormal chain in \(C\), and the
remaining steps advance its lower central degree.
Thus for a child in \(\gamma_{d+v}(Q_i)\) one genuine
left ratio from \(L_e\cap\gamma_v(Q_i)\) can zero its
entire displacement. The bound is not a claim of a
different correction for each slot.

\paragraph{Extending a prescribed prefix and bounding the error.}
Let \(S_s\) be the genuine passing tuple group on levels
through depth \(s\) with all coordinates in \(Q\), with
restriction \(\pi_s:T\to S_s\) not assumed onto.
Let \(Y_s\) be the product over \(i\) of the actual passing
prefix groups on \(\gamma_{v_s}(Q_i)\); all factors are
normal in \(S_s\). We show
\(\pi_s(\gamma_{h_s}T)\le Y_s\) with
\(h_s=h_{s-1}+b(v_s)\). The root case is already proved.
For a true tuple in \(\gamma_{h_{s-1}}T\), take one
attained prefix factorization at depth \(s-1\).
At each new edge with parent product \(u_1\cdots u_a\)
and actual ratio \(k_1\cdots k_a\) from the above
\(L_e\)-factors, give factor \(i\) tentative child
\[
                 (u_1\cdots u_{i-1})^{-1} k_i
                    (u_1\cdots u_{i-1})u_i .
\]
The tentative products telescope to the old true child.
The \(i\)-th entry is in \(\gamma_{v_{s-1}}(Q_i)\) and
has a genuine \(L_e\) ratio. Use the preceding one-edge
argument, \(v_{s-1}=d+v_s\), to correct it to zero
without losing its \(\gamma_{v_s}(Q_i)\) bound.
The product may change; it now belongs to \(Y_s\) and
agrees on the old prefix. Its error from the actual
tuple is therefore in the genuine identity-prefix kernel
\(Z_s\) of \(S_s\). Only at this point are new leaves
independent: \(Z_s\) is the product, one group per new
leaf, of \(N_e=(L_e\cap Q)\cap\ker d_e\). Each \(N_e\)
is normal in \(Q\), since its translation homomorphism
transports linearly under conjugation. Applying
\eqref{short:cone-colour-centre} in each coordinate gives
\([Z_s,{}_{b(v_s)}S_s]\le Y_s\): the leaf factors embed
independently at identity prefix. Take the indicated
commutators modulo the normal \(Y_s\) to obtain the
induction statement. No surjectivity from a merely
passing prefix to a full future tree was used.

At depth \(j\) this proves (F) with
\[
               \eta=b(v_0)+1+\sum_{s=1}^j b(v_s)
                          =O((a+1)(j+1)^2(d+1)).
\]
The factors are exactly the passing \emph{full} tuple
groups in the common normal chart. This calculation
counts levels, not the cardinality of an old family.

\paragraph{The formal family and one simultaneous short list.}
\label{short:cone-list-domain}
Fix \(l\) for the actual raw predicates at this field entrance.
Count at most \(2l=O_A(1)\) original ordinary reader \emph{records},
using the bounded retained operands of
Section~\ref{short:actual-field-receipt}. A record carries its
whole maps and forced parent-address and ancestor restrictions;
it is not one independent term per earlier name, whole-map
value, or copied path. The bounded entry charts or genuine retained
tuple vertices, bounded local readers and one same-list ratio
suffice here. The actual reserve at one record is
\(r_0=O_A(x/\sqrt z)\), in field ordinary-plus-moving rank.
Take \(K\ge C_A(2l+1)(1+r_0)\), within the original
\(O_A(x/\sqrt z)\) cone reserve. The formal family is all eligible
perfect subgroups of the finite cover over a full
pointwise stabilizer of a primal and dual marking, with the thin
relative grades and rank at most \(K\) of
Section~\ref{short:cone-common-chart}. It contains the initial
marked terminals and their actual ancestors and is conjugation
invariant. Conversely an eligible formal enlargement of an
original node is already its original ancestor: the original
family is upward closed under these perfect enlargements, and
rank cannot increase along an enlargement. Thus the original
ancestor-closed shadow has exactly its true strict ancestors,
not new formal ancestors at the original nodes. The formal family
is closed under joins: the ordinary marks intersect
by \eqref{short:fixer-join}; on the common broad supported
complement the new quotient grades are subquotients of the
corresponding old grades, and the thin and strict-rank statements
of that section apply. At a fixed node the parent-label
join closure therefore has height at most \(K+1\), and a spanning
basis of at most \(K+1\) actual labels is obtained by adding a
parent only when the join strictly enlarges. There is no
algorithmic enumeration of the formal family.

For a list of at most \(2l\) original records let \(E_i\) be
their characteristic marked point terminals. Here at the
original record \(y\) the terminal is the stable term of the derived series of the
full actual point-stabilizer preimage over its indicated ordinary
mark, as in Section~\ref{short:obstruction}; it is not a separately
chosen minimal Hall lift. Use \(P_0\) in the finite cover
of this comparison, whose full marked preimage is being used
(or whose stable derived subgroup is being used).
For an already selected smaller operating cover first take its
own actual scalar kernel and use the inherited old grades; do not
claim that the scalar kernel of a larger cover normalizes an
arbitrary smaller operating group. A scalar-identity element of the
point stabilizer fixes the indicated ordinary heading and normalizes
that entire marked preimage. It therefore normalizes its characteristic
terminal. In particular
\[
        (P_0)_y\ \le\ P_0\cap N_{\Gamma_0}(E_i).
\]
This is the direction needed for the record orbit to map
onto the orbit of the terminal name. The inclusion
\(P_0\cap E_i\le (P_0)_y\) alone would not give this conclusion.
The elementary orbit grades of the name are quotients of those of
the record: use the same \(P_{0,j}\) and replace its point
stabilizer by the displayed larger denominator in every grade.
The maps are equivariant on the same retained complementary scalar.
This continues to hold in the joint stabilizer of preceding
names by intersecting and refining those old grades, not by sizing
an abstract old group or a freely re-ordered ancestor list.

Complete the ordinary primal and dual marks on the common genuine
chart. A stipulated strict ancestor uses its bounded name list
and the pointwise fixation of Section~\ref{short:cone-position-source-proof};
its whole map, when required, remains a separate indicated input.
These statements cover every original record in the untrimmed shadow,
including one used only in an inactive denominator. Nothing is
inferred about the orbit of an arbitrary noncharacteristic choice of
subgroup or reader.

In the already attained joint stabilizer of preceding
names apply the affine-prefix point fixation of the
inherited field construction: first quotient each prefix by
its kernel translations, use the scalar-fixed origin
from \(H^1\), and mark its remaining moving coordinates.
The preimage of the supported complementary stabilizer then has
actual lifts fixing that prefix. This is one charged moving
coordinate per original moving constituent on the corresponding orbit; the
restrictions inherit the earlier measured grades. Taking the
complete complementary frame and the stable term of the derived series \(Z\)
of the full joint stabilizer over its stabilizer gives one simultaneous
subgroup. It lies in every \(E_i\): the part of
\(N_{\Gamma_0}(E_i)\) over \(\pi E_i\) modulo \(E_i\) is a
\(p\)-group, since \(E_i\) covers \(\pi E_i\). Perfection kills
this quotient.

For the relative rank let \(A=P_0\cap\bigcap_i E_i\). At the
\(i\)-th cut refine its previous kernel intersection \(R\) by
the subgroups \(R\cap(P_{0,j}(P_0\cap E_i))\), where
\(P_{0,j}\) is the original central elementary series. Their
sections inject into the corresponding old relative grades,
equivariantly on the common supported scalar. Their total moving
multiplicity is at most the sum of the old ones. The interval
from \(A\) to \(P_0\cap Z\) is static: \(A\) lies in the named
joint stabilizer at scalar identity and normalizes its terminal
\(Z\), while \(Z\) normalizes \(A\). Hence
\([Z,A]\le P_0\cap Z\). The equivariant elementary refinement
comparison of Section~\ref{short:cone-common-chart} now gives
these same bounds on the intrinsic grades. On each relevant
commuting coprime cycle pair the character idempotents are exact
through the refined sections. Thus their two-cycle thinness test
holds on the whole intrinsic elementary grade; the thin splitting
there gives the required actual modules, not only a count of
composition factors. Charge the ordinary frame completion once. Thus \(Z\) is an eligible formal
common descendant within \(K\).

A compatible assignment of whole maps at formal nodes,
constructed by the genuine tuple descent, gives a single
whole tuple representative at that descendant. Its actual
restrictions realize the whole listed records and every indicated
old strict ancestor. This supplies the ordinary pair tests
and the one \(T\cup dT\) test of length at most \(2l\) on
the full ordinary shadow, before any effective masks. It
also supplies one common source preimage list when reading
a child ratio. The completed bijective readback is on this
original shadow, closed under its real old movement orbits. The
compatible formal assignment need not be bijective on arbitrary
extra nodes or give a common movement for an ineligible pair of
enlarged formal nodes. Every pair used in the original readback
is among the bounded original lists just tested; no short-list
enlargement of an already enlarged list is invoked.

\paragraph{The direct root start and the final readback.}
For an original node \(i\) let \(D_*=\bigcap_{E>i}E\) over
its strict ancestors (the full ambient if none). The
formal ancestors above an original node are exactly these
actual ones. The original subnormal bound persists for
\(P_0\cap D_*\) by intersecting the chains. Write
\(B_i(A)=A\cap D_*\cap N_\Gamma(i)\) and
\(W_i(A)=B_i(A)/(A\cap i)\). Only the root is required
to be the specified normalizing automorphism; each child is
an actual map satisfying its authentic ratio and
zero test, not a separately prescribed normalizing automorphism.

The root view of the one-edge supply gives the needed
simultaneous lift inside \(K_{D_*}\) directly. Put
\(U=C\cap D_*\), \(H=U^{[v]}\), and let \(d_0\)
be its original ambient defect before taking this
derived term. For \(a_0=\lceil\log_2(d_0+2)\rceil\),
a child guess in \(H^{[a_0]}\) has displacement in
\(I(H)^{2^{a_0}-1}V_e\). The first \(d_0\) repeated
brackets with \(H\) enter \(U\) and one more enters
\(H\); the same full-family translation calculation
supplies a correction there. Do this down the tree,
decreasing the requested derived index by \(a_0\)
at each edge and using one child as the next
parent. Its incoming full-family zero remains true.
Hence root projection of \(K_{D_*}\) contains
\((A\cap D_*)^{[j a_0]}\). This does not assume
\(A\) contains any of the child kernels.

Let \(b\) be the common initial gauge depth from
Section~\ref{short:cone-gauge} and \(u=j a_0\).
For a required automorphism in \(W_i(A)^{[u+b]}\), first
take its representative in \(B_i(A)^{[u+b]}\).
It is a root of a genuine tuple in \(K_{D_*}^{[b]}\),
by the preceding root-image inclusion and functoriality
of derived groups under surjections. Take one lift in
the derived term of the full free preimage of
\(K_{D_*}\). All coordinates of that tuple lie
simultaneously in every strict ancestor and its free
lift is in the starting gauge at each. For the additive
root-zero variant use \(A^{[1]}\) as the normal root
from the beginning and spend one additional derived
step on the desired old automorphism; \(B_i(A)'\) is still in
\(D_*\) and normalizes \(i\). No surjection from a
smaller zero-output root onto all old automorphisms is required.

Assign the literal identity tuple to every node outside
the downcone, including every other node of the same
original rank as \(i\). The strict-ancestor inclusion
just proved is exactly the initial compatibility with
these choices.

\paragraph{Store one word per node in the same free lift.}
\label{short:cone-one-free-descent}
Fix the whole passing tuple group for this correction and
one free epimorphism onto it, as in Section~\ref{short:cone-gauge}.
All tildes in the descent refer to full preimages in this one free
group. Write \(s_D=\tau-2\rho(D)\), where \(\rho(D)\le K\) is
the numerical rank, increasing downwards, and \(\tau=2(K+1)\).
For each fixed node store a single word \(w_D\). The invariant for
any two stored comparable nodes is the right difference
\[
                  w_E^{-1}w_D\in\Psi_{s_D}(\widetilde K_E)
                           \qquad(E>D).                 \tag{I}
\]
No word is changed after it is stored, and an independently chosen
lift of its finite image is not substituted for it.

For the initial apex \(i\), the root-image inclusion over the true
intersection \(D_*\) implies that a desired representative in
\(B_i(A)^{[u+b]}\) has one lift to a passing finite tuple in
\(K_{D_*}^{[b]}\): take the derived group of the root-image
inclusion, using the epimorphism from \(K_{D_*}\) onto its root
image. The full free preimage of \(K_{D_*}\) also surjects on that
derived group, giving one \(w_i\) in
\((\widetilde K_{D_*})^{[b]}\). For every strict ancestor \(E\)
of \(i\), inclusion of the full preimages puts this very word
in \((\widetilde K_E)^{[b]}\le\Psi_\tau(\widetilde K_E)\).
There is no separate choice over
different ancestors, and no prescribed child automorphism at \(i\).
For initial output zero use the already indicated root \(A'\)
and the additional derived step. The other initial words are
identity outside the downcone of \(i\). The outside is
ancestor-closed. This proves (I) for every initial comparable
pair, including the pairs with the apex.

Now take an unfilled node \(D\) whose strict ancestors are stored,
and put \(s=s_D\). Let \(E_a,E_b\) be distinct immediate parents.
Their \emph{actual} join \(J=E_a\vee E_b\) is an earlier stored node,
strictly above both. By (I) at those nodes, both
\(w_J^{-1}w_{E_a}\) and \(w_J^{-1}w_{E_b}\) belong to
\(\Psi_{s+2}(\widetilde K_J)\), since each parent's stage is at
least \(s+2\). Consequently
\(w_{E_a}^{-1}w_{E_b}\) belongs to that same group. The
two-stage rule of Section~\ref{short:cone-gauge} puts this
difference in \(\gamma_\ell(V_aV_b)\) in the one host
\(\widetilde S_D\). In its exactification step, a basis
spanning a label \(c\) means \(E_c\le\bigvee_{a\in P}E_a\);
the containment used for its gauge is monotonicity from that
actual larger join, not equality of \(E_c\) with the join.
These pair memberships concern the same already stored words.
Left translate all of them by the inverse of one parent word
and apply Section~\ref{short:cone-free-crt} once to the
normal sectors. Translating its answer back gives one \(w_D\)
such that \(w_{E_a}^{-1}w_D\in M_a\subseteq
\Psi_s(\widetilde K_{E_a})\) for every immediate parent.
With only one parent copy its word instead. This step does not
assert simultaneous filling from the finite pair memberships.

For a more remote ancestor \(E\), choose one immediate
parent \(E_a\le E\). If \(E_a<E\), the old difference
\(w_E^{-1}w_{E_a}\) is in \(\Psi_{s_{E_a}}(\widetilde K_E)
\subseteq\Psi_s(\widetilde K_E)\), and the new difference
\(w_{E_a}^{-1}w_D\) lies in the latter group by monotonicity of
\(\widetilde K_{E_a}\le\widetilde K_E\). Their product gives
(I) for \(E,D\); for \(E=E_a\) use the immediate assertion.
Thus propagation does not require simultaneous normalization of
all remote ancestors in the boundary host. It also leaves the
literal exterior words unchanged. The finite supply parameter
\(\eta\) is a lower-central depth in \(K_J''\); the root leaf
and derived budgets are still \(b\) and \(u+b\), respectively.

Taking finite images of the words yields the full restrictions
at every comparable pair, coordinate by coordinate in the
same tuple. For each required bounded list take its
one genuine formal common descendant. The image of its one
stored word gives a single true passing tuple for that list;
it is not asserted to realize the assignments on all lists
at once. The remainder of the true readback uses precisely
these whole bounded-list witnesses.

At the end any tested list of at most \(2l\) original ordinary
operands has its genuine formal common descendant by
Section~\ref{short:cone-list-domain}, with the ordinary
ancestor closure already forced on these operands. In
particular use the one list \(T\cup dT\) for each applicable raw
normalizer test. The constructed representative there gives
the whole true tuple, with each component in \(C\). Conjugating
the required genuine \(d\in D\) by that component supplies its
actual \(D\)-image, since \(D\triangleleft C\). This is one
common short-list reserve, not a doubling at every copy depth.
Read each child ratio on the parent preimage of the tested list
to use this same witness for both components. Include
the older output and identity tests and the
same pair/bijectivity checks. Thus the formal descent
gives one simultaneous short-list witness on the
original readouts, including all old private
families. It does not posit a new domain or independent
per-slot corrections. The only free-tuple existence left
in this argument is the simultaneous filling on the
normal products in Section~\ref{short:cone-gauge}.

\subsection{Extending compatible cosets in a free group}
\label{short:cone-free-crt}

Let \(S\) be one ordinary free group and \(I\) a finite nonempty
set with the true join closure and normal subgroups \(M_i\) of \(S\).
Let \(h\) bound the dimension of the poset of nonempty flats.
For each proper flat \(F\) use
the normal sector \(R_F\le\bigcap_{i\notin F}M_i\) in \(S\).
Put \(V_i=\prod_{F:i\notin F}R_F\), and for a nonempty flat \(C\)
put \(F_C=\prod_{F:C\not\subseteq F}R_F\).
Thus \(F_{\operatorname{cl}J}=\prod_{i\in J}V_i\); the sector
factorization, not just this equality, will be used below.
Suppose
\[
        s_i^{-1}s_j\in\gamma_\ell(V_iV_j),\qquad
        \log_2\ell\ge h+5 .                                  \tag{PA}
        \label{short:cone-free-pairs}
\]
Then some \(s\in S\) has \(s_i^{-1}s\in M_i\) for all \(i\).
Left-translate first if all differences but not the representatives
are already in \(S\).

\paragraph{Fill on the flats.}
For \(C\) use the simplicial group \(G_C\) in degree \(n\)
with constant factor \(F_C\) and a free product of copies of
each active \(R_F\) (\(C\not\subseteq F\)), one for each
nonconstant monotone threshold \(a:[n]\to[1]\).
Precomposition takes such a copy to the resulting threshold copy,
to its inclusion in the constant factor for constant zero,
or to identity for constant one. Write \(G_C^S\) for the same
free product with constant factor \(S\).
All these are literal inclusion diagrams when a flat grows.
The \(G_C\) are connected because the sector edges connect
their generators of \(F_C\) to identity. They are free simplicial
groups: choose free bases in \(F_C,R_F\) by Nielsen--Schreier;
a degeneracy is precomposition by a surjection, so it takes
a nonconstant threshold to another such threshold and preserves
the replicated bases. No compatibility of free bases across
flats is required. By Curtis's connectivity theorem
\cite[Theorem 7.2]{short:Curtis}, the \(\ell\)-th term of the
lower central series of a connected free simplicial group is
at least \(\lfloor\log_2\ell\rfloor-1\) connected. Thus
\(\gamma_\ell G_C\) is \(h\)-connected by
\eqref{short:cone-free-pairs}.

The subsets \(X_C=s_i\gamma_\ell G_C\) of \(G_C^S\)
are independent of \(i\in C\) by \eqref{short:cone-free-pairs},
and include from flat to flat. In the homotopy-limit model
on chains, choose \(s_i\) at each flat \(C\) for some \(i\in C\).
Extend each successive simplex into \(X_C\) for its final flat
\(C\), using connectivity to fill the boundary; there are
no nondegenerate chains of dimension greater than \(h\).
The face at the last flat maps by the inclusion.
This is a coherent point on the flats. Pull it back along
\(J\mapsto\operatorname{cl}J\) to the diagram on nonempty
subsets. Write \(X(J)=X_{\operatorname{cl}J}\).

\paragraph{Restricting the normal subgroups to the test coordinates.}
Use \(L_A=\bigcap_{i\in A}M_i\), \(L_\varnothing=S\).
For disjoint \(A,J\) let \(C^A(J)_n\) be the group of
functions on \([n]^J\) generated by constants in \(L_A\)
and suffix orthants on \(B\subseteq J\) with value in
\(L_{A\cup B}\) (identity off the orthant).
The simplicial operators precompose every axis.
Write \(C(J)=C^\varnothing(J)\); adding axes extends a
grid independently of the extra coordinates.

Use the simplicial replacement \(X'(J)\) for
\(\operatorname{hocolim}_{\varnothing\ne I'\subseteq J}X(I')\):
a bar piece on a chain \(J_0\subseteq\cdots\subseteq J_r
\subseteq J\) has value in \(X(J_0)\) and parameter
\(\Delta[r]\). Its natural augmentation to \(X(J)\) is
a weak equivalence, by appending the terminal object \(J\)
to the bar chains. We give one map of these pieces to
\(C(J)\) satisfying the bar identifications \emph{literally}.
For an \(n\)-simplex parameter \(\tau:[n]\to[r]\),
send the constant factor \(S\) to constants. A value
\(g\in R_F\) in the threshold copy \(a:[n]\to[1]\)
at \(J_0\) gives at \(u=(u_k)\in[n]^{J_r}\) the value \(g\)
exactly when
\[
        k\in J_{\tau(u_k)}\ \Longrightarrow\ a(u_k)=0
                       \qquad (k\in J_r\setminus F);
\]
else give identity. Each condition is a prefix interval
of its axis, by monotonicity of \(a,\tau\).
A prefix box is a sum of signed suffix-orthant indicators,
by expanding the product of complements. For this one
value \(g\) these are commuting powers of \(g\), and every
used axis \(k\) satisfies \(R_F\le M_k\). The formula
therefore gives an actual grid and, for fixed \(\tau\),
a homomorphism on the entire \(R_F\). At least one axis
in \(J_0\setminus F\) is always active: constant zero
gives the constant grid and constant one the identity.
Thus the maps respect the endpoint relations and the
simplicial operators. Choosing subchain or repeated chain
by any order map \(\lambda\) simply replaces \(J_{\tau(u_k)}\)
by \(J_{\lambda(\tau(u_k))}\); coordinates outside its last
member are ignored. At the first member every originally
active sector still occurs through the inclusion of sources.
These are all bar face and degeneracy identities.
Extend independently of the axes in \(J\setminus J_r\).
This gives a strict natural map \(X'(J)\to C(J)\).

Objectwise weak equivalence of the augmentation gives
the equivalence on homotopy limits. Lift the coherent
component already obtained from the flats and map to
the grid homotopy limit. At a singleton the bar object
is just \(X(\{i\})\). Its vertices have constant coset
\(s_i M_i\) since \(F_{\operatorname{cl}\{i\}}=V_i\le M_i\).
Thus the constructed component has exactly these
singleton evaluations; no independent evaluations on
other physical maps are claimed.

\paragraph{Reading one original representative.}
For clarity, the target calculation needs delooping.
Adding an axis \(i\notin A\cup J\) to \(C^A(J)\) gives,
at a fixed degree on the other axes, a list of grids
with one common image modulo \(C^{A+i}(J)\).
Indeed read the first grid and its successive differences
on \(i\)-suffixes. This subgroup is normal: commutators
of orthants are supported on their intersection, with
\([L_U,L_V]\le L_{U\cup V}\).
The list is the quotient's \v Cech nerve, with contractible
fiber over each value. On diagonals it is therefore
equivalent to the quotient; the original grid inclusion
corresponds to the epimorphism with strict kernel
\(C^{A+i}(J)\). Take classifying spaces before iterating
the fibers: in each direction the based fiber is
\(BC^{A+i}(J)\), since the quotient is onto already in
degree zero. These comparisons respect the other axes.
The total fiber over identity of
\[
     BS\longrightarrow
        \operatorname{holim}_{\varnothing\ne J\subseteq I} BC(J)
\]
is \(BL_I\), which is connected.
The homotopy exact sequence and looping now give
\(S\twoheadrightarrow
\pi_0\operatorname{holim}_{\varnothing\ne J\subseteq I} C(J)\).
Singleton components are the quotients \(S/M_i\).
Hence one \(s\) has all the prescribed cosets, as required.

This is the final sector filling, not the preceding all-basis
exactification. Its rank-only sufficient depth does not lower the
\(M+1\) exactification suffix. Neither flags, sectors nor these
simplicial objects are enumerated during the graph algorithm:
the conclusion supplies one representative in the same free
preimage, and the existing exact physical readback uses its image.

\section{Predecessors and simultaneous local witnesses}
\label{app:Q}\label{short:cone-fresh-source}

A prescribed map at a node must agree with all its predecessors.
Two counts enter at different points of the proof. The number of
predecessors bounds the length of the lists on which agreement is
tested. The number of successive stages bounds how often a rank
estimate depends on an earlier one. Many nodes can be treated in
the same stage, so the second count can be much smaller than the
first. We give the list bound first and return to the stage count
in the final subsection.

\paragraph{Counting predecessors.}
In the complete cone of Section~\ref{short:cone-common-chart},
a rank-\((s+u)\) node has at most
\[
                           (1+2q^s)q^{2u}                         \tag{N0}
\label{short:cone-immediate-count}
\]
immediate overgroups. Fix on a spare two-plane a noncentral
\(p'\)-element \(d\) with \(\operatorname{rank}_F(d-1)\le2\)
on either moving constituent (\(-1\) on the plane for odd \(p\), an
order-three plane element in characteristic two). For a
same-scalar overgroup, some kernel conjugate of its
same-order lift in \(D\) lies outside \(D\); otherwise the
normal closure remains in \(D\), while it covers the whole
stabilizer and leaves only a perfect \(p\)-quotient. This
conjugate and \(D\) generate the overgroup: the generated
group's terminal covers the scalar and its solvable quotient
is a \(p\)-group, killed by \(D\) and the \(p'\)-lift.
Immediacy now applies.

For a changed scalar pair, say releasing \(v\) in the
primal mark, choose \(w\) in the plane moved by \(d\), and
\(\lambda\) killing that plane and the retained primal mark,
with \(\lambda(v)=1\). Set \(g=1+w\lambda\).
Put \(d'=g d g^{-1}\), the conjugate used for the new mark.
The subgroup generated by \(T_D\) and \(d'\) contains
\(d'd^{-1}=1+(w-dw)\lambda\), and hence the conjugate of
\(T_D\) by this shear. The formula follows by conjugating
\(d\) with \(g\), using that \(\lambda\) vanishes on the
plane. Since \(w-dw\) is nonzero in the spare plane, the
shear moves the released vector outside its old marked
subspace. Identity~\eqref{short:fixer-join} gives
the whole released stabilizer. Every \(p'\)-lift of this fixed
\(d'\) generates its immediate overgroup together with \(D\).
The dual construction is identical. There are at most
\(2q^s\) possible releases.

Count lifts of this one generator grade by grade. Let \(D_i\)
be the old grade image and \(E_i\) its span under the
specified scalar stabilizer, so \(E_i\) lies in the grade image
of every compatible overgroup. In the unchanged case use
\(E_i=D_i\). Two possible equal prefixes differ in the
next grade by \((d'-1)\) of a vector, because both are
\(p'\)-lifts of the same order and the norm for that
cyclic action kills their difference. Modulo
\((d'-1)E_i\) there are at most \(q^{2u_i}\) such classes:
\(d'\) is conjugate to \(d\) in the specified stabilizer and the
old quotient has \(u_i\) moving constituents over the field and a trivial part.
Coprime averaging identifies the intersection of the
difference image with \(E_i\) with \((d'-1)E_i\).
One full representative per class suffices at each grade:
conjugate by an actual lift of the needed vector in the
compatible overgroup, preserving the previous prefixes.
For unchanged marks the lift is in \(D\), so this preserves
the generated group; for a changed mark every such lift
works there. At full depth the generator and \(D\)
determine the group. Multiplication of the bounds proves
\eqref{short:cone-immediate-count}. In particular the number
\(h_*\) of all old ancestors satisfies
\(\log_2(2+h_*)=O((K+1)^2\log_2(2q))\) by the strict
rank chain bound. This is a count of genuine nodes, not
an instruction to enumerate their independent images.

\subsection{The input to the predecessor construction}
Use the old ordinary shadow of the selected genuine field
set of allowed maps, with its pre-existing terminal fibers, true full
maps and inherited masks. The current sources have the
fixed indexed copy tree of height \(j\). Each copy acts
on that same old shadow, closed under true old predecessors
and old affine movement orbits. The field star in the
current set of allowed maps is actually chosen over the field: its
operating perfect subgroup fixes each retained top-marked label
\(F\) on the selected shadow and covers the supported complement
on these axes. The full transported group before the zero test, earlier
joint ratios, and the actual \(F\)-indexed \(\chi\) tests
and origins are retained together in the presentation
over the full field. Fixed \(F\) is asserted on this
selected complement, not throughout an augmented cover or on
individual movable attachments. Old augmented copy arms are original
raw literal roles with genuine readouts and do not become private
zero edges. On an edge \(e=(u,v)\) for a sealed marked type, the normal
\(p\)-subgroup \(L_e\) is the prescribed \(C_i\). At a
parent \(h\)-lift the private-zero rule is applied to the
\emph{whole} retained family of one \(F\), giving one
actual lift \(k h\) with \(k\in C_i\). This uses the true
image condition before the zero test \(d_{i,F}(h)\in d_{i,F}(C_i)\)
at the retained origins for every allowed parent.
Different \(F\)'s
are independent only on their verified common-prefix
kernel. Old public probes, active maps and previously
frozen identities are retained. Thus the old joint
list and relative-map tests give the homogeneous
source \(W\) and lifted \(p\)-cover of the supported
field scalar. In it each required old pair in a single
copy has an old representative. On each tested list in the transported parent target, the ratio of the child map to the parent map agrees with an element of \(L_e\); this condition is closed under product
and inverse by true normalization there. We use those
real source properties, not an extension of a previously
chosen prime star, and never assert that the whole
multi-copy tuple has one old representative. The
inputs needed here are precisely the old retained source,
full-list recognition, and same-characteristic private-zero
lifts; the ordinary \GroupClass{} caller and its outgoing
rows are not redefined.

\subsection{The invariant for predecessors}
In this calculation \(L_e=C\cap K_i\) is the ratio kernel of the
\emph{whole} transported sealed marked family at edge \(e\), over
its entire old exterior. Work in the actual unwound Hall-orbit
presentation of \(\Gamma_0=CH_1\) from
Section~\ref{short:physical-q-heredity}. Both \(C\) and the
\GroupClass{} minimal-cover kernel of \(H_1\) fix the retained
marked selector value \(F\); we did not use the unminimized
augmented kernel for this. Thus a representative of
\(u\in P_0\) fixing \(F\) transports the full collection of
attachments of that completed type before its zero test and its outside roles
setwise, by the actual completed-product transport of
Section~\ref{short:boundary}. Individual attachments and maps
can move. The group \(K_i\) is exactly the intersection in
\eqref{short:boundary-kernel} of the group before the zero test
\(\widehat T\) with identity on the whole outside-role union.
This transport preserves both, hence preserves \(K_i\); it also
normalizes \(C\). Therefore \(uL_eu^{-1}=L_e\) in the
corresponding typed chart. This proves that the whole ratio
kernel is the same along the real movement orbit in one copy.
Normality of a single attachment kernel or retention of a
smaller effective mask would not suffice. Old augmented arms
are not among these sealed ratio edges.
On a nonroot copy \(v\) over edge \(e=(u,v)\) use the
old node
\[
                  F_e(D)=\langle D^\ell:\ell\in L_e\rangle .
\]
It is an eligible perfect old enlargement with the same
old scalar as \(D\), lies in \(D L_e=L_eD\), and is
\(L_e\)-normalized. The formula is monotone, transported
under the old action, and constant on \(L_e\)-conjugacy
classes. The pointer
\[
                          (v,D)\longmapsto(u,F_e(D))        \tag{P1}
\label{short:cone-predecessor-pointer}
\]
is transported by the entire true source group: at \(D\)
and its ancestor \(F_e(D)\) the parent's maps restrict
from one old representative, and the child's image of
\(D\) is an \(L_e\)-translate of its parent's image.
These two images have the same \(F_e\). The cross-copy
pointer is a predecessor \emph{name}, not its whole map. Keep
any required earlier whole-map identity as its separate bounded
literal predicate on the displayed maps; within a copy
use actual restriction for an indicated ancestor map. Neither
identity follows from equality of the two names. Together with the
strict old ancestors in each same copy,
\eqref{short:cone-predecessor-pointer} gives a predecessor
structure of strictly decreasing integer grade
\(\rho(D)+\operatorname{depth}(v)\), where \(\rho=s+u\).
All its underlying old nodes contain \(D\); all their
headings are contained in those of \(D\), and only the
single path of copies to the root is used. There are at
most \((j+1)(h_*+1)\) predecessor names. In particular
neither an independent frame nor an independent moving
count is attached per predecessor or copy.

If \(F_e(D)>D\), it is constant on the real old affine
movement orbit of \(D\): for \(u\in Q_D\) the same whole kernel
gives \(F_e(uDu^{-1})=uF_e(D)u^{-1}=F_e(D)\), since \(u\) lies
in every strict ancestor. The same is true
of all strict predecessor lists, since old strict
ancestors agree along the movement orbit and all further
predecessors are taken from those names. Thus previous
masks retain the entire movement orbit. At a root use the
actual movement rule of Section~\ref{short:cone-movement}. If \(F_e(D)=D\), then \(L_e\) normalizes
\(D\) and all its old translates. The child destination
\emph{name} is already prescribed by the exposed parent
at \((u,D)\) and the true ratio; no new movement is
exposed, although the child full map can still differ.

\subsection{Differences at the free stage}
Expose the new abelian output and any surviving
old stationary root shifts before node movements; keep
the old reference core and its actual frozen identities.
At a fixed prefix use true whole-map cosets modulo the
successive derived subgroups of
\[
 W_D(U)=
 \frac{U\cap J_D\cap N(D)}{U\cap D},
       \qquad U=A\ \text{at the root},\quad U=L_e\
       \text{at the child}.
 \tag{P2}\label{short:cone-intrinsic-loop}
\]
Here \(J_D\) is the intersection of the old strict
same-copy ancestors, enforcing identity of their whole
maps, not their setwise normalizers
(Section~\ref{short:cone-movement}). The group \(A\) is the
old true normal root. These are the
intrinsic automorphism groups for the actual edge, not intersections
of derived subgroups taken in a larger group.

The exact difference calculation is worth making explicit.
On the common target compare two joint witnesses by inversion,
keeping the old masks and predecessor identities. At a
nonroot the parent component has a representative
\(n\) at \(D\) whose restriction to the full
\(F_e(D)\)-fiber is identity. This is the old joint pair
test at \(D,F_e(D)\) in that component, whether or not
\((u,D)\) is in the new position list. The pointed old
fiber stabilizer gives \(n\in F_e(D)\le L_eD\).
Consequently its action on the whole \(D\)-fiber is that
of an element of \(L_e\). Composing with the actual
ratio at the parent destination supplies the child
whole map by a true \(L_e\) element. The movement phase
fixed the node, and full restriction fixed each old strict
ancestor, hence the element is in \(J_D\cap N(D)\).
At the root the same calculation starts in \(A\).
This proves \eqref{short:cone-intrinsic-loop} for the
differences, with real abelian derived sections and
transported action there. A representative ambiguity in
\(D\) is trivial in this quotient. Identity of the
parent \emph{name} alone would not prove it.

At the free stage take the old cone correction on
the whole subtree below \(v\), at old node \(D\), with
root \(U\) from \eqref{short:cone-intrinsic-loop}.
At a child use \(U'\) for the apex to kill that edge's
own additive zero on the entire tested \(F\); one extra
initial derived step suffices, since the derived of the
actual numerator in \eqref{short:cone-intrinsic-loop}
lies in \(U'\) and maps onto the derived of the
quotient. At a root set old additive shifts zero.
Sections~\ref{short:cone-finite-apex} and
\ref{short:cone-free-crt} supply this correction with
the same source, finite normals and one genuine
free group, not just pair-compatible finite images.
Restrict its full old tuple to the shadow and place it
at \(v\), extending by identity on the parent and other
branches. Its possible other changes are precisely in
the downward cone of \(D\) in the affected subtree.
Earlier frozen cores are ancestor closed; outside such
a core this downward cone misses its earlier nodes,
and inside a fully prescribed earlier core the current
automorphism coordinate was trivial already. At a partly
prescribed old rank use the deep automorphisms after the old
movement and earlier abelian quotients; other names of
the same old rank remain fixed. Nonroot corrections
leave the new root output \(\delta'\) unchanged.
At the root \(\delta'\) is the actual cut defining \(W\):
take the deep automorphism beyond every old movement and abelian
quotient defining that cut, or take the original full
additive zero if the cut is at the initial output.
Old additive zeros alone do not control an arbitrary
new thin output. These statements hold for every
retained identity cut, so the embedded tuple is in the
actual \(W\) with its current output zero. Every changed
key other than \((v,D)\) has
strictly greater grade: either a later copy or a
strict old descendant. This is the required true
independence at a free stage, after the real past
identities, not a product rule for raw witnesses.

\paragraph{Actual sites and source classes.}
A site records the intrinsic old projected heading and
the already exposed predecessor names. Forgetting to an
earlier predecessor deletes requirements, including at
the canonical parent, whose old heading lies under
the child's and whose predecessor set is contained in
its list. At a movement orbit this list is constant;
at a deterministic movement the already exposed parent
transports the name. Hence at a cut the unexposed
classes are indexed by copy, grade, full old heading
and the exposed predecessor names (including own name
after movement). The previously inherited masks take
whole classes by forgetting. One genuine representative
on a position and its closure transports the entire
class bijectively to the matching target class: the
representative and inverse respect the displayed
incidence, while the true pair tests give consistency
with previously prescribed images. Thus the homogeneous
cosets use the original target, not a fabricated
target constructed from marginal images. Full
assignments still satisfy the original complete-copy
recognition tests and conversely; we added only actual
restrictions of those witnesses.

\subsection{The whole predecessor list and the source coset}
\label{short:cone-position-source-proof}

First we give the finite-size test for the \emph{actual} possibly
nonsplit cover. Let \(J\) be a finite perfect group with a normal
\(p\)-kernel and scalar image \(T\). Suppose that the indicated
supported \(S=\operatorname{SL}_h(q)\), \(h\ge3\), normally
generates \(T\). If \(J\) acts on a set of size
\(L<q^{h-1}-1\), it fixes that set pointwise.
Indeed a proper subgroup of \(S\) has index at least
\(q^{h-1}-1\). For the nontrivial action on its cosets, the
first-row transvection group \(E\simeq(\mathbb F_q^{h-1},+)\)
acts nontrivially since its conjugates generate \(S\).
The complex permutation module then contains a nontrivial
\(E\)-character. Via the trace pairing the complementary
\(\operatorname{SL}_{h-1}(q)\) permutes the \(q^{h-1}-1\)
nontrivial characters transitively; distinct character spaces
are linearly independent. Now retain a minimal subgroup of \(J\)
over this supported \(S\). If it moves a position in the set,
its proper stabilizer projects to a proper subgroup of \(S\)
by minimality, so its orbit has size at least that index.
It therefore fixes the set. The action kernel contains its
normal closure in \(J\), which projects onto \(T\); the
remaining image is a quotient of a \(p\)-group and is perfect,
hence trivial. This argument does not assert that an abstract
simple section of a permutation group is a faithful subgroup
on the same permutation domain.

Apply this test at the stable term of the point stabilizer of the
old position, over its retained ordinary mark. At a whole-map
position the node \(D\) is fixed. At an unprescribed movement
position only the whole \(O_D\) is fixed; do not pin a member
of it for this argument. By Section~\ref{short:cone-movement}
all members have the same full strict ancestor list, so its
position stabilizer preserves that list setwise. The lists of
cross-copy predecessor names are transported too: apply the
canonical map \eqref{short:cone-predecessor-pointer} with the
same whole ratio group, not one attachment kernel. Iterating
this predecessor operation preserves the list as a set. It
does not impose an identity on a predecessor's whole map.
The indicated scalar normally generates the ordinary full
stabilizer by Section~\ref{short:cone-common-chart}; for a supported
scalar preimage use that scalar itself. The finite-size test
thus fixes each member individually in the terminal,
also when its own node in a movement orbit can move.

Here is an explicit reserve for this step. Since \(s+u\le K\),
\eqref{short:cone-immediate-count} is at most \(3q^{2K}\).
The ancestor chain has length at most \(K\), whence
\[
   h_*+1\le 2(K+1)(3q^{2K})^K.
\]
Indeed, every ancestor is reached by a chain of immediate
steps. At each length we bound the number of endpoints
by the number of chains with the maximal branching bound.
Summing over all permitted lengths also covers the empty chain.
For one position use its one path of copies of length at most
\(j+1\). For \(b\) bounded retained operands, or a retained
intrinsically specified bounded set of parent readers, take
\(L=b(j+1)(h_*+1)\). A sufficient complement is
\[
  h\ge \max\{30,\,2+\lceil\log_q(L+2)\rceil\}.
\]
The first term ensures the standing large-rank assumptions.
The second makes the lower bound on a nontrivial orbit in
the preceding finite-size test strictly larger than the
length of the list.
Thus the extra absolute reserve is
\(O(1+K^2+\log_q(2+b(j+1)))\), before adding the indicated
own mark or genuine omitted frame. Here \(b=O_A(1)\) is the
retained bounded operand count, not the outer prescription
radius or the number of compatible alternatives for a reader.
For a reader given by compatible duplicates use the actual
duplicate convention of Section~\ref{short:actual-field-receipt};
the assertion does not fix an arbitrary reader among all such
alternatives. At the original \(K=O_A(x/\sqrt{\log_2(2q)})\)
and \(j=O_A(\sqrt x)\), this is at most \(O_A(1+x^2)\)
in the independent initial scalar reserve. Take its maximum
over simultaneous sites. On later genuine smaller restrictions
inside the same marked position stabilizer the original
pointwise fixation is inherited: the new perfect subgroup is
inside the old perfect restriction because it lies in its
preimage. Transported sites inherit it by conjugation. Do not
re-estimate the old list size from the new small rank. This
test imposes no paid enumeration of the ancestors or of the
elements of a minimal subgroup.

This also makes the coefficient assertion at movements
explicit. Let \(\mathcal T\) be the retained stable term of the derived series
for \(O_D\). Its actual scalar fixes the ordinary mark of \(D\).
In the real cover it lies in each individually fixed strict
ancestor \(E\): the part of \(N(E)\) over \(\pi(E)\) modulo
\(E\) is a \(p\)-group, killed by perfection. In the lifted
flat cover of Section~\ref{short:physical-q-heredity} use
instead the action of \(\mathcal T\) on the \emph{whole}
\(E\)-fiber in that copy. For \(t\in\mathcal T\), compose its
old operating lift with the actual \(C\)-representative on
that fiber, in their stipulated source/destination order,
and take the class modulo \(E\). Changing the local
representative changes it by \(C\cap E\), so the class in
\((N(E)\cap\pi^{-1}(\pi E))/E\) is well defined. This
assignment is multiplicative by composition of whole
maps on that same fiber. Perfection kills the actual
\(p\)-quotient. We did not choose one simultaneous global
representative over different \(E\)'s.
For \(t\in\mathcal T\) choose an old representative
\(r\) on the whole map at one \(D\), after the actual
operating lift in this copy if needed. Its ancestor
restrictions are those same whole maps, so \(r\in J_D\).
It represents the movement on the entire \(O_D\): the pair
test at \(D,D'\) for any \(D'\in O_D\) can only change its
homogeneous representative by \(C\cap D\), which fixes every
member of the orbit. This requires no single genuine map
on all the whole maps at other orbit members. Choose
\(d\in D\) over the scalar of \(r\) and write
\(r=vd\), \(v\in Q_D\). On the true torsor \(Q_D/U_D\) this gives
the linear action of \(d\) followed by translation by \(v\).
The choice of \(d\) does not affect the linear action since
\(D\cap P_0\le U_D\) and \(Q_D/U_D\) is elementary abelian.
Filter it by the images of \(Q_D\cap P_{0,i}\).
These elementary sections are subquotients of the old
\(D\)-relative grades: if
\(a\in Q_D\cap P_{0,i}\) lies in \(P_{0,i+1}(P_0\cap D)\),
its factor in \(P_0\cap D\) lies in \(U_D\) and the remaining
factor lies in \(Q_D\cap P_{0,i+1}\). This proves the
subquotient assertion equivariantly for the scalar;
the old thin test and elementary splitting give the same
moving bound. At a fixed whole-map position the same
normalizer argument with \(D\) itself puts each such
representative of the terminal in \(D\). Its commutator
with a numerator representative of
\eqref{short:cone-intrinsic-loop} lies in \(D\), since that
representative normalizes \(D\), and in \(U\), since the
indicated root or whole-child ratio group is transported by
this stabilizer. It is trivial in the quotient. These are
the coefficient actions, not stationarity of the
original new output as a whole.

Finally, consider the homogeneous row/locality query on one
fixed source shadow with unrestricted targets in its
old domain, at the same inherited
exposure and prior prescription. Use the full old ordinary
heading (including its fixed outside part), copy and grade
and the exposed predecessor names to define an unexposed
class. Earlier restrictions are tested by forgetting data
within this description, so the source contains the whole
class. Movement already prescribed is read at any retained
member, with equality on the old pair. At a remaining class
the earlier data determine the target class. To see its
size, choose a representative of the whole map
of one member in its old copy. The representative realizes
all its same-copy ancestor \emph{names} and maps by the
restrictions of that one map. For cross-copy predecessor
names use \eqref{short:cone-predecessor-pointer}, which
commutes with this genuine action because its ratio group
is the same transported whole family; iterate toward the
root. This realizes the predecessor names of that member
without a request for one representative of all copies'
whole maps. Such maps, if prescribed, stay separate tests.
The representative and its inverse give a bijection of the
full old classes described by the headings and these names.
Pair tests make the virtual witness injective on the class,
so it maps onto this same target class. No assertion here
says that the old homogeneous group preserves newly computed
effective marks. Hence any two witnesses of the same
preceding values have the same entire target shadow; this
also covers fixed output positions.

\subsection{Tests within an inherited family}
\label{short:free-exposure-closure}
Fix the outer star \(X\) and its attained preceding root identities.
The full literal tuple group on its untrimmed ordinary shadow is
\(\widehat W_X\) from Section~\ref{short:physical-q-heredity}.
In the flat locality induction, on a bounded list of retained entries
require the whole list to be the reading of one element of this
\emph{full} tuple group. The operands are the original addressed whole
maps and bounded output readings, including the true pair tests.
This choice of short tests makes no change to the full-flat problem:
every member of \(\widehat W_X\) passes, and each defining literal test
of that group occurs on such a list. In particular the full group has
already unwound the sealed projected conditions to parent/child ratio
tests and actual literal zeros. The raw normalizer test on \(T,dT\)
is checked on the full ordinary shadow, where both lists occur as in
Section~\ref{short:raw-local-normalizer}. It is not legitimate to
assume that \(dT\) survives a later effective mark. On an inherited
flat star we use the true tuple image on its matching retained list,
not the normalization assertion on a substituted, shortened domain.
These are structural tests only; neither the group nor its list
images are new algorithmic inputs. This convention is only for the
inner flat induction, not a test of membership in a global older
\(C_i\) in the outer induction.

At an exposure let \(S\) be the retained source, and let \(e,f\) be
two witnesses on \(S\) for the same entire preceding prescription.
Their target set is the same by the preceding class argument.
For any bounded list \(T\) in \(S\), choose \(f_0\in\widehat W_X\)
agreeing with \(f\) on \(T\), and \(e_0\in\widehat W_X\) agreeing
with \(e\) on \(e^{-1}fT\), which is a list of the same length in
\(S\). The element \(e_0^{-1}f_0\) realizes the whole difference
on \(T\), including its actual output readings. Thus \(e^{-1}f\)
passes every retained test and has the preceding identities. A
witness with those identities has image \(S\), by comparing with
the identity witness. Right composition by such a witness preserves
the prescription by the same matching-list argument. This proves the
source coset, and its joint abelian image, without choosing
one original map or one full-flat extension of a partial
witness. Apply this separately on the two homogeneous sides and in
each fixed-index copy.

For the whole-map difference at a nonroot key \((v,D)\), use one
of these true tuple tests on the child map at \(D\) and the earlier
\emph{whole} parent map at \(F_e(D)\). The latter is identity in
the source comparison. In that tuple, use the old pair
representative for the parent at \(D,F_e(D)\), even if the
parent's key at \(D\) was not itself displayed. It belongs to
\(F_e(D)\le L_eD\), so its action at \(D\) is that of an
element of \(L_e\). Use the actual ratio on this transported
fiber, to obtain a representative of the child map in \(L_e\).
For every strict same-copy ancestor \(E>D\), the child map
restricts to its already prescribed whole identity there. This can
be verified by separate pair tests using the same given whole
child map: changing its local representative by \(C\cap D\)
does not affect restriction to \(E\). Thus the one child
representative is in \(J_D\), and the prescribed movement puts it
in \(N(D)\). At the root start with its homogeneous group.
This gives the single intrinsic automorphism group of
\eqref{short:cone-intrinsic-loop}; it does not use the intersection
of an ambient derived image with the ratio image.

\paragraph{One fixed prefix, then one choice per whole fiber.}
At the free step the last prescribed map quotient is the right
source quotient by \(W_D(U)^{[c]}\) at each underlying key. Thus,
even if two allowed values of this key were read in different stars,
their difference lies in this same subgroup. Use a common \(c\)
large enough for the actual cone correction above. At a nonroot key
its true apex is in \(L_e'\), killing the edge's whole additive
zero, and all descendant edges are filled by the true tuple
construction. The embedded correction leaves the common parent and
all other branches at identity. This is a legal extension by
identity because the unchanged \emph{whole exterior} contains every
read-across map; a genuinely tied block remains a single actual
edge/kernel and is not factored. At the root the older additive
outputs are killed at their normal homogeneous root. When a
flat output is an old movement or derived-map cut, the same
correction preserves that cut by support below the intended node
and by its depth at the one own old key. It does not kill an
unrelated thin output by additivity. A key already exactly fixed by
an inherited prescription has no nonidentity difference to apply.

The correction is a member of the full literal tuple group with
the required earlier identities. In the grade
\(\rho(D)+\operatorname{depth}(v)\) it acts only on the indicated
whole fiber, fixes its destination name, and leaves every earlier
entry unchanged; all other possible changes are to strictly later
keys. Its restriction preserves a smaller inherited source, since
the retained classes are defined by their full old headings and
the earlier predecessor names, all unchanged. For one chosen witness
on a star, multiply these corrections at its retained keys. At
the current grade the actions on distinct keys do not interfere;
commutation at later entries is not needed. Choose the desired value
of each as-yet unprescribed \emph{underlying} key from any star
containing it, using the prescribed value where present. Observing or
duplicating one fiber does not give another independently selectable
key. Every star of the full-prescription rank now has a witness of
those same full choices over the same preceding prefix. Use the
next exposure's assertion on the same inherited system, or the
literal final test if this is last. The product is an existence
argument, not a search over the possible corrections.

At the last flat exposure the complete choice specifies the actual
tuple, not only its marginal values. A defining list has the bounded
number of genuine operands in Sections~\ref{short:cone-list-domain}
and~\ref{short:independent-flat-reserve}. Complete their effective
marks in one allowed frame. All forced predecessors are retained
there by forgetting site data, with individual fixation supplied at
the original reserve by Section~\ref{short:cone-position-source-proof}
and inherited on the indicated later supports. No new mark is
charged for each member of a closed list. The witness on this
one star verifies the whole test; duplicate and pair tests verify
the common whole maps and the bijection. The result satisfies every
literal bounded test on the same chosen tuple, including all slots
of each child zero with the \emph{same} child map. The flat base has
no remaining projected older test. All extra room is the existing
initial bounded-list reserve, and a free exposure adds no abelian
transfer and no new shorter-template request.

\paragraph{Testing the ratio on all the original records.}
The preceding argument matched lists inside an inherited
family. We now check the ratios on the full ordinary shadow,
as required in particular by the outer comparison. This shadow
is closed under the earlier movement orbits. An effective mask
may restrict the displayed keys, but both raw lists used in
the normalizer test must remain intact. To compare two
witnesses we invert one of them and compose on the source.

Use right-to-left composition. For two witnesses \(e,f\)
over the same attained target on their matched old shadows
let \(e_u,e_v\) and \(f_u,f_v\) be the parent and child
maps at an edge \(u\to v\). Their ratios
\(a=e_ve_u^{-1},\ b=f_vf_u^{-1}\) are on the transported
parent domain, with the indicated destination whole ratio
type. For \(n=e^{-1}f\) in source coordinates,
\[
           n_v n_u^{-1}=e_u^{-1}a^{-1}b e_u.
\]
Here \(a^{-1}b\) lies in the common older admitted group
of that actual template. On a tested parent-target list
\(T\), use one element \(d\in D\) for that virtual
ratio on \(T\). Conjugating the ratio uses the raw predicate
of Section~\ref{short:raw-local-normalizer} for the
parent map or its inverse on the two retained lists
\(T,dT\) of the same untrimmed ordinary shadow. This does not
infer a representative of the parent on their
combined list, or of the entire tuple. The child maps with zero displacement are closed under composition and inversion. The earlier exterior maps cancel because the two witnesses
agree on those entire maps. Agreement on predecessor names alone
would be insufficient. Conversely, a witness acting as the
identity on the preceding data maps the source to itself, by
comparison with the identity. Composing on the right with such
a witness preserves the prescription. Thus every nonempty
fiber is a coset of the homogeneous source group fixing the
preceding data. In source coordinates its image at the abelian
step is a translate of the joint image \(U_X\) of that group. In fixed-index
copies the proof is independent in each copy, followed by
the same-position coefficient constraints from
Section~\ref{short:rows}. The two original homogeneous
sides have this assertion independently; the coset argument alone cannot supply a map between the references. At a free exposure the real
correction supplied earlier in this section changes its one
intended coordinate through the current grade, and affects
only later keys otherwise. Applied in the actual exposure
order it gives independent choices at this free step, not a
product claim for the entire raw maps. None of these steps
uses locality or hereditary row generation at this count.

The original strict effective-mark drop and inheritance apply to
these real supported subgroups and their smaller restrictions.
The coefficient is still prime-primary; the field counts the
two additive moving simples only. Original decorated horizontal
and one-sign row generation on these sites is separate,
not inferred from the predecessor count.

\subsection{Successive stages on a fixed set of positions}
For the strengthened source assertion, quantify at each
stage over all genuine scopes, independent fixed-index
copies, same-position subgroup constraints, and separately
realized past prescriptions. There are two kinds of dependence. A full prescription
uses the next stage on the same positions and in the same
group. The support bound at a fixed stage uses a smaller
subgroup with strictly fewer moving constituents. In a
derived-map block all stages have the same retained
positions, full sites, masks before the block, and
operating group. Therefore the next stage needs no
reset of the allowed number of moving constituents there. Resets are
allowed between different grades and between movement
and map cohorts. If \(Y(t,u)\) majorizes the genuine
floor and locality rank at stage \(t\), with present
moving bound \(u\), the original additive one-relator
law gives a bound of the form
\[
 C\,2^{\Gamma+\sigma}(K+2)^C
 \max\{ E,\ Y(t+1,u^\circ),\ \max_{w<u}Y(t,w)\},
\]
where \(u^\circ=u\) within a cohort and equals the full
allowed bound on entering another cohort. The quantity \(E\)
includes the reserve, the bounded test, and the initial and
placement thresholds. By Lemma~\ref{short:row-termwise-reserve}
the sums of earlier ranks and thresholds in each term cost
at most a polynomial in the moving bound times their maximum.
We can therefore estimate the recurrence along a single
dependency path. Within each cohort, a step either reduces the
number of stages left or decreases \(u\). Once the path leaves
a cohort it cannot return. Thus at most
\(O((K+j+1)(c_q+K+1))\) updates contribute to the logarithm
along a path, irrespective of how many separate stars,
branch calls, or names occur.

For the original full-field parameters \(z=\log_2(2q)
\le C_Ax\), \(K\le C_Ax/\sqrt z\), and
\(j+1\le C_A\sqrt x\), the finite/free gauge
gives \(c_q=O_A(x^2)\). Thus the number of updates is
\(O_A(x^3/\sqrt z)\). The field-row/one-sign
cost gives \(O_A(x^3/\sqrt z)\) per update on those
same positions, including the polynomial in \(x\)
array-count logarithm. Thus a full comparison with no
earlier input contributes \(O_A(x^6/z)\) in addition to
the logarithm of its initial bound. For a bound used by an
earlier test, only the stages through the specification
of that test contribute. Appendix~\ref{app:X} proves this
assertion on the same sets of positions.

\section{A covering argument for arrays over a finite field}
\label{app:R}\label{short:one-sign-cover}

The next four appendices prove the rank bound for generation
of relations. The first step is an array problem. A row can
vary one family of coordinates while the other is held fixed.
The single-family covering argument below is applied to both
families in Section~\ref{short:broad-array}. The bound for the
resulting arrays enters the proof in Appendix~\ref{app:S}.
Appendices~\ref{app:T} and~\ref{app:U} establish the facts about
flags and moments used in that proof.

The distinction between separate and simultaneous tests appears
again here. For each subspace, a decomposition into products of
differences may depend on that subspace. We need a decomposition
in which, for each product and each subspace of the specified
ranks, enough designated differences vanish on that subspace.
Which differences vanish may depend on the subspace. The number of
rows of the array can be large. The bound on the number of
designated differences must therefore be independent of that
number.

Let $E=\mathbb F_q$, $q=p^f$, and $k=\mathbb F_p$. Write $Z=E^R$,
$Q=k[(Z_E^*,+)]$, and $\mathcal A=\bigotimes_vQ_v$, with one
factor per actual named row of the \emph{one} unrestricted
$E$-array. For a mark $U\le Z$ over $E$, let $L_U$ be the kernel of
$Q\to k[(U_E^*,+)]$. Its extension from all rows generates the
ideal $I_U$ in $\mathcal A$. Write $\Delta_v(\beta)=[\beta]-[0]$
in that row. A designated occurrence hits $U$ if $\beta|_U=0$.
The identity
$\Delta(u+v)=\Delta(u)+[u]\Delta(v)$
follows by expanding the differences in the group algebra and using
the multiplication of the two basis elements. Thus we can telescope
in one row, leaving all other factors and designations intact. In an $E$-linear decomposition the
new direction $c\beta$ gives the factor $\Delta(c\beta)$;
we do not identify the principal ideals of $\Delta(c\beta)$
and $\Delta(\beta)$ in a single row.

The finite cover asserts that for each demand $a\ge0$ and rank $r$
there is some sufficient $D\le(Cq)^{C(r+1)}(1+R+a)$ such that
$\bigcap_{\dim_E U\le r}I_U^D$ lies in the ideal of products with
at least $a$ genuine designated hits on every such $U$.
Each accepted product needs at most the same bound on designated
length, independent of the number of actual rows. Any stronger
threshold $D$ also suffices. With no rows the positive-order
intersection is zero. We use this assertion to prove a span bound. The algorithm
never enumerates the products.

We will use two elementary estimates. Write $Y$ for a sum of
independent indicators of total mean $\mu$. Then
$\Pr(Y<h)\le 2^h e^{-\mu/2}$ by Markov's inequality applied
to $2^{-Y}$, since each indicator of mean $a$ contributes the
factor $1-a/2$ to its expectation. Similarly,
$\Pr(Y>h)\le 2^{-h}e^\mu$ by applying the same inequality to
$2^Y$, whose corresponding factor is $1+a$. Both estimates
use the exponential upper bound on one plus a real number.
The lower-tail proof also works with conditional lower bounds
on the means, by iterating conditional expectation.

\subsection{Covering all but one subspace by a potential argument}
\label{short:stock}
Suppose there are at least $A$ old hits on every $(i-1)$-space,
where $1\le i\le R$, and $H_0\ge1$ is the new demand. If
\[
                  A\ge Cq(1+H_0+Ri\log(2q)),
\]
a product can be expanded into terms each having $H_0$ new hits
on all but at most one $i$-space, with at least $A/4$ untouched old
hits on every $(i-1)$-space. If the old designations were on
distinct real rows, the new and untouched designations are on
disjoint real rows, with at most one on each. With one $i$-space
there is nothing to prove.

First prove a bound for any stock with at least $b$ hits on every
$(i-1)$-space. For weights $w_C$ on the $i$-spaces summing to one,
none above $1/2$, put $h(\beta)=\sum_{\beta|_C=0}w_C$.
Let $h^*(\beta)$ be the largest level such that $\beta$ lies in
the $E$-span of covectors with $h$ at least that level. Then
\[
                          \sum_{\text{stock}}h^*(\beta)\ge b/(4q).
\tag{W1}
\]
Take a greedy basis $\beta_1,\ldots,\beta_R$ by maximum weight
outside the previous span, and let $C_j$ annihilate its first
$R-j$ vectors. Put $t_j=h(\beta_{R-j})$ for $j<i$ and
$t_{-1}=0$. On $C_j^\perp$ one has $h^*\ge t_j$, and on
$C_j^\perp\setminus C_{j+1}^\perp$ one has $h\le t_j$.
For $M(D)=\sum_C w_C q^{\dim(D\cap C)-\dim D}$,
\[
 M(C_j)-M(C_{j+1})\le (1-1/q)q^{i-j}t_j.
\]
To verify it, take $u$ spanning $C_{j+1}$ over $C_j$ and choose
uniform $\beta\in C_j^\perp$ with $\beta(u)\ne0$. If $u\in C_j+C$
then $\beta$ cannot kill $C$ and that summand of $M$ does not
change. Otherwise the conditional probability of killing $C$ is
$q^{\dim(C_j\cap C)-i}$, exactly its contribution after multiplying
by $(1-1/q)q^{i-j}$. Since $M(C_0)=1$ and
$M(C_i)\le(1+1/q)/2$, this proves
$\sum_{j<i}q^{i-j}t_j\ge1/2$. A random $(i-1)$-extension of
$C_j$ is hit by a specified nonzero covector of $C_j^\perp$
with probability
$(q^{R-i+1}-1)/(q^{R-j}-1)\le q^{-(i-1-j)}$,
by counting subspaces in a hyperplane. Thus at least
$bq^{i-1-j}$ stock hits are in $C_j^\perp$. Summing its nested
threshold contributions and telescoping gives
\[
 \sum_{\text{stock}}h^*(\beta)
 \ge b\sum_{j<i}(t_j-t_{j-1})q^{i-1-j}
 \ge (b/q)(1-1/q)\sum_{j<i}q^{i-j}t_j\ge b/(4q).
\]
The first inequality counts the increment of the level at
each successive subspace using the lower bound on its supply
of hits. The second follows by shifting the index in the
negative sum and dropping the nonnegative end correction.
The last uses the preceding lower bound of one half on the
weighted sum and the fact that a field has at least two elements.
The stock here consists of actual occurrence identifiers, even
when their directions coincide.

For one term let $N$ be the initial number of old occurrences,
$T=\lfloor N/2\rfloor$, and $S_s$ the unused stock after $s$
moves. For every stock $S$ at time $s$, define $b_s(S)$ to be
the fraction of its $(N-T)$-element subsets that have fewer than
$A/4$ hits on at least one predecessor. This is harmonic under
one uniform deletion:
$b_s(S)=\mathbb E_{\beta\in S} b_{s+1}(S\setminus\{\beta\})$.
If the current stock has already lost the guard then $b_s(S)=1$.
Initially $b_0(S_0)\le1/4$ with the displayed choice of $A$.
In fact, for a predecessor with $m\ge A$ original hits, let
$D$ be the number in a uniform deleted $T$-set. Any $\ell$
specified IDs are all deleted with probability at most $2^{-\ell}$,
so $\mathbb E 2^D\le(3/2)^m$. Losing the guard requires
$D>3m/4$, with probability at most $((3/2)2^{-3/4})^m$.
Take a union bound over at most $q^{R(i-1)}$ predecessors.

If $u_C$ is the new hit count at $C$, use the genuine pair
potential $\Psi=\sum_{\{C,C'\}}2^{-u_C-u_{C'}}$ over unordered
distinct $i$-labels. Define
$\tau=2^{-2H_0}$ and $\theta=1-A/(32qN)$. We maintain the single
budget
\[
                   b_s(S_s)+\theta^{T-s}\Psi/\tau<1.
\tag{W2}
\]
Initially its second term is at most $1/4$: $N\ge A$, $T\ge N/3$,
$\Psi\le q^{2Ri}$, and the stated $A$ makes
$\theta^T\le \exp(-A/(96q))$. At later times (W2) implies
the stock guard. If $\Psi\ge\tau$, let $w_C$ be the incident
pair weight at $C$ divided by $2\Psi$. These weights satisfy
the conditions of (W1). Choosing one old $\beta$ and telescoping
it along directions with $h\ge h^*(\beta)$ decreases $\Psi$ on
\emph{every} surviving child to at most
$(1-h^*(\beta)/2)\Psi$: the pairs having a hit lose at least half
their weight, and their weight is at least $\Psi h^*(\beta)$.
By (W1) and $|S_s|\le N$ the average of those upper bounds is
at most $\theta\Psi$. Together with harmonicity this means the
average \emph{childwise upper bound} on the new budget is at
most the old budget. Choose one occurrence achieving this upper
bound and use that telescope. This gives (W2) on all children
without a union bound over branches, or any assumption about
which child is subsequently used. Stop if $\Psi<\tau$ and keep
the remaining stock; otherwise (W2) forces $\Psi<\tau$ at time
$T$. Two deficient labels would contradict that inequality.
The telescopes give a formal span and length bound, not an
executable row-cover procedure within the claimed time bound. The
conditional fractions need never be computed and the number of
terms is not charged as an algorithmic bound.

\subsection{Covering the exceptional subspace on the original rows}
\label{short:wc-handoff}
Write
$\mathcal F_U^d=\sum_{|S|=d}(\bigotimes_{v\in S}L_U)
 \otimes(\bigotimes_{v\notin S}Q)$, so $d$ counts distinct real rows.
At $i=0$ the assertion is generation of the augmentation kernel on
each of $a$ different rows. For $1\le i<R$, set
\[
 k_0=\lceil C_0q(1+a+Ri\log(2q))\rceil,\qquad
 H_0=k_0+3a,\qquad A=\lceil C_1q(1+H_0+Ri\log(2q))\rceil .
\]
Take the constants successively large, so $A/4-a\ge k_0$, and
$d_i(a)=\max(H_0,d_{i-1}(A))$. Apply the preceding pass to the
sparse monomials from level $i-1$. Set aside terms with no exception
and group by the exceptional $i$-space $B$. Its group sum belongs to
$\mathcal F_B^{H_0}$, by subtracting all other groups and already
accepted terms. No termwise high-order assertion is made about
this group. The new hits and the untouched old pool occupy
disjoint real rows.

Put $Q_B=k[(B_E^*,+)]$, $\pi:Q\to Q_B$. Fix a section $s$ induced
by an $E$-linear right inverse. In $\ker\pi$ use a $k$-basis
of nonconstant coordinate-difference monomials on the additive
kernel, times group letters from the section. Each basis element
supplies one actual $B$-hit. In every product expand rows with
zero projection in this basis, stopping once $a$ positive kernel
rows have been marked. In an early stop at least $H_0-a$ original
new hits survive for every other $i$-space. Otherwise there are
$h<a$ positive rows and every other projection is nonzero.
For each projective line $\ell=E\alpha$ in $B_E^*$ the untouched
hits on $\ker(\alpha|_B)$ give at least $A/4-a$ available rows
whose designated directions restrict nontrivially to $\ell$.
These pools are disjoint across types since the old labels
were globally sparse. Choose $k_0$ rows for each type.
Their whole projections lie in
\[
                  P_\ell=(\Delta(t\alpha):t\in E^\times)\le Q_B .
\]
This ideal is not assumed principal. Also set $P_0=Q_B$.

Choose $k_0$ common $E$-sections $\gamma_j:B_E^*\to Z_E^*$ such
that for every rank-$i$ rival $B'\ne B$ there are at least $3a$
indices $j$ for which some $\ell$ satisfies $\gamma_j(\ell)
\subseteq(B')^\perp$. A random section acts on the
$d=i-\dim_E(B\cap B')>0$ excess dimensions by a uniformly random
$d$-square matrix: its variable part is any map into $B^\perp$,
whose restriction onto the dual of $B'/(B\cap B')$ is onto.
Its singular probability is at least $1/q$ by exposing the
first $d-1$ columns. A lower binomial tail and a union bound
over at most $q^{Ri}$ rivals give the common choice. For each
type assign all its chosen rows the distinct indices $j$.
Replace each such row $w$ by $s_j\pi w+(w-s_j\pi w)$, where
$s_j$ is induced by $\gamma_j$. Expand errors in the kernel
basis. On an early crossing to $h=a$, the disjoint original new
bank still suffices. Afterwards the assigned rows supply the
rivals: an $s_j P_\ell$ factor is a sum of actual factors
with one $\Delta(\gamma_j(t\alpha))$, $t\ne0$. With at most $h$
missing pairs $(\ell,j)$ in the whole term, every rival still
has at least $3a-h$ successful indices on distinct real rows.
Put all remaining untyped rows in the section $s$ with kernel
errors. A crossing now uses the assigned bank; throughout
discard accepted terms only after finding $a$ positive $B$ rows.

Here is the linear calculation for the unresolved terms. Use
the exact row grading from $Q=\ker\pi\oplus sQ_B$. At the
lowest remaining $h<a$, fix the actual $h$ kernel rows and
their basis elements. The sum of projected tensors on all
remaining rows is zero, since the unresolved sum stays in
$\mathcal F_B^a$. This is true even when a lifted row $s_j w$
has extra kernel components: its grade-zero coordinate
is precisely $\pi(s_jw)=w$. Append $h$ symbolic slots with
the same factor $u=\sum_{\beta\in B_E^*}[\beta]\ne0$.
This genuine additive norm lies in every $P_\ell$, by factoring
it through a nonzero additive line in $\ell$. Assign each missing
pair to a separate symbolic slot, and give any other slot type 0.
The extended relation is now homogeneous, with $k_0$ copies of
each nonzero type, on slots used exactly once.

Apply the linear multiview theorem of Conca, De Negri
and Gorla~\cite[Theorem~4.1]{Conca} and its consequence
for the multidegrees of generators.
For $N$ slots take the subspaces $P_\ell^{\oplus N}$ of
$Q_B^{\oplus N}$, including type 0. The kernel of the polynomial
map sending a type-$\ell$ linear form $w$ to $t_\ell w$ is
generated in degrees at most one in each type. Indeed the
theorem gives a Cartwright--Sturmfels ideal; a radical
multigraded Borel generic initial ideal is an intersection
of coordinate-block prefix primes, so minimal generators
use at most one variable from each type. Lifting homogeneous
Gr\"obner generators gives the claimed degrees. Refine by the
additional slot grading and take its component of degree
exactly one per slot. Thus multilinear relations are sums of
relations changing at most one slot of each type, multiplied
by identical outside factors. Passing to an infinite coefficient
field for this theorem and descending the span is ordinary
base change of linear maps. The slots are \emph{whole vectors}
in the real row algebra; there is no theorem here about two
independent symbols multiplying inside a single row.

For an elementary relation, assign identical $j$-labels outside
its changing slots, and the same $j$ (say 1) on the single
changed slot of each changing nonzero type. Apply $s_j$ also
on any changing type-0 slot. The relation lifts to a literal
zero by multilinearity. Changes of assignment within a type
are generated by transpositions; on two slots their difference is
\[
 (s_j-s_k)(x)\otimes s_k(y)
       +s_k(x)\otimes(s_k-s_j)(y).
\]
Each term creates one kernel slot, losing at most one assigned
pair. Changing the section on an untyped slot also makes one
kernel error and loses no pair. Formally choose the lift
linearly on each layout by a fixed assignment; switch to the
elementary assignments, then back, by these identities.
Contract every symbolic slot by $\eta\pi$ where $\eta(u)=1$.
The entering terms recover their exact real lifts. Errors at
symbolic slots vanish; each other error adds one
kernel row with the previous $h$ held fixed. At most $h$
pairs were put on symbolic slots, so the new real term has
at most $h+1$ missing pairs in the entire collection, even
if the decomposition changed its layout. Expand the new
positive row in the kernel basis. The replacement is exact
and still in the same unresolved sum after accepted terms
are removed. Iteration increases $h$, ending at $a$.
In particular the relation is not replaced by pairwise
comparisons of projected type spaces.

The accepted degree-$i$ terms have at most
$\max(L_{i-1}(A)+a,k_0(q^i-1)/(q-1)+a)$ designations,
where $L_{i-1}$ is the previous length bound. Coverage of
smaller marks follows by extending them to rank $i$.
Both $d_i$ and the length are bounded by
$(Cq)^{C(i+1)}(1+R+a)$: the previous demand is multiplied only
by an absolute power of $q$ at each step, with an additive
$O(q^2(1+Ri\log(2q)))$. In particular there is no extra
factor of $i$ multiplying the previous demand.

\subsection{Passing from distinct rows to arbitrary powers of the ideals}
\label{short:wc-profile}
For the measured use we also record the transition to
$\bigcap_{\dim_E U\le r} I_U^D$, not an identification of powers
with distinct-row orders. Assume $1\le r<R$ and $a\ge1$;
rank $r\ge R$ includes the zero ideal $I_Z$, rank zero uses the
augmentation generators, and $a=0$ needs no hits.
In one row let $M$ be the augmentation ideal. For a chosen
$k$-basis of $Z_E^*$ the coordinate differences present $Q$
as a polynomial algebra truncated by $p$th powers. Set
$S=(fr+1)(p-1)$. Project a row onto the span of monomials of
degree at most $S$, or onto a single degree $m>S$.
Every such projection preserves each $L_U$ for $\dim_E U\le r$:
all high pieces are in $M^{S+1}\le L_U$, since the quotient
has only $f\dim_E U$ additive coordinates. Take all these
projections independently on the original rows. In a resulting
profile put $E_* = \sum_{\mathrm{high}\ v}(m_v-S)$. For any fixed
$U$, expand $I_U^D$ by tensor products of powers $L_U^{e_v}$
with $\sum e_v=D$. A nonzero projected term has $e_v\le S$
on low rows and $e_v\le m_v$ on high rows, because $L_U\le M$.
Its positive-order rows remain in $L_U$. Therefore the
\emph{same profile} lies in $\mathcal F_U^{d_r(a)}$ for every
$U$ if $D-E_*\ge S d_r(a)$; the witnessing expansions may
differ with $U$. In that case apply the distinct-row theorem.

For large $E_*$, use true additive norms. The ideal $M^{p-1}$
is generated by the norms
$\Delta(\beta)^{p-1}=\sum_{c\in k}[c\beta]$.
Indeed polarization in the associated graded at degree $p-1$
is valid since $(p-1)!$ is a unit. These generators span
modulo $M^p$ and nilpotence gives the ideal equality.
A product of additive line norms is the norm of their
direct sum, or is zero if they are dependent: in that case the
fibers of the sum map have positive $p$-power size. Thus a row
of degree $m$ is spanned by norms of $k$-subspaces of dimension
$\lfloor m/(p-1)\rfloor$ times multipliers.

Take $t_*=\lceil C q^r(1+Rr\log(2q)+a/(p-1))\rceil$ and
$D=S d_r(a)+(p-1)t_*+1$. In a profile with $E_*>(p-1)t_*$,
retain from its high-row norms subspaces $T_v$ of dimensions
$fr+e_v$, $e_v\ge1$, with $\sum e_v=t_*$. There is room since
$\sum_v(\lfloor m_v/(p-1)\rfloor-fr)_+>t_*$.
Any complementary norm is just a multiplier. For a rank-$r$
mark $U$, $T_v\cap U^\perp$ has $k$-dimension at least $e_v$.
At each of the first $e_v$ draws of a uniform ordered $k$-basis
of $T_v$, conditional success probability is at least
$(1-1/p)q^{-r}$: the preceding span removes at most a $1/p$
fraction of this intersection. If $Y$ counts those successes
across all retained rows, conditional iteration gives
$\mathbb E 2^{-Y}\le (1-1/(4q^r))^{t_*}$.
Markov and the union bound over at most $q^{Rr}$ marks give one
common set of actual bases with $Y\ge\lceil a/(p-1)\rceil$
for each mark. Express each norm in its chosen basis;
a success gives $p-1$ true differences at that same row.
The designated length is at most $(p-1)(fr+1)t_*$.
This treats every term of the high-profile span. Summing profiles
gives the required cover, with both length and $D$ at most
$(Cq)^{C(r+1)}(1+R+a)$.

Apply this result to the two arrays in Section~\ref{short:broad-array},
one at a time, holding the other fixed. By annihilator duality, the result
bounds the degree of a separating function in the socle. Boolean
interpolation will rule out such a function. Only the degree and rank
bounds enter the algorithm.

\subsection{From the covering argument to tests over the field}
\label{short:true-broad-supplier}

Throughout this section $E=\mathbb F_q$, $k=\mathbb F_p$ and
$K_r=(Cq)^{C(r+1)}$ with absolute $C$, which may be increased
a fixed number of times. A signed mark $C=(C^+,C^-)$ is a pair
of primal and dual subspaces, with $|C|=\dim_E C^++\dim_E C^-$.
A full paired frame contains perfect paired primal and dual
lists; a partial mark admits a full completion of rank at most
its signed size. All scalars below are genuine supported special
linear groups over $E$ and all lifts are over their specified
$p$-covers. In a finite $p$-primary observation one may keep
the finite scalar by factoring out only an open kernel inside
the $p$-kernel. We need no splitting of the $p$-cover.

Type $(r,d)$ means that each defining-characteristic constituent
is a subquotient of an $r$-entry vector/covector permutation
module tensored with at most $d$ natural or dual slots.
Slots may be Frobenius twisted, or taken in the $k$-additive
natural and dual. Type bounds pass to restrictions to supported
blocks, duals, subquotients and finite sums. Tensoring adds costs.
These assertions follow by filtrations and splitting the natural
and tuple coordinates over the supported blocks; for $p$-primary
observations use their $p$-layers. A vector is $C$-small of
degree $a$ if its span under the whole inverse image of the
pointwise $C$-stabilizer has pure slot degree at most $a$ on its Levi
(the unipotent radical and lifted kernel are $p$-groups).
This is more than fixation by the terminal.

\subsection{Two tests from one flag operator}
\label{short:broad-flag}
On a block of size $s\ge r+2$ let $U$ be upper unitriangular, $T$ diagonal
of determinant one, $B=TU$, $X=\sum_{b\in B}b$ and
$W=\sum_{\sigma}\operatorname{sgn}(\sigma)\dot\sigma$ for
determinant-one monomial representatives. In $k[\mathrm{SL}_s(E)]$,
$e=XW/|T|$ is idempotent. To see this, work with $WX$ in the
flag permutation module of left coset sums. Applying $X$ to the
alternating coordinate flags leaves only the longest permutation's
orbit: every other flag has a common upper root group, whose
order $q$ is zero in $k$. The opposite flags form a free transitive
$U$-set by triangular elimination, so the coefficient is
$|T|\operatorname{sgn}(w_0)$. Applying $W$ back gives the signed
count of row orders for which every leading minor of a flag
basis is nonzero, with the fixed sign $\operatorname{sgn}(w_0)$.
If the first basis column has more than one nonzero row, swap
the first row with the earliest other such row in the order.
For prefixes before the swap, expansion on the first column
preserves the nonzero test; later prefixes have identical row
sets. These orders cancel in pairs. If there is one nonzero
row, it must come first and the same argument deletes it;
it yields the signed coordinate flag sum. This proves
$(WX)^2=|T|WX$; inversion gives the stated identity.

On a tuple of $a'$ vectors and $b'$ covectors with $a'+b'\le r$,
there is an upper transvection fixing the tuple: choose a nonzero
vector on the first $b'+1$ axes killed by the covectors, and
a nonzero covector on the last $a'+1$ axes killing the vectors.
The two sets are disjoint. Thus the $U$-sum kills the tuple
permutation module. On $d+1$ disjoint blocks, split each of
the tensor slots into the block supports and the fixed part.
Every summand misses one block and its flag operator is zero
there; the others cannot alter the block assignments. Hence
the product $e_*$ of the $d+1$ idempotents annihilates every
type-$(r,d)$ field module, including extensions by idempotence.
The dual statement follows either by the same type test or by
taking inverses for the transpose action.

Here is the lifted avoidance threshold, also for the entire
$p$-primary module. Suppose $G=\sum_C G_C$ is a transported
enclosing sum with type $(r,d)$ and $|C|\le b_{\rm br}$. For
any $D$ of size $r+1$ and $C\supseteq D$, complete $C$ to a full
paired $W_0$ of rank $\le b_{\rm br}$. Represent it on a core
and the $d+1$ auxiliary $s$-blocks as the paired graph
\[
   x\mapsto(x,(C_ix)_i),\qquad
   \ell\mapsto(\ell,(\ell D_i)_i).
\]
The $C_i$ have basis restrictions on $D^+$ in the last
$\dim D^+$ positions and $D_i$ have columns inducing a basis
on $D^-$ in the first $\dim D^-$ positions. Other entries are
zero; thus $D_i C_i=0$ and the core graph preserves the pairing.
It is the actual $W_0$ in suitable paired coordinates. There
is one middle coordinate. A block matrix fixing both graph
lists of $D$ on its block is lower block unitriangular: its
first rows and last columns are fixed, and the middle diagonal
entry is 1 by determinant. This subgroup $L_i$ is a $p$-group.
The support $B\dot{\mathfrak S}_s$ of $e$ meets it just at 1:
nonzero diagonal entries force the identity monomial
permutation in this support, and $B\cap L_i=1$.
The coefficient at 1 is a unit.

At coefficient precision $\mathbb Z/p^u$, lift $e_*$ to the
group algebra of the inverse image of the block
product and take an idempotent power (the algebra is finite;
its image modulo the kernel and $p$ is already idempotent).
It kills the observation since it kills every simple factor.
Its part over $\prod_i L_i$ is a unit in the group algebra
of that $p$-group preimage: augmentation is nonzero modulo
$p$ and the augmentation radical modulo $p$ is nilpotent.
Multiplying by the inverse unit expresses 1 on $G$ as a
linear combination of lifts outside the inactive subgroup.
Indeed left multiplication by an inactive scalar cannot turn
an outside scalar inactive. For each resulting scalar $g$,
$D\not\le gW_0$: containment would fix every auxiliary
projection of both $D$ lists since the core coordinates are
unchanged. Thus $gC$ necessarily avoids $D$. This proves,
with a fixed scalar reserve $b_0$,
\[
     G=\sum_{C\not\supseteq D}G_C
        \quad (|D|\ge r+1),\qquad
     \dim_E Y\ge b_0+K_r(1+b_{\rm br}+d).
\tag{B1}
\]
Larger $D$ follow from submarks of size $r+1$. These are
actual additive groups, not just their scalar constituents.
The normalization did not require commuting lifts.

\subsection{Rectangle sums on a single unrestricted array}
\label{short:broad-array}
Let $Z$ have rank $R$, and suppose a space of $k$-valued
functions on $\operatorname{Hom}_E(Z,H)$ is stable under
translations and scalar row changes, of type $(r,d)$ on
the row scalar. Pair functions and measures. The annihilator
$\mathcal I$ is a scalar-stable translation ideal in the
additive group algebra, and the quotient of measures is the
dual function module. If $R<s=r+2$ the full mark already
suffices. Otherwise, on each of $d+1$ disjoint $s$-row
blocks $H_i$, choose any $s$-space $V_i\le Z_E^*$ of columns.
The product of the actual rectangle norms
$N(H_i\otimes_E V_i)$ belongs to $\mathcal I$, where
$N(L)=\sum_{x\in L}[x]$.

Indeed apply the flag product to the measure at
$\sum_j e_j\otimes a_j$ on each block, with paired bases
$e_j,a_j$. Multiply the result by the norm on the complementary
triangular entries (the entries at $i\ge j$ in column $a_j$).
For the identity permutation the projection of $U$ onto the
entries at $i<j$ is bijective for each torus scaling, giving
the full rectangle. For a nonidentity permutation some column
$j$ of the input goes to a row earlier than $j$ and supplies
fewer than $j-1$ independent projected entries there. The
projection is affine in the independent upper coordinates and
each nonempty fiber then has cardinality divisible by $p$.
Those sums are zero. Normalization by $|T|$ leaves exactly
the full norm on each block, proving the assertion. Dual row
action is the same proof in a dual basis.

The following finite calculation works for any nonzero column space $V$. Put
$I_{[a]}=(\Delta(w\otimes_E a):w\in H)$, an ideal depending
only on the $E$-line of $a$. In the quotient by all row norms
$N(w\otimes_E V)$, counted with multiplicity for $w=0$, one has
\[
                       \prod_{a\in V\setminus0} I_{[a]}=0 .
\tag{B2}
\]
For given $w_a$ sum
$\prod_{a\ne0}([w_a\otimes b]-[w_a\otimes a])$ over $b\in V$.
Only $b=0$ can contribute. But upon expanding, every summand
is a fixed multiplier times $[w\otimes b]$ for one $w$, so
its sum is a row norm. This proves (B2) without confusing
an $E$-line with a cyclic $p$-line. For an $s$-space use $s$ copies of (B2):
any packet of $h=s(q-1)$ arbitrary row differences per
projective line of $V$ forces a sum of $s$-row rectangle
norms times multipliers. In fact products of $s$ row norms
vanish for linearly dependent $w$ (the sum map has $p$-divisible
fibers), and otherwise give precisely the rectangle. This holds
inside the span of the packet's true row vectors.

Choose a fixed list of at most $K_r(1+R)$ column $s$-spaces
so every codimension-$s$ space has a complementary list entry.
A random $s$-space is complementary with probability at
least $\prod_{j=1}^s(1-q^{-j})\ge2^{-s}$, and there are at
most $q^{Rs}$ targets. Keep one waiting packet of each type,
replacing a completed one with an empty copy. Choose a
deficient line from each waiting packet. Their span has
codimension $<s$, or some list space would intersect it
trivially. Hence a fresh original difference hitting the
annihilator of that span can be telescoped into these lines.
Every surviving term gains one place. In total the waiting
capacity plus $(d+1)$ complete packets needs at most
$K_r(1+R+d)$ designations, and that demand at each mark
ensures a fresh difference at every step.

Before this column telescope, make the row vectors at all
designated occurrences independent: split the vector $w_j$
into $w_j+z_j,-z_j$, with the $z_j$ independent modulo
the original row span, by the ordinary additive telescope.
The chosen vectors in any surviving term are independent,
by their distinct spare projections. Later column expansion
leaves the row lines unchanged. Thus complete packets have
disjoint row spans and any nonzero rectangle produced from
each can be put on its own supported block. The rank reserve
is linear in the designated length. This applies to products
of the length guaranteed by the row cover above, on its
actual rows, and to all their ideal multiples by translation
stability. The cover through rank $s-1$ therefore gives
$\bigcap_{\dim_E U\le s-1} I_U^{D}\subseteq\mathcal I$ with
$D$ and required row rank both $\le K_r(1+R+d)$ after
increasing $C$. The annihilator of $I_U^D$ consists of
arbitrary dependence on the restricted array on $U$, times
polynomials of degree $<D$ in the underlying $k$-coordinates
of a complement: this follows in a coordinate difference
basis by its dual binomial polynomials. Taking the sum
over $U$ yields the claimed one-sign presentation, with free
mark rank at most $r+1$. No construction of the presentation
or the row-cover factors is performed by the subroutine.

\subsection{Paired shifts with prescribed independent outputs}
\label{short:broad-shift}
We record one construction used for both broad tests. Let
$W_0$ be full paired, let $W_1$ be its disjoint helper copy,
and write
$\omega(x,x_1)=x-x_1$ on the two primal copies (zero elsewhere),
$\phi(x)=(x,x)$ into them. Thus $\omega\phi=0$ and both
$\omega$ on $W_0^+$ and $\phi^*$ on $W_0^-$ are identity.
For $A_\pm$ from the corresponding $W_0$ list to orthogonal
output blocks off both copies, use
\[
                 S(A)^+=1+A_+\omega-\phi A_-^* .
\tag{B3}
\]
All products of two increments, even with different $A$, are
zero by the displayed identity and output orthogonality.
These are commuting determinant-one shears, with action
$x\mapsto x+A_\pm x$ on the two lists, fixing the chosen output
lists. A domain restricted to a partial mark is extended by
fixed linear retractions. The row scalars on the two output
blocks normalize this family and give exactly ordinary,
respectively dual, row action. Alternatively, take a rotation
on each private paired output block with $\tau-1$ invertible
there, and choose its part of $A_\pm$ by applying
$(\tau-1)^{-1}$ to a desired shift. The conjugated rotations
$S(A)^{-1}\tau S(A)$ now add the desired shifts on the two
lists, with every subset action equal to the sum of its
shifts. Several disjoint rotations may be grouped into a
single bit. These are conjugated disjoint scalar supports;
their group admits actual commuting lifts by coprime splitting.

For usable prescribed projections, let $Q_*$ be a sum of
paired probe planes meeting $W_0$ trivially on both signs.
The projection $W_0^\perp\to Q_*$ is onto in each sign,
by the opposite-sign intersection. Lift prescribed
output lists in a full completion of $W_0+Q_*$; off this
completion add independent private primal coordinates.
Correct the cross-pairings with the dual lifts on these
coordinates, then add independent private dual coordinates
in a further part. The resulting lists are independent
and mutually orthogonal between signs. Complete them to
disjoint output blocks by completing the primal list first,
then the dual list in its paired complement. The helper,
planes and these corrections use rank linear in the number
of probes, input rank and number of desired outputs.

\subsection{Vanishing on broad marks using the two arrays}
\label{short:broad-probes}
Use standard fixed-point-free coprime rotations on disjoint paired
two-planes (signed Weyl flips in odd characteristic and the
order-three plane in characteristic two). A plane is invisible
on a mark if both signed projections vanish, equivalently its
rotation fixes the mark. Suppose $v$ in a type-$(r,d)$ observation
is $C$-small of degree $a$, $|C|\le b$, and for every
$L\le C$ of size $\le\ell=2r+2$ at least $\delta t$ out of $t$
planes are invisible on $L$. Here $\delta^{-1}\le K_r$ and
$t=K'_r(1+b+d+a)$ with a fixed larger constant of the same
form; the ambient rank has another such reserve. Then for
the commuting coprime lifts $\tau_\nu$,
\[
                         \prod_\nu(\tau_\nu-1)v=0 .
\tag{B4}
\]

Complete $C$ to full $W_0$. Delete at most $2b$ planes so
their remaining sum $Q_*$ meets $W_0$ trivially on both signs:
on each original intersection choose at most $b$ coordinate
plane projections jointly injective and delete those planes.
The corresponding commuting factors may be placed at the left.
For each $L$ at least $\delta t/2$ old invisible planes remain.
We give all the simultaneous choices for the proof. Put
$n_0=1+b+d+a$, fix $K=K_r$ large enough for the one-sign
bound and $\delta^{-1}$, and take
\[
               k_*= \lceil K^4n_0\rceil,\quad
               z=\lceil K^3 k_*\rceil,\quad t=\lceil K^{10}z\rceil .
\]
Choose two independent uniformly random linear maps of
abstract $z$-spaces to the two lists of $Q_*$. With positive
probability both of these hold:
\begin{enumerate}
\item Every $k_*$-subset of the retained planes receives a
surjective projection in both signs. The failure bound is
$2\binom{t}{k_*}q^{2k_*-z}$.
\item For every $|L|\le\ell$ and every pair of maps of its
lists into the abstract $z$-spaces, their projected maps
are both zero on at least $\delta q^{-2\ell}t/4$ planes
already invisible on $L$. For fixed data use the lower
binomial tail on $\delta t/2$ independent trials of success
probability at least $q^{-2\ell}$, and the union bound over
at most $(\ell+1)^2 q^{(b+z)\ell}$ data.
\end{enumerate}
The powers of $K$ displayed make the two failure bounds
sum to less than one; in the first use $\binom t{k_*}
\le(et/k_*)^{k_*}$. Realize these maps as output projections
of disjoint paired $z$-blocks by the preceding construction.
Now the two shears have literal unrestricted arguments
\[
 \mathcal U=\operatorname{Hom}_E(C^+,Z_+^+)
          \oplus\operatorname{Hom}_E(C^-,Z_-^-).
\]
They commute as scalar shears, not as chosen arbitrary lifts.
Call $A\in\mathcal U$ good if the moved $C$ is invisible on
at least $a+1$ retained probes.

It suffices to put $v$ in the additive span of $gv$ for
\emph{all actual lifts} $g$ of good $S(A)$. For each such $gv$
choose $a+1$ invisible rotations in the whole stabilizer preimage.
On pure type $a$ the product of their nonfixed projectors
is zero by the unused-block argument. These coprime averaging
projectors commute, and their product is idempotent, so it
kills the actual $p$-primary span as well; each difference
factors through its projector. This proves (B4) on the
claimed span.

If span containment fails, an additive character of the
finite $p$-primary coefficient group into a cyclic $p$-group
gives a nonzero matrix coefficient $F(g)=\lambda(gv)$ on the
full preimage of $\mathcal U$, vanishing on every lift above
a good $A$. Its left $p$-kernel translates still vanish there.
Their additive span has nonzero invariant $p$-torsion
(any nonzero field module of a finite $p$-group has invariants).
Thus a nonzero $k$-valued coefficient $h(A)$ descends on the
two \emph{whole} unrestricted arrays, zero at good arguments.
This is not a purported invariant lift of the original vector.
For its translation and row span, take the image of the
tensor of the character group and the span of $v$ under the
supported row preimages, via
$(\lambda_0,v_0)\mapsto[g\mapsto\lambda_0(gv_0)]$.
Left shear translations change just the first factor;
row conjugation changes both. The second costs pure $a$
as the row groups are off $W_0$; the first costs $(r,d)$
by duality. Invariant $p$-torsion functions are stable under
the induced actions, so on \emph{each row group separately}
the descent has type $(r,d+a)$.

Apply the one-sign covering argument of Section~\ref{short:one-sign-cover} to the first argument
holding the second fixed, and then on the second holding
the first fixed. By adapted bases the intersection of
$V_+\otimes\operatorname{Func}_-$ and
$\operatorname{Func}_+\otimes V_-$ is $V_+\otimes V_-$.
It gives a sum over marks $|L|\le\ell$ of arbitrary functions
of $A_\pm|_{L^\pm}$ times polynomials of total degree at most
$D_*=K_r(1+b+d+a)$ in the \emph{underlying prime-additive
coordinates}. This is the joint presentation; it uses no
mixed Gram locus or extension of a prime-only tested mark.

Fix any $A$. By property 2, each small moved $S(A)L$ is
invisible on a set of at least $\delta q^{-2\ell}t/4$ planes.
A single $k_*$-subset $J$ meets each such set in at least
$a+D_*+1$ places: include each retained plane independently
with probability $k_*/(2\,\#\text{retained})$. Use the lower
tail and the union bound over at most $(\ell+1)^2q^{b\ell}$
marks, and use the upper tail for total size $>k_*$. With
positive probability all conditions hold; enlarge to size
$k_*$ if necessary.
This selection is made for a single $A$, not uniformly over
all maps on the full broad mark. By property 1 take linear
right inverses onto the two projections for $J$. For each
$j\in J$ form $\Delta_j$ lifting the negative current
projection of $S(A)C$ at $j$ and zero on the other planes
in $J$. If $j$ is invisible on $S(A)L$, then $\Delta_j|_L=0$.
On $A+\sum_j\epsilon_j\Delta_j$, the term for $L$ has Boolean
degree at most $k_*-(a+D_*+1)+D_*=k_*-a-1$, since all
prime coordinates are affine in the bits. The sum vanishes
whenever at least $a+1$ bits are on, by goodness. Written in
omission bits, its values at all weights $\le k_*-a-1$ are
zero; Boolean M\"obius inversion makes it identically zero.
In particular $h(A)=0$. This contradiction proves (B4).
Only true scalar motions and actual lifts were used.

\subsection{Relative avoidance and pure degree in the quotient}
\label{short:broad-relative}
First consider a translate supported on a full frame $W'$
of rank at most $R_0$ in a fixed ambient frame $X$, with
an alternative presentation by $C$-small terms on $C\le W'$
and $C\not\supseteq U$, where $U=W'\cap W$ and $W$ is the
initial support. Work relative to a fixed partial $D\le U$
when required. In that case each $C$ contains $D$ and the
presentation may be in a quotient for the $D$-stabilizer only,
as long as each term has the small lift in the
full module. Pick a sign with $U^\epsilon/D^\epsilon\ne0$
uniformly, and a functional on $(W')^\epsilon/D^\epsilon$
nonzero on that subspace. For any $L\le W'$ of size
$\le\ell$ with $U\not\le D+L$, some available sign of
$U^\epsilon$ is not contained in $D^\epsilon+L^\epsilon$.
In that sign the conditional probability of killing $L$
is at least $q^{-\ell}(1-q^{-1})$. Thus one can pick
$K_r(1+R_0+d+a)$ choices such that each such $L$ is
missed by the fraction required in (B4), using independent
trials and a union bound over the small marks only.
For $L\le C$ this condition always holds. Realize the
directions by private outputs independent modulo $W+W'$,
with the rank-one rotations of (B3). They fix $D$.
By (B4), tested separately on the lifts of the summands,
their full product of differences kills the presented vector.
The resulting integral sum over nonempty subproducts
strictly lowers $|W'\cap W|$ at each term: an input mapping
into $W$ was in $U$ and must annihilate every retained
functional, and at least one was nonzero on $U$. Output
independence in each sign is used here.

For the threshold-one application the original vector, and
therefore each of its translates, has an alternative
presentation avoiding each one-step mark above $D$.
Whenever $W'\cap W>D$, choose one such mark inside that
intersection and pull it back to one of the original
avoidances. Continuing the lowering gives a sum of
presentations with all surviving $C\cap W=D$. More generally
without fixed $D$, if the presentation avoids each
size-$u$ mark, use the same argument whenever $|W'\cap W|\ge u$;
the resulting $|C\cap W|<u$. Choose one fixed $X$
of rank $K_r(1+R_0+d+a)$: each branch still has only
a rank-$R_0$ support, so a completion of $W+W'$ and new
private outputs are always available in that same $X$.
There is no serial rank or degree increase along the
finite branching of this algebraic identity.

Now let $v$ be $W$-small of degree $a$ and
\[
      v=\sum_C m_C,\quad C\le X,\quad C\cap W\le D\le W\le X,
                        \qquad \rk X=B .
\]
In the version for a $D$-stabilizer quotient each $C\ge D$ and
each $m_C$ is the image of its $C$-small lift in the full
type-$(r,d)$ module. We show $D$-smallness of degree
$K_r(1+B+d+a)$, with the same sort of ambient reserve.
Take $t+2B$ disjoint standard coprime probes in a supported
Levi off $D$, or any conjugate under the actual $D$-stabilizer
preimage. Delete at most $2B$ to meet $X$ trivially on
both signs. On each of $X^\pm/W^\pm$ choose
$h=O(1+a+B\log(2q))$ functionals such that after deleting
any $a$ there is still a spanning list. Testing each
nonzero vector in the quotient against independent uniform
forms proves existence by a binomial lower tail.
Give each form an independent rank-one output and group
the two signs per bit. Use (B3) and prescribed projections
for the resulting commuting lifts $\sigma_j$, fixing $W$.
The Boolean orbit of $v$ has degree $\le a$ by the coprime
unused-slot test. Over the actual additive group, Boolean
inversion in omission bits expresses $v$ as an integral
combination of $\sigma_Iv$ with $|[h]\setminus I|\le a$.

For each such $I$ and each $L\le X$ of size $\le\ell$
satisfying $L\cap W\le D$, choose the variation outputs'
projections uniformly and independently per plane as above.
The restrictions of the retained forms span on $L$ modulo
$W$. Making the moved $L$ invisible on a fixed probe is
consistent on the intersection with $W$ because the probe
fixes $D$. Its probability is at least $q^{-2\ell}$,
independently across probes. For $t=K_r(1+B+d+a)$ the
binomial tail and a union bound over at most
$2^h(\ell+1)^2q^{2B\ell}$ pairs give one choice making the
required fraction of probes invisible for every pair.
For each $\sigma_Im_C$, all small submarks of its moved mark
have this property by applying it to their inverse images.
Apply (B4) to these individual lifts, then project. This
annihilates $\sigma_Iv$ and hence $v$ in the quotient:
all rotations needed in that quotient fix $D$. Its denominator
was never put into the larger shear module of (B4).

As the probe tuple was arbitrary up to conjugation in the
whole $D$-stabilizer, the product vanishes on that whole span.
Apply the full-field twisted-slot promotion in
Section~\ref{short:broad-promotion} to its supported Levi, with at most $2(t+2B-1)$ slots and the
linear fresh-plane reserve. This is the claimed pure degree.
For the threshold-one sweep, a generator carried from rank
$\le R$ remains small at its old support, since there all
its listed labels are inside that support and its flags
are pointwise fixed. The preceding relative movement and
degree test, applied above the input floor $b_0$ with
$B=K_r(1+R+d+a)$, prove at every sufficiently large vertex
\[
            \text{threshold and degree}\ \le\
                  b_0+K_r(1+R+d+a).
\tag{B5}
\]
The pointwise terminal condition and all later pure transfers
are separate. At the measured call the adapted ordinary flag
costs at most $r_1$ new columns, $r\le2r_1$ is sufficient,
$d=1$, and $a=d_1$ is the proved private width. The logarithm
of each update coefficient is thus $O((r_1+1)\log(2q))$.
The already proved number of serial updates stays
$O((m+1)(r_1+1))$. In the complete measured slope retain the
additional $\log(2+J_{\rm inc}+L)$ at each update. The original
$q$-entrance, inherited restrictions and whole original lifts
have not been inferred from a finite-array calculation. No projected row representative, finite graph
orbit, or physical output transporter is altered by this
algebraic construction.

\subsection{Linear promotion for rotations over the same field}
\label{short:broad-promotion}
For reference, if the product of the differences of $m$
disjoint standard paired-plane rotations kills a simple
$\mathrm{SL}_n(E)$ module and $n\ge8m+4$, the simple has
twisted-slot degree at most $2(m-1)$. It suffices to prove
this over $\overline{\mathbb F}_p$ and descend the
constituent bounds through scalar extension. A normal
$p$-kernel is trivial on simples, so the same assertion
applies on the supported scalar of a lifted stabilizer.

Use the defining-characteristic Steinberg classification
and tensor product theorem. Write the $q$-restricted
dominant weight as $\lambda$ modulo a determinant shift.
If it has $m$ disjoint unequal-coordinate pairs, conjugate
the standard probe to these paired axes, using a determinant
spare. For highest-weight calculation each generator is
a signed Weyl flip (at characteristic two times an upper
elementary factor on the right). This upper factor fixes
the highest vector and commutes with the other pairs.
The subset expansion on that vector has distinct, nonzero
\emph{algebraic} Weyl weight terms, a contradiction.
A maximal such matching thus has at most $m-1$ pairs;
all unmatched entries are equal. Shift this value to zero.
There are $r_+$ positive and $r_-$ negative entries with
$r_++r_-\le2m-2$.

Fix the negative axes and use the scalar on the positive
and zero part. For $1\le i\le r_+$ let
$a_i=\lambda_i-\lambda_{i+1}\in[0,q-1]$, with the next entry
zero for $i=r_+$. In the northwest $r_+$-square $X$, the
highest-line matrix coefficient is
\[
      F(X)=\prod_{i=1}^{r_+}\det(X_{[i],[i]})^{a_i}.
\]
The expression follows on the open lower-diagonal-upper
cell by the torus character and leading minors, then
everywhere by polynomiality on the algebraic special
linear group. The prime-additive degree of this
function on $E^{r_+\times r_+}$ is
$D_+=\sum_i i\,s_p(a_i)$, where $s_p$ sums the base-$p$
digits. In one $E$-coordinate the functions
$x,x^p,\ldots,x^{p^{f-1}}$ are independent additive linear
coordinates over the coefficient closure (a nonzero additive
polynomial of degree $<q$ does not vanish on all of $E$).
Their $p$th powers cycle to the next one; consequently
the $q$ functions $x^b$, $0\le b<q$, are an additive
filtered basis with weights $s_p(b)$. Tensor this basis
for the matrix entries. Digit expansion of the determinant
powers gives the upper bound $D_+$. For the reverse bound,
take the raw antidiagonal leading monomial (earlier rows
first and later columns first in each row).
It has exponent $a_i$ on each of the $i$ distinct sites
of the $i$th antidiagonal. These antidiagonals are disjoint.
All displayed exponents are $<q$; altered monomials in
reducing by $x^q=x$ have strictly smaller raw total degree
than this homogeneous leading monomial, so cannot cancel
it. Its weight is exactly $D_+$.

If $D_+\ge m$, prime-coordinate differences yield a
nonzero joint additive difference at some $X_0$ in $m$
rank-one steps $E_j=c_j E_{u_jv_j}$. In reduced prime
coordinates the full list of losses for a highest-degree
monomial extracts a nonzero coefficient, since every
coordinate multiplicity is $<p$; an initial segment of
length $m$ therefore still gives a nonzero function.
Factor $E_j=u_j'v_j'{}^{\,t}$. In the $j$th standard plane
choose $w_j$ with $(\tau_j-1)w_j\ne0$. Choose a column
injection $B$ whose projection there is $w_jv_j'{}^{\,t}$,
and a row map $A$ sending $(\tau_j-1)w_j$ to $u_j'$.
Use one spare $r_+$-space with $B$ identity to arrange
$AB=X_0$, and another with $B=0$ to make $A$ onto.
The dimension hypothesis gives these spaces and determinant
spares inside the nonnegative part. Complete $A,B$ to
the first rows and columns of two actual special linear
matrices $g_0,g_1$. The tested northwest block of
$g_0\tau_Ig_1$ is $X_0+\sum_{j\in I} E_j$.
The matrix coefficient of $g_0\prod_j(\tau_j-1)g_1$
is therefore nonzero, a contradiction. Thus $D_+\le m-1$.
Apply the same argument to the dual to get $D_-\le m-1$.
Each base-$p$ digit of the positive and negative differences
is realized by the indicated exterior power of the natural
or dual, in its Frobenius twist, by taking the highest
constituent. The Steinberg product realizes the given
simple with at most $D_++D_-$ slots. Prime-defined type
follows by including the field-restriction natural and
dual, whose scalar extensions contain all twists.
Conversely the nonfixed-projector product on $d+1$
disjoint planes kills every pure type-$d$ module at every
$p$-primary precision by the unused-slot and idempotence
argument. This bound concerns twisted slots, not raw
degree in a single $E$-polynomial variable.

\section{Generating relations from local tests}
\label{app:S}\label{short:relation}

Suppose every small frame admits a witness. Each witness determines
a character on the equations supported there. To obtain one global
assignment we must extend these characters to the sum of the local
row groups. Agreement on pairwise intersections alone does not
suffice. For instance, in a plane over the field of two elements,
the three lines intersect pairwise only at zero. A character on
each line is determined by its value at the nonzero vector.
The three values must sum to zero because the three vectors do.
This is a relation among three rows that no pair can detect.

We address the general problem in two steps. First we prove that
the rows have generators with one common fixing subgroup for all
positions and coefficient values of each generator. We can use
the extension assertion at a smaller number of moving constituents
for this step. Then we prove that the relations among the resulting
generators are themselves detected in bounded rank. This second
step gives extension at the current count. The two steps use the
same stars and all their witnesses, including the earlier conditions
and identities, with unrestricted targets.

Ranks of paired frames are taken over $Q=\mathbb F_q$, the scalar
field for the current comparison. The coefficients remain finite
abelian $p$-groups for $p=\operatorname{char} Q$, the characteristic
of that field. We write $V^*=\operatorname{Hom}(V,\mathbb Q_p/\mathbb Z_p)$
for the character group of such a finite group, using additive
notation. We construct the initial lifts, restriction maps and
marks over this field. An extension of scalars on the earlier
prime-field data would not supply the required lifts.

The proof uses the arrays of Section~\ref{short:true-broad-supplier},
the choices of lifts and flag intervals of
Sections~\ref{short:q-starts} and~\ref{short:actual-interval},
the normalizer and moment arguments of
Sections~\ref{short:q-normalizers}, \ref{short:q-moment-conservation}
and~\ref{short:direct-test}, and the two width estimates of
Sections~\ref{short:q-germ-interface} and~\ref{short:q-private-width}.
Appendix~\ref{app:W} verifies the hypotheses concerning source
cosets, the decrease in the moving count, and recognition after
a full prescription for the systems reached by the algorithm.

\subsection{Integral paths of rank two}
\label{short:paths}
In a relative source over a full frame $W$, let $O$ be its base
starts, before forgetting stationary tags. Let $O_v$ consist of the starts
whose terminals contain that of a prescribed allowed upper vertex $v$,
if one is specified. Any two base vertices are joined through ranks at
most $\operatorname{rk}W+2$; if both lie below $v$, the path can be kept
below or equal to $v$. Successive base vertices on the path have a
common upper vertex of rank at most that bound. Here and below there must be the
ordinary exterior scalar spare. To see this, lift the endpoints to
$O$ or to $O_v$ and use
the degree-zero part of the integral cell contraction in
Section~\ref{short:q-polycells}. A one-cell has an integral zero-sum boundary and a joint
partial witness with at most one axis in each sign. Write $J$ for the
intersection of the terminals of the cell's actual supporting starts.
Complete its least mark to a full $F$ by at most two paired axes over $W$;
if an upper $v$ is prescribed, complete inside its frame $Y_v$:
$A_v\le J$ forces the least mark to lie in $Y_v$ by
Lemma~\ref{short:paired-support-intersection}, applied in this one
joint stabilizer's scalar image. First restrict the joint witness to the \emph{full} complementary
scalar off $F$. Retaining a minimal lift of that scalar in a universal
start at $F$ puts its terminal inside all the supporting terminals,
by simultaneous retention. By perfection this allowed base terminal
lies in $J[F]$. In the relative case $A_v\le J[F]$ as well, by
perfection, but it covers the smaller complementary scalar off $Y_v$.
Only now apply the source-fiber retention argument of Section~\ref{short:q-polycells} over
the allowed host $J[F]$ at base $F$: retain in an allowed base
terminal a minimal subgroup of $A_v$ over the scalar off $Y_v$.
The unique universal terminal at $Y_v$ retaining that subgroup is
$A_v$, and simultaneous retention puts it below the chosen base
terminal as a subgroup. The vertex over $F$ is consequently a common
upper vertex of the cell's starts and, in the relative case, is also
below or equal to $v$. Replace the signed one-cell boundary by the
edges from its participating base vertices to that single upper vertex.
The lifted difference of the two endpoints therefore bounds in the indicated
ordinary graph of incidences. This argument works on finite chains even if
the set of starts is infinite. It uses the rank-two cone, not an
assertion that independent scalar marginals of two starts have a joint lift.

We will also use the following elementary intermediate-vertex fact.
Between two incident vertices, any intervening ordinary full frame admits
an incident vertex. Keep a minimal subgroup of the upper terminal and
choose the intermediate start in the allowed source of the lower terminal,
retaining it. Uniqueness and simultaneous retention give both incidences.
Without a prescribed lower vertex the same statement uses the original
relative source. These are the universal-start retention properties; the
claim does not require any path theorem in higher degree.

\subsection{Generating rows and extending prescribed values}
\label{short:rows}
For a star with frame $X$ let $Y_X$ be its positions,
$U_X\le\bigoplus_{y\in Y_X}V_y$ its realizable step differences with
preceding identities, and $D_X=U_X^\perp$. Thus zero extension sends $D_X$
into $D_Z$ for $X\le Z$. Permit any fixed finite copy set $I$ and a
transported subgroup $A_y\le(V_y^*)^I$ at each position. An allowed
derived row is the image of
\[
                         D_X^I\cap\bigoplus_{y\in Y_X} A_y
\tag{1}\label{eq:s1}
\]
by homomorphisms at the individual positions. Output support restrictions,
another local equation, or another local image just imposes a local inverse
image or composes the maps. Products concatenate copy indices. Thus the
same operation covers any finite repetition, including a chain differential
whose coefficients are signed maps at the \emph{same} position. It does not
cover permutations of the copy indices by the operating subgroup, or
equations identifying different positions. Its thin coefficients are
subquotients of the original fixed part and the two elementary moving
isotypes: on an invariant subgroup of their sum, differences span its
moving part, since that part is semisimple with no trivial quotient; the
fixed part then separates. This works with arbitrary multiplicities and
fixed $p$-power exponents.

Induct first from later exposures to earlier ones and then in increasing
maximum moving count $u$ at one abelian exposure. The full-prescription
rank $b$ comes from the already proved next exposure on the same
inherited system, or from the bounded short tests at the last exposure.
At the next exposure each star is contained in the current star of its
frame, since the added site requirements can be forgotten; restriction
keeps the same unrestricted targets. At the last exposure the complete
prescription fixes the entire map, and each test list with its ancestors
lies in one witnessing star. At a free exposure choose each unspecified
entry from any witnessing star containing it. The independent
corrections give these full prescriptions on all $b$-stars over the same
earlier prefix. At an abelian exposure the
assertion covers $I$ independent full-witness problems, prescribed earlier
identities or prefixes in each copy, and step values in prescribed
translates modulo $A_y^\perp$. Full step prescriptions at $b$ can be
solved copywise.

First establish hereditary generation of (1) at \emph{every} bounded
star of the current count $u$, under each required operating subgroup
covering a supported block off $X$, with the stipulated positive
rank fraction and ambient floor. Choose a minimal lift of that same
block there. Changing operating group changes the effective marks and
therefore the finer inherited stars, not the full difference group $U_X$
on the fixed star or the original group $N$ used by its short tests.
If $u>0$, the strict drop holds at \emph{every} current position in
this inherited problem, with all earlier identities kept.
Apply the strictly smaller-count locality assertion, with preceding
identity and prescription modulo $A_y^\perp$, on the inherited stars
$X'$ of sufficient rank. The group of feasible prescriptions is
$U_X^I+\bigoplus_y A_y^\perp$. It is the intersection of the inverse
images of the analogous groups on those $X'$. Annihilating this equality
gives
\[
 D_X^I\cap\bigoplus_y A_y
   =\sum_{X'}\operatorname{ext}_{Y_{X'}'}
       \left(((U_{X'}')^\perp)^I\cap\bigoplus_{y\in Y_{X'}'} A_y\right).
\tag{2}
\]
Indeed, characters annihilating an intersection of subgroups
are sums of characters annihilating the individual subgroups,
by exactness of finite character duality. The dual of restriction
extends a character by zero. Each such extension annihilates
the original differences because a witness restricts to a witness,
and its components still satisfy the local subgroup constraints.
Iterating this argument while fixing the earlier frames uses the
relative rank and
supported ambient floor of Lemma~\ref{short:row-termwise-reserve}.
Its stable term of the derived series fixes both positions and values in
each term, including permitted local images and invariant output
support. In particular this row input does not use locality at
the present \(u\).

To prove locality at this $u$, choose reference values in the prescribed
cosets, using source differences. In the actual $I$-copy coefficient
group at $y$ put $H_y=A_y^\perp$, and put
$H_X=\bigoplus_{y\in Y_X}H_y$. On a star $X$ with witnesses the
attainable unknowns in $H_X$ are one coset of $U_X^I\cap H_X$,
by the source-coset argument. They have one prescribed character
evaluation on the actual restriction of the raw $I$-copy rows to $H_X$:
\[
       D_X^{\mathrm{res}}=\operatorname{res}_{H_X}(D_X^I)
             \ \le\ H_X^*=\bigoplus_{y\in Y_X}H_y^* .
\tag{3}
\]
The first equality defines the restriction of the row group.
Its image consists of characters of $H_X$, whose dual decomposes
coordinatewise because the sum is finite. To see that the image
is the entire annihilator of $U_X^I\cap H_X$ in this dual, take
such a character and extend it by zero on $U_X^I$. This defines
a character on the sum of the two groups because the prescribed
values agree on their intersection. Finite character extension
now gives an ambient character that annihilates $U_X^I$, as
required. The characters supplied by the witnesses agree on
comparable stars by restricting a
single witness on the larger star. Only the homogeneous rows, not the
references or prescribed values, must be transported. Formula (3) and
its local operations are of the form (1), so the hereditary generation
already proved applies to them. The row-termwise lemma below keeps the
raw $D_X^I$ in (1). Through the activated transfer, including the
germ and first-list diagrams, use $D_X=D_X^{\mathrm{res}}$ and
$R_y=H_y^*$ for (3); a direct homogeneous call uses its original rows
and original coefficient groups instead.

\begin{lemma}[Relative bound for a row term]
\label{short:row-termwise-reserve}
Fix one abelian exposure and one source star \(X\),
with its full original restrictions and inherited earlier
identities. Use a genuinely supported \(\operatorname{SL}(V,E)\)
off the given mark, with \(E=\mathbb F_{p^f}\) and its fixed
paired field chart. A restriction in this lemma is one of
the inherited supported-frame restrictions of
Section~\ref{short:physical-q-heredity}, for which all retained positive moving counts drop and count zero
stays zero. Thus, if the entering maximum is \(u>0\), the new maximum
is strictly less than \(u\). On a genuinely supplied flat tuple-cover, apply this reasoning
inside that cover after the separate virtual orbit-grade argument
of Section~\ref{short:flat-virtual-kernel-grades}; it does not
identify that virtual kernel with a subgroup of the old
physical cover.

Suppose that at each strictly smaller moving count
\(w<u\) on this exposure the exact fixed-index locality
assertion is available at rank \(b_w\) and supported ambient
floor \(L_w\), including its exterior margin. Take \(E_*\)
to bound the already required true retained base, site and
same-chart hull reserves and the stable scalar floor inside
this support. All these quantities are measured relative
to the already fixed original frame. Define
\[
 a_u=1+2\sum_{w<u} b_w,\qquad
 D_u=C_A\left(E_*+1+a_u+\max_{w<u} L_w\right),
 \qquad\max\varnothing=0.
\]
The first choice allows two copies of each smaller-count
rank and one additional axis. The second includes that rank
allowance, the original reserve and the largest ambient
threshold still required. The last convention covers the
case with no smaller counts.
Use \(C_A\) to include the already stipulated fixed positive
support fraction and the fixed multiplicative margin of the
inherited frame comparisons. At supported dimension at least
\(D_u\), the row group (1), with any permitted local support,
equations or local images on fixed indices, is generated
by terms fixed in position \emph{and value} by one actual
perfect complementary lift with at most \(a_u\) additional
paired axes, besides its original star frame. These are
mathematical generators of the stipulated row group,
not an enumeration of all supporting frames. The same bound
holds for any simultaneous collection of such groups as a
bound on each term, not for the sum of their mark sizes.
\end{lemma}

\begin{proof}
First note precisely what the smaller-count implication supplies.
For \(B_y=A_y^\perp\) in the dual of the finite
coefficient at \(y\), the permissible residue classes are
exactly membership in \(U_X^I+\bigoplus_y B_y\).
The strictly smaller-count locality test on the actual
inherited stars \(\mathcal Y\) says
\[
 U_X^I+\bigoplus_y B_y
 =\bigcap_{X'\in\mathcal Y}\operatorname{pr}_{Y_{X'}'}^{-1}
      \left((U_{X'}')^I+\bigoplus_{y\in Y_{X'}'}B_y\right).
\]
This is an equality of complete source groups against
the same simultaneous prescriptions, not equality of
entrywise marginal images. Taking finite character duals
turns an intersection into a sum of annihilators because
double annihilation holds. The dual of each restriction
map is actual extension by zero, and the annihilator of
a sum is the intersection of the annihilators. This gives
exactly (2), with each summand in the original constrained
group. To specify a support restriction after a local
map \(T_y\), take the local inverse image of zero outside
the required positions, rather than require an
unnecessary zero for its input. No copy index moves and
no equation involves different \(y\)'s. Applying the
allowed maps \(T_y\) to the summands commutes with their
zero extensions and transport. It does not assert any
lifting theorem for a projection on different source
positions.

Here is the rank charge when the operation is iterated.
Given an already full paired mark in the actual chart,
project the new primal and dual lists to its paired
complement. If their dimensions are \(r,s\) and their
cross rank is \(c\), complete them there using at most
\(r+s-c\) pairs. Indeed split off a nondegenerate pair
of rank \(c\); the two remaining subspaces annihilate
one another. Choose a dual basis of mates for the
remaining primal subspace, then choose primal mates for
the remaining dual subspace in the kernel of those
first mates. The latter restrictions are onto since
the two dual lists are independent. Thus already
protected axes are never counted again. For a newly
requested smaller star of rank \(b_w\), charge at most
\(2b_w\) additional axes, enough also if its two signs
are given separately. Use its indicated induced
frame and full preserving preimage, then take a minimal
lift of the supported complementary scalar in that
preimage. This is the inherited-frame operation
in the hypothesis; ordinary paired completion alone
would not guarantee a lift of a newly invented
decoration. All earlier frames remain fixed.

Following one term in the expansions of (2) gives a
strictly decreasing list of possible moving counts.
At each application, use the full supported
complement of the newly protected frames inside the
currently available chart. The dimension removed over
the whole list is at most \(2\sum_{w<u}b_w\).
The initial \(D_u\) leaves all the lower floors and
the original relative site comparison room after
these losses, with the indicated fixed fraction of
the originally available support. There is no repeated
independent shrink by a new fraction at each term, nor
an appeal to the locality assertion at the present
count. Siblings are separate term decompositions and
take maxima of their reserves. If the indicated
supported ambient is too small, this lemma does not
supply termwise generation; the full-star convention
of Section~\ref{short:full-ambient-locality} is only for
the locality implication.

At count zero the current perfect lift fixes every
retained position. By the genuine thin coefficient
assertion its action on the direct sum of all current
coefficient copies factors through the fixed supported
scalar and is a fixed finite \(p\)-group plus elementary
natural and dual \(\mathbb F_p\)-modules. A Frobenius twist
of an elementary summand is identified with the same
\(\mathbb F_p[\operatorname{SL}(V,E)]\)-module by the
corresponding entrywise Frobenius isomorphism on the
\emph{same} chart. The claim does not identify charts of
different fields. Let \(M\) be the elementary moving
summand. For an invariant subgroup \(D\) of this
direct sum, the projection of \(D\) to \(M\) is
semisimple and has no trivial simple factor, so is
spanned by its scalar differences. Lift these differences
from \(D\); the fixed coordinates cancel. It follows
that the projected moving part is already in \(D\),
and the fixed part separates.

For clarity, the scalar intertwining in this elementary
step is actual \(\mathbb F_p\)-linear intertwining.
On \(V\) an additive endomorphism commuting with the
elementary \(i\leftarrow j\) transvections preserves
each \(E\)-axis. Write \(\phi_i\) for its axis maps.
Commutation gives \(\phi_i(\lambda t)=\lambda\phi_j(t)\)
for all \(i\ne j\) and \(\lambda,t\in E\), so the map
is one \(E\)-scalar. The same holds for the dual.
A map from the natural to the dual commutes with the
transvections only if it takes the image of each
\(i\leftarrow j\) to the dual \(j\)-axis; for each
\(i\) there are at least two choices of \(j\) on the
retained large support. It is therefore zero, and so
is the transpose-direction map. Thus each moving
simple summand in \(D\) is described across its
actual copies by one column or one covector with fixed
scalar multiples in the indicated coordinates. The
common line or dual line completes by one paired axis.
Take the stable term of the derived series over its
complementary preimage inside the already chosen
position stabilizer. It fixes every retained position and
all entries of this generator, hence also its actual
images under the fixed local maps. Fixed generators
need no extra axis. This proves the asserted
termwise budget.
\end{proof}

The budget is linear in the earlier rank and floor values:
\(1+a_u+D_u\le C_A(u+1)\max(1+E_*,\max_{w<u}(1+b_w+L_w))\).
Consequently this row input is a single additive/max update
of the locality recursion. It does not add a second iteration
along a history or a dependence on the number of row terms,
flags, labels, or copies. The positive horizontal comparison
at the current count is still needed to establish that
count's locality assertion; this lemma supplies its row
input from the strictly earlier assertions.

\paragraph{The full inherited star at small ambient rank.}
\label{short:full-ambient-locality}
A locality assertion here has as its hypothesis a witness of
the prescribed data on every bounded-rank star of the
selected scope. Choose its final locality allowance to bound
both the rank of the large-ambient construction and its
required ambient threshold, including the exterior spare.
Both terms are bounded by the stated common rank/reserve
estimate, so this changes the allowance by at most a fixed
factor. A witness on a larger star yields the needed smaller
one by restriction on its actual operands.

If the ambient has rank below that threshold, use the full
star of this \emph{same inherited source} as an actual member
of the bounded-rank witness family, with its whole exterior,
all retained role and mask constraints, and the prescribed
data on either side or between the two sides. The full star contains every
retained occurrence and imposes exactly its original tests;
it is not re-formed on a smaller operating group, projected
onto marginal maps or padded with missing positions. Its rank
is within the allowance. The witness supplied by the
hypothesis at this member is already a full witness of the
required locality conclusion. In particular the witness
family is not empty, nor is a cheaper proper star substituted
for it. This is a logical case of locality. It neither
constructs a new solver call on that star nor asserts
decorated homology vanishing or termwise (R) for small
ambient rank.

\subsection{Reducing compatibility of characters to first homology}
\label{short:obstruction}
A relation among local rows can be viewed as a formal sum of
rows at different frames with zero sum in the ambient space.
We first connect the contributions at each position by a chain
of incidences, allowing arbitrary coefficients there. We then
need to replace this chain by one whose coefficients are themselves
rows. Passing to the quotient by the rows turns the first chain
into a cycle. A filling of this cycle lets us make the replacement
without changing the boundary. The point of the rank bounds is
to carry out both operations on frames where local witnesses
are available.
For this locality invocation let $K$ be its actual perfect
operating cover of the supported scalar, not the physical
homogeneous kernel. Write $K[X]$ for its genuine perfect ordinary
restriction off the full frame $X$. A decorated vertex $x=(X,A_x)$
uses the true universal terminal $A_x\le K[X]$. For an eligible
position $y$ with its effective mark in $X$, put
$L_y(X)=(\operatorname{Stab}_{K[X]}(y))^\infty$. Write
\[
 M(x)=\bigoplus_{y\in Y_X:A_x\le L_y(X)} R_y^{A_x},\qquad
 D(x)=D_X\cap M(x),\qquad F(x)=M(x)/D(x).
\tag{4}
\]
The first group retains precisely the fixed coefficients at
eligible positions. The intersection then selects the rows
supported on these entries, and the quotient records the
obstruction to being such a row.
For a full paired completion $C\le X$ of the effective
ordinary mark of $y$, perfect restriction gives
$L_y(X)=L_y(C)[X]$ on the indicated supported scalar.
The coefficient is thin under $L_y(C)$ with action through its scalar;
hence on an active $y$, $R_y^{A_x}=R_y^{L_y(X)}$. The first two
systems use actual zero extension; the third need not have injections.

By (2), a rank-$b$ row is a sum of rows whose positions and values
share one fixing subgroup over a frame of rank at most $b+a$. Inside
that subgroup retain one minimal lift over the same complementary scalar
in a universal start. Its terminal is contained in every occupied
$L_y(X)$: simultaneous retention applies to all their forced origins,
with height at least the moving count. It fixes the values by the
fixed-space equality for the thin coefficient. Thus each summand at
rank $b$ lifts to one actual $D(x)$; it has not been projected from a
larger row. We will use this same activation argument for solutions of
local coefficient equations.

Let $r_*$ be a full-completion bound for one mark. If a $0$-chain of
$M$ through rank $v_0$ has zero ambient sum, it bounds through
$v_0+2r_*+10$. Work one position at a time. Complete its mark to $C$,
of rank at most $r_*$, and move each incoming coefficient to a frame
containing $C$ and its original frame, adding at most $2r_*$ axes.
The supporting starts at a full frame $Y\ge C$ form the base vertices
of the relative source over $Y$ inside $L_y(Y)$; they are connected
there within two extra axes by Section~\ref{short:paths}. Such a start
exists at every full $Y\ge C$ by retention, and it can be extended
starting from any smaller supporting frame. In particular a fixed
coefficient at $C$ has one class, and a pure moving tensor with column
on an added paired axis has one class over $C$ plus that axis. The latter
class depends only on the column and multiplicity vector, and is
bilinear: compare at a common completion of at most three axes over
$C$ (at most six axes added), then use the rank-two path. The thin
fixed-space formula at any $Y\ge C$ says the fixed coefficients are
exactly the fixed part and moving tensors with columns in the two
lists of $Y\ominus C$. Consequently these assignments extend additively
to $R_y$ and give the original class of every incoming value. Their
zero sum gives the claimed ambient boundary.

Suppose now that the map on $H_1(F)$ from that cutoff to $w$ is zero.
For any relation on the separated rank-$b$ rows, lift its terms to a
$0$-chain $d$ in $D$ at $v_0=b+a$. Fill $d$ by a $1$-chain in $M$
as just shown. Its projection to $F$ is a cycle because its boundary
lies in $D$. By the hypothesis on first homology this cycle has a
filling at rank cutoff $w$. Lift the filling on the same simplices
to $M$ and subtract its boundary from the original chain. The
projection of the difference vanishes, and the boundary remains
$d$ because the boundary of a boundary vanishes. This gives the
required chain in $D$. The lift exists flag by flag, since each
flag uses the coefficient at its first vertex and the quotient map
there is surjective. We need neither a condition on $H_0(F)$ nor
injectivity of the maps in $F$.

If the prescribed cosets have witnesses on all stars at a common
rank at least $w$ (also allowing singleton and short-list coverage),
their compatible characters on $D$ annihilate this boundary.
Thus they kill every
relation on the separated rank-$b$ rows. Extend the resulting character
from their image to $\bigoplus_y R_y$ and apply biduality. One common
tuple now satisfies each rank-$b$ prescription; the full-prescription
assertion at $b$, independently in the $I$ original copies, gives the
full witnesses. Necessity is restriction. This closes the induction
once the positive horizontal estimate below is supplied. At the first
exposure, applying the homogeneous assertion to all possible prescribed
values and dualizing gives (2) for the actual total output, by original
recognition. Hence all derived rows of its annihilator, not merely its
coordinate projections, have the same hereditary allowance.

\subsection{Two chain operations for the flag reductions}
\label{short:chains}
For bounded cochain systems $C^v$ on the decorated source, use total
index $h-v$ on horizontal degree $h$. If the cochains of a transported
flag poset use the coefficient at the last label and have an initial
label, prepending that label contracts the augmented cochains.
Thus passing to such cochains preserves horizontal homology at every
cutoff, by taking objectwise cohomology first. All flag incidences below
agree with extension by zero on new flags: an old label's predecessor
interval is unchanged, so a new final label projects its old contribution
to zero; a new interior label cannot occur in an old interval.

Here is a common sweep for two different flag posets. Suppose strict
comparisons increase an integer size, the largest size with a nonzero
coefficient is at most $l$, and horizontal maps preserve the first label.
For a first label $E$ of size $s$, let $J_E$ be the flag complex with
$E$ held first (ignore the differential terms adding a new first label).
Give bidegree $(h,v)$ of that piece weight $2s+v$. A vertical term that
changes the first label strictly lowers this weight. At highest weight
in a positive total $i$-cycle the component is vertically closed and
represents a horizontal cycle in $H^v(J_E)$: the total-cycle equation at
$(h,v+1)$ has no possible higher-weight terms, and the equation at
$(h-1,v)$ has only the same-first-label horizontal term and vertical
boundary remaining. Its horizontal index is $i+v>0$. Fill its class
horizontally, lift the filling to vertical cocycles, subtract the total
boundary, then remove the residual vertical boundary by a primitive
of degree $v-1$ (none at $v=0$). The new terms have lower weight. All
first labels at a given weight use a maximum rank, not a sum. Since
$s+v\le l$, there are at most $2l+1$ sequential transfers, through
horizontal degree $i+l$, not one nested run for each first size.
For an ordinary base of size $d_0$ use sizes relative to that base,
so the bounds use $l-d_0$.

A system whose maps across every rank gap $g$ are zero has zero
homology transitions, including degree zero, after a shift: use the
integral chain map of Section~\ref{short:interval-shift} into ranks at least the old
cutoff plus $g$. The coefficient-map of each resulting summand is zero,
and the map compares to ordinary inclusion at the same enlarged cutoff.
The same operation works for bounded complexes with the same incidence.
In particular, for a map of coefficient systems with such a kernel and
cokernel one can transfer a positive horizontal cycle by shifting past
the cokernel, lifting the chain, and shifting once to kill its boundary
in the kernel. In the other direction, a surjection with such a kernel
allows one to fill in the quotient, lift the filling and shift once on the
residual kernel cycle. Chain degrees include zero in these statements;
the only positive-homology transfer invoked is on the lifted
cycle. Objectwise long exact cohomology of a termwise surjection with
dying kernel gives dying kernel \emph{and} dying cokernel on cohomology.

\begin{lemma}[Permutation modules at an affine restriction]\label{short:actual-cut-permutation-type}
Work at one supported \(q\)-chart. Consider one
finite observation of the actual predecessor and coefficient
data, retaining its scalar quotient and normal \(p\)-kernel.
On an actual cut chain use its subgroup inclusions:
a stationary passage to a normal stable term of the derived series over
the same scalar; or an affine zero-stabilizer passage
over that scalar, with the original single natural or
dual translation fiber. Use only cuts and end placements
supplied by the genuine universal-start/name construction,
respectively the actual canonical elementary fiber tower.
Then undoing a stationary passage adds no permutation
column to the field type of a coefficient, and undoing
one affine passage adds at most one vector or
covector permutation column, of its original sign. A
final paired frame of rank at most \(r\) adds at most
\(2r\) ordinary columns. This is a bound on constituents
in the sense of Section~\ref{short:true-broad-supplier},
not a splitting of the physical cover or product assertion
on the original joint output rows.
\end{lemma}

\begin{proof}
Write \(k=\mathbb F_p\). A normal \(p\)-kernel of a
group kills every elementary simple module:
its fixed subspace is nonzero for a nonzero module
of characteristic \(p\) and is normal-group invariant.
Thus every such simple is inflated from the
scalar. The same reasoning works after a restriction
and a prolongation inside a group having the same
scalar quotient. For \(p\)-primary coefficients it
suffices to filter by exponent and then by simple
constituents. Exact induction can be used over the
original additive group and on these layers, since
a right subgroup coset basis makes the group ring a
free right module. Multiplicities are immaterial.

At a stationary step let \(J=H^\infty\) be the stable term of
the derived series of \(H\). Both groups surject to the same scalar. Consequently \(H/J\)
is an image of the \(p\)-kernel. Restricting the
induction from \(J\) back to \(J\) gives the sum of
the conjugates on the cosets of \(J\). Conjugation
induces inner conjugation on the common scalar,
which does not change its type. Any elementary
simple for \(H\) remains simple on \(J\), since
both cover that scalar. Thus the passage adds no
column. This argument also handles the stable term of the derived series of the full preimage of the
complementary scalar before the final placement.

For an affine passage let \(J\le H\) be the genuine
zero stabilizer. In the construction \(J\)
surjects to the indicated scalar: at this just-cut
fiber the quotient by the kernel translations has
its compelled fixed origin and the available
translations transport a lift to that origin.
The \(H/J\)-set is the elementary affine
fiber \(A\), not an independently chosen torsor
of the same cardinality. On elementary simple
coefficients a \(J\)-module inflated from the
scalar extends to \(H\) by the same scalar map.
For such a module \(M\) there is the exact tensor
identity
\[
  \operatorname{Ind}_{J}^{H}(M)
       \simeq k[H/J]\otimes M,\qquad
          g\otimes m\longmapsto[gJ]\otimes gm .
\]
The generic form of the identity uses
\(\operatorname{Res}_J^H M\) on the left; it applies
here to the indicated extension. The formula is
well defined on the stabilizer, and the inverse
on the \(gJ\)-summand sends \([gJ]\otimes m\) to
\(g\otimes g^{-1}m\). In particular induction did
not replace the affine fiber by independent position
images.

Choose an affine origin just to identify \(k[A]\)
with the group algebra of its elementary additive
direction. A map \(h\) acts as its linear
map followed by multiplication by \([t_h]\) for
its true translation \(t_h\). On every grade of
the augmentation ideal filtration this multiplication
is identity, because \([t_h]-[0]\) is in the
augmentation ideal. The linear action on the resulting
grades is exactly that on the same graded pieces of
the natural or dual vector permutation module in the
actual chart. This proves the one-column cost.
At an elementary restriction, a linear
subquotient of the indicated direction has a
permutation module which is a quotient of the
permutation module of its subspace, and that
one embeds in the full direction permutation module.
A fixed direct summand adds only trivial multiplicity.
This applies to the real canonical orbit grades
when using the separate actual fiber argument of
Section~\ref{short:flat-virtual-kernel-grades}; it
does not identify a virtual group with a subgroup
of the old physical cover. If an affine fiber has trivial
linear action on the retained chart, its augmentation pieces
are trivial; it adds no moving column even if its translation
set is nontrivial.

Finally the full preimage of the pointwise stabilizer of
a paired frame is a stabilizer of the displayed
ordered primal and dual bases. Its coset permutation
module is the actual module of their placements,
embedded in the vector/covector tuple permutation
module on at most \(2r\) entries. Each complementary
vector/covector or natural/dual tensor slot is a
subquotient of the corresponding restricted ambient
slot: the paired frame splits off as the fixed summand
on that complementary scalar. Apply the same exact
tensor identity and exact induction to these slots.
Thus the placement adds only the indicated \(2r\)
entries. No additional entries are required for the
coordinates already on the frame.

If using a profinite carrier, first take the
finite observation with observation kernel inside the
\(p\)-kernel, so the original scalar remains. In a
single moving-sign step the observation kernel in the actual
predecessor stabilizer has translation image invariant under the retained scalar
on the natural or dual simple. If the image
is full, that affine orbit is killed in the observation.
If it is zero, the affine action descends as given.
The stationary argument is unchanged. There are at
most as many columns as original moving
coordinates, not one per observed label or flag.
All this work is verification of a field-type bound;
it is not enumeration of the inducing cosets in the
ordinary algorithm.
\end{proof}

For the whole ordinary type of (7), the actual perfect
position terminal fixes the specific predecessor flag
and acts thinly on that coefficient. Its orbit module
is an image of induction from this terminal, by the
map sending a placed coefficient to its transported
value. The stabilizer may be larger than the terminal;
one needs only the exact surjection, not equality of
stabilizers. Apply the lemma to the inverse
name chain and the paired placement: the total type
is \((2r+m,1)\), with no factor for the number of flags.
For the private width, induction over the actual rooted
affine fibers costs at most the current number of moving constituents \(j\).
The thin value costs at most one more permutation column:
each natural or dual slot is an equivariant quotient of
its vector permutation module by \([v]\mapsto v\).
The resulting type with at most \(j+1\) columns passes
to the indicated coinvariant and support subquotients.

\subsection{The affine flag reduction}
\label{short:affine}
Use the predecessor poset of actual position germs $\gamma_y$ and its
initial empty occurrence. Its size is moving count, at most $m$; use
reverse inclusion of occurrence groups. For a germ $E$ let
$\widehat J_E=\{y:\gamma_y\ge E\}$, taking intersections with $Y_X$
in an $X$-star. Put
\[
 F(E,x)=\operatorname{im}\!\left[
    M(x)\longrightarrow
    \left(\bigoplus_{y\in Y_X\cap\widehat J_E}R_y\right)
        /\operatorname{pr}_{\widehat J_E}D_X\right].
\tag{5}
\]
In the fixed-first-germ complex $J_E$, degree $v$ at $x$ is
$\bigoplus_{E=E_0<\dots<E_v}F(E_v,x)$. Use the alternating differential
with the first germ held, and the coefficient projection for the last
face. Write $J_E^{\mathrm{first}}$ for the cochain complex obtained by
restriction to simultaneous first-list flags, with incidence there and
the initial zero list $T=0$ corresponding to $E(0)=E$.
Thus the empty coefficient is $F(x)$ and the denominators include
inactive positions. Section~\ref{short:q-germ-interface} proves the
one-germ anchor move in rank $O((L+1)(1+R+m))$, the natural first-list
coreflection, and the separate denominators. In that notation
put $J=\{y\in Y_X:L_y(X)\le E_X\}$ and
$D'=(\operatorname{pr}_{\widehat J_E}D_X)[J]$. Brackets denote
support restriction, while $\operatorname{pr}$ is coordinate
projection. The literal signed lists $T$ are contained in the
actual vanishing-name space of at least one $y\in J$, with $T=0$
always included in the augmented convention. Set
$Z_T=J\cap\widehat J_{E(T)}$ and $M_J=\bigoplus_{y\in J}R_y$.
Use the coefficients below at the last list of each flag:
$B^\circ$ is the image from the active $M(x)$, not the full $B$.
\[
 B(T)=M_J[Z_T]/\operatorname{pr}_{Z_T}D',\qquad
 B^\circ(T)=\operatorname{im}\{M(x)[Z_T]\to B(T)\},
\tag{6}
\]
including $T=0$. As proved there, a lift of $D'$ vanishes on
$\widehat J_E\setminus J$; projection gives the natural termwise
surjection $B^\circ\to J_E^{\mathrm{first}}$, not an equality of the
two denominators.

\begin{lemma}[The two kernels for the first lists]
\label{short:exact-first-list-activation}
In the genuine anchored source of \textup{(6)},
let \(a\) be the available common mark bound for the row operations
of \textup{(1)} on the supported group \(A_x\).
On its admitted working range and exterior reserve, both
\[
 \ker(B^\circ\longrightarrow J_E^{\mathrm{first}}),\qquad
 \ker\bigl(H^v(B^\circ)\longrightarrow H^v(B)\bigr)
\]
have zero incidence maps at a rank increase at least \(a+1\).
The first assertion is termwise; the second is on vertical
cohomology. No claim is made that their literal denominators agree.
\end{lemma}

\begin{proof}
The fixed indices in this step are the first-list germs,
not the flags of all refinements. To check fixation, write \(z\) for
a derivation representing a name of \(E_X\), in either sign. For
\(h,g\in E_X\),
\[
        h z(h^{-1}gh)=z(g)+(g-1)z(h).
\]
This is the cocycle identity applied twice, using the
cocycle value at the inverse to cancel the contribution of
the first factor. The extra term is a coboundary.
Thus inner transport fixes the name class, hence every signed
subspace \(T\) and each flag of first lists. By the literal/germ
comparison of Section~\ref{short:q-germ-interface} these are the
actual indices on the contributing predecessor intervals; their
origin choices may move, but not their first-list germs. In
particular \(A_x\le E_X\) fixes the indices used in the two local
equation problems below.

Before any quotient, keep the true row entries and all auxiliary
entries of a solution. The projection onto its row entries has
image in the required product of copies of \(D_X\), cut by the
per-position subgroup obtained by eliminating the auxiliary entries
at that position. The equations couple neither distinct positions
nor moving copy indices. Conversely any such row lifts by choosing
solutions on its occupied positions, and choosing all zero at other
positions. Its kernel (row part zero) is the direct sum of the actual
one-position solution subgroups. This projection need not split.
Apply Lemma~\ref{short:row-termwise-reserve} and the local operations
to the projected group. Lift each generator at its occupied positions
and adjoin generators of the actual one-position kernel. A kernel
summand with zero active output can be discarded. Every other kernel
summand is at one active position whose position is fixed by
\(A_x\). Thus
each retained term has a perfect subgroup fixing the positions in \(A_x\)
over its supported complement. Its additive orbit span is still
in the actual solution group, with no new positions. Split this
span into its fixed part and elementary natural and dual copies as
in Lemma~\ref{short:row-termwise-reserve}. Each resulting generator's
auxiliary as well as active values use a common column or covector,
so one extra paired axis suffices for the whole term. This does not
assume that an initially chosen preimage itself has a common column.

For the first kernel, at a flag ending in \(T\) take an active
array \(z\), extended by zero to \(\widehat J_{E(T)}\). It maps to
zero exactly when \(z=\operatorname{pr}_{\widehat J_{E(T)}}d\)
for an actual \(d\in D_X\), including the equality on inactive
positions. Apply the preceding solution decomposition. Activate the
occupied positions of the row term by the simultaneous retention of
Section~\ref{short:obstruction}. Every occupied \(E\)-carrier is
then literal, by order reflection with the new common pointing.
Thus the projection of this \emph{same} zero-extended \(d\) over
\(\widehat J_E\) is now in the larger \(D'\), and its projection
to \(Z_T\) kills the term in the new \(B^\circ\). This does not
choose a new projected row at each flag.

For the second kernel, an active cochain representing a class is
the image before quotient of a relation \(z=\delta u+d_*\), with
\(u\) a literal array in degree \(v-1\) and \(d_*\) the indicated
actual projected \(D'\)-rows in degree \(v\); take \(u=0\) for
\(v=0\). Lift the latter rows back to \(D_X\) with their required
zeros on \(\widehat J_E\setminus J\), and keep the chosen \(u\)
in the same-position equations. A generated active output is a
cocycle: in \(B\) it is a coboundary, and \(B^\circ\hookrightarrow B\)
termwise. After simultaneous activation \(u\) is active and the
projected denominator row is still legal by its old zero extension.
The same equality is now a coboundary in \(B^\circ\). At no point is
a pre-quotient representative required to be a literal cocycle.

In each argument only the resulting active array is fixed by all
of \(A_x\). Pad one successful activation to gap \(a+1\) in the
same permitted chart. Over the fixed pointed vertex \(x\) the
ordinary complementary scalar compares the full upper marks of
that rank, and the kernel in the relative host then
compares their compatible upper terminals
(Section~\ref{short:q-polycells}). Thus \(A_x\) transports this
activation to every actual upper at that rank, with the same active
array. No common choice of the auxiliary entries across upper
vertices is required. At larger gaps use an intermediate genuine
vertex. The result for all terms follows by linearity.
\end{proof}

By Section~\ref{short:chains}, positive horizontal transfer on
\(H^v(J_E)\) therefore reduces to
\[
 I^v=\operatorname{im}\bigl(H^v(B^\circ)\longrightarrow H^v(B)\bigr).
 \tag{7}
\]
There are a constant number of dying-system shifts, including
the shift on a lifted boundary in degree zero. All added rank is
already included in \(a+1\); neither the number of auxiliary
entries nor the number of nonzero terms is charged.

For the first type check, Section~\ref{short:q-first-line-width}
proves the pure degree \(d_1\) on the whole literal \(H^v(B)\),
including the genuine rotation promotion. Its degree and absolute
floor have the independent logarithmic coefficient
\(O((m+1)\log(2q(m+2)))\), linearly multiplying the row
allowance and its floor. This is not a claim on the active system
before the two defects above; the whole-preimage comparison
below retains the active image in \textup{(7)}.

For the whole ordinary type, use the transported arrays of positions
with the actual predecessor flags. Here \(r\) bounds the paired
completion of the effective primal and dual marks of \emph{one}
original record, including its retained reader columns
and same-slot duplicates (also on inactive or germ-only entries).
The actual predecessor flags above that record's terminal add no
independent moving marks. Thus \(r\le M_v\), the original one-record
allowance of Section~\ref{short:ledger}; it does not count the current
cutoff rank or the already prescribed full older \(F\) heading.
Lemma~\ref{short:actual-cut-permutation-type}
gives type $(r_1,1)$ with $r_1=2r+m$ for their orbit modules and
the subquotient (7). The count uses the inverse name cuts
and the paired placement; a moving higher flag does not become a
fixed copy index for (1). The supported whole-preimage degree bound
needed next is a separate assertion.

\begin{lemma}[Degree bound for the span under the full inverse image]
\label{short:whole-preimage-smallness}
Let \(x\le y\), with full ordinary frames \(C\le X\le Y\), be in
the relative germ source in \(H=E_C\). Suppose that
\(H^v(B(X))\) has the pure bound \(d_1\) on the genuine
\(E_X=H[X]\) of Section~\ref{short:q-first-line-width}. In the
upper actual normalizer \(H\cap N(A_y)\), let \(G\) be the full
inverse image of the supported \(\operatorname{SL}(Y\ominus X)\)
inside \(\operatorname{SL}(Y\ominus C)\). The \(G\)-span of the
image of \(I^v(x)\) at \(y\) has pure type at most \(d_1\) on
this same scalar. This is a statement on the entire
preimage, not merely one chosen scalar lift at the lower vertex.
\end{lemma}

\begin{proof}
Let \(N=G\cap E_X\). The indicated scalar of \(G\) fixes both
lists of \(X\) pointwise and lies in the full ordinary
complementary scalar off \(X\) in the ambient chart. Consequently
\(G\) lies in its full inverse image in \(H\), whose characteristic
stable term of the derived series is \(E_X\). Thus \(N\triangleleft G\).
For \(s\in\operatorname{SL}(Y\ominus X)\), lift \(s\) first in
\(E_X\). This preserves \(Y\) and normalizes the perfect ordinary
restriction \(E_X[Y]\). The incidence gives
\(A_y\le A_x\le E_X\). The relative host \(E_X\) contains
the allowed lower terminal \(A_x\); its ordinary restriction
\(E_X[Y]\) contains \(A_y\) by perfection, and also its transport
by the chosen lift, which preserves \(Y\). The transported terminal
need not be contained in \(A_x\). These are same-height
allowed relative terminals at \(Y\). Section~\ref{short:q-polycells}
gives their conjugacy by the kernel of \(E_X[Y]\to T_Y\),
not a kernel obtained from the lower terminal's scalar. Correct the
lift by that kernel element. Now it normalizes \(A_y\), lies in \(N\), and still maps to
\(s\). In particular \(N\) and \(G\) have exactly the same scalar
image, with their actual \(p\)-kernels. Discarding the normalization
condition before taking the intersection would not prove this.

The first-list stationary system \(B(X)\) depends only on the
ordinary frame at the fixed germ, not on the chosen \(A_x\). Old
literal positions and all their first-list flags persist, with
their actual zero extensions, by Section~\ref{short:q-germ-interface}.
Thus the incidence \(H^v(B(X))\to H^v(B(Y))\) intertwines \(N\)
even if some element of \(N\) transports the lower decoration.
Its image contains the required images of \(I^v(x)\). On the
supported \(\operatorname{SL}(Y\ominus X)\), a natural or dual
twisted slot for the larger same-field scalar restricts to one
such slot plus fixed coordinates. Hence the \(N\)-span of the image
has pure type at most \(d_1\) there. This uses the bound on the
whole \(H^v(B(X))\), not \(E_X\)-invariance of \(I^v(x)\).

Finally, the full \(G\)-span is a sum of \(G\)-translates of this
\(N\)-span. Since \(N\) is normal, these are \(N\)-modules. An
element of \(G\) induces inner conjugation by its scalar on the
common supported scalar quotient, so all their pure types agree.
Passing to finite observations as in
Section~\ref{short:q-starts} and then to elementary layers, a
simple factor of \(G\) is trivial on its normal \(p\)-kernel and
remains the very same simple on \(N\), which covers the full scalar
image. The claimed degree bound on the full span follows. For an
ordinary broad label, sum these spans for all its actual lower
vertices; no choice of an equivariant decorated representative
of the label is needed.
\end{proof}

\subsection{A comparison on projected flags}
\label{short:projected-flags}
Let $G=\sum_U G_U$ be the transported enclosing sum, and $F$
the natural subsystem to be transferred. At a relative
ordinary base $D_0$ the labels contain $D_0$. Define
\[
 G_{\neg T}=\sum_{U\not\supseteq T}G_U,\qquad
 F(T)=\operatorname{im}(F\longrightarrow G/G_{\neg T}).
\]
The first sum collects the labels that do not contain the
given mark. The second group retains the image of the
coefficient system after those labels have been killed.
At a new mark outside an earlier frame all earlier labels avoid
it, so the flag cochains are natural by extension by zero.
Suppose $F(T)=0$ for $|T|>l$ at all ranks. On a relative
part with base $E$, the image $F(E)$ has labels containing
$E$, and further projection to $T\supseteq E$ is exactly
$F(T)$ since the two avoidance quotients compose. Thus its
relative threshold decreases by $|E|-|D_0|$, as before.
Over $D_0$ take
ordinary flags with last coefficient $F(T)$, including $D_0$,
and use Section~\ref{short:chains} to reduce to the horizontal
homology of the defects $H^v(J_D)$ of a fixed first mark $D$.
The enclosing coefficient group for that defect is
\[
 \left(\bigoplus_{\sigma=(D<\cdots<T_\sigma),\ |T_\sigma|\le l}
                       G/G_{\neg T_\sigma}\right)\big/\delta J_D^{v-1},
\tag{8}
\]
using flags of length $v+1$ and the actual coboundaries, not
coboundaries of the enclosing groups. At $v=0$ there is no
denominator. For each one-step mark $A>D$, project the
complex further to the coefficients at joins $T+A$, with
$F(A)$ initial. On the full poset (even terms with zero
coefficients), the comparable map $T\mapsto T+A$ retracts
onto the part containing $A$ with identity coefficient maps
there. Its prism and prepending $A$ contract the projected
augmented complex. Lift the primitive entrywise by the
surjections, and subtract its genuine coboundary.
The remaining entries come from $G_{\neg(T+A)}$ and their
terms with $U\not\supseteq T$ project to zero. This gives for
every $A$ separately a presentation of the defect by labels
$U\supseteq T$ avoiding $A$ in (8). It never makes its summands
individually cocycles or gives a simultaneous choice of
representative. If instead one starts with the augmented flag
complex on marks at gap at least $t$ over $D$, the same
argument for each $A$ of gap at least $t$ gives the original
balanced threshold-$t$ defect statement. No rank increases
in this argument.

For the full-type broad pure stop on the subsystem generated
through the current entering rank $R'$, tensor the original $G$
with the full permutation modules of transported flags.
Evaluate on the first-$D$ flag summands of (8), sending
other flags to zero; the evaluation is equivariant for the
whole $D$-stabilizer preimage. A single adapted pair of bases
of the last mark, with its dimensions, describes the
entire flag, at most $l$ new columns in total. A label
containing the flag fixes it, so its term has the stated
small lift. Use the simultaneous avoidance and pure-degree
bound (B5), then the pure horizontal theorem appropriate to
this source. No lift of the whole cocycle through the
denominator is required.
By the weight argument the
stop is used at most $2(l-|D_0|)+1$ times, through positive
horizontal degree $j+l-|D_0|$. All these horizontal degrees are positive.

\subsection{Applying the comparison to the ordinary frames}
\label{short:broad}
At an entering rank $R$ take $G_U$ to be the sum of all
images of (7) from frames of rank $\le R$ whose ordinary
source frame relative to the anchor is $U$; unused labels
are zero. Whole type $(r_1,1)$ and each label's degree
$d_1$ under its whole supported stabilizer preimage were proved
above. Before the sweep put
\[
              F_{\rm ord}=G\cap\bigcap_{|D|=r_1+1}G_{\neg D}.
\]
It equals $G$ above the true (B1) threshold
$b_0+(Cq)^{C(r_1+1)}(2+2R)$. Shift the input cycle there
by the actual carrier and take $F=F_{\rm ord}$; for all
ranks its last-label projection is zero at size
$\ge r_1+1$, as it avoids each size-$(r_1+1)$ submark.
Apply the broad stop of the preceding sweep with $l=r_1$.
For each defect generated through its current rank $R'$,
(B5) supplies degree and threshold at most
\[
                  b_0+(Cq)^{C(r_1+1)}(1+R'+d_1).
\tag{9}
\]
Here $r\le2r_1$ suffices for its full transported flag
module. Each broad coefficient is a lift in that module
before quotienting; the other hypotheses are the preserved
actual placements from (7) and the genuine $q$-scalar.
Both array tests are the one-sign case, with raw
prime-additive/twisted degree, not raw $q$-polynomial degree.

Now make one decorated pure transfer (proved below), completing $D$
and carrying coefficients into its relative source. Its
terminal condition holds: $A_y$ fixes the active coefficients of (7)
and every ordinary flag inside $Y$ pointwise, hence their relevant
subquotients. We have not inferred it from small degree. At an overall
requested degree $j$ use $L=2+j+m+r_1$ as a bound on horizontal orders.
Write $J_{\rm inc}$ for the separately bounded retained incidence and
homological orders in one transfer (the register $J$ of the measured
rate ledger), or zero when they are included in $L$. This is not the
number of inherited ancestors, copied tests, or entries of an older
marker $F$; their genuine incidence and room keep their separate bounds.
The pure rank and reserve are linear in $R'$ and the right side of
(9) with an $O(L+1)$ multiplier. Recentring at an ordinary completion,
first-germ anchoring, large-label threshold, and the constant number
of dying-system shifts are covered by fixed powers of this multiplier.
At the inner ordinary sweep there are at most $2r_1+1$ such transfers.
At the outer germ sweep there are at most $2m+1$ applications of the
inner bound. With $P_0=2+J_{\rm inc}+L+b_0+d_1+a+D_0$ the complete updated radius and
reserve are bounded by
\[
  \left[C(2+J_{\rm inc}+L)(Cq)^{C(r_1+1)}\right]^{C(m+1)(r_1+1)}
       (R+P_0).
\tag{10}\label{eq:s10}
\]
Every step here gives a maximum over its simultaneous pieces.
At sufficient ambient rank the $j=1$ conclusion supplies the
actual $F$-cycle input of Section~\ref{short:obstruction}, in the same
order of induction. Below that ambient threshold only the locality
implication is needed, and Section~\ref{short:full-ambient-locality}
takes its full inherited star. In that case no $F$-cycle vanishing
or fresh termwise generation claim is used.

\subsection{Transferring the degree bound on a fixed interval}
\label{short:pure}
In the genuine headed source $\mathcal Y(\mathcal H,B_0)$ let
$\Gamma_y=\mathcal H\cap N(A_y)$ be the whole normalizer.
From rank $b_0$ onward require the pure-degree bound $d$ on simple
factors for the full preimage in $\Gamma_y$ of the supported scalar
on the head-relative frame $Y$. Require also trivial action of each
actual terminal on its coefficient at that vertex and the real
supported normalizer joins of Section~\ref{short:q-normalizers}.
The result is zero positive homology transitions
through degree $j$ by rank
\[
                    \max(b,b_0)+C(j+1)(1+d+j)
\tag{11}
\]
with the corresponding ambient spare and fixed scalar floor.
Here $b$ is the entering rank. We give the
interval proof to specify where the pure comparison and the
kernel, rather than a scalar approximation to that kernel, are used.

Choose one anchor rank
$B=\max(b,b_0,T_0+2)+C_1(1+d)$ for a sufficient absolute margin
$C_1$.
Generate above the entry from the finitely many coefficient orbits
in the input cycle through rank $b$. At any fixed vertex these
transported generators have finite
orbits: for a coefficient at $z$, all placements at a fixed upper
rank are one orbit of the upper stabilizer after correcting by
$A_z$, which fixes the coefficient; continuity gives finite
coefficient orbits. Section~\ref{short:q-anchor} expresses each generator at a rank-$B$
anchor to a sum stable at genuine lower supports of rank
$s_0=O(1+d)$. The anchor has room for the same compression of genuine
relations on a frame of rank $T_0+2$, where $T_0=O(1+d)$ is the ordinary
first-relation threshold below.

For a stable coefficient at a rank-$B$ anchor $x$ with lower vertex
$z$, an actual placement at $y$ is a coset $gA_z$ with $gz\le y$.
Choose a representative taking $x$ below $y$: the actual upper
vertices of one rank above $z$ form one $A_z$-orbit, and intermediate
vertices exist. For independence, suppose two such representatives
differ by $a\in A_{gz}$ on their two transported anchors. Realize its
ordinary anchor motion by an element of $A_{gz}\cap N(A_y)$:
extend the supported scalar in $Y$ fixing the lower frame (determinant
correct off it) and use the normalizer lift. Correct the anchor
decoration in the kernel of the lower host at the new anchor frame,
then correct the resulting upper decoration in the kernel of the
new anchor at $Y$. Both corrections are the genuine single-orbit
comparisons. The resulting element is in $A_{gz}\cap N(A_y)$ and
has the same anchor image as $a$. Their discrepancy stabilizes the
first anchor. Stability at the anchor and at $y$ proves independence.
The evaluations therefore commute with incidences and transports.
A sum of letters whose lower vertices all lie below $w$ is stable
at $w$ on every common anchor: its relevant normalizer inside $A_w$
fixes every placed coset.

Fix a final working interval $[B,a_0]$ and a finite upper test range
$[a_0+M,a_0+M+c]$, with $M=O(1+d)$ the proper-locus spare and
$c=O(j+1)$ the shift gap of Section~\ref{short:interval-shift}. The choices of $B,a_0,M,c$ are made
once. At the greatest nonzero rank $r$ of the test range choose one
simple quotient under the entire normalizer at one rank-$r$ vertex;
transport it at that rank. It is elementary, kills the normal
scalar kernel and is semisimple of the specified degree on the
normal supported scalar (the span of translates of one simple
submodule). Testing at any upper rank-$r$ vertex gives the same
kernel at a given lower vertex: its terminal fixes its coefficients
and acts transitively on these upper choices. The test-image diagrams
have injective transitions.

A tested letter depends only on its ordinary paired endpoint lists.
For equal endpoints, right-adjust one placement inside $A_z$ to
match the scalar matrices. Their left ratio is in the scalar kernel
and sends the first placed lower vertex to the second. Restore the
upper decoration by the scalar kernel of this second lower host;
this correction fixes the second coset. The resulting ratio in the
upper normalizer's kernel is invisible to the simple test. Every
ordinary endpoint embedding in a given frame has an actual lift by
intermediate-vertex retention, conjugating within the kernel
at its endpoint frame if necessary. For a common ordinary frame
$X$ of rank at most $a_0$, even below $B$, the relations among those
ordinary letters are independent of the containing test vertex:
ordinary transports fixing $X$ and the kernel compare the upper
choices. At an actual $q$-star these are paired $Q$-endpoint lists and
the moment degree is \emph{prime-additive}. In a twisted natural or
dual tensor every Frobenius embedding is $\mathbb F_p$-linear on its
own scalar field coordinates; use the separate paired mate coordinates
for duals. Count the resulting prime-linear slots, not the ordinary
$Q$-polynomial degrees of the powers. With this degree convention the
proper-locus and paired Gram argument of Section~\ref{short:q-gram} applies
to the single test with $D=2d+2$. The moment calculations in
Section~\ref{short:q-moment-conservation}
proofs then give all free-letter relations through $T_0=O(1+d)$.
This uses neither scalar extension of an older prime-only star nor
$Q$-linearity of its prime-primary coefficient groups. In particular, on
$[B,a_0]$ the test image is the pullback of $Q_0=L/\overline K$,
where $L$ is the ordinary moment system and $\overline K$ is generated
by those small ordinary test kernels. This assertion is restricted to
that working interval, not claimed at the enlarged testing rank.

The fixed-block proof gives actual augmented ordinary exactness,
uniformly in every ambient, for the moment system and the
ordinary system generated by the small true kernels. Their
quotient has it at the same cutoff $T=O((j+1)(1+d+j))$.
By Section~\ref{short:direct-test} its actual pullback has zero
positive homology on this same interval once
$a_0\ge \max(B,T)+O(j+1)$, with the stated exterior spare.
Only a pro-zero transition for constants would not suffice.

Regenerate the \emph{actual} test kernel at the same anchor rank $B$.
Express a kernel element by placed letters and split its scalar
relation using the just-proved ordinary first-relations. Lift the
small relations integrally; the remaining errors are $p$ multiples
and differences of actual letters with the same scalar endpoints,
also genuine relations. For a relation supported in one small ordinary
$W$, let the $i$th actual letter be $g_iA_{z_i}$, with $z_i$ over its
source frame $U_i$. At the current vertex $v$ extend its lower
vertex $g_i z_i$ to one over $W$ below $v$. Use
Section~\ref{short:paths} in the source over $W$ to join these
base vertices to a common one below $v$; successive rank-$W$
vertices have a common upper vertex below $v$ of rank at most
$\operatorname{rk}W+2$. For \emph{each} rank-$W$ vertex on the
$i$th path, choose a lower terminal at the exact old endpoint frame
$g_i U_i$ beneath that vertex, by reverse retention from the upper
vertex to the smaller frame. Use the original lower vertex at the
initial step. The permitted scalar kernel at $g_i U_i$ is transitive
on its allowed terminals. Transport the original coset by an element
of this kernel taking $g_i z_i$ to the chosen lower vertex. Thus each
new letter is an actual coset and has the same two \emph{ordered}
endpoint lists as $g_iA_{z_i}$, not just the same spanned frame.
At the first vertex take the original coset itself. A path vertex
is not a placement: the path only supplies a common upper vertex
for the lower terminals on each consecutive pair. Telescope these
differences with the original coefficients. Each difference has
zero \emph{test} by equality of endpoints, not by equality of its
placed values, and its lower vertices have a common decorated upper
of rank at most $T_0+2$. The remaining sum has the same property
under the chosen common base vertex. Evaluate each such sum at an
intermediate rank-$B$ anchor below $v$.
It belongs to the kernel there by injective test incidence,
and is stable at the relevant common lower vertex. Apply
Section~\ref{short:q-anchor} at the same anchor to regain supports
of rank $s_0$. Thus kernel
elements and only such elements are generated on $[B,a_0]$.
Actual placements retain their tags throughout; equality of ordinary
endpoints is used only after the simple test or to form a kernel
difference, not as equality of placed coefficients.
The one extra axis compared with a rank-$T_0+1$ path is included
once in $B$. It changes neither the compressed support bound $s_0$
nor the proper-locus and exterior spares; no allowance depends on
the length of these paths or the number of letters.

Replace the current system by the one generated by these recompressed
kernel anchors throughout the fixed range. It is a subsystem, equal
to the kernel on $[B,a_0]$, and strictly smaller at the selected
rank-$r$ vertex. At fixed rank the host is transitive on vertices,
so the sum of the group sizes of one vertex per test rank is a finite
strictly descending measure. A cycle in the working interval can be
moved into the new system there: fill its image in $Q_0$, lift the
filling and subtract its boundary. These steps never enlarge the
interval. When the test range vanishes, the shift of Section~\ref{short:interval-shift} to that range
kills the residual cycle. The initial shift of the input into
$[B,a_0]$, and the final shift, have gap $O(j+1)$. This proves (11),
without multiplying rank by the number of simple layers. For a
partial base complete it once and shift by the linear partial-mark
carrier above each actual incident vertex; the extra reserve is
$O(1+j+|D|)$ for base mark $D$. The working group is its true perfect
restriction and the terminal hypothesis is retained.

\subsection{The rank cost of one comparison}
\label{short:return}
The exact source/displacement equality and the two physical producing
calls are proved in Section~\ref{short:physical-q-heredity}. The
comparison above changes neither the retained operands nor any
original-vertex lifts.

At one actual update put $z=\log_2(2q)$. Formula \eqref{eq:s10} has logarithmic
coefficient
\[
 C(m+1)(r_1+1)\big((r_1+1)z+\log_2(2+J_{\rm inc}+L)\big)+C.
\tag{12}\label{eq:s12}
\]
The stationary floor and entering radius remain additive before
applying this coefficient. At the measured entrance $m,r_1=O(K_q)$,
$K_q=O(x/\sqrt z)$, $J_{\rm inc},L=x^{O(1)}$, $z=O(x)$, so \eqref{eq:s12} is
$O(x^3/\sqrt z)$. At most $O_A(x^3/\sqrt z)$ successive
updates are required over all the grades on this field.
A full calculation consequently contributes $O_A(x^6/z)$
in the logarithm. Appendix~\ref{app:X} bounds the number of
updates through which the rank of an earlier completed
comparison enters. The resulting bound on the
logarithm of the common rank allowance is $O_A(x^6)$,
as proved in Section~\ref{sec:cost-earlier}.

\section{Flag complexes and the choice of initial lifts}
\label{app:T}\label{short:interval}

The filling argument of Appendix~\ref{app:S} needs control of
the ranks at which chains can be filled. A cycle that bounds after
we enlarge the interval need not bound in the interval where its
coefficients are defined. We therefore prove exactness on the
specified interval itself.

Two issues arise. First, a prescribed list of vectors and covectors
may fail to form a nondegenerate pair. We compare the flags of
its possible completions, using the sphericity of the split
building in Lemma~\ref{short:split-rank-interval}. Second, a
completed frame may admit several lifts. Section~\ref{short:q-polycells}
constructs the compatible choices and the integral contractions
for them, including the choices below a prescribed upper terminal.
All ranks are relative to the original fixed frame and are
measured over the scalar field of the comparison.

\subsection{A flag comparison with two augmentations}
\label{short:bi}
For an ordered set $P$ and a covariant abelian coefficient system $N$,
take normalized chains on strict flags with coefficients at the first
vertex. The first face uses incidence, all other faces keep the
coefficient. When there is a specified augmentation, exactness through
degree $j$ includes degree $-1$.

We use the following elementary rule. A nonnegative double complex
$D_{h,k}$ can be augmented along its $h$-rows to a chain complex $U_k$.
If each augmented row is exact in the range $-1\le h\le j-k$,
then $\operatorname{Tot}(D)\to U$ is an isomorphism on homology
through degree $j$. Indeed put $U_k$ in bidegree $(-1,k)$;
the resulting total complex is the shifted cone of the augmentation.
For a cycle of total degree $n\le j$ cancel its component of greatest
$k$ by a boundary in that augmented row. The remaining new terms
have smaller $k$. This fills the cone through degree $j$ in its
shifted numbering, which is the assertion. The same rule holds
after interchanging $h,k$. It only uses finite chains. If two
augmentations to ordinary complexes both have a further common
augmentation, their induced isomorphisms also compare the augmented
homology (including surjectivity in degree $-1$).

Here is the mixed flag instance. An ordinary coefficient system $Q$
is defined on all full subframes of an ambient $V$. Let $\mathcal O$
be a chosen ordinary rank range and $\mathcal D$ a set of allowed
decorated vertices. Take a flag $W_0<\cdots<W_h$ in $\mathcal O$
and a flag $x_0<\cdots<x_k$ in $\mathcal D$ satisfying
$W_h\le X_{x_0}$, where $X_x$ is the frame of $x$. Use coefficient
$Q(W_0)$. Ordinary first faces use $Q$-incidence, decorated faces
use identity on this coefficient. Both face operations preserve the
condition and commute. One augmentation is the $Q$-incidence
to $Q(X_{x_0})$, with resulting decorated chain complex the pullback
of $Q$; the other forgets the single flagged decorated vertex in
decorated degree zero and gives the ordinary chain complex on
$\mathcal O$ with $Q$. The maps have common augmentation to $Q(V)$.
To check the first map, fix a decorated flag: its ordinary row is
the chosen ordinary rank range inside $X_{x_0}$, augmented to
$Q(X_{x_0})$. To check the other, fix one ordinary flag: its vertical
row is the decorated set above $W_h$, with \emph{constant}
coefficient $Q(W_0)$. In particular the ordinary and decorated
complexes have the same homology through $j$ if these two families
of augmented rows are exact through $j$.

\begin{lemma}[Intervals in the poset of complementary subspaces]\label{short:split-rank-interval}
Let \(V\) be a finite-dimensional vector space over the
scalar field \(E\) (including \(E=\mathbb F_2\)). The order complex
of its proper full paired frames, restricted to any \(s\) nonempty
proper ranks, is integrally acyclic through degree \(s-2\).
The same holds in each full relative interval, with its own
ambient dimension and the ranks measured relative to its lower
frame. If an indicated interval contains the zero or ambient
full frame, the corresponding initial or terminal vertex
instead gives a cone.
\end{lemma}
\begin{proof}
A full paired frame is a pair \((U,L)\) with \(U\le V\) and
\(L\le V^*\), of equal dimension and with perfect evaluation
between them. The map
\[
                  (U,L)\longmapsto (U,\operatorname{ann}_V L)
\]
is an isomorphism onto the splitting poset. Indeed nondegeneracy
is equivalent to \(V=U\oplus\operatorname{ann}_V L\), and the
annihilator reverses the second inclusion. The inverse sends a
splitting \((U,K)\) to \((U,\operatorname{ann}_{V^*}K)\).
Charney's split-building theorem \cite[Theorem 1.1]{short:Charney}
says the proper splitting complex of an \(n\)-dimensional space
is a wedge of \((n-2)\)-spheres. This is applied to the field itself,
not to a decorated complex, a lift, or a set of representatives
of a projected quotient.

For a flag of splittings \((U_i,K_i)\) with \(U_i\) increasing and
\(K_i\) decreasing, the vectors in each gap form the actual summand
\(U_{i+1}\cap K_i\); at the ends use \(U_1\) and \(K_{\rm last}\).
An additional compatible splitting in that interval is uniquely
a splitting of the gap summand, extended by the forced parts.
Thus the simplex link is the join of the proper splitting
complexes of these gaps. Gaps of dimension one contribute
the empty link, of dimension \(-1\). The integral join formula
and the preceding theorem give the requisite lower-degree
vanishing of every link, including the empty flag. Refining
a splitting by a basis of each gap proves purity.

For completeness, deletion of a rank preserves that lower link
vanishing with the dimension reduced by one. The removed vertices
are incomparable. If the original complex has dimension \(d\),
the relative chains for adding them back are the direct sum of
their augmented link chains shifted up by one: a simplex removed
contains exactly one removed vertex. They have no relative
homology in degrees \(<d\), since each link has dimension \(d-1\)
and is acyclic below it. The long exact sequence of the pair
then gives vanishing below \(d-1\) for the complex after deletion.
Apply the same argument in the original link of any retained
simplex. Every retained simplex extends to all retained ranks
by paired flag extension, so the dimension after deleting a
rank really drops by one and the link argument iterates.
Keeping \(s\) proper ranks gives dimension \(s-1\), hence the
claimed degree \(s-2\). The relative and endpoint versions
follow by the actual gap isomorphism and the initial/terminal
vertex observations.
\end{proof}

\subsection{Exactness on the prescribed interval of ranks}
\label{short:actual-interval}
First prove simultaneously the cap and strict-link assertion:
the source through rank $w$, or the strict lower link of
one allowed upper vertex of rank $w$, is integrally acyclic through
$j$ for $w\ge c_j$, with $c_j=2(j+2)+C_0$ sufficient and the
ordinary exterior spare. The degree-$-1$ assertion is terminal
retention (in the strict case retain a lower start when rank is
positive). For the induction, use the following partial-mark fact
in the degrees already known.

Suppose unmarked relative caps and strict links are acyclic through
each $i\le t$ at relative rank $c_i$, with
$c_t\ge h+c_{t-h}$ for $1\le h\le t+1$ and $c_{-1}\ge1$.
In a cap or strict link require a partial signed mark $D$. One can
also impose an extra source condition, provided that over \emph{each}
full completion $F$ of $D$ the surviving poset over $F$ is exactly an
unmarked genuine relative cap or strict link there. Then the marked
poset is acyclic through $t$ when
\[
           w\ge \dim D^++\dim D^- -
                   \operatorname{rk}(\langle\ ,\ \rangle|_{D^+\times D^-})
                   +c_t .
\]
The first three terms count the rank needed to complete
the two prescribed subspaces to a nondegenerate pair. Each
independent pairing already present saves one axis. The
last term is the rank left for the unmarked relative problem.
For degree $-1$ choose a full completion and use relative nonemptiness.
Peel off a nondegenerate subpair of rank equal to the cross rank
$\rho$ and work in its paired complement. It costs $\rho$ and removes
$\rho$ dimensions from each list, giving exactly the signed-size
allowance in the display. The two remaining lists $U,L$ annihilate
each other.

When the mark is pure and there is no extra condition, use the
product of full simplices on the sets of dual mates of each basis
vector of $U$ (or primal mates for the other sign). A mate for one
vector is required to give its corresponding coordinate functional
on the whole basis. Use the cell-by-flag complex of this product:
over each flag the allowed choices are those inside its first full
frame, a nonempty product of full simplices by the perfect pairing.
In an $h$-cell choose one reference mate per basis vector.
They give a full base of rank $\dim U$. The $h$ remaining choices
differ from their references by covectors annihilating $U$.
Consequently the vertical fiber is exactly the relative source
over that full base with an opposite pure mark of dimension at
most $h$. For the zero-cell use the unmarked degree $t$ assertion;
for $h>0$ use the pure assertion recursively in degree $t-h$.
The inequality $c_t\ge h+c_{t-h}$ pays for the residual mark.
Thus the augmented rows are exact, and the augmented columns
are exact through $t-h$ at horizontal degree $h$. Section~\ref{short:bi}'s
two augmentations, the latter to the global product of simplices,
prove the pure assertion in both signs.

For the general partial mark use two such products. First take the
dual mates of $U$, leaving in the complement the pure negative
list $L$ together with the $h_1$ extra covector differences.
For a fixed $h_1$-cell take primal mates of a basis of this whole
negative list. In a cell of degree $h_2$ of the latter product the
reference mates now give a full completion of the original
mark. Thus the extra source condition disappears by hypothesis,
and only the pure extra mark of dimension at most $h_2$ remains.
The previous pure case applies through $t-h_1-h_2$: the two full
bases cost at most $\dim U+\dim L+h_1$ in the peeled complement,
and $c_t\ge h_1+h_2+c_{t-h_1-h_2}$. This includes nonemptiness at
$h_1+h_2=t+1$. If $t-h_1=-1$, take just a full completion in that
fiber. Apply the same two augmentations at each product. In the
strict case all ordinary choices are inside the prescribed upper
frame; the positive relative slack ensures that no required
completion exhausts it. This proves the partial-mark fact
without adding the sizes of different full completions.

Now take the cell-by-flag complex on the polycells of genuine base
starts and the decorated flags. In the strict case use only
the base starts fixed by that upper terminal; the integral
contraction in Section~\ref{short:q-polycells} uses exactly these starts.
For a fixed decorated flag the compatible cell complex consists of
the starts fixed by its first terminal. The same contraction proves
exactness of the augmentation.
The global polycell complex is also contractible in the required
degrees. A zero-cell fiber has its base-terminal cone. A positive
$h$-cell fiber is the common upper intersection of the
supporting starts, with joint stabilizer $J$ and least partial witness
mark $D$ of signed dimensions at most $h$ each. In the strict
case $D$ lies in the prescribed upper frame because its terminal
is in $J$. At each full completion $F$ of $D$ retain a minimal
subgroup of the joint stabilizer over the \emph{full} $F$-complementary
scalar to obtain an allowed base terminal in $J[F]$.
Above $F$ the fiber is exactly this relative source by
perfection. In the strict case the prescribed upper terminal
belongs to $J[F]$, so the fiber there is its actual strict link.
Apply the partial-mark fact in degree $j-h$, already proved by
induction on $j$, to this fiber. The rank condition
$c_j\ge 2h+c_{j-h}$ holds for the displayed constants. The two
augmentations prove the cap and strict-link assertion. All cells
of degree at most $j+1$ have witness width at most $j+1$ in each
sign, so the original scalar spare plus $O(j+1)$ suffices.
Rebasing subtracts the same full-frame rank from cap and ambient.

Finally take an interval $[B,a]$, with $a\ge B+j+1+c_j$.
For the mixed flag comparison in Section~\ref{short:bi} take
constant coefficients and auxiliary ordinary ranks $[B,B+j+1]$.
That ordinary interval is acyclic through \(j\) by
Lemma~\ref{short:split-rank-interval}: it has \(j+2\) consecutive
proper ranks, or a zero or full-frame endpoint giving a cone.
In a first decorated frame $X_{x_0}$ the ordinary row is the
indicated interval inside $X_{x_0}$, clipped at
$\min(B+j+1,\operatorname{rk}X_{x_0})$. If it reaches the full
$X_{x_0}$ use its terminal cone, and if $B=0$ the zero-frame
cone also applies.
For a fixed ordinary flag the decorated upper set is the
relative cap over its last frame: that frame has rank at least
$B$ and at most $B+j+1$, so the cap has relative rank at least
$c_j$. The mixed flag comparison proves the exact interval
assertion with gap $O(j+1)$, at the stated ambient spare.
The integral calculation gives the same vanishing with arbitrary
constant abelian coefficients by the universal coefficient theorem.

\subsection{Shifting chains to higher ranks}
\label{short:interval-shift}
For shifts with arbitrary covariant coefficients, use upper carriers
above the first vertex of each incoming flag in the desired
interval, now relative to the first terminal. From ranks
through $b$ to an interval starting at $B$, a top rank
$\max(B,b)+O(j+1)$ suffices through degree $j$ (take the interval
gap for degree $j+1$). The preceding gap bound fills their integral
chain boundaries successively;
the face omitting the first vertex has a smaller upper carrier.
Transport coefficients by their given incidence to the first
vertex of each output flag. The comparison to inclusion is by
coning the homotopy in the unrestricted upper carrier at the old
first vertex. If the input is already above the lower bound,
the homotopy stays there. For a shift to a prescribed partial mark
or to a particular full completion impose its two projected lists
in each such upper carrier. The partial-mark fact for these caps
costs at most the sum of the added list dimensions and $O(j+1)$.
This also supplies the nested upper carriers used for fixed-germ
anchoring; none forgets a genuine lower terminal.

\subsection{Application to the ordinary test}
\label{short:direct-test}
In one simple test let $Q_0=L/\overline K$ be the
auxiliary ordinary moment system. It agrees with the actual
test-image diagram on the single working interval $[B,a]$ by
the placement and first-relation proofs. This equality need not
hold below $B$ or at the larger testing rank. Lemma~\ref{short:fixed-block-exact-cutoff} turns the fixed-block
transfer into \emph{actual augmented exactness} at cutoff $T$
in each full ambient $X$, simultaneously for $L$ and $\overline K$,
at $T=O((j+1)(1+d+j))$. The latter system is the one generated
from the small true kernels, not the large-rank test kernel.
The global ordinary ambient in this auxiliary calculation need
not lie in the fixed upper test \(Y\): only the small
true kernels and their permitted local paired transports are
used there and no actual test is evaluated there.
Short exactness of the ordinary chain groups and augmentations
gives the same exactness for $Q_0$. If $\operatorname{rk}X<T$,
there is the terminal cone at $X$.

Use Section~\ref{short:bi} with ordinary ranks $[0,T]$, coefficient
$Q_0$, and the decorated interval $[B,a]$. Its ordinary
row at $x_0$ is exactly the just-proved augmented complex in
$X_{x_0}$. Its decorated row at $W_h$ is the relative interval
over $W_h$, with relative bounds
$[\max(0,B-\operatorname{rk}W_h),a-\operatorname{rk}W_h]$ and
with constant coefficient $Q_0(W_0)$. It is actually exact, not
just pro-zero, when $a\ge\max(B,T)+O(j+1)$ by the interval
theorem above, with the same exterior spare. The global ordinary
augmented complex is exact in the original ambient as well.
Consequently positive homology of the test image is zero
\emph{on that same working interval}. The augmentation to the
auxiliary $Q_0(V)$ serves only to prove the positive-degree
assertion of Section~\ref{short:pure}. The same cutoffs work for
every simple layer.

\subsection{Field coordinates and initial lifts}
\label{short:q-starts}
Use \(E=\mathbb F_q\), \(k=\mathbb F_p\), \(S=\operatorname{SL}(V,E)\),
and the two simple \(k[S]\)-modules \(V^\pm\), the natural
module and its dual with scalars restricted to \(k\).
All ordinary marks are over \(E\); all kernels, scalar
cohomology coefficients and literal readouts retain their
original characteristic. We use the stable \(H^1,H^2\),
thin splitting, scalar joining and equal-mark Frattini
results already proved in Sections~\ref{short:cone-cohomology}
and~\ref{short:cone-common-chart}.

\paragraph{Finite comparisons in the host.}
The optional common profinite host is obtained by taking a
free profinite cover of the given finite group and replacing
its kernel over \(S\) by its maximal pro-\(p\) quotient. This
retains the finite group. To lift any finite \(p\)-kernel
extension problem, first include the projection to \(S\)
in its target and lift the original free generators. The
image of their kernel over \(S\) is a \(p\)-group, hence
the lift factors through the new host. This proves
\(p\)-cohomological dimension at most one by the extension
criterion for \(H^2\) and dimension shifting; closed
subgroups inherit it. For a profinite group, the stable term of the derived series means
the inverse limit of the stable terms in finite quotients retaining
the indicated perfect scalar. These terminals project onto
one another and commute with surjections, by the finite
statement and compactness. All orbit/coset observations
are continuous with finite precision.

For a finite chain of cuts choose an open normal observation
kernel \(Z\) killing its crossings on the respective groups.
Every cut terminal \(J\) is \((ZJ)^\infty\): induct down the
cuts, since a perfect subgroup of \(ZJ\) lies in the preceding
terminal and the next crossing is zero there on
\((Z\cap\text{preceding terminal})J\).
A perfect overgroup over the same scalar is generated by its
conjugates of \(J\) (the other quotient would be perfect
pro-\(p\)). Thus \(Z\) normalizes it, and the whole interval
is represented in this finite observation. A simultaneous
list may be infinite: the joint translation image in its
product of moving copies is onto by its finite independent
projections. In any finite observation, quotient that image
by the image of the observation kernel; the residual moving
quotient is finite and elementary. The image of the
simultaneous zero group is precisely the zero group in
this quotient (adjust a representative by the observation
kernel), and terminal images commute. Equivalently use the
eventually stable images of finite sublist terminals.
To extend a continuous cocycle on the intersection, choose
a finite quotient through which both the cocycle and the action
on its finite target factor there. In this quotient the images
of the subgroups for finite sublists form a decreasing directed
family. Their intersection is the image of the intersection,
by compactness of each fiber. A finite sublist therefore
already gives this image. Pull back the cocycle along the
projection of that subgroup. Finitely many crossings, equalities
and ordinary restrictions use one refinement. These
conventions justify all finite square calculations below
also in actual simultaneous towers.

\subsection{Restriction maps in a common coordinate system}
\label{short:q-name-squares}

For a perfect cover \(D\) with kernel \(P_D\), a name of sign
\(\epsilon\) is a class in \(H^1(D,V^\epsilon)\). Inflation
and restriction identify this space with
\(\operatorname{Hom}_{S}(P_D/\Phi(P_D),V^\epsilon)\):
both outer terms \(H^1,H^2\) for the scalar vanish.
Here the term \emph{name} always refers to the cohomology class.
Different cocycles for one class can induce different affine
maps because they use different origins. Scalar multiplication
on the target makes the space linear over \(E\). Independent
lists of classes in each sign realize their joint affine
quotient \(X\rtimes S\). Indeed a proper translation image
in a sum of moving simples would be killed by one nonzero
combination of the indicated names over their endomorphism
field. A cut fixes the chosen origin and takes the
terminal. The origin fixed by any compatible full-scalar
pointing is unique in each moving constituent.

An occurrence over a full frame first restricts perfectly to
the supported scalar and then takes finitely many cuts.
Each cut consumes exactly one moving factor in the
relative elementary series: in the affine quotient the
kernel displacement is one simple, and passage from its
zero preimage to the terminal adds only static layers.
Conversely if \(D<F\) over the same scalar has relative thin
grades, \(P_F/(P_D\Phi(P_F))\ne0\) by the Frattini criterion.
In the split affine image perfection excludes a trivial
quotient, so one moving constituent gives a cut still retaining \(D\).
Iteration terminates by the strict rank criterion from the
common chart. Supported ordinary restriction retains one
moving factor per copy, adding only static grades. Thus this
is the true interval of cuts, rather than an arbitrary
family of \(p\)-subgroups.

\paragraph{Affine square, without a separate bracket lemma.}
Take a joint quotient \(F\to X\rtimes S\), its zero terminal
\(H\), and for \(Y\le X\) a scalar submodule let \(F_Y\)
be the full preimage's terminal over \(Y\rtimes S\).
The kernel \(R\) on \(X\) normalizes all these terminals;
\(R/P_H\) is static under \(H\). Each \(F_Y\) is generated
by \(H\) and the immediate atoms from a basis of moving
lines of \(Y\): the joint image generates, and the part
of \(R\) in \(F_Y\) normalizes them, leaving only a
perfect \(p\)-quotient. The kernel of name restriction
from \(F_Y\) to \(H\) is exactly
\(\operatorname{Hom}_S(Y,V^\epsilon)\), since a name
zero on \(P_H\) kills the static residual kernel.

Suppose a nonzero name on \(H\) extends separately to
\(F_{Y_1}\) and \(F_{Y_2}\); restrict to \(Y_1+Y_2\)
if necessary. Choose the actual origin of its cut \(H_0\).
For each basis atom \(U\) over \(H\) in either list, restrict
the corresponding extension to \(U\) and cut with that
same origin on \(H\). The resulting \(U_0\) is an
immediate atom over \(H_0\): \(H_0\) to \(H\) loses
one moving constituent and \(U_0\) to \(U\) loses the same single
rank. These are the relative ranks in the \emph{same}
genuine equal-scalar interval: the inclusion
\(H_0\le U_0\le U\) follows from the common zero origin,
and additivity along the two paths gives one moving constituent
from \(H_0\) to \(U_0\). The prescribed name on \(H\)
is nonzero, so \(H\not\le U_0\). Hence \(H\vee U_0=U\)
by immediacy. Consequently \(F\) is generated by the
actual equal-scalar atoms \(H,U_0\) over \(H_0\).
The relative grades above \(H\) are the true moving
copies in \(X\) and the static remainder from \(R\)
(which normalizes \(H\), so the relative central
elementary grades in \(R/P_H\) are static). Below \(H\)
there is the one crossing over \(H_0\) and only a
static remainder. Refining these genuine layers gives
thinness above \(H_0\), without bounding the number of
copies. Apply only the equal-scalar Frattini proof of
Section~\ref{short:cone-equal}: its evaluations and
brackets use an absolute geometric spare, independently
of the number of lines, and use none of the mixed
or ordinary \(K\)-bounded pads. It gives \emph{one}
elementary quotient for this interval over \(H_0\);
\(H\) is one moving line in it. Extend the prescribed name from that
line by scalar-module projection. The resulting name on
\(F\) extends the given one on \(H\), without any choice
of commuting lifts of the different cuts. For a zero
name use zero instead.

The two remaining discrepancies are genuine scalar maps
on \(Y_1,Y_2\). They extend together exactly when they
agree on their intersection, and uniquely if their sum
is \(X\). For disjoint directions this gives the
independent-list pullback. For overlapping imposed lists,
their remaining directions sum to the annihilator of
the common imposed names; the preceding image
calculation gives that common sublist's image. Actual
representatives on a common subgroup are matched by the
same origin (the possible coboundary is zero there only
at its fixed origin). No constraint on the hidden
nonabelian kernel is replaced by a marginal test.

\paragraph{Ordinary square.}
Restricting a nonzero name to a smaller supported scalar
still has its whole moving translation image in the
complement: take the terminal of the preimage of that
scalar in its affine quotient. Thus ordinary restriction
is injective. For disjoint orthogonal frames \(B,C\),
put \(P=P_F\), \(P_B=P_{F[B]},P_C=P_{F[C]}\).
Their product is \(P\): the two terminals generate \(F\)
by the pointwise stabilizer identity and normality under \(P\).
Their commutators with \(P\) lie in their respective
kernels, so the quotient by the product would otherwise
give a nonzero perfect central \(p\)-cover, impossible.

If two names agree at \(B+C\), the homomorphism on
\(P_B\) is invariant under \(P_C\) by injectivity and
agreement, hence under \(P\). It kills the intersection
of the image of \(P_B\) with the Frattini subgroup of
\(P/[P,P_B]P_B^p\): \(P_B\) is central elementary there,
and \(F[B]\) changes all arguments of commutators and
powers only by such central elements. Hence that
intersection is fixed by the supported scalar. Extend
the map on \(P/\Phi(P)\) across its static quotient
uniquely by \(H^1=0\) and absence of fixed moving constituents.
The two extensions agree after the common coordinate
projection: over \(F[B+C]\) the terminal's normality
makes \(P/P_{B+C}\) static, so two equivariant maps
agreeing on \(P_{B+C}\) have zero difference. This does
not require equality of the intersection of the two
ordinary kernels with \(P_{B+C}\).

Agreement after any bounded common enlargement defines
an equivalence of such ordinary names by injectivity.
The common class is fixed by \(F[B]\) and \(F[C]\),
hence by \(F\). In the natural sign, evaluate any
covector using the extended map on \(P\) for a translate
of \(B\) annihilated by that covector. Compare two
choices with a fresh orthogonal frame also annihilated
by it; agreement of the projected extensions proves
independence. One frame works for two covectors and
their linear combination, so these values assemble
an actual additive equivariant map \(P\to V\).
The dual proof exchanges the two variances. This is
disjoint ordinary descent on the group.

For the mixed square it suffices to paste single cuts.
If \(L\) is obtained by one cut, the kernel on names
is its scalar line, also after ordinary restriction,
by the affine-kernel observation. Given compatible
names on \(F[B]\) and \(L\), translate \(B\) to a
disjoint orthogonal \(C\) by an element of \(L\).
Their two ordinary names differ over \(B+C\) by
the restriction of a global multiple of the cut name:
their images on \(L[B+C]\) agree. Subtract it, apply
disjoint descent and restore it. Equality on \(L\)
follows by ordinary injectivity. To match cocycle representatives exactly, adjust by the coboundary of
their difference of origins on \(L\). Its complementary
projection is the corresponding \(B\)-origin
discrepancy, since there are no fixed moving constituents on
\(L[B]\). Static coordinates vanish by perfection.
This proves the ordinary/occurrence pullback with the
actual origins,
and pastes along finite chains and simultaneous steps
by the finite-observation convention.

For germ comparison start at any common frame. Follow
the cuts of the required earlier occurrence. A
crossing which is zero on the later occurrence after
enlargement is a coboundary there by the ordinary
square; its stationary part is zero by perfection.
Adjoin the one defining vector or covector, then
restrict perfectly, at one paired axis per cut.
Conversely descend a predecessor by the mixed square
one cut at a time, each time with its representative
zero on the given later terminal; uniqueness of that
moving origin gives the exact descended crossing.
These two operations prove the inclusion and
predecessor rules used when a flag is put in one heading.

\begin{lemma}[Generating the pointwise stabilizer of an intersection]
\label{short:paired-support-intersection}
In the field chart \(V\) over \(E\), let
\(D_i=(U_i,L_i)\) be two signed partial marks, with
\(U_i\le V\), \(L_i\le V^*\). Write \(T_D\) for the pointwise
stabilizer of both lists in \(\operatorname{SL}(V)\). Suppose a common
full paired completion of the two marks leaves at least five axes
outside it. Then
\[
 \langle T_{D_1},T_{D_2}\rangle
   =T_{(U_1\cap U_2,L_1\cap L_2)}.
\]
The equality holds in the scalar image of any one joint
stabilizer containing both stabilizers. It makes no claim that separately
chosen preimages of correlated motions can be combined.
\end{lemma}

\begin{proof}
For one partial mark \((U,L)\), first split off the nondegenerate
part of its cross pairing. A pointwise stabilizer fixes this part and
acts on its paired complement. There the two remaining lists
annihilate each other. Write this complement as
\(U_0\oplus W\oplus Z\), with \(L_0\) dual to \(Z\) and
annihilating \(U_0\oplus W\). The matrices of the pointwise stabilizer
have identity blocks on \(U_0,Z\), a special linear block on \(W\),
and the three free rectangular upper shear blocks. Elementary
elimination in these blocks shows that the stabilizer is generated by
transvections \(1+e\phi\), with \(e\in L^\perp\),
\(\phi\in U^\perp\) and \(\phi(e)=0\). The transvections used by
this elimination need neither meet nor move the already split
nondegenerate part.

Now take such a transvection for the componentwise intersection.
Write \(e=e_1+e_2\) with \(e_i\in L_i^\perp\), and
\(\phi=\phi_1+\phi_2\) with \(\phi_i\in U_i^\perp\); these are
the two ordinary annihilator identities. In the paired complement
of a common full completion, take \(y\) annihilated by both
\(\phi_i\) and outside the span of the projections of the two
\(e_i\). The available complement has dimension at least five,
so the kernel of the two forms has dimension at least three
and is not contained in that at-most-two-dimensional span.
Take \(\mu\) on this complement with \(\mu(y)=1\) and
\(\mu(e_i)=0\), extended by zero on the full completion.
Thus each \(1+e_i\mu\) and \(1+y\phi_i\) is in \(T_{D_i}\).
Within each of these two lists the elementary additions multiply
by addition, giving \(1+e\mu\) and \(1+y\phi\). Their commutator
in this order is \(1+e\phi\): \(\mu(y)=1\), whereas
\(\phi(e)=\phi(y)=\mu(e)=0\). This also holds in characteristic
two. The converse containment holds because both stabilizers preserve
the two intersections pointwise.
\end{proof}

To use this inside the source, let \(J\) be the \emph{one}
joint stabilizer of the original lower tuple in its relative
host, and call a bounded mark qualifying if \(\pi(J)\) contains
\(T_D\). Intersect qualifying marks one at a time; the intermediate
mark is never larger, and two such small lists have a common paired
completion within the original exterior allowance. As the field and
rank are finite, if there is a qualifying mark this gives the least
one. If an actual upper terminal over \(Y\) belongs to \(J\), its
scalar is the full \(T_Y\). Compare the least small mark with
\(Y\) using the same lemma: complete the projections of that
small mark in the complement of \(Y\), adding at most the sum of
its two signed dimensions, and use the already allowed remaining
exterior spare. Then their intersection qualifies and cannot be
smaller than the least mark, so the latter lies in \(Y\). This case
does not require an extra complement of size \(\operatorname{rk}Y\).
In the interval proof a degree-\(h\) cell has at most \(h\) axes
in each sign. Two bounded marks need at most \(4h+5\) axes including
the fresh ones. For comparison against a full \(Y\) it
suffices to have \(2h+5\) axes outside \(Y\). Both counts are in
the scalar chart off the common original full base, and are covered
by its existing \(O(j+1)\) exterior allowance for \(h\le j+1\).
All lift and completion operations below are inside the
inverse image in \(J\) of the resulting stabilizer. The lemma is a
geometric existence proof; it does not enumerate the possible
marks or change the retained comparison.

\begin{lemma}[Fixed origins for the stabilizer of a pair of subspaces]
\label{short:partial-fixer-affine-origin}
Let \(D=(U,L)\) be a genuine signed partial mark in the same
field chart. Use the pointwise scalar stabilizer \(T_D\) of
Lemma~\ref{short:paired-support-intersection}. Assume its middle
complementary block is in the stable rank of the thin scalar
calculations. On the full additive modules \(V/U\) and \(V^*/L\)
one has zero fixed space and \(H^1(T_D,-)=0\). A minimal cover of
\(T_D\) in the joint stabilizer with one of the
affine name coordinates fixes a lift in that full coordinate.
One minimal cover works for all its genuine coordinates at once.
This is not a statement about a chosen invariant affine slice of
the quotient for the stabilizer of a partial mark.
\end{lemma}

\begin{proof}
Split the nondegenerate part of the cross pairing as in
Lemma~\ref{short:paired-support-intersection}. In its paired
complement, use \(U_0\oplus W\oplus Z\) with the remaining
fixed primal part \(U_0\) and dual part \(Z^*\). Thus
\(V/U=W\oplus Z\) after this splitting. With the Levi
\(S=\operatorname{SL}(W)\), the radical \(R\) has upper blocks
\(a:W\to U_0\), \(b:Z\to W\), and \(c:Z\to U_0\). The radical
acts trivially on \(W\) and by arbitrary shears \(b\) on the
quotient by the fixed primal list. The static quotient \(Z\) is
fixed by all of \(T_D\). To see that \(T_D\) is perfect, observe that the Levi
is perfect, its commutators with each of the two adjacent shear
groups generate that group, and the commutators of these shear
groups give the whole far block (products \(ab\) span it). Any
empty block is simply omitted. The only possible scalar-fixed
vector in \(W\oplus Z\) has zero \(W\) by the Levi and zero
\(Z\) by all the shears \(b\).

Let \(f:T_D\to V/U\) be a derivation. Its projection to \(Z\)
is an ordinary homomorphism from a perfect group, hence zero.
Subtract a coboundary with vector in \(W\) to make \(f\) zero
on \(S\), using the same-field stable \(H^1(S,W)=0\).
The restriction to \(R\) is now an additive \(S\)-equivariant
homomorphism to \(W\). It kills \([R,R]\), hence the far block.
The \(a\)-block is a sum of copies of the additive dual, so its
image is zero: an intertwiner from the dual to \(W\) kills a
nonzero covector since its stabilizer contains the complementary
Levi and shears with no common nonzero fixed vector in \(W\).
On the \(b\)-block the identity \(\operatorname{End}_{\mathbb F_p[S]}(W)=E\)
gives exactly
\(b\mapsto b(z_0)\) for a single \(z_0\in Z\), using a basis of
\(Z\). The endomorphism identity follows by subtracting identity
from every \(1+\lambda E_{ij}\) and multiplying the resulting
matrix units, so a commuting prime-linear endomorphism is a
single \(E\)-scalar. The displayed homomorphism is the coboundary
of \((0,z_0)\), which fixes the already zero restriction to the Levi. Thus the entire derivation is a coboundary. Transpose inverse exchanges the two signed
lists and gives the same proof on \(V^*/L\).

Take the one minimal actual subgroup above \(T_D\) in the
specified genuine joint stabilizer. It is perfect, since its
stable term of the derived series already covers the perfect scalar. Consider
one full affine coordinate, say the primal one. In
\(V/U\) the translation to \(Z\) is zero by perfection. Its
kernel over \(T_D\) has a translation image in the elementary
additive moving constituent \(W\), invariant under the Levi, so the image is
zero or all of \(W\). If it is all of \(W\), take the stabilizer
of any point of this full quotient coordinate. Each scalar lift
moves that point only by an element of \(W\), which a
kernel translation corrects. The point stabilizer then still
surjects but is strictly smaller, contradicting minimality.
Therefore the affine action on the quotient factors through
\(T_D\). The derivation is a coboundary by the preceding argument. Thus the affine action has a fixed point, which we take as origin.
On the fiber of this origin in \(V\), translations along \(U\)
are a homomorphism since \(T_D\) fixes \(U\) pointwise. They
vanish by perfection, so every lift of this origin in the full
coordinate is fixed. The dual argument uses the same minimal
subgroup; no intersection of newly chosen scalar lifts is used.
If the next coordinate is defined only after its earlier
prefix, the same subgroup already fixes that prefix and hence
acts on the next coordinate. This is induction through the
activation order, not a simultaneous affine chart on the entire
unrestricted group.

For an actual \emph{relative} start at a full frame, use its
full-base host before forgetting tags. Its terminal covers the
whole base scalar, so the host is the product of its scalar
kernel with that terminal. Each actual prefix stabilizer \(B\) in the chosen relative
orbit contains the transported tagged terminal \(E_b\), fixing a
reference lift \(b\) over its prefix and covering the full base
Levi. Hence \(B=(B\cap\ker\pi)E_b\). Its fiber orbit is precisely
\(b\) plus the closed translation image of \(B\cap\ker\pi\), not
an arbitrary invariant affine slice. Its genuine moving directions
are invariant under that whole Levi, with fixed residual coordinates.
Choose the complement using
that full-base action, then restrict the affine projection to
the indicated smaller action. For closed product multiplicities,
dualize a closed inclusion to a surjection of discrete
\(E\)-spaces, split it, and dualize back to get the continuous
complement on multiplicities. After centering at one
point of that fiber, an equivariant projection along a scalar
invariant complement of that submodule is affine equivariant:
the translation of the chosen origin lies in the submodule.
Thus an already established fixed lift in the full coordinate
projects into the relative fiber. This is the full-frame
fiber argument in Section~\ref{short:q-polycells}; it does not
assert a semisimple complement for the partial parabolic radical.
\end{proof}

\subsection{Simultaneous retention and the complex of initial lifts}
\label{short:q-polycells}

A universal step fixes origins for a basis of all names
of one sign and takes the stable term of the derived series. Alternate
the two signs for the stated number of rounds. All
choices in each step are conjugate by the
kernel by the joint affine image; after matching one
step use the next matched kernel, not independent
choices for all rounds. Before forgetting stationary
tags this is one kernel-transitive orbit. An incidence
means reverse terminal inclusion over increasing full
frames. Retaining a minimal covering subgroup in one
upper complementary scalar fixes the chosen projected
origin at each old activation: on the moving quotient
it is unique, and on fixed coordinates the displacement
vanishes by perfection. This proves simultaneous
retention of a whole finite list and uniqueness of a
terminal of the given height at one frame containing
that subgroup. A stationary step is fixed by a perfect
subgroup of its preceding stabilizer.

The same argument for a relative host \(J\) containing
an allowed base terminal works before forgetting tags.
At one frame, a start of \(J\) retaining a minimal
subgroup of an allowed terminal is contained in that
terminal (use the restricted old lists in its universal
steps). Conjugate these \(J\)-starts in \(J\) and use
uniqueness at that scalar to compare the allowed
terminals. Thus they are one kernel orbit. For an
upper minimal subgroup in \(J\), first retain it in
a \(J\)-start at the base by affine point fixation
on the smaller scalar. Transport from one already
allowed base terminal as just described. This gives
reverse retention; forward retention uses one minimal
subgroup in the full common stabilizer. Consequently
for every full completion \(F\) of a tuple's partial
support, the source above \(F\) in the joint stabilizer
is the relative source in \(J[F]\), the
stable term of the derived series of the ordinary restriction of \(J\) off \(F\). A prescribed incident upper
terminal lies in \(J[F]\) by perfection. The choices
at different completions need not agree.

The least partial witness mark in this joint stabilizer
is furnished by Lemma~\ref{short:paired-support-intersection}.
Lemma~\ref{short:partial-fixer-affine-origin} supplies the common
minimal-cover point fixation used in the following relative
contraction, with the same supported exterior spare.

\paragraph{A joint affine witness.}
Fix one lower tuple, allowing repeated occurrences, whose least
partial mark is \(D=(D^+,D^-)\). In its joint stabilizer
let \(L\) be the stable term of the derived series of the preimage of \(T_D\).
Use one chosen minimal subgroup of \(L\) over \(T_D\) to fix a
baseline \(b\) in the next affine fiber, as in
Lemma~\ref{short:partial-fixer-affine-origin}. In this calculation
the next affine directions of each sign are the genuine
\(V^\epsilon\otimes_E I_\epsilon\) of the full-frame relative
orbit; choose its own multiplicity spaces after centering in that
orbit. Stationary fixed coordinates are retained. There is no
claim about arbitrary partial-frame affine slices.

Write \(V^+=V,V^-=V^*\), set
\[
 C_D^\epsilon=V^\epsilon/D^\epsilon,\qquad
 W_D^\epsilon=((D^{-\epsilon})^\perp+D^\epsilon)/D^\epsilon,
\]
and use the joint translation image of \(\ker(L\to T_D)\)
on the tuple, modulo \(D\). It lies in the sum of the two moving
parts because \(L\) is perfect and the residual coordinates are
trivial for \(T_D\). Over the middle Levi the two active signs are
nonisomorphic additive simples with endomorphism field \(E\).
The joint image is therefore exactly
\[
       (W_D^+\otimes_E J_+)\ \oplus\ (W_D^-\otimes_E J_-)
\]
for subspaces \(J_\epsilon\le I_\epsilon\). Indeed a submodule
of the direct sum of the two semisimple isotypes splits by signs,
and in each the embeddings of a simple are the tuples of its
endomorphisms, one scalar for each copy. In product coordinates
the finite group algebra image on the two nonisomorphic simple
types is the product of their two full matrix algebras: its
radical kills both simples, and their two distinct primitive
quotients act on the indicated modules. Use its matrix units and
record the closed multiplicity image from the \GroupClass{} kernel. The finite
observations of Section~\ref{short:q-starts} determine that joint
image. For prescribed offsets take the inverse images of their
finite correction conditions in the \emph{same} closed actual
\(\ker(L\to T_D)\), with the complete lower tuple and older conditions
retained throughout. The finite intersection property gives one
kernel element satisfying the full list. It does not combine lifts
in separately changing hosts.
Correlations between repeated or otherwise linked positions
within a sign stay in the same \(J_\epsilon\); they are not
replaced by a product of coordinate projections.

For a larger partial mark \(W_0\ge D\) through the permitted
working ranks, keeping its middle Levi in the stable exterior
range, an actual tuple of lifts \(a\) has a common witness at
\(W_0\) if and only if
\[
        a^\epsilon-b^\epsilon\in
            V^\epsilon\otimes_E J_\epsilon
               +W_0^\epsilon\otimes_E I_\epsilon
                  \quad(\epsilon=+,-).
        \tag{P}\label{short:q-partial-tuple}
\]
For necessity take the stable term of the derived series of a witness; it lies in
\(L\) by perfection. On projection to \(V^\epsilon/W_0^\epsilon\)
and then modulo \(J_\epsilon\), its only action on the difference
is the linear scalar: each scalar lift differs from the lift
fixing \(b\) by the kernel whose projected image was just
computed. The difference is therefore invariant under \(T_{W_0}\),
and the vanishing of fixed vectors from
Lemma~\ref{short:partial-fixer-affine-origin} makes it zero.

Conversely suppose (P). Lift one \(s\in T_{W_0}\) in the subgroup
fixing \(b\). The difference to correct, modulo \(W_0\), is the
image of \((1-s)(a-b)\). The \(W_0\)-terms are fixed. On the
flexible terms, \(1-s\) has image annihilated by the entire
opposite list of \(W_0\), since \(s\) fixes that list pointwise.
Thus their images lie in \(W_{W_0}^\epsilon\otimes_E J_\epsilon\),
contained in the projection of \(W_D^\epsilon\otimes_E J_\epsilon\).
One element of the kernel of \(L\to T_D\) makes both
corrections. The group fixing the projected tuple therefore
covers \(T_{W_0}\); its stable term of the derived series fixes the whole original
tuple, because its residual translations on the fixed axes of
\(W_0\) and on the stationary coordinates are ordinary
homomorphisms. This proves (P) using the same joint stabilizer.
The flexible term is all of \(V^\epsilon\otimes J_\epsilon\), not
just the middle moving axes at the old mark. The actual interval's
exterior allowance keeps the middle Levi in the required range
for the prescribed full upper frame and for a witness enlarged by
one deleted axis below.

\paragraph{One coordinate projection for all faces.}
For a finite lower set with least mark \(D\), choose a single
baseline tuple \(a^0\) fixed by one witness at \(D\), with one
entry per lower vertex; repeated occurrences use that same
entry in the set map. Let a particular subtuple of lower vertices
have least mark \(E\le D\).
Its version of (P) at \(D\) expresses \(a^0-b\) as a flexible
term and a \(D\)-supported term. Retain just the first term to
modify its own baseline \(b\), leaving its fixed coordinates
equal to those of \(a^0\). The new baseline still has a witness at
\(E\) by (P) and differs from \(a^0\) only on \(D\). All these
choices lie in their affine direction spaces.

Use a coordinate projection \(P_0\) fixing \(D\) in each sign,
centered at the one common baseline \(a^0\), with stationary
coordinates unchanged. The image of a tuple over this lower set
is a tuple over the same affine fibers. For the indicated
subtuple its new deviation from the modified baseline is exactly
\(P_0(a-b)\); here \(P_0\) preserves the \emph{whole} flexible
multiplicity subspace, and sends the actual witness lists to their
images. These lists still contain \(E\) since \(E\le D\) and
the projection fixes \(D\). Hence (P) proves witness width does
not increase on that face. For consecutive images, restrict the
first actual witness to the enlarged mark including the one
deleted axis in its sign. The difference to the second image is
on that axis, hence fixed by this scalar, so the same actual
restricted witness fixes the second image too. At the last projection their common
baseline witness at \(D\) fixes all images. This is one set map
per coordinate deletion, not a choice of a new map per face.

When the starts are required to be fixed by an actual upper
terminal \(A_x\) over a full \(X\), first produce an \(A_x\)-fixed
next lift over each lower vertex by the compatible actual upper
prefix. Its activated origin agrees in the quotient off \(X\);
the remaining displacement is stationary and vanishes by
perfection. For a full-frame relative fiber use the
affine-equivariant projection in
Lemma~\ref{short:partial-fixer-affine-origin}, not projection on
a slice of a quotient for the stabilizer of a partial mark. The least mark of the finite
lower set lies in \(X\) by
Lemma~\ref{short:paired-support-intersection}. Apply (P) at \(X\)
to its tuple of fixed lifts; retain the flexible part of its
deviation from a least-mark baseline instead of the part supported
on \(X\). This gives a least-mark baseline \(a^0\) still fixed by
\(A_x\). Differences between \(A_x\)-fixed lifts in the same
fiber are supported on \(X\) in the moving coordinates, since
the scalar of \(A_x\) is the full complementary special linear
group off \(X\). Take all subsequent deletions inside \(X\),
fixing \(D\). The resulting lifts remain \(A_x\)-fixed and the
relative witness widths are still those of the same original
host. In a genuine stationary tag step the tag action
of the earlier stabilizer \(B\) factors through \(B/B^\infty\).
This quotient is pro-\(p\), since \(B^\infty\) still covers the
perfect base scalar and the scalar kernel is pro-\(p\).
Every perfect subgroup of \(B\) therefore fixes every such tag;
use identity maps at these steps. No rank is spent per activation
level or per choice of affine lift.

For the integral contraction, an \(i\)-cell records a
finite set of starts with one partial witness of width
at most \(i\) and an \((i-1)\)-cycle of earlier cells
supported there as its boundary. Use vertices and
augmentation in dimension zero. A coordinate deletion
induces a cell map. Consecutive deletions have a prism
constructed recursively: the difference on a cell
minus the previous homotopy of its boundary is a cycle
on the union of its two image supports, of width at
most \(i+1\), hence is an allowed next cell. At the
last projection the support has the common lower
witness. Over a lower \(i\)-cell this proves all
required filling assertions in degrees \(i-1\) and
\(i\); the degree \(-1\) assertion is the fixed lift.
Lift the map of towers inductively over lower cells
using the first fillings, and compare lift-after-
projection to identity on upper cells using the
second. The bottom point contracts. The \emph{same}
width schedule works at every tower step and in the
\(A_x\)-fixed starts. Thus the resulting integral
polycells and all rows of starts over an actual
decorated flag contract in that schedule. Together
with the just-proved relative full-completion
property this supplies the input of
Section~\ref{short:actual-interval}; its exactness
therefore holds on the genuine \(q\)-interval,
without extending an older prime-only star.

\section{Normalizer generation and polynomial moments}
\label{app:U}\label{short:q-normalizers}

The flag argument has to control a coefficient throughout the
frames to which it is transported. For incident vertices \(z,y\)
of the system in Section~\ref{short:q-starts}, let \(A_z,A_y\)
be their terminal groups. For a subgroup \(B\), write \(N(B)\)
for its normalizer in the acting group. Then
\(L_z(y)=A_z\cap N(A_y)\) denotes the subgroup at \(z\) that
normalizes \(A_y\). We need invariance under these groups on
the lifted objects.
A generation statement about their scalar images alone would
leave the action of the kernel undetermined.

We first prove the required generation statement and reduce
the ranks needed to test invariance while keeping the chosen
vertex fixed. The second argument uses polynomial moments to
compare cycles on smaller ambient spaces. Lemma~\ref{short:fixed-block-exact-cutoff}
converts this comparison into exactness at the specified cutoff.
All closures use the finite-observation convention of
Section~\ref{short:q-starts}.

\paragraph{Ordinary restriction before vanishing.}
Write \(\mathcal H(B)\) for the pair of spaces of cohomology
classes of the two signs at \(B\), as defined in
Section~\ref{short:q-name-squares}. Restriction is taken
separately in each sign. For \(z\le y\) with upper frame \(Y\),
the map \(\mathcal H(A_z)\to\mathcal H(A_y)\) is injective and
\(A_y\) is obtained from \(A_z[Y]\) by external
occurrence cuts. To verify this, follow their actual
universal prefixes. These are nested by the forced
ordinary origins. Suppose the lower prefix is \(D\),
the upper \(E\), and the assertion holds for the
prefix. In the activated sign first cut the whole
common name list \(R\) from \(D\) at both ends.
It is independent of each next external list on its
parent: any member of the latter vanishes
on \(E\). Paste the independent and mixed squares of
Section~\ref{short:q-name-squares}, commuting the
common list past those external cuts. Writing
\(D'\) for the lower activation and \(E_0\) for
this partial upper activation, the square with
rows \(\mathcal H(D)\to\mathcal H(E)\) and
\(\mathcal H(D')\to\mathcal H(E_0)\)
is a pullback. Its lower map is injective, and
\(E_0\) is obtained by the residual external cuts
from \(D'[Y]\). Next impose the remaining upper
name complement. A name of \(D'\) dying there
would lift in the pullback from \(\mathcal H(D)\). In the active
sign that name was killed by \(R\); in the other sign
the last activation has zero kernel. This proves the
assertion by induction on the actual schedule. Infinite
lists use the same finite observation on both sides.

Take compatible lower vertices over \(U+F_1,U+F_2\)
for disjoint full pads off \(U\), and an upper over
\(Y\). The two restricted terminals \(A_{z_i}[Y]\)
generate \(A_z[Y]\). Otherwise a nonzero name on
\(A_z[Y]\) vanishes on both, by the proper-overgroup
cut criterion in \(\ref{short:q-name-squares}\).
Descend it first to each \(A_z[U+F_i]\) by that
section's mixed square, vanishing on \(A_{z_i}\).
Disjoint ordinary descent then gives a name on \(A_z\),
zero on \(A_{z_i}\), contrary to injectivity.
The same generation holds for their kernels because
they share the upper terminal over the same scalar.
This proof also applies inside one pad with two
further disjoint pads.

For three mutually disjoint pads choose compatible vertices
over all their unions between \(z\) and \(y\), ordered by
incidence as the unions increase. Section~\ref{short:q-anchor}
uses a common torus to make these choices. The full lower
kernels \(P_i=P_{A_{z_i}}\) generate \(P=P_{A_z}\),
even before ordinary restriction to \(Y\).
A homomorphism \(\lambda:P\to k\) killing these
three kernels, on the ordinary kernel off each pad,
is a sum of evaluations of vanishing names.
Indeed the quotient of its Frattini module by \(P_i\)
is thin by the occurrence filtration, splits by the
thin splitting result, and has no fixed quotient by
perfection and scalar \(H^2(k)=0\).
Compare these evaluations on the ordinary kernel off
pads \(i,k\). Their restricted vanishing name spaces
have zero intersection by disjoint ordinary descent
and injectivity. All restricted moving constituents therefore have
joint full image; the evaluations can agree only
where both are zero. This confines the original
evaluations on side \(i\) to the axes of pad \(k\).
The two choices of \(k\) force zero. The ordinary
kernels for two disjoint frames generate \(P\) by the
ordinary square, so \(\lambda=0\). Frattini generation
proves the claim.

\paragraph{Three-pad centralizers.}
For an equal-scalar group \(H\), let \(R\) denote its
\(p\)-kernel and \(T\le H\) its coprime torus
with no fixed moving constituent. Suppose three occurrence terminals
\(H_i\) contain \(T\), and their vanishing-name spaces
in \(\mathcal H(H)\) have direct sum. Then
\[
                         C_R(T)=
              \left\langle C_{R\cap H_i}(T):i=1,2,3\right\rangle .
\tag{N1}
\]
Test a homomorphism \(\lambda:C_R(T)\to k\) killing
the right side. In the one-cut case write \(K_i\)
for the crossing kernel in \(R\), \(R_i=R\cap H_i\).
\(K_i/R_i\) is centralized by \(H_i\) because its
terminal is normal in the zero stabilizer. The
centralizer \(C_R(T)\) is in every \(K_i\), and
maps onto \(K_i/R_i\) by coprime lifting of fixed
points. Thus \(\lambda\) extends on each \(K_i\)
to its \(H_i\)-invariant homomorphism \(\lambda_i\)
through that quotient. The extensions agree on each
overlap: their difference is \(T\)-invariant and
zero on its full centralizer, so coprime fixed-point
lifting makes it zero. The common evaluation of
\([a,b]\) for \(a\in K_1,b\in K_2\) is additive
in both variables by invariance under
\(K_1K_2=R\); it vanishes if either argument belongs
to \(K_1\cap K_2\). The joint translation
image of the three names is onto, so adjust the two
arguments modulo this overlap to lie in \(K_3\).
Their commutator is killed by \(\lambda_3\).
Consequently \(\lambda_1,\lambda_2\) glue to a
homomorphism on \(R\), invariant under \(H=RH_i\)
on each generating \(K_i\). It is zero by perfection
and stable central closedness. In particular the proof
does not declare opposite-sign commutators zero.

For a deeper occurrence split its first cut \(H_1'\)
off. Intersect the other paths with that first zero
condition. Its name stays independent of their next
cuts since it survives their final terminals. Their
relative vanishing kernels in \(H_1'\) are the restricted
old kernels, by the affine pullback applied at each
cut, with actual \(T\)-fixed origins. These two kernels
and the remaining first path have direct sum: a
relation would give a relation among the old three
vanishing spaces after restriction to \(H_1\).
Induction on total cut depth first shows that \(\lambda\)
kills \(C_{R\cap H_1'}(T)\), and then applies to the
shortened three paths in \(H\). A missing path makes
(N1) immediate. Finite observations retain the residual
moving lists and preserve independence by inflation;
coprime centralizers map onto their images in these
observations. This proves (N1) also in the closed form.

Now apply this at \(H=A_z[Y]\) to the three pads
\(A_{z_i}[Y]\), with \(T\le A_y\). Their vanishing
spaces are independent: pairwise zero intersection
follows from the two-pad joins, after normalizing
crossings to vanish on \(T\). A relation among three
restricts on the first terminal to an equal pair
killed by its two joined descendants over the
corresponding two-pad sums. The same join there makes
the common class zero, and pairwise independence
finishes. Write \(J=P_{A_z}\cap N(A_y)\).
The scalar image of \(L_z(y)\) is the full setwise
stabilizer of \(Y\) in the complementary scalar off \(U\):
lift it and correct its terminal by the
kernel orbit at \(Y\). Similarly put
\(J_i=P_{A_{z_i}}\cap N(A_y)\); the same orbit
correction and full-kernel generation give generation
modulo \(R\cap J\) by the \(J_i\). Moreover
\[
                     R\cap J=P_{A_y}\,C_R(T).
\]
One inclusion follows by correcting conjugates of
\(T\) in \(A_y\) by coprime kernel conjugacy.
For the reverse inclusion use uniqueness of the
\(T\)-containing universal terminal at \(Y\):
at each activation it fixes the unique origin in
each moving constituent, and stationary directions are trivial
on the terminal. To choose \(T\), partition the complementary axes outside
\(Y\) into pairs, with one triple when their number is odd.
The available complement has dimension at least two. On a
block of dimension \(e\), identify the block with
\(\mathbb F_{q^e}\) and use multiplication by the elements
of norm one over \(\mathbb F_q\). Each multiplication has
determinant one. The order of this group is
\((q^e-1)/(q-1)\), which is prime to \(p\) and exceeds one
even for \(q=2\). Multiplication by any nonidentity element
has no nonzero fixed vector on the block or its dual. The
product over all blocks therefore has no nonzero common
fixed vector on the complement or its dual. In each finite quotient retaining the scalar action,
apply Schur--Zassenhaus to the preimage of this product in \(A_y\).
A common refinement gives compatible lifts for each finite set
of quotients, so compactness gives a lift in \(A_y\).
The analogous identity holds at each pad, with
compatible \(T\). Finally the scalar images of the
pad normalizers generate the full setwise stabilizer:
use elementary groups off the two disjoint pads
with a common spare, the entire scalar outside
\(Y\), and compensated determinants on one spare
axis in each part. Together with (N1) this proves
the \emph{actual} equality
\[
                   L_z(y)=\langle L_{z_1}(y),
                                           L_{z_2}(y),L_{z_3}(y)\rangle .
\tag{N2}
\]

Indeed the scalar generation just proved allows us to match
the image of an element of the left side. Within the kernel,
the groups \(J_i\) account for the quotient by \(R\cap J\),
and the centralizer decomposition and (N1) supply the
remaining elements. The reverse containment follows from the incidence
of the three chosen vertices with the original one.
\subsection{Testing stability at a fixed vertex}
\label{short:q-anchor}

Let a coefficient at an anchor \(x\) over \(X\)
be strongly stable at \(z\le x\) if its image at
every \(y\ge x\) is fixed by \(L_z(y)\).
A coefficient from \(z\) has this property by
terminal fixation. Suppose the full supported action
at \(x\) has pure (possibly twisted) tensor degree
at most \(d\) on its simple factors. We compress
stability to rank \(O(d+1)\) at \(x\) itself,
with additive spare \(O(d+1)\), by one integral
matching argument.

Choose an even \(t\) a sufficiently large absolute
multiple of \(d+1\). There is a bipartite graph between
\(t\) input blocks and \(t/2\) output blocks of degrees
at most \(8,16\) and at least \(2s\) unique neighbors
for every \(s\le10^{-4}t\) inputs. Take eight random
bijections to two slots per output: the probability of
an offending set of size \(s\) with at most \(5s\)
neighbors is at most
\(\binom ts\binom{t/2}{5s}(10s/t)^{8s}
 \le(e^6 10^3(s/t)^2)^s\).
Sum over \(s\); more than \(5s\) neighbors and at
most \(8s\) edges imply the unique-neighbor requirement.
Use \(D=32(d+1)\), taking \(10D\le10^{-4}t\).

There is an integral \(p\)-adic signed measure on the
partial matchings, of mass one, obeying
\[
  \mathbb E\big[(1-\sum_j x_{ij})F(x)\big]=0
                  \quad(\deg F\le D-1)
\tag{N3}
\]
for every input \(i\); \(x_{ij}\) is the chosen-edge bit.
For a proof take coefficients in
\(A=\mathbb Q_p/\mathbb Z_p\). Partial matching monomials
are a basis of functions by triangular incidence;
degree first orders them. A degree-\(D\) relation local
on at most \(10D\) input rows vanishes whenever those
rows are covered. If its leading term is the matching
\(M\), force a row not in \(M\) to one of its unique
neighbors not in \(M\), deleting competing edges first.
This preserves the leading term, removes the row from
the vanishing condition, and changes the relation by a
smaller-leading one on the old rows. When no such row
exists, at least \(2s\) unique neighbors are incident
with a row or output of \(M\), hence \(2s\le9D\).
Constants cannot be nonzero local relations. Nor can
a sum of local relations be a nonzero constant:
at the greatest cancelling leading matching, reduce
all its relations to the smaller row sets and cancel
against a leading coefficient of greatest order.
The coefficients lie in a cyclic \(p\)-group, so this
needs only integral multiples; each difference is
local on the union of two reduced sets of size at
most \(9D\), with smaller leading term. Descend.
The constant copy of \(A\) therefore embeds in the
function group modulo local relations. Its identity
extends to that quotient (a divisible group is
injective; equivalently extend across one cyclic
new generator and use maximality). The coordinates
of the resulting homomorphism are endomorphisms of
\(A\), giving the required \(p\)-adic measure.
Apply it to every local row relation times a
degree-\(D-1\) monomial. This proves (N3) at every
finite \(p\)-primary precision, not just on a field
layer.

If the support has rank at least \(2t\), separate
\(t\) two-axis paired input blocks from a core
\(W_0\). In \(X\) off the support put the ordinary
outputs, a pool of \(3t\) private output blocks,
and edge intermediates, all two-axis blocks.
Meta-axis cycles of length three, or five at \(p=3\),
are determinant-one permutations of paired blocks.
Use one common norm-one torus on each block off
\(W_0\), including the outside complement of \(X\)
(split it into pairs and a triple if necessary).
Lift the product inside the full anchor normalizer,
with factors off the support in \(A_z\) and outside
\(X\) in \(A_x\): first lift these subproducts in the
allowed normalizers, whose scalar images are full
by the preceding orbit correction. The factor outside
\(X\) belongs to \(A_x\) since its quotient there is
pro-\(p\). Extend the lift to the full scalar
torus product and adjust the subproducts by coprime
kernel conjugacy. For every union of these blocks
and \(W_0\) use its unique true terminal containing
the torus off that union. It is in the allowed
source by terminal transitivity and coprime conjugacy.
These terminals are nested: restrict each activation,
use the unique torus-fixed moving origin, and kill
fixed-axis displacements by perfection. They include
the original support and anchor terminals.

Give each input a private edge into a chosen \(t\)-pad
of the pool. Color all edges into at most \(32\) matchings,
keeping private edges in separate color. Lift the
cycle products of a color in the anchor normalizer
of the chosen torus: a lift normalizing the scalar
torus can be kernel-corrected to normalize its
actual lift, then coprime splitting lifts the
commuting color. The ordinary edge lifts and order
remain the same for different private pads, and
private edges can reuse intermediate blocks between
calculations. Each such lift transports the actual
designated terminals by uniqueness. On the coefficient
group the product in fixed color order of
\(1+b_e(g_e-1)\) is a polynomial of degree at most
\(D\): within a color the product of \(d+1\) nonfixed
projectors is zero on every pure simple, since a
tensor entry is supported on at most one active
block and disjoint block permutations commute with
the field twists. The projector is idempotent, so
is zero on all \(p\)-primary extensions and the
corresponding product of differences is zero.
No different colors are assumed to commute.

For a subset \(S\) of selected inputs, the ordinary
matching sends its matched inputs to ordinary outputs,
and each unmatched selected input to its private
output. This is a genuine matching of the augmented
edges and moves precisely \(S\). Average the resulting
actual coefficient with (N3). The private-bit terms
are all zero under this average; the remaining
expression in ordinary lifts is common for all three
choices of disjoint private pads. It has Boolean degree
at most \(D\) in the selected-input bits, and equals the
original vector at the empty subset. For each choice
it is strongly stable over
\(W_0+(\text{unselected inputs})+(\text{ordinary outputs})
       +(\text{private pad})\), since every actual
matching has that support. Apply (N2) at each actual
upper \(y\) to remove the private pad altogether.
Boolean inversion at the all-one vertex expresses
the original coefficient integrally by the averages
with \(|S|\ge t-D\). Their supports have strictly
smaller rank: at least \(t-D\) inputs replaced by at
most \(t/2\) ordinary outputs. Repeat in the same
anchor; spare never decreases. This yields genuine
strongly stable terms of rank \(O(d+1)\), also inside
any actual equivariant kernel at the anchor.

Thus Section~\ref{short:pure} can choose a single
anchor rank with this spare for both entry sources
and regenerated true relations. The proof uses the
whole actual normalizer, terminal-invariance, the
existing field restriction squares, and the raw
twisted degree of its supported simple
factors. It neither assumes a bounded augmentation
order on the complementary kernel nor claims that an
ordinary moment quotient alone detects the original
decorated placements.

\subsection{Conservation of moments over the full field}
\label{short:q-moment-conservation}

We prove the ordinary scalar part of the simple test at
one fixed interval. Its input is the already supplied actual
strongly stable placements, not arbitrary formal origins in a
\(p\)-cover. The cone, tagged-source regeneration and finite
descent remain the ones in Sections~\ref{short:actual-interval}
and~\ref{short:pure}. In particular no new section through the
physical \(p\)-kernel is asserted.

\subsection{Degree reduction for Gram entries in prime coordinates}
\label{short:q-gram}

Let \(T=k[x,y,\ldots]/(x_v^p,y_w^p,\ldots)\) be the
truncated box over \(k=\mathbb F_p\). Put \(g_{ij}=\sum_{v=1}^n
y_{iv}x_{vj}\), \(i\le a,j\le b\), on disjoint primal and
dual lists. Extra variables are arbitrary. With \(m=ab\), we
claim, for \(n\ge 2\lceil d/p\rceil+4(a+b)+2\), that
\begin{equation}
\label{short:q-gram-norm}
 \ker\left(\prod_{ij}g_{ij}^{p-1}:T_d\longrightarrow
 T_{d+2(p-1)m}\right)=\sum_{ij}g_{ij}T_{d-2}.
\end{equation}
The case \(m=0\) is empty. Extend scalars for the proof; this
does not affect a kernel identity.

Here is the one graded bound needed. A sum \(u\) of \(N\)
disjoint products \(xy\) acts on their box via the graded
primitive Hopf algebra \(k[u]/u^p\), \(\deg u=2\). Write
\(J_e[h]\) for a string of length \(e\) starting in degree
\(h\). On one pair the diagonal is \(J_p[0]\), and the
strings with exponent difference \(\pm r\) are
\(J_{p-r}[r]\), \(1\le r<p\). A tensor with a free
string is free, by the Hopf change from diagonal to regular
action on its first factor. On a remaining tensor product put
\(R=\sum r\). Its literal bottom degree is \(R\), and
up to shifted free summands it is
\[
 \left(\bigotimes J_{p-r}\right)[R]
        \simeq_{\rm st}\Omega^N\left(\bigotimes J_r\right)[-R].
\]
Indeed \(\Omega J_e=J_{p-e}[2e]\) for nonfree strings;
tensoring a free-cover sequence with another factor gives a
free middle term, so graded Schanuel moves \(\Omega\)
through the tensor with no shift. Moreover \(\Omega^2\)
shifts nonfree strings by \(2p\), and a first syzygy on a
nonnegative-degree module starts in nonnegative degree. A
homogeneous Jordan basis shows that stable equivalence
preserves the starting degrees of the nonfree strings.
The nonfree part starts no earlier than
\(\max(R,2p\lfloor N/2\rfloor-R)\), hence either periodic
homology of the two maps \(u,u^{p-1}\) requires degree at
least \(p\lfloor N/2\rfloor\). This includes \(p=2\)
and odd \(N\).

For \(m>1\) use \(\mathbf P^{m-1}\) with coordinates
\(\lambda_l\), one per quadric, and exterior basis \(e_l\).
The finite free-bundle complex in horizontal degree \(i\) is
\[
 \bigoplus_{j+2t=i}
 T_{d+2j+2pt+2(p-1)m}\otimes\bigwedge^j k^m\otimes
       \mathcal O(t),\qquad
 \partial=\sum_l g_l e_l\wedge+
             \sum_l\lambda_lg_l^{p-1}\iota_l.
\]
Its square is zero by \(g_l^p=0\). In the standard Cech
double complex, taking vertical cohomology leaves rows
\(0,m-1\): a Laurent monomial contributes to the first
only when all its exponents are nonnegative and to the
second when all are negative. This also follows by the
simplex contraction for each other Laurent monomial.
In total degree \(-1\) the only term is the top exterior
wedge at \(t=-m\), times
\((\lambda_1\cdots\lambda_m)^{-1}\) and \(T_d\);
the incoming map is the Gram ideal in degree \(d\).
The only later possible outgoing map leads to
\(t=0,j=0\). It kills any numerator killed by the norm:
each contributing horizontal path has exactly \(m\)
contractions (no wedge), and cannot contract a position
twice, so its scalar multiplier contains the full norm.
The intermediate vertical splittings on Laurent monomials
do not change the scalar/exterior factors. Thus negative
exactness of the sheaf complex implies
\eqref{short:q-gram-norm} by taking horizontal cohomology
first on the affine intersections. The reverse inclusion
is immediate.

To prove negative exactness compute at a projective
point with coefficient matrix of rank \(r\ge1\).
After scalar extension take
\(Q=\sum_l\lambda_l^{1/p}g_l\) as first wedge generator.
The contraction part may be changed to
\(Q^{p-1}\iota_1\). In fact on independent formal
quadric symbols the old and new contractions have the
same pairing \(Q^p\) with the wedge vector. The difference
is a sum of Koszul syzygies
\(h_{uv}(g)(g_u e_v^*-g_v e_u^*)\). Conjugation by
\(1\pm h_{uv}\iota_u\iota_v\) makes each correction:
two contractions commute with the contraction differential,
and the commutator with the wedge differential is the
indicated syzygy. The inverse has the other sign; the
quadratic term vanishes. The degree \(p-2\) of each
\(h_{uv}\) in the quadrics is exactly the scalar shift
when decreasing \(j\) by two and increasing \(t\) by
one. Specialize back to the truncated box.

Row and column changes now give \(Q=\sum_{l\le r}g_{ll}\).
Keep the \(m'=(a-r)(b-r)\) untouched quadrics in the
exterior list. Filter by exterior degree in the other
positions, apart from \(Q\). The graded complex separates
the periodic line on \(nr\) disjoint pairs and the
ordinary wedge complex on the untouched lists. In the
latter, weight \(y_{iv}\) by \(2iv-v^2\) and
\(x_{vj}\) by \(2jv\), and offset by the leading
weight of each exterior position. The unique leading
pair for \((i,j)\) uses coordinate \(v=i+j\).
These pairs use mutually disjoint variables. Over their
box, the one-position kernel of multiplication by \(xy\)
requires degree at least \(p-1\); its cokernel has
nonnegative degree. Taking the tensor product and then
the weight filtration proves that exterior position \(h\)
in the ordinary factor requires degree \((p-1)(m'-h)\).
The two factors use disjoint variables and the conserved
scalar grade is a direct summand of their tensor complex.
Since \(h\le j\), the periodic degree bound gives for a
nonzero fiber in degree \(i\)
\[
 pi\ \ge\ p\lfloor nr/2\rfloor-d-2(p-1)m+(p-2)m'.
\]

If \(i_0\) is the first degree of nonzero cohomology
sheaf, localize at a generic component of its support,
of codimension \(c\). Cancel invertible differential
entries in the regular local ring. If the remaining free
complex begins at degree \(s\), that is the first
nonzero fiber degree, and exactness below \(i_0\)
gives a free resolution of length at most \(i_0-s\)
of the incoming cokernel at \(i_0\). Its depth is
at least \(c-i_0+s\): apply the long exact Ext sequences
with the residue field to that resolution, using the
regular parameter Koszul complex. It contains the
nonzero finite-length localized cohomology, hence has
depth zero. Thus \(i_0\ge s+c\). The coefficient
rank-\(\le r\) locus has codimension
\((a-r)(b-r)=m'\), by solving on the nonzero minor
charts. Consequently
\[
 pi_0\ge p\lfloor nr/2\rfloor-d-2(p-1)r(a+b-r)\ge0.
\]
For \(m=1\) the periodic bound directly gives
\(\ker g^{p-1}=\operatorname{im}g\) in the indicated
degree. This finishes the proof.

Now let the underlying paired lists have coordinates in
\(E=\mathbb F_{p^f}\), counting degree in \(k\)-coordinates.
After extending scalars to \(E\), for each entry use its
Frobenius components \(x,x^p,\ldots,x^{p^{f-1}}\) in
place of the \(k\)-coordinates. This is an invertible linear
change: an additive polynomial using these powers cannot
vanish on all of \(E\) unless zero, by its degree
less than \(p^f\). The associated graded of field
functions is the box of all these coordinates; a linear
change preserves the ideal of their \(p\)-th powers.
In the \(f\) separate components the leading Gram
equations are the same disjoint-box quadrics.
Multiplication by their simultaneous norm is injective
on the corresponding quotient in total grade \(d\):
use \eqref{short:q-gram-norm} on every multidegree
summand and tensor the injections. Its bound for degree
\(d\) bounds every component's degree. This uses an
extension of scalars in a vector-space calculation only.

For actual equations \(e_{ij}=g_{ij}+\ell_{ij}+c_{ij}\)
over \(E\), multiply a vanishing polynomial by the exact
indicator \(\prod(1-e_{ij}^{q-1})\). Its top piece is the
simultaneous norm, since
\(e^{q-1}=\prod_{\nu=0}^{f-1}(e^{p^\nu})^{p-1}\).
Remove the resulting top-degree Gram-ideal expression
by multiples of the equations and continue
downward. Thus every polynomial vanishing on the
affine Gram locus is generated in its own degree by
the Gram errors, with the usual reduced-coordinate
identities. The statement descends to \(k\) by linear
exactness. Dually, a degree-\(D\) law annihilating
the Gram-error multiples through degree \(D\) is a
\emph{single} signed sum of genuine placements, not a
family of inconsistent field marginals. An \(s\)-frame
with \(BA=I\) is injectively placed in both signs.
The sufficient rank in the full paired case is
\(2\lceil D/p\rceil+8s+2\).

\subsection{Partial injections and the simple test}
\label{short:q-dual-lifts}

A partial-injection law specifies arrays on injections of each
input subset of size at most \(D\), compatible under all
deletions. Over any coefficient field, a \(j\)-slot array
with all one-slot deletions zero is a sum of such cycles
each using at most \(2j\) target letters. If the alphabet
has more than \(2j\) letters, slice on the last target
letter separately at each slot. Each slice is a cycle in
\(j-1\) slots. Inductively split it and insert that last
letter minus an unused letter in the fixed slot; subtract
to remove all uses of the last letter. The empty array is
its mass. Compatible deletions specifying a \(j\)-slot
array can be filled using \(2j-1\) target letters: correct
the prescribed deletions in order. At the \(i\)-th
correction fix the last \(j-i\) slots; the discrepancy is
a cycle in the first \(i-1\) slots. Each split summand uses
at most \(2(i-1)\) letters there and one spare remains
for the missing slot after excluding the fixed letters.
Inserting it does not change earlier deletions.

Take the identity law on a block \(M\) of rank \(y=x+1\),
where \(x\ge\max(2D,2\lceil D/p\rceil+16s+8)\).
Eliminate its residual arrays in order of subset size:
once smaller arrays vanish, the next residual array is
a cycle, split as above. For each summand pad its alphabet
to \(x\), prescribe zero on the other subsets at that
size, and extend to larger sizes by the deletion filling.
Thus identity is a sum of laws with proper output
subframes \(M_i\) of rank \(x\). Substitute the
\(0,1\) injection entries for the primal matrix, and its
transpose for the dual matrix. Any product of degree
\(D\) uses at most \(D\) actual input letters, and
\(BA=I\) times any degree-\(D-2\) multiplier is
checked on their common injection array. Prime-coordinate
functions of the entries give the same checks. Extend by
identity on the complementary pair \(O\).

There are \emph{two} lifts. For a source of rank at most
\(s\), complete its two projected endpoint lists in \(M\)
by at most \(2s\) axes in \(M\). Restrict the formal
law to this completion. Its Gram-error multiples vanish
by the same finite-array check, and
Section~\ref{short:q-gram} lifts it into \(M_i\).
Reattach the unchanged projection in any full \(O\)-frame
containing its two lists: cross blocks vanish, so every
lift now gives a paired placement of the whole
source in the designated proper output. Separately, for the \emph{whole}
changed block \(M\), use the same section in a true
larger testing frame with \(O(y+D/p+s+1)\) more axes.
This gives one signed combination of genuine paired
embeddings of \(M\) with precisely the formal law.
Extend each to determinant-one transformations of the
larger frame fixing \(O\) pointwise, using one spare.
The local lift alone would not preserve a relation in an
unknown quotient; the whole-block lift does so by
equivariance. This is an existence argument, not
an enumeration of the laws in the graph algorithm.

For clarity, the polynomial test is taken on the
simple quotient of the full setwise stabilizer of one supplied
upper \(Y\). There the normal \(p\)-kernel acts trivially,
and restriction to the supported scalar is semisimple:
the translates of one simple submodule span. In a constituent
of prime-coordinate mixed tensor degree at most \(d\)
the action has degree at most \(d\) in the scalar and
its inverse (use linear sections and projections for a
subquotient). Off any proper output \(X<Y\), choose a
paired copy \(Z\) of the source. In order
\((Z^\perp,Z)\), for target lists \(A,B\) in \(X\)
with \(BA=I\), the section and inverse are
\[
 \begin{pmatrix}I-AB&A\\-B&0\end{pmatrix},\qquad
 \begin{pmatrix}I-AB&-A\\B&0\end{pmatrix}.
\]
The first is the product of shears with matrices
\((I,A;0,I)\), \((I,0;-B,I)\), \((I,A;0,I)\);
both follow using \(BA=I\). The pair is transported
to the designated primal and dual endpoints, so each
placement value in the quotient has degree
at most \(2d\). Frobenius twists are prime-linear,
not new ordinary axes. Two genuine tags at the same
endpoints act the same in this simple test, but they
are not identified on the original integral source.

Let \(L\) be the ordinary degree-\(D=2d+2\) moment image
of the genuine placements, one summand per actual source
index. Test in a common larger \(Y\) with the indicated
reserve, and let \(K(X)\) be the kernel on \(L(X)\)
for each output rank through the chosen terminal
comparison rank. The scalar endpoint fixation of the
source makes this definition independent of the containing
upper, via the pointwise stabilizer action.
This is the natural kernel over those ranks only.
For any moment in \(K(X)\), apply the whole-block lift
and use equivariance in the same \(Y\). Each image is
still a relation there. Its moment on the proper output
is in the local \(L\) by the first lift. It has the
same test value by the proper-locus section, keeping
\(s+1\) further axes beyond all lists used in the lift.
The sum is the original moment. Iterate, always at a
smaller output rank in the same upper. It follows that
\(K\) is generated through rank \(O(1+s+D)\) on the
working ranks. This does not assert generation for the
global relation kernel at \(Y\) itself.

\subsection{Projecting all operators to a common space}
\label{short:q-fixed-block-prism}

Use any honest natural subsystem \(N\) of the bounded
ordinary moments, generated through rank \(u\).
Choose the preceding block with source bound \(u\).
On each generator use one local paired lift on its
\emph{entire} rank-\(u\) support, not independent lifts
on its constituent letters; this preserves the generated
subsystem. The proper laws act by one and the same linear
map on the
ambient moment space; inclusions are injective. In
particular independent local lifts do not create separate
values at a common frame.

For a full frame \(W\) of rank \(r\), project both
signed lists to \(O\). Their cross rank is at least
\(r-y\), since its matrix on the original paired lists
is \(I\) minus the block-\(M\) contribution. Thus their
completion cost
\(\dim P^++\dim P^--\operatorname{rk}(P^-P^+)\)
is at most \(r+y\). The lists themselves are monotone
on comparable frames. For incoming ranks at most \(R\),
their common carriers of full completions in \(O\)
with cap \(R+y+O(j+1)\) are integrally acyclic through
\(j\) by the paired partial-completion result of
Section~\ref{short:actual-interval}; if the cap reaches
all of \(O\), use its terminal cone.

On the subdivision of incoming flags, a simplex is a chain
of nonempty flags \(\sigma_0\subset\cdots\subset\sigma_l\).
Use the carrier above the projected largest frame of
\(\sigma_0\). On faces the carrier is contained in
the original one. Fill successive geometric boundaries
through degree \(j+1\) to choose one integral carrier
chain map, independent of the operator, with compatible
augmentations. In a chosen flag of completions \(U\), use
\(M+U\) to carry the original coefficient and
\(M_i+U\) to carry its \(i\)-th proper-law image.
The input coefficient maps first to the largest frame
in \(\sigma_0\); incidence on a face changing that
frame is the same literal transport, so both are
coefficient-chain maps. The first compares to ordinary
subdivision followed by last vertex, by coning at the
largest frame of \(\sigma_0\) in the upper carrier.
Inclusion of the second into the first carrier is the
ordinary inclusion prism on the same geometric flag,
with the coefficient transported at its first
vertex. Sum the prisms: the proper-law images sum to
the input coefficient. At rank \(R+O(y+j+1)\) this
splits every class into cycles in strictly smaller
ambients. In degree zero the augmentation remains zero
in each ambient by linearity and injective inclusion.

\begin{lemma}[Exactness at the specified rank bound]
\label{short:fixed-block-exact-cutoff}
Let \(N\) be the ordinary moment subsystem on the
permitted paired subframes, with its covariant coefficient
maps, and augmented coefficient \(N(V)\) in ambient \(V\).
Assume it is generated through rank \(u\) in every permitted
ambient. For each \(0\le i\le j\), assume that the construction
of Section~\ref{short:q-fixed-block-prism} compares every
augmented \(i\)-cycle of cutoff \(R\) with a sum of cycles in
proper permitted subspaces at cutoff at most \(R+\Delta_i\).
Require this comparison in every permitted ambient space of
relative rank greater than \(R+\Delta_i\), with the same
restrictions on the moments and the same additional rank for
the test. We use a family of ambient spaces closed under the
indicated restrictions to subspaces and truncations by rank.
In the application with a fixed heading, choose every block
in its same actual head-relative paired complement. The fixed frame
stays in the untouched data, and \(u,R,\Delta_j\) are relative
ranks. In constructing the true small kernels \(K(X)\) on the
working ranks use one actual containing test \(Y\), its common
paired extension of the changed block, and the original
proper-locus spare off that extension and the untouched data.
All whole-block lifts and actual test evaluations stay in this
same \(Y\). After the subsystem \(\overline K\) is generated
from the contained small true kernels, a formal ordinary ambient
for those generated moments may exceed \(Y\). There use the
local paired laws on the whole rank-bounded support of each
generator, and the same natural moment operators, not whole-block
lifts into a newly invoked test. No actual simple test is evaluated
in that larger formal ambient.
The comparison itself assumes no exactness at a rank cutoff.
Set \(T_{-1}=u\) and \(T_i=T_{i-1}+\Delta_i\) for \(0\le i\le j\).
Then the ordinary augmented complex is exact through degree
\(j\) at each cutoff \(R\ge T_j\).
\end{lemma}

\begin{proof}
Write \(C_{\le R}(V;N)\) for the augmented chain complex of
strict flags of rank at most \(R\), carrying the coefficient
at the first frame. If \(V\) itself is included, appending
\(V\) gives the terminal contraction, with the same
augmentation. Generation through \(u\) is exactly
\(\widetilde H_{-1}(C_{\le R}(V;N))=0\) for \(R\ge u\).

For a new rank \(\ell\), every flag in the relative complex
\(C_{\le\ell}(V;N)/C_{\le\ell-1}(V;N)\) ends at one unique
frame \(W\) of rank \(\ell\). The relative differential
does not remove this last frame, because that face is in the
old complex. The other faces are precisely the lower-flag
differential over \(W\); removing the first frame transports
its coefficient by the original incidence. In degree one,
such removal maps the old first vertex to \(N(W)\), the
augmentation of the lower-flag complex. Thus the relative
complex is the direct sum, over these actual \(W\), of
\(C_{\le\ell-1}(W;N)\) shifted by one, with its augmentation
to \(N(W)\). The quotient has zero degree \(-1\) since
both ambient augmentations were already \(N(V)\).
This calculation does not impose an injection on the
coefficient maps.

Induct on homological degree, the preceding statement
holding in every permitted ambient. For \(R\ge T_{j-1}\),
the relative \(j\)-homology of each single rank addition
above \(R\) is zero by the induction hypothesis in degree
\(j-1\) for its actual \(W\). The exact sequence therefore
makes
\[
       \widetilde H_j(C_{\le R}(V;N))
          \longrightarrow \widetilde H_j(C_{\le R'}(V;N))
                 \quad(R'\ge R)
\]
onto. This is only a surjectivity assertion, not
injectivity, and already includes \(j=0\) by generation
in degree \(-1\).

Now fix an incoming \(R\ge T_{j-1}\).
Prove that this map is zero for \(R'=R+\Delta_j\)
by induction on the actual ambient dimension. If the
enlarged cutoff includes the ambient, its terminal
contraction proves this directly. Otherwise the
block construction identifies the image of the incoming
class with a sum of classes of proper ambients, at
cutoff at most \(R+\Delta_j\). In each such ambient the
surjectivity just proved represents that smaller class
by an augmented cycle of cutoff \(R\). The ambient
induction kills this incoming class at \(R+\Delta_j\)
inside the same proper ambient. All those fillings
include into \(V\) at the same cutoff; there is no
addition of a rank increment for each step of the
ambient induction. In degree zero the proper images
are augmented cycles in their own ambients: the
block construction respects their genuine
augmentations and the ordinary moment inclusions
into the original ambient are injective, as in its
hypotheses.

For \(R=T_{j-1}\) the very same map is now both zero
and onto, so its target homology is zero at \(T_j\).
Surjectivity gives zero at every later cutoff;
lower degrees were already settled. This finishes
both inductions. In particular, if the block calculation
has \(\Delta_j=O(y+j+1)\), then
\[
                 T_j\le u+C(j+1)(y+j+1).
\]
This follows by summing the successive increments starting
at \(u\). There are \(j+1\) increments, each bounded by a
constant times the largest displayed scale.
The argument counts attained rank increases, not the
number of cycles, proper ambients, or auxiliary terms.
\end{proof}

Apply this to \(L\) and to the system \(\overline K\), each in its
authorized ordinary ambient. Specifically, \(\overline K(X)\) is
generated by the small true moment kernels whose supporting frames
are contained in \(X\). It is not formed by intersecting an ambient
generated kernel with the term at \(X\), and does not assert equality
with the full true tested kernel outside the working interval.
The short exact sequence
of their augmented chain complexes gives the same exactness
at a common cutoff for \(Q_0=L/\overline K\); for degree
\(j\) it uses exactness of \(L\) in degree \(j\) and of
\(\overline K\) in degree \(j-1\). These are the
ordinary rows of Section~\ref{short:direct-test} in the
indicated working interval. The proof makes no statement
about the full relation kernel at the larger comparison
rank, decorated homology at small unsupported rank, or
exactness obtainable from a pro-zero map without the
separate surjectivity argument.

In particular apply this first to \(L\). Augmented
degree-zero vanishing means that moment-zero free
relations are generated on frames of the stated bounded
rank: place their letters, fill the resulting zero-cycle
by edges in \(L\). Lift each edge coefficient to
free letters at its smaller vertex and use those very
letters transported along the incidence at its larger
vertex. This leaves only vertexwise relations. Next
extend \(K\) by generating from its one bounded-rank
source, using the kernels just proved. The
extended subsystem equals \(K\) on the working ranks.
The same prism and the augmented long exact sequence
give the ordinary quotient test on that one fixed
interval. To obtain the kernel generators, lift
these local relations through the original placement
letters, split the remaining moment-zero relations
as above, and retain the local \(p\)-multiples and
same-endpoint tag differences. This is the input to the
same-anchor regeneration and finite descent in
Section~\ref{short:pure}. That step still uses the
rank-two tagged-placement telescope over a
common decorated upper, followed by the same-anchor
normalizer compression. Ordinary equality of endpoint
lists alone does not supply those actual tag moves,
and no fresh support size is charged per layer. An initial fixed partial mark is
kept by that section's upper-carrier comparison.

This conservation proves the ordinary full-\(q\) test
including raw balanced slot degrees. The
coprime type recognition and the polynomial degree
becoming available under a full scalar are
the separate promotion in
Section~\ref{short:broad-promotion}. Neither conservation
nor promotion by itself produces a physical row or
replaces an old live parent or name.

\section{The width of the remaining equations}
\label{app:V}\label{short:q-private-width}

When the classical quotient fixes every class, comparison on
the selected subsets can leave equations untested. We bound the
width of their quotient by the equations already imposed. Two
operations in this argument have different effects. Restricting
support forces all omitted coefficients to vanish. Projecting
a row merely hides those coefficients. We first record how these
operations interact, then filter the rows by orbits of the kernel.
The later argument for the first lists of a flag uses the same
support calculation with a different denominator.

Let \(G\) be the actual \(p\)-cover of a large supported
\(S=\operatorname{SL}(V,E)\); write \(P\) for its kernel.
Use a finite observation retaining the scalar, the actual
positions and their \(p\)-primary values. For an invariant
row group \(D\), write \(D[Z]\) for support in the subset
\(Z\), not projection. If \(Z'\subset X\subset Z\), the
projection identity is
\[
 (\operatorname{pr}_X D[Z])[Z']
    =\operatorname{pr}_{Z'}D[(Z\setminus X)\cup Z'].
\tag{Q1}
\]
Indeed a row on the left lifts to a row supported on \(Z\)
which vanishes on \(X\setminus Z'\). Conversely every row with
that support projects to a row on \(X\) vanishing outside \(Z'\).
Here we identify rows supported on \(Z'\) with their restrictions
to \(Z'\), using zero extension in the other direction.
We use the genuine termwise support statement (R) on the
permitted subgroups at their supported field
scalars and actual invariant subsets. In particular any
equivariant ordinary reading of one of its generators
has all occupied values in a common mark of signed size
at most \(a\): its values are fixed by the complementary
scalar of that row's one common fixing subgroup. Fixation of the
coefficient values, needed by the physical return,
is part of the supplied termwise result; the width
calculation below only uses fixation of the positions
and of their ordinary readings. No (R) assertion is
used for arbitrary submodules, or for a separate
marginal image of a transported family.

Use disjoint coordinate cycles of length three, or five if
\(p=3\). They generate a group of order prime to \(p\).
The Schur--Zassenhaus theorem supplies a simultaneous lift,
unique up to conjugation by the kernel. Width at most \(d\)
means that the product of the differences for any \(d+1\)
distinct cycles vanishes. To pass this bound through an
invariant filtration, replace each difference by the projection
\(1-|t|^{-1}\sum\langle t\rangle\) onto the nonfixed summand.
The difference vanishes on the complementary summand and is
invertible on the image of this projection. Since the projections
commute, their product is idempotent. If it vanishes on every
successive quotient, it lowers the filtration and hence is also
nilpotent. The only nilpotent idempotent is zero. This proves
that the maximum of the bounds on the quotients suffices.
The argument applies to all finite abelian \(p\)-groups.

\subsection{A single-position test and the bound for private witnesses}

Filter rows by support on initial segments of actual
\(P\)-orbits. The increments of the image filtration in
\(D_P\) are quotients of the coinvariants of projected
groups on the last orbit, using (Q1). Freeze each leading
stationary alphabet by its kernel: it covers the scalar
because the stable term of the point stabilizer fixes that alphabet.
Re-filter the resulting orbits. In count zero the
terminal fixes the positions and the coefficients are
thin, so the width is at most one. Otherwise call the
first moving coordinate \(w\), dualizing as needed.
The actual translations fill \(V\), and the origin
stabilizer \(G^0\) covers the scalar with \(P^0\)
transitive in each exact fiber. By (R) and (Q1) the
whole set of \(w\)-values of an individual generator
lies in an \(E\)-space \(W\) of dimension \(r\le a\).

At count \(j\), every elementary layer of \(D_P\) has factors
of permutation type with at most \(j+1\) actual vectors or
covectors by Lemma~\ref{short:actual-cut-permutation-type},
applied along the elementary fiber tower and its thin
coefficient. This uses the stabilizers, without splitting
original rows into marginals. Taking endomorphisms under
conjugation doubles this type bound to \(2j+2\): permutation
modules are self-dual and the tensor with a dual adds the
two bounded tuple lengths.

Here is the private induction with explicit uniform
constants. Set \(d_0=1\), \(s=4j+7\), \(h=s(q-1)\),
\(\nu=q(d_{j-1}+1)\), and
\[
 d_j=a+\nu+s\big((a+1)q^s h+(s+2)\nu+2\big)+10 .
\tag{Q2}
\]
On coinvariants work with scalar operators. Telescope
a product of \(d_j\) disjoint cycle differences into
products of differences of \(1+u_i f_i\). The rows are
independent across the disjoint blocks and
\(f_i(u_l)=0\) for every pair; prefixes from different
blocks commute past the other differences. Put at most
\(r\) factors on the left and keep the rows independent
modulo \(W\) in a common row space \(V_0\). Scalar
operators placed on the left need not commute with
later replacements.

Suppose \(\nu\) differences with rows in \(V_0\) and
forms annihilating \(V_0\) restrict on \(W\) to forms
in one \(E\)-line (including all zero). Their product
kills the generator's class. Indeed split the rows by
adding independent dummy rows modulo \(W+V_0\)
annihilated by the entering forms. All shears within
this list commute. Next telescope the forms by adding
independent dummy forms annihilating \(W\) and the
new rows, independent modulo the old forms. Every
expanded list has independent rows modulo \(W\),
independent forms, and the same restriction bound.
Complete to disjoint paired planes and then five-axis
blocks, with all auxiliary covectors zero on \(W\):
the row vectors are independent off \(W\), so their
dual mates can be chosen there; the prescribed forms
have rank at most one on \(W\), so choose the dual
mates to the remaining vectors off these forms.
Consequently the chosen block projections of \(W\)
have joint rank at most one. Gather into \(q\) disjoint
blocks with \(d_{j-1}+1\) differences each, filling
with axes whose duals vanish on \(W\) to relative
rank at least \(1/(3q)\). All these choices fit with
the reserves below.

At most \(q\) distinct joint projections occur. Assign
each to a separate block. A \emph{single genuine}
translation in \(P\), unchanged in coinvariants,
cancels the assigned value on each block simultaneously.
The row now has support on the union of the loci where
a designated block projection is zero. Filter by
successive unions and use (Q1). On increment \(i\),
for the \(i\)-th block scalar in \(G^0\), the first
coordinate is fixed and the genuine subsequent grades
lose at least one moving copy: \(P^0\) is transitive
on its exact fibers, and the inherited graded action
off the block has only stationary components.
Use (R) on that actual restriction and its kernel
images. The \(i\)-th block operator kills that increment
by induction. To pass from cycles to the indicated
transvections, the difference of any element of a
five-axis group lies in the two-sided ideal of one
cycle difference: its normal closure is the whole
perfect simple-central group. Different blocks commute.
Apply the block operators in reverse increment order;
they preserve the filtration and kill its successive
increments. This proves the test integrally.

Split each remaining form along
\(V_0^\perp\to W^*\) (surjective since \(V_0\cap W=0\))
using an \(E\)-linear section \(A\) of dimension \(r\).
Any branch with \(\nu\) complementary factors kills
the generator by the one-line test. The other branches
have at least \(d_j-a-\nu+1\) differences in the actual
abelian shear \(V_0\otimes_E A\).
On an elementary coefficient layer \(M\), the
translation-stable matrix coefficient functions of
this shear form a quotient of \(M^*\otimes M\) for the
supported row scalar: translation of a coefficient
\(u\mapsto\lambda(uv)\) multiplies one of its two arguments
by a genuine shear, and row conjugation transports both arguments.
The row group fixes every form in \(A\subset V_0^\perp\), so
its action on this genuine shear array is a single natural row
action (after the stated duality if needed). The input coefficient
type is therefore \((2j+2,0)\), as above: its tuple entries may
have both signs, but there is only one shear variance and no
extra tensor slots for the rectangle test. Apply the one-block
rectangle of Section~\ref{short:broad-array}, then its row norm
identity (B2), with the permissible tuple bound \(s-2\). On any \(s\)-space \(B\le A\),
\[
           \left(\prod_{\ell\in\mathbb P_E(B)}
                            I_\ell^{h}\right)M=0,
\tag{Q3}
\]
where \(I_\ell\) is generated by the actual differences
with form on \(\ell\). Here \(h=s(q-1)\) uses the
one-sign norm argument: one of every nonzero column
in \(B\) gives a genuine additive norm along a common
row and \(s\) copies either give zero (dependent rows)
or the full killed rectangle. There is no use of a
\((q-1)\)-st power of an individual prime direction.

For each surviving branch build a coordinate \(i\)-space
in \(A\) containing \(h\) retained factors on every
one of its lines. For each original basis vector
\(\lambda\) outside it request \(h\) copies on every
line through \(\lambda+w\) with \(w\) in that space.
If all requests of some \(\lambda\) are met, adjoin it.
Otherwise a deficient representative for each outside
basis vector together with the original \(i\) inside
vectors is another basis of \(A\). Expand the next
difference on this basis by the additive telescope,
moving its nonzero scalar into the row. It fills a
request or uses one of the \(i\) fixed directions;
\(\nu\) occurrences on one of those kill by the one-line
test. Thus at most \((r-i)q^i h+i\nu+1\) factors
per stage suffice, without disturbing earlier requests.
At \(i=s\) use (Q3); if \(i=r<s\), another
\(r\nu+1\) factors suffice by exhaustion in the original
basis. If \(r=0\) the first test already suffices.
Formula (Q2) bounds the sum.

Apply this field calculation to the original \(p^u z\)
on every elementary layer; the coprime projectors transfer
it to the integral group. With initial absolute rank
floor \(D_0\) a sufficient reserve is
\[
 N_0=D_0+100,\qquad
 N_j=6qN_{j-1}+200q(1+a+d_j).
\]
It leaves the indicated relative block ranks and the
linear dummy/completion space in each invocation.
In (Q2) the coefficient of \(d_{j-1}\) is
\(O(q(j+2)^2)\); the term with \(q^s\) is additive
and bounded by \(O((j+2)^2q^{4j+9}(1+a))\).
Hence through moving count \(m\),
\[
             d_m\le F(1+a),\quad
 N_m\le F(1+a+D_0),\quad
 \log_2 F=O((m+1)\log(2q(m+2))).
\tag{Q4}
\]
For the first bound, expand (Q2) along the moving counts.
Each summand has at most one additive term, followed by at
most \(m\) factors polynomial in \(q\) and \(m+2\). For the
second, substitute this width estimate in the recurrence
for the ambient rank. The extra factors are again polynomial
per step. Taking logarithms gives the third estimate, since
the logarithm of the largest additive coefficient is already
linear in \(m+1\) times the logarithm of \(2q(m+2)\).
Use the hereditary row bound on the relative
restrictions in this estimate, not a fresh division by
the rank of each smaller block.

\subsection{Aligning coordinates and bounding width modulo the stars}

We record why alignment is linear rather than multiplying
a mark by its width. On an ordinary scalar quotient of
width \(d\), the endomorphism module has width \(2d\):
for a commuting cycle family, a cycle trivial on the
two chosen source/target components is trivial on maps
between them. In an abelian shear group with independent
row vectors \(u_i\) and forms in the opposite fixed block,
choose disjoint supported cycles \(t_i\) and \(v_i\)
in their planes with \(t_i v_i-v_i=u_i\). For
\(2d+1\) such rows, applying their conjugation differences
to the operator of the sum of the shifts
\(v_i\otimes\lambda_i\) gives the product of the shift
differences with rows \(u_i\), times an invertible
common shift. It is zero. An arbitrary row list is
reduced to independent ones by splitting each row with
a dummy independent modulo the original rows. Only
\(O(d+1)\) spare axes outside the fixed column block
are needed. The same proof works in the other variance.

On a mark of total size \(b\) first choose pivot rows
in the primal matrix. Each nonzero off-pivot row is
cleared by a shear with that row as output and covector
on the pivots; these commute and affect dual lists only
on the pivots. Expand a zero product of \(2d+1\)
differences; all nonidentity terms use fewer primal
rows. Reduce until at most \(2d\) excess rows remain.
Keep this primal support fixed, and repeat dually off
it, using a spanning pivot list of the remaining dual
columns. This adds at most \(2d\) excess dual axes,
so coordinate marks of size \(b+4d\) suffice when the
reserve is available (otherwise take the full frame).
For subgroups attached monotonically to marks this
gives generation on the kernel coinvariants, hence on
the group: their sum is kernel-invariant, and
any nonzero finite \(p\)-primary quotient of a
\(p\)-group has nonzero coinvariants (reduce modulo \(p\)
and take a fixed vector on the dual). Thus no field
division or arbitrary lift of a mod-\(p\) relation occurs.

\paragraph{Positions and their prescribed observations.}
Keep the measured position set \(I\) and the original row group \(D\).
Let \(\mathcal X\to I\) be the transported family of the original
pins used for the star sum; write \(x(\xi)\) for the bare anchor of
\(\xi\) and \(\mathcal B_\xi\subseteq I\) for its original star.
The family contains a pin over each bare position. A pin is the
existing addressed comparison with its carried maps, not one
additional row position. Transport carries \(\mathcal B_\xi\) to
\(\mathcal B_{g\xi}\), and repeated descriptions of the same comparison
only repeat the same summand. Put
\[
 M=D\big/\sum_{\xi\in\mathcal X}D[\mathcal B_\xi].
\]
Use the following two conditions on the whole measured cover:
\begin{equation}\tag{Q5}
 G_\xi\twoheadrightarrow S,qquad
 y\notin\mathcal B_\xi\ \Longrightarrow\
             G_\xi\cap G_y\twoheadrightarrow S.
\end{equation}
There is no assumption that the bare stabilizer \(G_{x(\xi)}\)
fixes \(\xi\) or preserves its particular star.

At the original augmented comparison these are conditions on
\(G=C^+L/A\), with the original \(D=D'\) and the stars
\(\mathcal B_\xi=J_x^+\) belonging to the transported decorated
pins of Sections~\ref{short:field-observation-tower}
and~\ref{short:prime-return-actual}. The singleton argument
gives a scalar-surjective stabilizer of the \emph{whole} measured
pin in \(\Pi^+L\); for a pair it gives the same surjection while
fixing the indicated second bare position (in fact it fixes that
one's actual decoration too).
For passage through Hall, the decorations here are exactly the
measured whole stationary maps, the stipulated opposite linear
readings and the addressed paths of that argument. They are fixed
by \(A\) in the stated prefix order: a stationary whole-map reading
determines the entire corresponding map, so the singleton correction
puts the image of the prefix-fixing \(p'\)-group in the correcting
\(p\)-image on this reading; at a defining affine child the action
at top and parent identity is by \(p\)-translations, and the opposite
linear reading is determined by the fixed top and path. After that
linear reading the opposite translation of a correcting \(p\)-automorphism
is trivial. Top-only qualifiers are already fixed. This is only the
measured decoration, not an assertion on arbitrary older private
maps. For \(l\in L\), both a tested tuple of these readings and its
\(l\)-image are \(A\)-fixed; thus the nonempty \(\Pi^+\)-coset of
singleton or simultaneous pair corrections is \(A\)-invariant.
The coprime fixed-coset argument gives a representative in \(C^+\).
This proves both surjections in (Q5) on \(G\).
Its full scalar kernel \(P\) is the product of the image of
\(C^+\) and the image of the \(p\)-factor of \(\ker(L\to S)\).
The former is normalized by \(L\), so \(P\) is a \(p\)-group;
it need not equal the image of \(C^+\), since the downstairs
\GroupClass{} lift may already have a nontrivial \(p\)-kernel over
\(S\). Use this actual \(P\) for the orbit grades. On measured
bare positions \(L\) preserves the individual \(\Pi^+\)-orbits
and \(C^+\) has their action, so the bare \(P\)-orbit still lies
in the old \(T^+\)-orbit. The same coefficient action
and (L3) give the measured \(D'\). The set of
stars is the original transported star sum, evaluated at the original step by
the \(T^+\) orbit-size ratio; this argument neither adds pin
variants to the solver nor recomputes a star in a subgroup.

\paragraph{Induction on the selected bare orbit.}
Filter \(M\) by orbit support as before. An increment is an image
\(M_Z\) of \(D[Z]\), killing the rows off a selected last bare
orbit \(Y\subseteq Z\) and all rows supported in any one original
star. In a relative comparison use an actual \(H\) over its
supported scalar \(S_H\). Only require (Q5) for pins above \(Y\)
and the second positions in \(Z\) outside the indicated star,
with the stabilizers taken in \(H\). The singleton condition
implies that the selected bare positions remain stationary.
Other positions in \(Z\) need not be stationary. If the selected
positions split, filter their kernel orbits, leaving the
other positions available. At a leading stationary alphabet pass
to its kernel. The image on that alphabet is a \(p\)-group
(a fixed canonical direction with kernel translation);
the stable terms of the derived series of the preceding singleton and pair
stabilizers therefore fix it, still surjecting onto \(S_H\).
In particular the new kernel orbits in \(Y\) are invariant,
and the other positions of \(Z\) remain available.
At count zero the perfect group fixes the selected positions;
projection to them, and thin coefficients, give width at most one.

In a moving step use the first affine coordinate \(w\)
on \(Y\). Write \(H^0\) for its origin stabilizer and \(P^0\)
for its kernel over \(S_H\). Choose \(x\in Y\) with \(w(x)=0\)
and an original pin \(\xi\) above \(x\). Then
\(H_\xi\le H^0\) and \(H_\xi\twoheadrightarrow S_H\).
The set \(Z-\mathcal B_\xi\) is invariant under \(H_\xi\);
by the maintained pair condition every position there is
stationary for \(H_\xi\). Its actual bare orbit and coefficient
grades inherit thinness from the original measured cover.
Use the projection of \(D[Z]\) to this complement.
Its kernel is \(D[Z\cap\mathcal B_\xi]\), killed in the
increment, so the projection maps onto \(M_Z\) with the
\(H_\xi\)-action. Its coinvariants over the kernel of \(H_\xi\)
therefore surject onto \((M_Z)_{P^0}\) as scalar modules.
The support/projection identity (Q1) supplies the hereditary
row condition for this projection. Apply the completed private
theorem here, not the pair induction. The subgroup fixes an actual
pin but has lost \emph{no} scalar rank at this step.

By (R) in \(H^0\), the images of the rows whose \(w\)-values on
\(Y\) lie in one space of rank \(a\) generate \(M_Z\);
all of \(Z-Y\) remains allowed. Use alignment on \((M_Z)_{P^0}\)
and its original preimage to choose coordinate spaces
\(C\) of rank at most \(a+4d_{m_0}\) in the basis of the present
cycle test. Fix one such summand. Set \(Y_C=Y\cap w^{-1}(C)\),
keep \(Z-Y\), and put
\(H_C=H^0\cap\pi^{-1}(S_C)\), where \(S_C\le S_H\) is the
complementary scalar fixing \(C\) pointwise. For
\(x\in Y_C\), any original pin \(\xi\) above \(x\), and a prescribed
\(s\in S_C\), the old singleton lift fixing \(\xi\), or the
old joint lift fixing \(\xi,y\) when \(y\notin\mathcal B_\xi\),
belongs to \(H_C\). Indeed it fixes \(x\), so its affine
translation is \(w(x)-s w(x)=0\). This also holds in the dual
variance. This proves both inductive conditions in the
subgroup, using the same pins and old stars. It would not follow
by simply intersecting their stabilizers with an arbitrary
subgroup covering the scalar.

The kernel of \(H_C\) is still \(P^0\), transitive in each exact
first-coordinate fiber of the old orbit. The relative-grade
calculation in Section~\ref{short:relative-grade-actual-mark},
on these old orbits and the first translation kernel,
proves strict loss of that coordinate without any increase in later
grades. The same two quotient-kernel conditions hold
on the support restriction. Induct on the selected bare moving
count there. Only cycles meeting the coordinate support \(C\)
are omitted, at most \(\dim C\) of them. The remaining commuting
cycle lifts in \(H^0\) lie jointly in \(H_C\); their differences
kill this summand within the inductive allowance, regardless of
whether the other cycles preserve it. Changing a full commuting
lift at the earlier scalar uses coprime conjugacy on the whole
module. Thus the argument proves the width on the original sum
of coordinate summands and then on the original orbit filtration.

\paragraph{Scope and cost.}
Let \(m_0\) bound \emph{every bare measured orbit} at the whole
cover, including the unselected orbits used in a private call.
The private bound \(d_{m_0}\) from (Q4) works for all these
stationary restrictions by inheritance. A stationary prefix or
choosing a real pin loses no rank; at the strict moving-count
steps the only new omitted axes are the same at most
\(a+4d_{m_0}\) coordinate axes, with the same linear alignment
spare. Thus \(W_0=1\), \(W_j\le W_{j-1}+a+4d_{m_0}+O(1)\).
The sufficient reserve is
\(N_{m_0}+O((m_0+1)(1+a+d_{m_0}))\); the pre-existing
heading costs its rank once. No bound on the number of map
values or on the orbit of a decorated pin is used. The
complement \(Z-\mathcal B_\xi\) deletes exactly the old star
positions in that support; it adds no positions, and no new
individual orbit bound is inferred by measuring a decorated
orbit. All pin choices in this proof are existential within the
given original incidence; the implementation is unchanged.

For (R) use the genuine working subgroup \(H_1\le H\)
above the prescribed supported scalar and its raw \(CH_1\)
presentation before restricting final row support. That theorem
supplies stabilizers inside the chosen subgroup, in particular when
it is a pin stabilizer. It is not a license to replace the
whole measured cover by \(CH_1\) in (Q5). The old star quotient
survives a later ordinary comparison on its same literal envelope
as in Section~\ref{short:prime-return-actual}: pair coverage
there is obtained first on the full preimage of the true
later field image, with old stars unchanged, and the width
then passes by the paired prime lift. An arbitrary
later true subgroup is not asserted to retain the original
pair-stabilizer property.

\subsection{Rows on the first lists at a fixed vertex}
\label{short:q-germ-interface}
This section concerns the retained full-field source.
The signs, paired frames and names are those of
Section~\ref{short:q-starts}; the row groups and their
positions are unchanged. In particular the first-list
calculation below is not the physical pair test
of Section~\ref{short:q-private-width}.

\paragraph{Order and one anchor.}
Use the notation \(K[X]\) of Section~\ref{short:obstruction}.
At a full frame \(X\), suppose the mark of \(y\) lies in \(X\)
and its stabilizer in \(K[X]\) covers the complementary scalar.
Write \(L_y(X)\) for the stable term of the derived series of
that stabilizer. It is an occurrence by thinness
and the genuine cut criterion. At an active position
it contains \(A_x\). Perfect restriction gives
\(L_y(X)[Y]=L_y(Y)\), with the same moving count.
Order labels by reverse subgroup inclusion. Among labels
with a common pointing, a join under a surviving upper
is the terminal of the intersection.

Ordinary restriction reflects order among labels at \(X\)
containing a common scalar-surjective perfect group \(A\):
for each such \(L\), \(L=\langle A,L[Y]\rangle\).
Indeed move the added frame by \(A\) to a disjoint
paired copy; the two restricted kernels generate the
full one by the ordinary square, and the two scalar
images generate by elementary matrices. Moreover
restriction gives the \emph{whole} predecessor interval
of any occurrence, not just the originally pointed
predecessors: descend a chain of cuts from above by
the mixed square, paired with zero on that occurrence,
one cut at a time; the forced origin then agrees on
the smaller scalar, and order reflection gives uniqueness.
In particular predecessor labels of an old position
are not created by extension to a larger frame.

A germ is equality after a bounded common full
enlargement. To retain an already possible inclusion
\(L'[Y]\le L[Y]\) over any new common frame, read the
cuts of \(L\) one at a time. Their names on \(L'\)
are coboundaries by ordinary injectivity. The difference
between its forced and the designated origin fits on
one paired axis; adjoin it and take the ordinary
terminal. Static homomorphisms from a perfect group
vanish. Thus at most the count of \(L\) additional
axes are needed after any common frame; transitivity
uses one further common enlargement and this same
compression. Two labels at the same frame and with
common pointing compare as germs exactly when they
compare literally. This applies also to transports:
two translated compatible labels have the translated
pointing, so they cannot acquire a new predecessor when
the frame changes.

Within the fixed initial-count term of the actual
cochains, horizontal incidence preserves the first
germ. Work one piece at a time. Choose one representative
\(E_C\) of this germ. For every incoming vertex take
a common correction frame with \(C\), plus the at most
\(m\) origin axes. Over a face use the sum of the
two signed lists of its vertex corrections; put the
carrier above its last vertex, imposing that whole
partial mark. On subdivision use the carrier of the
smallest face; face carriers refine it, and it contains
the last vertex's own correction. The genuine integral
partial-completion and interval result therefore fills
the carrier chains and the comparison to the original
(cone at its last vertex), in rank and reserve
\(O((j+1)(1+R+m))\) through order \(j\) and entering
rank \(R\). Use the same chain map and homotopy on all
cochain rows, transporting the coefficient by incidence.
The label is now literally \(E_C[X]\) in the single
relative source over \(C\) in \(E_C\). No globally
equivariant choice of representatives is needed.

\paragraph{First-list coreflection and the two denominators.}
Write \(N^\pm(D)=H^1(D,V^\pm)\) for the two spaces of names on the
indicated complementary scalar (continuous cohomology if a profinite
host is used), as in Section~\ref{short:q-name-squares}.
Here \(N(D)\) is their signed pair, not a group normalizer.
At a pointed vertex of this piece the intrinsic first
list of a strict refinement \(L\) of \(E_X=E_C[X]\) is
\(T=\ker(N(E_X)\to N(L))\). Its simultaneous zero
terminal, with the origins fixed by the pointing,
contains \(L\) and has exactly this kernel of names.
This is a monotone retraction below each refinement,
identity on simultaneous first lists; the ordinary
pullback preserves it on whole predecessor intervals.
On a flag pull back a cochain by this retraction
and use the last coefficient incidence. The alternating
prism inserting the comparable pair \(h(L_i)\le L_i\)
gives a homotopy to the identity, including the
augmentation; degenerate flags are zero in normalized
cochains. Thus restriction to first lists is a natural
quasi-isomorphism also with the covariant quotient
coefficients: extension by zero at new flags commutes
with it by the whole-interval assertion. Take vertical
cohomology first to use it for horizontal total cycles.
Higher varying flags are not fixed copy indices.

Let \(\widehat J_E\) consist of \emph{all} old positions
whose germs carry \(E\), including inactive ones.
The denominator of an original coefficient is
\(\operatorname{pr}_{\widehat J_E}D_X\), projected
from the whole original row group on the actual star.
Let \(J\) consist of the literal
\(L_y(X)\le E_X\) and
\(D'=(\operatorname{pr}_{\widehat J_E}D_X)[J]\).
These are invariant under \(E_X\), and each literal
stabilizer is its original \(L_y(X)\). Set
\(A_y=\ker (N(E_X)\to N(L_y(X)))\) and
\(Z_T=\{y\in J:T\le A_y\}\).
Two origins for the same first list agree after adding
one axis per basis name; distinct lists still differ by
injectivity. Thus \(Z_T=J\cap\widehat J_{E(T)}\) for
its germ \(E(T)\), even at an inactive literal position
which need not share \(A_x\). Every active position
carrying \(E\) is literal by order reflection at
the common pointing. On the literal diagram use
\(M_J[Z_T]/\operatorname{pr}_{Z_T}D'\), with its active
image as the source of the map to the original
coefficient. The map is onto the original first-list
cochains. In fact each lift of a \(D'\)-row is zero
on \(\widehat J_E\setminus J\) and hence projects
on \(\widehat J_{E(T)}\) exactly as on \(Z_T\).
This proves the denominator implication, not equality.
Old literal positions and their first lists persist
under incidence, and zero-extended lifts remain zero
on the omitted original positions. Hence no new flag
sees a spurious old component.

All CR operations here take the fixed inner-invariant $T$-flag
indices at the same original position. Their exact local subgroup
and output-map rule is \eqref{eq:s1} of Section~\ref{short:rows}; it does not
apply to equations that couple distinct positions or move indices.

\subsection{Width after activating the first lists}
\label{short:q-first-line-width}

Use one true headed source and its single supported field chart. Work
with the literal set $J$ and its denominator $D'$ of \textup{(6)};
in particular $D'$ is the support restriction of the projection on
$\widehat J_E$, not the unrestricted projection on $J$. Set $F=E_X$,
$P=\ker(F\to S)$, where $S$ is the whole supported special linear
scalar. For $y\in J$ write $F_y=\operatorname{Stab}_F(y)$ and
$L_y=(F_y)^\infty$ for its actual stable term of the derived series. Put
$A_y=\ker(N(F)\to N(L_y))$ for its two signed first lists.
We use the already established termwise \textup{(R)}/CR at the current
count on actual inherited supported subgroups, on fixed indices,
including support restrictions and positionwise images. This is the
row theorem supplied from strictly smaller locality by \textup{(2)};
no locality at the current count is used below. Write $a$ for its
termwise signed size (at most twice its paired rank) and $D_0$ for
its uniform relative ambient floor.
Use the private bound \textup{(Q4)}, not the physical pair condition.
The counts are those on the whole original row domain, including
the inactive coordinates needed to lift a supported denominator.

\paragraph{True zero subgroups and their fibers.}
The names in $A_y$ are exactly the names whose restrictions to
$P_y=P\cap F_y$ vanish. In one direction, any such crossing descends
on $F_y$ to the full scalar and is a coboundary by stable $H^1$.
In the other direction, normalize its representative to vanish on
$L_y$. For $b\in P_y$, $l\in L_y$ normality gives
$0=\lambda(blb^{-1})=(1-\pi(l))\lambda(b)$, hence $\lambda(b)=0$.
For each finite signed list $T\le N(F)$ the joint affine
image on $P$ is the full sum of its copies of $V^+,V^-$. Indeed,
a proper image of a semisimple sum would give a nonzero name in
their span annihilating $P$. The image of $P_y$ in this sum is
exactly the annihilator of $T\cap A_y$: it is invariant under the
full scalar of $F_y$, so the same multiplicity-space argument
applies to its annihilator. These are joint images, not separate
liftability of the slots. In particular $\dim A_y$ is bounded by the
moving count on $P/P_y$, by taking the quotient grades of its
relative series. If $A_y=0$, then $L_y=F$ by the
first-cut criterion; in this case the position is already fixed.

Choose one cocycle representative per basis name, in each sign.
The forced origins on $A_y$ define $w_y\in\operatorname{Hom}_E(A_y,V^+\oplus V^-)$,
interpreted sign by sign. On real positions these are affine readings:
$w_{gy}=\pi(g)w_y+\lambda(g)|_{A_y}$. The $A_y$'s themselves are
unchanged by inner transport. For a signed sublist $T$ put
$G_T^0=\{g\in F:\lambda(g)|_T=0\}$ and $P_T=G_T^0\cap P$.
This zero subgroup covers $S$. On each old orbit $Y_i$
its kernel has precisely the fibers of $w_y|_{T\cap A_i}$ as its
orbits. An element of \(P\) taking one point of a fiber to another has displacement
on $T$ in the actual image of $P_y$, and one correction in that
same stabilizer takes it to $P_T$. Likewise, whenever a prescribed
scalar fixes $w_y|_{T\cap A_i}$, an actual lift fixing $y$ can be
corrected by $P_y$ into $G_T^0$. The same facts hold after genuine
ordinary restriction, with the projected origin and its actual
restricted kernel on the same field chart.

\paragraph{Activation and the new vanishing lists.}
Here is the precise comparison used below. Work first at one scalar
and with a common compatible choice of zero origins. Suppose $R$
is a signed subspace of original names containing the lists $A_i$
under consideration. Let $F(T)=(G_T^0)^\infty$ and $F_*=F(R)$.
For $L=L_y$ after alignment, the stable term of its point stabilizer in $F_*$ is
$L_*=(L\cap F_*)^\infty$. Then
\begin{align*}
 \ker(N(F_*)\to N(L_*))&\subseteq
      \operatorname{im}(N(F(A_y))\to N(F_*)),\\
 \bigcap_i\operatorname{im}(N(F(A_i))\to N(F_*))&=
      \operatorname{im}(N(F(\bigcap_i A_i))\to N(F_*)).
\end{align*}
For the first inclusion follow a finite true cut path from
$F(A_y)$ to $L$. The residual names $R/A_y$ inject on $L$ and on
each intermediate terminal. Consequently they are jointly
independent of each next cut name on its parent. Intersect
each parent and child with their zero conditions and take the
stable terms of the derived series. These are the simultaneous zero groups:
a perfect subgroup satisfying the zeros is contained in the
appropriate terminal before intersection, and hence also after it.
The affine pullback of Section~\ref{short:q-name-squares} applies
to each independent cut and residual list with their common
origins. Paste backwards a name on the zero side vanishing on
$L_*$ with the zero name on the next unactivated child. It lifts
on the preceding zero side and still vanishes on that child.
Iteration gives a name on $F(A_y)$, vanishing on $L$, with exactly
the given restriction on $F_*$. No splitting of a p-cover is used.

For the second equality it suffices to merge two lists $A,B$.
Two names with the same image on $F_*$ differ on $F(A+B)$ by a
name killed by $R$. By the affine restriction-kernel calculation
on the joint quotient, this discrepancy is a combination
of residual names $R/(A+B)$ and therefore comes from $F$. Subtract
it from one lift. The overlapping-list image statement in
Section~\ref{short:q-name-squares} now pastes the two agreeing
names to $F(A\cap B)$. This gives the equality by induction. It
also proves it for a finite family of distinct lists regardless of
the number of occupied sites.

When an ordinary complete frame $C$ was first imposed, the
vanishing lists for $F[C]$ and $L_y[C]$ are exactly the restrictions
of the old lists. For the converse to obvious restriction, apply
the ordinary/cut pullback successively up the path from
$L_y$ to $F$, always pasting with zero on the unprojected child.
This lifts a vanishing name to one of the old names; ordinary
injectivity preserves intersections. For $w_y$ in the fixed
coordinate support $C$, the projected origins on $A_y$ are zero;
the unprojected fixed displacements on $C$ vanish by perfection.
Thus $L_y[C]$ lies in the required common $A_y$-zero group. The
simultaneous $R$-zero terminal after this ordinary restriction
lies in the original $G_R^0$, again by perfection on the fixed
coordinates. It covers the complementary scalar, its
retained $L_*$'s cover it by the kernel correction above,
and their first lists are the kernels in the preceding display.

These arguments can be made on finite observations: take all
first lists for the finite position table, their span $R$, and
the finitely many cut paths and names occurring in a comparison.
If using the optional profinite host, use the observation and
stabilizing-image conventions of Section~\ref{short:q-starts}
for those finite data. Only the span of the relevant first lists
is activated; no enumeration of all names or possible origins is
needed for the algorithm or charged here.

\paragraph{Width of the support quotient.}
Let $D$ be any of the allowed fixed-index row groups, on a finite
set of genuine positions with these same first lists, and take
an invariant quotient $M$ of $D$ killing every $D[Z_\ell]$ for
$Z_\ell=\{y:\ell\le A_y\}$ and any genuine signed line $\ell$.
We bound its disjoint-coprime-cycle width by induction on the
maximum actual moving count $j$. All row constraints are still
at individual positions, with the original raw preimages.
Filter $M$ by the sums of the images of rows supported on at
most $v$ genuine $P$-orbits. An increment is a sum of quotients
$Q$ of supported groups, one per fixed set of $v$ old orbits,
killing every row missing any one of those orbits. Each orbit is
$F$-invariant because its point stabilizer covers $S$. If the
intersection of the corresponding $A_i$ is nonzero, a whole row
in that group lies in one $Z_\ell$ and $Q=0$. Thus assume their
intersection zero. Exact coprime nonfixed projectors take a
maximum over the increments, even for finite $p$-primary values.
When $j=0$ the positions are fixed by the perfect group and the
coefficients thin, giving width at most one.

For any $T\le R$ let $W(T)$ bound the width of $Q_{P_T}$ on the
scalar of $G_T^0$. At $T=0$ use \textup{(Q4)}: this
quotient is a quotient of the coinvariants of the old supported
row group. Otherwise choose $i$ with $J_0=T\cap A_i<T$, possible
because the intersection is zero. Suppose the bound for $J_0$
known. In $G_{J_0}^0$ the termwise row theorem puts all readings
$w_y|_{J_0}$ on orbit $i$ of one row in one paired mark of signed
size at most $a$: the one subgroup fixing the row fixes the readings, and
there is no affine translation on these names in its group.
The coordinate alignment lemma of Section~\ref{short:q-private-width}
on $Q_{P_{J_0}}$ replaces these marks by coordinate marks $C$ of
rank at most $a+4W(J_0)$. For each mark take the supported
row group defined by zero tests outside the allowed fiber locus
on orbit $i$, leaving every other orbit intact. These groups are
$P_{J_0}$-invariant. Their images generate $Q$ itself by finite
$p$-Nakayama (a nonzero $p$-primary quotient of a $p$-group has
nonzero coinvariants). In particular their images generate the
further quotient $Q_{P_T}$, without treating $P_T$ and $P_{J_0}$
as the same kernel.

On one such support project to the allowed part of orbit $i$.
It maps onto that support's image in $Q$: the kernel consists
of rows missing orbit $i$, which are already zero. Keep the
other orbit operands when lifting this projection. For the
complementary scalar off $C$ in $G_T^0$, the positions in this
projection are stationary, by the point correction for
$T\cap A_i=J_0$, whose whole readings now lie in $C$. Their
relative number of moving constituents is at most $j$ by equivariant refinement on
the same real $p$-orbit, and thin coefficients are inherited.
Its kernel is the actual $P_T$. Thus \textup{(Q4)} bounds the
width of its coinvariants, and hence of its image in $Q_{P_T}$.
For each fixed disjoint cycle family at most $\dim C$ cycles
meet this coordinate support; all other lifted cycles belong to
that same full scalar preimage. They preserve the supported
projection. The unused operators commute and can be applied
last. This proves
\[
   W(T)\le a+4W(J_0)+d_j+O(1),
\]
where $d_j$ is the private width of \textup{(Q4)} (at the same
uniform relative floor). Its fractional reserve is relative to
the support entering that private invocation. Different
$T$'s and coordinate supports do not nest these invocations.
After the first step each $J_0$ has
dimension at most $j$. Hence $W(R)=O(4^{j+1}(1+a+d_j))$ with
the same coordinate-spare bound, independent of $\dim R$.

Now use \textup{(R)} inside the same actual $G_R^0$ on the
whole supported row group. Each row term has one fixing subgroup, so all
its $w_y|_{A_y}$ simultaneously lie on one paired mark of signed
size at most $a$, across different old orbits and different names.
Alignment on $Q_{P_R}$ and the same invariant-sum argument
generate $Q$ by actual coordinate-supported images with
$\dim C\le a+4W(R)$. For one such $C$ use the complementary
scalar and its perfect $R$-zero terminal $F_*$ above. In the
old orbit of each retained position a quotient of the
kernel orbit has moving part $\operatorname{Hom}_E(A_y,V^+\oplus V^-)$,
by the joint name image at its real point stabilizer. Fixing it
deletes its $\dim A_y$ moving constituents in the relative series:
refine first through the subgroup $P_R P_y$ before and after
ordinary restriction, then use the equivariant relative-grade
comparison. No new moving constituent is added by passing to the terminal.
Every positive-count position loses at least one by the first-cut
criterion, while the zero-count positions stay zero.

Filter the coordinate-supported image again by subsets of the
new actual kernel orbits. Each nonzero increment meets every old
orbit, because otherwise it is already zero in $Q$. The two
activation identities show that the intersection of the new
vanishing lists of its orbits is zero. Indeed choose a represented
position from each old orbit. A common new vanishing class, by
the intersection identity and the zero intersection of the old
lists, is the restriction of some $z\in N(F[C])$. At any one
represented $y$, the restriction of $z$ on $L_y[C]$ dies on
$L_*$. Its kernel of restriction is exactly its residual
activated-name space by the joint affine quotient of
$L_y[C]$. Thus subtract an actual restricted $R$-name from $z$ to
make it vanish on $L_y[C]$. The difference is in the restricted
$A_y\le R$, so $z$ was already an activated name and its class
on $F_*$ is zero. We need not claim that every name on $F[C]$
comes from $F$.

In particular every row on one new line locus dies in each
surviving increment: if it met every old orbit its common
nonzero line would contradict the preceding conclusion. Apply
the induction hypothesis at count at most $j-1$ on precisely
these new supported subquotients, still fixed-index row images.
This is the count of the retained output positions for
width. Hereditary row generation at the original allowance
continues to hold on their entire preimages by the same local
zero tests, even at a position projected away in this quotient.
Real coprime kernel conjugacy in the full $G_R^0$ preimage of
the complementary scalar compares its cycle lifts with those
in $F_*$; conjugation by the kernel preserves the entire
coordinate row support. For a fixed test omit only the cycles
meeting $C$, then apply the lower-count bound to the others.
Ranks of the coordinate supports and exterior spares are
additive at these strict drops. Thus the width and sufficient
relative floor have bounds respectively
\[
  2^{O((j+1)\log(2q(j+2)))}(1+a),\qquad
  2^{O((j+1)\log(2q(j+2)))}(1+a+D_0).
\]
Indeed the induction adds $O(4^{j+1}(1+a+d_j))$ to width and
that many axes and the separate private reserve to room; the
entire sums have the displayed multiplier by \textup{(Q4)}.
Take the ambient margin once larger than the sum of the cuts,
so every supported subcall has the prescribed scalar room and
no repeated multiplicative loss of its ambient fraction.
All orbit-set filtrations, line choices and supported tests here
are proof decompositions, not extra visits.

\paragraph{Cohomology for the full system of relations.}
For clarity the preceding bound is applied to an allowed row
group as follows. On the augmented first-list poset put
$\mathcal R(T)=\bigoplus_{Z_T}R_y$, $\mathcal C(T)=\operatorname{pr}_{Z_T} D'$
and $\mathcal K(T)=D'[J\setminus Z_T]$. Use a finite full name
span containing every contributing list; expanding past it
adds no nonzero $B$, $\mathcal R$ or $\mathcal C$ coefficients.
The cochains of $\mathcal R$ contract positionwise at $A_y$,
except at $A_y=0$, where the residual coefficient is thin.
The constant augmented cochains of $D'$ contract at the full
list. The two exact termwise sequences
\[
  0\to\mathcal C\to\mathcal R\to B\to0,
  \qquad 0\to\mathcal K\to D'\to\mathcal C\to0
\]
therefore reduce the nonthin contributions to subquotients of
cohomology of $\mathcal K$. If the full name span is zero the
literal coefficient is already a quotient on fixed positions.
In any degree its cocycle group is an allowed row group:
use one fixed copy of the real $D_X$ per flag, keep the zeros
on $(\widehat J_E\setminus J)\cup Z_{T_\sigma}$ in the copy ending
at $T_\sigma$, and leave entries outside $\widehat J_E$ unprescribed.
Impose the cocycle equations on the projections to $J$, at each
single original position, with their original signed incidences
and actual inclusions of support groups. This gives the exact
projected cocycles, not an inverse restriction of a denominator.
Inner action fixes the flag indices; an orbit restriction or
projection remains an allowed local zero condition or output
map on those copies. The auxiliary full list poset here is
objectwise only: no additional nonzero $B$ flags occur in the
horizontal system or in its permutation type.

A cocycle with support inside $Z_\ell$ represents zero in that
cohomology. For its coefficient $D'[Z_\ell\setminus Z_T]$ the
map $T\mapsto T+\ell$ has identity coefficient transitions; its
comparable-map prism retracts to the augmented cone at $\ell$
with zero augmentation. Its contraction is thus in the
supported subcomplex. This proves that the cocycle quotient
kills the required supported subgroups (it may kill more),
giving the width bound above for all the cohomology and then
for $H^v(B)$. On its simple scalar factors, where the normal
$p$-kernel is trivial, convert the disjoint three- or five-coordinate
cycles to paired-plane probes by the two-sided difference ideals
in disjoint genuine $\operatorname{SL}_5(E)$ blocks: the normal
closure of each test cycle contains the full block, and all other
blocks commute. No such commutation of different full preimages
in the nonsplit cover is asserted. This costs only linear spare. The rotation
promotion in Section~\ref{short:broad-promotion} gives the same
pure-degree and scalar-room bounds claimed for the entire literal
cohomology. The active image requires the two actual activation
defects and the whole-preimage lemma as before. The remainder of
the proof uses the actual interval and its ordinary/pure sweeps
without enlarging the input scope or adding new solver calls.

\section{Hereditary generation of the field relations}
\label{app:W}\label{short:physical-q-heredity}

We combine the preceding constructions on the subgroups
selected by a proposed relation. There are two uses of the
induction. We generate relations with restricted support and
we extend a compatible list of local values. The same earlier
comparisons occur in both uses. We retain their original
domains here. Appendix~\ref{app:X} gives the cost of passing
their rank bounds through the construction.

The main task is to verify that the witnesses used in
Appendix~\ref{app:S} describe exactly the translation image of
the original problem. An auxiliary group may preserve every
short list and still have extra choices before the earlier
constraints are restored. We will recover the original image
in both directions, using the boundary of Appendix~\ref{app:N},
the Hall reduction of Appendix~\ref{app:J}, and the bounded
records of Section~\ref{ph:source}. Write
\(B_{\rm sh}\) for the kernel of the \emph{whole} designated
shared movement in the true top kernel \(T\); use \(X\)
for a geometric star frame. Work on the original finite
measured group. All changes of records below serve to prove
rank bounds; none is a new graph-algorithm input.

For the marked port (L3) is the attained
\(d(B_{\rm sh})^{A_i}=d(C\cap B_{\rm sh})\) on the real
\(CL_i/A_i\)-system. Duality of the coprime direct summand
gives exactly \((D')^{A_i}\). For the augmented port (L3)
is \(d(C\cap B_{\rm sh})=d(B_{\rm sh})\), with the true
pair property of Section~\ref{short:field-observation-tower}
on \(G^+=C^+L/A\) outside the genuine \(J_x^+\).
Its width uses the \(m_0\) bound on \emph{every} measured
individual orbit. Neither the marked semicut nor any
later hereditary subgroup replaces this augmented group
in the pair test.

For a hereditary request under \(H\) on either domain,
take \(H_1\le H\) minimal over its stipulated supported
\(S_W=\operatorname{SL}(W,E)\); the raw operating envelope
is \(\Gamma_0=CH_1\), with kernel
\(P_0=C\ker(H_1\to S_W)\). This is after the Hall quotient:
\(H_1\) acts on the orbit presentation of the unwound
literal system of Section~\ref{short:actual-field-receipt}, using
Lemma~\ref{ph:quot} with its faithful \(C\)-action, tagged parent fibers, actual
simultaneous maps, and the original augmented-anchor incidence
and zero tests on their true images. For verification on original
operands, use the representatives normalizing the
indicated Hall group before quotienting. Do not view \(H_1\)
as acting on individual prequotient anchors or put the Hall
group into the \(p\)-kernel \(P_0\). The full old exterior and
designated sealed marked families remain in this presentation.
This envelope retains \(K=C\cap B_{\rm sh}\) and every required
normal marked ratio group \(C_i\), including ones not contained in \(K\).
This additional raw system is not a replacement for the current joint
public measurement or the archived ordered-reference observations.
The actual operating subgroup for supported row queries
is \(H_1\). A chosen \(H\)-invariant sublist is
\(H_1\)-invariant and need not be \(C\)-invariant:
make the support restriction of the final rows, not
an early deletion in the recognition tests. All final
fixing groups will lie inside \(H_1\le H\).

\subsection{Frames preserved by the previous comparisons}
At the fresh large-rank comparison the image in \GroupClass{} of
\(H_1\) is minimal over \(S_W\), since the scalar map
factors through that image. At the actual entrance
\(w=\dim_EW\ge\lceil k^{2/3}\rceil\) and
\(w^2\gg_A k\log(2+k)\); the same-characteristic minimal
matrix-cover result and the other-characteristic valuation
in Section~\ref{short:old-kernel} fix the older
retained entries by the kernel. The vertical \(C\)
fixes these old marker values too, though it can move their
taken attachments in an old augmented literal copy. No assertion of
this kind is made for the augmented anchors, the maps carried
there, or the whole kernel of \(G^+\).

Measure the old ordinary and thin grades on original
bounded records and on \emph{single} old retained entries
at their full field entrance. Qualifiers determined by a
record are fixed by its stabilizer. An independent longer
selector is not such a qualifier. Restrict the two ordinary
lists by projection, and at an old prefix quotient by the
kernel translations. In its thin affine quotient the
scalar has a fixed origin by \(H^1\); marking the desired
moving coordinates costs at most one paired axis per
original moving constituent. Each lift of the complementary scalar
off these projected marks then corrects to a point stabilizer.
For an old letter fixed by \(P_0\), every lift over that
complement fixes it, since one such lift does. Concatenate
the inherited single-letter headings only when a particular
whole \(F\) is prescribed or retained in the chosen star;
its true heading also includes any required independent
readings and their transported references. The
resulting \(F\)-support is charged at its own complete
prescription, not as extra retained degrees or moving
positions. A star here retains \(F\) only if its actual
heading is contained in the selected frame, with originally
omitted axes restored where required. Passing to smaller
permitted supports preserves these old fixations. It
does not repeat the valuation or divide an old orbit
logarithm by a newly small rank.

\subsection{Successive quotients of an orbit}\label{short:relative-grade-actual-mark}
Let \(G\twoheadrightarrow S=\operatorname{SL}(W,q)\) be the
whole measured field cover, \(P\) its full \(p\)-kernel, and
\(y\) a bare addressed equation position, with its prescribed
qualifiers and roles. In the augmented port \(P\) is the kernel
of \(C^+L/A\to S\); it is not replaced by the image of \(C^+\).
Write \(P_y=P\cap G_y\). Use a characteristic lower exponent-\(p\)
series \(P_i\), starting at \(P\) and ending at 1. For
\(B_i=P_iP_y\) one has \(B_{i+1}\triangleleft B_i\), and
\(B_i/B_{i+1}\) is elementary:
\([P,P_i]\le P_{i+1}\) and \(P_i^p\le P_{i+1}\).
The action of \(G_y\) on this section kills \(P_y\), again by
the commutator inclusion. The dimensions sum to
\[
   \sum_i\dim_{\mathbb F_p} B_i/B_{i+1}
       =\log_p[P:P_y]=\log_p|P y|.
\]
The first equality sums the logarithms of the successive
indices, which telescope from the whole kernel to the point
stabilizer. The second is the orbit--stabilizer theorem.
No size of an orbit of whole decorations occurs in this identity.
On a fresh genuine field chart, apply the small-index completion
to the original raw address and the stable simple and signed-Hom
calculations at that broad complementary scalar. Alternatively,
at a stationary bare point itself the stabilizer already covers
the required scalar. Each nontrivial elementary moving constituent then uses
at least \(f h_0\) prime dimensions, where \(q=p^f\) and \(h_0\)
is that broad rank, at least half the initial rank. In particular
the original packet bound \(O_A((1+H)k)\) in base two gives at most
\(O_A(x/\sqrt{\log_2(2q)})\) such moving constituents. Long sealed top markers
are prescribed at their own edge; this estimate is for the actual
bare address, not for an independently variable tuple of their
values or of whole maps.

Now take the \emph{genuine} subgroup \(J\le G\) used after a pin,
zero-fiber or supported scalar restriction in this same chart.
This comparison does not describe a flat virtual kernel
as a subgroup of \(G\); Section~\ref{short:flat-virtual-kernel-grades}
uses a separate old orbit partition for that case. Put \(U=J\cap P\) and
\(U_y=U\cap P_y\). The sections of
\(U\cap B_i\) embed, one by one, in the corresponding
\(B_i/B_{i+1}\), equivariantly for the same actual \(J_y\).
Both this filtration and the intrinsic filtration
\(U_jU_y\), for the characteristic lower exponent-\(p\)
series of \(U\), start at \(U\) and end at the same \(U_y\).
They are subnormal series invariant under \(J_y\).
The equivariant Schreier refinement compares them without
requiring \(U_y\triangleleft U\): for two decreasing chains
\(A_i,D_j\) between common endpoints, refine through
\(A_{i+1}(A_i\cap D_j)\) and
\(D_{j+1}(D_j\cap A_i)\). The corresponding factors are both
the quotient of \(A_i\cap D_j\) by
\[
       (A_{i+1}\cap D_j)(A_i\cap D_{j+1});
\]
the product is of normal subgroups of the intersection.
All maps are induced by the original inclusions, so they commute
with every element of \(J_y\). Hence the intrinsic elementary
grades have the same total simple multiplicities as the
intersected grades, not the multiplicities of a larger abstract
orbit with the same degree.

On the same supported field chart, each old additive natural
or dual restricts to one corresponding moving copy plus fixed
prime coordinates; an old fixed constituent stays fixed.
The small signed-Hom splitting on the supported block, within
the retained stable-rank reserve, makes each new elementary
grade thin, and the number of moving constituents cannot increase.
If the original point was not stationary globally but its mark
was retained, use this argument on its inherited
complementary point scalar. It does not divide an old orbit
logarithm by an arbitrary new small rank or identify fields
through an abstract isomorphism.

Here is how this applies to the decorated-pair restriction.
If \(\xi\) is an actual pin, \(y\) lies outside its unchanged
original star, and the whole pair stabilizer covers the scalar,
then the subgroup \(J=G_\xi\) covers it and \(J_y\) covers it
as well. For any \(g\in J\) choose \(g_0\in J_y\) with the
same scalar; \(gg_0^{-1}\in U\). Thus \(Jy=Uy\).
This supplies stationary bare orbits on the invariant complement
of this particular star, not on the complement of a star chosen
only at the level of an undecorated anchor. In the coordinate alignment of the width calculation
of Section~\ref{short:q-private-width}, \(H^0\) is the
origin stabilizer of the current affine coordinate. Choose its
origin using the designated preliminary address only.
At the later mark \(C\), the actual bare addresses \(x\in Y_C\)
satisfy \(w(x)\in C\); they are not all the origin.
For each \(s\) in the supported pointwise complementary group \(S_C\),
use the established genuine singleton lift fixing \(\xi\) or,
when \(y\) is prescribed, the whole pair lift fixing \(\xi,y\).
It fixes the actual \(x\), so its displacement on \(w\) is
\(w(x)-s w(x)=0\), because \(s\) fixes \(C\) pointwise.
Thus this very lift belongs to \(H_C=H^0\cap\pi^{-1}(S_C)\)
and still lies in the required actual pin or pair stabilizer.
This keeps the same support, original star and whole readings. To check the strict drop, let \(U\) be
the kernel before this first moving coordinate is fixed, and
\(U^0\) the kernel of its translation on that coordinate.
The actual translation action is onto \(W\) (or its dual),
and \(U_y\le U^0\). Two points of the old \(U\)-orbit with the
same first coordinate are related by an element of \(U^0\):
every element of \(U\) taking one to the other has zero displacement on that coordinate. The group \(U/U^0\) is exactly that one elementary
moving module, with the actual \(J_y\)-action. Use the refined
chain \(U\ge U^0\ge U^0_jU_y\ge U_y\) in the same relative
Schreier argument. When restricting it to the supported
complement, \(U/U^0\) still has precisely one moving copy.
Deleting this grade decreases the number of moving constituents by at least one,
and none of the descendant canonical grades can acquire an
additional moving copy. The new orbit is the exact fiber,
not a union formed by identifying unrelated marginal positions.

The same relative filtration therefore applies at each legal
subsequent restriction. The new kernel is the actual \(J\cap P\)
at the corresponding supported scalar, and the pair argument
introduces no independent list of pin decorations. On a
different genuine later field chart re-establish the initial
packet calculation and whole readings there before using this
inheritance lemma.

For a point already stationary on the supported block, the same
small-complement thin test on its canonical grades uses the common
large supported subblock: conjugate the two coprime cycle test
there, or use the equivalent large-supported thin result of
Section~\ref{short:cone-common-chart}. This gives the stated
moving constituent bound and elementary splitting before the coefficient step.

At an already stationary point with only off-mark coefficient
information, let \(D=(H_y)^\infty\), \(N=D\cap P\) for the actual
working scalar kernel \(P\), and let \(\pi\) be the scalar
projection on \(D\). In the original complementary support to the
retained old mark (with its projected primal and dual columns),
let \(S_{\rm old}\) be the whole indicated supported scalar. Take
\(D_0=(D\cap\pi^{-1}(S_{\rm old}))^\infty\), not an arbitrary
subgroup selected from a particular point stabilizer. This is the
restriction of the old off-mark full-preimage assertion; it does not
promote an unmarked occurrence to one equipped with such data.
It normally generates \(D\) by the supported block argument of
Lemma~\ref{rate:qphysical}. Since \(N\) normalizes the full preimage,
it normalizes its characteristic terminal \(D_0\), and
\([D_0,N]\le D_0\cap N\) acts trivially on the old coefficient.
Thus the image of \(N\) is central in the paired coefficient
cover. A nonzero central \(p\)-kernel would have a central
order-\(p\) quotient, split by \(H^2(S_W,k)=0\), impossible
by perfection. So this action factors through the scalar.
Now \(pR_y\) is fixed by \(D_0\), hence by \(D\).
Thus \([D,R_y]\) is elementary and thin by the same supported
two-cycle test, with no fixed summand since
\([D,[D,R_y]]=[D,R_y]\). The fixed quotient has fixed
representatives by \(H^1(S_W,V^\pm)=0\). The whole supported
coefficient is fixed plus elementary moving copies. If it was
stationary on \(D_0\), normal generation gives stationarity on
\(D\) directly. This last case is used for the old outputs
turned into records, not to declare a new thin output stationary.

\subsection{Local equations for the homogeneous group}

Use one ordinary shadow at \(X\), with fixed omitted
axes and all eligible predecessor nodes. The
effective core is the original one at the current
exposure. A bounded list has its old complete
maps and ordered addresses; do not replace it by
independent linear or endpoint images.
For a normal homogeneous subgroup \(D\le C\) let
\(E(D,l)\) be the group of virtual maps on this
shadow passing its actual length-\(l\) list tests.
Pair tests give a bijection on the full ordinary
shadow, with actual fiber maps. Products and inverses
use the transported source lists. These groups are
\(p\)-groups by their true movement and automorphism filters.

\paragraph{The normalizer on the original records.}
\label{short:raw-local-normalizer}
To avoid a doubled output-list bound at every older tier, keep
one common raw predicate. For each required \emph{transported}
normal subgroup \(D\triangleleft C\), take the typed relation of
the whole local map records \(d|_{T_0}\), for \(|T_0|\le l\),
\(d\in D\), and \(T_0,dT_0\) in the retained ordinary shadow.
The record includes its ordered destinations and full
fiber maps. Require that conjugating this record by \(e\) gives
an actual \(D\)-image on \(eT_0\), with the target's indicated
transported group. This observes only \(T_0\cup dT_0\). The
bijections preserving these finite typed relations form a group
(and whole relation transports a groupoid); preserve both
directions on transported shadows. There is no enumeration of
all the records or normal subgroups in this proof.

This implies normalization of \(E(D,l)\): on any tested
\(T_0\) an element \(a\in E(D,l)\) has one representative
\(d\in D\) on the whole list, with \(dT_0=aT_0\) retained.
The raw predicate shows that \(eae^{-1}\) passes the list test
at \(eT_0\). On a fixed shadow finiteness gives equality of the
conjugate with \(E(D,l)\). We do \emph{not} infer the raw
predicate from normalization of the virtual group: a local
\(d|_{T_0}\) may not extend to an element of the corresponding group \(E(D,l)\) on a smaller shadow. Intersect \(E(D,l)\) and \(E(C,l)\) with the
common raw group. An accepted parent normalizes the former by
this one-way implication and group closure. It also preserves
the intersection with the same older accepted subgroup when
both parent and ratio belong to that subgroup.

Retain the whole transported family before restriction, so
smaller shadows keep the applicable relations on their retained
lists. Each genuine \(C\)-restriction with the indicated shadow
transport satisfies them by normality. A genuine cone correction
has a true \(C\)-representative on each \(T_0\cup dT_0\) by
Section~\ref{short:cone-finite-apex}, hence also satisfies these
predicates. This uses one common length-\(2l\) test budget on
the old lists; arbitrary virtual elements are not required to
admit length-\(2l\) representatives. A root output uses one
actual reader at a time; two choices agree on
their union, and a missing reader on a smaller
shadow is not a fabricated new output test. Keep
the retained single-coordinate and duplicate tests
where specified. This is a common bounded-list
presentation of the exact target, not equality
between every possible artificial closure.

Key a private type by its actual dependency-closed
set of allowed maps \(P_i\) before the zero test and its \emph{entire} actual
exterior identity. The group \(C_i\) here is formed
before imposing this type's new \(F\)-zero or its
current measured output. The later parent conditions
and tests on other private copies do not become
prerequisites of this child: exterior data fixed at
identity stay fixed, and this child's actual strict
systems prior to the zero test are exactly those in \(P_i\).
Take the induction uniformly for every inherited
supported field lift and every retained legitimate
condition of that template. Order it first by the
strict prior-template dependency, then backwards
by exposure and in increasing moving count on a
fixed presentation. In particular a later call
with changed ambient constraints does not ask for
the current theorem as an older input.

Define older accepted directions in that order, for sealed
marked types only. The original augmented zero tests stay
literal on their own copied operands.
At one requirement of type \((i,F)\)
the permitted ratio is the virtual \(C_i\)-group
with the very same normalizers and the earlier
accepted conditions of that actual template.
It is normalized by the accepted parent: conjugation
preserves the raw ratio subgroup by the preceding
paragraph and the earlier accepted subgroup because
both lie in it. Its full translated output image
under \(d_{i,F}\) is a single joint additive group.
Membership of the parent displacement in this
image is equivalent to adjoining a child at the
same parent with a ratio in that older group
and zero on the \emph{whole} \(F\)-family.
Attach the strictly earlier requirements at this
child. The comparison of ratios is on two copies
of the \emph{same} bounded source list; no older
predicate is substituted as extra arguments in
that list. The equivalence holds by induction:
given membership use one witness and then its
earlier witnesses; conversely divide the
child from its own parent and use the common
older accepted group. This gives an exact group
\(\widehat W_X\) of homogeneous tuples, with the
actual root prior identities and t-output,
recognized by bounded operand lists. Opposite-
characteristic tests are the bounded
recognition tests of Section~\ref{short:boundary};
they do not add transport-cleared private children.

For the lifted action take \(J=H_1^X\), the actual
operating group over the full complement off \(X\).
Every retained sealed top-marked value \(F\) is fixed there
by its heading; its retained attachments may still move.
For all parents, including transported
ones lower in the tree, Section~\ref{short:coprime}
proves that the rebased whole-family displacement is
in \(d_{i,F}(C_i)\): the original full projected
criterion supplies direction membership, and true
Hall-rebasing and the coprime fixed-coset argument
supply the fixed image. Replacing a parent by an
allowed ratio keeps it inside that original group.
Thus at each sealed marked edge there is a genuine \(kg\) with
\(k\in C_i\) fixing the selected whole zero. At a moved attachment
this is the correction in the complete transported family
from \eqref{short:coprime-image}, never a lift chosen in a
single marginal or at a half-orbit of private data. The action
on the tuple is the group \(\widetilde J\) of these
transports; its kernel over \(J\) is a \(p\)-group.
The conjugated virtual ratio is
\(k(gag^{-1})xk^{-1}x^{-1}\), with
\(x=geg^{-1}\) the new parent. The common normalizers
make this a genuine admitted ratio, and the child's
\emph{own} conjugation preserves zero. The coefficient
at the new t-output factors through the root \(J\).
This verifies equivariance of the exact tuple group
and its root projection. Across different stars
restrict the same witnesses on their full ordinary
shadows and transport their directions; no
inhomogeneous prescribed value is required to be
invariant.

\paragraph{Virtual orbit grades use the original kernel partition.}
\label{short:flat-virtual-kernel-grades}
The admissible flat presentation is
\(\widehat W_X\rtimes\widetilde J\), with homogeneous
group \(\widehat W_X\). Retain one entire old affine orbit or node
fiber in each copy, not a tuple of its independent point actions.
At a fixed node the old ordinary heading is fixed. The induced
whole-fiber normalizer action modulo its node terminal is a
\(p\)-group, so the stable term of the point stabilizer kills it.

\begin{lemma}[Comparing the orbit quotients of the two actions]
\label{short:exact-flat-virtual-grades}
Use one old addressed chart with old group \(G_0\), scalar
projection and full scalar kernel \(P_0\). Let \(G\) be a flat
tuple-cover acting group on the corresponding original records. At a retained
record \(y\) suppose that every transported ordered pair has one
old representative of the same scalar, as in the actual
flat entry above. Keep the full untrimmed old shadow in this action;
an operating-group-invariant row sublist is a support constraint,
not a change of the test domain. Use only a same-field supported scalar over which
the old ordinary point mark at \(y\) is retained. Then the grades
of the virtual scalar-kernel orbit of \(y\) embed, after equivariant
refinement, in the old grades at that same record. In particular
their moving multiplicity does not exceed the old one. The
affine-prefix calculation gives a complementary point mark
at cost at most one paired axis per old moving copy. On a retained
star where the point scalar is covered, a minimal cover of that
scalar eliminates a moving grade wherever the count is positive.
All assertions use the original stable supported rank ranges.
\end{lemma}

\begin{proof}
We first verify the pair hypothesis for this use. A component of a
genuine lifted transport has the root scalar: only genuine left
ratios in \(C_i\le C\) were inserted, at the transported
copies of \eqref{short:boundary-kernel}. An absolute homogeneous
map in a copy has one genuine \(C\)-image on each bounded old
list. For a child written as a parent times its accepted ratio,
first take the parent on the pair and then the ratio on the same
transported pair, in the indicated order of the two maps. This
gives a single genuine representative for that absolute map,
without asserting one representative for every copy at once.
Composing this with the component of the lifted transport
proves the hypothesis for any flat semidirect-product map. For
a virtual scalar-kernel map the representative is in \(P_0\);
for any other map it has that map's true scalar. The pair is
on the named common old shadow in its actual indexed copy of
Section~\ref{short:cone-fresh-source}, including its whole addressed
readouts, not a pair of linear marginals or a new domain defined
by an exposure mask.

Let \(P_i\) denote the old characteristic lower exponent-\(p\)
series, starting at \(P_0\) and ending at 1. Its orbit partitions
are nested. On the old \(P_i\)-orbit of the record \(y\),
the \(P_{i+1}\)-blocks form a torsor for the elementary group
\[
       V_i=P_i/\bigl(P_{i+1}(P_i)_y\bigr).
\]
The product denominator is normal in \(P_i\), since
\(P_i/P_{i+1}\) is elementary. In this torsor use the block of
\(y\) as zero; write \(\xi_i(z)\) for the block of \(z\).
Every member of \((P_0)_y\) acts trivially on this torsor:
conjugating any \(P_i\)-translation changes it only by \(P_{i+1}\),
by the central-series commutator inclusion. Thus the linear
action on \(V_i\) of an old stabilizer element at \(y\)
depends only on its scalar. The retained actual old point mark
supplies such an old stabilizer lift for the same supported scalar.

All old block comparisons in the virtual domain are well-defined
using its record addresses. The pair hypothesis and its use
on inverse maps make each restricted old partition invariant.
Let \(G_i\) stabilize the block at \(y\) in the restriction of the
old \(P_i\)-partition. For a map \(g\in G_i\), choose an old
point stabilizer lift \(h_s\) of \(s=\pi(g)\). Take an old whole
pair representative for \((y,z)\), where \(z\) is any retained
point in that block. If \(p_i\in P_i\) sends \(y\) to the
record \(gy\), this representative differs from \(p_i h_s\)
by a right factor in \((P_0)_y\). Hence, simultaneously for the
block labels of all such \(z\),
\[
              \xi_i(gz)=\xi_i(gy)+s\,\xi_i(z).
\]
Indeed the right factor fixes the base point and acts trivially
on this elementary quotient. The point-stabilizer lift induces
the scalar part and the remaining kernel element translates
the origin to the displayed image of the base point.
In particular its indicated affine extension to \(V_i\) is a
homomorphism: the linear parts multiply, and compatibility on the
base point and its transported block gives the affine composition
law. This does not require a whole-fiber old representative. It
proves the required actual affine prefix, not just a comparison of
abstract group orders.

Write \(K=\ker(\pi|_G)\) and \(K_i=K\cap G_i\). Every \(K\)-move
of \(y\) is in the old \(P_0\)-orbit by one local
representative. Thus \(K_0=K\); the last \(K_i\) is \(K_y\).
The translation component just proved is a homomorphism
\(K_i\to V_i\) whose kernel is exactly \(K_{i+1}\). These
elementary sections are equivariant for \(G_y\), fixing the zero
block, with the very same scalar action on \(V_i\) as in the
old chart. In particular the \(K_i\) form a
\(G_y\)-invariant subnormal chain from \(K\) to \(K_y\).

\paragraph{Why the scalar kernel is a \(p\)-group.}
Before using the characteristic series of the new \(K\), we
must show that its order is a power of \(p\). Consider one
absolute copy. Apply the preceding partition argument with
trivial scalar to any subgroup of the permutation group induced
on the nodes by the accepted absolute maps. Each point
stabilizer has index a power of \(p\), by the chain just
constructed. Successively stabilizing the points of a base
shows that the permutation group is a \(p\)-group. This
argument works even when the selected nodes form only parts
of the old \(C\)-orbits.

It remains to account for a map fixing every node. At each
node its action on the entire fiber belongs to the image of
the corresponding \(C\)-stabilizer, by the test on one whole
record. The kernel on the nodes therefore embeds in a product
of \(p\)-groups. Together with the permutation action this
proves the assertion for one copy. Additional constraints only
pass to subgroups, and the component maps embed the homogeneous
tuple group \(\widehat W_X\) in the product over the copies.
Finally, \(\widetilde J\to J\) has \(p\)-kernel and the scalar
kernel of \(J\) lies in \(P_0\). The scalar kernel of the flat
semidirect product is consequently a \(p\)-group, as is the
scalar kernel in each supported subgroup. At no step did we
need a single map in the old group realizing all the fiber
maps simultaneously.

Apply the
Schreier refinement of
Section~\ref{short:relative-grade-actual-mark} to this chain
\emph{inside \(K\)} and the characteristic chain of \(K\) with
endpoint \(K_y\). Both have the same equivariant refined factors.
No refinement intersects a virtual subgroup with the old group.
The factors are subquotients of the indicated old \(V_i\)'s. At
an already-covered supported point scalar, or after the
point marking below, the same-chart signed-Hom splitting on that
stable support makes the new elementary layers thin. No such
thinness is asserted for an arbitrary scalar image of \(G_y\).
The sum of the moving multiplicities at the covered scalar is
bounded by that of the old orbit of one original record, not that
of all its predecessors or copies.

For the point-mark assertion, at one actually retained prefix
take the currently allowed subgroup and its scalar kernel,
still within the old marked point scalar. This does not assume
the virtual stabilizer of \(y\) already covers before marking.
Its action on the next old block labels is the affine action just
proved. Quotient by the joint translation image of that kernel.
The affine action factors through the current scalar there. The
elementary quotient is thin, so its cocycle is a coboundary
by the stable same-field \(H^1\) for a natural, dual or fixed
summand. Choose a fixed origin in the quotient. Mark the desired
block's displacement from this origin on each of its moving
coordinates, one paired axis per moving constituent (the fixed summands need
none). Passing to the full complementary scalar fixing those
projected axes, every lift moves the block only by an element of
the original translation image. Correct by an element of the
kernel at this prefix, obtaining a next-block stabilizer
which covers that complementary scalar. Continue with it. The
previous marks are protected by taking complements and later
inherited restrictions in the same chart; no fresh packet-size
measurement is made on a small support. The charge is the sum of
old moving multiplicities for \(y\), so bounded by the one-record
allowance. At the last block one has a point stabilizer.

For strict decrease use a current supported point scalar as in the
locality induction. In the ambient star group \(G\), the retained
effective mark of \(y\) is contained in the input star and its
same-field point stabilizer covers the requested scalar.
Work over that scalar. Then \(G=K G_y\) and \(G_i=K_i G_y\):
subtract a true \(G_y\)-lift of the scalar of the given element.
At each old prefix the action on the \emph{attained} next blocks
of this ambient orbit is therefore affine with translation space
the actual \(K_i/K_{i+1}\), not the full old \(V_i\). Let \(B\le G\)
be the permitted operating subgroup covering this scalar. We do
not infer that \(B_y\) covers it. Choose one minimal subgroup
\(M\le B\) covering it. It is perfect and acts on those same
attained fibers. Prior to the first moving layer, the affine
displacement on the attained static block labels is an ordinary
homomorphism and hence zero on \(M\). At the first positive layer
let \(U\) be the translation image of \(M\cap K\).
On the quotient of that attained
affine layer by \(U\), the scalar action has a fixed origin by
the same \(H^1\) calculation. In this origin fiber, lifts of any
given scalar in \(M\) can be corrected by a true element of its
own kernel realizing a translation in \(U\) to fix one point.
If \(U\ne0\), its point stabilizer in \(M\le B\) is strictly
smaller and still covers the scalar, contradicting
minimality. Therefore the new kernel has zero image on this
positive layer; we have not made the entire minimal subgroup fix
every next block. Where a point stabilizer at \(y\) is wanted after the
restriction, retain its affine marking in the
complementary preimage as above. Its orbit filtration on the same supported chart
has lost at least one moving constituent, and restriction and
equivariant refinement of the other layers cannot create one.
Apply this calculation to every retained record with the very
same minimal subgroup; it is not a different covering lift per
position. Count zero stays zero. This is the strict-drop input
to the smaller-count row induction. It asserts no such drop or
point-mark bound on an unmeasured new field or outside the actual
prefix-supported subgroups.
\end{proof}

Old initial outputs promoted to records have their
already stationary coefficient action (the actual
one-label fixed-parent stationary/valuation test, then
the inherited-terminal argument above). In their
translation alphabet the additional affine kernel is a
\(p\)-group, so the stable term of the point stabilizer fixes
the whole alphabet. Prescribed higher identities are
zero on the actual core; unprescribed extra old
stationary slots may either be omitted when unused
or kept with their original translation action.
There are three root t-output readings: original
translation for an initial output; on a movement
orbit the translation in the actual \(Q_D/U_D\)
after its strict ancestors are fixed, as in
Section~\ref{short:cone-movement}; on a node
after its movement is fixed the right-source class
of the whole automorphism in
\(W_D^{[j]}/W_D^{[j+1]}\).
These are additive on the homogeneous group;
the final deep automorphism is the free case, not another
abelian coefficient. The t-output may be thin,
but remains an output. Retain the actual root
readout and duplicate equality. Thus replacing the
bounded tests by their genuine \(\widehat W_X\)-images
imposes exactly the same homogeneous group and
root displacement. This verifies the full flat
entry of Section~\ref{ph:source}, not a claimed
recognition of some marginal quotient of it.

\subsection{From local prescriptions to the original translation image}
\label{short:physical-q-rows}

On a flat bounded-list entry use the simultaneous
\(\widehat W_X\)-images on the retained matching lists and the
true free-exposure prescription of
Section~\ref{short:free-exposure-closure}. Invoke
Section~\ref{short:rows} with the actual sites:
an ordinary mark and the already exposed original
ancestor names, retaining a whole movement orbit
until its movement is prescribed. Ancestor closure
and common-image/source-coset comparison are precisely
those of Section~\ref{short:cone-fresh-source}.
Lemma~\ref{short:exact-flat-virtual-grades} supplies the
marked point scalar and strict count drop on this actual
flat orbit source, with one common minimal covering subgroup
for all positions. At count zero it fixes all positions. The
fixed and elementary moving coefficient splitting proved above
then gives fixed terms and terms supported on one moving column,
requiring at most one further axis for all values of a term.
This is the input to the local count induction, including
fixed-index copies and same-position transported conditions.
It is not an assumption of (R).

The horizontal calculation at that count is the
one in Section~\ref{short:relation}: use the
field starts and interval, the pointed first-list
comparison and width, the genuine one-sign
promotion and full-array nuisance lifts, one
decorated normalizer anchor, and exact local field
moment conservation. The integral direct comparison
of Section~\ref{short:direct-test} replaces the
representable-resolution step on this interval.
The tag telescope and restoration of genuine
source coefficients still occur in
Section~\ref{short:pure}. In particular the terminal
\(L_y(X)\) for each position has its thin
coefficient action through its full scalar after
the off-mark proof above, and its restriction is
\(L_y(Y)=L_y(X)[Y]\) on incidence. Given a termwise
generator, put its true supporting frame in the
ordinary star, then retain its one common minimal
stabilizer in a universal start at that frame. The
resulting terminal is in every occupied true
\(L_y\), by the joint retention theorem on its
pointed occurrences, with height at least the
actual moving count. The stabilizer and the terminal
have the same scalar there, hence fix exactly the
same relevant values at those positions. This
activates one generator, not a projection
of some larger coefficient. It supplies the
true starting coefficients of (4) in
Section~\ref{short:obstruction}. The same rule for
same-position auxiliary equations lets the two
literal active-kernel defects die without moving
to an enclosing normalizer or assigning new
heights. All later regenerated tag differences
are restored and recompressed in the same
rank-\(B\) anchor, as proved in
Sections~\ref{short:q-anchor} and~\ref{short:pure}.
Thus the actual relation kernel has bounded-rank generators under the
supplied termwise hypothesis; scalar-moment equalities
alone would not give this. The annihilator
induction establishes that hypothesis first at the
present count from strictly smaller-count locality,
then uses the relation kernel for gluing. At a flat
entry every fully prescribed final test, with its
true ancestors, fits in a single bounded star.

For an outer nonflat presentation, at each star
and abelian exposure the exact root projection
above identifies its homogeneous differences
\(U_{t,X}\) with \(\delta'_t(\widehat W_X)\), not
with a product of its individual coordinate
images. Apply the just-proved \emph{flat} theorem
to \(\widehat W_X\rtimes\widetilde J\).
For any supported subgroup in the requested root
operating group take its preimage upstairs.
The t-output action factors through it, so the
fixing subgroups for the individual terms descend inside the requested
group. The same is true with fixed-index copies,
transported subgroups at one position, and actual
local output maps as in (1) of
Section~\ref{short:rows}. Thus it supplies that
section with (R)/CR on the true \(U_{t,X}^\perp\);
the group recognized at the inner entry has
literal tuple tests, not the projected problem
whose row statement is being proved. This is the
separation of the two inductions.

\paragraph{The flat reserve is independent of the outer prescription.}
\label{short:independent-flat-reserve}
Fix a producing set of allowed maps, with the field size \(q\),
\(z=\log_2(2q)\), original one-record field allowances at most \(M\),
and at most \(H\) installed retained levels. The same allowance is used
on the inherited relative restrictions, with the omitted frame
already excluded. We first bound the \emph{flat} locality and CR output
allowances on the core at every outer star, uniformly over its actual
previously prescribed values, its legitimate operating subgroup and
its outer full-prescription radius. This is a bound on the additional
rank and room \emph{off} that star, not on its total rank. The fresh
old-label threshold \(\lceil k^{2/3}\rceil\) is a separate entrance
floor; the resulting fixation is inherited on the smaller supports.

Here is why the short tests and the final flat prescription have no
outer radius as input. On the actual Hall-orbit record presentation
take the exact \(\widehat W_X\) and the lifted operating action above.
The outer prefix fixes old movement names or their old whole fiber
maps, or imposes the indicated right-source class on such a map after
the earlier identities. These are tests on the same old entries and
their true predecessors; they are not a test on a concatenation of
all previously prescribed entries. A movement is read at its old
representative with the original pair agreement, a map from its
whole fiber map, and a translation from its local reader.
The preceding requirements are imposed on the homogeneous
differences (and the inhomogeneous problem is their actual coset).
Adding such fixed values changes the test or the sublist, not the
ordinary rank or length of one input list. At a normalizer test use
the same two transported original lists. At a child edge use the
same original operands for the parent and child ratio, and keep a
bounded reader and the actual duplicate equalities on its
slot. Reconstituting all ancestors of one such operand uses the old
map and its restrictions, not one freely chosen map for each
ancestor. Thus the direct flat theorem has the original short-test
base at its last exposure, with no smaller-template projected test
to call there. Its target is the group of virtual tuples
\(\widehat W_X\) itself, with the known joint root projection, not
recognition in a global older \(C_i\); that later recognition is a
different outer prescription.

More precisely, the sealed marked tests have already been unwound
as bounded ratio tests and literal slot zeros in \(\widehat W_X\),
to the bottom of their strict predecessor templates. One whole
\(F\)-family has one child ratio, with its original exterior
and correlations. Its long label is fixed on the selected
complement, not a new independent collection of ordinary columns
at a site. Earlier \emph{augmented} copies were never packed as
projected direction tests: their original incidence and original zero
are permanent literal tests on their bounded old operands.
Such a copy uses its retained bare anchor and the maps tagged at their
real parents; it contributes neither a new ratio child nor an
observation of all possible whole maps. Moving augmented attachments
are allowed in the quotient; their simultaneous tests and
the old whole-fiber pair representatives are those already proved
above. At a completed literal return discarded temporary search
histories are not restored. Thus these copies do not add a projected
membership to the flat base or increase the one-record bound, the
constant number of operands in a test, or the sealed-copy depth.
Multiple tests and compatible readers are retained separately;
agreement for two readers uses their bounded union. For the
underlying count use the inherited old pair grades, not the log
size of the enlarged simultaneous tuple group.

The represented \(t\)-output is still the joint \(U_{t,X}\).
The direct flat induction of Section~\ref{short:rows} gives its CR
assertion on every permitted subgroup: fixed-index repeated copies
and local subgroup constraints give the same (1) by dualizing their
locality with the preceding identities retained. The relative
fixing subgroups for the individual terms descend to the requested subgroup since the output
action factors through it. Neither the number of copies nor a rank
already fixed by the outer star enters this implication.

We spell out the two different recurrences. Put
\[
  U=O_A((M+H+1)(c_q+M+1)),\qquad
  \lambda=\Gamma+\sigma+O_A(\log(2+M+H+J_{\rm inc})),
\]
where \(c_q\) is the proved cone cutoff, \(\Gamma\) bounds \eqref{eq:s12}, and
\(\sigma=O_A((M+1)\log_2(2q(M+2)))\) is the separate private-width
and complementary-room multiplier from (Q4) and the first-line
recurrence. To enter \eqref{eq:s10}, a rank-\(b\) relation first activates at
rank at most \(b+a\); the ambient \(M\)-chain uses at most
\(2r_*+10\) more axes, where \(r_*\) bounds one retained full
completion. Thus the \emph{initial} \(R\) of the horizontal transfer
can be taken at \(b+a+2r_*+10\), with baseline singleton/short-list
coverage included in \(b\). This is the ambient transport of
Section~\ref{short:obstruction}, before the inner increases in \eqref{eq:s10}.
By (Q4), the first-line recurrence and the linear rotation promotion,
both its degree \(d_1\) and its scalar room \(b_0\) can be bounded by
\(E_0+2^\sigma(1+a+D_0)\), after a fixed enlargement of \(\sigma\).
Here \(E_0\) includes the separate retained scalar reserve in (B1),
not already fixed outer axes. Thus \eqref{eq:s10}, with the baseline reserve
included in \(b\), gives the one-transfer additive form
\[
  g\le C2^\Gamma\bigl(1+b+2^\sigma(1+a+D_0)\bigr).
\]
Here \(b\) is the rank for complete prescription at the next
exposure, while \(a,D_0\) are hereditary rank and room on the current
complement. The bound for a private width is linear in \(a,D_0\);
neither the width call nor the omission of an already specified
frame raises \(b\) to a power. Use the degree-one locality
return, with the same bounded horizontal orders and existing
retained-incidence register: this bounds lengths and orders of the
actual incidence operations in one transfer, not the cardinality of
the set of ancestors, tests, copies, or marked labels. The original
bounded operand lists, path and sealed-copy heights, and the horizontal
order \(L=2+j+m+r_1\) in \eqref{eq:s10} give a polynomial bound in \(x\) for
these orders. For one immediate predecessor-name calculation, write
\(N_\partial\) for the count in \eqref{short:cone-immediate-count} of
Section~\ref{short:cone-fresh-source}; it is not the one-record
allowance \(M\). On the relative ranges the already fixed
heading is excluded, and the relevant \(s+u=O_A(M+1)\). Thus
\(N_\partial\le (1+2q^s)q^{2u}\) gives
\(\log_2(2+N_\partial)=O_A((M+1)z)\). This counts actual
immediate parents, not new independent marks. The entire transported
predecessor list is already fixed by the stable term of the derived series at its
genuine site. Its old population enters the separate additive
initial room, not \(J_{\rm inc}\), another level of \(d\), or a
repeated outer rank multiplier.
Let \(E_0\) bound the independent
flat base reserves (short tests, initial placements, cones and
retained margins) in relative rank. It may dominate the opening
register, whose log is \(O_A(x^5)\), without becoming a multiplier.

In the flat induction, \(V_{s,u}\) is a common bound at exposure
\(s\) and bound on the number of moving constituents \(u\) over the whole class of these relative
presentations. Its next-exposure argument is \(V_{s+1,u^*}\), with
\(u^*=u\) within a same-site cohort and the genuine cap at its next
cohort. At fixed exposure the count-drop proof of (2) bounds
\(a,D_0\) by a sum of smaller-count ranks and floors, with the
new omissions added back once. Thus one can choose
\[
 V_{s,u} \ \le\ 2^{C\lambda}
       \max\{E_0,V_{s+1,u^*},\max_{u'<u}V_{s,u'}\}.
\]
The three entries bound the initial requirements, the next
prescription and the smaller numbers of moving constituents
at this same prescription. When \(u=0\) there is no third
entry, since the number of constituents is nonnegative. The sum over smaller counts costs at most their
number times the maximum, which is absorbed in the multiplier
by the logarithmic term in \(\lambda\).
Use the same-site path count of Section~\ref{short:cone-fresh-source};
it counts at most \(U\) transfers, not all allowed earlier
prescriptions or stars. After the last (R)/CR support additions one
relative reserve \(V\) therefore satisfies
\[
       \log_2(2+V)\le \log_2(2+E_0)+O_A(U\lambda).
\]
To obtain this estimate, follow a maximizing term at each
step. The initial bound appears once, and each step adds at
most a constant times \(\lambda\) to the logarithm.
The previous paragraphs show why its input parameters ignore the
outer \(b\). This is a uniform majorant for the applicable exact
groups, not a claim that their generators or old restrictions agree.

In the outer induction use this same \(V\) for \(a,D_0\) at
every abelian exposure. In particular there is no new flat induction
evaluated on the outer \(b_{s+1}\). Apart from additive omissions
and independent retained terms already covered by \(E_0\), the outer
step chooses a sufficient bound
\[
  b_s\le C2^\Gamma\bigl(1+b_{s+1}+2^\sigma(1+V+E_0)\bigr).
\]
A free exposure uses the next prescription and its old
corrections, without another flat call. Along at most \(U\) steps,
this gives a fixed polynomial factor in \(2+U\) times
\[
    2^{O_A(U(1+\Gamma))}
    \bigl(1+b_{\rm end}+2^\sigma(1+V+E_0)\bigr).
\]
For the complete outer prescription, the two requests on an older
sealed template use its \emph{same} earlier relative allowance, one
for a generator and one for locality with its frame omitted. Add
both, restore that frame, and add the old \(F\)-heading at the step where it was
introduced. Incomparable requests take their maximum, since they certify
separate whole witnesses over the same proposed outer reference.
This gives an upper bound with the cost of every earlier
test placed at the last step. For the sharper bound keep the
same inequalities but impose the earlier direction test at
the first stage determining its entire affine action. The
construction and proof in Appendix~\ref{app:X} show that all
the other requirements of the complete assignment remain valid.
Each earlier allowance is uniform over the permitted inherited
fields of its comparison. The current field determines the
cost of a transfer at the current comparison. A product of
earlier augmented copies contributes its retained literal
tests without introducing an additional marked comparison.

At the genuine parameters \(M=O_A(x/\sqrt z)\),
\(c_q=O_A(x^2)\), \(H=O_A(\sqrt x)\), both \(U\) and \(\lambda\)
are \(O_A(x^3/\sqrt z)\). Hence the additive \(\log V\) and the
full outer logarithmic multiplier are each \(O_A(x^6/z)\).
In particular \(V\) is independent of the incoming earlier
ranks. Keeping the separate stage of each earlier requirement
as in Appendix~\ref{app:X}, we obtain the bound of
Section~\ref{sec:cost-earlier}. The groups used for this
rank argument need not be enumerated by the algorithm.

The free step uses the full-fiber corrections
of Section~\ref{short:cone-fresh-source}, retaining
the old root readout and every previous identity.
When t is fully prescribed, the next step's genuine
effective core is inside the current one, by
forgetting newly added requirements; all other
tests remain on the same ordinary shadow. The
last complete prescription needs the following
extra check, since a projected old criterion is
not a bounded literal predicate.

\paragraph{Using an earlier comparison on its full output.}
\label{short:earlier-whole-output-replay}
The two shorter-template requests here are governed by the following
precise induction domain. Fix the first genuine broad supported
field at a producing visit and its original nominal scale. For a
strictly earlier closed \emph{marked} type, use its original
set of allowed maps before the zero test, all its own strict predecessor templates, and the exact
identity conditions on its entire recorded exterior. Permitted
subgroups and further frames are only the supported
restrictions of this readout on the retained later chart. The
uniform relative locality and row assertions for such a type
are assertions for all these replayed operands, including
each legitimate genuinely later chart at its own original
heavy entrance, not just the chart that was present when that
type first returned. We verify the inputs to this induction here.

\emph{The earlier kernel fixes the entire exterior.}
An edge to an earlier comparison uses a system of prior conditions \(P_i\) and the same
exterior in every occurrence. A transported
attachment is understood with its original map. At
identity on the exterior the supported group in the unwound
presentation is precisely the group of automorphisms at those attachments
before imposing the zero condition, with identity on every outside role.
Indeed restriction of a supported automorphism gives these automorphisms
on the original alphabets; conversely such a tuple extends
by identity, using the already attained product over the
entire exterior in Lemma~\ref{ex:P} and
Section~\ref{short:actual-field-receipt}. In this extension any
read-across coordinates are exterior, and a coupled block
uses one joint group. Its separate projections need not
determine that group.

Fix the whole exterior and vary the choice of origin among
the lifts available before the zero test. The two lifts
differ by an element of the kernel, so their displacements
give the same class by \eqref{short:boundary-defect}.
Membership in the set of allowed maps already imposes all strict
predecessor conditions on both lifts. A new test on the
exterior imposes no additional condition on the private
witness. This gives exactly \(K_i\) of
\eqref{short:boundary-kernel}, with the simultaneous identity
condition on the whole exterior.

For the current genuine Hall group \(A\) work with
\(C_i=C\cap K_i\), not with a centralizer retained from a
different earlier field. The whole indicated family is
transported, so its outside identity is preserved setwise,
and this is an intersection on the actual presentation.
Equation~\eqref{short:coprime-image} identifies its joint
fixed output, for each whole \(F\), including a
moved orbit of attachments. The earlier source for the
requests is thus the source before the zero test, with that
exterior and the actual Sylow and Hall ratio, followed by
the actual readout \(d_{i,F}|_{C_i}\).
The input equation is the support sublist at the original
step, with the same path maps and pinned roles;
Section~\ref{sec:earlier-coefficients} checks
every possible raw operand. An old augmented zero is
still a literal predicate on its copied original roles.
It is not a second sealed type. Opposite-characteristic
older tests stay literal after the coprime fixed origin;
a new ratio request has only the current coefficient
characteristic. Neither a quotient for the affine point conditions on the
designated reference nor a virtual internal t-output is
an extra raw coefficient of \(P_i\).

\emph{The later scalar already acts on the old raw letters.}
Before the current support is shrunk, use the original
whole preserving field preimage with the \GroupClass{}-coordinate, including all actual transports of the older
type. The original public record and the unwound system
have their same corresponding joint image, separately
for each original set of allowed maps. All retained copies carry the
same \(C_{\rm in}\) coordinate on their indicated actual
reference. Thus the fresh supported scalar of the current
visit is present through its old preimages; it is not
obtained by assigning an abstract field action to an old
annihilator. In the stationary augmented use of the
field preserve the original pair in full where that
is required (Section~\ref{short:whole-birth-field-pairs}).
This is separate from replay of a sealed marked type, which
has no augmented pair assumption.

For a different genuine chart use the earlier raw
packet and fixed-parent bounds on this broad field preimage:
\eqref{short:whole-cover-packet-entropy},
Lemmas~\ref{rate:qphysical} and~\ref{rate:qkernel},
and Section~\ref{short:later-field-remeasure}. A change of
axes is a chart change unless there is an actual preserving
identification, even when the field orders agree. The
actual bare orbit dimension and the real stationary
coefficient readings are measured in the broad chart, not
estimated from the size of a small inherited subgroup.
Only afterwards impose the relative supports and retain
the permitted reads. Smaller ranks on that field use
Section~\ref{short:relative-grade-actual-mark}.
An independently chosen new field at a small prime mark has
no such representation, so the construction does not apply to it.
Put the particular \(F\) on its own genuine transported
heading, allowing all of its required roles and
restoring the omitted part. The full earlier exterior is
not enlarged by independently reading those labels.
Unrestricted conjugate attachments are retained until their
actual prescribed records are compared.

For the operating action at the smaller frame use the
preimage over its indicated supported subgroup,
on the completed whole boundary. At the indicated marked
edges, after the Hall rebasing, the genuine lifts in
\(\widetilde J\) of Section~\ref{short:boundary} use exactly
the already witnessed full ratio cosets, before selecting
any virtual witnesses. On the earlier template each such lift acts by an allowed map of the original transported copy before the zero test. Its correction lies in the stated
\(C_i\) on the complete exterior. Thus its action is a
restriction of the transported earlier action
at the component being read. If copies move, keep their
transported joint product and stabilize the actual copy
address only when prescribing that reading. The extra
kernel of the lifted action is a \(p\)-group and the output
uses the same earlier coefficient and site readouts
on those components. This is the genuine action used for
the previous relative restrictions, not an identification
of a virtual witness filter with a subgroup of the old
physical cover. The latter still takes the separate
argument of Lemma~\ref{short:exact-flat-virtual-grades}.

\emph{The two uses and their limits.}
For a prescribed candidate at complete prescription, use
the replayed group first for termwise generators of its
actual output annihilator and then for the complete
locality comparison on the support of each such generator.
The candidate can be an inhomogeneous prescribed vector:
this does not assume it is already a source map.
Every local test keeps the earlier full exterior and
normalizers and uses its actual compatible reader. A
single \(C_i\)-element for all the prescribed coordinates
of the one \(F\) is recovered only by the locality implication
and finite duality, as below. This is not supplied by the
collection of readout marginals or by the preceding virtual
flat comparison.

The induction proving the respective assertions on \(P_i\)
uses only its own strict earlier templates and its own
exposure and movement orders. The old actual witnesses
are already conclusive comparison results; the analytic
row assertion is derived before any use of the current
new zero equations. A proof remeasurement takes no new
solver step. Save the bound uniformly over the legitimate
broad chart entrances, as in
Section~\ref{short:independent-flat-reserve}; the two
relative requests add their ranks at the single earlier
edge and incomparable full \(F\)-requirements take maxima.
This verifies the older input and actual operating domain
of replay. It does not prove the positive same-count
decorated comparison at a flat base, or its quantitative
bound.

Fix one earlier private template and one
whole \(F\), restoring its actual omitted heading.
All original parent test lists already lie in
one parent star when fully prescribed, so one
candidate supplies their joint values.
Apply the already established shorter-template
row and locality bounds to the actual \(C_i\)-output
\(d_{i,F}\), retaining full exterior identity and
all its earlier requirements.

\paragraph{Use the same parent operating action for the older test.}
\label{short:archive-replay-fixed-readers}
At this actual edge write \(J\) for the prescribed parent operating
subgroup over its supported complement, with the entire old
\(F\)-heading restored. Let \(J_i\) be its earlier-component
image in the lifted comparison. Work in the paired group
\(E\le J\times J_i\), the image of the simultaneous transports
of Section~\ref{short:boundary}, with its two projections \(\rho\)
and \(\sigma\). Both projections preserve the stipulated scalar.
The child transport has the form \(g_i=k g\) in the common
coordinate system before the zero test, with \(k\in C_i\) fixing the entire old exterior.
On that chart \(C_i\) projects into the original kernel at shared
identity, so acts there by translations: its \emph{linear} action,
including its permutation of the nonzero output positions, is
trivial. Thus \(g_i\) and \(g\) have the same linear action on the
old slots and values, even though their whole reader maps can differ.
They also have the same scalar action on ordinary columns. This
comparison is made at the immediate old edge. One does not assume
that corrections at unrelated edges fix its private reader maps.

Use the genuine output system for this fixed \(F\) first.
When the following duplicate construction is needed, form it and
prescribe its compatible output sublist before asking for row
generation and choosing a term. For a termwise generator of the
resulting true earlier output annihilator,
let \(H_i\le J_i\) be its actual fixing subgroup over the scalar
off the supplied frame \(C_0\). Take
\[
                  H=\rho\bigl((\sigma^{-1}H_i)^\infty\bigr)
                  \quad\text{inside the actual parent }J.
\]
The whole subgroup \(H_i\) is pulled back in \(E\), not just its
scalar image pulled back in an unrelated top cover. The terminal
still covers the complementary scalar since that scalar is perfect.
The scalar kernel in \(E\) is a \(p\)-group: the parent is the
actual Hall-rebased \(p\)-cover and the kernel of \(\rho\) comes
from actual private \(p\)-ratios. Hence \(H\) is a perfect
\(p\)-cover of this same supported scalar, not an arbitrary
perfect preimage with additional simple factors. For a member of
\(H\) its actual accompanying earlier action is in \(H_i\), so
the parent fixes the corresponding original slots and values.
If the slot carries a bounded transported set of reader and ancestor
names, its indicated broad stable term of the point stabilizer preserves and
fixes that set by the small permutation margin of
Section~\ref{short:cone-position-source-proof}. On a later allowed
support use the inherited pointwise fixation at that same actual
slot: its mark is contained in the supporting frame, and a perfect
subgroup in the indicated stabilizer preimage is in its terminal.
The required parent effective marks therefore fit off this
complement. No unrelated child point stabilizer is used.

\paragraph{When a reader has interchangeable choices.}
Use the genuine duplicate version of the earlier readout. In the
parent system at complete prescription, choose one bounded actual
reader list for a slot \(s\). Include its required ancestor data.
Project the two signs of their \emph{parent effective marks at
complete prescription} onto the complementary space off the
restored omitted heading, and retain spanning ordered columns.
Keep the original ordinary slot data as well. Keep every transported
compatible pair of the slot with these columns. An intrinsic bare
mark of a reader alone would not ensure its presence in the complete
parent core. The chosen columns are bounded by the sum of the
retained effective-mark allowances of the bounded list, by
Section~\ref{short:cone-position-source-proof}; its individually
fixed predecessor names do not contribute separate frames.

If the full earlier action requires a larger set of duplicates,
use all column lists of the bounded lengths on the supported
scalar and keep the original ordinary slot data on each duplicate.
Each duplicate has the same actual output value as its old slot.
This is a transported output system: \(C_i\) fixes those
slots and the scalar columns, whether or not it fixes a reader name.
The old linear action and coefficient are unchanged. The scalar
kernel sees no new orbit from the appended columns, and their
ordinary rank cost is bounded per slot. Prescribe only the
transported compatible subset for the indicated parent action;
apply the supported row assertion on the whole duplicated readout
with this output support restriction, not after dropping any raw
test. The compatible subset is invariant in the paired action
above, since the root and earlier transports agree on slots and
scalar columns, and a parent transport carries actual complete-site
marks to the complete-site marks of its transported reader. A
compatible pair asserts that a reader exists with those columns; it
does not select a name equivariantly. These are actual transported
output positions, not independently fixed copy indices of (1). The compatible projection of
the diagonal duplicated output is injective on the old output since
there is a prescribed copy at each requested original slot. Thus
duality for this output recovers exactly the original whole vector.

For the chosen row generator apply the earlier locality assertion
on its occupied support under the earlier projection
\(\sigma((\sigma^{-1}H_i)^\infty)\). It is a subgroup of
the earlier whole preserving action, covering the very same
complementary scalar, so qualifies for the hereditary locality
assertion with the original exterior kept. Its parent action for
the reader calculation is the paired \(H\) constructed above.
Use \emph{every} required earlier star. To form the larger parent
frame, add that star's frame, \(C_0\), and the actual restored
omitted heading. In the bounded-reader case the fixed effective
marks already lie there. In the duplicate case a retained prescribed
pair puts the projected complete effective columns of a
parent reader in the frame and their missing components are in the
restored heading. Thus that reader lies in the complete parent core.
The parent's actual array gives the necessary value at that slot
from the same complete exterior. Its private witness restricts to
the earlier star, with its full earlier tests, all original
identities and all its genuinely prior projected requirements. If a retained smaller reader differs, the genuine union of the two
bounded operand lists in the larger ordinary shadow gives the
same value; if no smaller reader is retained, use the original
no-reader convention. Unprescribed duplicates retain their own
ordinary slot data and genuine readings, or stay unprescribed in
the output projection. We have one full local witness on every
required earlier star with the same indicated values. Earlier
locality gives a genuine \(C_i\)-element on the support, so that
generator annihilates the proposed vector. This uses the same two
relative requests (row fixation and earlier locality) and the one
actual omitted heading; it installs neither another shared level nor
another multiplier in the flat reserve.

Every generator of the annihilator thus vanishes on the
proposed vector. By finite duality, a \emph{single} element
of \(C_i\) realizes that vector on all slots simultaneously.
Undo the change of Hall representatives in the target and
restore the earlier projected conditions in their original
order. For a stationary record we use the stationarity proved
above. For a new thin output we use only the projection
specified in the assertion for the shorter template.

\paragraph{Which ranks add?}
We invoke the assertion for the shorter template twice, first
to fix a row and then to apply locality on its support. Each
application has the same uniform bound on the additional rank.
We add the ranks of the omitted frames and the required lower
bounds for these two applications at this dependency. For
incomparable \(F\)'s we can take the maximum. Their witnesses
may be chosen separately once the full common reference has
been prescribed.

An \(F\) retains the length it had when it was formed. To
recognize the action on its private exterior, we need only
its strict predecessors. Later constraints on a particular
private witness are irrelevant to this recognition. When a
descendant returns, its equation on the original data replaces
the temporary projected comparison. All shared references still
in use have remained in the exterior. Thus a new level enters
the count only when the argument uses a completed product at
a strictly smaller shared height. Continuing on a subset or
transporting the same earlier set of allowed maps before its zero
test leaves this count unchanged.

\paragraph{Recovering the original group.}
Once all projected conditions hold, the tests on the original
data and on the top action identify \(T\) or \(K_i\).
The \(\Pi\)-pair tests and coprime centrality then identify
\(C\) or \(C_i\). Requiring the identity on the shared data
gives \(K\). The original readers at the root recover the
coefficient, with the same duplicate and equality checks.
Conversely, a full action of \(C_i\) or \(K\) satisfies every
original list and normalizer condition. Its ordered earlier
witnesses restrict to the required child ratios and zero tests.
This proves both inclusions after all restrictions.

In particular, the attainable data on any requested sublist
at the initial output are exactly \(\operatorname{pr}\,d(K)\).
The tuple group at one star certifies only the corresponding
local condition. Locality identifies the global image with the
intersection of these conditions. By finite duality, the
annihilator is the sum of the local row spaces extended by zero.
For CR, repeat the argument on independent copies whose indices
are fixed, including the annihilators of the transported local
subgroup constraints. The fixing subgroups for individual terms
descend to \(H_1\le H\) with the original output positions and
values. This proves the hereditary assertion both at the marked
comparison and in each admissible subgroup of the augmented
comparison. We can now apply the pair width theorem to
\(D'/D_+\) on the whole cover \(G^+\). The nested lift to the
prime field, the correction by \(A_0\), and the return of the
original transporter and source generators proceed as before.

\paragraph{Order of the field arguments.}
\label{short:relative-field-dispatch-order}
Fix one attained translation-grade set of allowed maps, one genuinely
supported chart from its field representation and the record of \emph{already
completed} boundary products. Here is the order of the field proof
on this set of allowed maps; the intermediate virtual calculations are not extra
recursive algorithm calls.

First build the raw current domain and its complete earlier exteriors
from Section~\ref{short:actual-field-receipt}. The pure defining
preimage, its original packet and movement labels, and the genuine
observation tower in Sections~\ref{short:field-coverage} and
\ref{short:field-observation-tower} precede classification or comparison
of current rows. Use Section~\ref{short:coprime} to handle only the
sealed marked private types and to retain old augmented products
as literal copies. The full original pairs are inherited by
the indicated true inverse images; a different later field on
new heavy axes instead uses its own fresh grade measurement
(Sections~\ref{short:whole-birth-field-pairs} and
\ref{short:later-field-remeasure}). No current target solution is
used to obtain any of these data.

Next work at one fixed relative star and one exposed grade.
Unwind each sealed projected membership on this star by adjoining
its child ratio and whole zero condition. Keep its earlier
tests in the indicated typed operands on that same original
shadow. This identifies the local root output with the joint
image of \(\widehat W_X\), not with global membership in a
particular older \(C_i\). The fixed-arity flat tests are the
resulting bounded whole-tuple tests. Their lifted operating group,
the whole ordinary shadow, and the common-normalizer predicate
are supplied above. Lemma~\ref{short:exact-flat-virtual-grades}
now establishes the inherited point marks and strict
decrease on this flat presentation. It neither calls a row solver
nor uses a global comparison of an earlier marked predicate.

In the flat proof order the dependencies by remaining exposures,
then by number of moving constituents within one abelian exposure. The base of
complete prescription checks the entire indicated bounded tests
on their real local operands; at a free step the
whole-fiber corrections of Section~\ref{short:cone-fresh-source}
give that prescription after the earlier values. At an
abelian step full prescription uses the next exposure. Hereditary
row generation uses strictly smaller count by the
fixed-index constrained annihilator identity~\textup{(2)}.
After that generation is known, the same-count character gluing
uses the positive decorated transfer in
Sections~\ref{short:relation}, \ref{short:actual-interval} and
\ref{short:pure}, with the active entries of~\textup{(4)}.
The proved kernel defects and full supported degree are
Lemmas~\ref{short:exact-first-list-activation} and
\ref{short:whole-preimage-smallness}. The degree-zero comparison
in Section~\ref{short:obstruction} and the degree-one filling
there yield one compatible value tuple, which the already
available full-prescription step realizes. The output of this
flat induction concerns its true tuple group and its joint
additive output, including CR, not the global older predicate.

The outer relative locality then uses the joint projection to
descend those flat fixing subgroups for the individual terms inside the requested operating
group; it uses neither a product of marginal outputs nor its
own current locality theorem. At its last full prescription,
each still projected older test is restored by the two strictly
earlier-template applications above and finite duality in its
whole \(F\)-family. This is now one genuine \(C_i\)-element
over the one prescribed exterior. Only once these tests and
the original literal/top tests hold may the pair and coprime
recognition recover \(C_i\) or \(K\) and the original output.
Section~\ref{short:independent-flat-reserve} accounts for the independent
flat floor and these strictly earlier requests separately. The
smaller moving count orders a geometric proof; the induction on earlier comparisons uses only
completed boundaries of strictly smaller shared height.

For the marked case combine this hereditary conclusion with
the Hall averages and the reduction for spaces with a form in
Section~\ref{short:field-observation-tower}. This gives the
support sum for \(D'\). On the stationary augmented port apply the private
and pair width conclusion of Section~\ref{short:q-private-width}
with the pair established in the earlier comparison, on the whole measured cover, not
the hereditary auxiliary one. This completes the relative inputs to the
marked/stationary dispatch and the prescribed prime return.
The actual subset solver, its complete shared preimages, and
both original homogeneous comparisons on a negative cross are
those of Section~\ref{short:extension-assembly}.

\paragraph{The rank needed for a previous comparison.}
The rank, arity and moving constituents above use the
original measured positions. The full earlier \(F\) is
restored for the two applications to the earlier witness.
The updates of Section~\ref{short:cone-fresh-source}
have the logarithmic coefficient of formula~\eqref{eq:s12} in
Appendix~\ref{app:S}. The recurrences for pairs and first
coordinates in Appendix~\ref{app:V} are linear in the
incoming rank and absolute allowances. The resulting full
logarithmic cost is \(O_A(x^6/\log_2(2q))\) at a single
field. Indeed, the number of transfers and the logarithm
of the multiplier for one transfer are each of order at
most \(x^3/\sqrt{\log_2(2q)}\), as derived in
Section~\ref{sec:cost-earlier}. Their product bounds the
logarithm of the total multiplier. To determine which part multiplies an earlier
rank, we next locate the first stage at which the earlier
affine action is available.

\section{When is an earlier affine map determined?}
\label{app:X}
\label{sec:first-determination}

The rank estimate in Section~\ref{sec:cost-earlier} depends on
which stages of a comparison multiply the rank required by an
earlier test. Consider a proposed sequence of partial maps.
At first it may leave the affine transition of the earlier test
undetermined. At some stage all its linear parts and offsets are
fixed, even though the current sequence may still admit many
extensions. From then on, every extension requires the same
displacement on the earlier source.

There are two questions. How soon do we know this displacement,
and how can we certify that a single group element realizes it
on the entire earlier set? Lemma~\ref{lem:early-grade} answers
the first. Lemma~\ref{lem:early-test} answers the second using
local witnesses for the proposed prefix, before any global
extension is known. The resulting recurrence
\eqref{eq:first-time} charges the earlier rank only through the
first stage at which the transition is determined.

Fix a comparison \(v\) on one homogeneous side. Suppose that its
proof uses a completed marked comparison \(c\) at an earlier shared
level. We use the group and position data at \(v\), before the
new subset tests. The same argument applies on the other side.
After a coset representative has been chosen the transported
equations use these two homogeneous calculations on their respective
domains.

There are three separate objects in the proof.
\begin{enumerate}
\item The field action at its original large rank gives the
dimensions of the elementary sections in the orbit calculations.
This is the action measured before subsequent restrictions.
\item A finite group with its original records gives the nodes
and the bounded lists on which to check a witness. Its scalar
coordinate is retained when we pass to the action on a whole
earlier copy.
\item A subgroup prescribed by the current row or extension
problem supplies the fixing groups, the coefficient action and
the translations used to decrease the number of moving
constituents. This subgroup can be smaller than the group in
the second item.
\end{enumerate}
We first describe the exact domain of the earlier test. We then
show that the transfer of this domain to an earlier copy respects
all three actions.

\subsection{The earlier equation on its own source}
\label{sec:previous-source}

For \(c\) keep the reference immediately before imposing its
marked zero conditions. This includes all preceding tests of
that reference. Its \emph{exterior} is the whole common action,
including every map or observation that will be used outside
that copy. The active set \(I_c\) is its original set of
displacement summands. A list \(F\) selects \(J_F\subseteq I_c\).
Different choices of \(F\) use the same parent action on \(I_c\).
For a source slot \(s\) write the parent affine transition as
\[
                \Phi_s(g)(w)=m_s(g)w+d_s(g).
\]
This is the affine decomposition into the linear part and
the image of the origin. Its codomain is the slot at the
destination of \(s\). The
permutation of slots is included in \(m(g)\). When two values
are subtracted to form a displacement, both readings with their
actual incidences are retained.

Let \(C_c\) denote the earlier homogeneous group over identity
on its entire exterior before imposing the new zero on \(J_F\).
On these slots it acts by translations, and we write
\[
                U_{c,F}=\{(d_s(k))_{s\in J_F}:k\in C_c\}.
\]
This definition takes one common kernel element for the
entire selected set. Applying a correction \(k\) on the source
and then the parent map \(g\) gives \(gk\) with
zero displacement on \(J_F\), exactly when
\begin{equation}\label{eq:source-ratio}
 u|_{J_F}\in U_{c,F},\qquad
                     u_s=-m_s(g)^{-1}d_s(g).
\end{equation}
The second formula defines the required source displacement
by applying the inverse linear map to the negative offset.
Indeed, \(d(gk)=d(g)+m(g)d(k)\) by composition. Vanishing of
this vector requires exactly the prescribed source displacement
at every selected slot. The membership condition enforces those
values simultaneously. This is \eqref{short:boundary-defect}
in source coordinates. The
calculation takes the offset of the parent before correction.
For a child \(ag\) with \(a\) a target translation the
linear part is unchanged, but its offset is \(d(a)+d(g)\).

Equation~\eqref{eq:source-ratio} makes sense as soon as the
complete affine transition is known at each of the slots in
question. We will apply it to a globally proposed initial part
of a list of maps. Each required local set has a full witness
for that initial part. The global proposal itself may still
have no known extension. In particular we cannot choose a
global \(g\) merely to define \(u\). The maps used in the
definition will be obtained from the proposed earlier records
in Lemma~\ref{lem:holder} below.

Only a completed marked family produces this kind of earlier
request. At an open prefix the immediate references have
separate exterior coordinates. An earlier product with
decorated pins remains a product with its given zero tests,
anchor incidences and earlier maps. A local comparison returned
as a condition on its entering reference keeps that condition
on the same reference. These are the constructions of
Appendices~\ref{app:I}, \ref{app:J} and~\ref{app:N}.
They do not add a request for a new independent private
translation at each local test.

\subsection{The full set of original records on a frame}
\label{sec:ordinary-shadow}

We recall precisely the local witnesses used for
\eqref{eq:source-ratio}. Work on a finite field cover with
scalar projection \(\pi\) and \(p\)-kernel \(P\). A node in
the original family is a marked stable term of the point stabilizer of
an original record or an eligible ancestor of such a terminal,
as in Section~\ref{short:cone-list-domain}. For a node \(D\)
let \(\sigma_D\) be its two ordinary marks, one primal and
one dual. Project these columns to the supported block in
use. For a paired frame \(X\) keep
\begin{equation}\label{eq:ordinary-shadow}
                \mathcal X_X=\{D:\operatorname{pr}\sigma_D
                                       \text{ lies in }X\},
\end{equation}
intersected with the previous original restrictions. We call
this the ordinary shadow of \(X\). The mark of an ancestor is
contained in the mark of its descendant, so the shadow is
closed under ancestors. It is a union of \(P\)-orbits, since
\(P\) acts trivially on the scalar columns. These properties
persist on projecting the same columns onto a smaller
supported block. The effective core at an intermediate
stage is the subcollection on which that stage prescribes
values. The other records of \(\mathcal X_X\) are available
to a witness on this frame without making their values common
to all frames.

Retain a selected family on a frame when its required ordinary
support lies there. Retain its slots whose reading lists,
ancestors and specified slot marks lie in the shadow, using
the transported supports. At a point with several valid
reading lists we use their common original slot value. A
missing reading on a smaller shadow supplies no prescription
there. The full original incidence with the coefficient and
the destination is part of a reading. The parent and child
use the same original shadow.

Here is the bounded-list argument for this convention. For a
homogeneous subgroup \(N\) of the scalar kernel take the passing
assignments of maps on the shadow that are images of a true
\(N\)-element on each required bounded list, with its inherited
ancestors. The representative may depend on the list. Each
map at a node is a whole map, including its coset on the
corresponding fiber. Single records have destinations in the
shadow, and pair consistency gives an injection, hence a
permutation of this finite set. Taking the list at its transported
location proves closure under products and inverses.
The movement and automorphism filtrations of Appendix~\ref{app:P}
make these groups \(p\)-groups. The same statements apply to
the group of earlier ratios in the corresponding transported
type. All affine slot actions are defined by their original
bounded lists, so composition uses the actual destination
list, and the joint test of two readings gives the same
transition at either one.

Suppose a parent \(e\) normalizes the earlier type and its
earlier accepted conditions. For a local ratio \(a\), to test
\(eae^{-1}\) at a list \(L\), use the ratio representative on
\(e^{-1}L\) and the parent on
\[
                         e^{-1}L\ \cup\ ae^{-1}L .
\]
When the parent has a single representative on this union, ordinary
conjugation proves the required image condition. More generally the
common relation of Section~\ref{short:raw-local-normalizer}
requires precisely that transport of a true ratio record on a
list and its image give a record of the transported type.
Apply it also to the inverse. This uses one fixed bound on the
size of a union of two lists. It avoids doubling the allowed
arity at each earlier level. The same conjugation preserves
the earlier accepted subgroup because both participating maps
satisfy its conditions. The argument requires the full shadow,
since an effective core alone can omit a node in the second
list.

For fixed \(F\) write \(K_{X,F}\) for this local ratio group.
Its displacement is a translation on all the retained slots.
The common parent therefore acts on the direct sum
\(\bigoplus_F d_F(K_{X,F})\), permuting the summands as
prescribed. In particular, if the independent translation
choices are denoted by \(\xi\), the multiplication of pairs
and their defect are
\[
 \begin{split}
 (e,\xi)(e',\xi')&=(ee',\xi+m(e)\xi'),\\
 c(e,\xi)&=d(e)-\xi .
 \end{split}
\]
The product transports the second translation by the first
linear action before adding the first translation. The
defect subtracts the chosen translation from the required
displacement in those same coordinates.
The defect satisfies the affine composition law. A true accepted
parent has a zero defect on every retained set by restriction of
its private witnesses. Restriction to a smaller frame also takes
a passing array to a passing array on the retained data. This is
a description of the local witness problem. At the end of the
argument the earlier direction test must use the actual \(C_c\)
in \eqref{eq:source-ratio}.

\subsection{Independent copies of an entire comparison}
\label{sec:whole-copy}

For a completed comparison keep together its entire original
description before the new zero test. This includes its own
joint private action, its exterior, all previous conditions and
its full, unreplicated output set. We call an occurrence of this
entire description a \emph{block} in this appendix. In particular
an orbit of positions or a slot of the output need not be a
block. A correlation present when the comparison was formed
stays inside it.

\begin{lemma}\label{lem:block}
At identity on all the exterior data the later independent copies
of one completed comparison have the product of their original
whole-block kernels. After the coprime reduction, the corresponding
independent factors are indexed by simultaneous orbits of whole
blocks. The earlier displacement image and its annihilator split
over these factors, including the allowed fixed-copy constraints
at one position.
\end{lemma}
\begin{proof}
Induct on the constructions carrying a completed comparison.
Restriction by a condition on the exterior takes an inverse image,
so it leaves the kernel over exterior identity unchanged. In a
product of child fibers over a common reference, identity on the
entire exterior fixes the common maps and child addresses. Any
permitted automorphism in one child extends by identity in each other
child, and every kernel element is a tuple of these automorphisms.
When a further map is read across children, that map is part of
the exterior for this calculation. Before the product is completed,
the still separate maps are retained as separate coordinates.
A projected condition returns on the entering reference. No later
test can read a removed witness as a new private coordinate.
These are exactly the two operations on the kernel described in
Appendix~\ref{app:N}. They prove the product assertion by induction.
A family coupled at its origin is applied as one factor throughout.

Let \(\mathcal A\) be the set of these independent occurrences
before the coprime reduction, with product of groups
\(\prod_{\alpha\in\mathcal A}K_\alpha\). Intersect the product
with the Sylow subgroup \(\Pi\) of the construction in
Appendix~\ref{app:N}. The product is normal in the indicated
group, so its intersection is Sylow in the product. Such a
Sylow subgroup is the product of the respective Sylow subgroups,
by projection and order. For the retained Hall group \(A\)
and an orbit \(\beta=A\alpha\) of whole blocks, evaluation at
\(\alpha\) gives
\[
 C_{\prod_{\alpha'\in\beta}(\Pi\cap K_{\alpha'})}(A)
                \ \cong\ C_{\Pi\cap K_\alpha}(A_\alpha).
\]
The inverse transports one fixed element along the orbit. The
stabilizer condition makes the transport independent of the
chosen word, and the resulting tuple extends by identity on the
other orbits. If an element of the normalizer of \(A\) fixes
\(\beta\), it can be multiplied by one element of \(A\) to fix
\(\alpha\). The ambiguity is precisely \(A_\alpha\). Thus
\[
                        N(A)_\beta/A
                         \ \cong\ N(A)_\alpha/A_\alpha .
\]
For a further attachment use the stabilizer of the simultaneous
tuple in this same action. This accounts for the possible motion
of the original representative before passage to the quotient.

The displacement map on the product uses the original whole
output on each factor. The coprime fixed-coset result in
Appendix~\ref{app:N} applies to that entire output. Hence
\(U_{c,F}=\bigoplus_\beta U_\beta\) in the resulting partition
of slots, and annihilators split in the corresponding dual
partition. Taking a fixed number of copies, imposing a subgroup
at an individual position, taking a local image or restricting
final support all preserve this decomposition. Duplicate
readings of one slot remain readings of the same variable.
This proves the assertion for the row operations of
Section~\ref{short:rows}.
\end{proof}

It follows that a generating row can be chosen on one \(\beta\)
and extended by zero on the other blocks. Its fixing subgroup
will be chosen inside the required operating group stabilizing
this \(\beta\). The extension argument for its support uses
that same block and subgroup. A different row can use a
different block. All the internal correlations on the selected
block are retained. In particular this reduction needs no
simultaneous pin of all the blocks permuted by the acting group.

\subsection{Recovering the affine transition from an ancestor}
\label{sec:holder}

For one occurrence of an earlier equation let \(t\) be the
attachment of its parent reference together with the summand
of \(I_c\) and the original position and type data needed to
read that summand. We call \(t\) its address. When several
observations are required, use their joint tuple or the
indicated bounded list of such addresses. The list \(F\) selects
summands of this one parent. Its whole ordered heading will be
restored at the test of \(U_{c,F}\). Neither \(F\) nor a possible
value of an entire permutation is an extra coordinate of \(t\).

We first verify that the affine action on these addresses is
defined on the coprime quotient. Before passage to that quotient,
take the average of the \(A\)-orbit of the zero of the full
original affine output, using the inverse of \(|A|\) on the
finite abelian \(p\)-group. In coordinates this is
\[
                        o=|A|^{-1}\sum_{a\in A}\Phi(a)(0).
\]
This is an average in the additive group of the output. Its
normalizing factor exists because the order of the averaging
group is prime to \(p\).
Every map of the affine action preserves affine combinations
whose coefficients sum to one. Hence \(o\) is fixed by \(A\).
The selected \(F\) is fixed by \(A\) and each translate of
zero on \(J_F\) belongs to its permitted direction by
\eqref{short:boundary-defect}. The restriction of \(o\) belongs
to this same subgroup. Replacing zero by \(o\) consequently
gives an allowed common choice of origins for every \(F\).
Its projection to any one selected family is the average for
that family. A transporter normalizing \(A\) maps the fixed
torsor to the corresponding fixed torsor, so its rebased
displacement belongs to the fixed output. We use the same
origin for the parent and its children. In particular the
test on the quotient is still \eqref{eq:source-ratio}.

For an \(A\)-orbit of a tagged tuple take one representative
and correct the transporter by one element of \(A\) for that
representative. The remaining ambiguity is its stabilizer
in \(A\), which acts trivially on the indicated fixed torsor.
Lemma~\ref{ph:quot} and the fixed-coset calculation of
Appendix~\ref{app:N} give the entire joint direction on this
quotient. The construction supplies an affine action
between the corresponding fibers, including the affine
composition law. This use of the parent before imposing zero
is possible because it occurs as a component of the system
of records in Appendix~\ref{app:N}. An element of the exterior
alone would determine only the displacement class in
\eqref{short:boundary-defect}.

\begin{lemma}\label{lem:holder}
Let \(\pi:G\to\SL_h(q)\), \(q=p^f\), be the finite field cover
at the original supported rank of a comparison, with \(p\)-kernel
\(P\). At an address \(t\) of the preceding kind let \(T_t\)
be the largest full pointwise stabilizer of signed marks in
\(\pi(G_t)\) in the permitted range, retaining all the stipulated
scalar coordinates of the address. Put
\[
                   D_t=(G_t\cap\pi^{-1}T_t)^\infty .
\]
The subgroup \(D_t\) fixes the whole earlier affine alphabet at
\(t\). Its complete map determines the affine transition at
this address. Every indicated original reading of the transition
has \(D_t\) as an ancestor, after adjoining the address to the
reading if necessary.
\end{lemma}
\begin{proof}
The small-index bound of Appendix~\ref{app:B} gives a signed
mark for the point stabilizer at the original rank. To see that
there is a largest permitted stabilizer, start with this mark and
join its stabilizer with the other admissible stabilizers one at a time.
By \eqref{short:fixer-join} each join intersects the two
primal marks and the two dual marks. It stays inside
\(\pi(G_t)\), the mandatory columns remain fixed, and the
mark can only decrease. There is room for each join by the
common rank bound at the original field. The finite result
is transported under changes of address. The stabilizer is perfect,
so \(\pi(D_t)=T_t\).

We check the coefficient action at the specified address.
For the evaluation of a difference of two affine shifts, the
contragredient action at the covector cancels the action on
the direction. For a local elementary section, a shared linear
reading or an anchored constituent, keep its actual designated
parents, directions and preceding observations. The linear
action is a section of the corresponding fixed-parent map
images, by the simultaneous inheritance argument of
Appendix~\ref{app:N}. At the large rank the observation argument
of Lemma~\ref{rate:qphysical} excludes the supported projective
special linear group from each of these images. Use the kernels
of the preceding maps in order, so this conclusion applies to
their one joint action. The stable term of the derived series over the broad
middle block of the stabilizer therefore acts trivially. Indeed,
any image of this terminal without that simple factor is solvable,
and a perfect solvable group is trivial.

For an earlier coefficient initially controlled on the
complement of its marked frame, take the full preimage of
the supported middle block in \(D_t\) and its stable term of the derived series.
The block normally generates \(T_t\) by the root calculation
following \eqref{short:fixer-join}. Consequently the normal
closure of this terminal in \(D_t\) maps onto \(T_t\). The
remaining quotient of \(D_t\) is a perfect image of a
\(p\)-group and is trivial. Thus the same linear fixation
holds on \(D_t\). This is the stationary case for earlier
outputs used as records in Appendix~\ref{app:W}. A new
coefficient with moving linear constituents is handled there
by its own calculation. At the fixed address the affine
offset on \(D_t\) is now a homomorphism to an abelian group,
so is zero. Hence \(D_t\) fixes the entire affine action.

For \(d\in D_t\), composition gives
\(\Phi_t(gd)=\Phi_t(g)\). In particular at the parent
homogeneous group \(C\) the transition factors through the
whole coset \(g(C\cap D_t)\) of the map. This statement
uses the coset, including its action on the fiber. The
destination name alone need not determine it.

Finally take an ordered reading \(r\) of this same map
and adjoin \(t\) to its record, retaining the incidence,
the destination and equality of its whole projected map.
This is the ordered record construction of
Definition~\ref{ph:plant}. Use all transported compatible
readings if a choice occurs. Every original action extends
uniquely on these incidences. A completed assignment projects
back by forgetting them. The number of operands increases by
an absolute constant and the logarithm of the position count
remains \(O_A((1+H)k)\) by the address bounds in
Appendices~\ref{app:N} and~\ref{app:O}.

The stable term of the derived series \(E_r\) of the joint record fixes
\(t\). Its full signed scalar stabilizer lies in \(T_t\) by the
construction of the largest stabilizer. Since every perfect subgroup
of a finite group lies in its last derived subgroup, we
have \(E_r\le D_t\). The ancestor closure of
Section~\ref{short:cone-list-domain} therefore contains \(D_t\).
Restriction of a whole map at \(E_r\) gives the map at
\(D_t\). The same reasoning for the bounded reading
list preserves the joint values of a difference. We have
used only ancestors of original records.
\end{proof}

\subsection{Conditioning on a complete earlier block}
\label{sec:conditional-grade}

At a newly measured field let \(h\) be the original large
rank, \(z=\log_2(2q)\). By Appendix~\ref{app:O},
\[
           h\gg_A k/\sqrt{xz},\qquad
           h\log q=O_A(k),\qquad 1\le z\le C_Ax .
\]
The first estimate comes from the order threshold and the
fixed fraction of rank retained. The second follows from the
degree bound. The lower bound on the logarithmic field size
is immediate from its definition, and the upper bound follows
by combining the first two estimates.
Write \(\beta\) for a selected whole block, after the Hall
identification of Lemma~\ref{lem:block}. At the first comparison
the enclosing block is fixed. At later comparisons the selection
will be made in the required subgroup with a supported point
stabilizer. We prove the cost of making one further selection,
or of reading one further address \(t=(\beta,s)\) in this
block. Write \(\delta=\delta_{v,c}\) for the positive gap of
shared heights from the current comparison to the earlier one.
Here \(\delta\) counts levels and is independent of the
threshold parameter in Section~\ref{sec:outer}.

\paragraph{The conditional number of destinations.}
In a fixed \(\beta\) the orbit of the next address has logarithm
at most
\begin{equation}\label{eq:cond-dest}
                            C_A(1+\delta)k .
\end{equation}
At the comparison where the summand was created it is one
original displacement index with a bounded number of retained
qualifiers. Its possible destinations have logarithm \(O_A(k)\)
by the address count in Appendix~\ref{app:O}. Follow the
path of its attachments up to the fixed block. A copied
comparison supplies the address of the copy and the indicated
immediate sibling or incidence. The prescribed maps stay on
their original domains. A new augmented anchor is a retained
qualifier. After its attachment has been fixed, a stipulated
deeper pin has one conditional destination. In a completed
marked product \(F\) selects a sublist of the common parent
output and does not create another parent address. Pending
prefixes retain their separate immediate coordinates. The
same-height restrictions that return on the entering reference
add no further copy. Thus a bounded number of retained addresses
is charged at each of the \(\delta\) intervening levels, by
the construction of Appendix~\ref{app:N}. Multiplication of
these conditional numbers gives \eqref{eq:cond-dest}.
For simultaneous Hall orbits adjust to the one representative
of \(\beta\) and use its stabilizer, as in Lemma~\ref{lem:block}.
Taking this quotient cannot increase the count. The argument
also applies to the address of the next complete block by
stopping at that block. It counts the destinations of positions,
independently of how many whole maps can occur at one of them.

\paragraph{The conditional elementary factors.}
Work in the original large group fixing \(\beta\) over the
supported complement of its paired mark \(B\). Let
\(P_\beta=P\cap G_\beta\) and \(P_t=P\cap G_t\).
Since \(t\) includes the block, \(P_t\le P_\beta\).
The index of the projected stabilizer of \(t\) in this
complementary group is at most \([G_\beta:G_t]\) on the
restricted action, hence is bounded by
\eqref{eq:cond-dest}. The small-index calculation gives at most
\[
                           O_A\left(1+
                           \frac{(1+\delta)k}{h\log q}\right)
\]
additional ordinary axes whenever the rank remaining after these
short marks is at least a fixed fraction of \(h\).

For the moving coordinates use the characteristic lower
exponent-\(p\) series \(P_j\) of the original kernel and the
subnormal chain
\[
                         P_\beta\cap(P_jP_t).
\]
The factors inject into \(P_jP_t/P_{j+1}P_t\), equivariantly
under the stabilizer of \(t\). They are elementary abelian
and their dimensions sum to
\[
               \log_p[P_\beta:P_t]
                 \le \frac{C_A(1+\delta)k}{\log p}.
\]
Indeed the dimensions telescope through the elementary
quotients, and the index is at most the number of destinations
in \eqref{eq:cond-dest}. Dividing the binary logarithm by the
logarithm of the prime converts it to prime-field dimension.
In the original large complementary action, each moving
constituent uses at least \(c_A fh\) prime dimensions by the
stable signed splitting of Appendix~\ref{app:P}. Thus the
number of additional moving constituents is
\(O_A((1+\delta)k/(h\log q))\). Replacing the point stabilizer
by its stable term of the derived series adds no moving constituents between \(P_t\) and
\(P\cap D_t\). Indeed \(P_t\) normalizes \(D_t\), and
\([D_t,P_t]\le D_t\cap P_t\). Intersecting the central
series with this interval gives only stationary factors.

For a further supported subgroup \(J\) intersect this same
chain with its scalar kernel and compare it with the
intrinsic chain by the equivariant Schreier refinement of
Section~\ref{short:relative-grade-actual-mark}. Both chains
have the same endpoints in that kernel. A projection to the
action on the whole block retaining the scalar gives
subquotients of these same factors, because the kernel
of the projection fixes the block records. Thus the counts
were obtained at the large rank \(h\) even if the requested
supported subgroup acts on a much smaller space.

To obtain a point stabilizer in \(J\), project the ordinary
columns to its supported scalar. At each successive affine
fiber quotient by the actual translation image of the kernel
at that prefix. In the quotient the action factors through
the scalar. Its cocycle is a coboundary by the fixed, natural
and dual calculations of Appendix~\ref{app:P}. From a fixed
origin mark the displacement of the desired point in each
moving component. A lift of the complementary scalar then
moves the point by a displacement in the attained translation
image. Correct within that kernel and continue with the
stabilizer obtained. Each moving constituent costs at most one paired
axis. This is the point-mark argument of
Lemma~\ref{short:exact-flat-virtual-grades} applied with the
retained conditional factors. It yields a subgroup in the
prescribed \(J\), covering the complementary scalar and
fixing the selected block or address.

\paragraph{A single flag bound.}
Set \(w=C_A\max\{1,k/(h\log q)\}\). At each selection the
additional rank is at most \(C_0 w(1+\delta)\) for an absolute
\(C_0\). With \(L\) levels remaining allow \(C w(1+L)\)
axes for the whole remaining path, where \(C\ge2C_0\).
The bound is preserved after the selection since
\(1+\delta\le2\delta\) and the remaining length becomes
\(L-\delta\). The sum over a path is consequently
\[
             O_A((1+H)k/(h\log q))=O_A(x/\sqrt z).
\]
For the equality, the rank lower bound gives a contribution
of order at most \(\sqrt{x/z}\) per level. The shared-height
bound allows at most a constant times \(\sqrt{x}\) levels.
At the scale in \eqref{eq:dyadic} this is \(o(h)\) uniformly.
Starting with the empty flag proves by induction the use of
at least \(h/2\) in the preceding large-rank estimates.
The additional omissions required by a particular supported
test use the separate relative rank accounting of
Appendix~\ref{app:W}. The full old ordered heading \(F\)
is restored for its two requests, outside the bound on
these flags.

\begin{lemma}\label{lem:early-grade}
In the comparison at \(v\), the complete affine transitions
needed for an earlier marked test \(c\) are determined by
the end of a grade \(g_{v,c}\) satisfying
\[
                  g_{v,c}\le C_A\left(1+H+
                         (1+\delta_{v,c})\sqrt{x/z_v}\right).
\]
This applies at a conditioned whole block and under the
supported restrictions of its field.
\end{lemma}
\begin{proof}
In the order of Appendix~\ref{app:Q} the grade of a node
is its ordinary plus moving rank \(\rho\) and the depth of
its copy. All proper predecessors have smaller grade.
The grade is completed after its movement, derived factors
and final free choice have been prescribed. Thus it gives
a whole map. By Lemma~\ref{lem:holder} the map at \(D_t\)
determines the required affine transition, including its
offset. The address count and elementary factors just proved
give ordinary plus moving rank
\(O_A(1+(1+\delta_{v,c})k/(h\log q))\).
The copy depth is \(O_A(1+H)\) by the shared-height bound.
Also \(k/(h\log q)=O_A(\sqrt{x/z_v})\) by the original rank
bound in Appendix~\ref{app:O}, since the logarithm of the field
size is within a constant factor of \(z_v\). Adding these
contributions gives the stated grade bound.
If the field changes, begin with the full preserving preimage
and measure it at its own original rank by
Section~\ref{short:later-field-remeasure}. No columns from a
different field are used.
\end{proof}

\subsection{Transferring a local problem to a whole block}
\label{sec:shadow-transfer}

Lemma~\ref{lem:early-grade} used a field chart with an enclosing
block already fixed. We must supply the local witnesses for that
chart from the original comparison. Restriction of a point
stabilizer to a subgroup can give a finer fiber. We construct
the required map on whole maps using additional, uniquely
determined records.

\paragraph{Records with a prescribed flag.}
In the original finite field presentation include copies
\((r,\beta,\theta)\) of an original record \(r\) together with
its block address and an ordered flag \(\theta\)
of paired scalar columns. The flag records the successive
short marks of Section~\ref{sec:conditional-grade}. Use the
total bound there, deducting the rank already used at each
selection. The scalar determines the transport of the columns.
Require the original incidence at \(r\) and equality of the
entire map on its old alphabet. In particular a shared
exterior record uses its old map. The additional data are
forced by an original map and the scalar, and a completed
assignment projects to the original conditions. The kernel
of the scalar fixes the columns, so they add no moving
constituents. A flag of total rank \(r_0\) has at most
\(q^{O(hr_0)}\) destinations, with the finite choices of
lengths kept as types. By the flag bound this costs
\(O_A((1+H)k)\) in the logarithm. The simultaneous block
address has this same bound. Ordered tuples of columns are
one transported record in Definition~\ref{ph:plant}, with
bounded incidence and equality tests. The ordinary rank
and list estimates therefore hold with an absolute increase
of the constant in \(M=O_A(x/\sqrt z)\). These flags are
used in the existence proof. The algorithm does not enumerate
the possible flags as a new family of comparisons.

Use the original untagged address to read an earlier affine
transition in Lemma~\ref{lem:holder}. The additional copies
with flags serve to pass to a smaller block. Their extra
coordinates do not enter that first read.

\begin{lemma}\label{lem:shadow-lift}
Let \(G\) be the finite group for the current records,
\(\beta\) the selected block, \(B\) the accumulated paired
flag and \(W\) its complementary space. Set
\[
         U_B=G_\beta\cap\pi^{-1}(\SL(W)),\qquad
         \phi:U_B\twoheadrightarrow\overline G ,
\]
where \(\overline G\) is the image on the entire original
block, retaining the scalar. For each original node \(E\)
of this block put
\[
                         E^\uparrow=(\phi^{-1}E)^\infty
                              \quad\text{in }U_B.
\]
Then \(E^\uparrow\) is an original node in the parent family
with \(\phi(E^\uparrow)=E\). The local shadow at \(X\) receives
its original nodes and all required bounded-list tests from
the parent shadow at \(B+X\), with previously omitted frames
restored.
\end{lemma}
\begin{proof}
The scalar is retained, so \(\ker\phi\) is a \(p\)-group.
Since \(E\) is perfect, all derived groups of \(\phi^{-1}E\)
project onto it, giving the asserted equality. If \(E\) has
ordinary marks \(U,L\) on \(W,W^\vee\), the scalar on the
lift is exactly the signed stabilizer with marks
\[
                           B+U,\qquad B^\vee+L
\]
in the original chart. Here \(B\) and \(B^\vee\) denote the
primal and dual spans of the flag. The two pointwise conditions
on that paired flag give the embedded copy of \(\SL(W)\).
Inclusion of nodes is preserved under the lift and conjugation
transports the lift. Different nodes have different lifts by
their images.

By definition, \(E\) contains the terminal of some original
record \(\bar r\) of the block. Use the corresponding parent
record with its true occurrence, the address \(\beta\), and
the flag obtained by prefixing \(B\) to any further scalar
flag on \(\bar r\). It is included by the single flag bound.
Its terminal fixes \(\beta\) and \(B\), hence lies in \(U_B\).
Its projection is perfect, fixes \(\bar r\) and has a full
signed stabilizer on \(W\) respecting all the scalar qualifications.
The argument for the largest stabilizer of Lemma~\ref{lem:holder} puts
this image in the marked preimage for \(\bar r\), and
perfection puts it in the terminal there. Thus the parent
record terminal lies in \(E^\uparrow\). The latter is an
eligible ancestor. It has the full stabilizer just calculated,
and the elementary factors remaining after enlargement
are subquotients of those of the original terminal, with
the rank monotonicity of Appendix~\ref{app:P}. Consequently
\(E^\uparrow\) belongs to the original ancestor-closed family.
If \(E\) belongs to \(\mathcal X_X\), the marks of
\(E^\uparrow\) itself put it in the parent shadow at \(B+X\).
Every strict ancestor is present as well. The finer record
used to prove that \(E^\uparrow\) belongs to the original
family need not itself belong to this shadow.

Now fix a parent witness on this enlarged shadow, including
its earlier homogeneous ratio. The map at \(E^\uparrow\)
projects modulo \(E\), since changing a representative by
an element of \(E^\uparrow\) changes its projection by an
element of \(E\). The representative is taken in the
group of the required type. In particular the earlier ratio
has scalar identity and preserves the enclosing whole block,
whose exterior it fixes. Equivalently a representative for a
nonempty list of these tagged source and target cosets belongs
to the indicated stabilizer after the block alignment, since
the cosets are in \(U_B\). This supplies the correct projection
of each whole map. Inclusion and conjugation give the
compatible destinations and restrictions to ancestors.

For one bounded list of original local nodes choose the
representative of that same parent witness on the lifted
list and its required ancestors. Its projection is a
single representative on all the local entries of the
list. This applies to the original homogeneous group and,
in their order, to the earlier admissible ratios. The
entire fixed-exterior groups inside a block are projections
of the corresponding transported family by Lemma~\ref{lem:block}.
An element with the given exterior identity extends by
identity on the other independent blocks. Therefore for a
local true ratio \(\bar n\) on a list \(L\) we can choose a
preimage \(n\) of the same type. The list \(nL^\uparrow\)
is \((\bar nL)^\uparrow\). Apply the common normalizer test
to \(L^\uparrow\) and \(nL^\uparrow\), then project its
result. This gives exactly the local normalizer test in the
required earlier group. The construction works for the
inverse operation as well.

The resulting local assignments are projections of one
chosen parent witness. Representatives on bounded lists
verify their compatibility. There is no demand for a single
representative on an arbitrary union of such lists. The
additional formal nodes of the finite filling argument are
constructed within that argument, after its original nodes
and tests have been supplied. They are not further inputs
to the original shadow of \eqref{eq:ordinary-shadow}.
\end{proof}

\subsection{The groups used after restriction}
\label{sec:two-field-groups}

We verify that the finite group \(\overline G\) of
Lemma~\ref{lem:shadow-lift} can be kept for the geometry
when the operating subgroup is smaller. This avoids
asserting that a newly computed terminal in a subgroup
is a projection of a terminal of the original group.

At a new field, start with the group \(CH_1\) of
Appendix~\ref{app:W}, where \(H_1\) is the specified minimal
subgroup over the supported scalar in the actual request.
Its scalar kernel fixes the old marked selector values, as
proved in the predecessor calculation of Appendix~\ref{app:Q}.
The full augmented group used for the pair estimate of
Appendix~\ref{app:V} continues to be used for that estimate.
At a selection of a whole block take the stabilizer over
the short flag and then its image \(\overline G\), with the
scalar retained. Each scalar-identity element of this image
has a scalar-identity preimage in the preceding group. Thus
the property of fixing the marked values is inherited,
even though the positions of their attachments can move.
For a Hall orbit of blocks use the simultaneous representative
and its stabilizer of Lemma~\ref{lem:block}.

The groups of homogeneous motions and of earlier ratios over
a full exterior are transported on the whole collection of
their occurrences. In particular the original typed ratio
kernel is the intersection of the group before imposing
zero with identity on the full outside set, as in
\eqref{short:boundary-kernel}. Both are preserved by
transport of the whole collection at its fixed selector.
The corresponding ratio group \(L_e\) is therefore normal
where needed in the scalar kernel. Inside a selected block
take the entire transported collection of the next earlier
occurrences, with the enclosing exterior also fixed. The
same argument gives the required normality for their
images. Individual moving positions do not have to be
normal subgroups of this action.

We check the three uses of the field presentation separately.
\begin{enumerate}
\item \emph{Finite constructions and the free choices.}
The movement sets \(Q_D\), automorphisms and whole maps of
Section~\ref{short:cone-movement} use the fixed original
kernel and the intersections of the homogeneous group
with \(D\). The finite simultaneous lifting and the free
corrections in Appendix~\ref{app:P} use the corresponding
normal subgroups, their cosets and the whole earlier
\(L_e\). The predecessor
\(\langle D^\ell:\ell\in L_e\rangle\) is computed with
that same \(L_e\). In the proof of the predecessor invariant
the use of \(CH_1\) is that its scalar kernel preserves
the selector, the transported family and the required
exterior identity. All three properties persist as just
proved. The true corrections for a transport to a zero
child come from the subgroup with the already accepted
zero conditions in Appendix~\ref{app:W}. No such
correction is required for an arbitrary element of
\(\overline G\).

\item \emph{Orbit grades.}
In the comparison of a local tuple action with the original
orbits, use the actual operating subgroup \(J\) and the
simultaneous lifts of its earlier zero conditions.
On each pair of original records a transported entry has a
representative in the fixed finite group with the same
scalar. Its absolute component consists of the prescribed
lift and the earlier ratios on that pair. Over
identity its image belongs to the original \(p\)-kernel.
Lemma~\ref{short:exact-flat-virtual-grades} compares the
chain of the tuple kernel with the orbit partitions of
this \(p\)-kernel. It uses representatives on the pair
and the successive translation images of the current
subgroup. It does not identify the two kernels. The point
corrections and the strict decrease use the kernel in \(J\)
or a minimal lift inside it, with the conditional elementary
factors of Section~\ref{sec:conditional-grade}. Thus all
these corrections take place in the prescribed action.

\item \emph{Generation and extension.}
On a fixed frame the realizable difference group of
Section~\ref{short:rows} uses the full original tests and
their original witness groups. Restricting the operating
group changes the effective marks and the finer collections
on which local extension is tested. The original shadow is
recalibrated by projecting its original columns and retaining
the tests on the resulting lists. At an abelian step the
coefficient homomorphisms, the fixed-index products and the
subgroups at one position are those for the prescribed
action. Choose the minimal lift inside that action when
proving generation at smaller moving count. The decorated
chains and their starts use the indicated perfect lift
there. Consequently the fixing groups in the resulting
rows lie inside the requested subgroup. The full difference
group on the initial frame and the homogeneous group
supplying its original bounded tests have stayed unchanged.
\end{enumerate}

These verifications apply again on each strict descent to
an earlier completed block. They justify using the finite
image in Lemma~\ref{lem:shadow-lift} throughout the local
geometric argument. The full size of a lifted parent node
belongs to the test on the parent shadow. The next grade is
measured in the conditioned block, using the stabilizer
and its own elementary factors. This is why the earlier
outside address is not charged again at that next grade.

\subsection{Testing the earlier direction on a proposed prefix}
\label{sec:old-direction}

We prove the assertion about the first test used in
Section~\ref{sec:cost-earlier}. All earlier groups in the
following argument are those before the new marked zero at
their own comparison, with their strict earlier requirements
already in place.

\begin{lemma}\label{lem:early-test}
Let a proposed common initial segment of the successive
prescriptions in Appendix~\ref{app:W} be given, through the
end of the grade of Lemma~\ref{lem:early-grade}. Suppose it
has complete local witnesses on the frames required by the
two earlier requests of that appendix, with the original
omitted frames and the short flags restored. Then
\eqref{eq:source-ratio} holds for the entire required earlier
set \(J_F\). This conclusion persists under any extension of
the proposed segment. The two earlier requests need only their
sum of relative ranks and the restored marks.
\end{lemma}
\begin{proof}
The group \(C_c\) and the output are on the earlier source.
The already prescribed whole maps at the addresses of
Lemma~\ref{lem:holder} determine \(m_s,d_s\) at each slot
and hence the proposed \(u_s=-m_s^{-1}d_s\). If there
are several transported readings, take all the compatible
readings as described below. No compatibility of the as yet
unprescribed values on different frames is assumed. The
proof will establish membership of the entire vector \(u\)
in the joint translation image.

\paragraph{One group fixing a term.}
First restore the ordered heading of \(F\), with all
the earlier omitted coordinates. Use Lemma~\ref{lem:block}
and stabilize a whole block in the operating subgroup by
Section~\ref{sec:conditional-grade}. For this older system
take a termwise generator \(\lambda\) of the annihilator of
the required output image. The earlier generation result
applies with the full exterior at identity, on the indicated
output support. Extend the term by zero to the remaining
independent blocks.

To compare the two actions on its support, let \(J\) be the
permitted parent group with the heading restored and \(J_c\)
the earlier component. Use the simultaneous group
\[
                  E\le J\times J_c,\qquad
               \rho:E\to J,\quad \sigma:E\to J_c
\]
of Section~\ref{short:archive-replay-fixed-readers}.
Here both coordinates of a pair have the same scalar.
The earlier component at the old reference has the form
\(kg\) for its parent \(g\), with \(k\) a true ratio at
identity on the whole exterior. Such a ratio has trivial
linear action at the selected slots, including their
indices. It also fixes the enclosing block address. Thus
the two components transport the same blocks and have the
same linear actions there.

Let \(H_c\le J_c\) fix the positions and values of \(\lambda\)
over the complementary scalar off its frame \(C_0\). Set
\[
              E_0=(\sigma^{-1}H_c)^\infty,\qquad
              H=\rho(E_0),\qquad H'_c=\sigma(E_0).
\]
Take the inverse image in the simultaneous group \(E\).
It maps onto the specified scalar, and its stable term of the derived series
still does since the scalar is perfect. Its scalar kernel
is a \(p\)-group by the kernel on the parent and the
private ratios. Thus \(H\) and \(H'_c\) are supported
subgroups in their prescribed actions. The agreement on
linear actions shows that \(H\) fixes the corresponding
earlier slots and coefficient values of this very term.
It need not give the same offsets as the second projection.

\paragraph{Including all required readings.}
If an occupied slot has a bounded transported set of reader
and ancestor names, the stable term of the derived series fixing that slot
fixes each of these names. Its only possible nonabelian
simple image on these names would require the large supported
projective simple section, excluded by the permutation
degree bound of Section~\ref{short:cone-position-source-proof}.
A solvable image is trivial. For a smaller supported subgroup
use the inherited pointwise fixation in the original
stabilizer terminal. Hence the corresponding effective
columns lie in the omitted frame and \(C_0\).

For interchangeable readings the following preparation is
done before taking the generating term. Choose one allowed
bounded parent reading list of each slot, with its required
ancestors. Project both signs of its effective marks
\emph{at complete parent prescription} onto the complement
of the restored heading and take spanning ordered columns.
Use the pairs of slots and columns obtained from this choice
by all the indicated transports. Each such pair has a genuine
reading with those columns, whether or not the choice of a
reading can be made equivariantly. Keep the ordinary marks of
the slot as well. Where an ambient action on a larger system
is needed, take all column lists of the same bounded lengths,
giving every duplicate the original output. Each homogeneous
ratio fixes the underlying slot and the scalar columns.
Equality to the original reading is a bounded-list test.

Prescribe the values just on the compatible pairs. This
sublist is invariant in the paired action, since the parent
and earlier transports agree on the slots and the columns
and carry the complete effective marks to the corresponding
marks. Apply the earlier generation assertion to this output
support after keeping all original tests. Projection of the
diagonal duplicated output to the compatible pairs is
injective, as every required slot occurs. The annihilator
includes the equations of equality between displays of
the same value. The rank for a single set of appended columns
is bounded by the sum of the complete effective marks of
its bounded reading list, with the predecessor bound of
Appendix~\ref{app:Q}. This charge is independent of the
number of compatible pairs.

\paragraph{A witness on an earlier frame.}
Use the earlier extension assertion on the support of
\(\lambda\) under \(H'_c\). For each frame \(X\) it requires,
enlarge the parent frame by \(X,C_0\), the actual omitted
heading and the short block flag. In the first case the
effective columns just proved fixed lie there. In the
duplicate case the retained pair puts the complete
projected effective columns of an appropriate reading
in that frame. The missing columns are restored by the
heading. Thus all the required readings occur in the
complete parent core on this frame. This conclusion holds
for every occupied slot together, since it is containment
in the same frame. Each earlier address of
Lemma~\ref{lem:holder} is an ancestor in the ordinary
shadow and its whole map is already prescribed. A
complete local witness for the proposed initial segment
therefore gives the prescribed affine transitions even
if the finer reader maps have yet to be made common.

In this one local witness take the parent map \(e\)
and its own earlier child satisfying zero at \(F\). Their
exteriors agree on the whole frame. Write the child as
\(ae\), with \(a\) its left ratio. By the two-list
normalizer argument of Section~\ref{sec:ordinary-shadow}
and the earlier accepted conditions, the single source
ratio \(e^{-1}ae\) belongs to the permitted earlier
local ratio group. Lemma~\ref{lem:shadow-lift} transfers
its original nodes, exterior identities and required
bounded-list tests to the earlier frame. Since
\(ae=e(e^{-1}ae)\), the affine law and zero on the
child give the values
\[
                 d_s(e^{-1}ae)=-m_s(e)^{-1}d_s(e)=u_s
\]
at all prescribed slots of this frame at once. The first
equality solves the zero-displacement equation by applying
the inverse linear map. The second uses the affine transition
already prescribed on the prefix. Two
available reading lists are compared on their union
in the larger shadow. When a reading is absent on the
smaller shadow it imposes no new value there. No change
is made to the conditions at an available reading.

We have thus supplied a witness for every earlier frame
on the support of \(\lambda\). Their exteriors on different
parent frames need not have been chosen alike. The ratio on
each earlier frame has identity on the exterior of the
same earlier source. Earlier locality now gives an element
of \(C_c\) with the proposed values on that support. Consequently
\(\lambda(u)=0\), since the row annihilates every displacement
from that group and reads only the positions in its support.

\paragraph{One correction for the entire set.}
Apply this argument to each generating term. By finite
duality the proposed vector belongs to the original
joint image. With duplicates this also proves consistency
and descends to the original vector. Thus one element of
\(C_c\) realizes the entire prescribed change in
\eqref{eq:source-ratio}. The two earlier requests used the
rank of a term and the rank of an extension on that term's
support, with \(C_0\) omitted in the second request.
Their ranks add after restoring the omitted coordinates.
The argument is independent for different choices of \(F\)
over the same proposed reference.

Finally the positions, full actions and offsets on which the
test depends are already prescribed. Every extension of the
initial segment uses the same values. This proves persistence.
The final recognition of a completed parent still checks the
original reference conditions, in their specified domains and
order, including the group, exterior, Sylow and Hall conditions
of Appendices~\ref{app:N} and~\ref{app:W}.
\end{proof}

\subsection{Placing an earlier test in the rank recurrence}
\label{sec:rank-recurrence}

Index the ordered stages of the outer extension proof at \(v\)
by \(0,\ldots,n_v\). The inner calculation on the explicit tuple
system of Appendix~\ref{app:W} uses its own initial rank \(E_v\).
It ends in bounded original list tests with the ratios and zero
witnesses already present in that system. Its output is the
joint group of differences at the current step. In particular
the previously projected direction tests of the outer proof
are not inputs to this inner calculation. If \(Y_v\) is the
largest of the necessary inner bounds at this comparison, then
Section~\ref{short:independent-flat-reserve} gives
\[
              \log(2+Y_v)\le\log(2+E_v)+O_A(x^6).
\]
The bound follows by expanding the independent recurrence
of Appendix~\ref{app:W}. Its initial value enters once, and
the product of the number of transfers and the logarithm of
their multiplier is of order at most \(x^6\).
This includes the strict decreases in the number of moving
constituents. The field used for such an inner calculation can
be different from the field at which an earlier family was
formed. Its own full estimate applies in either case.

For the outer proof strengthen the assertion at a proposed
prefix by assuming that the earlier direction tests already
determined there have been verified on that prefix. Leave
all the original requirements in the local witness groups
at every step. At the final stage, after verifying any tests
first available there, the earlier tests therefore hold and
complete recognition is exactly the one in Appendix~\ref{app:W}.

For the backward induction from \(s+1\) to \(s\), include in
the requested rank at \(s+1\) the maximum of the two-request
bounds for all earlier comparisons whose full transition is
first determined there. Include their omitted headings and
complete reader marks. The free-choice or abelian extension
step supplies a common next prefix with the full local
witnesses required at that rank and at the rank of the
remaining proof. On that prefix apply Lemma~\ref{lem:early-test}
to each newly determined condition. This proves the strengthened
hypothesis at \(s+1\). Conditions already verified stay true.
The local difference groups, their homogeneous conditions
and the constraints used in the character argument have not
changed. If a condition is already determined at stage zero,
apply the same calculation to the entering witnesses. Actual
dependencies of earlier conditions use their earlier reference
domains throughout. This proves the assertion by induction
on the stages, inside the induction on strictly earlier
completed comparisons.

To count these dependencies, let \(a_{v,j}\ge1\) denote
the multiplicative rank bound at the transition from \(j\) to
\(j+1\), rounded up to one if necessary. Include
the constant factors and the polynomial factors in the local
parameters in this bound. Let \(s_{v,c}\) be the first
prescription stage just proved sufficient for \(c\), and put
\[
          A_v(s)=\sum_{j<s}\log_2 a_{v,j}.
\]
This definition records the logarithm of the product of the
multipliers strictly before stage \(s\). When inserting the earlier
bound, include a factor \(p_{v,c}\ge 1\). The lower bound of
one allows an unchanged rank. This covers the addition
of its two ranks, restoration of the heading and the omitted
axes, and the retained multiplicity. Indeed the heading is
included in the bound at its own earlier comparison, and
the short flags and additional reader marks cost a polynomial
in \(x\) by Section~\ref{sec:conditional-grade} and the
one-record estimates. The two rank requests together cost at most twice the earlier
bound. Adding the polynomial cost of the flags and marks can
increase this by only a polynomial factor, since the allowance
includes at least one position. Thus we can take
\(\log p_{v,c}=O_A(1+\log(2+x))\), with independent initial
bounds included separately. In particular \(p_{v,c}\) occurs
also at \(s_{v,c}=0\), the case of an initially determined
transition. Then \(A_v(0)=0\) by the empty-sum convention.
The recurrence for one transfer in
Section~\ref{short:independent-flat-reserve} is linear in
the entering ranks. With \(b_v\) a sufficient earlier
comparison bound and \(\ell_v=\log_2(2+b_v)\), the result is
\begin{equation}\label{eq:first-time}
 \ell_v\le\max\left\{d_v+A_v(n_v),\
               \max_c\bigl(\ell_c+\log p_{v,c}+A_v(s_{v,c})\bigr)\right\}.
\end{equation}
Here \(d_v\) includes the initial bounds and the logarithms
of the independent additive terms, including \(Y_v\).
If the calculation uses no earlier comparison, only the first
entry occurs in the maximum.
To see the inequality, replace a sum of a bounded or
polynomial number of terms by its largest term times the
number of terms, absorbing this factor in \(a_{v,j}\).
The two earlier terms at one edge add their ranks, and the
incomparable requirements at a stage take a maximum. A
bound inserted at \(s\) is then multiplied in backwards
substitution by its insertion factor \(p_{v,c}\) and
the \(a_{v,j}\) with \(j<s\). This accounts also for a test
first read at the end of a free stage.

All steps of an entire comparison give
\(d_v+A_v(n_v)=O_A(x^6)\) by Appendix~\ref{app:W} and the
initial estimates of Appendix~\ref{app:O}. At one grade the
successive stages with the same positions need no reset
of the moving count within their block, by
Appendix~\ref{app:Q}. Counting the movement and the
map stages, including their derived and free steps, up to
and including grade \(g\) gives at most
\(O_A((1+g)(c_v+M_v+1))\) transfers. With the logarithmic
coefficient in Appendix~\ref{app:S}, we obtain
\[
           \log p_{v,c}+A_v(s_{v,c})=
                O_A\left(\frac{(1+g_{v,c})x^5}{\sqrt{z_v}}\right).
\]
Indeed, each transfer costs at most the logarithmic coefficient
in \eqref{eq:s12}. Multiplying by the preceding count, the
quadratic bound on the number of stages per grade contributes
two powers of \(x\) and the coefficient contributes three.
The polynomial insertion factor adds only a logarithmic term.
The initial terms of \eqref{eq:first-time} are alternative
places to end a path. On each continuing edge the shared
height decreases by the positive gap used in
Lemma~\ref{lem:early-grade}. Taking a uniform maximum over
the admissible later fields preserves these height gaps.
Section~\ref{sec:cost-earlier} sums the resulting path
and proves \eqref{eq:allowance}. The separate population
count there pays for all copied tables in the algorithm.

\section{Initial representations and the order of parameter choices}
\label{app:Y}\label{short:ordinary-native-profile}

We verify the representation and size bounds starting with the two
graphs. For the field representation at each translation step,
including the earlier references before their zero tests, use
Sections~\ref{short:actual-field-receipt} and~\ref{short:ordered-clause-inheritance}.
For the independent fixed-arity comparison use Section~\ref{sec:fixed-arity};
it does not invoke Theorem~\ref{thm:graph-isomorphism} recursively.

\subsection{Recognizing a normal kernel given by relations}
Let a finite group \(E\) act by the given permutations on a
given faithful domain and other actual role alphabets. Let
\(K\triangleleft E\) be exactly the group satisfying a given collection
of literal predicates within the old allowed domain. An original raw literal point predicate uses
a bounded list of actual operands of one role signature. If a list
originally consists of a variable-arity selected tuple, its addressed
entry and coordinate vertices have already been made retained: use the
literal relations on those vertices, not the tuple as a fresh list of
independent operands. For the dense selected table these are the
ordered incidences of Section~\ref{short:dense-addressed-incidence}. This construction is for those point predicates. A separately designated
whole map remains the action on its old alphabet; it is neither
sampled nor made a new operand alphabet of all maps.

For a bounded signature, take its actual operand tuples, including
all their prescribed \(E\)-transports. Compute their \(K\)-orbits on
that domain from the generators. Record the relation \(a\sim b\)
that two such operand tuples lie in the same orbit. The exact kernel
condition is \(a\sim ga\) at the original scopes. Every element of \(K\)
passes. Conversely such a map preserves the original literal tests,
since those tests are constant on the matching \(K\)-orbits and the
map on each original domain is a bijection. It therefore lies
in the same original allowed \(K\). If we also require the relation
at all the transported scopes, the answer is still exactly \(K\): it
already contains every one of its genuine maps. This argument is
\emph{not} recognition of \(K\) as the full group merely preserving the
unlabelled partition into orbits. A permutation can permute different
orbit classes, and the condition was specifically \(a\sim ga\).
Normality gives
\[
   a\sim b\quad\Longleftrightarrow\quad ea\sim eb\quad(e\in E).
\]
This is the required equivariance of the recognition tests, even if
\(E\) does not fix the marked coloring or the original \(K\)-decoder
graph. On an occurrence transported by a word carrying one chart to the other
use its conjugated kernel; an empty set of allowed maps between the objects does not restrict
any same-side calculation. Equal orbit counts alone do not give a word carrying one chart to the other.

Concretely, an absolute arity \(r_*\) on \(n_0\) retained letters uses
at most \(n_0^{r_*}\) records per signature, both actual sides included
by disjoint union. One can grow the transported closure under the given
\(E\)-generators; no enumeration of \(E\) or \(K\) is used. Orbit
IDs are computed by traversal under the actual \(K\)-generators, and
an orbit-equality table is an optional square of this already bounded
list. Size and bit work are \(n_0^{O(r_*)}\) times an absolute
polynomial in the explicit source tables and generator length. This
can also be done separately per indicated scope; it does not create
one acting group on all combinations of older auxiliary copies. In an older
copied product, retain the same literal scope on that addressed copy,
with its actual transport and sharing equations.

In the recursion on the given relations, the base of the real supplement \(W\) on its
nonfixed simple orbit has length at most 202. Indeed \(|W|\le q^{100}\)
and the genuine primitive quotient of that orbit has the same
simple socle, so each nonidentity fixing this orbit has fixed fraction
at most \(4/(3q)\le q^{-1/2}\). Use the Liebeck--Saxl bound
as stated in Guralnick and Kantor~\cite[Theorem~2.3]{GK},
with \(q\) the natural form parameter. In the unitary case the
matrix field has order \(q^2\). The high rank here
excludes the enumerated low-rank exceptions. An element moving the
orbit has no fixed point there. For the asserted primitive quotient
of a preserved orbit, take a maximal overgroup of its point stabilizer
in \(\langle S,w\rangle\); it cannot contain the transitive \(S\),
and the quotient has equal fibers. These facts justify the fixed
fraction bound on the original orbit and the union bound
\((|W|-1)q^{-101}<1\). Test bases by constant-arity enumeration.
The real decoder uses a bounded tuple of such charts together with
its original fixed-arity orbit/axis occurrences; a later controlled
tag uses its two named charts. Distinct old constraints stay separate.
Thus the absolute packet bound at the original start is available,
not merely the coarser \(O_A(\rho^{-2})\) bound on the bookkeeping
predicates. This is the \emph{same} supplemented base as
Section~\ref{short:physical-entry-bases}, not a new search for a
short base of an arbitrary group.

\subsection{The padded and dense inputs to the kernel comparison}
Use \(K_g=\lceil\log_2(N+2)\rceil\), the outer scale defined in
Section~\ref{sec:outer}. At the root we compare the disjoint union
\(J\) with itself. The symmetric group on its vertices acts
diagonally on ordered pairs, whose colors record equality and
adjacency. The two sides of the union carry no distinguishing
colors. This single stabilizer computation also covers inputs of
unequal size. Lemma~\ref{lem:components} recovers the decision and
the two automorphism groups from the component action, and a
vertex bijection whenever the component counts agree in every orbit.

Use Subsection~\ref{short:outer-handoff} for the actual
strict, prefix and fresh transitions and their physical
returns. A normalized test is not a strict restart.
For an exact condition through the joint axis/parity image,
restore its full preimage in the invoking set of allowed maps. For a
whole normalized query instead use its proved cover by
true source automorphisms. A necessary condition does not finish
the original query. Keep the source finite tests and all
allowed images of those actual choices. A sparse witness
still needs its whole original color test.

\emph{Padded literal.} Use the same addressed positions and
cap below \(Q\) at scale \(k=aK_g\) from that admission,
starting with the actual \(E=K\). At the later low-kernel
entrance keep the actual decoder output sort \(Y\), its
graph as a literal predicate of \(K\), and the supplied
\(E\)-action on both sorts. Only \(K\) is required to preserve
that graph. The preceding normal-kernel argument supplies
transported recognition; the \GroupClass{} parent is the actual
promoted chart image at the size and order of
Lemma~\ref{rate:driver}. Undo the decoder and temporary
restrictions by the same exact preimages and source corrections.
This is the padded input to Lemma~\ref{alg:extension}.

\emph{Dense literal.} Use the inputs and original scale of
Subsection~\ref{short:outer-handoff}. At the site exit,
Section~\ref{dn:slow} obtains the occupied-site action in the
real finite table; Section~\ref{short:visible-site-host} builds
its full pre-identification set of allowed maps, not just a projection of
locally compatible images. The original pair and anchored
reads have the coverage and charges of
Section~\ref{short:dense-stage-executable} and
Section~\ref{short:anchored-physical-read}. Use the whole
physical return of Section~\ref{short:ordinary-dense-full-return}
for the joint predicates and any remaining comparison.

In the logarithmic cost of the dense reduction the coefficients
of the powers of \(k_q\) are bounded by fixed powers of \(B\)
times polynomials in \(x\). Here \(B=2^{O_A(x^4)}\) by the choice of
the reduction factor. In particular the bound applies to
\(\log_2(J+2)\). The integer \(J\) itself can be much larger.
The size condition (D4) controls the operations that depend on
\(J\) itself. Likewise the rational threshold for the fourth
moment needs \(O((\lambda u)^{-1})\) bits, by the denominator
bound in Appendix~\ref{app:D}. The finite search determines
one source choice before trying its possible target images,
so the algorithm needs no extra information about that choice.

For both ports a negative comparison between the two objects is conclusive only
through an exact empty necessary/full table or exhaustion of an
actual cover. It never measures the homogeneous group by that
necessary table. In particular the same-site \GroupClass{} chart and
literal history may be formed on each original side even if there is no map between the sides. The medium/\GroupClass{} auxiliary terminals
retain their own actual group and log-degree models; they neither
start a new ordinary input nor ask a new literal physical producer.

\subsection{Cost of retaining a copy of an earlier augmented comparison}

In a completed old augmented product a retained copy is attached to
one actual \emph{bare} retained anchor. The old whole stationary map and
its stipulated opposite-linear reading are carried on their genuine
alphabets at that anchor, and the old selected support is the original
birth incidence. It is not recomputed in the current smaller group.
Use the genuine already completed literal zero-child copy on this
support, without Hall-rebasing an old hidden affine condition indexed
by a moved anchor. At fixed full exterior (including each shared map)
its zero witnesses are exactly the actual child fiber of the original
prefix product. Composition transports a child only to the actual
image of that anchor. Hence keeping the child and its genuine path
and map equalities neither changes the joint public image nor changes
the measured original displacement, pair orbits and return kernels.
At exterior identity the fixed copies inject into their old actual
\GroupClass{}-identity groups. Thus the lowness used by the field proof is
preserved. A Hall subgroup may still permute these complete raw copies
when its exterior is not identity; this is an ordinary transported
literal-role action, not an assertion that an old marked kernel is
fixed at each moved copy.

Quantitatively a single raw record under this product needs at most
one additional retained anchor relative to its already addressed old
operands. If the candidate prezero copy has degree \(m\), and there
are at most \(2^{C_Ak}\) such anchor positions, its disjoint union
has degree at most \(2^{O_A(k)}(1+m)\), with an absolute constant for
both sides and the required paired scopes. One stores/carries a
whole map on its old alphabet, not one copy for each possible value
of the map. Conditional on its earlier address, the anchor contributes
at most \(C_A k\) to the log orbit of that record by orbit--stabilizer.
There are not \(O_A(x)\) fresh independent old anchors at one shared
height: a same-height subset solve either keeps the ancestor pins
fixed, or returns its exact literal equation and drops their proof
history. Only the next actually exposed anchor at a prefix merge
becomes an index. Nested live products through that construction have
bounded multiplicity per strictly shorter shared height. With
\(H=O_A(\sqrt x)\), the total original bare-record log orbit for
one bounded reader is still \(O_A((1+H)k)\), before any
smaller scalar cut. At the true field rank, each independent moving
field copy costs \(\Theta(h\log q)\) bits; hence the old omission
and mover allowance is still \(O_A(x/\sqrt{\log(2q)})\), not that
allowance plus one separate rank reserve for every decoration or for
the full family of anchors. Old long \GroupClass{} markers are a separate
top-only indexed prescription. This raw augmented addition does not
introduce a new level of private ratios. This argument proves the
cost of the stated retained augmented constructor; it does not
validate a projected type not known to come from that constructor.

\subsection{Choosing a common scale}
Fix the exponent in the degree bound on the retained domain once, large enough for the
bounded-arity constructions above. Fix rational dyadic cuts within
constant factors of the prescribed \(\rho,\eta\asymp_A x^{-3}\),
\(\delta\asymp_A x^{-3}\) with \(\delta\le a\eta\), and
\(\alpha\asymp_A x^{-1/2}\). Exponents and logarithmic thresholds
can be rounded outward. Let \(K\) be the scale of the original
pair in Theorem~\ref{thm:graph-isomorphism}; take the largest power of two
\(x\ge2\) with \(\lfloor\log_2 K\rfloor\ge C_*x^6\) for a
sufficiently large fixed integer \(C_*\). Compute
\(\lfloor\log_2 K\rfloor\) as an integer bit length minus one.
This is an exact integer test. The nominal bound \(N=4n\)
covers the two logical copies of the one homogeneous root on \(J\),
whose order is \(2n\). Hence \(K\le K_g\le K+1\); the same \(x\)
and constants are used throughout, not recomputed on a subdomain.
The fixed finite initial range uses the independent exact comparator
as in Section~\ref{short:ledger}. For any actual nonterminal branch,
the selected \(q\) obeys \(q\ge Q\); in particular
\[
    k_q\ge\delta K_g-O(1),\qquad
\log_2 K_g < 64 C_* x^6+2 .
\]
The first inequality takes logarithms of the lower bound
on the section alphabet, allowing a constant for the shifted
and rounded logarithms.
Here the second inequality uses failure of the test at \(2x\) for
the original \(K\) and the additive unit bound on \(K_g-K\).
The first bound dominates the dense \(2^{O_A(x^4)}\) bound and
the polynomial loss to any actual dense/original scale. Small-cap
calls below \(Q\) use the padded scale, not a newly tightened
cut on their possibly small effective domain.

On these two starts every other required numeric choice is either
an explicitly computed bound on an attained object or one common
choice of upper or lower precision for a proved family of numerical
parameters. The outer enumerations have log depth
\(O_A(K_g^2/x)\); the real star work starts at the inherited scale,
and the ordinary precision \(u=\rho\) gives nonterminal log cost
\(O_A(u^{-5}k)\). True \GroupClass{} degree, order and accuracy
coefficients are polynomial in \(x\); their floor is
\(\exp(O_A(\log^2(2+x)))\). Retained medium uses its own \(1/x\)
cut and its proved prime-width decrease. Enlarged occupied tables
use Section~\ref{short:auxiliary-boundary} with a separately
polynomial floor in their installed log-size coefficients. They are
not a \GroupClass{} parameter or an expanded input to the ideal
comparator. The literal retained-path tag and free-vector floors are
polynomial in the actual cut reciprocals. The independent opening
reserve has log \(O_A(x^5)\) at the retained starts and fields.
For the physical visits use the actual histories from
Section~\ref{short:actual-field-receipt} on the two admitted
literal starts. The recurrence of Appendix~\ref{app:X} gives a common installed bound
\(b\le2^{C_b x^6}\) by Appendix~\ref{app:X} and
Section~\ref{sec:cost-earlier}, for a fixed \(C_b\), with
actual \(q\) used at each visit. Save only this common majorant
and the other uniformly priced numerical bounds. The actual
fields, subgroup maps, coefficients, representatives, source pins
and lower-dimensional choices are found by the stated computations
or explicit searches. There is no profile listing a successful
witness per visit, nor a chosen target history.

More explicitly, the needed setting entries have bit length bounded
by a fixed polynomial in \(2+x+b+\log(k+2)\), and the number of
parameter types is bounded by a fixed polynomial in \(x\): one may
use uniform maxima where the proof uses only an upper bound, and a
uniform finer reciprocal where it uses only a lower accuracy. True
rank or width checks themselves are performed on the map;
the polynomially bounded profile is not a substitute for them.
The exponent constant in \(b\) comes from Appendix~\ref{app:X} and the
opening reserves and is independent of \(C_*\). Since \(k=O_A(K_g)\)
and the upper bound from the choice of the power of two bounds \(\log(k+2)\) by a
fixed polynomial in \(x\) once \(C_*\) is fixed, increasing
\(C_*\) absorbs this whole fixed polynomial and the desired
auxiliary floors. The entries together use \(O_A(K_g)\) bits.
Use the choices of Section~\ref{short:canonical-numeric-setting}
on both sides of every comparison. The induction in
Lemma~\ref{short:ordinary-dependency-closure} applies at this
common scale. It covers every permitted map through the union
of the target placements. Earlier decorated values are supplied
by the compatibility rules. Section~\ref{sec:fixed-arity}
accounts separately for the fixed-arity steps.

\subsection{Order of the numerical choices}
\label{short:canonical-numeric-setting}

The constants below are fixed once for the algorithm. At each
comparison compute the current orbits, fields, subgroups,
cosets and points. A threshold specifies a precision or an upper
bound. A test on a rank, orbit size, representation or field
uses its computed value.

\paragraph{Outer parameters.}
At the largest power of two \(x\) from the integer
test of Section~\ref{short:ordinary-native-profile}, use fixed rational multiples of
\(x^{-3}\) for \(\rho,\eta,\delta\), choosing \(\delta\le a\eta\),
a dyadic within a fixed factor of \(x^{-1/2}\) for the path cut,
and \(\gamma=1/x\) at fine medium leaves. Use the same physical
\(\epsilon=c^\star_A\alpha^2\) of
Section~\ref{short:extension-assembly}, not another adjustable
outer or field tolerance. Fix their two-sided
constant factors when proving the independent heavy and stationary
margins. Do not choose arbitrary finer outer cuts: this changes the
cap and layer counts. Define \(B\) by \(\log_2B=\lceil x/\delta\rceil\)
and the other actual outer integer bounds by the formulas of
Section~\ref{sec:short-driver}. In particular the array arity and
\(k_q\) use the measured section alphabet rather than the largest
array seen elsewhere. Small-cap detection always uses the same
nominal scale. All true searches for markers, trial images of a
chosen source, two-sided actual tints, dense modal output, plane bases
and charts are searched as specified, with their genuine sets of
possible images. They are not alternative numerical programs. The
source search can use a fixed ordering; the target restores all
prescribed actual tied data or tries the corresponding images, not
a second independent source-search preference. Numerical rounding
can use integer powers with the fixed slack of each inequality.

\paragraph{Low, \GroupClass{}, and auxiliary calls.}
At a mixed-width call use the parameters of the supplied acting groups
and block partition. If an integer upper bound is needed for \(h,L\),
use a fixed-constant ceiling of their defining bounds. This only
controls the cost proof: actual alternating sections, row-kernel
identities and the cases of the giant comparison are tested by the
real group maps. The comparison of the ideal tables has a separate cost bound. For \GroupClass{} input
use the ordered retained schedule of Section~\ref{short:compact-core}:
fix the genuine order, field and degree coefficients and desired
accuracy first; at the mixed-product step compute the list-depth,
\(v_1,M\) and then \(\nu=[C''v_1(1+M)]^{-2}\) as in the rate proof.
For a \GroupClass{} Fourier layer let \(L\) be the proved bound on the
actual derived length, and take an inverse-polynomial dyadic cut
\(\eta_0\) satisfying
\(P_0\sqrt{\eta_0}\le 1/(64v(L+1))\), with \(P_0\) fixed \emph{before}
this cut. Its upper bound for the width of the new matrix
cover is then fixed; only afterwards take the separate cut \(\xi\)
with \(Q_0\sqrt\xi\le1/(64v(L+1))\). Here \(Q_0\) depends on that
already fixed width, not on \(\xi\). These smaller cuts can shrink
retained ranks, but the proofs leave at least inverse-polynomial
rank fractions at the new fixed cut, so the corresponding lower
scale bounds are polynomial in its reciprocal. They are not imposed
by restarting a calculation on arbitrary smaller supports.

For an auxiliary \GroupClass{} input fix \(U=2+A+B+C+s\) from its true
original and auxiliary coefficients and use the cutoff \(U^{-c_4}\)
for the fixed sufficiently large proof constant. The retained terminal
keeps its fixed-poly precision \(cs\) and true retained fanouts. An
auxiliary installed coefficient enters the polynomial scale threshold,
not the \(F_{\rm nat}\) argument. At a retained occupied or stationary
traversal choose its log-orbit cutoff \(D\) at least the prescribed
fixed multiple of \(s(b+1)(c+1)\) for the actual traversal
widths \(b,c\); the accompanying \(O(D+b+1)\) actual log-size
coefficient is paid only where the proof sends it. In the anchored
medium comparison use the exact prepared type, prime width and
numbers of active factors, e.g. \(s=\lceil x(t+2)\rceil\) when the
static product has those \(t\) factors and one projective multiplicity.
No guess at the number of active factors is part of the root setting.

\paragraph{Dimension thresholds for coefficient comparisons.}
For graph and finite-coefficient comparisons the quantitative
application of Proposition~\ref{cm:subcubic} uses
\(\dim M\le k^{5/2}\). The
matrix-coset calls have \(O(k^2)\) coefficients before
any harmless fixed homogenization. The \GroupClass{} Fourier grade, where
its raw coefficient dimension can be larger, uses its separately
proved true short-cycle triple-difference test giving the same
weight premise. In these applications take one inverse-polynomial
\(\eta_0\) after the physical width bound and desired accuracy \(v\),
with \(P_0\sqrt{\eta_0}\le1/(Cv)\) for the fixed necessary slack.
In the small coefficient cases the retained high-rank cycle family
has size at least \(k/P\) with \(P\) polynomial in the actual
parameters and that reciprocal. Three moved positions would require
\(\Omega(k^3/P^3)\) coefficients, more than \(k^{5/2}+1\) at a
polynomial floor; thus the qualitative phrase ``arbitrarily small''
needs no additional search. In the Fourier-grade case use the
actual identities. The direct enumerations for small or
empty components have the separate bounds proved above.

\paragraph{Order of the scalar, phase and graph thresholds.}
For the scalar comparison choose its outer small-block and component
cuts by the prescribed individual accuracy and the consumed-dimension
sum. The reset bound \(P_1\) then depends on those cuts and the actual
original widths, not on the large positioned-row threshold. Choose the
requested sparse error/refinement \emph{charge} precision after that
bound, the sparse log density threshold \(R\) and then the grid size
\(t\). Define the separate \(U^3\) tolerance only afterwards, a dyadic
\(\lambda\) with
\(\lambda\le p^{-Rt^2}/(16t^2)\) and the indicated logarithmic size.
Choose the outer large-row threshold
only after its branching cost (in particular \(P_1\)) is bounded.
The bound on the small orbits and hence the bound \(h\) on the
support of a short row may depend polynomially on that threshold.
Now choose the precision for the inner graph and phase comparisons
using the bound on the number of descendants obtained by reducing
the rank or the number of slots. Complete each comparison and
recompress its answer before continuing. In the outer comparison
the loss in group order pays for the images tried for the old
direction. The larger alphabet of a child incurs no further
branching at that step. Thus a precision determined by \(h\)
leaves \(P_1\), the outer cutoff and the threshold unchanged.

For the final low comparison on one row, fix the accuracy and
widths before choosing \(\nu\). Then set \(\theta=c_0\sqrt\nu\)
with the fixed small multiplier from the simple-index test.
If necessary, increase the lower bound on the original scale
while keeping \(\theta\) fixed.

In the common phase comparison, first apply the outer component
cut using the width before the cut. Bound the retained field and
direction widths. Choose a sufficiently small flag fraction
\(\delta_1\) using the logarithmic index bound
\(O(\delta_1 k\dim(G\text{ carrier})\log p)\).
Here the dimension is that of the original matrix representation,
so the coefficient in this estimate is fixed before the flag is
constructed. The resulting flag has polynomially bounded length
\(e\). Choose the threshold \(2^{\tau k}\) for large pair orbits
using the bounds already obtained for the original directions and
the number of decreases in group order.

When all pair orbits are small, the orbit bound for the graph
comparisons includes the factor \(2^{2e\tau k}\). This factor
enters the local construction and its polynomial lower bound on
the scale. It leaves the outer estimate for decreases in group
order unchanged. Use the depth bound for decreasing ranks and
slot counts to choose the precisions of the graph comparisons.
All parameters in their polynomial bounds are now fixed.
The costs of completed calls add. The orbit arrays and code
coefficients in these calls do not enlarge the original matrix
representation. Since a polynomial choice of \(\tau\) suffices
for the large-orbit continuations, substituting this value of
\(\tau\) leaves the lower bound on the scale polynomial in the
small-orbit case. This is the
order of choices used in Sections~\ref{cm:twist}
and~\ref{cm:scalar}.

\paragraph{The two initial representations.}
At each field comparison use the current prime, dimension,
earlier marked set, rank and orbit data. The different
thresholds of Section~\ref{sec:layers} enter separately.
Use the recurrence in Appendix~\ref{app:X} once to bound
the coefficients. The choices of frames and the earlier
affine maps are made as in the field construction, in the
order of Lemma~\ref{short:ordinary-dependency-closure}. At both
entrances the original parameters and auxiliary coefficients
therefore satisfy their respective bounds. The common dyadic
parameters take \(O_A(K_g)\) bits. Each call computes the
remaining quantities from its groups and records.

\clearpage
\section{A degree-sensitive consequence}
\label{app:Z}

A further consequence of our general-graph result is a saving in the
exponent for graphs of bounded maximum degree. The fixed-parameter
algorithm of Ye, Chu and Lin~\cite[Theorem~1]{YCL26} has running time
\(d^{O(\log d)}n^{O(1)}\). Combining that result with
Theorem~\ref{thm:graph-isomorphism} gives, for two graphs on \(n\) vertices
each and of maximum degree at most \(d\), the running time
\[
  n^{O\left(1+\frac{\log(d+2)}{(\log\log(n+2))^{1/12}}\right)}.
\]
The additive constant in the exponent includes polynomial work in the
input size, also for bounded \(d\). We give only the idea of the
combination here; the fixed-parameter algorithm is described in
\cite{YCL26}.

\paragraph{Proof sketch.}
Write \(L=\log_2(n+2)\), \(D=\log_2(d+2)\), and
\(Z=\log_2(L+2)\). The two algorithms give logarithmic running times
\(O(L^2/Z^{1/6})\) and \(O(L+D^2)\), respectively. Use the
degree-parameterized algorithm when \(D\le L/Z^{1/12}\) and the
general algorithm otherwise. The logarithm of the resulting bound is
\[
 O\left(L+\min\left\{D^2,\frac{L^2}{Z^{1/6}}\right\}\right)
 \le O\left(L+\frac{LD}{Z^{1/12}}\right),
\]
using that the smaller of two nonnegative quantities is at most their
geometric mean. Both algorithms decide isomorphism and, in the affirmative
case, supply an isomorphism and the generators of the source
automorphism group. This gives the stated bound. In particular, up to
a polynomial factor in \(n\), the exponent is
\(O(\log(d+2)/(\log\log(n+2))^{1/12})\).
This is a consequence of the combination, rather than a change to the
general-graph algorithm proved in the main text.

\end{document}